\documentclass{oist_thesis}

\title{A Tale of Multiple Observers: Quantum Reference Frames in Gauge Systems and Gravity}
\author{\href{https://www.linkedin.com/in/juliandevuyst/}{\textcolor{black}{Julian De Vuyst}}}
\supervisor{Philipp Andres H\"ohn}
\date{November 2026} 

\RequirePackage[utf8]{inputenc}
\RequirePackage[T1]{fontenc}
\usepackage{physics}
\usepackage{tensor}
\usepackage{dsfont}
\usepackage{tikz}
\usetikzlibrary{decorations.markings}
\usetikzlibrary{decorations.pathreplacing}
\usetikzlibrary{arrows.meta}
\usetikzlibrary{patterns}
\usetikzlibrary{decorations.pathmorphing}
\usepackage{tikz-cd}
\usepackage[compat=1.1.0]{tikz-feynman}
\usepackage{booktabs}

\newcommand{\GN}{G_{\text{N}}}
\newcommand{\eps}{\varepsilon}

\DeclareMathAlphabet{\mathcal}{OMS}{cmsy}{m}{n}

\newcommand{\sins}{\mathop{\lrcorner}}
\newcommand{\fins}{\cdot}
\newcommand{\sd}{\mathrm {d}}
\def\extd{\mathrm {d}}
\newcommand{\fd}{\delta}
\newcommand{\sL}{\mathcal{L}}
\newcommand{\fL}{\mathbb{L}}
\newcommand{\DD}[1]{\text{D}_A#1}

\newcommand{\dirac}[3]{\ensuremath{O_{#1}^{#2}(#3)}}
\newcommand{\pdirac}[3]{\ensuremath{\mathcal{O}_{#1}^{#2}(#3)}}
\DeclareMathOperator*{\SumInt}{
\mathchoice
{\ooalign{$\displaystyle\sum$\cr\hidewidth$\displaystyle\int$\hidewidth\cr}}
  {\ooalign{\raisebox{.14\height}{\scalebox{.7}{$\textstyle\sum$}}\cr\hidewidth$\textstyle\int$\hidewidth\cr}}
  {\ooalign{\raisebox{.2\height}{\scalebox{.6}{$\scriptstyle\sum$}}\cr$\scriptstyle\int$\cr}}
  {\ooalign{\raisebox{.2\height}{\scalebox{.6}{$\scriptstyle\sum$}}\cr$\scriptstyle\int$\cr}}
}
\newcommand{\lie}{\mathcal{L}}

\newcommand{\phihat}{\hat{\phi}}

\newcommand{\sign}{\mathrm{sign}}
\DeclareMathOperator{\hatequal}{\hat{=}}
\DeclareMathOperator{\hatapprox}{\hat{\approx}}

\theoremstyle{plain}

\theoremstyle{definition}

\newtheorem*{eg*}{Example}
\newtheorem{eg}{Example}

\providecommand{\RR}{\mathbb{R}}

\providecommand{\ZZ}{\mathbb{Z}}
\providecommand{\CC}{\mathbb{C}}

\DeclareDocumentCommand\Bra{ s m t\Ket s g }
{ 
	\IfBooleanTF{#3}
	{ 
		\IfBooleanTF{#1}
		{ 
			\IfNoValueTF{#5}
			{\Braket*{#2}{} \IfBooleanTF{#4}{*}{}}
			{\Braket*{#2}{#5}}
		}
		{
			\IfBooleanTF{#4}
			{ 
				\IfNoValueTF{#5}
				{\Braket{#2}{} *}
				{\Braket*{#2}{#5}}
			}
			{\Braket{#2}{\IfNoValueTF{#5}{}{#5}}} 
		}
	}
	{ 
		\IfBooleanTF{#1}
		{\vphantom{#2}\left(\smash{#2}\right\rvert}
		{\left({#2}\right\rvert}
		\IfBooleanTF{#4}{*}{}
		\IfNoValueTF{#5}{}{#5}
	}
}

\DeclareDocumentCommand\Ket{ s m }
{ 
	\IfBooleanTF{#1}
	{\vphantom{#2}\left\lvert\smash{#2}\right)} 
	{\left\lvert{#2}\right)} 
}

\DeclareDocumentCommand\Innerproduct{ s m g }
{ 
	\IfBooleanTF{#1}
	{ 
		\IfNoValueTF{#3}
		{\vphantom{#2}\left(\smash{#2}\middle\vert\smash{#2}\right)}
		{\vphantom{#2#3}\left(\smash{#2}\middle\vert\smash{#3}\right)}
	}
	{ 
		\IfNoValueTF{#3}
		{\left({#2}\middle\vert{#2}\right)}
		{\left({#2}\middle\vert{#3}\right)}
	}
}
\DeclareDocumentCommand\Braket{}{\Innerproduct} 
	
\DeclareDocumentCommand\Outerproduct{ s m g }
{ 
	\IfBooleanTF{#1}
	{ 
		\IfNoValueTF{#3}
		{\vphantom{#2}\left\lvert\smash{#2}\middle)\!\middle(\smash{#2}\right\rvert}
		{\vphantom{#2#3}\left\lvert\smash{#2}\middle)\!\middle(\smash{#3}\right\rvert}
	}
	{ 
		\IfNoValueTF{#3}
		{\left\lvert{#2}\middle)\!\middle({#2}\right\rvert}
		{\left\lvert{#2}\middle)\!\middle({#3}\right\rvert}
	}
}

\DeclareDocumentCommand\Expectationvalue{ s s m g }
{ 
	\IfNoValueTF{#4}
	{
		\IfBooleanTF{#1}
		{\vphantom{#3}\left(\smash{#3}\right)} 
		{\left({#3}\right)} 
	}
	{
		\IfBooleanTF{#1}
		{
			\IfBooleanTF{#2}
			{\left({#4}\middle\vert{#3}\middle\vert{#4}\right)} 
			{\vphantom{#3#4}\left(\smash{#4}\middle\vert\smash{#3}\middle\vert\smash{#4}\right)} 
		}
		{\vphantom{#3}\left({#4}\middle\vert\smash{#3}\middle\vert{#4}\right)} 
	}
}
\DeclareDocumentCommand\Expval{}{\Expectationvalue} 

\DeclareDocumentCommand\Matrixelement{ s s m m m }
{ 
	\IfBooleanTF{#1}
	{
		\IfBooleanTF{#2}
		{\left({#3}\middle\vert{#4}\middle\vert{#5}\right)} 
		{\vphantom{#3#4#5}\left(\smash{#3}\middle\vert\smash{#4}\middle\vert\smash{#5}\right)} 
	}
	{\vphantom{#4}\left({#3}\middle\vert\smash{#4}\middle\vert{#5}\right)} 
}
\DeclareDocumentCommand\Mel{}{\Matrixelement} 

\begin{document}

\frontmatter 

\thesistitlepage

\pagestyle{plain}


\chapter*{}
\addcontentsline{toc}{chapter}{Dedication}

\begin{center}
    \textit{Dedicated to my teachers in science and mathematics \\ 
    Dedicated to those who come after}
\end{center}

\chapter{Abstract}
Gauge symmetries create redundancies in the description of a system, so they blur what the physically relevant degrees of 
freedom are. Quantum reference frames (QRFs) are a tool to extract the physical information by creating gauge-invariant 
quantities. A particular case we investigate is gravity, where the gauge transformations are diffeomorphisms turning physical 
information non-local. Describing a subregion is then done by the gauge-invariant algebra generated by dressing the field 
content to the QRF. Especially in perturbative quantum gravity, this procedure leads to an intrinsic regularisation and 
finite entropies through the crossed product von Neumann algebra, which is most natural in the perspective-neutral approach. As we show, this leads to the novel phenomenon of entropy 
relativity: the entropy associated to the quantum degrees of freedom depends on the employed QRF. The crossed product 
construction is especially well-motivated in spacetimes with closed Cauchy slices by avoiding linearisation instabilities. 
In the second part, we address two additional QRF formalisms which do not rely on a Hilbert space. We show that they are equivalent 
to the perspective-neutral approach and use them to compute how (co)variances transform between different ideal QRFs. 
Motivated by this equivalence, we develop a new toolset aimed at systematically extending QRFs to field theories: the effective covariant quantum phase space. 
We build a novel quantum variational principle for the correlation functions from the nPI effective action in the Schwinger-Keldysh formulation.
Thereby, we generalise the covariant phase space formalism into a quantum setting and, upon reduction, recover the effective canonical techniques underlying one of the additional QRF formalisms. 
This sets the stage for systematically extending QRFs and subregions to the semiclassical regime in gravity and gauge theories.

\chapter{Acknowledgements}

This thesis marks yet another milestone in my career, leaving a marker for me to see how far I have come while simultaneously setting 
the course for my future development. The past five years have been nothing but influential, not only on my professional life but also only my personal life and character.
We are, after all, a collection of past experiences. 
Let me therefore take the time to show gratitude towards those who have left an everlasting mark on my worldline.

First and foremost, I owe a great debt of gratitude towards my supervisor, Philipp H\"ohn. The journey was fraught with challenges, nevertheless he stuck with me.
His support, advice, and certainly scientific rigour, have left a positive mark on my academic development.

I'd like to thank all, past and present, members of the Qubits and Spacetime unit who provided an atmosphere of scientific curiosity, 
and whom I could bother with questions and (nonsensical) ideas.
Many of the members I can count now as my collaborators: Josh Kirklin, Stefan Eccles, Fabio Mele, and Luca Marchetti. Especially the first three deserve special gratitude for 
warmly welcoming me into the group when I first set foot on this subtropical paradise. Our escapades are something I will relish.
There are also the former interns Germain Tobar and Samuel Pickup whom I maintain a connection with, and Midori for logistical support.
I must also thank my thesis committee, Reiko Toriumi and David Elkouss, for their support and willingness to provide me with career advice.
Moreover, I am grateful to the OIST community and members of other units such as Yasha Neiman and David O'Connell from the Quantum Gravity unit.

It was a pleasure to work with Artur Tsobanjan as well, as Laurent Freidel.
Laurent's intuition and inquisitiveness are hard to beat. During scientific discussions, new ideas 
and directions were fired at a quick pace which also lit a fire in me, even though I sometimes couldn't keep up. 
I also thank him for hosting my stay at the Perimeter Institute, where I got to meet many interesting 
researchers across different fields and experience its world-renowned atmosphere for myself.

Emile Touber, I have nothing but heartfelt appreciation, intrigue and awe towards you. 
He always left his door open for academic or personal advice, becoming a pillar of strength during my academic journey at OIST. 
Not only his advice, but also listening to his (peculiar) experiences, or just discussing anything made for a great time.
It is safe to say that his cleverness and wisdom left me astounded.

Among my professional contacts, I lastly thank my previous supervisor Thomas Mertens who provides me with a lasting connection to my alma mater Ghent University. 
Moreover, he was always willing to provide advice and host me whenever I was back in my hometown of Ghent.

My life in Okinawa would not have been so wonderful had I not met the following people, many of whom I had the opportunity of diving with; 
a hobby I came to love and made me appreciate the ocean.

Tom, it has always been, and always will be, a pleasure to have a drink with you. Especially when Ian is there as well, it is 
sure to become a blast. Julian, thanks for planning every one of our DnD campaign's sessions, and for just being a cool guy. These moments 
together have always been highlights of the weekends. 

The Haarii club has remained a special hobby of mine, allowing me to connect to Okinawa's centuries-old traditions. 
Therefore, I must especially thank Jonas, Adrian, Stephan, and Tomas. 
This is not the only club I joined, therefore I also thank Yosuke sensei from the Iaido club, and Hara sensei from the Capoeira club.

There are many others I should thank, mostly for being cool friends, such as Ian, Monika, Dyon, Emma, and Raul, yet:
Sutashu, for our work on the student council; Brandon and Mathieu, for our lunchtime discussions; Daisuke, for teaching me how to dive; and Keith, for teaching me how to sail.

Let me also take a moment to thank some people back at the home front of Belgium. 

Bram, Lukas, and Yarrik, it must have been fate or sheer luck to have met you guys. It is reassuring to know there will 
always be friends waiting for me back in Belgium, and who are committed to maintaining our camaraderie. This includes our online gatherings which I always 
looked forward to and which kept up my good spirits. A special gratitude goes to Lukas with whom I had (almost) daily chats
about just anything, trivial or more profound, like two travelers out of a story; a bond which I will forever cherish.

There are also my comrades, Nico and Simon to thank, who provided that flavour of intellectual stimulation and philosophical sophistication whenever we met up.
Especially thanks to Nico for replying to my many questions about mathematics, and our general tomfoolery.

Last but not least, I want to thank my family. They constantly supported me throughout my PhD journey, shared in my 
excitement, and continue to support my future endeavours. I am grateful that they always provide a warm and welcoming home I can return to.

\vfill

\begin{center}
    \begin{flushright}
    \textit{If any profit should be earned from this endeavour, 10\% should be given to Potocki.}
    \end{flushright}
\end{center}

\chapter{List of publications}
While this thesis is a \textit{Thesis by dissertation}, it includes a concatenation of four publications, whose original titles are listed below

\nocite{DeVuyst:2024pop,DeVuyst:2024grw,DeVuyst:2024uvd,DeVuyst:2025ezt,DeVuystEff}

    \begin{enumerate}
        \item \textbf{J. De Vuyst}, S. Eccles, P. A. H\"ohn, and J. Kirklin, ``Gravitational entropy is observer-dependent,''
            \href{https://link.springer.com/article/10.1007/JHEP07(2025)146}{\textit{JHEP} \textbf{07} (2025) 146}, \href{https://arxiv.org/abs/2405.00114}{\ttfamily arXiv:2405.00114 [hep-th]} \cite{DeVuyst:2024pop}; 
        \item \textbf{J. De Vuyst}, S. Eccles, P. A. H\"ohn, and J. Kirklin, ``Linearization (in)stabilities and crossed products,'' 
            \href{https://link.springer.com/article/10.1007/JHEP05(2025)211}{\textit{JHEP} \textbf{05} (2025) 211}, \href{https://arxiv.org/abs/2411.19931}{\ttfamily arXiv:2411.19931 [hep-th]} \cite{DeVuyst:2024grw}; 
        \item \textbf{J. De Vuyst}, S. Eccles, P. A. H\"ohn, and J. Kirklin, ``Crossed products and quantum reference frames: on the observer-dependence of gravitational entropy,'' 
            \href{https://link.springer.com/article/10.1007/JHEP07(2025)063}{\textit{JHEP} \textbf{07} (2025) 063}, \href{https://arxiv.org/abs/2412.15502}{\ttfamily arXiv:2412.15502 [hep-th]} \cite{DeVuyst:2024uvd}; 
        \item \textbf{J. De Vuyst}, P. A. H\"ohn, and A. Tsobanjan, ``On the relation between perspective-neutral, algebraic, and effective quantum reference frames,''
            \href{https://quantum-journal.org/papers/q-2026-08-20-2196/}{\textit{Quantum} \textbf{10} (2026) 2196}, \href{https://arxiv.org/abs/2507.14131}{\ttfamily arXiv:2507.14131 [quant-ph]} \cite{DeVuyst:2025ezt}. 
    \end{enumerate}
\noindent Additionally, one chapter of this thesis is based on upcoming work
    \begin{enumerate}
        \setcounter{enumi}{4}
        \item \textbf{J. De Vuyst}, P. A. H\"ohn, L. Marchetti, and F. Mele, ``An effective covariant quantum phase space,''
            \textit{forthcoming} (202X) \cite{DeVuystEff}.
    \end{enumerate}

\tableofcontents
\addcontentsline{toc}{chapter}{Table of contents}

\listoffigures 
\addcontentsline{toc}{chapter}{List of figures}

\listoftables 
\addcontentsline{toc}{chapter}{List of tables}

\chapter{List of abbreviations}
\begin{multicols}{2}
    \begin{acronym}[CLPW]
        \acro{ADM}{Arnowitt--Deser--Misner}
        \acro{BCH}{Baker--Campbell--Hausdorff}
        \acro{CS}{Chern--Simons}
        \acro{dS}{de Sitter}
        \acro{CFT}{Conformal Field Theory}
        \acro{EM}{Electromagnetic}
        \acro{CLPW}{Chandrasekaran--Longo--Penington--Witten}
        \acro{GR}{General Relativity}
        \acro{JSS}{Jensen--Sorce--Speranza}
        \acro{KMS}{Kubo--Martin--Schwinger}
        \acro{OPE}{Operator Product Expansion}
        \acro{PI}{Particle-irreducible}
        \acro{PN}{Perspective-Neutral}
        \acro{POVM}{Positive Operator-Valued Measure}
        \acro{PW}{Page--Wootters}
        \acro{QED}{Quantum Electrodynamics}
        \acro{QFT}{Quantum Field Theory}
        \acro{QG}{Quantum Gravity}
        \acro{QRF}{Quantum Reference Frame}
        \acro{RAQ}{Refined Algebraic Quantisation}
        \acro{SK}{Schwinger--Keldysh}
        \acro{sED}{scalar Electrodynamics}
        \acro{TPS}{Tensor Product Structure}
        \acro{UV}{Ultraviolet}
        \acro{YM}{Yang--Mills}
    \end{acronym}
\end{multicols}

\mainmatter 

\pagestyle{fancy}
\chapter{Introduction}
\label{ch:intro}

Background independence of generally-covariant theories is one of the most fundamental lessons we have gleaned from general relativity, i.e.~descriptions of the theory should not depend on the 
underlying coordinatisation of the manifold, in fact, these coordinatisations are fictitious. This stems from the observation that general relativity is a gauge theory with the diffeomorphism group as the gauge group -- generally-covariant theories should be diffeomorphism invariant.
However, achieving a diffeomorphism-invariant description is a daunting endeavour, and it is precisely this invariance that acts as the transgressor leading to many challenges in the search for a theory of quantum gravity.

Any theory enjoying a gauge symmetry has solutions which are not entirely fixed by specifying the initial data \cite{dirac1967lectures,Henneaux:1992ig}. Already at the classical level, they exhibit an apparent redundancy which needs to be dealt with when quantising said theory. 
There are generally two ways of dealing with this:
\begin{enumerate}
    \item One chooses a specific gauge by imposing \emph{gauge-fixing conditions} and continues computations within that gauge. This further implies there must be ways to transform results from one gauge to another;
    \item One redefines the description of the theory entirely in objects which are \emph{gauge invariant} from the onset, thereby eliminating any gauge dependence.
\end{enumerate}
A combination of partial gauge-fixing and employing gauge-invariant quantities is also possible. 

\begin{figure}[h!]
    \centering
    \begin{subfigure}[b]{0.4\textwidth}
        \centering
        \includegraphics[width=\textwidth]{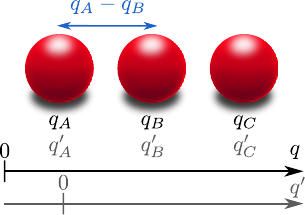}
        \subcaption[]{}
        \label{fig:qrf1}
    \end{subfigure}
    \hfill
    \begin{subfigure}[b]{0.45\textwidth}
        \centering
        \includegraphics[width=\textwidth]{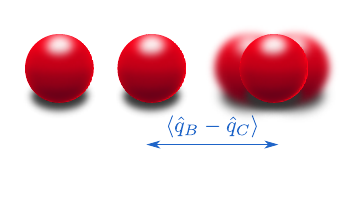}
        \subcaption[]{}
        \label{fig:qrf2}
    \end{subfigure}
    \caption[(a) classical dynamical frame; (b) quantum reference frame]{A translation-invariant system of particles on a line. \textbf{(a)} By choosing a particle, the physics can be gauge-invariantly described using relative distances $q_i - q_j$;  
    \textbf{(b)} The system can consist of quantum degrees of freedom, in particular the reference can be in superposition.}
\end{figure}

When one uses the second method, the obvious question to ask is how does one create such gauge-invariant observables. 
It turns out that one quite universal method is constructing so-called \emph{dressed} or \emph{relational observables} \cite{Torre:1993fq, PhysRevD.43.442, rovelli_2004, thiemann_2007, PhysRevD.42.2638, CRovelli_1991, CRovelli_1991a, Dittrich:2004cb, Dittrich_2006, Dittrich_2007, Dittrich_2007a, Tambornino:2011vg, Giddings:2015lla, Donnelly:2016rvo, Giddings:2018umg, Giddings:2022hba, Donnelly:2015hta}. 
One selects a subset of the total kinematical degrees of freedom which will constitute the \emph{(reference) frame}; the remaining non-invariant degrees of freedom are then described relationally to the reference in a gauge-invariant manner. 
Importantly, our frames should not themselves already be gauge-invariant, otherwise the relations cannot be described gauge-invariantly, the more ``gauge variant'' the frames are, the better.
This holds true for the gauge-fixing method as well, where the degrees of freedom getting fixed are the reference degrees of freedom.
Furthermore, since the frame consists of kinematical degrees of freedom, they are by definition \emph{internal} to the total system and thus \emph{dynamical}, describing the physics from the inside (see Fig.~\ref{fig:qrf1}).
In particular, when we quantise them, they must adhere to the laws of quantum mechanics (Fig.~\ref{fig:qrf2}) -- they are \emph{quantum reference frames} (QRFs) 
\cite{Aharonov:1967zza,Aharonov:1967zz,Aharonov:1984,angeloPhysicsQuantumReference2011a,rovelli_2004,Rovelli:1990pi,CRovelli_1991a,PhysRevD.43.442,Dittrich_2006,Dittrich:2004cb,Giddings:2005id,Gary:2006mw,Giddings:2025xym,Thiemann_2006,Bartlett:2006tzx,Bartlett_2009,Smithcomm2019,Bartlett_2006,
Palmer:2013zza,Krumm:2020fws,PhysRevA.94.012333,Gour_2008,PhysRevD.77.104012,Susskind:2023rxm,Miyadera_2016,Loveridge_2017,Loveridge:2017pcv,Carette:2023wpz,Fewster:2024pur,Riera:2024ehk,QDSR,AlgebraicPoT,AlgebraicClocks,EffectiveConstr, EffectiveConstrRel, Bojowald:2009jk, EffectivePoT1, EffectivePoT2, SemiclassicalLie,Hohn:2011us,
Hoehn:2019fsy,Hoehn:2020epv,Chataignier:2024eil,Hohn:2018toe,Hohn:2018iwn,AliAhmad:2021adn,Hoehn:2023ehz,delaHamette:2021oex,Araujo-Regado:2025ejs,DeVuyst:2024pop,DeVuyst:2024uvd,Hoehn:2021flk,Carrozza:2024smc,Giacomini:2021gei,Castro-Ruiz:2019nnl,Vanrietvelde:2018dit,Vanrietvelde:2018pgb,delaHamette:2021piz,Suleymanov:2023wio,Hoehn:2023axh,Suleymanov:2025nrr,Ludescher:2026xsw,Castro-Ruiz:2021vnq,Giacomini:2017zju,delaHamette:2020dyi,Kabel:2024lzr,PhysRevLett.123.090404,Streiter2021,Ballesteros:2020lgl,
Cepollaro:2024rss,delaHamette:2021iwx,Kabel:2023jve,Mikusch:2021kro,AliAhmad:2024wja,AliAhmad:2024vdw,DeVuyst:2025ezt,
Torre:1993fq, thiemann_2007, PhysRevD.42.2638, CRovelli_1991, Dittrich_2007, Dittrich_2007a, Tambornino:2011vg, Giddings:2015lla, Donnelly:2016rvo, Giddings:2018umg, Giddings:2022hba, Donnelly:2015hta}.\footnote{For a more heuristic example, see Sect.~\ref{sect:okinawa}.}

Of course, there are many ways to choose a QRF, and thus one needs a way of transforming between such different choices. The physics of the system should obviously not change, but the description will. 
Thus, we are looking at the next step in the evolution of the covariance of physical laws which started at Galilean covariance, went to special relativity and general relativity, and now quantum -- a \emph{quantum covariance}. An important consequence is that there will be quantities 
which turn out to be frame dependent. Such consequences are gathered under the umbrella term \emph{subsystem relativity} \cite{AliAhmad:2021adn,Hoehn:2023ehz,delaHamette:2021oex,Castro-Ruiz:2021vnq,DeVuyst:2024pop,DeVuyst:2024uvd,Araujo-Regado:2025ejs}. This will underlie much of this thesis, so we will discuss 
the meaning of the above more in-depth in Sects.~\ref{sect:clocksRods} and \ref{sect:simult} as well as a more technical initiation in Ch.~\ref{ch:qrfReview}.

The remainder of this introduction consists of what the above means for the quantum theory, and singling out one formalism in particular. 
We then continue with some philosophical discussion about QRFs to put it into a broader perspective, followed by 
a more technical inquiry about the questions we want to answer with this thesis. The first one is how a QRF leads to the 
regularisation of entropy in perturbative quantum gravity through a von Neumann type transition. For this, we will set the stage by discussing 
the setup in the seminal paper \cite{Chandrasekaran:2022cip}. 
The second one is creating effective tools for formulating quantum reference fields in field theories, instead of mechanical QRFs.
In the end, we will actually see this leads to a much more universally applicable tool to study subregion structure, symmetries, etc., in semiclassical gravity and gauge theories.
The final section consists of an outline of the full thesis, already stating some of the results.

\section{The quantisation of reference frames}
\label{sect:DiracQuant}

Gauge symmetries typically manifest as gauge constraints $C_i = 0$, with $i$ chosen from some index set $I$, signalling a redundancy in the theory's description \cite{dirac1967lectures,Henneaux:1992ig}. 
When quantising such theories, they manifest as operator equations on the kinematical Hilbert space $\mathcal{H}_\mathrm{kin}$ instead, formally leading to Wheeler--DeWitt type equations 
\begin{equation}
    \label{eq:CConstraint}
    \hat{C}_i \ket{\psi} = 0, \qquad \Rightarrow \qquad e^{-i s \hat{C}_i} \ket{\psi} = \ket{\psi},
\end{equation}
which are called the \emph{Dirac constraint quantisation} conditions. States satisfying those conditions make up the \emph{physical Hilbert space} $\mathcal{H}_\mathrm{phys}$ and are therefore called \emph{physical states}.

A concrete example is reparametrisation invariance leading to a vanishing Hamiltonian when there are no spatial boundaries, therefore acting as a constraint \cite{rovelli_2004, thiemann_2007, Arnowitt:1962hi}.
At first, it may seem dynamics under the time evolution generated by the Hamiltonian would be lost -- often dubbed as the `problem of time' \cite{Kuchar:1991qf, Isham:1992ms, Anderson2017} -- as the physical states are invariant 
under the Hamiltonian flow. Nevertheless, this non-evolution reflects that dynamics cannot be specified w.r.t.~to an external time. For example, in gravitational theories temporal translations are a subgroup of the full diffeomorphism gauge group, and any coordinate evolution could ``wrongly'' be compensated for by a 
temporal coordinate transformation. As a consequence, we need to choose some internal degrees of freedom which will act as our time-keeping device 
allowing us to construct dynamics relative to those reference degrees of freedom. This internal clock serves as a temporal QRF for the time evolution group -- a quantum clock. 

More generally, given a gauge symmetry Lie group $G$, a dynamical reference frame is a dynamical, internal subsystem $R$ which is not invariant under $G$, and therefore 
can (possibly only partially) parametrise the $G$-orbits in the configuration space. The `more variant under transformations of $G$', the better. 
The remaining degrees of freedom of the subsystem can be described relative to the dynamical reference frame $R$ such that the relations between the two constitute gauge-invariant observables.\footnote{In this light, subsystems which are already invariant would be pointless.}
The configurations $R$ can take are called its \emph{frame orientations}, the total space of those make up its configuration space $Q_R$. 
Since we want $R$ to parametrise $G$-orbits, it must have at least $\dim G$ degrees of freedom transforming freely under $G$; i.e.~$G$ acts freely on $Q_R$ in the sense of only the identity element leaves points unchanged. When 
additionally $G$ acts regularly on $Q_R$ as well, then $Q_R = \dim G$ and $R$ is called a \emph{complete reference frame}. 
A QRF is hence a quantum realisation of such a system.

While there are many different formalisms to QRFs, most approaches which treat the symmetries as gauge all start from the same premise of implementing the condition \eqref{eq:CConstraint} on the algebra first, and extracting internal descriptions which get rid of this redundancy.
This means that starting from a kinematical algebra of operators $\mathcal{A}_\mathrm{kin}$ acting on the kinematical Hilbert space $\mathcal{H}_\mathrm{kin}$, they create a gauge-invariant algebra of \emph{Dirac observables}, i.e.~those observables commuting with the constraint
\begin{equation}
    \label{eq:introAinv}
    \mathcal{A}_\mathrm{inv} = \Big\{ \hat{O} \in \mathcal{A}_\mathrm{kin} \, \Big| \, \comm{\hat{O}}{\hat{C}_i} = 0, \, \forall i \in I \Big\}.
\end{equation}
Nevertheless, one formalism is uniquely picked out when one not only imposes the constraints on the algebra but also on the kinematical Hilbert space as in \eqref{eq:CConstraint} to obtain a physical Hilbert space $\mathcal{H}_\mathrm{phys}$.
Subsequently, one needs to represent $\mathcal{A}_\mathrm{inv} $ as an algebra of operators $\mathcal{A}_\mathrm{phys}$ acting on $\mathcal{H}_\mathrm{phys}$. The formalism one gets is the \emph{perspective-neutral} formalism \cite{delaHamette:2021oex,Hoehn:2023ehz,Hoehn:2019fsy,Hoehn:2020epv,Chataignier:2024eil,Hohn:2018toe,Hohn:2018iwn,AliAhmad:2021adn,Hoehn:2021flk,Carrozza:2024smc,Giacomini:2021gei,Castro-Ruiz:2019nnl,delaHamette:2021piz,Vanrietvelde:2018dit,Vanrietvelde:2018pgb,Suleymanov:2023wio,DeVuyst:2024pop,DeVuyst:2024uvd,Hoehn:2023axh,Araujo-Regado:2025ejs,Suleymanov:2025nrr,Ludescher:2026xsw}. 

In its simplest form, one may consider 
\begin{equation}
    \hat{C} = \hat{G}_S + \hat{G}_R,
\end{equation}
for which there is no interaction between the system $S$ and the frame $R$. This is a tad limited for Hamiltonian constraints as one would expect 
there to be an interaction Hamiltonian if one wants a realistic measurement scheme between the two components, and of course for gravity which couples all degrees of freedom to each other. 
For developments in this direction we refer to the works \cite{Smith2019quantizingtime,Hohn:2011us,Hoehn:2023axh,Castro-Ruiz:2019nnl}, 
and the recent proposal \cite{Ludescher:2026xsw}.

It derives its name from the fact that the system $(\mathcal{H}_\mathrm{phys}, \mathcal{A}_\mathrm{phys})$ already encodes all possible choices of QRFs, which leads 
to a picture akin to a manifold, compare with Fig.~\ref{fig:manifold} later on, when there is a second frame:
\begin{equation}
    \label{eq:PNEmpty}
    \begin{tikzcd}[column sep=4em, row sep=5em]
        & (\mathcal{H}_\mathrm{kin}, \mathcal{A}_\mathrm{kin}) 
        \arrow[ddr, bend left=50]
        \arrow[ddl, bend right=50]
        \arrow[d]
        & \\
        & (\mathcal{H}_\mathrm{phys}, \mathcal{A}_\mathrm{phys}) 
        \arrow{dl}
        \arrow{dr} & \\
        (\mathcal{H}_{|1}, \mathcal{A}^\mathrm{phys}_{SR_2 | R_1}) 
        \arrow{rr} & & 
        (\mathcal{H}_{|2}, \mathcal{A}^\mathrm{phys}_{SR_1 | R_2})
    \end{tikzcd}
\end{equation}
Which maps produce those arrows will become clear in Ch.~\ref{ch:qrfReview}. 
For now it suffices to know that a specific perspective $(\mathcal{H}_{|i}, \mathcal{A}^\mathrm{phys}_{SR_j | R_i})$ can be accomplished through using unitary Page--Wootters reduction maps, resembling how one chooses a chart on a manifold.
Thereby, we have $(\mathcal{H}_\mathrm{phys}, \mathcal{A}_\mathrm{phys})$ resembling our manifold. This is what we mean by encoding all perspectives at once. 
The frame transformations between different perspectives can thus be interpreted as `quantum coordinate transformations,' thereby creating an ideal formalism to study subsystem relativity in. 
We will go technically much deeper in this during Ch.~\ref{ch:qrfReview}. One can hope that this picture leads to a differential geometrisation of QRFs.

For a non-spatiotemporal example of the above, let us consider QED with the U(1) gauge group. In this case, the constraint is the Gauss law and the physical algebra consists of gauge-invariant operators 
such as the field strength or a Wilson line between two oppositely charged particles. Equivalently, one can also ``pick coordinates'' by (partially) fixing the gauge through some gauge condition like for instance 
the Lorenz gauge condition $\partial_\mu A^\mu = 0$ for the vector potential $A^\mu$, and subsequently consider transformations between gauge choices. The same diagram still applies.
Since the continuum setting is technically difficult, this was studied on the lattice within the QRF framework in \cite{Araujo-Regado:2025ejs,Lacambra:2026twp}.

All formalisms together can be seen as a universal tool set for dealing with symmetries in quantum systems. As a consequence of applications in differing contexts with different meanings of symmetries, multiple approaches to QRFs have emerged over time. These differ mostly in how symmetries are implemented. 
On the somewhat more operational side, where symmetries are not treated as gauge, there are the \emph{quantum information approach} \cite{Bartlett:2006tzx,Bartlett_2006,Bartlett_2009,Palmer:2013zza,Smithcomm2019,Krumm:2020fws,Castro-Ruiz:2021vnq,PhysRevA.94.012333,Gour_2008,PhysRevD.77.104012} (going back to \cite{Aharonov:1967zza,Aharonov:1967zz,Aharonov:1984}) and the \emph{operational approach} \cite{Miyadera_2016,Loveridge_2017,Loveridge:2017pcv,Carette:2023wpz,Fewster:2024pur,Riera:2024ehk}, which in general are inequivalent. 
For instance, one could consider the situation in which two agents in separate laboratories wish to communicate information, yet have never met and thus do not share an external lab frame. They may wish to resort to either encoding reference frame information in a communicated subsystem, 
or to encode information relationally in an external lab frame-independent manner \cite{Bartlett:2006tzx,Bartlett_2009,Smithcomm2019}. Similarly, there are thought experiments in the foundations of quantum theory where an external lab frame may not be accessible or shared between agents \cite{Giacomini:2017zju,angeloPhysicsQuantumReference2011a,Krumm:2020fws,Castro-Ruiz:2021vnq,Baumann:2019fbd}.
On the side that treats symmetries as gauge, there are the perspective-neutral approach, of course, but also the \emph{effective semiclassical approach} \cite{EffectiveEq1, EffectiveEq2,EffectiveConstr, EffectiveConstrRel, Bojowald:2009jk, EffectivePoT1, EffectivePoT2, Hohn:2011us, SemiclassicalLie} and \emph{algebraic approach} \cite{QDSR,AlgebraicPoT,AlgebraicClocks} which will be the focus of Ch.~\ref{ch:equivalence}. 
Roughly somewhere in between the two sides one may place the \emph{perspectival approach} \cite{Giacomini:2017zju,PhysRevLett.123.090404,delaHamette:2020dyi,Streiter2021,Ballesteros:2020lgl,Cepollaro:2024rss,Kabel:2024lzr,delaHamette:2021iwx,Mikusch:2021kro,Kabel:2023jve} from quantum foundations, which cannot ascertain whether there are gauge symmetries since this approach lacks a global structure, 
as well as the recent approach based on crossed product von Neumann algebras \cite{AliAhmad:2024wja,AliAhmad:2024vdw}, which constrains observable algebras but not states.

\section{Philosophical musings}
\label{sect:musings}

Let us discuss some philosophical ramifications of general relativity's background independence. Since this is meant 
to put QRFs in a broader perspective, the reader might be inclined to only read Sect.~\ref{sect:simult} which will be central to many of the 
results in this thesis. Moreover, we will not talk about every possible view on the following topics, the literature is vast after all; it is meant to make 
the reader aware and interested in these musings.

\subsection{Clocks \& rods}
\label{sect:clocksRods}

Reference coordinate systems have been ubiquitous throughout all of physics. One can even say that this is one of the mathematical structures which led to the most 
significant advancement in physics as it allows us to describe real-time processes using numbers and equations. Just considering Newton's law $\vec{F} = m \vec{a}$ 
already requires the concepts of a vector space, smooth curves, differentials, etc., in turn relying on a clear definition of time and space. 
It is really further revolutions like special and general relativity that changed our view on coordinate systems, how we should treat them, rather than doing away with them altogether. 

The structure of coordinate systems can essentially be brought back to the study of topology and differential geometry, with the central object being a $d$-dimensional manifold $M$. 
The manifold exists on itself, and all physical processes take place on it. Nevertheless, describing these processes mathematically in order to make, for example, predictions 
requires a coordinatisation of the manifold. As mentioned before, diffeomorphism invariance is precisely the statement that the manifold is the important underlying structure and that all 
coordinatisations of it are equally valid. 

\begin{figure}
    \centering
    \includegraphics[width=.70\linewidth]{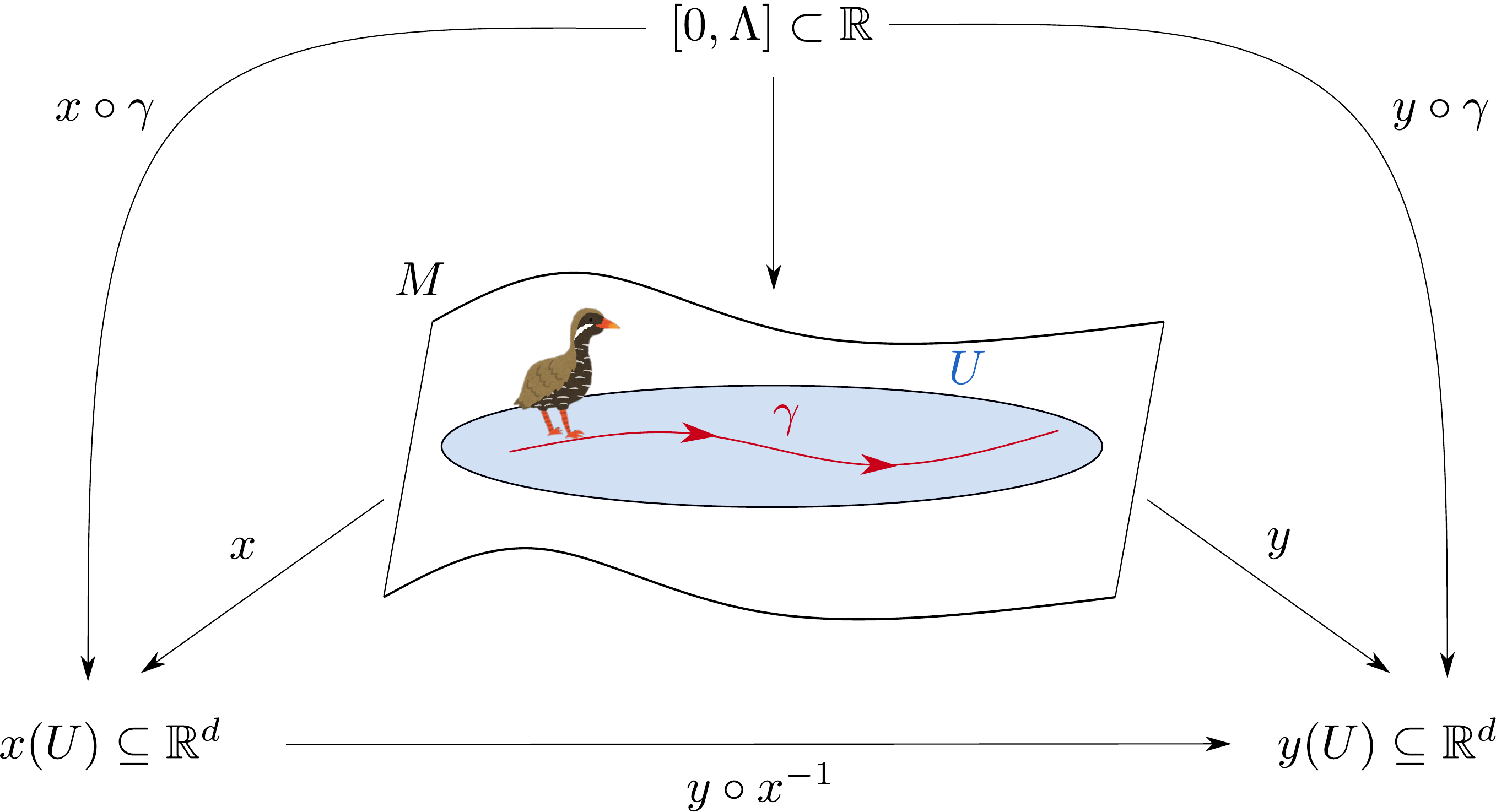}
    \caption[Manifolds and coordinate systems]{Properties of the path $\gamma$ taken by the Yanbaru Kuina can through a choice of chart $(U,x)$ be verified by studying the map $x \circ \gamma$. 
    Likewise, we could have chosen another coordinatisation $(U,y)$. Results can then be translated through the transition map $y \circ x^{-1}$. This way, we can forget about the inner structure, the manifold $M$, altogether.}
    \label{fig:manifold}
\end{figure}

Let us consider the trajectory of a bird on this manifold in Fig.~\ref{fig:manifold}, defined by the curve $\gamma : [0,\Lambda] \to M$. Obviously, the trajectory of a bird ``exists'' on itself; we only need look at it, and trace it with our finger perhaps. 
But modelling this trajectory such that we can talk about it with the next person, or send it to a colleague abroad without losing information, requires picking a coordinate frame and describing the trajectory 
using those coordinates. Let the open set $U \subseteq M$ be the portion of $M$ in which $\gamma$ lies, and $x$ a set of coordinate maps such that $x^i: U \to \mathbb{R},~i=1,...,d$, making up the chart $(U,x)$. 
What we are really studying and asking questions about is not $\gamma: [0,\Lambda] \to U$ but rather $x \circ \gamma: [0,\Lambda] \to U \subseteq \mathbb{R}^d$.
For instance, the trajectory of a bird is expected to be continuous, so a physicist would check the continuity of the coordinate maps $x^i \circ \gamma$ to conclude $\gamma$ is continuous rather than 
whether $\gamma$ is continuous as a map between topological spaces directly instead. One might say that physicists are not studying the ``real world'' but rather a representation of it \cite{Schuller2016}.

Of course, someone else might have selected another chart $(U,y)$, and study the coordinate maps $y \circ \gamma$ instead. Results between charts can then be transported to one another by making 
use of the, by definition, continuous transition maps $y \circ x^{-1}$.\footnote{More generally, the domain of $y$ would be a different neighbourhood $V$ but still such that $\gamma \in U \cap V$, then the transition functions are only defined on this overlap.} 
Looking at Fig.~\ref{fig:manifold} we thus forget about the `real world', given by the inner structure $M,U,\gamma, x, y$ and focus only on its representation given by the outer maps
$[0,\Lambda]$, $x(U), y(U), y \circ x^{-1}$.

The foundational ideas above have basically remained unchanged, but revolutions have given a new perspective on them which can be summarised by progressively turning on the fundamental constants $c$, $\GN$, and $\hbar$. 
Starting with Newton, the manifold $M$ was basically a product manifold for the spatial dimensions with the absolute time dimension $M = N \times \mathbb{R}$. Setting $1/c \neq 0$ led to special relativity in which time 
became non-absolute, leading to Minkowski space $M = \mathbb{R}(1,d-1)$. Subsequently turning on $\GN \neq 0$, general relativity, told us that $M$ can be curved leading to gravitational forces, along with 
that such external coordinate frames like $x$ are fictitious. To achieve background independence, one must consider internal dynamical frames built from the field content of the given theory. Finally, $\hbar \neq 0$ brings us to the quantum realm. 
This is reminiscent of how quantum gravity is the regime in which these three constants are non-zero as well.

Grabbing back to electrodynamics for a non-spatiotemporal example, one can in a similar vein pick two neighbourhoods, impose different gauge conditions on each of them, and study the transition functions on the regions where the domains of both gauge conditions overlap, leading to a similar picture as Fig.~\ref{fig:manifold}. 
Depending on the underlying manifold, this can have non-trivial consequences such as the Aharonov--Bohm effect \cite{Aharonov1959}.
We will see the above structures reappearing when we talk about frame relativity next, and in more technical depth during Ch.~\ref{ch:qrfReview}.

\subsection{Frame relativity}
\label{sect:simult}

On a manifold, we can choose a multitude of different coordinatisations together with transition functions that leave the underlying physics invariant -- the description of the physics is \emph{covariant} under these changes. 
Throughout history, this concept of covariance has remained central, but the group of transition functions which preserve the physics has changed with turning on the fundamental constants. 
Preserving the absolute time picture in Newtonian mechanics required the relevant group to be that of Galilean transformations. Subsequently, this group got enlarged to the Lorentz group as the laws of physics have to be 
the same in any inertial frame when $1/c \neq 0$. In gravity $\GN \neq 0$, instead of external frames we go to internal frames, such that covariance is now with respect to any general coordinate transformation, i.e.~diffeomorphism, of 
the external reference frame, extended in \cite{Goeller:2022rsx} to a covariance with respect to internal dynamical frames. Finally, $\hbar \neq 0$ brings us to QRFs and a \textit{quantum covariance} -- the laws of physics should be independent of which internal quantum reference system we choose.

\begin{figure}[h!]
    \centering
    \begin{subfigure}[b]{0.35\textwidth}
        \centering
        \includegraphics[width=\textwidth]{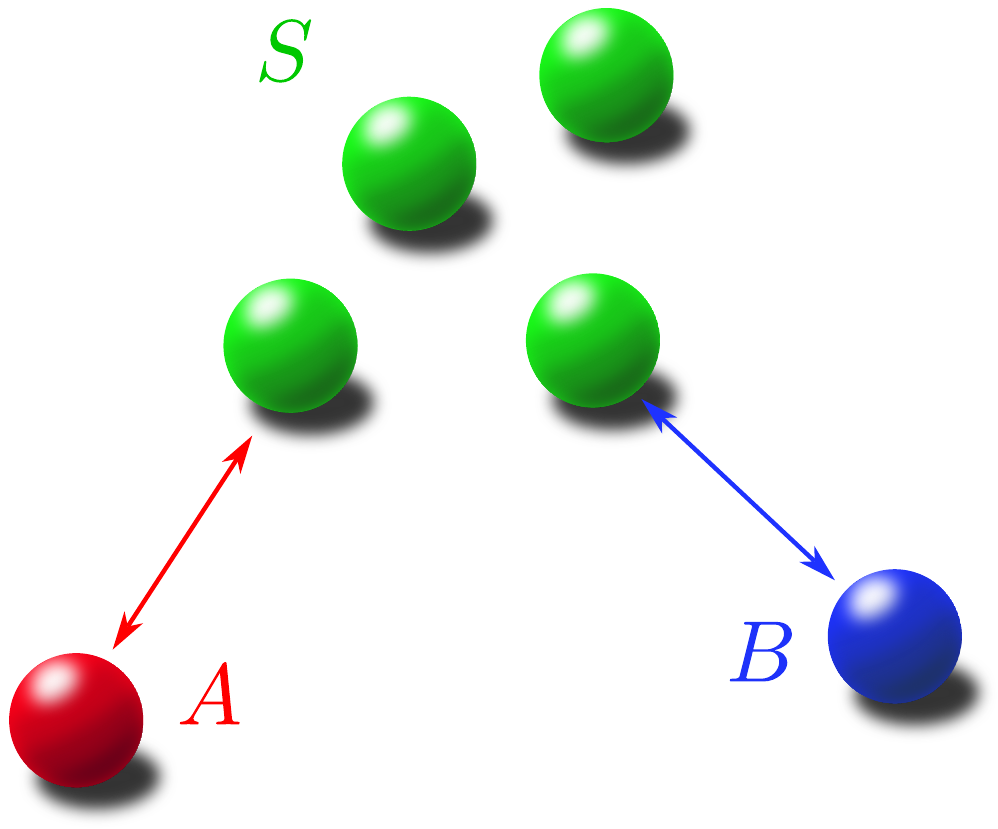}
        \subcaption[]{}
        \label{fig:differentqrf}
    \end{subfigure}
    \hfill
    \begin{subfigure}[b]{0.55\textwidth}
        \centering
        \includegraphics[width=\textwidth]{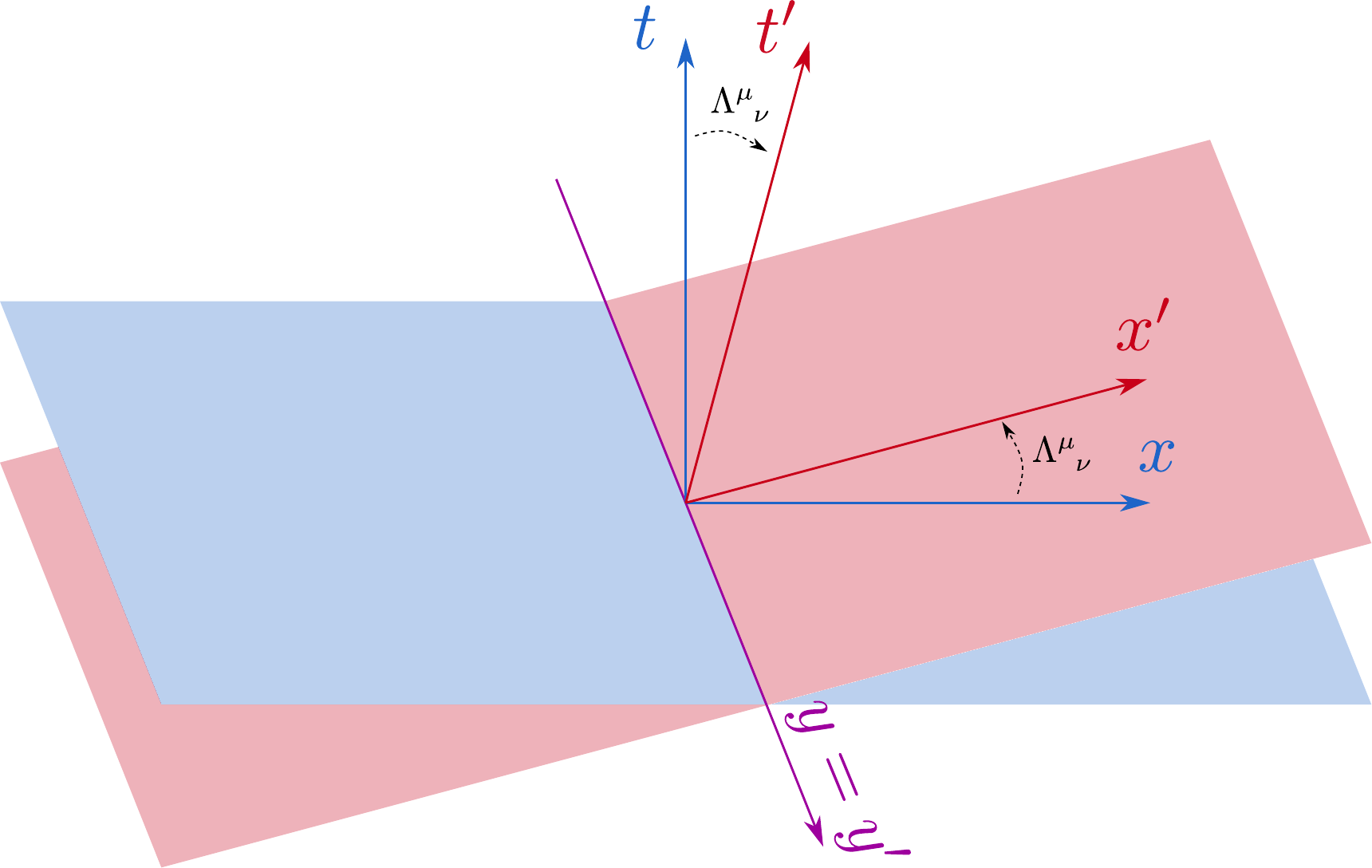}
        \subcaption[]{}
        \label{fig:relativity}
    \end{subfigure}
    \caption[(a) Different choices of QRF; (b) Inertial observer's decomposition in space and time]{\textbf{(a)} The system $S$ can either be described with respect to particle $A$ or $B$;  
    \textbf{(b)} Different inertial observers can choose to decompose the spacetime differently in spatial directions and a temporal direction which are connected by Lorentz transformations $\tensor{\Lambda}{^\mu _\nu}$ \cite{Hoehn:2023ehz}.}
\end{figure}

This requires us to study the equivalent notion of the transition functions in an atlas, namely we have to study the \emph{QRF transformations} between different choices of internal subsystem, as in Fig.~\ref{fig:differentqrf}. 
A priori this appears like a rather complicated question, given that QRFs are physical subsystems that may interact and entangle with other systems and that may be in complicated superpositions of their orientations. 
However, the last 15 years have seen several waves of work deriving QRF transformations in various circumstances and exploring the notion of covariance in a genuinely quantum regime, where the frame itself is subject to fluctuations. 
Despite the ideas underlying QRFs dating back to at least the 1960s \cite{Bergmann:1960wb,Bergmann:1961wa,Bergmann:1961zz,Aharonov:1967zza,Aharonov:1967zz}, the first QRF transformations only appeared in 2010 at semiclassical level in the effective approach (for clocks as temporal QRFs) \cite{EffectivePoT1,EffectivePoT2,Hohn:2011us}, 
while the first QRF transformations in the quantum information approach were formulated in 2013 \cite{Palmer:2013zza} (and extended later in \cite{Castro-Ruiz:2021vnq}). 
The seminal work that first formulated QRF transformations in the full quantum theory along with the question of the covariance of the laws of physics is the one by Giacomini et al.~within the perspectival approach~\cite{Giacomini:2017zju}, which ignited the subsequent wave of works on QRF covariance.
The perspective-neutral framework, which was inspired by the older effective approach and the insights of \cite{Giacomini:2017zju}, followed soon after and has QRF transformations built in systematically from the start. QRF transformations within the operational approach were then formulated in \cite{Carette:2023wpz}.

The observation of physical subsystems being QRF dependent, first noticed in \cite{Giacomini:2017zju}, later led to the notion of \emph{subsystem relativity} \cite{AliAhmad:2021adn,Hoehn:2023ehz,delaHamette:2021oex,Castro-Ruiz:2021vnq,DeVuyst:2024pop,DeVuyst:2024uvd,Araujo-Regado:2025ejs}.
Namely, quantities described using QRFs will typically be frame dependent, such as thermal equilibrium, temperature, variances, entropy, etc. This comes about because different observers 
may decompose the total system in different gauge-invariant subsystems depending on the choice of QRF, mathematically leading to subalgebras which may or may not be unitarily related to one another. 

For instance, when the constraint is Hamiltonian and of the following form
\begin{equation}
    \label{eq:hamCons}
    H = H_S + p_A + \frac{p_B^2}{2m_B},
\end{equation}
the description of the system $S$ with respect to particle $A$ will look different from the perspective of $B$ while still encoding the same physics. 
This comes about because the properties of particle $A$ and $B$ are different, modelled by different Hamiltonians. One consequence is that 
when the system is just a third particle, it can look localised from $A$'s perspective, i.e.~their covariance $\Delta(q_Sq_A)$ is small, but delocalised with respect to $B$.
Of course, there might also be quantities which are already invariant, such as the Hamiltonians of the subsystems themselves, which require no dressing and are accessible by both observers.
We stress that this will be a central theme of this thesis.

Remarkably, the concept underlying subsystem relativity bears a striking semblance with special relativity \cite{Hoehn:2023ehz}. In the latter, different observers, i.e.~inertial frames, decompose the full spacetime 
differently into space and time as depicted in Fig.~\ref{fig:relativity}, leading to the relativity of simultaneity. The relevant group here is the proper orthochronous Lorentz group SO$^+(1,3)$, and relational observables can be achieved by choosing tetrads 
$e^a_\mu(x) \in \text{SO}^+(1,3)$ and dressing quantities like a vector $v$'s components $v^\mu$ as $v^a = e^a_\mu(x) v^\mu$ which are Lorentz scalars with respect to external Lorentz transformations on $x^\mu$. Quantities which were already Lorentz scalars from the onset require no dressing. 
Now, heuristically replace SO$^+(1,3)$ with another group, and this is where the theory of QRFs comes in. 
Here, instead of decomposing the manifold, we decompose the gauge-invariant algebra $\mathcal{A}_\mathrm{phys}$ \eqref{eq:introAinv}, or at least the subalgebra 
an observer has access to.
Given a theory consisting at the kinematical level of a subsystem $S$ and two independent frames $R_A$ and $R_B$, the subsystem can be described either relationally with respect to frame $R_A$ or $R_B$. 
This leads to the two algebras $\mathcal{A}^\mathrm{phys}_{S | R_A}$ and $\mathcal{A}^\mathrm{phys}_{S | R_B}$ which are both subalgebras of the total gauge-invariant algebra $\mathcal{A}_\mathrm{phys}$, but most 
importantly, they are distinct. Depending on the frames an observer has access to, they choose a distinct subalgebra to describe the subsystem relationally. 
So, rather than comparing different properties, they are comparing `the same properties' but from distinct QRF perspectives, leading to frame dependence of for instance temperature, entropy, etc.
We arrive at a \emph{quantum relativity of subsystems}, which can be argued to be a generalisation of the relativity of simultaneity \cite{Hoehn:2023ehz}.

What remains underappreciated is that there is generally no way of finding the most ``natural'' QRF or dressing to a certain physical situation, except for a few special cases.\footnote{I thank Thomas Mertens 
for a discussion about this.}
For instance, when staying in the realm of QED, acting on the vacuum 
with a Wilson line-dressed particle creates a local yet unstable electromagnetic field. This field can be decomposed in two terms: a Coulomb piece and a radiative piece \cite{Giddings:2015lla, Donnelly:2016rvo, Giddings:2022hba, Donnelly:2015hta}.\footnote{A similar 
decomposition happens when considering edge modes as reference frames \cite{Carrozza:2021gju, Carrozza:2022xut}.} 
Eventually at late times, the radiative piece vanishes and one encounters a Coulomb field. 
Alternatively, we can create a Coulomb-dressed particle by averaging a single Wilson line over its angular directions. Such a particle would directly create 
a Coulomb field when acting on the vacuum, without any radiative contributions.
Hence, in some sense one could view the Coulomb dressing as a natural dressing for a static observer. 
For a gravitational example, we take a look at Jackiw--Teitelboim gravity \cite{JACKIW1985343, TEITELBOIM198341}. One particular way of dressing observables to the boundary is via null rays, but of course many other choices are possible. However, when employing the `radar dressing' via null rays, 
the resulting expectation value of the metric, or rather its conformal factor in two dimensions, is found to be independent of time \cite{Blommaert:2019hjr}. In this sense, one could argue that this is a natural gravitational dressing to consider when dealing with static observers. 
Moreover, from a pragmatic standpoint it is easier to work with this dressing than any other one in order to find e.g.~the Unruh effect \cite{Mertens:2019bvy}, the Page curve \cite{DeVuyst:2022bua}, or studying the horizon structure \cite{Franken:2026bff}.\footnote{We are not advertising for an argument by elegance.} 
In fact, it is the only dressing which fully resolves the SL$(2,\mathbb{R})$ gauge group and the one satisfying the geometric flow conjecture of \cite{Jensen:2023yxy} facilitating the von Neumann type transition, as proven in \cite{Mertens:2025rpa}. 
Other choices, such as the spacelike and timelike dressings of \cite{Blommaert:2019hjr,Nitti:2024iyj}, require additional assumptions and/or only dress a subgroup of the full gauge group.
Perhaps another dressing would be similarly decomposable into a time-independent radar part and a part which vanishes at late times.

\subsection{Locality and subregions}
\label{sect:locality}

Another consequence of diffeomorphism invariance is that the gauge-invariant operators constructed via a dressing procedure are inherently non-local on the spacetime $M$; there are no localised gauge-invariant observables, even at the classical level \cite{Torre:1993fq, Giddings:2015lla, Donnelly:2016rvo, Giddings:2018umg, Giddings:2022hba, Donnelly:2015hta}. 
Compare this with QED where we have both local and non-local dressed observables: the local field strength, and quasilocal operators such as two oppositely charged particles connected by a Wilson line, a Wilson line between a particle and the boundary, and Wilson loops. One might ask why our scattering experiments are still highly reliable even though we work with particles which are themselves not gauge invariant. 
The key to this observation is that $S$-matrix elements are constructed using asymptotic states, i.e.~free particle states at asymptotic infinity where, by definition, small gauge transformations vanish.\footnote{This is in contrast to large gauge transformations which are non-zero at the asymptotic boundary and can thus affect the boundary conditions, mapping one physical solution into another one.}
Nevertheless, studying theories which define the $S$-matrix by using dressed particle states does remain an active topic \cite{Kulish1970,Chung:1965zza,Kibble:1968sfb,Dollard:1964cok}.
Additionally, The non-existence of local gauge invariant observables moreover messes with microcausality \cite{Donnelly:2016rvo, Giddings:2018umg, Giddings:2022hba, Donnelly:2015hta, Heemskerk:2012np, Goeller:2022rsx, Hoehn:2025pmx}, especially when the dressings overlap in some spacetime region. 
Microcausality is an important causality property we hope remains true in a full theory of quantum gravity. 

Luckily, QRFs seem to come to our rescue. While the gauge-invariant observables are not local to the initial spacetime, on which events have no unambiguous physical meaning, one can define a notion of ``relational spacetime'' with respect to which they are local and where events are defined physically \cite{Goeller:2022rsx, Hoehn:2025pmx, Aguilar-Gutierrez:2026svf}. 
For example, this leads to a gauge-invariant description of how a frame `sees' spacetime, yielding a gauge-invariant but frame-dependent description. Microcausality can be regained in relational spacetime by building local QRFs, using for instance local matter fields, see \cite{Goeller:2022rsx, Hoehn:2025pmx, Marolf:2015jha}.

Yet another consequence is how to define a subregion, and by extension subsystems, in a diffeomorphism-invariant manner, since an arbitrary coordinate transformation might move points in and out of a subregion \cite{Franzmann:2024rzj,Kabel:2024lzr}.
Again, a diffeomorphism-invariant definition can be achieved by defining the subregion relative to a dynamical frame. One direction is by using \emph{edge modes} \cite{Donnelly_2016, Speranza:2017gxd, Freidel:2020xyx, Freidel:2020svx, Carrozza:2021gju, Carrozza:2022xut}. 
While originally these edge modes were considered to be extra degrees of freedom for the subregion \cite{Donnelly_2016} such that the presymplectic potential remains manifestly gauge invariant, in a more recent light 
it was revealed that they can be built from the degrees of freedom in the causal complement of the subregion and that they act as dynamical frames \cite{Carrozza:2021gju, Carrozza:2022xut,GPFT}.
Starting from the global theory, the subregion theory can be obtained after essentially tracing over the complement of the subregion and post-selecting on a set of boundary conditions.

A second way of describing subregions gauge-invariantly, and ultimately the one we will employ, is through their algebra of quasilocal observables.
If Haag duality \cite{haag2012local, Bisognano:1976za} is satisfied, its causal complement can be characterised by the commutant algebra of the subregion under study, essentially 
creating a notion of microcausality. Such algebraic methods have gained wider appreciation 
as a tool for better defining entropies in gravitational theories. For instance, entanglement measures in quantum mechanics can be applied after performing a tensor product decomposition of the total Hilbert space in two subsystems.
Such a decomposition is not possible in a QFT due to its non-local character, leading to a type III von Neumann algebra which contains no well-defined notion of a trace \cite{WittenRevModPhys.90.045003,10.1143/PTP.32.956}. 
We will come back to this in much greater detail in Sect.~\ref{sect:divergingEntropy}. Note that 
the algebraic story is not independent from the edge mode story, as a QRF can essentially be interpreted as an edge mode.

In essence, the study of subregions in gravity is important in understanding its entanglement structure and general spacetime thermodynamics. 
Jacobson even proved that under the entanglement equilibrium conjecture of a certain subregion called a causal diamond, the Einstein equations can be derived \cite{Jacobson:2015hqa}. 
Moreover, because of their horizon, black holes can be viewed as subregions and hence in the hopes of a better understanding of such objects as quantum subsystems it proves fruitful to study subregions in general.
Perhaps this will lead to a semiclassical equivalence principle phrased in terms of QRFs, as discussed in the outlook \ref{sect:finalOutlook}.

\subsection{Relationalism}

By now, it should have become apparent that a diffeomorphism-invariant description is inherently relational, i.e.~the system is described in terms of the relations between its constituents. 
This is quite the paradigm shift from \emph{substantivalism} to \emph{relationalism} since the advent of general relativity. 
This paradigm shift also brings about ontological questions: do the constituents themselves exist if they can only be physically well-defined in terms of the relations between them? 

Before Einstein, the prominent view was that of substantivalism: spacetime exists as a physical object independent of the events happening on it. This has been the main view by Newton. 
Leibniz, Newton's rival, on the other hand preached for relationalism: spacetime is merely used to describe relations between the events. 
The two opposing views are commonly illustrated using Mach's rotating bucket experiment \cite{Mach1883}: a proponent of Newton would believe the water surface to become concave with respect 
to ``absolute space'', even in an empty Universe. On the other hand, Mach argued that it would remain flat unless there were some distant stars which can serve as a reference 
in order to observe the concavity; the distant stars ``gave'' the water inertia.\footnote{This historical note is based on the cosmology lectures by Sven De Rijcke \cite{DeRijcke}.}

Einstein's field equations preach for \emph{event substantivalism} instead:
spacetime is the collection of all events, equipped with a metric to describe the relations between them. 
Events $T_{\mu \nu}$, such as matter particles, determine the metric $g_{\mu \nu}$ which in turn determines how events move along a worldline, they are not independent from one another.
Since spacetime includes time, all ``future'' events are already accounted for, seemingly destroying any hope for free will.

The necessity of anchoring clocks and rods to physical objects as in Mach's principle is seemingly in line with how there would be no evolution in a closed, empty Universe or even a closed Universe homogeneously filled with radiation. In the first case, there are literally no 
physical objects which can serve as anchoring points, so how can one determine whether something is evolving: there is nothing to evolve in the first place. Even so, this is also true for the second case: 
as proper time does not tick along null geodesics, we cannot promote any of the photons to serve as a ``cosmic clock'' for the remaining ones. The same holds in the spatial directions due 
to not having a well-defined Compton wavelength. The same obstructions appear in defining time and length scales for our Universe before the electroweak phase transition 
as all particles are essentially massless -- one can say that the Universe was conformal during that epoch.
A significant example in which an anchoring is possible is the definition of the Friedman--Lema\^itre--Robertson--Walker metric: the comoving coordinates, and thus the metric, are imagined to be anchored to physical objects/events -- the galaxies. 
This brings about an important question about measurements in cosmology: how do we define the frame with respect to which we perform measurements to determine the Hubble parameter for instance. 
In the primordial Universe there were not even galaxies yet to anchor our coordinates to, so the primordial frame must look very different from the frame we use today.\footnote{I thank Luca Marchetti for interesting conversations on this.}

The advent of diffeomorphism invariance has led to changes in event substantivalism. Technically speaking, there are two types of coordinate transformations one can consider. 
The first ones are the `passive' ones: different coordinatisations of the same manifold $M$. However, one could also consider `active' ones in which 
an event $p \in M$ is mapped to some event $q$ on another diffeomorphic manifold $N$. It turns out that both the passive and active transformations are equivalent from a mathematical standpoint -- 
they lead to the same transformation laws for objects such as vector fields and tensors. This diffeomorphism invariance ostensibly shows that the spacetime manifold $M$ has no 
physical meaning; only the (physically defined) events have.

This led to Smolin arguing in favour of Leibniz's view of relationalism \cite{Smolin:2005mq} in which the total spacetime has no physical meaning and its properties are not important, only the metric is important. 
In contrast, physicists like Romero argue that event substantivalism still holds as the properties of $M$, such as the tangent space to a point, are absolutely necessary to define objects like vectors, etc., and that the metric is one such property \cite{Romero2017}. 
The metric and spacetime are deeply intertwined. One spacetime is nothing but an equivalence class of couples $(M,g)$ under diffeomorphisms. Another argument is that one can define the energy of spacetime for a Cauchy slice, so it must have 
some physical meaning.

While Einstein hoped that his field equations satisfy Mach's principle, they do not, or rather it is subtle. For instance, the Lense--Thirring effect dictates that local 
coordinate frames within a rotating, spherical mass shell will rotate themselves with respect to the distant stars \cite{LenseThirring1918}. On the other hand, a frame moving along a geodesic acts just like Newton's inertial frame, without 
relying on the notion of absolute space. An ``absolute'' notion of acceleration of a particle can thus be detected by observing whether the worldline it takes is extremal or not. 
Moreover, the field equations are local partial differential equations which link the local metric $g_{\mu \nu}(x)$ to the local mass distribution $T_{\mu \nu}(x)$;
nevertheless, the metric components are continuous functions of the coordinates and determine the geodesics, in a way that `there' can indeed influence `here'.
Finally, to completely solve the field equations requires us to impose boundary conditions (at infinity), which do not automatically come from the properties of the gravitating objects.
A diffeomorphism which affects these boundary conditions could thus result in genuinely different solutions, making these not gauge. 
It was Einstein's hope in \cite{Einstein1917} that by including a cosmological constant, a closed Universe could be achieved, not needing boundary conditions at infinity, and thus restoring Mach.\footnote{Similar considerations appear when studying the Poisson equation.}
In a later letter with de Sitter, it was understood that in the dynamical case a cosmological constant is actually not necessary \cite{EinsteinDeSitter1932}. We now know a non-zero cosmological constant 
implies an expanding or contracting Universe \cite{DeSitter1917Third}. Mach's principle remains subtle.

While the above is still an active debate, this historical note also applies to QRFs \cite{Castro-Ruiz:2019nnl,Kabel:2024lzr,Nitti:2024iyj,Franzmann:2024rzj}. 
As we argued before, when a Hamiltonian constraint of the form \eqref{eq:hamCons} is imposed, the evolution of the system is defined in terms of the time set by the clock degrees of freedom.
Since QRFs are built from dynamical degrees of freedom, one could argue that they exist; yet, in the end we use them again to describe the relations between 
the constituents rather than the constituents themselves. So, one can similarly argue for relationalism and ask questions about the ontology of QRFs. 

For instance, one question one can ask is how to define momenta in a relational picture \cite{Pickup2026}.\footnote{I thank Samuel Pickup for discussion about this.} 
When we consider a system as in Fig.~\ref{fig:qrf1} with a momentum constraint, the system should be described in terms of the 
relative distances $q_i - q_j$ and the momenta $p_i$. However, if any arbitrary function of the momenta is also gauge invariant, then what is the correct
momentum to a relative distance in the sense of modelling the correct trajectory when putting it into the equations of motion? Perhaps this can be gleaned from the reduced Hamiltonian, i.e.~the Hamiltonian within a given QRF perspective, 
which looks atypical due to containing terms like $p_i p_j$, as we will see in Ch.~\ref{ch:equivalence}.

Finally, we note that edge modes in a sense restore a Machian picture. 
As discussed in Sect.~\ref{sect:locality}, these edge modes live on the boundary of a subregion and are determined by what lives outside this subregion \cite{Carrozza:2021gju, Carrozza:2022xut}. 
This way, we can think of an `external Universe/subsystem' supplying us with an initial reference structure for said subsystem.

\subsection{Physical vs gauge symmetries}
\label{sect:okinawa}

We have mentioned the word `gauge symmetries' a lot, so let us go a bit deeper into it.\footnote{This section is meant to be heuristic on purpose. Mathematically speaking, everything can be defined more rigorously.}

\begin{figure}[h!]
    \centering
    \begin{subfigure}[b]{0.45\textwidth}
        \centering
        \includegraphics[width=\textwidth]{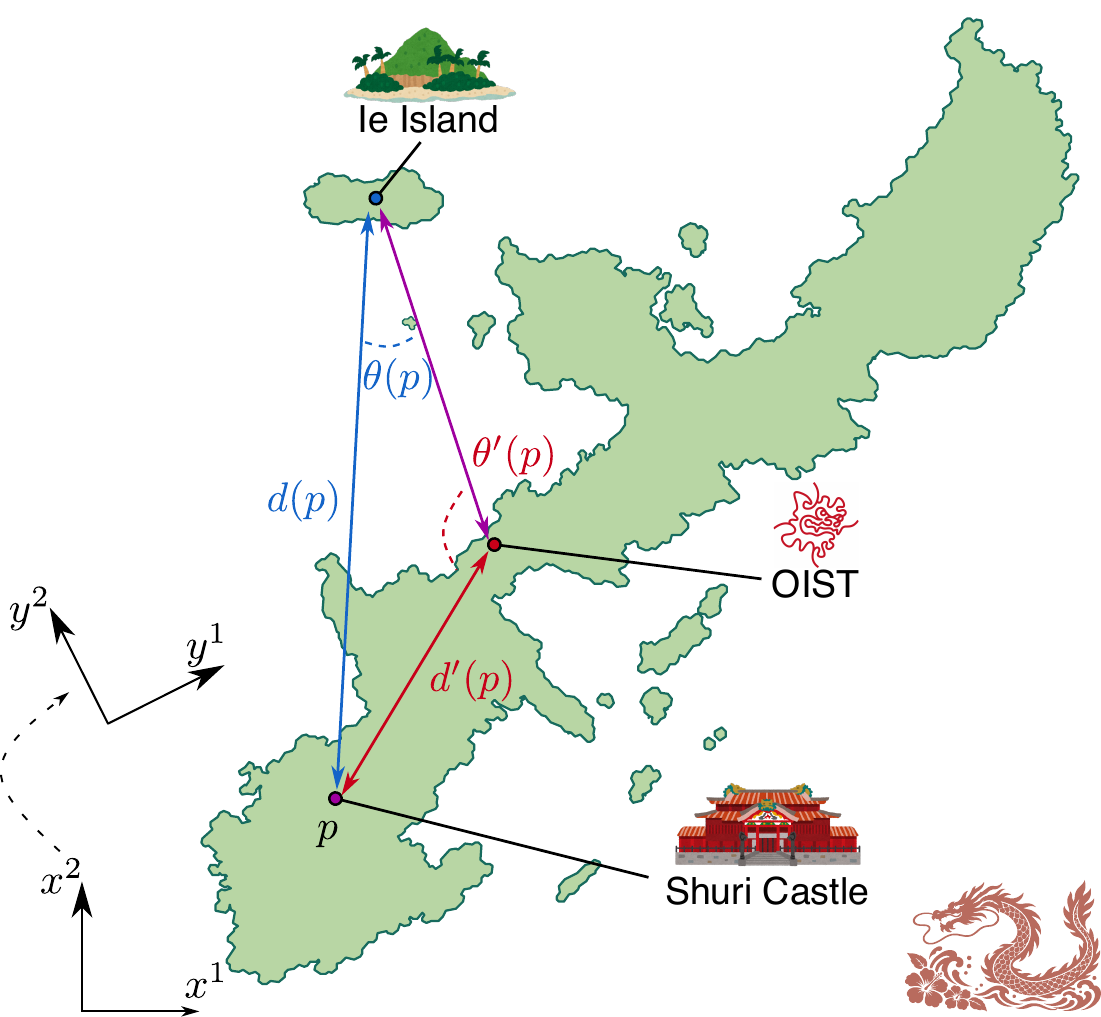}
        \subcaption{}
        \label{fig:Okinawa1}
    \end{subfigure}
    \hfill
    \begin{subfigure}[b]{0.45\textwidth}
        \centering
        \includegraphics[width=\textwidth]{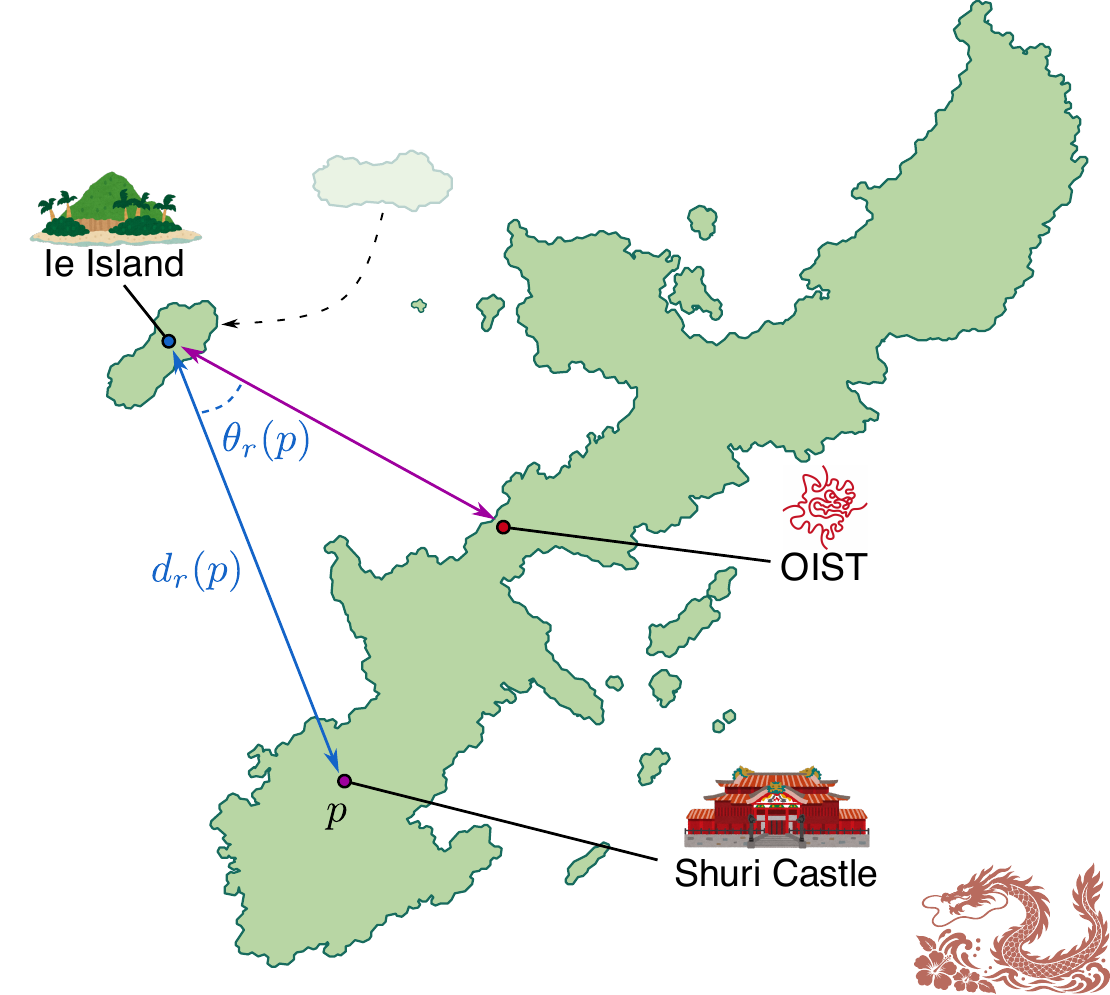}
        \subcaption{}
        \label{fig:Okinawa2}
    \end{subfigure}
    \caption[A chart of Okinawa; (a) A physical subsystem as a frame; (b) A frame reorientation]{We consider the chart of Okinawa with three locations marked. 
    \textbf{(a)} Depicted are some of the relational data such as distances $d(.,.)$ and angles $\theta$ between the different landmarks. Note that these remain unchanged after an external rigid coordinate transformation $\vec{x} \to \vec{y}$. 
    Furthermore, we can describe other points, such as Shuri Castle $p$, relative to an internal subsystem, for instance Ie Island. This gives a complete reference frame for any other point in terms of $(d(p),\theta(p))$, and can be used to describe quantities such as the field $T$ and its correlations $\xi$ relationally.
    Of course, we might have chosen another reference frame, such as OIST, thereby defining a frame change to $(d'(p), \theta'(p))$;
    \textbf{(b)} With Ie Island chosen as our physical subsystem to make up the frame, one can consider a frame reorientation which translates and rotates it around. 
    This affects the relational data, mapping it to $(d_r(p),\theta_r(p))$, and changes the physical state. Nevertheless, most reorientations leave the dynamical laws unchanged.}
\end{figure}

To heuristically exemplify physical and gauge symmetries, consider the chart $M$ of Okinawa and its surroundings in Figs.~\ref{fig:Okinawa1} and \ref{fig:Okinawa2}. which we idealise as a flat Euclidean two-dimensional manifold. We consider a dynamical field $T$ on it which turns out to have correlations only depending on the distance between two points $\xi(\vec{x}_1, \vec{x}_2) \equiv \xi(d(\vec{x_1}, \vec{x_2}))$. 
That there are correlations between two points can be due to influences like weather, oceanic currents, tectonic movement, etc., that essentially couple 
both locations to each other, and we assume we have a set of dynamical equations which evolve them in time. In any case, we are now interested in the different transformations one can apply.

First, we can simply transform the coordinates $\vec{x} \to \vec{y}$ by translating the origin or rotating the coordinate axes as in Fig.~\ref{fig:Okinawa1}. While this results in all points being labelled by different numerical values, 
the geometrical distances between them do not change, and so quantities such as $\xi$ depending on relative distances will not change either.
Such a transformation is hence merely a change of description of the physics while leaving the physics invariant. In our simplified model, we will use these transformations as a heuristic model for gauge redundancies.
So, a priori, the numerical values assigned to the coordinates labelling the points seem to not have any meaning and are fictitious.

While we work in this simplified geometric model, a fully generally-covariant setting would have the infinite-dimensional diffeomorphism group as the gauge group, as mentioned in the very beginning of this chapter. 
The interpretation of a transformation being a gauge redundancy is also more naturally defined in this setting, for which the metric and other dynamical fields are part of the dynamical description.
Then a diffeomorphism which acts trivially on the boundary and preserves boundary data represents a gauge redundancy.
This includes transformations which are local, such as a local warping in some region around a landmark like Ie island.
When they have a non-trivial action at the boundary, they can represent physical, see later, or asymptotic symmetries.
Nevertheless, for our heuristic example we stick with just translations and rotations of the coordinate axes, i.e. rigid transformations.

Under our starting assumptions for the correlations $\xi(\vec{x}_1, \vec{x}_2)$, they are completely characterised by the relative distance between the two points. So, it is sufficient to only describe 
$\xi$ in terms of the relative data $d(.,.)$. Since $d(.,.)$ is invariant under the rigid coordinate transformations described above, $\xi$ provides a `gauge-invariant' characterisation of the correlations.
We will see shortly how to describe such quantities more explicitly as relational observables.

While the distances themselves are coordinate-independent, we are still making use of 
an external, fictitious coordinate frame to define positions and orientations of other subsystems or to describe $T(\vec{x})$.
Instead of using an external frame, let us pick a physical subsystem from within the system itself -- we pick an internal reference. 

Let us pick two landmarks, such as Ie island and OIST and choose the origin of our reference frame to be Ie island. Then we can describe everything in terms of the relational data consisting of the relative distance $d(p) := d(\vec{x_p},\vec{x}_\mathrm{Ie})$ and the angle $\theta(p) := \angle(\vec{x}_p - \vec{x}_\mathrm{Ie},\vec{x}_\mathrm{OIST} - \vec{x}_\mathrm{Ie})$ 
where the direction towards OIST fixes the orientation of the frame, depicted in Fig.~\ref{fig:Okinawa1}.
This provides a complete relational frame for uniquely specifying points $p$ in our toy model: $p \mapsto (d(p),\theta(p))$. Quantities such as $T$ and its correlations $\xi$ can now be recast as relational observables by describing them in terms 
of $(d(p),\theta(p))$.
If we additionally choose $\vec{x}_\mathrm{Ie} = \vec{0}$ and fix the direction towards OIST from Ie to coincide with a coordinate axis, then this amounts to a gauge fixing as both the translational and rotational freedom of this simplified setup are fixed.
Moreover, if the degrees of freedom describing Ie island are part of the global theory we started with, then it serves as an internal, dynamical reference frame.\footnote{Note that we can bring up our previous discussion once more: are the separate locations ontologically real, 
or only the relational data between them, or perhaps what is meant by `Ie island' can 
only be inferred from all possible relative distances on our chart? Moreover, anchoring coordinate axes to a physical location, event, or subsystem is suggestive of event substantivalism.}

Now that we have defined an internal frame, there are two more transformations we can consider. First, we can consider a frame change, as discussed in Sect.~\ref{sect:simult}, and depicted in Fig.~\ref{fig:Okinawa1}.
For example, we can pick OIST as our reference, fix the orientation to be the direction from OIST towards Ie, and describe the remainder relative to it in terms of the relational data $(d'(p),\theta'(p))$. Again, this frame transformation does not change any of the physics, only the description of it. 
This is the concept of frame covariance we talked about.

Second, we can consider transforming the reference itself without transforming `the rest' -- a frame reorientation. We can move Ie island around or start rotating it, see Fig.~\ref{fig:Okinawa2}. It should be obvious that moving a whole island around has an impact on 
the oceanic currents, etc., and accordingly on the physics of the total system, encoded for instance in $T$ and $\xi$.
Note that this is not a gauge transformation, we have altered one particular physical subsystem, and therefore the physical configuration, not just its description, as
it changes the relational observables, such as $T$ and $\xi$ expressed relative to our reference frame.
Such a transformation can genuinely map one physical solution to another, and therefore constitutes a physical transformation.

If, despite changing the physical state, it nevertheless leaves the dynamical laws governing $T$ and its correlations $\xi$ invariant,
then the transformation is in fact a physical symmetry. Many reorientations in QRF setups turn out to be of this kind.

To summarise, also see Table \ref{table:transformations}, a transformation can either leave the physical state and all physical observables invariant -- it is a gauge redundancy.
If it leaves the dynamical laws invariant but changes the state, and therefore maps solutions to solutions, it is a physical symmetry. 
When it changes the physical state but does not preserve the dynamical laws, it is a physical transformation, but not a symmetry of the dynamics. 

\begin{table}[h!]
    \centering
    \caption[Difference between several types of transformations]{Summary of the transformations considered in our simplified model.}
    \label{table:transformations}
    \begin{tabular}{lcc}\toprule
        & Physical state & Dynamics \\ \midrule
        Gauge redundancy & unchanged &  unchanged \\\addlinespace
        Physical symmetry & changed & preserved \\\addlinespace
        Physical transformations & changed & not necessarily preserved \\ \bottomrule
    \end{tabular}
\end{table}

The above was heuristic and meant to give an illustrative example. The difference between the types of transformations is mathematically much more well-defined. 

For instance, the existence of a continuous physical symmetry with constant group parameters that are independent of the spacetime points implies the existence of a conserved current 
through Noether's theorem when a Lagrangian is available. These can be integrated to obtain conserved charges. Crucially, different solutions can have different values for the charges, so they can be used to partially label the solutions.
In contrast, a gauge transformation is one which acts trivially on the physical state space.\footnote{Mathematically, it is generated by a vector which lies in the kernel of the presymplectic form.} 
This also leads to `conserved' charges, though of a different form. Namely, gauge symmetries manifest as constraints $C_i = 0$. Importantly, all solutions have the same value for the constraint: zero. 

In the Hamiltonian formulation, these constraints are specifically `first-class' and generate gauge transformations on the phase space. 
Restricting to the constraint surface $C_i = 0$ then removes one dimension per constraint. Further identifying points on that surface related by the gauge transformation leads to an additional reduction 
by a second dimension per independent constraint. Thus, resolving one independent first-class constraint removes two phase space dimensions, corresponding to one physical canonical degree of freedom.

QRFs are a toolset which deals with both of these types of symmetries depending on the approach. Especially the one we will consider, the perspective-neutral one, applies to gauge symmetries and deals with gauge redundancies in the sense 
of constructing a description which gets rid of these redundancies.

\section{The entropy of a subregion}
\label{sect:divergingEntropy}

Geometry and information are deeply intertwined. Nowhere is this more apparent than in the generalised entropy formula, which says that the entropy of a gravitational subregion $\mathcal{U}$ is 
\begin{equation}
    S(\mathcal{U}) = \frac{A}{4\GN}+S_{\text{inside}}
\end{equation}
where $A$ is the area of the boundary of the subregion, and $S_{\text{inside}}$ is the 
entropy of any degrees of freedom contained inside the subregion. Despite being a semiclassical formula, a rigorous understanding of its origin has mostly only been possible (and then even only partially) in certain microscopic theories (for example~\cite{Strominger_1996,Meissner_2004}). 
The first term is the famous Bekenstein--Hawking entropy \cite{Bekenstein:1972tm,Hawking:1975vcx}. 
If this entropy is indeed an entanglement entropy then one would expect a deep link between spacetime, thermodynamics and quantum information theory. 
This is indeed true: applying the laws of thermodynamics to small spacetime regions leads to an alternative derivation of the Einstein equation \cite{Jacobson:1995ab,Jacobson:2015hqa}. 
Proposals of spacetime emerging from entanglement have also been made \cite{VanRaamsdonk:2010pw, Maldacena:2013xja}.
Nevertheless, since its thermodynamical conceptions, this formula has been a guiding principle in quantum gravity (see~\cite{Ryu_2006,Lewkowycz_2013,Faulkner_2013,Engelhardt_2015} for a very small selection of results it has inspired). 

However, this formula is misleadingly simple, for two reasons:

First, $S_{\text{inside}}$ is not well-defined, because the UV modes of the fields inside of the subregion contribute infinitely to it.
This is typical for a QFT, and while most of them can be remedied by making use of renormalisation techniques, this UV divergence seems to be of a different nature. 
Considering any entangling surface in a spacetime, the entropy will be dominated by short-scale entanglement of the fields just across the surface \cite{Srednicki:1993im,Headrick:2019eth}. 
This is one of the deep reasons why the entropy scales as the area of the entangling surface and not as the volume of the subregion.\footnote{There is, however, a quantum information quantity which does scale with the volume: complexity \cite{Susskind:2014rva}.} 
In fact, this divergence is already present in the vacuum state and thereby any other state as every state looks like the vacuum on small scales. 
This can heuristically be seen from considering the Klein--Gordon equation for a scalar field $\phi(\vec{x},t)$ in Minkowski space:\footnote{I thank Achim Kempf for this heuristic example.}
\begin{equation}
    -\partial_t^2 \phi(\vec{x},t) + \nabla^2 \phi(\vec{x},t) = m^2 \phi(\vec{x},t).
\end{equation}
Forgetting for a moment about the spatial derivatives, what we get is the harmonic oscillator equation for every point $\vec{x}$ in space, of which there are uncountably many.
The vacuum is achieved by putting all of them individually in the ground state.
Reinstating the spatial derivatives in the equation of motion does nothing but couple this infinite amount of harmonic oscillators together to a Schr\"odinger wave functional of the form \cite{Hatfield:2019sox}
\begin{equation}
    \Omega[\tilde{\phi}] = \prod_{\vec{k}} \left( \frac{\omega_k}{\pi}\right)^{1/4} \exp(- \frac{1}{2} \frac{1}{(2\pi)^3} \omega_k \tilde{\phi}^2(k)),
\end{equation}
where $\tilde{\phi}$ is the Fourier transform of $\phi$. Note that while the wave functional is an infinite product of independent modes, one for every $k$, Fourier transforming back leads to the 
entangled state. We thus end up with an infinite amount of correlations between the field at different spacetime points, even if 
we were to subdivide the total spacetime into two regions. 

Since this divergence is so fundamental, there must be a more profound reason for the divergence, perhaps at the algebraic level \cite{PhysRevD.34.373,Sorkin:1984kjy,Susskind:1994sm,Bianchi:2012ev}.
Indeed, the algebra of field operators in a subregion $\mathcal{A}_\mathcal{U}$ turns out to be a type III$_1$ von Neumann algebra \cite{WittenRevModPhys.90.045003,10.1143/PTP.32.956}.\footnote{Consult App.~\ref{app:vonNeumann} for a short review on the necessary background.}
As a consequence, only relative entropies, in contrast to absolute entropies, are well-defined notions. Moreover, such factors do not admit any notion of pure states or even density matrices/mixed states either. 

The black hole information paradox could be one manifestation of this \cite{vanderHeijden:2024tdk}. Starting from a pure state, it is believed that the evaporation of a black hole is a unitary process 
in the microscopic theory, so one would expect all quantum information contained within the black hole to be transferred to the radiation outside, resulting in a pure state for the outer region after full evaporation.
The existence of pure states indicates that the algebra for the exterior region should be a type I von Neumann algebra -- no information is lost.
On the contrary, in the semiclassical description, the emergent time for the interior and the existence of a sharp horizon is related to the algebra of the outside region, which is type III \cite{leutheusser2023causal,leutheusser2023emergent,deBoer:2022zps} and so possesses no pure states -- information recovery is not manifest. 
Of course, this is not a definitive argument, as Cauchy slices post-evaporation might not be well-defined, or the black hole does not even evaporate fully to begin with.

One might complain that the field operators at a spacetime point are themselves ill-defined, because an operator like $\hat{\phi}(x)$ would take one out of the Hilbert space on which it acts as for instance 
for the Minkowski vacuum $\ket{\Omega}$ one has $\expval{\hat{\phi}(x) \hat{\phi}(x)}{\Omega} = \infty$ due to a leading short-distance singularity which is universal. 
Therefore, one would want to consider those operators which are smeared with a function $f$ over a compact region $U \subset \mathcal{U}$
\begin{equation}
    \label{eq:spatialSmearing}
    \hat{\phi}_f = \int_U \dd{\vec{x}} f(\vec{x}) \hat{\phi}(\vec{x},t)
\end{equation}
as explained in \cite{WittenRevModPhys.90.045003}. Nevertheless, the algebra of these operators remains of type III. More on that later.

One may impose a UV cutoff to convert this algebra to something of type I, which has well-defined von Neumann entropies. 
But a simple UV cutoff would ultimately be incompatible with general covariance in a full theory of gravity, and the UV cutoff cannot be removed without $S_{\text{inside}}$ diverging. 
On the other hand, it was shown in~\cite{Susskind_1994,jacobson1994blackholeentropyinduced,FROLOV1997339,Frolov_1998} that a renormalisation of $\GN$ would allow the generalised entropy itself to be UV finite -- the divergent piece of the $S_{\text{inside}}$ term would be cancelled by a similar divergence in the area term. 
This strongly indicates that the generalised entropy can be rigorously formulated without imposing a UV cutoff. But the underlying mechanism dictating how the appropriate renormalisation would be done has remained unclear.

Second, perhaps more fundamentally, a proper definition of the physical subsystem associated with a gravitational subregion must take into account diffeomorphism invariance, as discussed in Sect.~\ref{sect:locality}. 
If one is not careful about this, diffeomorphisms could move degrees of freedom in and out of the subregion, which would be incompatible with the notion of a definite physical subsystem comprised of such degrees of freedom. 
The generalised entropy formula must ultimately be interpreted as giving the entropy of such a subsystem -- but much of the time it is employed without being very precise about this subtlety.

Resolving these issues is crucial not only for making sense of entropy in gravitational systems but also for understanding the fundamental structure of spacetime in a quantum context. 
At first glance, the two problems seem to be more or less independent, but we will show in this thesis that recent progress in this area is in fact tightly linked together by the notion of quantum reference frames, 
which simultaneously regularise the entropy and account for diffeomorphism invariance, though the latter at least perturbatively for a one-dimensional subgroup.

\subsection{Adding an observer to de Sitter}
\label{sect:dS}

Let us give a brief account of some developments leading towards this thesis.
First, perhaps surprisingly, it has been revealed that the entropy in QFTs is better behaved when taking into account small gravitational corrections in the $\GN \to 0$ limit. In~\cite{leutheusser2023causal,leutheusser2023emergent}, it was shown how an effective type III${}_1$ algebra emerges from the large $N$ limit of the set of single trace operators acting on one of two copies of a holographic CFT in a thermofield double state; this was interpreted as the algebra of effective field theory operators with support on one side of the bulk dual black hole. 
Then,~\cite{Witten:2021unn} demonstrated that one may consistently also include the CFT Hamiltonian in the set of operators, and that doing so, together with $1/N$ corrections, modifies the emergent algebra to be type II${}_\infty$. 
The bulk interpretation of this construction is that one is taking the so-called \emph{crossed product} of the field theory algebra by the action of a Killing boost preserving the black hole horizon. This boost corresponds to the `modular flow' of the bulk vacuum state, 
which is what is responsible for the type conversion~\cite{Takesaki:1970aki,10.1007/BF02392041,Takesaki1979,Takesaki2002a,takesaki2013theory,Connes}. 
Unlike type III algebras, type II algebras \emph{do} have a well-defined entropy functional, at least up to a state-independent constant.

Next, it was explained in a paper by Chandrasekaran, Longo, Penington, and Witten (CLPW) \cite{Chandrasekaran:2022cip} (with generalisations by \cite{Jensen:2023yxy}) how this construction extends beyond the 
holographic context; in particular, that paper considered a system consisting of an \emph{observer} carrying a clock inside of a static patch of de Sitter (dS) spacetime. 
The algebra of operators which act on the clock and the fields in the static patch, and which are invariant under static patch time evolution/Killing boosts (which is a gravitational gauge symmetry) 
was shown to be given by the crossed product of the type III${}_1$ static patch field algebra with respect to the action of this time evolution. Again, this is type II${}_\infty$, 
which renders the entropy well-defined up to a state-independent constant (or even of type II${}_1$ when the clock energy is bounded from below, 
which means the algebra admits a maximally entangled state). Remarkably, it was then shown that (in a certain class of states consistent with a semiclassical approximation) 
the entropy functional for this algebra \emph{agrees} with the generalised entropy formula.
Since~\cite{leutheusser2023causal,leutheusser2023emergent,Witten:2021unn,Chandrasekaran:2022cip}, 
there has been a flurry of follow-up works exploring extensions and applications of these results 
(see~\cite{Chandrasekaran_2023,Kudler-Flam:2024psh,Jensen:2023yxy,Ali:2024jkx,Klinger:2023tgi,Faulkner:2024gst,AliAhmad:2023etg,KirklinGSL,Kudler-Flam:2023qfl,Witten:2023xze,Kudler-Flam:2023hkl,Gesteau:2023hbq,Balasubramanian:2023dpj,Soni:2023fke,Aguilar-Gutierrez:2023odp,Gomez:2023wrq,Gomez:2023upk,Klinger:2023auu} for a selection).

\begin{figure}[h!]
    \centering
    \begin{subfigure}[b]{0.45\textwidth}
        \centering
        \includegraphics[width=\textwidth]{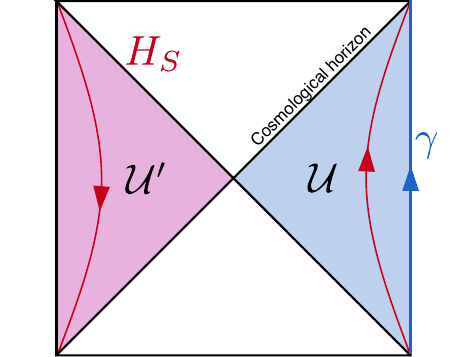}
        \subcaption[de Sitter static patch]{}
        \label{fig:staticPatch}
    \end{subfigure}
    \hfill
    \begin{subfigure}[b]{0.33\textwidth}
        \centering
        \includegraphics[width=\textwidth]{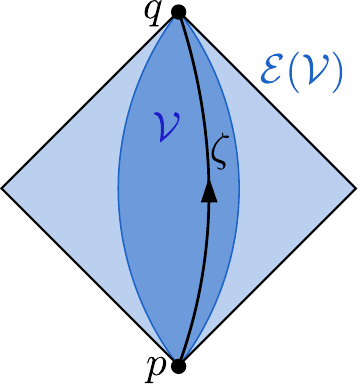}
        \subcaption[Timelike tube theorem]{}
        \label{fig:timelikeTube}
    \end{subfigure}
    \caption[(a) de Sitter static patch; (b) Timelike tube theorem]{\textbf{(a)} Conformal diagram of de Sitter space where the static patch $\mathcal{U}$ is the region causally accessible to an observer moving along the worldline $\gamma$. The causally disconnected region is $\mathcal{U}'$. Also 
    shown are the time translations generated by $H_S$; 
    \textbf{(b)} Timelike tube theorem: an observer moving along $\zeta$ who can influence the fields in their immediate vicinity $\mathcal{V}$ can inquire about the properties of the fields in the entire timelike envelope $\mathcal{E}[\mathcal{V}]$ of the worldline $\zeta$.}
\end{figure}

Let us give a more detailed account of the setup considered in \cite{Chandrasekaran:2022cip}.

We consider an observer in $(1+D)$-dimensional de Sitter space travelling along an arbitrary worldline $\gamma$ from a point at past infinity to a point in future infinity as in Fig.~\ref{fig:staticPatch}. The region causally accessible to that observer is called the static patch $\mathcal{U}$ and is bounded by two horizons which intersect at the bifurcate horizon. 
Spacelike separated from them, there is another region of de Sitter $\mathcal{U}'$ that they can neither influence nor receive signals from. Considering a QFT on the full spacetime with a Hilbert space $\mathcal{H}$, 
the algebra of observables $\mathcal{A}_\mathcal{U}$ for any local region, in particular the static patch, is a type III factor as discussed above. 

Now, according to the \emph{timelike tube theorem} \cite{Borchers1961,Araki:1976zv,Strohmaier:2023hhy,Strohmaier:2023opz,Witten:2023qsv}, this is the same algebra our local observer has access to, as it states that 
the algebra of observables associated to a local region $\mathcal{U}$ around a timelike curve $\gamma$ is equivalent to the one associated to its timelike envelope $\mathcal{E}(\mathcal{U})$. 
Here, the timelike envelope $\mathcal{E}(\mathcal{U})$ is defined as the set of all points reachable by a family of continuously deformable timelike curves in $\mathcal{U}$ while keeping their endpoints fixed, as depicted in Fig.~\ref{fig:timelikeTube}.
In general, $\mathcal{E}(\mathcal{U}) \subseteq (J^+(\mathcal{U}) \cap J^-(\mathcal{U}))$ with $J^\pm(\mathcal{U})$ the causal future/past of $\mathcal{U}$.
By Haag duality \cite{haag2012local, Bisognano:1976za} the algebra associated to the causally disconnected region is the commutant algebra $\mathcal{A}_\mathcal{U}' \equiv \mathcal{A}_{\mathcal{U}'}$.

Because of the choice of worldline $\gamma$, the full automorphism group of de Sitter SO$(1, D)$ gets broken to the subgroup $\mathbb{R}_t \otimes \mathrm{SO}(D - 1)$, the automorphism group of the static patch, where $\mathbb{R}_t $ denotes time translations along $\gamma$, or simply Killing boost flow,
and the remaining factor consists of the rotations around it. The time translations are generated by a Killing vector field $\xi^a$ which we can choose to be future-oriented timelike in the static patch and past-oriented timelike in its complement. 
Moreover, there is a generator $H_\mathrm{dS}$ associated to this group. If we consider the natural vacuum state $\Psi$ of de Sitter, known as the Bunch--Davies state invariant under the full automorphism group, then the modular Hamiltonian \eqref{eq:modularH} associated to this state and $\mathcal{A}_\mathcal{U}$ is
\begin{equation}
    \hat{H}_\Psi := \beta \hat{H}_\mathrm{dS},
\end{equation}
with $\beta$ the inverse temperature, which we will set to unity. One can think of the modular Hamiltonian providing a notion of thermality for the state $\Psi$ with respect to $\mathcal{A}_\mathcal{U}$ through the KMS condition \eqref{eq:KMScondition}
\begin{equation}
    \expval{\hat{a} e^{is\hat{H}_\Psi} \hat{b}}{\Psi} = \expval{\hat{b} e^{-(1+is)\hat{H}_\Psi} \hat{a}}{\Psi}, \qquad \forall \hat{a}, \hat{b} \in \mathcal{A}_\mathcal{U}, s \in \mathbb{R}.
\end{equation}

Let us now turn on gravity perturbatively. When gravity becomes dynamical, conserved charges associated to diffeomorphisms become surface terms at spatial infinity, for instance the ADM Hamiltonian. 
However, the static patch only has the future and past horizons as boundaries, so the generator of time translations in the static patch $H_\mathcal{U}$ becomes a boundary term on the cosmological horizon. 
This one-sided Hamiltonian is actually ill-defined due to fluctuations near the cosmological horizon owing to the type III nature of de Sitter. Essentially, 
because the modular operator associated to $\Psi$ is not factorisable, the Hamiltonian $\hat{H}_\Psi$ cannot be split into well-defined Hamiltonians for $\mathcal{U}$ and $\mathcal{U}'$ separately, see App.~\ref{app:tomita}. 
This is the main reason why the algebra is of type III, because $\hat{H}_\Psi$ cannot be an element of $\mathcal{A}_\mathcal{U}$ only if it also acts on $\mathcal{U}'$ and thereby is not made of operators local to $\mathcal{U}$ only.
Another consequence is that the automorphisms generated by the global Hamiltonian $H_\mathrm{dS}$ become gauge constraints since all spatial sections in de Sitter are compact. In particular, one needs to
project the kinematical Hilbert space $\mathcal{H}$ to a physical Hilbert space $\mathcal{H}_\mathrm{phys}$ consisting of states satisfying $\hat{H}_\mathrm{dS} \ket{\psi} = 0$ and define a new physical
inner product since the kinematical one does not render all physical states obeying the gauge constraints normalisable.
Additionally, since we are interested in the algebra of observables the observer in the static patch has access to, we need to apply the constraints to the algebra
as well. For reasons explained later, we will concern ourselves with the time translation symmetry $\mathbb{R}_t$ being the only constraint.

Imposing the constraints on the algebra is the same as looking for the fixed-point algebra, or gauge-invariant algebra, $A^{H_\mathrm{dS}}_\mathcal{U}$ consisting of those operators commuting with $\hat{H}_\mathrm{dS}$. 
However, this algebra turns out to consist only of $c$-numbers which is a consequence of $\mathcal{A}_\mathcal{U}$ being a type III$_1$ algebra specifically on which its modular Hamiltonian acts ergodically. 
Consequently, this means there are no non-trivial $\mathcal{U}$-local measurements one can perform.
To remedy this, CLPW added an explicit observer Hamiltonian $\hat{p}$ for the observer, generating forwards evolution along the timelike Killing flow $\xi^a$ in the static patch only, such that the total constraint is
\begin{equation}
    \label{eq:dSconstraint}
    \hat{H} = \hat{H}_\mathrm{dS} + \hat{p}.
\end{equation}
They essentially added an ideal quantum clock, as we will discuss in Ch.~\ref{ch:qrfReview}. 
A sensible physical assumption is that $\hat{p}$ is bounded from below $p \geq 0$ such that $\mathcal{H}_\mathrm{obs} = L^2(\mathbb{R}_+)$, making it a non-ideal quantum clock. 
For now, we will deal with arbitrary $p \in \mathbb{R}$ and in the end project to the bounded case.

Imposing the new constraint, and let $\hat{p}$ act multiplicatively with canonical dual $\hat{q}$, the gauge-invariant algebra is given by the following 
\begin{equation}
    \label{eq:dSAlg}
    \mathcal{A}_{\mathcal{U} \mathrm{obs}}^H = (\mathcal{A}_\mathcal{U} \otimes \mathcal{B}(L^2(\mathbb{R})))^H = \Big\langle e^{i \hat{q} \hat{H}_\mathrm{dS}} \hat{a}_S e^{-i \hat{q} \hat{H}_\mathrm{dS}}, e^{-it \hat{p}}\, \Big| \, \hat{a}_S \in \mathcal{A}_\mathcal{U}, \, t \in \mathbb{R} \Big\rangle'',
\end{equation}
where the notation $\langle .,. \rangle$ stands for `the algebra generated by'. The essential 
observation is that this algebra is isomorphic to the crossed product algebra \eqref{eq:twistedCrossed} of $\mathcal{A}_\mathcal{U}$ with its modular automorphism group -- it is its twisted form -- and by 
Tomita--Takesaki theory cannot be of type III, so it is at least of type II$_\infty$.

Two more observations are noteworthy to mention:
\begin{enumerate}
    \item If one projects the gauge-invariant algebra via $\Theta(\hat{p})$ to enforce $\hat{p}$ to be bounded from below, the resulting algebra is of type II$_1$;
    \item There is a puzzle left stated by CLPW that if one were to represent this algebra on the physical Hilbert space, the result would not be a von Neumann algebra. 
    They argued that one needs an additional observer Hamiltonian in the complementary patch $-\hat{p}'$ and impose the constraint 
    \begin{equation}
        \hat{H} = \hat{H}_\mathrm{dS} + \hat{p} - \hat{p}'
    \end{equation}
    on $\mathcal{A}_\mathcal{U} \otimes \mathcal{B}(L^2(\mathbb{R}))$ essentially resulting in the same algebra \eqref{eq:dSAlg}. 
    Yet, representing this algebra on the physical Hilbert space under the new constraint does turn out to be a von Neumann algebra. 
    The Hilbert space they constructed for this to work was built via the $T$-map 
    \begin{equation}
        \label{eq:TCLPW}
        T \Psi = \int_\mathds{R} \dd{q'} e^{iq'(\hat{H} + \hat{p})} \Psi(q') \in \mathcal{H}_S \otimes \mathcal{H}_\mathrm{obs},
    \end{equation}
    where $\Psi(p')$ is an element $\Psi \in \mathcal{H}_S \otimes \mathcal{H}_\mathrm{obs} \otimes \mathcal{H}_{\mathrm{obs'}}$ valued in $\mathcal{H}_S \otimes \mathcal{H}_\mathrm{obs}$.
\end{enumerate}
We will see how these observations come back in Chs.~\ref{ch:qrfReview} and \ref{ch:crossedProduct}.

We conclude that accounting for invariance under certain gravitational gauge symmetries can kill, at least perturbatively, two birds with one stone. One gets a rigorous and well-defined entropy functional that reproduces the generalised entropy 
(up to a state-independent constant), and one has a physical subsystem that is invariant under (a restricted set of) diffeomorphisms.
This will be the starting point for much of our analysis consisting of relating these observations to the formalism of QRFs.

\subsection{Causality \& coarse-graining}

It is rather surprising that it is a special type of smearing in the time direction, or around a timelike curve, by imposing the boost constraint that leads to a regularisation of the QFT algebra, in the sense of the type conversion. 
Precisely because this means smearing for values beyond the time we are performing the measurements at, which is different from how we view an instrument, such as a thermometer, to 
give a measurement by averaging over the elapsed time and some compact region around the point of insertion.
It has been argued in \cite{Chandrasekaran:2022cip} and confirmed in \cite{Fewster:2024pur,AliAhmad:2024eun} that imposing the remaining gauge constraints, such as the compact group of rotations around the worldline $\gamma$, does not 
affect the type transition. Then why does time appear to be special?

A heuristic hint towards, or similarity with, considering the boost constraint was given by \cite{Witten:2023qsv,Witten:2023xze}, with earlier results in \cite{1964NCim...33.1600B}.\footnote{One would still need to build a Gelfand--Naimark--Segal construction, take the von Neumann completion, etc., and even then the result would still be type III.}
It does not explain the type transition but only that UV divergence-free operators, as in well-defined operators mapping between Hilbert space elements, can be obtained by smearing along timelike curves -- the answer is essentially causality.

We return again to the observation that correlation functions such as $\expval{\hat{\phi}(x) \hat{\phi}(x)}$ in any spacetime are universally divergent. 
It reflects that a product of multiple operators at the same spacetime point is ill-defined, which can be seen from the operator product expansion (OPE) of the composite operator 
$\hat{\phi}(x) \hat{\phi}(y)$ and taking the $x \to y$ limit. We would thus need to smear our operator with some complex-valued smearing function $f(x)$ to create operators $\hat{\phi}_f$ whose OPE singularities are integrable. 
We specialise to a conformal scalar $\hat{\phi}(x)$ \cite{Witten:2023qsv}.

Let us first consider the spatial smearing of \eqref{eq:spatialSmearing} again for $D$ spatial dimensions. This would lead to an integral of the form 
\begin{equation}
    \label{eq:spatialCorr}
    \int \dd{\vec{x}} \dd{\vec{y}} f^*(\vec{x}) f(\vec{y}) \expval{\hat{\phi}(\vec{x},0) \hat{\phi}(\vec{y},0)}
\end{equation}
for the correlation function of interest. For a conformal scalar $\hat{\phi}(x)$ of dimension $\Delta$, the singularity in the OPE goes as 
\begin{equation}
    \hat{\phi}(\vec{x},0) \hat{\phi}(\vec{y},0) \sim \frac{1}{\abs{\vec{x} - \vec{y}}^{2\Delta}} + (\mathrm{regular~terms}).
\end{equation}
Regularity in \eqref{eq:spatialCorr} is then guaranteed if $2\Delta < D$, which is true for a free scalar field for which $\Delta = (D-1)/2$. 
However, in QCD the smallest value for a gauge-invariant operator turns out to be $\Delta = 3$. Then clearly, $2\Delta < D$ is never satisfied in our 4d spacetime. 
Thence, smearing in spatial directions only does not lead to a ``true'' operator. 

Let us now smear in real time instead, we consider
\begin{equation}
    \label{eq:temporalCorr}
    \int \dd{t} \dd{t'} f^*(t) f(t') \expval{\hat{\phi}(0,t) \hat{\phi}(0,t')}.
\end{equation}
The OPE now goes as 
\begin{equation}
    \hat{\phi}(0,t) \hat{\phi}(0,t') \sim \frac{1}{(t-t'-i\eps)^{2\Delta}} + (\mathrm{regular~terms}),
\end{equation}
where the $i\eps$ is necessary for causality. Now, if one writes the singularity in terms of a $n$th derivative 
of $(t-t'-i\eps)^{-2\Delta}$ in $t$ for some integer $n$, the integral in \eqref{eq:temporalCorr} can be rewritten to 
\begin{equation}
    C_n \int \dd{t} \dd{t'} \frac{\partial^n f^*(t)}{\partial t^n} f(t') \frac{1}{(t-t'-i\eps)^{2\Delta - n}}, 
\end{equation}
which is convergent in the $\eps \to 0$ limit when $n$ is sufficiently large by making use of dominated convergence.
These arguments can indeed be extended to more general QFTs and for smearing 
along a timelike curve as well as to more general spacetimes as the singularity is a universal short-distance one \cite{Strohmaier:2023hhy,Hollands:2009bke,Keyl:2000iu,Fewster:2012yh}.

The above thus provides a heuristic similarity, or a hint for why smearing in time leads to convergent correlation functions of operator-valued distributions such as $\hat{\phi}(x)$.
This does not explain the type transition of the von Neumann algebra, it only provides a clue towards why imposing the boost constraint with the modular Hamiltonian might be interesting.

\subsection{Linearisation instabilities}
\label{sect:introLinearisation}

One might have objected to something in the setup of Sect.~\ref{sect:dS}, namely that we are working in a linearised theory while the boost constraint is second order in the expansion parameter 
$\kappa \propto \sqrt{\GN}$. This can be seen straightforwardly from any action with matter coupled to gravity, namely the (rescaled) matter action comes in at second order relative to the gravitational action. 
Hence, the first-order constraint is purely gravitational and turns out to vanish on a symmetric background. The next likely candidate to be \eqref{eq:dSconstraint} is thus the second-order constraint which includes matter, and also clocks, and was confirmed by \cite{Jensen:2023yxy,Kudler-Flam:2023qfl}.
Then why does one want to impose this second-order constraint on a linearised theory in the first place? This question is basically answered 
by the classical theory of linearisation instabilities pioneered by Fischer, Marsden, Arms and Moncrief \cite{fischer1980structure,Arms:1982ea,Marsden_lectures,Arms:1986vk,Deser:1973zza,Moncrief1,Moncrief:1976un,Moncrief:1978te,Moncrief:1979bg,Arms1,Arms:1979au}.

That this question can be related to linearisation instabilities was also mentioned in \cite{Jensen:2023yxy,Kaplan:2024xyk}, but we will make that connection explicit through the Taub charges introduced below.
Even more, Moncrief already suggested in \cite{Moncrief:1978te,Moncrief:1979bg} that to address questions regarding the thermodynamics of de Sitter space, one must include internalised observers.

Linearisation instabilities essentially concern themselves with the question of whether, after expanding in a small parameter, a perturbation that solves the linearised
equations of motion actually approximates the full solution. For perturbation around a background metric 
\begin{equation}
    g_{\mu \nu}=g_{\mu \nu}^0+\kappa h_{\mu \nu}+\frac{1}{2}\kappa^2 k_{\mu \nu}+O(\kappa^3)
\end{equation} 
it turns out that if $g_{\mu \nu}^0$ admits Killing vectors, i.e.~there are background symmetries, then for every Killing vector $\xi^\mu$ there is a conserved charge 
called the \emph{Taub charge}
\begin{equation}
    \int_\Sigma\left(-2G^{(2)}_{\mu \nu}(h,h)+T_{\mu \nu}^{(0)}\right)\xi^\mu(\epsilon^0)^\nu\approx 2\int_{\partial\Sigma}(\epsilon^0)^{\mu \nu}F_{\mu \nu}(k)+O(\kappa)\,.
\end{equation}
In this expression $G^{(2)}_{\mu \nu}$ is the second-order Einstein tensor while $T_{\mu \nu}^{(0)}$ is the first-order stress-energy tensor, $F_{\mu \nu}$ is some tensor we leave for Ch.~\ref{ch:linearisation}.
These equations must be satisfied in order for the on-shell linear perturbation $h_{\mu \nu}$ to be a good approximation to the full solution.

This will be the starting point of our analysis in Ch.~\ref{ch:linearisation}. The goal will be to expand this for the first time to covariant phase space language \cite{Witten_Crnkovic,Lee:1990nz, Wald:1993nt, Jacobson:1993vj, Wald:1999wa, Iyer:1994ys, Iyer:1995kg}, apply the resulting framework to the case of gauge theories, 
and answer the following questions\footnote{See App.~\ref{app:CPS} for a review.}
\begin{itemize}
     \item[(a)] Why should one impose second-order constraints when exploring the linearised theory;
    \item[(b)] Why is it legitimate to consider only a single (or finitely many) second-order constraint(s) as in Eq.~\eqref{eq:dSconstraint} while the diffeomorphism gauge group of gravity is infinite-dimensional;
\end{itemize}
while we will comment on the question
\begin{itemize}
    \item[(c)] Why should one impose such constraints in spacetimes with boundaries where isometries are typically not gauge.
\end{itemize}

This concludes the story about the entropy of a subregion in perturbative quantum gravity in this thesis. We will show that 
the algebraic divergence can be tamed through QRFs while also supplying the subregion with a diffeomorphism-invariant description, although specifically for a one-dimensional subgroup of it, 
by imposing the boost constraint which can be argued for through the formalism of linearisation instabilities.

\section{Towards QRFs for field theories}

The discussions above pertain to the implementation of the boost constraint as a gauge constraint, generating the one-dimensional temporal translation group. 
As we have argued in the beginning, a generally-covariant theory is diffeomorphism invariant, so we want to gauge the full diffeomorphism group, not just the temporal subgroup.
Since the diffeomorphism group is infinite-dimensional, a simple mechanical frame as considered in Sect.~\ref{sect:dS} will not sufficie, we need a structure which resolves the 
infinitum of degrees of freedom -- we need a field.

It is only quite recently that the QRF community has started working on extending the approaches to encompass field-theoretic frames, 
see for examples the works \cite{Carrozza:2021gju,Carrozza:2022xut,Goeller:2022rsx,Hoehn:2025pmx,Hoehn:2023axh,Aguilar-Gutierrez:2026svf,Chen:2026kui,Donnelly:2022kfs,Geiller:2019bti,Araujo-Regado:2024dpr,Araujo-Regado:2025ejs}, which we will explain more detailed in the Outlook \ref{sect:finalOutlook}.

Of course, explicitly building a physical Hilbert space \`a la PN approach will be more difficult in field theories than mechanical models. 
To extend QRFs to field theories, we will make use of an approach that circumvents this -- the effective semiclassical approach \cite{EffectiveEq1, EffectiveEq2,EffectiveConstr, EffectiveConstrRel, Bojowald:2009jk, EffectivePoT1, EffectivePoT2, Hohn:2011us, SemiclassicalLie}.
We will show that this formalism is equivalent to the PN approach, at least for ideal frames in quantum mechanical settings, thereby providing us with a foundation for constructing effective tools for QRFs in QFTs, which we embark on in Ch.~\ref{ch:covariant}.

\subsection{The algebraic and semiclassical effective approach}
\label{sect:introEquiv}

There is not a unique method to implementing the Dirac quantisation condition: some approaches only implement it on the algebra while 
the perspective-neutral approach specifically also implements it on the Hilbert space.
For the latter, this does not mean that constructing the physical Hilbert space is an easy task, especially when there are interactions between 
the system and reference frame present \cite{Smith2019quantizingtime,Hoehn:2023axh,Castro-Ruiz:2019nnl}, and in some cases not even known \cite{Hohn:2011us}.
It might thus be beneficial to look for a formalism that does not require this construction explicitly: this is where algebraic methods come into play.

The two main algebraic approaches we will consider in Ch.~\ref{ch:equivalence} are the \emph{algebraic approach} \cite{QDSR,AlgebraicPoT,AlgebraicClocks} 
and the \emph{effective semiclassical approach} \cite{EffectiveEq1, EffectiveEq2,EffectiveConstr, EffectiveConstrRel, Bojowald:2009jk, EffectivePoT1, EffectivePoT2, Hohn:2011us, SemiclassicalLie}.
Both start from the same considerations: an algebra of kinematical operators on which states are defined as linear functionals $\omega$ from the algebra to the complex numbers. 
Hence, one can define a state as a list of numbers -- the expectation values. Thereafter, the approaches differ. 

The algebraic approach continues by constructing physical states as the equivalence classes $[\omega]_C$ under the gauge transformations, i.e.~the gauge orbits, which are positive on the algebra of Dirac observables. 
Introducing an (ideal) frame is then accomplished by picking a reference variable $\hat{Z} \in \mathcal{A}$ such that the constrained system $(\mathcal{A},\hat{C})$ can be mapped to an unconstrained one $\mathcal{F}$ where 
$\mathcal{F}$ is a $*$-subalgebra of $\mathcal{A}$. More specifically, one applies gauge-fixing conditions 
\begin{equation}
    \omega((\hat{Z} - \rho)\hat{a}) = 0 , \qquad \forall \hat{a} \in \mathcal{A}
\end{equation}
and chooses $\mathcal{F}$ to be isomorphic to $Z' / (\hat{Z} - \rho)Z' \subset Z'$, consisting of all operators which can be measured simultaneously with $\hat{Z}$ as 
$Z' \subset \mathcal{A}$ is the subalgebra of operators commuting with $\hat{Z}$. The quotient hence denotes the algebra of operators commuting with $\hat{Z}$ 
while the latter takes the value $\rho$.

Instead, the effective semiclassical approach begins with a basis change to describe the states in terms of \emph{classical} $y_i$  and \emph{quantum variables}/covariances $\Delta(y_1^{n_1}...y_N^{n_N})$ where the 
$\hat{y}_i$ are the $N$ generators of the algebra and $n_i \in \mathbb{N}$. A natural Poisson bracket exists for these variables, inherited from the commutator on $\mathcal{A}$
\begin{equation}
    \acomm{\expval{\hat{a}}}{\expval{\hat{b}}} = \frac{1}{i\hbar} \expval{\comm{\hat{a}}{\hat{b}}}, \qquad \forall \hat{a}, \hat{b} \in \mathcal{A}.
\end{equation}
We thus end up with an infinite-dimensional \emph{quantum phase space}.
In order to reduce to an `effective' or finite-dimensional quantum phase space, we 
assume the states are semiclassical and allow for an expansion in $\hbar$ such that we can truncate to a certain order. 

The constraints can be treated in a similar vein by writing them in terms of the classical and quantum variables, leading to an infinite set of \emph{effective constraints}
\begin{equation} 
    \expval*{\hat{C}} = 0, \qquad \left \langle (\hat{y}_1 - y_1)^{n_1} ... (\hat{y}_N - y_N)^{n_N} \hat{C}\right\rangle = 0 \ .
\end{equation}
This produces an infinite set of gauge flows through the Poisson bracket. The truncation scheme turns this into a finite set instead. 
While one might ask whether this is not a roundabout way of treating constrained quantum mechanics, we stress that its usefulness stems from avoiding the need to build 
a physical Hilbert space.

A reference gauge is then implemented by choosing a canonical pair $\{\hat{y}_1, \hat{y}_2\}$ and applying the following gauge-fixing conditions 
\begin{equation}
    \Delta(y_1^{n_1} y_3^{n_3}...y_N^{n_N}) = 0, \qquad n_1 \neq 0,
\end{equation}
effectively setting all frame fluctuations to zero. The constraint functions are used to eliminate $y_2$ and its moments. These two procedures 
eliminate all remaining gauge flows, at least proven when the truncation is to order $\hbar$, except one: the flow in $\hat{y}_1$ such that $y_1$ can be interpreted as our relational parameter.

After introducing the above methods more thoroughly, the aim of Ch.~\ref{ch:equivalence} is to show that both of them are equivalent to each other and to the perspective-neutral approach for the case of ideal 
frames. We will also look at how to define QRF transformations in these algebraic approaches and use them to show the frame dependence of covariances. 
The ultimate aim would be to extend these approaches to the case of non-ideal frames. We will not completely solve this but lay the groundwork for future work.

By showing the equivalence between the PN approach and the effective semiclassical
approach, we lay a foundation for constructing effective tools for QRFs in QFTs, which will be the topic of the final bulk chapter.

\subsection{Towards an effective covariant quantum phase space}
\label{sect:introECQPS}

A systematic formulation of QRFs in QFTs is not easy. For example, we already identified in the previous section that explicitly constructing the gauge-invariant Hilbert space is an arduous task. 
Performing the same task for field theories is even more daunting, where we now have to deal with wave functionals instead of wave functions, and renormalisation procedures are required as field theories contain UV divergences.

As a first step, one would like a systematic tool where we can at least do the above approximately, perhaps semiclassically. In particular, can one sidestep the arduous explicit physical Hilbert space constructions in gauge theories, while still being able to extract quantum information? 
One way forward is the effective canonical quantum phase space we briefly introduced in the previous section, central to Ch.~\ref{ch:equivalence}.

Nevertheless, the aforementioned method is formulated in the canonical setting, while field theories are more conveniently treated using covariant techniques, especially when studying symmetries. 
One powerful tool which studies symmetries classically, and has been applied to classical reference fields recently, is the covariant phase space formalism.\footnote{For an introduction, see App.~\ref{app:CPS}.} 

We would thus like to combine both approaches: the canonical effective one and the covariant phase space one into a new tool which allows for a systematic formulation of QRFs in QFTs, and supplies us in general with a systematic semiclassical covariant phase space for QFTs  -- an \textit{effective covariant quantum phase space}. 
Consistency with the effective canonical framework will be required. Can we pick a Cauchy slice and set up a reduction procedure to find the results from the effective canonical quantum phase space, similarly to how in the classical setting the canonical phase space is obtained from the covariant one via a reduction \cite{Berglund:2020har}?

To create this formalism, we need to combine the following key properties:
\begin{itemize}
    \item[(a)] Just as in the canonical case where one considers a manifold of states, we need an effective action which encodes state information and allows for a variation over the manifold of states. Similarly, in the classical covariant phase space, the action is defined on a manifold of states, so we want to mimic this in the quantum theory;
    \item[(b)] All $n$-point functions should become independent fields and their dynamics are determined by the equations of motion through a variational principle of an action just like in the covariant phase space; 
    \item[(c)] The fields in the effective action should correspond to actual expectation values of positive powers of the initial field, not transition amplitudes, i.e.~the $n$-point functions should be genuine expectation values.
\end{itemize}
We will see that the answer lies in constructing the nPI effective action \cite{PhysRevD.10.2428,Berges:2004pu,Berges:2004yj} in the Schwinger--Keldysh (SK) setting \cite{Schwinger:1960qe,Keldysh1964,Vernon:1959vsj,CALDEIRA1983587}.
For instance, the SK path integral naturally includes the state information by inserting the initial density matrix $\rho$ \cite{Weinberg:1995mt}
\begin{equation}
    \label{eq:introZ}
    Z_\mathcal{C} = \int \mathcal{D} \phi(\vec{x}, t) \mel{\phi_1,t_0}{\rho}{\phi_2,t_0} \exp(i \int_\mathcal{C} \dd[4]{x} \mathcal{L}[\phi(\vec{x}, t),\dot{\phi}(\vec{x}, t)]),
\end{equation}
with integation along the time contour $\mathcal{C}$ running from $t_0$ to $t_f$ and back to $t_0$, such that
\begin{equation}
    \int_\mathcal{C} \dd[4]{x} \mathcal{L}[\phi(\vec{x}, t),\dot{\phi}(\vec{x}, t)] = \int_{t_0}^{t_f} \dd{t} \int \dd{\vec{x}} (\mathcal{L}[\phi_1(\vec{x}, t),\dot{\phi}_1(\vec{x}, t)] - \mathcal{L}[\phi_2(\vec{x}, t),\dot{\phi}_2(\vec{x}, t)]).
\end{equation}

Note already two interesting features of this equation:
\begin{enumerate}
    \item There is a doubling of degrees of freedom. This is actually needed to ensure the correlations functions can be interpreted as genuine expectation values. Eventually, when going to the physical limit, 
    we recover the original number of degrees of freedom;
    \item The state is encoded at the initial time only, there is no reference to a final time. This implies that our variational principle would lead to an initial value problem rather than a boundary value problem.
\end{enumerate}
We will discuss in detail the consequences of this, and how similar perspectives were found in the classical mechanical setting \cite{Galley:2012hx,Horowitz:2026pbz,Horowitz:2026forth}.

A variational principle will be defined using the nPI effective actions derived from \eqref{eq:introZ}, where we vary with respect to both the dynamical fields, as usual, and the state parameters encoded in the initial density matrix. 
The latter allows us to vary over the manifold of states. The astute reader might now realise that varying a state with respect to its parameters essentially leads to a quantity called the Berry connection \cite{Berry1984} from which the Berry curvature follows.
We will indeed see that our variational principle shapes a clear connection between the Berry curvature and the symplectic form, the latter following from the boundary variations of the dynamical fields. 
The link between these two objects was considered in earlier works in the context of holography and semiclassical gravity \cite{Belin:2018fxe,Kirklin:2019ror,Bhattacharya:2025cld} for the gravitational symplectic form. 
Here, we generalise this beyond the classical limit.

Finally, to show the power of this new toolset, we apply our formalism to the particular case of a mechanical system with an initial density matrix consisting of squeezed coherent pure states. 
This will become our important working proof of principle as we will give a positive answer to one of our earlier questions: yes, we recover the results from the canonical quantum phase space of \cite{Berglund:2020har}.
As QFTs work qualitatively similarly, this sets the stage for a systematic semiclassical covariant phase space for QFTs.

\section{Outline of the thesis}

The application of QRFs to gravity, or gravity inspired models, will be the main thread running throughout the thesis. Therefore, we will employ the perspective-neutral approach 
which will require a thorough introduction of all its ingredients, especially the important concept of subsystem relativity, and show that the 
algebra of dressed observables and reorientations is isomorphic to (a subalgebra of) the crossed product.
This was based on the observation of CLPW \cite{Chandrasekaran:2022cip}, and we will show that their computation was nothing but the PW reduction to a reference frame/clock in the 
causally disconnected patch, thereby showing that CLPW = PW. Thereafter, we can discuss the entropy of a subregion and how subsystem relativity leads to a notion of observer-dependent gravitational entropy.
Since the above comes from implementing the boost constraint, we utilise the theory of linearisation instabilities to clarify why imposing this second-order constraint on a linearised 
theory is justified in some situations. Finally, we consider the algebraic and effective semiclassical approaches to QRFs which circumvent the need to build the laborious physical Hilbert space, show that 
they are equivalent to the PN approach for ideal frames, and set the foundations for extending them to non-ideal frames. In fact, this equivalence serves as a motivation for developing a tool to extend 
QRFs to QFTs. Even so, this will actually lead to a more universally applicable toolset for studying semiclassical gravity and gauge theories.
Additional details of computations will be put as appendices at the very end.

Let us give a more detailed breakdown of this thesis' structure:

Ch.~\ref{ch:qrfReview} will serve as an introduction to the perspective-neutral formalism with the specific translation group $(\mathbb{R}, +)$ as the main gauge group in mind. 
For a Hamiltonian constraint, the frames are called `quantum clocks', but since the QRF can for other types of constraints be spatial or even non-spatiotemporal as well, we simply refer to it as the `frame.'
Nevertheless, it will be the first time that the co-invariant method is employed within the PN formalism, since this is the method used in studying gravitational von Neumann algebras \cite{Chandrasekaran:2022cip,Jensen:2023yxy}.
We will prove its equivalence to the usually employed method of refined algebraic quantisation (RAQ) \cite{Giulini:1998kf,Giulini:1998rk,Landsman:1993xe,Higuchi:1991tm,Marolf:2000iq}, to make the link between the observers of \cite{Chandrasekaran:2022cip} and QRFs explicit.
Emphasis is placed on the structure of the gauge-invariant Hilbert space and algebra and how this is related to the crossed product, thus leading to a type II algebra. Hence, this chapter also forms the first adaptation of the 
PN formalism to von Neumann algebras. The reader might need to refer to App.~\ref{app:vonNeumann} to make themselves 
comfortable with the basics of von Neumann algebras. Subsequently, we consider frame transformations and the notion of subsystem relativity, and give an intuitive explanation for why one 
would expect certain quantities, such as entropy and temperature, to be frame dependent. We will also discuss the formalism for degenerate and periodic U(1) reference frames.

In Ch.~\ref{ch:crossedProduct} we build upon the observation of the gauge-invariant regional algebra being type II in the presence of a QRF/observer, specifically for the temporal gauge group, to construct a trace and density operator on this algebra. 
In fact, we will generalise this to a situation where there are arbitrarily many clocks in both subregions, and we want to describe the subregion with any subset of the clocks. The resulting framework on how to build a trace and 
the expressions for the density operators for any arbitrary state significantly generalise the results of \cite{Chandrasekaran:2022cip,Jensen:2023yxy}.
Moreover, we comment on the puzzle left in \cite{Chandrasekaran:2022cip} of why a clock in the complement is a necessity.
Because computing the entropy explicitly will still be largely unfeasible, we formulate conditions under which one can make certain approximations to render it more tractable -- the semiclassical regime. 
It turns out we can reproduce the generalised entropy formula with additional terms related to the entropy of the clocks whenever this regime applies. Afterwards, we go beyond this regime by deriving 
linear-order corrections to it and also consider the totally opposite regime -- the anti-semiclassical regime, which turns out to be bad when trying to obtain information about the system. 
Furthermore, we discuss subsystem relativity in this scenario and how the gravitational entropy is observer dependent but not the horizon entropy associated to the subregion including all the clocks. 
Finally, we give a specific physical example by considering a quantum version of Shapiro time delay -- the gravitational interferometer.

Next, in Ch.~\ref{ch:linearisation} we argue that for spatially closed spacetimes the imposition of the second-order boost constraint is a necessary condition 
to avoid linearisation instabilities. In fact, there are finitely many such constraints and imposing higher-order ones is not needed. Contrarily, there will be setups in which this is actually not necessary, such as in spacetimes with a spatial boundary where the fields 
have appropriate fall-off conditions. Yet, one might still be interested in imposing them, though not as gauge constraints, when considering operators of second order such as the area operator. 
We will also show that including a particular action for a clock travelling along a timelike Killing flow line leads to the associated clock Hamiltonian 
being additively added to the total boost constraint. Finally, we extend these tools to a unified machinery based on the powerful covariant phase space approach. 
This is the first time linearisation instabilities are studied in this framework, and it provides us with a formalism that works for both 
gauge theories and gravity. To exemplify this, we show that they reproduce the results from the literature by considering specific models.

Then, Ch.~\ref{ch:equivalence} introduces two other formulations to QRFs: the algebraic and the effective semiclassical approach. 
Both have the advantage of avoiding the construction of the physical Hilbert space. Afterwards, we show that these two approaches are equivalent to each other and to the PN approach 
for the case of ideal frames. Again, frame transformations are considered for these two methods as well, and we specifically apply them to a simple model of particles on a line and a particle of non-zero spin.
The transformations for the covariances between the position operators are straightforwardly computed using the effective semiclassical method, as they form the basic building blocks for it. 
We relate this to subsystem relativity by showing that for a simple model, a particle can be localised from Alice's perspective but delocalised from Bob's.
Finally, we discuss generalisations of the physical projector and gauge-fixing operators towards a future avenue for extending the algebraic approach to encompass non-ideal frames. 

The previous chapter sets the stage for the final chapter of the bulk, Ch.~\ref{ch:covariant}, an effective semiclassical quantum covariant phase space. 
It combines ideas from both the powerful classical covariant phase space and effective semiclassical approach to QRFs in the hope of building a formalism that extends QRFs to QFTs. 
The central idea is to define a variational principle using the nPI effective action which has the $n$-point correlation functions as independent fields from which all moments, the basic variables in the 
effective semiclassical approach, can be built. Quantum effects at this level reside in the $n$-point correlation functions as loop contributions. Starting from a path integral with state information defined on the boundary, 
we apply the covariant phase space techniques to both the 1PI and 2PI effective action to show that for mechanical systems and Gaussian states we recover the same symplectic form as Jackiw--Kerman \cite{Jackiw:1979wf} from a very different approach, and through a Berry curvature computation. 
We will explicitly recover the canonical quantum phase space of Bojowald et al. \cite{Berglund:2020har} including its symplectic structure. This result turns the example into 
an important proof of principle showing promise towards future generalisations.
This will set the stage to consider scalar field theories and gauge symmetries in future work, treating the latter similarly to the 
constraints and gauge-fixing conditions in the effective semiclassical approach, since we showed that this is equivalent to the PN approach in the previous chapter.
We do stress that whilst the initial motivation is for extending QRFs into the QFT regime, the resulting tool should be more universally applicable to study symmetries, subregions, etc., in gauge theories and gravity semiclassically. 

Finally, in Ch.~\ref{ch:conclusion} we provide a more technical summary of all our results, and provide an outlook towards future directions.

\subsection{Formatting changes}

Since this thesis is one ``by publication'', it is the concatenation of the aforementioned papers \cite{DeVuyst:2024grw,DeVuyst:2024pop,DeVuyst:2024uvd,DeVuyst:2025ezt} which have been completed 
during my enrolment. The content of these papers is the bulk of this dissertation and have mostly been left unchanged, up to the following modifications
\begin{itemize}
    \item Abstracts and acknowledgements have been removed from the papers while the bibliographies have been merged into one;
    \item Parts of the Introductions of the papers have been moved to the overall introduction in this chapter, and thus have been removed in the following chapters they were taken from to avoid redundancy;
    \item Self-referential language has been modified to allow for a more natural flow. For instance, ``this paper'' becomes ``this chapter'';
    \item Appendices have been taken from each paper and have been put together at the end of the thesis;
    \item The review sections about the perspective-neutral approach to QRFs of \cite{DeVuyst:2024pop,DeVuyst:2024uvd,DeVuyst:2025ezt} have been taken from their respective papers and 
    are merged in Ch.~\ref{ch:qrfReview}, which largely follows the structure of \cite{DeVuyst:2024uvd};
    \item A new appendix reviewing some of the von Neumann algebra machinery has been added, App.~\ref{app:vonNeumann};
    \item Notation has been made consistent across all chapters, following \cite{DeVuyst:2024uvd}. Essentially this means that the notations and conventions in Ch.~\ref{ch:equivalence} associated to \cite{DeVuyst:2025ezt} 
    will differ extensively from its published version.
\end{itemize}
Besides these changes, the original Conclusions have been left untouched, and some figures will appear twice as they appear in multiple papers.
Moreover, Ch.~\ref{ch:covariant} is based on upcoming material which will be published soon \cite{DeVuystEff}.

Finally, we will work in units for which $c = 1 = \hbar$ except in Ch.~\ref{ch:equivalence} where $\hbar \neq 0$ as it is important 
for the truncation scheme, and in Ch.~\ref{ch:covariant} where necessary.

\chapter{QRFs and von Neumann algebras}
\label{ch:qrfReview}

Since this is a dissertation about quantum reference frames (QRFs), we naturally begin by giving a review of one of its frameworks. For this chapter, and for the purposes of the following chapters, 
we limit ourselves to the case of quantum systems with a single constraint $\hat{C}$ generating the one-dimensional translation group as the gauge group or U(1) for periodic frames. This 
already encompasses the studies of the type conversion of local quantum field algebras in perturbative quantum gravity \cite{Witten:2021unn,Chandrasekaran:2022cip,Jensen:2023yxy,AliAhmad:2023etg,Witten:2023xze,Klinger:2023auu,DeVuyst:2024pop,DeVuyst:2024uvd,Fewster:2024pur}. 
There, the constraint specifically generates the temporal translation group and a QRF is subsequently called a \emph{quantum clock}. Here, we will just call it the frame and thus it can be 
temporal, spatial (in the case of a momentum constraint) or even non-spatiotemporal. 

We have previously mentioned that there are many formalisms for QRFs and there is no one formalism which fits all cases. For our goals, we will review 
the \emph{perspective-neutral} (PN) approach to QRFs \cite{delaHamette:2021oex,Hoehn:2023ehz,Hoehn:2019fsy,Hoehn:2020epv,Chataignier:2024eil,Hohn:2018toe,Hohn:2018iwn,AliAhmad:2021adn,Hoehn:2021flk,Carrozza:2024smc,Giacomini:2021gei,Castro-Ruiz:2019nnl,delaHamette:2021piz,Vanrietvelde:2018dit,Vanrietvelde:2018pgb,Suleymanov:2023wio,DeVuyst:2024pop,DeVuyst:2024uvd,Hoehn:2023axh,Araujo-Regado:2025ejs,Suleymanov:2025nrr,DeVuyst:2025ezt}. 
It differs from the other approaches, as it is built for dealing with gauge symmetries,
by explicitly implementing the constraint on both the states and the algebra of operators. It also encompasses approaches such as the Page--Wooters (PW) formalism \cite{1984IJTP...23..701W,Page:1983uc}. Moreover, it will be 
the approach we use in  Ch.~\ref{ch:crossedProduct} and Ch.~\ref{ch:equivalence}. For a treatment of the PN approach to more general gauge groups, we refer to \cite{delaHamette:2021oex,Araujo-Regado:2025ejs,Ludescher:2026xsw}.
Two other, more algebraically-motivated approaches to QRFs for gauge symmetries will be mentioned in Ch.~\ref{ch:equivalence}, and their equivalence with the PN formalism is the main objective of said chapter.

While the PN approach usually uses Refined Algebraic Quantisation \cite{Giulini:1998kf,Giulini:1998rk,Landsman:1993xe,Higuchi:1991tm,Marolf:2000iq}, we will for the first time 
apply the co-invariant method \cite{Chandrasekaran:2022cip} to the PN approach and prove their equivalence. This will be important for the next chapter to show that what CLPW called `observers' in \cite{Chandrasekaran:2022cip} 
are indeed nothing but QRFs in the PN formalism.

One of the most interesting cases is when the generator within $\hat{C}$ representing the system is not part of the system algebra, such that the system algebra is a type III von Neumann algebra, which is exactly what happens when discussing subregions in perturbative quantum gravity and is the main subject of  Ch.~\ref{ch:crossedProduct}. 
The most important realisation in this setup is that the relevant QRF algebra is a \emph{crossed product algebra} \cite{Takesaki1979,Takesaki2002a}, essentially being one of the central results of this thesis.\footnote{See App.~\ref{app:vonNeumann} for an introduction to von Neumann algebras.} 
Hence, we will need to apply the PN formalism to the specific case of von Neumann algebras. We will present these novel results in this chapter as well, as it seems most natural.
In this setup, discussed for de Sitter in \ref{sect:dS}, the relevant constraint is the Hamiltonian $\hat{H}$ with the system generator being the modular Hamiltonian, thus requiring a temporal QRF, i.e.~a \emph{quantum clock} $C$. We will often refer to this case and change 
the notation for a general QRF to the one for a quantum clock, i.e.~for the constraint $\hat{C} \to \hat{H}$, the generators $\hat{G}_i \to \hat{H}_i$, and the frame $R \to C$.

This review largely follows both \cite{DeVuyst:2024pop,DeVuyst:2024uvd} and \cite{DeVuyst:2025ezt}, and therefore these sections will be removed from their papers in  Ch.~\ref{ch:crossedProduct} and \ref{ch:equivalence} respectively.
Some derivations will be presented in App.~\ref{app:review}.

\section{The perspective-neutral formalism}
\label{sect:trinity}

The basic idea of the perspective-neutral (PN) framework is to implement the constraint(s) on both the Hilbert space and observable algebra level to construct a 
gauge-invariant stand-alone quantum theory from the original kinematical data provided at the outset. The group generated by the constraint(s) is interpreted as one corresponding to \emph{external} 
reference frame transformations, while the kinematical data is interpreted as the degrees of freedom distinguishable relative to such an external (possibly) fictitious frame \cite[section II]{Hoehn:2023ehz}. For example, when $\hat C$ generates translations in space, 
then these can be viewed as translations of a background position frame. When $\hat C$ generates time translations, then these constitute evolution relative to some external time (e.g.~some unphysical coordinate time in gravity). 
Imposing the constraints thereby means wiping out any such external (possibly fictitious) reference structures. 

The hurdle one must then jump over is to identify a suitable \emph{internal} reference frame relative to which the remaining degrees of freedom may be described. Such internal reference frames, transforming under the same group generated by 
the constraint(s), are what have become known as quantum reference frames (QRFs). They are the tool to describe the composite quantum system of interest from ``the inside'' in a purely relational manner. Note that a QRF need not necessarily have a spatiotemporal interpretation. 
When it does and $\hat C$ generates a spatial symmetry, it is a spatial QRF, e.g.\ a reference position for other subsystems; if it generates a temporal symmetry, such as reparametrisations in Hamiltonian constrained systems, then it is a temporal QRF, 
usually simply called a (quantum) clock, which keeps track of the evolution of the remaining degrees of freedom. The gauge-invariant theory obtained upon implementing the constraint(s) then corresponds to the data that is internally distinguishable, and gauge invariance is now another term for ``external reference frame independence''. 

In general, there is no preferred choice for an internal QRF and many different choices of subsystem may assume that role. For example, in Hamiltonian constrained systems, the reduced theory does not possess a preferred internal dynamical flow and this leads to 
a ``multiple choice problem'' in choosing a suitable internal time \cite{Kuchar:1991qf,Isham:1992ms,Anderson2017,EffectivePoT1,EffectivePoT2,Hohn:2011us}. The point is that this choice of internal QRF is not dictated by the gauge-invariant stand-alone theory; 
it actually encodes all such choices. This is why the gauge-invariant theory assumes the role of an internal QRF perspective-neutral structure that encodes and links all the different QRF choices, akin to how a spacetime manifold links all the possible coordinate frame choices, providing the framework with its name.

In what follows, we will treat quantum systems with a single constraint and be agnostic as to what the precise nature is of the QRF.  We assume that the kinematical degrees of freedom of the system are represented on the kinematical 
Hilbert space $\mathcal{H}_{\rm kin}$, and that the constraint that generates the frame transformation has been promoted to a self-adjoint operator $\hat{C}$ on $\mathcal{H}_{\rm kin}$ generating a one-dimensional translation group $(\mathbb{R},+)$. 
The Hilbert space-based reference frame constructions \cite{Hoehn:2019fsy,Hoehn:2020epv,Chataignier:2024eil,Hohn:2018iwn,Hohn:2018toe,Vanrietvelde:2018pgb,DeVuyst:2024uvd} explicitly assume that the kinematical Hilbert space factorises into the states associated with a chosen reference subsystem $R$ and those 
associated with ``the rest of the system'' $S$: $\mathcal{H}_{\rm kin} = \mathcal{H}_S \otimes \mathcal{H}_R$, though it was recently generalised in \cite{Ludescher:2026xsw}. Furthermore, we assume the constraint can be written as the sum of two commuting self-adjoint generators $\hat{G}_S = \hat{G}_S^*$ and $\hat{G}_R = \hat{G}_R^*$, each generating the external frame transformation on their respective factor as a unitary representation. 
In particular, we thus assume there is no interaction between the system and the frame, which will suffice for our story about gravitational entropies in this and next chapter.\footnote{This is a strong assumption of course. We refer to \cite{Smith2019quantizingtime,Hohn:2011us,Hoehn:2023axh,Castro-Ruiz:2019nnl,Ludescher:2026xsw} for developments in this direction.} 
Hence, the Dirac constraint quantisation condition \cite{dirac1967lectures,Henneaux:1992ig} in the sense of a Wheeler--DeWitt equation becomes
\begin{equation} 
    \label{eq:DiracQConstraint}
    \hat{C} \ket{\psi} = 0, \quad \hat{C} = \hat{G}_S + \hat{G}_R.
\end{equation}
Consequently 
\begin{equation}
    \label{eq:physstate}
    \hat{U}_{SR}(s) \ket{\psi} := \exp(-i s \hat{C} ) \ket{\psi} = \ket{\psi},~\forall s \in \mathbb{R}
\end{equation}
such that this embodies invariance under external frame transformations.

Algebraically, the kinematics of the system is captured by an algebra of kinematical operators $\mathcal{A}_{\rm kin}$. We note that the collection of all operators on $\mathcal{H}_{\rm kin}$\ does not in general form an algebra, 
since there may not be a dense subset of $\mathcal{H}_{\rm kin}$\ on which all linear operators are defined. Therefore, $\mathcal{A}_{\rm kin}$\ will typically be some subset of kinematical operators, sufficiently large to resolve the classical degrees of freedom, containing the identity $\mathds{1}$, and 
closed with respect to the $*$-involution that sends an operator to its adjoint. For example, the set of \emph{bounded} operators $\mathcal{B}(\mathcal{H}_{\rm kin})$ is of course an algebra. However, we may in some cases be interested in unbounded kinematical operators, such as momentum and position observables. 
In this case, one may also consider the algebra of polynomials formed by Heisenberg pairs and the identity.
We further assume $\mathcal{A}_{\rm kin}$\ is algebraically generated by a pair of commuting $*$--subalgebras $\mathcal{A}_S$ (containing operators $\hat{a}_S$) and $\mathcal{A}_R$ (containing operators $\hat{a}_R$) 
with \cite{QDSR,AlgebraicPoT,AlgebraicClocks}
\begin{equation}
    [\mathcal{A}_S, \mathcal{A}_R] = 0, \qquad \mathcal{A}_S\cap \mathcal{A}_R = \mathbb{C} \mathds{1}.
\end{equation}
Then $\mathcal{A}_{\rm kin}=\langle \mathcal{A}_S \cup\mathcal{A}_R \rangle \cong \mathcal{A}_S \otimes_\mathbb{C} \mathcal{A}_R$, where ``$\langle \text{subset} \rangle$'' denotes the (complex) algebra generated by an algebraic subset (subject to some closure, where appropriate).
Throughout the rest of the chapter, we will explicitly write out the tensor product structure of Hilbert space states. However, for the purpose of compactness, we will use the same symbol to identify an operator acting on a factor space $\hat{a}_S$\ and its extension to the full kinematical 
Hilbert space $\hat{a}_S \equiv \hat{\tilde{a}}_S \otimes \mathds{1}_R$, writing $\hat{a}_S$\ to denote both. The same will be true for $\hat{a}_R$. Similarly, where this does not create ambiguities, we will interchangeably treat $\mathcal{A}_S$\ and $\mathcal{A}_R$\ as subalgebras and as tensor product factor algebras of $\mathcal{A}_{\rm kin}$.

For the frame, we further assume for $\hat{G}_R$ that its spectrum $\sigma_R$ is purely continuous and non-degenerate.\footnote{The degenerate case will be treated in Sect.~\ref{sect:rhoDeg} while the discrete/periodic case is left for Sect.~\ref{Subsection: periodic vs monotonic}.}
Whether or not $\hat{G}_S \in \mathcal{A}_S$ does not have significant consequences for the formalism, but it does for its interpretation and the physics of the system. 
As we will see, the case when $\hat{G}_S \notin \mathcal{A}_S$ but it generates modular automorphisms of $\mathcal{A}_S$ is the core setup for the developments regarding the regularisation of 
type III algebras in perturbative quantum gravity \cite{Witten:2021unn,Chandrasekaran:2022cip,Jensen:2023yxy,AliAhmad:2023etg,Witten:2023xze,Klinger:2023auu,DeVuyst:2024pop,DeVuyst:2024uvd,Fewster:2024pur}, the central theme of  Ch.~\ref{ch:crossedProduct}. 
We will then have to make use of the machinery surrounding von Neumann algebras \cite{Murray:1936,Murray:1937,Murray:1940,Murray:1943} and Tomita--Takesaki theory \cite{Takesaki:1970aki,10.1007/BF02392041,Takesaki1979,Takesaki2002a,takesaki2013theory}.\footnote{See App.~\ref{app:vonNeumann} for an introduction of the core concepts.} 
All of this will be explained in due (quantum) time (Sect.~\ref{sect:crux}).

\subsection{The physical Hilbert space}
\label{sect:physH}

Let us begin by considering the states which satisfy \eqref{eq:DiracQConstraint} which we will call \emph{physical states} $\Ket{\Psi}$ and are elements of the \emph{physical Hilbert space} $\mathcal{H}_\text{phys}$, 
alternatively they are also called gauge-invariant states.
In this vein, we can view the kinematical Hilbert space $\mathcal{H}_{\rm kin}$ as the space of externally distinguishable states and the physical Hilbert space $\mathcal{H}_{\rm phys}$ as the one of internally distinguishable states from which all external frame information has been removed \cite[section II]{Hoehn:2023ehz}.
While this step is standard in gauge theories, gravity and string theory, it essentially singles out the perspective-neutral approach as mentioned before compared to other approaches.\footnote{See \cite[section II]{Hoehn:2023ehz} for more detail.}
In the sequel, we shall be using round bras and kets, $|\cdot)$, to denote such physical states, while we reserve the standard bra-ket notation for kinematical or gauge-reduced states. 

A word of caution on the meaning of Eq.~\eqref{eq:DiracQConstraint} for the case of a non-compact gauge group as the translation group here: as zero will lie in the continuous spectrum of $\hat{C}$, 
a state such as $|\Psi)$ corresponds to an improper eigenstate and thus cannot be normalisable in the original $\mathcal{H}_{\rm kin}$. To address this normalisation issue, we have to 
build a new inner product to turn the space of states formally obeying Eq.~\eqref{eq:DiracQConstraint} into a Hilbert space and and come up with a way of projecting a sufficiently large number of physically interesting operators to $\mathcal{H}_{\rm phys}$. 
Here, we will briefly recall two equivalent ways of constructing such a new Hilbert space $\mathcal{H}_{\rm phys}$ 
that will be convenient below: the procedure of co-invariants, also invoked by CLPW \cite{Chandrasekaran:2022cip}, and Refined Algebraic Quantisation (RAQ) \cite{Giulini:1998kf,Giulini:1998rk,Landsman:1993xe,Higuchi:1991tm,Marolf:2000iq}, 
usually employed in the perspective-neutral approach to QRFs \cite{delaHamette:2021oex,Hoehn:2019fsy}. Rather than viewing $\Ket{\Psi}$ as an element of $\mathcal{H}_{\rm kin}$, RAQ takes it as a distribution on it. 

The space of co-invariants is the space of gauge-equivalent kinematical states, i.e.\ $\ket{\psi}\sim\ket{\phi}$ iff $\ket{\psi}= \hat{U}_{SR}(s)\ket{\phi}$ for some $s\in\mathbb{R}$. 
This space of equivalence classes does not possess a linear structure, unless we impose the \emph{additional} relation that the differences between gauge-equivalent states are equivalent 
to null states, i.e.\ $(\mathds{1}-\hat{U}_{SR}(s))\ket{\psi}\hat{\sim} \,0$ for all $s\in\mathbb{R}$ and $\ket{\psi}\in\mathcal{H}_{\rm kin}$. This means in particular $H\ket{\psi}\hat{\sim}\,0$ for all $\ket{\psi}\in\mathcal{H}_{\rm kin}$. 
Quotienting the space of co-invariants by these null vectors yields a vector space, whose elements we denote by $|\Psi)$ and it is clear that gauge translations act trivially on this space, in that sense realising Eq.~\eqref{eq:physstate}. 
An inner product on this space is given by group averaging
\begin{eqnarray}
    \label{eq:physIP}
    \Braket{\Psi_1}{\Psi_2}:=\int_\mathbb{R}\dd{s}\bra{\psi_1}\hat{U}_{SR}(s)\ket{\psi_2},
\end{eqnarray}
where $\ket{\psi_i}\in\mathcal{H}_{\rm kin}$ resides in the equivalence class $|\Psi_i)$ and the inner product under the integral is the standard one on $\mathcal{H}_{\rm kin}$.
Whether or not this physical inner product is positive semidefinite is in general unknown,
as is convergence of the integral, though see \cite{Higuchi:1991tk,Higuchi:1991tm,Marolf:2000iq,Giulini:1998kf,Giulini:1998rk,Marolf:2008hg,Alonso-Monsalve:2025lvt} 
for some discussion on this. 
In what follows, we shall simply assume convergence and semi-definiteness. 
The physical Hilbert space $\mathcal{H}_{\rm phys}$ is then given by completing in norm. 
This is essentially the route taken by CLPW \cite[App.~B.1]{Chandrasekaran:2022cip}. Abstractly, this procedure defines a linear map $M:\mathcal{H}_{\rm kin}\to\mathcal{H}_{\rm phys}$ that implements the constraint in the sense that $M\hat{C}=0$, 
and the core question is how to explicitly construct it. CLPW provide a method within their setup \cite[section 4.2]{Chandrasekaran:2022cip} (see also example~\ref{ex1} below, and Sect.~\ref{sect:PW=CLPW}).

To prepare the grounds for establishing its equivalence with a Page-Wootters reduction of gauge-invariant states constructed via RAQ, we note that we can think of the inner product as $(\Psi_1|\Psi_2)=\bra{\psi_1}M^\dag M\ket{\psi_2}=\bra{\psi_1}\Pi_{\rm phys}\ket{\psi_2}$, where (assuming we can take the integral inside the inner product) 
\begin{equation}
    \label{eq:piphys}
    \Pi_{\rm phys}= \int_\mathbb{R}\dd{s}\hat{U}_{SR}(s) = \int_\mathbb{R}\dd{s} e^{-is \hat{C} }
\end{equation}
is sometimes informally referred to as a coherent group averaging `projector', though it is not literally a projector (it is essentially $\delta(\hat{C})$).\footnote{Since 
zero is in the continuous part of the spectrum of the constraint operator, $\Pi_\mathrm{phys}^2$ is undefined.} 
This formally defines an anti-linear `rigging map' \cite{Giulini:1998kf}, the core ingredient of RAQ,
\begin{equation}
    \label{eq:rigging}
    \eta(\ket{\psi}):= \bra{\psi}\Pi_{\rm phys}
\end{equation}
from kinematical states into kinematical distributions. Their key property is that, thanks to the translation invariance of the integral measure, states in the image of $\eta$ are gauge-invariant, $\hat{U}_{SR}(s)\eta(\ket{\psi}):=\eta(\hat{U}_{SR}(s)\ket{\psi})=\eta(\ket{\psi})$.\footnote{Somewhat more accurately, we have $\eta:\mathcal{D}\to\mathcal{D}^*$, 
where $\mathcal{D}\subset\mathcal{H}_{\rm kin}$ is a linear dense subspace closed under gauge transformations and $\mathcal{D}^*$ is its algebraic dual (space of all linear functionals as opposed to only continuous ones). This leads to the triple $\mathcal{D}\hookrightarrow\mathcal{H}_{\rm kin}\hookrightarrow\mathcal{D}^*$, 
which inspires the name `rigging map'. $\mathcal{D}^*$ inherits an action of the gauge group via $\hat{U}_{SR}(s)\xi[\phi]=\xi[\hat{U}_{SR}^\dag(s)\phi]$, for any $\xi\in\mathcal{D}^*$ and $\phi\in\mathcal{D}$. Gauge invariance should be understood in the sense that $\hat{U}_{SR}(s)\eta(\psi_1)[\psi_2]=\eta(\psi_1)[\hat{U}_{SR}^\dag(s)\psi_2]=\eta(\psi_1)[\psi_2]$ 
for all $\psi_1,\psi_2\in\mathcal{D}$ and $s\in\mathbb{R}$. See \cite{Marolf:2000iq,Giulini:1998kf,Giulini:1998rk} for details.} 
It is for this reason that the states in the image also correspond to equivalence classes of kinematical states. We can thus set $(\Psi'|=\eta(\ket{\psi})$  for representatives of physical states, where for distinction from the co-invariant case we equip them with a $'$, and their inner product is given as before by group averaging, 
so\footnote{We could also define an inner product on the image of $\eta$ as $(\eta(\ket{\psi_2}),\,\eta(\ket{\psi_1})):=\eta(\ket{\psi_1})\left(\ket{\psi_2}\right)=\bra{\psi_1}\Pi_{\rm phys}\ket{\psi_2}$. Relative to the left inner product, we can again interpret $\eta^\dag\,\eta=\Pi_{\rm phys}$ as in the case of the co-invariant map $M$.} 
\begin{equation}
    \label{eq:PhysicalIP}
    (\Psi_1'|\Psi_2'):=\eta(\ket{\psi_1})\left(\ket{\psi_2}\right)=\bra{\psi_1}\Pi_{\rm phys}\ket{\psi_2}=(\Psi_1|\Psi_2)\,.
\end{equation}
Quotienting by null vectors and completing in norm then yields an equivalent representation of $\mathcal{H}'_{\rm phys}\simeq\mathcal{H}_{\rm phys}$ of the physical Hilbert space.

\begin{eg}\label{ex1}
    \emph{A simple example is given by the constraint $\hat{C}=\hat{p}_S+\hat{p}_R$ on $\mathcal{H}_{\rm kin}=L^2(\mathbb{R}^2)$, with $\hat{p}_S, \hat{p}_C$ two momentum operators. 
    Defining $\hat{q}_\pm:=\hat{q}_R\pm \hat{q}_S$, any kinematical state can be written as $\ket{\psi}=\int\dd{q}_+\dd{q}_-\psi(q_+,q_-)\ket{q_+,q_-}$, with eigenstates of $q_\pm$ being\\ 
    $\ket{q_+,q_-}=\frac{1}{\sqrt{2}}\ket{q_R=1/2(q_++q_-),q_S=1/2(q_+-q_-)}$.}
    
    \emph{Following the co-invariant way, we notice that $\ket{\psi}\sim \hat{U}_{SR}(s)\ket{\psi}$ entails \\ $\ket{q_+,q_-}\sim\ket{q_++s,q_-}$ and $(\mathds{1}-\hat{U}_{SR}(s))\ket{\psi}\hat{\sim}\, 0$ implies $\ket{q_+,q_-}-\ket{q_++s,q_-}\hat{\sim}\,0$. As $\hat{U}_{SR}(s)$ acts ergodically on the $q_+$ label and trivially on $q_-$, 
    the conjunction of these relations means that for each fixed $q_-$, there is (up to normalisation) a unique surviving equivalence class of basis states; let us denote it by $|q_-)$. By Eq. \eqref{eq:physIP}, we have $(q_-|q_-')=\delta(q_--q_-')$. Physical states can thus be written as $|\Psi)=\int_\mathbb{R}\dd{q}_-\Psi(q_-)|q_-)$ with $\Psi$ square-integrable, so $\mathcal{H}_{\rm phys}\simeq L^2(\mathbb{R})$.}
    
    \emph{On the other hand, in momentum representation the `rigging map' Eq.~\eqref{eq:rigging} of RAQ reads 
    \begin{equation}
        (\Psi'|=\eta(\ket{\psi})=\int_\mathbb{R}\dd{p}_-\psi^*(0,p_-)\bra{p_+=0,p_-}.
    \end{equation}
    While such improper null eigenstates of $\hat{C}=\hat{p}_+$ are clearly not normalisable in $\mathcal{H}_{\rm kin}$, we have 
    \begin{equation}
        (\Psi_1'|\Psi_2')=\int_\mathbb{R}\dd{p}_-\psi_1^*(0,p_-)\psi_2(0,p_-),
    \end{equation}
whose absolute value is bounded if $\psi_1,\psi_2$ are bounded around $p_+=0$. Null states are those with $\psi(0,p_-)=0$ (i.e., by Fourier transformation, states such that $\int\dd{q}_+\psi(q_+,q_-)=0$). 
Quotienting by these, we again have $\mathcal{H}'_{\rm phys}\simeq L^2(\mathbb{R})$ in agreement with the construction via co-invariants.}  
\end{eg}

The observation that the co-invariant construction and RAQ lead to equivalent physical Hilbert spaces was also noted in the context of Jackiw-Teitelboim gravity in \cite{Held:2024rmg}.

In what follows, we shall at times operate with the co-invariant and RAQ representations of physical states in parallel, emphasising how certain maps and expressions appear in the two. This is to facilitate exhibiting the relation between the subjects of gravitational crossed product algebras and QRFs, 
where the former so far invoked co-invariants and the latter RAQ. In later sections, for definiteness, we shall mostly invoke the co-invariant scheme and only sometimes comment on how expressions change in the equivalent RAQ formulation. 

Henceforth, when pursuing the RAQ formalism, we shall abuse notation somewhat, writing, as is standard in much of the physics literature on relational dynamics,
\begin{equation}
    \label{sloppy}
    |\Psi')=\Pi_{\rm phys}\ket{\psi},
\end{equation}
instead of Eq.~\eqref{eq:rigging}, keeping in mind however that physical states can be understood as distributions on $\mathcal{H}_{\rm kin}$. As $\Pi_{\rm phys}$ is formally symmetric in the kinematical inner product, 
this does not cause problems. 
In particular, denoting the eigenvalues of $\hat{G}_R$ by $\epsilon$ and those of $\hat{G}_S$ by $\lambda$ (which may be continuous and/or discrete), possibly augmented by another degeneracy label $s_\lambda$ to complete a basis for $\mathcal{H}_S$.
Using these bases on $\mathcal{H}_S$\ and $\mathcal{H}_R$, an arbitrary kinematical state, written as 
\begin{equation}
    \label{eq:kinematicalState}
    \ket{\psi} = \SumInt_{\lambda \in\sigma_S} \sum_{s_\lambda} \int_{\sigma_R} \dd{\eps} \psi(\lambda,s_\lambda;\eps) \ket{\lambda,s_\lambda}_S \ket{\eps}_R 
\end{equation}
can be formally mapped to a physical state as \cite{Hoehn:2019fsy}
\begin{equation}
    \label{eq:projector}
    \Ket{\Psi'} = \Pi_{\rm phys} \ket{\psi} = 2\pi   \SumInt_{\lambda\in\sigma_S\cap (-\sigma_R)}\sum_{s_\lambda} \psi(\lambda,s_\lambda; -\lambda) \ket{\lambda,s_\lambda}_S \ket{-\lambda}_R,
\end{equation}
while the inner product becomes
\begin{equation}
    (\Phi'|\Psi') := \bra{\phi} \Pi_\mathrm{phys} \ket{\psi} =  2\pi    \SumInt_{\lambda\in\sigma_S\cap (-\sigma_R)}\sum_{s_\lambda} \phi^* (\lambda,s_\lambda; - \lambda)\, \psi (\lambda,s_\lambda;-\lambda).
\end{equation}

\subsection{Modelling QRFs through covariant POVMs}
\label{sect:POVMs}

Let us assume for a moment the constraint is the Hamiltonian $\hat{H}$ and generates time evolution in $t$, then 
given \eqref{eq:physIP} one is forced to accept that a physical state $\Ket{\Psi}$ is stationary with respect to this time coordinate. 
How can anything then really evolve? The answer lies in what we mentioned before, that $\hat{H}$ generates an \emph{external} time evolution and that $t$ itself is unphysical. 
This ought to be expected, since instead of applying $\hat{U}_{H}(t')$, one might as well do a coordinate transformation $t \to t + t'$, but in a reparametrisation-invariant system such as general relativity these are unphysical as well.
Then how do we ever get dynamics? We need to use an \emph{internal} clock, with respect to which the remaining system $S$ evolves. In other words, we consider \emph{relational dynamics}. 
This requires the extraction of a component from the total theory which is itself gauge variant and can be used to parametrise the gauge orbits. 

The simplest setup is adding a clock Hamiltonian $\hat{H}_C$ and using its properties to create the quantum clock to which the system can be described relationally, 
and whose \emph{orientations}, here time readings $\tau$, take values in the group the clock Hamiltonian generates, i.e.~the full translation group $\tau \in \mathbb{R}$ -- the clock is ``monotonic''.
This construction works not only for clocks but works for any reference frame $R$. For instance, in Minkowski spacetime one can consider tetrads $e_\mu^a(x)$ taking values in SO$^+$(1,3) as constituting the reference frame, 
while for a momentum constraint it can be the position $q$ of a particle such that an orientation is an element of the translation group again.
Whether it is a clock or some general frame, we want to construct an orientation operator together with according orientation states and a measurement scheme from the properties of the reference frame.

Recall that the generator $\hat{G}_R$ generates a unitary representation of the translation group $(\mathbb{R},+)$ via $\hat{U}_R(s)=\exp(-is \hat{G}_R )$ on its Hilbert space $\mathcal{H}_R$.
The frame's orientations $\rho$ take values in this group, hence $\rho \in \mathbb{R}$ without any periodicity, and the frame will transform monotonically under $\hat{U}_R$. Our main concern will be to construct suitable orientation states and observables.  
Ideally, we would like to construct a monotonic orientation observable $\hat{R}$ conjugate to $\hat{G}_R$, i.e.~$[\hat{R},\hat{G}_R]=i$, so that we can think of the latter as generating monotonic ``reorientations'' of the frame. Of course, if $\hat{G}_R$ is bounded, Pauli's argument tells us that such a $\hat{R}$ cannot be self-adjoint \cite{Pauli1958}. 
Unruh and Wald \cite{Unruh:1989db} refined this observation (dropping canonical conjugacy), showing that bounded clock Hamiltonians specifically do not admit self-adjoint monotonic time operators. The way out is to drop insisting on self-adjointness, and to invoke covariant positive operator-valued measures (POVMs) as the most general quantum observables to build orientation observables retaining canonical conjugacy, 
and a consistent probability interpretation for the orientation measurements \cite{holevoProbabilisticStatisticalAspects1982,buschOperationalQuantumPhysics,Braunstein:1995jb,Smith2019quantizingtime,Hoehn:2019fsy,Hoehn:2020epv,Brunetti:2009eq,Loveridge:2019phw}.

For now, we are dealing with frames with a non-degenerate, continuous spectrum $\sigma_R$, and leave the degenerate case and periodic case for Sect.~\ref{sect:degQRF} and Sect.~\ref{sect:periodic} respectively. 
Following \cite{Hoehn:2019fsy}, the orientation states can then be constructed via the eigenstates $\ket{\epsilon}$ of $\hat{G}_R$\footnote{We are using the symmetric convention for $2\pi  $ factors in Fourier transformations in contrast to \cite{Hoehn:2019fsy,Hoehn:2020epv}.}
\begin{eqnarray}
    \label{eq:orientationStates}
    \ket{\rho}= \frac{1}{\sqrt{2\pi  }} \int_{\sigma_R}\dd{\epsilon}e^{ig(\epsilon)}e^{-i\rho\epsilon }\ket{\epsilon},
\end{eqnarray}
where $g(\epsilon)$ is an arbitrary phase, accounting for the fact that an operator conjugate to $\hat{G}_R$ is unique only up to addition of arbitrary functions of $\hat{G}_R$. We will nevertheless set it to zero from here onwards. 
These orientation states are covariant in the sense that
\begin{eqnarray}
    \label{eq:clockcov}
    \hat{U}_R(s)\ket{\rho}=\ket{\rho + s},
\end{eqnarray}
and furnish a resolution of the identity
\begin{eqnarray}
    \label{eq:resid}
    \int_\mathbb{R}\dd{\rho}\ket{\rho}\!\bra{\rho}=\int_{\sigma_R}\dd{\epsilon}\ket{\epsilon}\!\bra{\epsilon}=\,\mathds{1}_R.
\end{eqnarray}
We may thus think of them as generalised (and distributional) coherent states associated with the translation group. 
 
A well-defined orientation observable can be constructed by first
by constructing covariant POVMs \cite{Hoehn:2019fsy,Hoehn:2020epv,Loveridge:2019phw,Smith2019quantizingtime,holevoProbabilisticStatisticalAspects1982,Busch1994,Braunstein:1995jb}. 
In order to construct the necessary probability measure, we define effect operators
\begin{eqnarray}
    \hat{E}_R(X)=\int_{X\subset\mathbb{R}}\dd{\rho}\ket{\rho}\!\bra{\rho} \geq 0
\end{eqnarray}
for any (Borel) subset $X$ of the set of possible orientations $\mathbb{R}$ (e.g.\ some interval). Thanks to the normalisation in Eq.~\eqref{eq:resid} and the fact that $\hat{E}_R(\cup_iX_i)=\sum_i \hat{E}_R(X_i)$ for any disjoint $X_i$ ($\sigma$-additivity), the effect operators form an operator-valued probability measure over the subsets of orientations. 
For example, $\bra{\varphi}\hat{E}_R(X)\ket{\varphi}$ is the probability that the orientation reading lies in $X$ for the state $\ket{\varphi}\in\mathcal{H}_R$. Further thanks to Eq.~\eqref{eq:clockcov}, we have for all $X$
\begin{eqnarray}
    \label{eq:covPOVM}
    \hat{U}_R(s)\hat{E}_R(X)\hat{U}_R^\dag(s)=\hat{E}_R(X+s),
\end{eqnarray}
and so the POVM is covariant with respect to the translation group generated by $\hat{G}_R$.

The orientation states need not be perfectly distinguishable as
\begin{eqnarray}
    \label{eq:chi}
    \braket{\rho}{\rho'} = \frac{1}{2\pi  } \int_{\sigma_R}\dd{\epsilon}e^{i\epsilon(\rho-\rho')}=:\chi(\rho-\rho')\,,
\end{eqnarray}
since, when $\sigma_R$ is just an interval, their overlap reads  
\begin{eqnarray}
    \label{eq:fuzzy}
    \chi(\rho-\rho')=\begin{cases}
        \delta(\rho-\rho') &\sigma_R=\mathbb{R}\,,\\
        \frac{1}{2\pi  }e^{i\epsilon_{\rm min}(\rho-\rho')}\left(\pi\delta(\rho-\rho')+i\rm{P}\frac{1}{\rho-\rho'}\right)&\sigma_R=[\epsilon_{\rm min},\infty),\\
        \frac{i}{2\pi  }\frac{e^{i\epsilon_{\rm min}(\rho-\rho')}-e^{i\epsilon_{\rm max}(\rho-\rho')}}{\rho-\rho'}&\sigma_R=[\epsilon_{\rm min},\epsilon_{\rm max}],
    \end{cases}
\end{eqnarray}
where $\rm{P}$ denotes the Cauchy principal value \cite{Hoehn:2019fsy}.\footnote{The term in parentheses in the middle case can also be understood as an $i\varepsilon$ prescription, since $\lim_{\varepsilon\to 0^+}\frac1{\rho-\rho'+i\varepsilon}=\rm{P}\frac1{\rho-\rho'}-i\pi\delta(\rho-\rho')$ through the Sokhotski--Plemelji theorem.} 
When $\sigma_R$ is given by a collection of disjoint intervals, the overlap will be given by a corresponding sum over these intervals of expressions as in the third line.  
Orientations are thus only perfectly distinguishable when the generator is unbounded, $\sigma_R=\mathbb{R}$, a case sometimes referred to as an \emph{ideal} (or \emph{perfect}) frame. 
For such ideal frames, the orientation states become the eigenstates, i.e. $\hat{R}\ket{\rho} = \rho \ket{\rho}$.
Unless $\sigma_R$ is bounded in both directions, orientation states are also distributional. In particular this means they are non-normalisable, and thus not true elements of $\mathcal{H}_R$. 
This does not obstruct the construction of $\hat{R}$ however. 
For later purpose, we explain in App.~\ref{app_fourier} that a Fourier transform continues to exist even when $\sigma_R$ is bounded.

We can define the moment operators associated with the covariant frame POVM as
\begin{eqnarray} 
    \label{eq:orientationObs}
    \hat{R}^{(n)}:= \int_\mathbb{R}\dd{\rho}\rho^n\ket{\rho}\!\bra{\rho}.
\end{eqnarray}
Unless the frame is ideal, we have $\hat{R}^{(n)} \neq (\hat{R}^{(1)})^n$ and these operators are not self-adjoint but only symmetric \cite{Hoehn:2019fsy,holevoProbabilisticStatisticalAspects1982,buschOperationalQuantumPhysics}. 
In particular, the orientation states $\ket{\rho}$ are only eigenstates of the moment operators when the frame is ideal. Nevertheless, they satisfy canonical commutation relations with the generator \cite[Proof of Lemma 2]{Hoehn:2019fsy}
\begin{equation}
    \label{cancon}
    [\hat{R}^{(n)},\hat{G}_R]=in\hat{R}^{(n-1)},
\end{equation}
and are thus conjugate to it. When the QRF is temporal, we will use $\hat{T}$ as the conjugate to the clock Hamiltonian $\hat{H}_C$ instead.

The sought-after frame orientation observable is given by the covariant POVM and all its moments. While these moments need not be self-adjoint, the effect operators $\hat{E}_R(X)$ are, 
thereby yielding well-defined probabilities over the orientations, even though the latter need not be perfectly distinguishable. Specifically, the non-monotonicity issue for frames with bounded generator reported by Unruh and Wald \cite{Unruh:1989db} is sidestepped thanks to the covariance of the POVM \cite{Hoehn:2019fsy}.

\subsection{The relational observable algebra}
\label{sect:relObs}

Let us now apply the constraint to the algebra by constructing observables which commute with it, therefore constructing the gauge-invariant algebra $\mathcal{A}_{\rm inv}$, or equivalently the fixed-point algebra 
$\mathcal{A}_\mathrm{kin}^C := \{ \hat{O} \in \mathcal{A} _\mathrm{kin}\, | \, \comm{\hat{O}}{\hat{C}} = 0 \}$, which for now
still acts on the kinematical Hilbert space.

One class of observables is already apparent, namely since by assumption the generators commute with one another, the unitary operators 
$\hat{U}_R(s)$ are gauge-invariant. While $\hat{U}_{SR}(s)$ creates reorientations of a fictitious external frame, and are therefore gauge, we can view 
$\hat{U}_R(s)$ as orientations of the internal frame $R$. These are physical and change the relation between the system and the frame.

The remaining observables, describing the system, are constructed by a dressing procedure of the system elements with the frame. 
For every element $\hat{a}_S \in \mathcal{A}_S$ and $\rho \in \mathbb{R}$ we create its corresponding \emph{relational Dirac observable} on $\mathcal{H}_{\rm kin}$ through an incoherent group averaging/$G$-twirl over the gauge group
\begin{equation}
    \label{eq:relobs}
    \begin{split}
        \dirac{R}{\rho}{\hat{a}_S} &:= \int_\mathbb{R}\dd{s}\hat{U}_{SR}(s)\left(\hat{a}_S \otimes \dyad{\rho}\right)\hat{U}_{SR}^\dag(s) \\
        &=\int_\mathbb{R}\dd{s}\ket{s}\!\bra{s}\otimes\sum_{n=0}\frac{i^n}{n!}(s-\rho)^n\left[\hat{a}_S,\hat{G}_S\right]_n,
    \end{split}
\end{equation}
where $\ket{\rho},\ket{s}$ are the orientation states in Eq.~\eqref{eq:orientationStates} and $[\cdot,\cdot]_n$ denotes the $n$th nested commutator with $[\hat{a}_S,\hat{G}_S]_0=a$; note that the latter expression is an expansion in the moments of the clock POVM.
This operator is known both as a `dressed observable', because it is constructed by dressing the fields with the frame, and also as a `relational observable' \cite{Rovelli:1990pi,Marolf:1994ss,Chataignier:2019kof,Hoehn:2019fsy}, 
because it measures the field observable $\hat{a}_S$ when the frame is in orientation $\rho \in \mathbb{R}$. Indeed, it was shown in \cite{Hoehn:2019fsy} 
that these operators are a quantisation of the classical relational observables in \cite{Dittrich:2004cb}, essentially through the last expression, and that they commute with the constraint.
For ideal frames, the relational observables take a particularly simple form \cite{Hoehn:2019fsy}
\begin{equation}
    \dirac{R}{\rho}{\hat{a}_S} = e^{-i(\hat{R} - \rho) \hat{G}_S} \,\hat{a}_S\, e^{i(\hat{R} - \rho) \hat{G}_S },
    \label{eq:idealDirac}
\end{equation}
since in this case the first moment operator $\hat{R}=\hat{R}^{(1)}$ is self-adjoint and the orientation states are its eigenstates.

Now, let $\mathcal{A}_S\subseteq\mathcal{B}(\mathcal{H}_S)$ be some algebra acting on the system such that transformations $\hat{U}_S(s)$ constitute a group of automorphisms of it. In particular, $\hat{G}_S$ need not necessarily be part of $\mathcal{A}_S$ in which case these automorphisms are outer; 
this will be the case in perturbative quantum gravity below. In App.~\ref{app_ginvalg}, we show that the gauge-invariant algebra of observables of the system and frame on $\mathcal{H}_{\rm kin}$ is given by relational observables and frame reorientations:
\begin{equation}
    \label{eq:gaugeinvalg}
    \mathcal{A}_{\rm inv} \equiv \mathcal{A}^C_{SR} :=\left(\mathcal{A}_S \otimes \mathcal{B}(\mathcal{G}_R)\right)^{C}= \Big\langle O^\rho_R(\hat{a}_S), \hat{U}_R(s)\,\Big|\,\hat{a}_S\in\mathcal{A}_S;\, s \in\mathbb{R} \Big\rangle.
\end{equation}
For the moment, we leave implicit what the topology is in which this algebra is closed. When $\mathcal{A}_S$ is a general $C^*$-algebra, closure will be with respect to the $C^*$-norm of the tensor product of Hilbert spaces $\mathcal{H}_S\otimes\mathcal{H}_R$, 
yielding the $C^*$-tensor product. When $\mathcal{A}_S$ is more specifically a von Neumann algebra,\footnote{Hence, $\mathcal{A}_S''=\mathcal{A}_S$, where $''$ denotes the bicommutant on $\mathcal{H}_S$.} the main focus later, closure will be defined in terms of the 
double commutant and we will highlight this by writing $\langle A,B\rangle''$ for the von Neumann algebra generated by $A,B$.\footnote{$\mathcal{A}_S$ could also be the algebra of polynomials in some basic set of generators and may thereby not 
be contained in the algebra of bounded operators, in which case the tensor product is an algebraic one.}

The reorientations $\hat{U}_R(s)$ are needed, because they shift the orientation label of the relational observables $O^\rho_R(\hat{a}_S)$. 
As discussed later, different frames define isomorphic gauge-invariant algebras, provided $SR = S'R'$.

\subsection{Physical representation of the algebra}

Although our gauge-invariant algebra $\mathcal{A}_{\rm inv} =\left(\mathcal{A}_S \otimes \mathcal{B}(\mathcal{H}_R)\right)^{C}\subseteq\left(\mathcal{B}(\mathcal{H}_{\rm kin})\right)^{C}\subset\mathcal{B}(\mathcal{H}_{\rm kin})$ has been originally defined on the kinematical Hilbert space, 
we will be interested in its representation on the space of physical states $\mathcal{H}_{\rm phys}$ (see App.~\ref{app_ginvalg} for details). While the latter is a different Hilbert space, this action is defined because gauge-invariant observables ``commute'' with the co-invariant map $M$ above in 
the sense that 
\begin{equation}
    \label{coinvrep}
    M\hat{O}\ket{\psi}=r(\hat{O})M\ket{\psi}=r(\hat{O})|\Psi)\,,\qquad\forall\,\hat{O}\in\mathcal{A}_{\rm kin}^C\text{ and }\ket{\psi}\in\mathcal{H}_{\rm kin},
\end{equation}
where
\begin{equation}
   \mathcal{A}_{\rm kin}^C:= \left(\mathcal{B}(\mathcal{H}_{\rm kin})\right)^C.
\end{equation}
$r:\mathcal{A}_{\rm kin}^C\rightarrow \mathcal{B}(\mathcal{H}_{\rm phys})$ defines here the \emph{physical representation} of the kinematical gauge-invariant algebra on the physical Hilbert space $\mathcal{H}_{\rm phys}$ defined the co-invariant way. 
Equivalently, kinematical gauge-invariant observables formally commute with the RAQ rigging map $\eta$ \cite{Giulini:1998kf,Giulini:1998rk,Marolf:2000iq}:
\begin{equation}
    \label{RAQrep}
   \Bra{\Psi'}r'(\hat{O}^\dag):=\eta(\hat{O}\ket{\psi})=\bra{\psi}\hat{O}^\dag\Pi_{\rm phys}=\bra{\psi}\Pi_{\rm phys}\hat{O}^\dag \,,
\end{equation}
where $r'$ now denotes the physical representation of kinematical gauge-invariant operators defined the RAQ way. Using the slightly sloppy notation from Eq.~\eqref{sloppy}, this becomes
\begin{equation}
    \label{sloppy2}
    r'(\hat{O})\Ket{\Psi'}=\Pi_{\rm phys}\hat{O}\ket{\psi}=\hat{O}\Pi_{\rm phys}\ket{\psi}
\end{equation}
and is formally consistent with the inner product: 
\begin{equation}
    \Mel*{\Psi_1'}{r'(\hat{O})}{\Psi_2'}=\bra{\psi_1}\hat{O}\Pi_{\rm phys}\ket{\psi_2}=\eta(\hat{O}^\dag\ket{\psi_1})(\ket{\psi_2})=(r'(\hat{O}^\dag)\Psi_1'|\Psi_2')\,.
\end{equation}
Formally we can thus write $r'(\hat{O})=\hat{O}$ when it is clear that we mean that $\hat{O}$ acts on physical states. One has to be careful with this, however, as $r'$ (equivalently $r$) is not generally faithful: there exist $\hat{O}_1,\hat{O}_2\in\mathcal{A}_{\rm kin}^C$, 
such that $\hat{O}_1\neq \hat{O}_2$ on $\mathcal{H}_{\rm kin}$, but $r'(\hat{O}_1)=r'(\hat{O}_2)$ \cite[Lemma 1]{Hoehn:2019fsy}. For instance, any observable in $\mathcal{A}_{\rm kin}^C$ that has exclusively support on eigenvalues inconsistent with solving the constraints will 
be mapped to zero under $r'$ (equivalently $r$).\footnote{Examples of such observables can be built diagonally in the eigenvalue bases of system and frame with exclusive support in the complement of the spectral intersection $\sigma_S\cap(-\sigma_C)$ in Eq.~\eqref{eq:projector}.}  
For the relational observables in Eq.~\eqref{eq:relobs} $r'(\hat{O})=\hat{O}$ on physical states formally trades the incoherent for coherent group averaging since
\begin{equation}
    \label{sloppy3}
    O^\rho_C(\hat{a}_S)\Pi_{\rm phys}=\Pi_{\rm phys}(\hat{a}_S\otimes\ket{\rho}\!\bra{\rho})\Pi_{\rm phys}\,,
\end{equation}
which allows one to write 
\begin{equation}
    \label{sloppy4}
    r(O^\rho_C(\hat{a}_S)) = \Pi_{\rm phys}(\hat{a}_S\otimes\ket{\rho}\!\bra{\rho})
\end{equation}
For notational simplicity, we shall henceforth write $r'(\hat{O})=\hat{O}$ with the implicit understanding that this holds on physical states.
While the formulations in Eqs.~\eqref{coinvrep} and~\eqref{RAQrep} are cleaner, expressions such as Eqs.~\eqref{eq:projector} and~\eqref{sloppy3} are somewhat more explicit.

For the physical representation of relational observables and reorientations, we shall henceforth write
\begin{equation}
    \label{physrep}
    \pdirac{R}{\rho}{\hat{a}_S} :=r(\dirac{R}{\rho}{\hat{a}_S})\,,\qquad\qquad \hat{V}_R(s):= r(\hat{U}_R(s))\,,
\end{equation}
and may thus write the \emph{physical algebra} as 
\begin{equation}
    \label{eq:physAlg}
    \mathcal{A}_\mathrm{phys} := r(\mathcal{A}_\mathrm{inv}) = \Big\langle \mathcal{O}^\rho_R(\hat{a}_S), \hat{V}_R(s)\,\Big|\,\hat{a}_S\in\mathcal{A}_S;\, s \in\mathbb{R} \Big\rangle
\end{equation}
in the language of co-invariants. 
By contrast, we continue to use $\dirac{R}{\rho}{\hat{a}_S},\hat{U}_R(s)$ in the physical representation of the RAQ method, in line with our conventions above.

We note that the discussions above would remain true had we instead chosen another QRF $R'$ inside the composite system $SR$, provided $\hat{C}$ also takes the form \eqref{eq:DiracQConstraint} with respect to that choice of QRF. 
In other words, the same operators in $\mathcal{A}_{\rm phys}$ can be interpreted as relational observables both relative to $R$, as well as to $R'$. In this sense, we may also view $\mathcal{A}_{\rm phys}$ abstractly as a 
\emph{perspective-neutral algebra}. The way in which we interpret its elements as relational observables depends on the choice of QRF, see \cite{Hoehn:2023ehz,delaHamette:2021oex} for more discussion of this.

\subsection{``Jumping into a clock frame'': the Page--Wootters formalism}
\label{sect:PW}

Now that we have a QRF, we would like to ``jump into its perspective'' and describe the remaining degrees of freedom, hence the system $S$, relative to it. For clocks $C$ this means nothing else than describing the evolution of $S$ relative to $C$. 
There are two equivalent ways of doing so, both of which will be useful later on:
\begin{description}
    \item[gauge-invariant:] The first amounts to simply evaluating the relational observables $O_R^\rho(\hat{a}_S)$ in Eq.~\eqref{eq:relobs} in physical states $\Ket{\Psi}\in\mathcal{H}_{\rm phys}$ and letting the orientation parameter $\rho$ run.
    \item[gauge-fixed:] The second conditions physical states on the orientation, i.e.~aligning the internal and external reference frame, yielding a relational Schr\"odinger picture in which states of $S$ evolve in $\rho$. This is the Page-Wootters formalism \cite{Page:1983uc,1984IJTP...23..701W} (see \cite{Dolby:2004ak,Gambini:2008ke,giovannettiQuantumTime2015,moreva2014time,Smith2019quantizingtime,Smith:2019imm,Hoehn:2019fsy,Hoehn:2020epv,Chataignier:2024eil,Castro-Ruiz:2019nnl,Hoehn:2023axh} for some later developments).
\end{description}
Note that the first one is not in contradiction with $\mathcal{H}_{\rm phys}$ and $\mathcal{A}_{\rm phys}$ constituting a perspective-neutral structure; they simply encode all possible choices of $R$ and the relational description relative to any QRF can be formulated gauge-invariantly.
We have essentially already seen this, so we introduce here briefly the Page-Wootters (PW) formalism. We will see next chapter in Sect.~\ref{sect:PWCLPW} that the procedure considered by CLPW \cite{Chandrasekaran:2022cip} (and adopted by Jensen--Sorce--Speranza (JSS) in \cite{Jensen:2023yxy}) to implement the constraint is equivalent to it.

To this end, we will follow the formulation of the PW-formalism in \cite{Hoehn:2019fsy,Hoehn:2020epv,Chataignier:2024eil},
which establishes its equivalence with the gauge-invariant formulation and thereby resolves three fundamental criticisms that Kucha\v{r} had raised against the formalism \cite{Kuchar:1991qf}, 
disrupting research on the topic for some time. It also connected it to the QRF paradigm.\footnote{For generalisations of the PW-formalism to QRFs associated with general symmetry groups and first steps in quantum field theory, see \cite{delaHamette:2021oex} and \cite{Hoehn:2023axh}, respectively.} 
The three criticisms were that the PW formalism yields
\begin{itemize}
    \item conditional probabilities which are incompatible with the constraint;
    \item incorrect transition probabilities and propagators;
    \item wrong localisation probabilities in relativistic settings.
\end{itemize}
(a) and (b) were resolved in \cite{Hoehn:2019fsy} through the equivalence with the gauge-invariant formulation, while (c) was resolved in \cite{Hoehn:2020epv} using the covariant clock POVMs for quadratic Hamiltonians exhibited in Sect.~\ref{sect:degQRF}. 
Giovannetti et al.~\cite{giovannettiQuantumTime2015} proposed an earlier resolution of (b), which does lead to correct transition probabilities but modifies the constraint by including measurement interactions and ancilla systems and further relies on ideal frames. 
The resolution in \cite{Hoehn:2019fsy} is not restricted to ideal frames and solves the problem in a more general form than originally posed by Kucha\v{r}. 
The qualitative differences between the two resolutions of (b) have been further investigated in \cite{Hausmann:2023jpn}.

\subsubsection{Relational Schr\"odinger picture}
\label{sect:PWnondeg}

We will first exhibit the traditional formulation of the PW-formalism, which invokes solutions to the constraint, and thus is best expressed in RAQ. 
We will then translate it into the equivalent language of co-invariants.

The aim of PW was to construct a conditional probability interpretation of ``timeless'' physical states (for a Hamiltonian constraint). 
This can be achieved by defining a reduction map $\mathcal{R}'_R(\rho):\mathcal{H}'_{\rm phys}\to\mathcal{H}_{|R}$, conditioning physical states on the frame orientation $\rho$ (the primes highlight that we are invoking the RAQ imposition of constraints): 
\begin{equation}
    \label{PWred}
    \mathcal{R}'_R(\rho):= \mathds{1}_S \otimes \bra{\rho},
\end{equation}
where $\ket{\rho}$ is an orientation state \eqref{eq:orientationStates} and $\mathcal{H}_{|R}\subseteq\mathcal{H}_S$ is the system subspace consistent with implementing the constraint (it is spanned by eigenstates of $\hat{G}_S$ residing in the overlap $\sigma_S\cap(-\sigma_R)$, cf.~\eqref{eq:projector}). 
It is the space of system states ``seen'' by frame $R$. This way, we can create the conditional states
\begin{equation}
    \label{PWstate}
    \ket*{\psi_{|R}(\rho)}:=\mathcal{R}_R'(\rho)\Ket{\Psi'}.
\end{equation}
For later, we note that the orthogonal projector onto this subspace is formally given by \cite{Hoehn:2019fsy}
\begin{equation}
    \label{projS}
    \Pi_{|R} := \mathcal{R}'_R(\rho) \mathcal{R}'^\dagger_R(\rho) = \bra{\rho}\Pi_{\rm phys}\ket{\rho}=\int_\mathbb{R}\dd{s}\chi^*(s)\hat{U}_S(s)=\int_{\sigma_R}\dd{\epsilon}\delta(\hat{G}_S+\epsilon),
\end{equation}
where $\chi(s)$ is the orientation state overlap distribution \eqref{eq:fuzzy} and $\Pi_{\rm phys}$ was defined in Eq.~\eqref{eq:piphys}. 
Hence, the projector $\Pi_{\vert R}$ essentially picks out those states of $\mathcal{H}_S$ which have a $\hat{G}_S$ eigenvalue corresponding to a state with the opposite eigenvalue of $\hat{G}_R$ in $\mathcal{H}_R$, 
it projects onto the overlap $\sigma_S \cap (- \sigma_R)$. Note that we have $\Pi_{|R}=\mathds{1}_S$ only when $\sigma_S \subseteq -\sigma_R$, which is certainly true for ideal frames. 
In the case that the frame spectrum is an interval $\sigma_R=[\epsilon_{\rm min},\epsilon_{\rm max}]$, this takes the more explicit form
\begin{equation}
    \Pi_{|R}=\Theta(\epsilon_{\rm max}+\hat{G}_S)\Theta(-\epsilon_{\rm min}-\hat{G}_S).
\end{equation}
One can heuristically think of these projectors as of what remains of the constraint $\hat{C}$,
and the state $\ket*{\psi_{|R}(\rho)}$ must be in its image $\mathcal{H}_{|R}$, which is known as the \emph{reduced Hilbert space} in the perspective of $R$
\begin{equation}
    \mathcal{H}_{|R} = \Pi_{|R} (\mathcal{H}_S \otimes \mathcal{H}_R) \subseteq \mathcal{H}_S \otimes \mathcal{H}_R.
\end{equation} 

It is well-known that the conditional states \eqref{PWstate}
solve a Schr\"odinger-type equation in the orientation readings
\begin{equation}
    \label{Schrod}
    i \dv{}{\rho} \ket*{\psi_{|R}(\rho)} = i \dv{}{\rho} \bra{\rho'} \mathds{1}_S \otimes \hat{U}_R^\dagger(\rho - \rho') \Ket{\Psi'}  = - \bra{\rho} \mathds{1}_S \otimes \hat{G}_R  \Ket{\Psi'} = \hat{G}_S \ket*{\psi_{|R}(\rho)}.
\end{equation}
This remains true regardless of whether $\hat{G}_S\in\mathcal{A}_S$. This evolution is an internal, gauge-invariant one, as the derivation invokes the reorientations $\hat{U}_R(s)$ and their equivalence with the system evolution $\hat{U}_S(-s)$ on $\mathcal{H}_{\rm phys}'$.

The observation in \cite{Hoehn:2019fsy,Hoehn:2020epv,Chataignier:2024eil} is that the conditioning on orientation readings in Eq.~\eqref{PWred} is nothing but a gauge fixing and its inverse, $\mathcal{R}'_{R}{}^\dag(\rho):\mathcal{H}_{|R}\to\mathcal{H}_{\rm phys}'$, is formally given by averaging over the gauge 
\begin{align}
    \label{PWinv}
    \mathcal{R}'_{R}{}^\dag(\rho)[\cdot] = \Pi_\text{phys}([\cdot] \otimes \ket{\rho}) =  \int_\mathbb{R} \dd{s}~\hat{U}_{SR}(s-\rho) [\cdot] \otimes \ket{s} .
\end{align}
The reduction map and its inverse are unitary and we have\footnote{Physical states are here taken in the form \eqref{sloppy}. If the more precise Eq.~\eqref{eq:rigging} was used instead, the reduction and its inverse would have to be taken in ``daggered'' form. The relation of the inner products would be unaffected.}
\begin{equation}
    \label{IPrel}
    (\Psi_1'|\Psi_2')=\Bra{\Psi_1'}\left(\mathds{1}_S \otimes \ket{\rho}\!\bra{\rho}\right)\Ket{\Psi_2'}_{\rm kin}=\braket*{\psi^1_{|R}(\rho)}{\psi^2_{|R}(\rho)},
\end{equation}
where the right expression is the standard inner product on $\mathcal{H}_{|R}$ (inherited from $\mathcal{H}_S$). By the intermediate expression, we mean the matrix element of $\mathds{1}_S \otimes \ket{\rho}\!\bra{\rho}$ in the physical states $\Ket{\Psi_i'}$ viewed as kinematical distributions and thus evaluated in the kinematical inner product. 
This expression follows from the left hand side, using the definitions in Eqs.~\eqref{eq:physIP} and~\eqref{eq:piphys} and the formal identity $\Pi_{\rm phys}\left(\mathds{1}_S \otimes \ket{\rho}\!\bra{\rho}\right)\Pi_{\rm phys}=\Pi_{\rm phys}$ \cite{Hoehn:2019fsy,delaHamette:2021oex}, 
which follows from the resolution of the identity in Eq.~\eqref{eq:resid}. 
This intermediate expression highlights that the right side is just a gauge fixing of the physical inner product. 
We can interpret the reduction map $\mathcal{R}'_R(\rho)$ as a ``quantum coordinate map'' into the perspective of the QRF $R$. The subscript $|R$ for objects in its image thus stands for ``relative to frame $R$''.

\begin{figure}
    \centering
    \includegraphics[width=.55\linewidth]{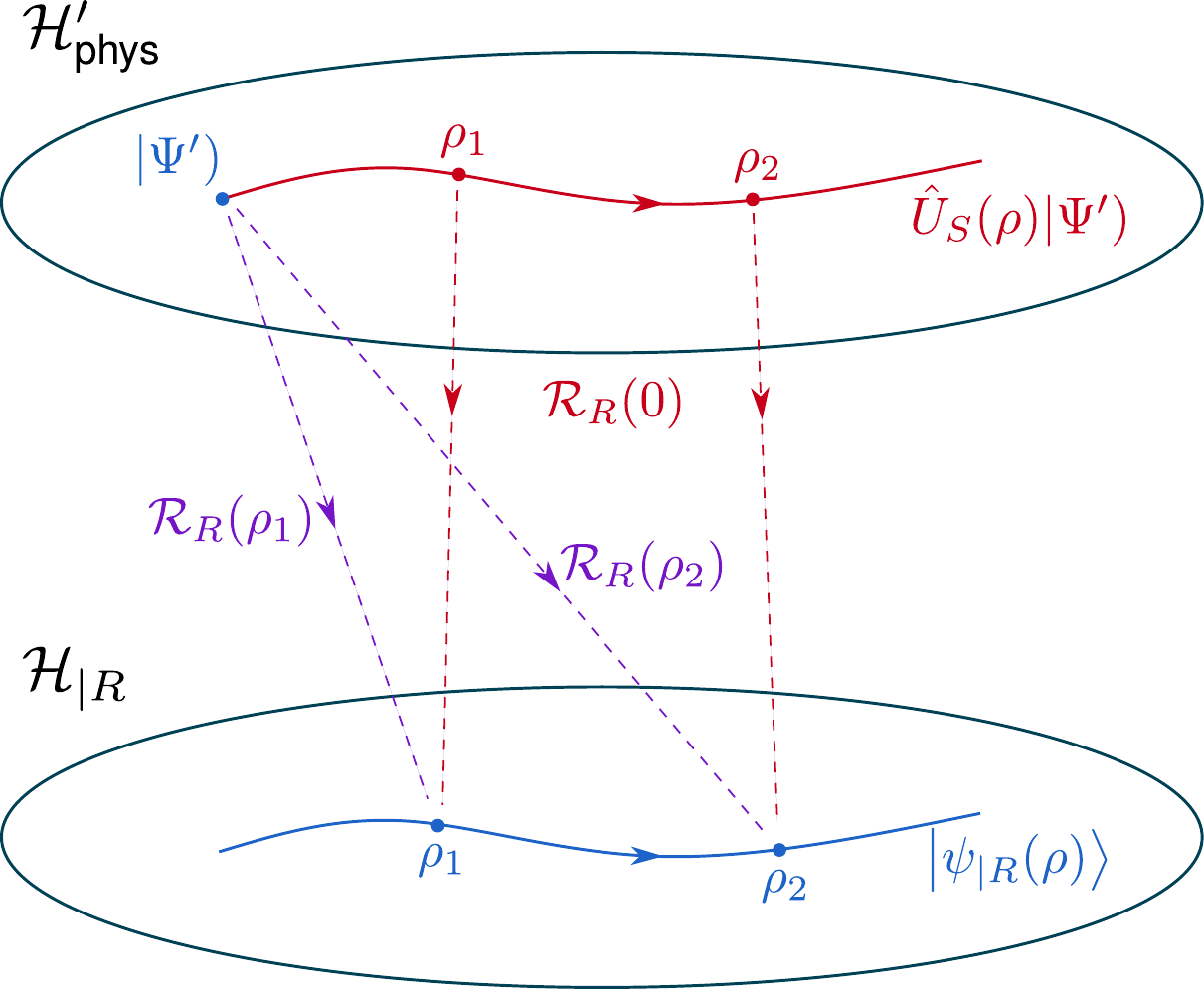}
    \caption[Orientation evolution on the reduced Hilbert space]{The Schr\"odinger-like evolution of $\ket*{\psi_{\vert R}(\rho)}$ stemming from $\Ket{\Psi'}$ can be obtained in two ways. 
    The tangential decoding is achieved by acting with $\mathcal{R}'_{\vert R}(\rho)$ on $\Ket{\Psi'}$ for different values of $\rho$. Alternatively, the transversal decoding first requires the trajectory $\hat{U}_S(\rho) \Ket{\Psi'}$ for different values of $\rho$ on which we then act with the same $\mathcal{R}'_{\vert R}(0)$.}
    \label{fig: Schrodinger evolution}
\end{figure}

Given that the conditioning on the orientation is a gauge fixing, one might now be worried that the Schr\"odinger-like evolution in $\rho$ described by Eq.~\eqref{Schrod} is one tangential to a gauge orbit and hence unphysical. 
At the same time, we argued above that this same evolution should be physical, and so transversal to a gauge orbit, because it invokes the frame reorientations. While at first these statements seem to contradict one another, both are in fact correct. 
To see this, we note that Eq.~\eqref{PWinv} implies that physical states can also be written as
\begin{equation}
    \Ket{\Psi'}=\int_\mathbb{R}\dd{s}~\ket*{\psi_{|R}(s)}\otimes \ket{s}.
\end{equation}
This is behind the slogan ``time from entanglement'', though we emphasise that this entanglement is defined with respect to a tensor product structure on $\mathcal{H}_{\rm kin}$ as opposed to one on $\mathcal{H}_{\rm phys}'$ \cite{Hoehn:2019fsy,AliAhmad:2021adn,Hoehn:2023axh}. 
This way of writing physical states makes transparent that the full Schr\"odinger-like trajectory $\{\ket*{\psi_{|R}(\rho)}\,|\,\rho\in\mathbb{R}\}$ is encoded both tangentially along a gauge orbit, as well as transversally to it, see Fig.~\ref{fig: Schrodinger evolution}. 
It is encoded tangentially because we can obtain the full trajectory from the same physical state $\Ket{\Psi'}$ (which corresponds to one gauge orbit) just by running through all gauges $\rho$ in $\mathcal{R}'_R(\rho)\Ket{\Psi'}$. 
Conversely, it is encoded transversally also because the same trajectory can be obtained by gauge fixing every state in the \emph{physical} Hilbert space trajectory $\{(\hat{U}_S(\rho) \otimes \mathds{1}_R)\Ket{\Psi'}\,|\,\rho\in\mathbb{R}\}$ (which satisfies the Schr\"odinger equation on $\mathcal{H}_{\rm phys}'$) in the same way, 
e.g.\ with $\mathcal{R}'_R(0)$. When we say that the Schr\"odinger evolution is physical, we have this transversal evolution in mind.

Let us now translate the PW formalism into the language of co-invariants. To this end, we recall that $\Ket{\Psi}=M\ket{\psi}$, $\ket{\psi}\in\mathcal{H}_{\rm kin}$, and $M^\dag M=\Pi_{\rm phys}$. Hence, to obtain the same relational Schr\"odinger picture 
on $\mathcal{H}_{|R}$ via a reduction $\mathcal{R}_R(\rho):\mathcal{H}_{\rm phys}\rightarrow\mathcal{H}_{|R}$ with
\begin{equation}
    \label{PWredcoinv}
    \ket*{\psi_{|R}(\rho)}=\mathcal{R}_R(\rho)\Ket{\Psi}\,,
\end{equation}
where the unprimed notation now clarifies that we are working with co-invariants, we must have
\begin{equation}
    \label{MR1}
    \mathcal{R}_R(\rho)M=\mathcal{R}_R'(\rho)\,\Pi_{\rm phys}\,.
\end{equation}
The ``dagger'' of this relation has to be defined with respect to the appropriate inner product. 
Since we have $(\Psi_1'|\Psi_2')=\bra{\psi_1}\Pi_{\rm phys}\ket{\psi_2}=\bra{\psi_1}\mathcal{R}_R'{}^\dag(\rho)\mathcal{R}'_R(\rho)\Pi_{\rm phys}\ket{\psi_2}=\braket*{\psi^1_{|R}(\rho)}{\psi^2_{|R}(\rho)}$ and 
this must be equal to $\bra{\psi_1}M^\dag\mathcal{R}_R^\dag(\rho)\mathcal{R}_R(\rho) M\ket{\psi_2}=\bra{\psi_1}M^\dag M\ket{\psi_2}=(\Psi_1|\Psi_2)$ and $\Pi_{\rm phys}$ is not a projector, 
this leads to the inverse relation for $\mathcal{R}_R^\dag(\rho):\mathcal{H}_{|R}\rightarrow\mathcal{H}_{\rm phys}$ with
\begin{equation}
    \label{MR2}
    M^\dag\mathcal{R}_R^\dag(\rho)=\mathcal{R}_R'{}^\dag\,.
\end{equation}
The inner product is then preserved and it is clear that the two formulations of the PW-formalism are equivalent.

\subsubsection{Observable reduction}
\label{sect:obsred}

A general system operator $\hat{a}_S \in\mathcal{A}_{S}$ acting in the perspective of $R$ will not keep us in the physical subspace $\mathcal{H}_{|R}$, 
so one should restrict to those which do, i.e.\ those satisfying $[\hat{a}_S,\Pi_{|R}]=0$.\footnote{Of course, for $[\hat{a}_S,\Pi_{|R}]\ne 0$, the dressed observable $\mathcal{O}_{R}^\rho(\hat{a}_S)$ 
is still a perfectly legitimate operator at both the perspective-neutral and reduced levels. However, including such observables at this stage would lead to certain issues stemming from the 
fact that the set of all dressed observables for arbitrary $\hat{a}_S$ does not close as an algebra, and so would not define a quantum subsystem in a traditional sense.}
It was shown in \cite{Hoehn:2019fsy} that relational observables gauge fix as follows for $\hat{a}_S\in\mathcal{A}_S$:
\begin{equation}
    \label{obsredthm}
    \mathcal{R}'_R(\rho){O}_R^\rho(\hat{a}_S)\mathcal{R}'_R{}^\dag(\rho)=\Pi_{|R}\,\hat{a}_S\,\Pi_{|R}\,.
\end{equation}
In particular when the frame is ideal, the relational observables assume their bare undressed form.
Using Eqs.~\eqref{MR1},~\eqref{MR2} and~\eqref{physrep}, as well as $r(\hat{O})M=M\hat{O}$ for $\hat{O}\in\mathcal{A}_{\rm kin}^C$, the left hand side becomes
\begin{equation}
    \begin{split}
    \label{equivred}
    \mathcal{R}'_R(\rho){O}_R^\rho(\hat{a}_S)\mathcal{R}'_R{}^\dag(\rho) &=\mathcal{R}'_R(\rho)O_R^\rho(\hat{a}_S)M^\dag\mathcal{R}_R^\dag(\rho)=\mathcal{R}'_R(\rho)M^\dag\mathcal{O}_R^\rho(\hat{a}_S)\mathcal{R}_R^\dag(\rho)\\
    &=\mathcal{R}_R(\rho)\mathcal{O}_R^\rho(\hat{a}_S)\mathcal{R}_R^\dag(\rho)\,,
    \end{split}
\end{equation}
so that we have an equivalent reduction result in co-invariant and RAQ language.
The gauge-invariant algebra therefore reduces equivalently in both languages as 
\begin{equation}
    \label{redalg}
    \mathcal{R}_R(\rho)\,r(\mathcal{A}_{\rm inv})\mathcal{R}_R^{\dag}(\rho) = \Pi_{|R}\mathcal{A}_{S|R}\Pi_{|R}=\mathcal{R}_R'(\rho)\mathcal{A}_{\rm inv}\mathcal{R}'_R{}^\dag(\rho),
\end{equation}
where $\mathcal{A}_{S|R}$ is generated by $\hat{a}_S\in\mathcal{A}_S$ and $\hat{U}_S(s)$, $s\in\RR$. 
Note that $\Pi_{|R}\in\mathcal{A}_{S|R}$ because it is a bounded function of $\hat{G}_S$.

Conversely, one can write 
\begin{equation}
    \mathcal{O}^\rho_R(\hat{a}_S) = \mathcal{R}_R^\dagger(\rho) \hat{a}_S \mathcal{R}_R(\rho),
\end{equation}
which gives us again the interpretation of $\mathcal{O}^\rho_R(\hat{a}_S)$ being the physical operator corresponding to $\hat{a}_S$ in the perspective of $R$ at orientation $\rho$.
Furthermore, the set of all such operators
\begin{equation}
    \tilde{\mathcal{A}}_{S|R} = \Big\langle\mathcal{O}^\rho_{R}(\hat{a}_S) \Big|\hat{a}_S\in\mathcal{A}_{S}: \,[\hat{a}_S,\Pi_{|R}]=0\Big\rangle
\end{equation}
forms an algebra isomorphic via $\mathcal{O}^\rho_{R}(\hat{a}_S)\leftrightarrow \Pi_{|R}\hat{a}_S$ to the algebra $\Pi_{|R}\mathcal{A}_{S}^{\Pi_{|R}}$ of system operators commuting with $\Pi_{|R}$, projected onto $\mathcal{H}_{|R}$.
We have not written superscripts $\rho$ on the algebra $\tilde{\mathcal{A}}_{S|R}$ or the projection $\Pi_{|R}$, because it turns out these do not depend on~$\rho$.

Including the reorientations again, we can write more precisely
\begin{equation}
    \label{Equation: reduced algebra}
    \mathcal{A}^\mathrm{phys}_{S|R} := \Big\langle \Pi_{|R}\,\hat{a}_S\,\Pi_{|R}\, , \exp(-i s (\hat{C} - \hat{G}_R))\Pi_{|R}  \Big|\,\hat{a}_S\in\mathcal{A}_S;\,s\in\mathbb{R} \Big\rangle
\end{equation}
In short, the perspectival algebra $\mathcal{A}^\mathrm{phys}_{S|R}$ is isometric to the physical representation $r(\mathcal{A}_\text{inv})$ of the kinematical gauge-invariant algebra, generated by $\mathcal{O}^\rho_R(\hat{a}_S)$ and $\hat{V}_R(s)$,\footnote{At this point, we \emph{can} include dressed observables $\mathcal{O}^\rho_{R}(\hat{a}_S)$ with $[\hat{a}_S,\Pi_{|R}]\ne 0$, because the inclusion of reorientations allows the resulting set of operators to close as an algebra.} through the reduction maps.
This establishes the picture of \emph{relational quantum dynamics} through the equations 
\begin{equation}
    \begin{split}
    \mathcal{R}_R(\rho) \hat{V}_R(s) \Ket{\phi} &= \ket*{\phi_{|R}(\rho-s)} = e^{is(\hat{C} - \hat{G}_R)} \ket*{\phi_{|R}(\rho)}, \\
    \hat{V}_R(s) \mathcal{O}_{R}^\rho(\hat{a}_S) \hat{V}_R(s)^\dagger &= \mathcal{O}_{R}^{\rho - s}(\hat{a}_S) = \mathcal{O}_{R}^{\rho}\qty(e^{is(\hat{C} - \hat{G}_R)} \hat{a}_S e^{-is(\hat{C} - \hat{G}_R)}),
    \end{split}
\end{equation}
which have the interpretation of a Schr\"odinger evolution for the states in the perspective of $R$, and a Heisenberg evolution for the operators dressed to $R$. 
The Hamiltonian for this evolution is $\hat{C} - \hat{G}_R$, and in the perspective of $R$, the reorientation $\hat{V}_R(s)$ maps to an evolution in the opposite direction, $e^{is(\hat{C} - \hat{G}_R)}$. 
In particular note that the reorientations are important to allow a dynamical description of the subsystem. 

Returning to the original motivation by Page and Wootters to define a conditional probability interpretation for physical states, it is now clear from Eqs.~\eqref{IPrel},~\eqref{obsredthm} and \eqref{equivred} that the evolution of a 
system observable $\hat{a}_S\in\mathcal{A}_S$ in relational Schr\"odinger states $\ket*{\psi_{|R}(\rho)}$ is equivalent to that of the relational observable $\mathcal{O}_R^\rho(\hat{a}_S)$ (respectively $O_R^\rho(\hat{a}_S)$) in the ``orientationless'' physical state $\Ket{\Psi}$ 
{(respectively $\Ket{\Psi'}$)} corresponding to $\ket*{\psi_{|R}(\rho)}$ via Eqs.~\eqref{PWstate} and~\eqref{PWredcoinv},
\begin{equation}
    \label{eq:PWExpVal}
    (\Psi|\mathcal{O}_R^\rho(\hat{a}_S)|\Psi)=\langle\psi_{|R}(\rho)|\hat{a}_S|\psi_{|R}(\rho)\rangle=\Bra{\Psi'}O_R^\rho(\hat{a}_S)\Ket{\Psi'}\,.
\end{equation} 
This can in particular be used to formulate consistent conditional probabilities that have an equivalent gauge-invariant and gauge-fixed form \cite{Hoehn:2019fsy,delaHamette:2021oex}.

Since the reduction map is unitary, the relations in Eqs.~\eqref{obsredthm} and~\eqref{equivred} tell us that the representation of relational observables on physical states, $\mathcal{O}_R^\rho(\hat{a}_S)$, always constitutes a unital $*$-homomorphism from $\Pi_{|R}\mathcal{A}_S\Pi_{|R}$ into $r(\mathcal{A}_{\rm inv})$, \emph{regardless} 
of whether $R$ is ideal (see \cite{Hoehn:2019fsy,delaHamette:2021oex} for further discussion). By contrast, $\dirac{R}{\rho}{\hat{a}_S}$ only constitutes a homomorphism from $\mathcal{A}_S$ (and even $\Pi_{|R}\mathcal{A}_S\Pi_{|R}$) into the kinematical gauge-invariant algebra $\mathcal{A}_{\rm inv}$ when the frame $R$ is ideal because otherwise 
the $G$-twirl does not preserve products \cite{delaHamette:2021oex,Hoehn:2019fsy}. In other words, relational observables only preserve algebraic structure on physical states.

In App.~\ref{app_bounded}, we use the reduction result in Eqs.~\eqref{obsredthm} and~\eqref{equivred} to further show that relational observables are complete on the physical Hilbert space. 
Specifically, we show that every bounded operator on $\mathcal{H}_{\rm phys}'$ can be obtained from a bounded kinematical or system operator via the relational observable construction in Eq.~\eqref{eq:relobs} and that this relational observable is also kinematically bounded.

\section{The relational algebra as a crossed product algebra} 
\label{sect:crux}

Let us pause for a moment and take the algebra $\mathcal{A}_{\rm inv}$ \eqref{eq:gaugeinvalg} under more scrutiny, and consider the case where the modular generator $\hat{G}_S \notin \mathcal{A}_S$, thus generating \emph{outer} automorphisms on the von Neumann algebra $\mathcal{A}_S$ 
characterising the QFT of a spacetime region $\mathcal{U}$.\footnote{Refer to App.~\ref{app:vonNeumann} for the necessary definitions.}
In fact, we could have looked at a simpler algebra by taking any $\hat{O}\in\mathcal{A}_{S}$ which commutes with $\hat{G}_S$. 
Although $\hat{O}$ is defined as a kinematical operator, any such gauge-invariant $\hat{O}$ has an unambiguous representation $r(\hat{O})$ on physical states defined by $r(\hat{O})\Ket{\Phi} = \Ket*{\hat{O}\Phi}=M\hat{O}\ket{\phi}$, or simply $r(\hat{O}) M = M \hat{O}$. 
Thus, the subalgebra of $\mathcal{A}_{S}$ consisting of gauge-invariant operators
\begin{equation}
    \mathcal{A}_{S}^C := \Big\langle \hat{O}\in\mathcal{A}_S\mid [\hat{O},\hat{G}_S]=0\Big\rangle\,,
\end{equation}
has a representation on $\mathcal{H}_{\text{phys}}$, which gives an algebra of physical observables $r(\mathcal{A}_{S}^C)$.
Unfortunately, the algebra $\mathcal{A}_{S}^C$ is often hopeless for the purpose of defining a physical subsystem. $\mathcal{A}_{S}$ is a Type $\mathrm{III}_1$ factor,\footnote{A factor is an algebra with trivial center, meaning only multiples of the identity commute with all other elements.} \cite{Araki:1976zv,WittenRevModPhys.90.045003,Yngvason_2005,Jensen:2023yxy}, 
and a mathematical fact about such algebras is that they always admit ergodic modular flows \cite{Connes,Takesaki1979}, with the \emph{vacuum} modular flow typically one of them,\footnote{We thank Elliot Gesteau for discussion on this.} 
which means that the only operators they contain which are invariant under such a flow are constant multiples of the identity; indeed, this is the case with the Bunch--Davies vacuum in de Sitter space \cite{Chandrasekaran:2022cip,Chen:2024rpx}. 
Hence, in that case we have $\mathcal{A}_{S}^C = \mathbb{C}\mathds{1}$. 
This algebra does not allow us to observe any physics whatsoever. For other types of KMS states, the modular flow need not necessarily be ergodic, but $\mathcal{A}^C_S$ may still be `too small' to be physically desirable.

Then why do we consider \eqref{eq:gaugeinvalg} instead? We first note that we can create non-trivial relational observables \eqref{eq:relobs} describing the physics. 
Secondly, if $\mathcal{A}_S$ is a von Neumann algebra, then so is the gauge-invariant algebra (see App.~\ref{app_ginvalg}), and 
in particular, if in addition the frame $R$ is ideal (and hence $\mathcal{H}_R=L^2(\mathbb{R})$), then this algebra equals the crossed product of $\mathcal{A}_S$ with the translation group generated by $\hat{G}_S$ (e.g., see \cite{Chandrasekaran:2022cip,Jensen:2023yxy,Witten:2021unn}): 
\begin{equation}
    \label{eq:algvNCrossed}
    \mathcal{A}_S \rtimes_{\hat{U}_S}\mathbb{R} \simeq\Big\langle e^{-i \hat{R} \hat{G}_S } \,\hat{a}_S\, e^{i\hat{R}  \hat{G}_S },e^{-is\hat{G}_R}\,\Big|\,\hat{a}_S\in\mathcal{A}_S;\,s\in\mathbb{R}\Big\rangle''=\left(\mathcal{A}_S\otimes\mathcal{B}(L^2(\mathbb{R})_R)\right)^{C}.
\end{equation}
This is a crucial result, as the crossed product of a type III algebra with its modular flow creates by default a type II algebra \cite{Takesaki1979,Takesaki2002a}, leading to a better behaved definition of density matrices and entropy, which is the topic of  Ch.~\ref{ch:crossedProduct} 
in which we focus on the case of a Hamiltonian constraint where $\hat{H}_S$ is the modular Hamiltonian of a cyclic and separating vector $\ket{\Psi}\in\mathcal{H}_S$ for $\mathcal{A}_S$.
Intuitively, this construction works because the crossed product `internalises' the generator $\hat{G}_R$ by the fact that $\exp{-is\hat{G}_R} \in \mathcal{A}_S \rtimes_{\hat{U}_S}\mathbb{R}$ and acts as $\exp{is\hat{G}_S}$ on physical states through 
the constraint. The previously outer automorphisms have now become \emph{inner}, and an algebra for which this is true can never be of type III. This intuition is explained in more detail in App.~\ref{app_ginvalg}.

More generally, from the point of view of QRFs, we can give crossed products the following interpretation: 
\begin{center}  
    \fbox{ \begin{minipage}[c]{0.9 \textwidth}
            \textit{The crossed product of a von Neumann algebra $\mathcal{A}$ by a locally compact group $G$ is the von Neumann algebra of relational observables describing $\mathcal{A}$ relative to an \emph{ideal} QRF associated with $G$, and its reorientations.}
    \end{minipage}  } 
\end{center}
We can thus think of the gauge-invariant system-frame algebra in Eq.~\eqref{eq:gaugeinvalg} as a generalisation of the crossed product to encompass non-ideal frames, which turns out to be a subalgebra of the ideal case, as well as the case when $\mathcal{A}_S$ is a $C^*$-algebra but not necessarily von Neumann.
We gather the three algebras one could use to describe the QFT of a spacetime region $\mathcal{U}$ in a gauge-invariant manner in table \ref{Table: different algebras}.

\begin{table}[h!]
    \centering
    \caption[Various algebras to characterise the QFT of a spacetime region $\mathcal{U}$]{The various observable algebras one can use to characterise the QFT of a spacetime region $\mathcal{U}$. {When $R$ is ideal, and there is at least one other ideal frame in the system, the last row is a crossed product algebra (otherwise a subalgebra of it)}.}
    \label{Table: different algebras}
    \begin{tabular}{lcc}\toprule
        & Perspective-neutral & $R$'s perspective \\ \midrule
        Pure QFT & $\mathbb{C}\mathds{1}$& $\mathbb{C}\mathds{1}$\\\addlinespace
        Dressed to $R$ & $\tilde{\mathcal{A}}_{S|R}$ & $\Pi_{|R}\mathcal{A}^{\Pi_{|R}}_{S}$ \\\addlinespace
        Dressed observables and reorientations & $r(\mathcal{A}_{SR}^C)$ & $\Pi_{|R}\mathcal{A}_{S|R}\Pi_{|R}$\\ \bottomrule
    \end{tabular}
\end{table}

We emphasise that, at this stage, the von Neumann nature of these algebras (i.e.\ their closure/bicommutant) is defined in terms of the kinematical Hilbert space $\mathcal{H}_{\rm kin}$. 
We will later investigate whether the action of these algebras on $\mathcal{H}_{\rm phys}$ through the physical representation $r(.)$ remains von Neumann.  
In fact, it turns out that while $\mathcal{A}_{\rm inv}$ is von Neumann provided $\mathcal{A}_S$ is, the same is no longer guaranteed for $r(\mathcal{A}_{\rm inv})$ because the notion of 
algebraic closure is now defined with respect to different structures (though in many cases of interest it will be von Neumann). Related to this, $r$ (equivalently $r'$) is not faithful as was noted before. 
(It may be faithful on \emph{sub}algebras of $\mathcal{A}_{\rm kin}^H$, cf.~Sect.~\ref{sect:vN}). This has repercussions for whether or not the frame reorientations $\hat{U}_R(s)$ in $\mathcal{A}_{\rm inv}$ 
(cf.~Eq.~\eqref{eq:gaugeinvalg}) survive as independent observables on $\mathcal{H}_{\rm phys}$ (respectively $\mathcal{H}_{\rm phys}'$): when $\hat{G}_S\in\mathcal{A}_S$ and $\hat{U}_S(s)$ are inner automorphisms (standard QRF setup), 
then $\hat{G}_S$ and $\hat{G}_R$ are not independent operators in $r(\mathcal{A}_{\rm inv})$ and so the frame reorientations are contained in (the representation of) the relational observables on $\mathcal{H}_{\rm phys}$. 
By contrast, when $\hat{G}_S\notin\mathcal{A}_S$ and $\hat{U}_S(s)$ are outer automorphisms (case of perturbative quantum gravity and QFT), then the frame reorientations remain independent within $r(\mathcal{A}_{\rm inv})$ and are not included in the relational observables.

We can even say more about the above when considering the reduced algebra \eqref{redalg}. Note that even when $R$ is ideal (and so $\Pi_{|R}=\mathds{1}_S$) and $\mathcal{A}_S$ von Neumann, so that $\mathcal{A}_{\rm inv}$ is isomorphic to the crossed product $\mathcal{A}_S\rtimes_{\hat{U}_S}\RR$, the intermediate expression $\Pi_{|R}\mathcal{A}_{S|R}\Pi_{|R}$ in Eq.~\eqref{redalg} 
is not unitarily equivalent to the crossed product algebra. Since $\mathcal{R}_R$ is unitary, this means that $r$ is not faithful for $\mathcal{A}_{\rm inv}$. Indeed, a standard `gauge-fixed' form of the crossed product is generated by $\hat{a}_S$ and bounded functions of $\hat{G}'-\hat{G}_S$ for some unbounded generator $\hat{G}'$ (e.g., see \cite{Chandrasekaran:2022cip,Jensen:2023yxy}), 
i.e.\ one of an ideal frame. Such an $\hat{G}'$ is missing from the right hand side in Eq.~\eqref{redalg}, which already tells us that an additional complementary ideal frame will be needed to render $r$ faithful. This is related to a puzzle discussed by CLPW in \cite{Chandrasekaran:2022cip}, and we will come back to this in  Ch.~\ref{ch:crossedProduct} 
as well as in Sect.~\ref{sect:vN} after introducing multiple QRFs.

\section{QRF transformations: changing to a different frame}
\label{sect:QRFchanges}

A core output of the recent wave of QRF research is the formulation of a quantum frame covariance of physical properties. This relies on transformations between different QRFs and their ``internal perspectives'' on the physics. The key difference to classical frame transformations is that one is now able to transform between reference frames that may be in relative superposition or entangled with other systems and this leads to interesting physical consequences.
Such transformations have appeared in somewhat different contexts and formulations \cite{Giacomini:2017zju,Vanrietvelde:2018dit,Vanrietvelde:2018pgb,Hohn:2011us,Hoehn:2019fsy,Hoehn:2020epv,Hoehn:2023ehz,delaHamette:2020dyi,AliAhmad:2021adn,delaHamette:2021oex,Castro-Ruiz:2019nnl,Castro-Ruiz:2021vnq,Giacomini:2021gei,Carette:2023wpz,Krumm:2020fws,Kabel:2024lzr}, but we will focus on
QRF transformations of the perspective-neutral approach \cite{Vanrietvelde:2018dit,Vanrietvelde:2018pgb,Hoehn:2019fsy,Hoehn:2020epv,Hoehn:2023ehz,AliAhmad:2021adn,delaHamette:2021oex,Castro-Ruiz:2019nnl,Giacomini:2021gei}. 
For our purposes, we restrict to the special case of QRF transformations associated to the translation group \cite{Hoehn:2019fsy,Hoehn:2020epv,Chataignier:2024eil} (with precursors \cite{Hohn:2011us,Hohn:2018iwn,Hohn:2018toe,Castro-Ruiz:2019nnl}) and refer to \cite{delaHamette:2021oex} for general symmetry groups.

The sought-after frame transformations are not related to the frame reorientations $\hat{U}_R(s)$. 
The latter change the orientation of the given QRF $R$, and thus the relation between the frame and evolving system. 
This is a physical transformation and changes the state in the physical Hilbert space. Instead, we would now like to change to a \emph{different} frame subsystem and ``jump into its new internal perspective''. 
This transformation will amount to a change of \emph{description} of any state in $\mathcal{H}_{\rm phys}$ (respectively $\mathcal{H}_{\rm phys}'$), but not a change of state itself. Indeed, it will take the form of a change of gauge.

To this end, we will assume additional structure in the system $S$, namely that it contains at least an additional frame subsystem. Thus, we replace $R\to R_1$ and $S\to SR_2$ and consider now 
\begin{equation}
    \label{2clockconstraint}
    \mathcal{H}_{\rm kin}=\mathcal{H}_{S}\otimes\mathcal{H}_{1}\otimes\mathcal{H}_2,\qquad\qquad \text{with} \qquad\qquad \hat{C}=\hat{G}_{S}+\hat{G}_{1}+\hat{G}_2,
\end{equation}
with all generators commuting and the two frames having arbitrary continuous but non-degenerate spectra;
henceforth simplifying the notation by writing just $i$ instead of $R_i$ in subscripts. 
The argument in App.~\ref{app_ginvalg} entails that we can write the gauge-invariant algebra
\begin{equation}
    \mathcal{A}_{\rm inv}:=\left(\mathcal{A}_S \otimes \mathcal{B}(\mathcal{H}_{1})\otimes\mathcal{B}(\mathcal{H}_{2})\right)^{C}
\end{equation} 
on $\mathcal{H}_{\rm kin}$ equivalently as being generated by relational observables and reorientations relative to either $R_1$ or $R_2$ (cf.~Eq.~\eqref{eq:gaugeinvalg})
\begin{equation}
    \label{eq:2clockAlgebra}
    \begin{split}
        \mathcal{A}_{\rm inv} &= \Big\langle O^{\rho}_{R_1}(\hat{a}_{S2}), \hat{U}_{1}(s)\,|\,\hat{a}_{S2} \in\mathcal{A}_S \otimes \mathcal{B}(\mathcal{H}_{2});\, s\in\mathbb{R}\Big\rangle \\
        &= \Big\langle O^{\rho}_{R_2}(\hat{a}_{S1}),\hat{U}_{2}(s)\,|\,\hat{a}_{S1} \in \mathcal{A}_S \otimes \mathcal{B}(\mathcal{H}_{1});\, s\in\mathbb{R}\Big\rangle,
    \end{split}
\end{equation}
where relational observables are defined as before in Eq.~\eqref{eq:relobs} but now also include the ones describing the two frames relative to one another. 
Again, when $\mathcal{A}_S$ is von Neumann, then so is $\mathcal{A}_{\rm inv}$, and when $\mathcal{A}_S$ is a Type $\rm{III}_1$ factor, then so is $\mathcal{A}_S \otimes \mathcal{B}(\mathcal{H}_i)$, $i=1,2$, 
in which case $\mathcal{A}_{\rm inv}$ is also a factor (cf.~App.~\ref{app_ginvalg}). In the special case of an ideal frame $R_1$, $\mathcal{A}_{\rm inv}$ is the crossed product of $\mathcal{A}_S \otimes \mathcal{B}(\mathcal{H}_{2})$ by the translation group. 

We begin again in RAQ language, before translating the observation into the language of co-invariants. The ``quantum coordinate map'' into the perspective of frame $R_2$ when it reads $\rho_1$ becomes 
\begin{equation}
    \label{R1}
    \mathcal{R}'_{1}(\rho_1)= \mathds{1}_S \otimes \bra{\rho_1}_1 \otimes \mathds{1}_2.
\end{equation} 
It is a unitary $\mathcal{R}'_1(\rho_1):\mathcal{H}'_{\rm phys}\to\mathcal{H}_{|1}$, where $\mathcal{H}_{|1}:=\Pi_{|1}\left(\mathcal{H}_{S}\otimes\mathcal{H}_2\right)\subseteq\mathcal{H}_{S}\otimes\mathcal{H}_2$ is the Hilbert space of $SR_2$ relative to frame $R_1$. 
It is the subspace of the kinematical Hilbert space factors $\mathcal{H}_S \otimes \mathcal{H}_{2}$ consistent with the constraint $\hat{C}$ and the corresponding projector is given via Eq.~\eqref{projS} 
\begin{equation}
    \label{pi1}
    \Pi_{|1}:=\Pi_{|R_1}=\int_\mathbb{R}\dd{s}\chi^*_1(s)\hat{U}_S(s)\otimes \hat{U}_2(s) = \int_{\sigma_1} \dd{\epsilon} \delta(\hat{G}_S + \hat{G}_2 + \epsilon),
\end{equation}
where $\chi_1(s)=\bra{s}0\rangle_1$. When $\sigma_1$ is just an interval $\sigma_1=[\epsilon_{\rm min}^1,\epsilon_{\rm max}^1]$, we have explicitly
\begin{equation}
    \Pi_{|1}=\Theta(\epsilon^1_{\rm max}+\hat{G}_S+\hat{G}_2)\Theta(-\epsilon^1_{\rm min}-\hat{G}_S-\hat{G}_2).
    \label{eq:reducedProjector}
\end{equation}
The reduction into $R_2$-perspective is defined analogously.

The transformation from the perspective of $R_1$ into that of $R_2$  is thus given by \cite{Hoehn:2019fsy}
\begin{eqnarray}
    \label{clockchange}
    V'_{1\to2}(\rho_1,\rho_2):=\mathcal{R}'_2(\rho_2)\circ\mathcal{R}_1'{}^\dag(\rho_1)=\int_\mathbb{R}\dd{s}\ket{s+\rho_1}_1\otimes\bra{\rho_2-s}_2\otimes \hat{U}_S(s).
\end{eqnarray}
It is clear that $\ket*{\psi_{|2}(\rho_2)}=V'_{1\to2}(\rho_1,\rho_2)\ket*{\psi_{|1}(\rho_1)}$, where $\ket*{\psi_{|i}(\rho_i)}=\mathcal{R}_i'(\rho_i)\Ket{\Psi'}$ is the state of $SR_j$ relative to $R_i$, $i\neq j$, which evolves in $\rho_i$ according to the Schr\"odinger equation with Hamiltonian $\hat{G}_S+\hat{G}_j$. 
The compositional form of the QRF change is reminiscent of how one changes between different coordinate systems on a manifold -- they are ``quantum coordinate changes'':
\begin{equation}
    \label{clockchangefig}
    \begin{tikzcd}[column sep=5em, row sep=3em]
        & \mathcal{H}'_\text{phys} \arrow[swap]{dl}{\mathcal{R}_1'(\rho_1)} \arrow{dr}{\mathcal{R}_2'(\rho_2)} & \\
        \mathcal{H}_{|1}=\Pi_{|1}\left(\mathcal{H}_{S}\otimes\mathcal{H}_2\right) \arrow[swap]{rr}{V_{1 \to 2}'(\rho_1,\rho_2) \,=\, \mathcal{R}'_2(\rho_2) \circ \mathcal{R}_{1}'{}^\dag(\rho_1)} & & \mathcal{H}_{|2}=\Pi_{|2}\left(\mathcal{H}_{S}\otimes\mathcal{H}_1\right)
    \end{tikzcd}
\end{equation}
In analogy to how a manifold is an intrinsic object independent of what coordinates we choose, we can likewise view $\mathcal{H}_\text{phys}'$ as an intrinsic state space encoding the internal physics independently of the choice of QRF. 
$\mathcal{H}_\text{phys}'$ (and similarly the algebra $\mathcal{B}(\mathcal{H}_{\rm phys}')$) is thus a QRF \textit{perspective-neutral} structure, encoding and linking all internal QRF perspectives. This provides this approach to QRF covariance with its name. 
It can be argued that this covariance structure constitutes a quantum extension of classical covariance structures akin to those underlying special covariance \cite[section II]{Hoehn:2023ehz} and \cite{delaHamette:2021oex}.

From the discussion in Sect.~\ref{sect:PW} it is clear that the same structure appears in co-invariant language, where the QRF transformations now read
\begin{equation}
    V_{1\to2}(\rho_1,\rho_2)=\mathcal{R}_2(\rho_2)\circ\mathcal{R}_1^\dag(\rho_1)\underset{\eqref{MR1}}{=}\mathcal{R}'_2(\rho_2)M^\dag\,\mathcal{R}_1^\dag(\rho_1)\underset{\eqref{MR2}}{=}V'_{1\to2}(\rho_1,\rho_2)
\end{equation}
and yield the same diagram as Eq.~\eqref{clockchangefig} with all primes dropped.

$V'_{1\to2}$  is a controlled, hence non-local unitary. This can also be seen by its action on observables, e.g.\ for $\hat{a}_S\in\mathcal{A}_S$, we have \cite{Hoehn:2019fsy}
\begin{equation}
    \label{wrongpersp}
    \begin{split}
        V'_{1\to2}(\rho_1,\rho_2)&\Pi_{|1}\left(\hat{a}_S \otimes \mathds{1}_2\right)\Pi_{|1}\left(V'_{1\to2}(\rho_1,\rho_2)\right)^\dag =\mathcal{R}'_2(\rho_2)\,{O}_{R_1}^{\rho_1}(\hat{a}_S \otimes \mathds{1}_2)\mathcal{R}'_2{}^\dag(\rho_2) \\
        &= \Pi_{|2}O_{R_1}^{\rho_1}(\hat{a}_S)=\Pi_{|2}\int_\mathbb{R}\dd{s}\hat{U}_{S1}(s)\left(\hat{a}_S \otimes \ket{\rho_1}\!\bra{\rho_1}_1  \right)\hat{U}_{S1}^\dag(s).
    \end{split}
\end{equation}
Note that $O_{R_1}^{\rho_1}(\hat{a}_S)$ commutes with $\Pi_{|2}$ as the latter is a function of $\hat{G}_1+\hat{G}_2$. Thus, when $R_1$ is ideal and so $\Pi_{|1}=\mathds{1}_{S2}$, a local system operator relative to $R_1$ transforms into a composite $SR_1$ operator relative to $R_2$. 
This is a reflection of subsystem relativity, which we will discuss in the next section, and which is at the heart of all QRF relative physical properties.
Thus, more generally
\begin{equation}
    \label{projalgeb}
    \mathcal{R}'_2(\rho_2)\mathcal{A}^C_{SR_1}\mathcal{R}_2'{}^\dag(\rho_2)=\Pi_{|2}\mathcal{A}^C_{SR_1}=\mathcal{R}_2(\rho_2)r(\mathcal{A}^C_{SR_1})\mathcal{R}_2^\dag(\rho_2)\,,
\end{equation}
where $\mathcal{A}^C_{SR_1}=\left(\mathcal{A}_S \otimes \mathcal{B}(\mathcal{H}_1)\otimes \mathds{1}_2\right)^C$ and an identity factor $\mathds{1}_2$ has been implicitly dropped in $\Pi_{|2}\mathcal{A}^C_{SR_1}$.

We noted above that the PW reduction map constitutes a gauge fixing. The QRF transformation therefore takes the form of a change of gauge. 
This does not mean, however, that a choice of frame is equivalent to a choice of gauge or that the QRF dependence of physical properties is a gauge artifact. 
Indeed, we saw above that there also exists an equivalent manifestly gauge-invariant manner to ``jump'' into a QRF perspective, namely to dress kinematical operators with the chosen frame. 
In Sect.~\ref{sect:subsystem relativity}, we will see that these lead to distinct gauge-invariant algebras\footnote{There also exists an equivalent gauge-invariant version of QRF transformations that acts on these algebras of observables and transforms them into one another \cite{Hoehn:2023ehz,delaHamette:2021oex} (see also \cite{Carrozza:2021gju,Goeller:2022rsx} for their formulation in classical gauge theory and gravity). 
This is a manifestation of a certain equivalence between gauge fixings and dressings. However, we will not be using this version of QRF transformations in this work and hence do not review them here.} and that a QRF transformation amounts to a change of tensor product structure on $\mathcal{H}_{\rm phys}$. 
Rather, the choice of QRF is a choice of convention to split the kinematical degrees of freedom into redundant and non-redundant ones. For a gauge fixing procedure this means a convention for {which} kinematical degrees of freedom one may fix, however, not yet \emph{how} to fix them; 
a choice of QRF thus corresponds to an entire family of possible gauge fixings but it is not a gauge itself. This is linked to our discussion above that the Schr\"odinger evolution is physical.

\section{Subsystem relativity}
\label{sect:subsystem relativity}

We started with an assumed tensor product structure (TPS) on the kinematical Hilbert space, $\mathcal{H}_{\rm kin}=\mathcal{H}_S \otimes \mathcal{H}_{1}\otimes\mathcal{H}_{2}$. 
Given that this is the space of states that are distinguishable relative to an external (possibly fictitious) frame, the TPS on it corresponds to an externally distinguishable subsystem structure. 
But our internal physics happens on the space $\mathcal{H}_{\rm phys}$ of internally distinguishable states, and as we have seen this is a distinct Hilbert space that in the present case is also not a subspace of $\mathcal{H}_{\rm kin}$; 
it thus does not inherit the kinematical TPS. We are now interested in an internally distinguishable subsystem structure and TPS on $\mathcal{H}_{\rm phys}$. 
Such a structure is crucial for defining a gauge-invariant notion of entanglement and entropies, but, as we will see, it depends on the choice of QRF and corresponds to its internal perspective \cite{Hoehn:2023ehz,AliAhmad:2021adn,delaHamette:2021oex,Castro-Ruiz:2021vnq}.

This can be seen in two equivalent ways \cite[section III]{Hoehn:2023ehz}. For later purpose, we will formulate everything here in the co-invariant language; 
from the preceding sections it is clear that all following statements take an equivalent form in RAQ language. Let us first consider the case that $R_1$ and $R_2$ are both ideal, so that $\Pi_{|1}$ and $\Pi_{|2}$ are each equal to the identity. 
Since the ``quantum coordinate maps'' are unitary, the diagram~\eqref{clockchangefig} tells us that each reduction map $\mathcal{R}_i(\rho_i)$, $i=1,2$, is nothing but a TPS on $\mathcal{H}_{\rm phys}$ and, because $V_{1\to2}$ is a non-local unitary, 
the change of frame amounts to a change of TPS on the physical Hilbert space. In other words, an \emph{ideal} internal QRF perspective is a TPS on $\mathcal{H}_{\rm phys}$. 
More precisely, a TPS on an abstract Hilbert space $\mathcal{H}$ is an equivalence class of unitaries, $\hat{U}:\mathcal{H}\to\bigotimes_\alpha\mathcal{H}_{\alpha}$, such that $\hat{U}_1\sim \hat{U}_2$ if $\hat{U}_2\hat{U}_1^{-1}$ is a product of local unitaries $\otimes_\alpha \hat{U}_\alpha$ 
(and possibly permutations of subsystem factors). Since $\mathcal{R}_i(\rho_i+s)=\left(\hat{U}_S(s) \otimes \hat{U}_j(s)\right)\mathcal{R}_i(\rho_i)$ via the equivalence of reorientations and subsystem evolution on $\mathcal{H}_{\rm phys}$, we have that $\mathcal{R}_i(\rho_i)$ defines the same equivalence class (and so TPS on $\mathcal{H}_{\rm phys}$) for all $\rho_i\in\mathbb{R}$. 
Hence, the TPS depends only on the choice of QRF but not on its orientation to which we might gauge fix.

Suppose now that $R_1$ and $R_2$ are non-ideal with $\sigma_i:=\sigma_{R_i}=[\epsilon_{\rm min}^i,\epsilon_{\rm max}^i]$, so $\Pi_i\neq \mathds{1}_{Sj}$. We show in App.~\ref{app_non-idealclockTPS} that the reduced Hilbert space in $R_1$-perspective of diagram \eqref{clockchangefig} admits the following decomposition
\begin{equation}
    \label{non-idealdecompeq}
    \mathcal{H}_{|1}=\mathcal{H}_{S2}^-\oplus\left(\Pi_S(\mathcal{H}_S) \otimes \mathcal{H}_{2}\right)\oplus\mathcal{H}_{S2}^+,
\end{equation}
where $\Pi_S$ is the projector onto the subspace of $\mathcal{H}_S$ spanned by eigenstates with $-\epsilon_{\rm max}^1-\epsilon_{\rm min}^2\leq \epsilon_S\leq-\epsilon_{\rm min}^1-\epsilon^2_{\rm max}$ and $\mathcal{H}^\pm_{S2}$ are direct sums/integrals of tensor products between $S$ and $R_2$ subspaces when $\sigma_S:=\rm{Spec}(\hat{G}_S)$ is discrete/continuous. 
That is, for non-ideal frames $\mathcal{R}_i(\rho_i)$ defines instead a direct sum/integral of TPSs on $\mathcal{H}_{\rm phys}$ and the frame change amounts to a change of such a direct sum/integral of TPSs.

Second, the QRF relativity of the internal subsystem structure can also be seen at the gauge-invariant, algebraic level.  To this end, we can ask which system observables can be measured relative to both frames if each frame has no operational access to the other frame degrees of freedom. 
These reside in the intersection of the two gauge-invariant kinematical subalgebras, describing $S$ and the frame $R_1$ or $R_2$, respectively,
\begin{equation}
    \label{subalgebras}
    \begin{split}
        \mathcal{A}_{SR_1}^{C} &:=\left(\mathcal{A}_S\otimes\mathcal{B}(\mathcal{H}_{1})\otimes \mathds{1}_{2}\right)^{C} = \Big\langle O^{\rho}_{R_1}(\hat{a}_S), \hat{U}_{1}(s) \,|\,\hat{a}_S \in\mathcal{A}_S;\, s\in\mathbb{R}\Big\rangle, \\
        \mathcal{A}_{SR_2}^{C} &:=\left(\mathcal{A}_S \otimes \mathds{1}_{1}\otimes\mathcal{B}(\mathcal{H}_{2})\right)^{C} = \Big\langle O^{\rho}_{R_2}(\hat{a}_S), \hat{U}_{2}(s)\,|\,\hat{a}_S \in\mathcal{A}_S;\, s\in\mathbb{R}\Big\rangle 
    \end{split}
\end{equation}
We have, using that $\mathcal{A}^{C}=\mathcal{A}\cap\big\langle \hat{C}\big\rangle'$, where $\big\langle \hat{C}\big\rangle'\subset\mathcal{B}(\mathcal{H}_{\rm kin})$ denotes the commutant of (bounded functions of) the constraint,
\begin{equation}
    \label{eq:alginter}
   \mathcal{A}_{SR_1}^{C} \cap\mathcal{A}_{SR_2}^{C}=\left(\mathcal{A}_{SR_1}\cap\mathcal{A}_{SR_2}\right)^{C}= \mathcal{A}_S^{C}.
\end{equation}
Thus, the algebra of observables accessible to both frames is equal to the algebra of gauge-invariant observables that are \emph{internal} to the system. 
The intuition behind this is simple \cite{Hoehn:2023ehz}: $\mathcal{A}_{SR_1}^{C}$ does not contain reorientations of $R_2$ but commutes with them and vice versa with $R_1$ and $R_2$ interchanged. 
Hence, observables in the intersection must commute with reorientations of both frames but cannot include reorientations of either. This means that the intersection is given by relational observables such that $\hat{a}_S$ in Eq.~\eqref{eq:relobs} 
already commutes with $\hat{G}_S$ and so $O_{R_i}^{\rho_i}(\hat{a}_S\otimes \mathds{1}_j)= \hat{a}_S\otimes \mathds{1}_{1}\otimes \mathds{1}_{2}$, $i=1,2$, $i\neq j$. These are also the only observables that are purely $S$-local relative to both frames \cite{Hoehn:2023ehz}.

\begin{figure}[h!]
    \centering
    \begin{subfigure}[b]{0.45\textwidth}
        \centering
        \includegraphics[width=\textwidth]{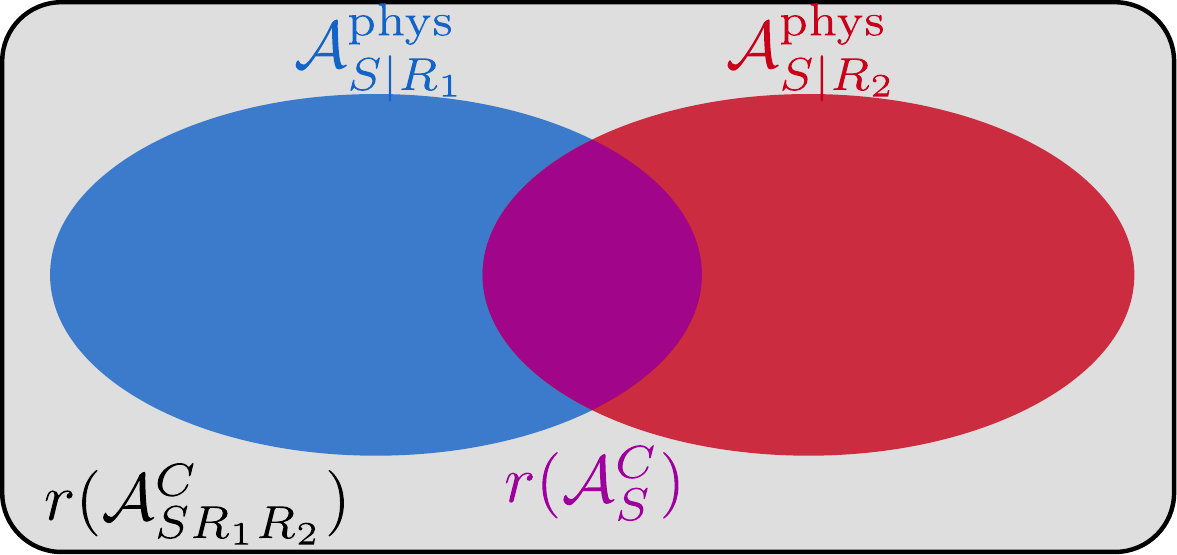}
        \subcaption{}
        \label{fig:subsystemRel}
    \end{subfigure}
    \hfill
    \begin{subfigure}[b]{0.45\textwidth}
        \centering
        \includegraphics[width=\textwidth]{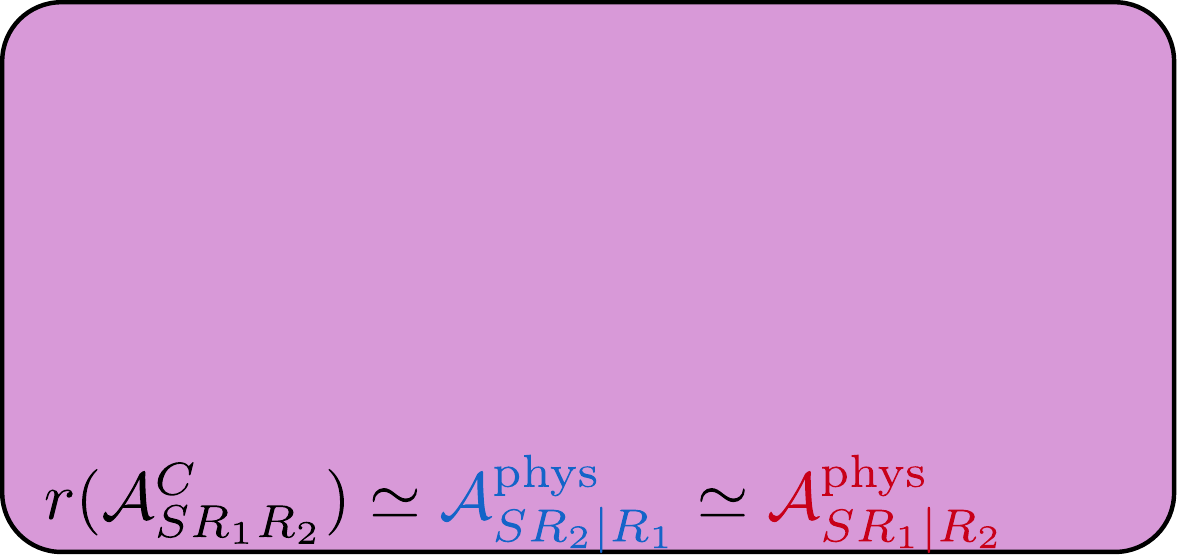}
        \subcaption{}
        \label{fig:fullPatch}
    \end{subfigure}
    \caption[Subsystem relativity for two frames: strong vs weak subsystem relativity]{\textbf{(a)} When only the system is described relationally, hence one does not have access to the other frame, we end up with two distinct algebras of observables. This is the origin of frame-dependent effects within the framework of QRFs --  strong subsystem relativity;
    \textbf{(b)} When all degrees of freedom are described relationally, we obtain different yet equivalent decompositions of the full gauge-invariant algebra -- weak subsystem relativity; 
    }
\end{figure}

The two subalgebras in Eq.~\eqref{subalgebras} are thus distinct, and this carries over to its representations on the physical Hilbert space, i.e.~
\begin{equation}
    r(\mathcal{A}_{SR_1}^{C}) \neq r(\mathcal{A}_{SR_2}^{C}),
\end{equation}
and\footnote{Here, $\vee$ is the `join' of von Neumann algebras, defined such that $\mathcal{A}_1\vee\mathcal{A}_2$ 
is the smallest von Neumann algebra containing both $\mathcal{A}_1$ and $\mathcal{A}_2$. One can show that $\mathcal{A}_1\vee\mathcal{A}_2 = (\mathcal{A}_1'\cap\mathcal{A}_2')'$.}
\begin{subequations}
    \begin{align}
        \label{physoverlap}
        r(\mathcal{A}_{S(R_1\cap R_2)}^C) &= r(\mathcal{A}_{SR_1}^{C})\cap r(\mathcal{A}_{SR_2}^{C})=r(\mathcal{A}_S^{C}), \\
        r(\mathcal{A}_{S(R_1\cup R_2)}^C) &= r(\mathcal{A}_{SR_1}^C) \vee r(\mathcal{A}_{SR_2}^C),
    \end{align}
\end{subequations}
These observation manifest into the notion of \emph{strong subsystem relativity}, see Fig.~\ref{fig:subsystemRel}. 
Each set describes different sets of physical degrees of freedom.

This differs from decomposing the full gauge-invariant algebra in different ways into chosem frame and complementary subsystem to be described relationally to it \eqref{eq:2clockAlgebra}.
This follows from using the isomorphism \eqref{redalg}
\begin{equation}
    r(\mathcal{A}^C_{SR_1R_2}) \simeq \mathcal{A}^\mathrm{phys}_{S R_2 | R_1} = \mathcal{R}_1(\rho_1) r(\mathcal{A}^C_{SR_1R_2})\mathcal{R}^\dagger_1(\rho_1),
\end{equation} 
followed by the QRF transformation \eqref{clockchange}, then 
\begin{equation}
    \mathcal{A}^\mathrm{phys}_{S R_2 | R_1} \simeq \mathcal{A}^\mathrm{phys}_{S R_1 | R_2} = V_{1 \to 2}(\rho_1,\rho_2) \mathcal{A}^\mathrm{phys}_{S R_2 | R_1} V^\dagger_{1 \to 2}(\rho_1,\rho_2).
\end{equation}
The result is a \textit{weak} form of subsystem relativity, see Fig.~\ref{fig:fullPatch}. Indeed, moving between the perspectives of different frames contained in $r(\mathcal{A}^C_{SR_1R_2})$ is just a 
change in description of the same physical subsystem. In line with this, the QRF transformation can be viewed as a unitary change of gauge. 
This does not mean, however, that the choice of QRF is equivalent to a choice of gauge; rather it is a convention of how to split 
kinematical degrees of freedom into redundant and non-redundant ones.

An extreme example of how distinct the algebras in the strong form can be is provided when $\mathcal{A}_S$ is a type $\rm{III}_1$ von Neumann algebra associated to a subregion $\mathcal{U}$ and $\hat{H}_S$ is a modular Hamiltonian for it with an ergodic action, a situation that will appear in perturbative quantum gravity (e.g.\ in de Sitter space \cite{Chandrasekaran:2022cip,Chen:2024rpx}) in  Ch.~\ref{ch:crossedProduct}. 
Then the only $S$ observables that commute with the constraint are $c$-numbers. In other words, in that case, the two clock frames $C_i$ do not share \emph{any} common QFT observables and we have
\begin{equation}
    \label{trivial}
    \mathcal{A}_{SC_1}^{H} \cap\mathcal{A}_{SC_2}^{H}=\CC \mathds{1}_{S12},
\end{equation}
Thus, in that case, distinct sets of clocks do not share \emph{any} degrees of freedom whatsoever. This is relevant because two observers in $\mathcal{U}$ with distinct clocks $C_1,C_2$  
therefore describe the QFT degrees of freedom in their subregion by \emph{distinct} physical subsystems that overlap trivially.

Moreover, there will in any state be fundamental correlations between the degrees of freedom measured by the two QRFs: note that $[\mathcal{A}_{SR_1}^C,\mathcal{A}_{SR_2}^C]\neq0$ because the dressed $S$ operators in one algebra do not commute with the dressed $S$ operators in the other. 
Hence, even in the extreme case that the algebras overlap trivially -- as they sometimes do in QFT, Eq.~\eqref{trivial} -- the two gauge-invariant algebras describing $S$ relative to the two frames do not define independent subsystems and acting with operators from one algebra will affect the outcomes of measurements from the other. 

Nevertheless, the two subalgebras \eqref{subalgebras} are isomorphic when $R_1$ and $R_2$ have identical spectra. For example, when both frames are ideal, both algebras are isomorphic to the crossed product $\mathcal{A}_S\rtimes_{\hat{U}_S}\mathbb{R}$ and hence also isomorphic to one another. 
However, they are not isomorphic more generally. As noted in Sect.~\ref{sect:obsred}, when the frame is ideal, relational observables constitute a homomorphism from the system algebra $\mathcal{A}_S$ into $\mathcal{A}_{\rm inv}$, while this is not true when the frame is non-ideal. 
Thus, for instance, when $R_1$ is ideal but $R_2$ is not, the two subalgebras are not isomorphic.\footnote{In Sect.~\ref{sect:relativitySources} of the next chapter, we will discuss more possibilities in which these algebras can differ.}

It is in particular somewhat simpler to see that $r(\mathcal{A}_{SR_1}^{C})$ and $r(\mathcal{A}_{SR_2}^{C})$ are isomorphic only when $R_1$ and $R_2$ have identical spectra.
Owing to the unitarity of $\mathcal{R}_i$, the relation in Eq.~\eqref{redalg} applied to this case tells us that
\begin{equation}
    \label{eq263}
    r(\mathcal{A}_{SR_i}^{C} )\simeq \mathcal{A}^\mathrm{phys}_{S|i} \equiv \Pi_{|i}\mathcal{A}_{S|i}\Pi_{|i}, \quad i=1,2,
\end{equation}
where $\mathcal{A}_{S|i}$ is generated by $\hat{a}_S\in\mathcal{A}_S$ and $\hat{U}_{Sj}(t)$ with  $j\neq i$. Since $\mathcal{A}_{S|1}$ and $\mathcal{A}_{S|2}$ are isomorphic and $\Pi_{|i}\in\mathcal{A}_{S|i}$, we have that the physical representations $r(\mathcal{A}_{SR_1}^{C} )$ and 
$r(\mathcal{A}_{SR_2}^{C})$ are isomorphic only provided the projectors $\Pi_{|1}$ and $\Pi_{|2}$ are identical functions of $\hat{G}_S+\hat{G}_2$ and $\hat{G}_S+\hat{G}_1$, respectively. Otherwise, 
suppose $\Pi_{|1}=f(\hat{G}_S+\hat{G}_2)$ and $\Pi_{|2}=g(\hat{G}_S+\hat{G}_1)$ for $f,g$ distinct. Then the projector $\mathds{1} -f\in\mathcal{A}_{S|i}$ maps to zero in one representation but not the other, i.e.\ $\Pi_{|1}(\mathds{1}_{S2}-f(\hat{G}_S+\hat{G}_2))\Pi_{|1}=0$, but $\Pi_{|2}(\mathds{1}_{S1}-f(\hat{G}_S+\hat{G}_1))\Pi_{|2}\neq0$. 
By Eq.~\eqref{pi1} this means that the spectra of $R_1,R_2$ coincide. Thus, the system will appear differently relative to a fuzzy frame than it does to a sharp one.

In the special case when the frame $R_j$ is ideal and $\mathcal{A}_S=\mathcal{B}(\mathcal{H}_S)$ is the full system algebra (hence a Type $\rm{I}$ factor), we have $r(\mathcal{A}_{SR_1R_2}^C)=\mathcal{A}^\mathrm{rel}_{i|j}\vee\mathcal{A}^\mathrm{rel}_{S|j}$\footnote{$\mathcal{A}_1\vee\mathcal{A}_2$ denotes the smallest algebra containing both $\mathcal{A}_1$ and $\mathcal{A}_2$.} 
with $[\mathcal{A}^\mathrm{rel}_{i|j},\mathcal{A}^\mathrm{rel}_{S|j}]=0$, for either $j=1$ or $j=2$ and $i\neq j$, where $\mathcal{A}^\mathrm{rel}_{i|j}=\big\langle\mathcal{O}_{R_j}^{\rho_j}(\hat{a}_i)\,|\,\hat{a}_i\in \mathcal{B}(\mathcal{H}_i)\big\rangle$ is the algebra of relational observables on the physical Hilbert space describing $R_i$ relative to $R_j$, 
and similarly $\mathcal{A}^\mathrm{rel}_{S|j}=\big\langle\mathcal{O}_{R_j}^{\rho_j}(\hat{a}_S)\,|\,\hat{a}_S\in \mathcal{A}_S \big\rangle$ is the algebra of relational observables on $\mathcal{H}_{\rm phys}$ describing $S$ relative to $R_j$. 
In this case, $\mathcal{A}^\mathrm{rel}_{i|j}$ and $\mathcal{A}^\mathrm{rel}_{S|j}$ induce the TPS $\mathcal{R}_j(\tau)$ associated with $R_j$ on $\mathcal{H}_{\rm phys}$ (e.g., see \cite{Hoehn:2023ehz} for the finite-dimensional case). 
When $R_j$ is non-ideal, then $\mathcal{A}^\mathrm{rel}_{i|j}$ and $\mathcal{A}^\mathrm{rel}_{S|j}$ do not close as algebras\footnote{For $\mathcal{A}^\mathrm{rel}_{S|j}$ this can be seen from Eq.~\eqref{eq263}, by noting that $\Pi_{|j}\mathcal{A}_S\Pi_{|j}$ is not closed under products because $\Pi_{|j}\notin\mathcal{A}_S$.} 
and typically do not commute \cite{AliAhmad:2021adn}.

To summarise, 
an internal QRF perspective $\mathcal{R}_i(\rho)$ is nothing but a tensor product structure (or direct sum thereof) on 
the physical Hilbert space $\mathcal{H}_{\rm phys}$, i.e.\ a \emph{physical} definition of a subsystem decomposition. 
The non-local QRF transformation~\eqref{clockchange} thus is a change of TPS on $\mathcal{H}_{\rm phys}$ and this means that different 
QRFs decompose the global system, as well as its subsystem $r(\mathcal{A}_{SR_i}^C)$, in different ways into further subsystems. 

The fact that different QRFs associate different gauge-invariant subalgebras and Hilbert space tensor factors with the same (kinematical) system $S$ means that the notions of 
subsystem and subsystem locality depend on the choice of QRF and with it essentially all physical properties that derive from a subsystem partition.
For example, in quantum mechanics it was shown that not only entanglement and superpositions (originally observed in \cite{Giacomini:2017zju}), but also entropies, interactions, and thermodynamical properties depend on the choice of QRF \cite{Hoehn:2023ehz}; 
in particular, subsystem  thermality and temperature are affected by QRF changes in a way that is independent of classical frame changes in quantum field theory, which lead to phenomena such as the Unruh effect. 
Subsystem relativity can further be understood as a generalisation of the relativity of simultaneity in special relativity \cite{Hoehn:2023ehz}; much like the latter explains the \emph{a priori} counter-intuitive phenomena of special relativity, 
so too is subsystem relativity the source of the novel QRF-dependent physics. Our observation in  Ch.~\ref{ch:crossedProduct} that entanglement entropy associated with gravitational subregions is observer dependent is a manifestation and (perturbative) quantum gravity extension of this.

\section{Kinematical vs.\ physical von Neumanness}
\label{sect:vN}

Let us assume again that $\mathcal{A}_S$ is a von Neumann algebra. We noted before that then so are both $\mathcal{A}_{SR_i}^C$, $i=1,2$, and $\mathcal{A}_{SR_1R_2}^C$. This statement refers to the gauge-invariant kinematical level, i.e.\ 
the closure\footnote{Thanks to the bicommutant theorem, this can be any of the bicommutant, weak or strong closure.} of the algebra is defined in terms of the structure of $\mathcal{H}_{\rm kin}$. 
What about the representations of these algebras on the physical Hilbert space $\mathcal{H}_{\rm phys}$, which is not a subspace of $\mathcal{H}_{\rm kin}$ and so closure will be defined differently? 
To answer this question, we will here again invoke the setting of co-invariants for later purpose, but it is clear that the conclusions are equivalent in RAQ language. We will now argue that, while $r(\mathcal{A}_{SR_i}^C)$ remains a von Neumann algebra, 
this is not {necessarily} true for $r(\mathcal{A}_{SR_1R_2}^C)$ when $\mathcal{A}_S$ is a Type $\rm{III}_1$ factor. In other words, for the physical von Neumanness of the observable algebras under consideration it is crucial that there 
is a (kinematically) complementary frame on which this algebra has trivial support. Indeed, in  Ch.~\ref{ch:crossedProduct} the system $S$ will contain many more frames.

To see that $r(\mathcal{A}_{SR_1}^C)$ (and similarly $r(\mathcal{A}_{SR_2}^C)$) remains von Neumann, we can invoke \eqref{projalgeb} which entails that reduction into the complementary frame $R_2$'s perspective gives
\begin{equation}
    \label{wrong2}
    \mathcal{R}_2(\rho_2)\,r(\mathcal{A}_{SR_1}^C)\mathcal{R}^\dag_2(\rho_2)=\Pi_{|2}\mathcal{A}_{SR_1}^C
\end{equation}
with $\Pi_{|2}$ and $\mathcal{A}_{SR_1}^C$ commuting. Note that $\Pi_{|2}$ is only contained in $\mathcal{A}_{SR_1}^C$ when $\hat{G}_S$ generates inner automorphisms of it; otherwise $\Pi_{|2}\mathcal{A}_{SR_1}^C$ is not a subalgebra of $\mathcal{A}_{SR_1}^C$. 
However, the right hand side is clearly a subalgebra of $\mathcal{B}(\mathcal{H}_{|2})$ and since this constitutes a $*$-homomorphism $\pi:\mathcal{A}_{SR_1}^C\to\mathcal{B}(\mathcal{H}_{|2})$ it is a representation of $\mathcal{A}_{SR_1}^C$ on $\mathcal{H}_{|2}$. 
$\mathcal{R}_2$ is unitary and so our physical representation is isomorphic to it, $r(\mathcal{A}_{SR_1}^C)\simeq\Pi_{|2}\mathcal{A}_{SR_1}^C$. But we also have that $\Pi_{|2}\mathcal{A}_{SR_1}^C$ is (ultra-)weakly closed in $\mathcal{B}(\mathcal{H}_{|2})$.\footnote{Let $a_i\in\mathcal{A}\subset\mathcal{B}(\mathcal{H})$ be a net of operators. 
It converges weakly to the limit operator $a\in\mathcal{B}(\mathcal{H})$ if the matrix elements $\bra{\phi}a_i\ket{\psi}\to\bra{\phi}a\ket{\psi}$ converge for all $\phi\in\mathcal{H}^*$ and $\psi\in\mathcal{H}$. 
$\mathcal{A}$ is weakly closed in $\mathcal{B}(\mathcal{H})$ if it contains the limit operator of every net of operators in $\mathcal{A}$ that converges in $\mathcal{B}(\mathcal{H})$. 
It is ultraweakly closed if tensoring in an identity factor $\mathcal{A}\to\mathcal{A}\otimes\mathds{1}$ on an additional infinite dimensional (separable) Hilbert space does not change these convergence and closure properties.} 
Indeed, since $\mathcal{A}_{SR_1}^C$ is a von Neumann algebra, it is (ultra-)weakly closed on $\mathcal{H}_S\otimes\mathcal{H}_1$, as well as on any subspace that it leaves invariant, like $\mathcal{H}_{|2}=\Pi_{|2}\left(\mathcal{H}_S\otimes\mathcal{H}_1\right) $. Hence, $\Pi_{|2}\mathcal{A}_{SR_1}^C$ is a von Neumann algebra and therefore also $r(\mathcal{A}_{SR_1}^C)$.

We conclude that $r$ is an ultraweakly continuous representation of $\mathcal{A}_{SR_1}^C$ (and similarly $\mathcal{A}_{SR_2}^C$) on the physical Hilbert space. The projector $\Pi_{|2}$ on the right hand side of Eq.~\eqref{wrong2} might at first suggest that this representation may not 
be faithful\footnote{The representation is faithful when its kernel is $\{0\}$.} when $R_2$ is non-ideal, so that the projector is non-trivial. However, it turns out that every non-trivial ultraweakly continuous representation of a von Neumann \emph{factor} is faithful \cite[Lecture 22, Proposition 3]{LurievNalgebras}. 

In  Ch.~\ref{ch:crossedProduct}, we shall be interested in the case when $\mathcal{A}_S$ is a Type $\rm{III}_1$ von Neumann factor, associated with the quantum field and graviton observables inside a gravitational subregion, and when $\hat{H}_S$ generates modular flow. 
We noted before that in this case both $\mathcal{A}_{SC_i}^H$, $i=1,2$, are Type $\rm{II}$ factors. Thus, the physical representation $r(\mathcal{A}_{SC_1}^H)$ (and similarly $r(\mathcal{A}_{SC_2}^H)$) is faithful regardless of whether the complementary clock is ideal or non-ideal, and in particular it remains a factor.

Let us now explain why the physical representation $r$ of $\mathcal{A}_{SR_1R_2}^C$ fails to be von Neumann when $\hat{G}_S$ acts ergodically on $\mathcal{A}_S$ and its commutant $\mathcal{A}_S'$ on $\mathcal{H}_S$ (as for the Type $\rm{III}_1$ static patch algebras in de Sitter space \cite{Chandrasekaran:2022cip,Chen:2024rpx}).  
The full commutant $(\mathcal{A}_{SR_1R_2}^C)'$ in $\mathcal{B}(\mathcal{H}_{\rm kin})$ is generated by $a'\in\mathcal{A}_S'$ and bounded functions of the constraint $\hat{C}$. Only the latter are gauge invariant because the ergodic action of $\hat{G}_S$ means that only $c$-numbers from $\mathcal{A}_S'$ commute with the constraint. 
The physical representation $r$ of the gauge-invariant component\footnote{By this we mean $(\mathcal{A}_{SR_1R_2}^C)'\wedge\mathcal{B}(\mathcal{H}_{\rm kin})^C$, the largest gauge invariant algebra whose elements are in both $(\mathcal{A}_{SR_1R_2}^C)'$ and $\mathcal{B}(\mathcal{H}_{\rm kin})^C$} of $(\mathcal{A}_{SR_1R_2}^C)'$ thus coincides with the identity factor $\CC\mathds{1}$.  
The double commutant on the physical Hilbert space then returns the full Type $\rm{I}$ factor $r(\mathcal{A}_{SR_1R_2}^C)''=\mathcal{B}(\mathcal{H}_{\rm phys})$. That is, $r(\mathcal{A}_{SR_1R_2}^C)\subsetneq r(\mathcal{A}_{SR_1R_2}^C)''$ is not closed under the bicommutant and therefore not a von Neumann algebra.

This observation links with challenges exhibited by CLPW in \cite[section 4.3]{Chandrasekaran:2022cip} when discussing a single observer with a clock in de Sitter space. We will return to this topic in Sect.~\ref{subsec: need for complementary frame} of the next chapter.

\section{Degenerate quantum reference frames}
\label{sect:degQRF}

So far, we have been dealing with frames whose generator in the constraint is non-degenerate. 
Let us now generalise Sect.~\ref{sect:trinity} to the case where the generators have degenerate spectra, following some of the discussion in \cite{Hoehn:2020epv}. 
The case that is of most physical importance is when $\hat{H}_C \propto \hat{p}_C^2$ as it arises for free particles or in relativistic dispersion relations for Hamiltonian constraints, but for now we will take the degeneracy to be more general.

\subsection{Covariant POVMs for degenerate frames}
\label{sect:degpovm}

Let us summarise the necessary modifications of Sect.~\ref{sect:POVMs} when $\hat{G}_R$ has a degenerate continuous spectrum, but the degeneracy does not depend on the eigenvalue (except possibly for a set of measure zero). 
Orientation states \eqref{eq:orientationStates} now read
\begin{equation}
    \label{eq:degclockstate}
    \ket{\rho,\lambda}:=\frac{1}{\sqrt{2\pi  }}\int_{\sigma_R}\dd{\epsilon}e^{ig(\epsilon)}e^{-i\rho \epsilon }\ket{\epsilon,\lambda},
\end{equation}
where $\lambda$ labels the degeneracy sectors. Since these sectors are orthogonal, we further have
\begin{eqnarray}
    \braket{\rho,\lambda}{\rho',\lambda'}=\delta_{\lambda\lambda'}\chi(\rho-\rho'),
\end{eqnarray}
where $\chi(\rho-\rho')$ is the overlap distribution in Eq.~\eqref{eq:fuzzy}. Clearly, per $\lambda$-sector, all the previous properties apply and the orientation states give rise to a covariant frame POVM per $\lambda$-sector. 
In particular, the normalisation takes the form
\begin{eqnarray}
    \int_\mathbb{R}\dd{\rho}\ket{\rho,\lambda}\!\bra{\rho,\lambda}=\Pi_\lambda\,,
\end{eqnarray}
with $\Pi_\lambda$ the projector onto the $\lambda$-degeneracy sector of $\mathcal{H}_R$ and $\sum_\lambda\Pi_\lambda=\mathds{1}_R$. A covariant frame POVM for the full Hilbert space $\mathcal{H}_R$ is thus obtained by summing over the degeneracy sectors. \\
\indent A relevant example is a clock Hamiltonian of the form $\hat{H}_C=s\hat{p}^2/2m$ with $s=\pm1$, as they appear in many relativistic and non-relativistic examples. Its spectrum $\sigma_C=s[0,\infty)$ is doubly degenerate, except for its zero eigenvalue, 
and clock states can be written as \cite{Hoehn:2020epv,Braunstein:1995jb}
\begin{eqnarray}
    \ket{t,\lambda}= \frac{1}{\sqrt{2\pi  }}\int_\mathbb{R}\dd{p}\sqrt{|p|}\Theta(-\lambda p)e^{ig(p)}e^{-itsp^2/2m }\ket{p},
\end{eqnarray}
where $\lambda=\pm1$ labels positive and negative frequency (or left and right moving) sectors. 
We have $\Pi_\pm=\Theta(\mp p)$ and, since $\ket{t,\lambda}$ has zero support on $p=0$, also $\Pi_\pm\ket{t,\mp}=0$. 
It can be shown \cite{holevoProbabilisticStatisticalAspects1982,Hoehn:2020epv,Busch1994} that the first moment operator of the corresponding POVM is a symmetric quantisation of the classically conjugate time variable $\hat{T}=s\frac{m\hat{q}}{2\hat{p}}$,  which thus is monotonic along the flow generated by $\hat{H}_C$ regardless of the frequency sector, i.e. 
\begin{eqnarray}
    \hat{T}^{(1)}=\sum_{\lambda=\pm1} \hat{T}^{(1)}_\lambda=\sum_{\lambda=\pm1}\int_\mathbb{R}\dd{t}t\ket{t,\lambda}\!\bra{t,\lambda}=s\frac{m}{4}\left(\hat{q}\hat{p}^{-1}+\hat{p}^{-1}\hat{q}\right).
\end{eqnarray}

\subsection{Decomposition of Hilbert spaces and observable algebras}
\label{sect:degclock2}

Let us analyse the equivalent of sections \ref{sect:physH} and \ref{sect:physH} for the case when the frame spectrum is degenerate in an eigenvalue-independent way (except possibly for a set of measure zero). 
This discussion will somewhat generalise the one in \cite{Hoehn:2020epv}, which was restricted to quadratic generators. 
From the above, we know that if frame $R$ has degenerate spectrum, then its Hilbert space can be decomposed into a direct sum over the degeneracy sectors labeled by $\lambda$
\begin{equation}
    \label{eq:degClockHilbertspace}
    \mathcal{H}_R = \bigoplus_{\lambda} \mathcal{H}^\lambda_R,
\end{equation}
where each single $\mathcal{H}^\lambda_R$ is a copy of $L^2(\sigma_R)$. This means that the total kinematical Hilbert space decomposes as (where we collect all remaining degrees of freedom in a single system $S$)
\begin{equation}
    \label{eq:kinematicalDeg}
    \mathcal{H}_{\text{kin}} = \mathcal{H}_S\otimes \bigoplus_\lambda \mathcal{H}_R^{\lambda}.
\end{equation}
Alternatively, we can write the frame Hilbert spaces as 
\begin{equation}
    \label{eq:degClockH}
    \mathcal{H}_R = L^2(\sigma_R) \otimes \mathbb{C}^{m},
\end{equation}
where $m$ is the number of degeneracy sectors, i.e.\ the multiplicity. The first tensor factor above gives the eigenvalue wavefunction, while the latter accounts for the different sectors. 
We then have
\begin{equation}
    \mathcal{H}_{\text{kin}} = \mathcal{H}_S\otimes L^2(\sigma_R) \otimes \mathbb{C}^{m}.
\end{equation}
The factor $\mathbb{C}^{m}$ may be viewed as a Hilbert space for a set of internal degrees of freedom of frame $R$.

The decomposition \eqref{eq:kinematicalDeg} carries over to the physical Hilbert space \cite{Hoehn:2020epv} as well 
\begin{equation}
    \label{hphysdecomp}
    \mathcal{H}_{\rm phys}=\bigoplus_\lambda\mathcal{H}_\lambda.
\end{equation}
One can see this by defining the charge operator $\hat{Q}:=\sum_\lambda c_\lambda\Pi_\lambda\in\mathcal{A}_{\rm inv}$ for some $c_\lambda\in\mathbb{R}$ with $c_\lambda\neq c_{\lambda'}$, whose eigenspace with eigenvalue $c_\lambda$ corresponds to the $\lambda$-degeneracy sector.
Then one observes that $\Pi_\lambda$ and the  charge $\hat{Q}$ commute with $\hat{C}$, leading to the decomposition.

As for the algebra, on the kinematical Hilbert space we have the following algebra of observables prior to imposing gauge-invariance
\begin{equation}
    \mathcal{A}_{SR} = \mathcal{A}_S\otimes \mathcal{B}(L^2(\sigma_R))\otimes \mathcal{B}(\mathbb{C}^{m}).
\end{equation}
Compared to the non-degenerate case, we now also have access to operators which swap between the different degeneracy sectors of the frames. These are contained in the tensor factor $\mathcal{B}(\mathbb{C}^{m})$. 
The gauge-invariant subalgebra may then be written as (rearranging tensor factors for convenience)
\begin{equation}
    \label{eq:AinvDegenerate}
    \mathcal{A}_\text{inv} = \Big(\mathcal{A}_S\otimes  \mathcal{B}(L^2(\sigma_R)) \Big)^C \otimes  \mathcal{B}(\mathbb{C}^{m}).
\end{equation}
The first factor is equivalent to the algebra in the non-degenerate case, consisting of the relational observables $O_{R}^\rho(\hat{a}_S)$ \eqref{eq:relobs} and frame reorientations $\hat{U}_R(s)$, 
while the latter factor is just a matrix algebra and encodes the sector dependency. Thus, when $\mathcal{A}_S$ is von Neumann, then so is $\mathcal{A}_{\rm inv}$; the latter will again be a Type $\rm{II}$ factor when $\mathcal{A}_S$ is a Type $\rm{III}_{1}$ factor and $\hat{H}_S$ a modular Hamiltonian.
The factorisation in a factor which represents the non-degenerate case and a factor containing the sector-swapping operators remains true on the physical Hilbert space after applying 
the physical representation $r(.)$
\begin{equation}
    \mathcal{A}_{\rm phys}=\mathcal{A}_{\rm phys}^{\rm nd}\otimes\mathcal{B}(\mathbb{C}^m),
\end{equation}
where $\mathcal{A}_{\rm phys}^{\rm nd}$ is the algebra of relational observables for the corresponding non-degenerate QRF.

\subsection{Operational superselection}
\label{sect:degSuperselection}

Suppose the system $S$ contains multiple degenerate frames. There are then various subalgebras of $\mathcal{A}_\text{inv}$ one can consider, corresponding to subtly different subsystems. 
To see this, let us jump ahead to the motivations we will give in Sect.~\ref{Section: arbitrary number of observers} of the next chapter for the degrees of freedom accessible to a certain observer travelling along a worldline. 
The basic assumption is that the observer can act on all of the degrees of freedom in the vicinity of the worldline. By the timelike tube theorem, it can then also act on the fields in the timelike envelope of the worldline, 
which (under certain assumptions \cite{Witten:2023qsv}) may be identified with the full causal development of the subregion bounded by the worldline. 
Using the gravitational constraints we can then argue that the observer may have access to the times and energies of some subset of other clocks $C_i$. 
Thus, the observer may act with arbitrary operators on the $L^2(\sigma_i)$ factor of the clock Hilbert space. 
But it is not necessarily true that the observer can act on the internal degrees of freedom i.e.\ the $\mathbb{C}^{m_i}$ factor -- unless such degrees of freedom can be related to the fields via the gravitational constraints. 
Whether this is true in practice changes depending on the exact nature of the clock, and at the present level of abstraction it should be viewed as operational input. 
If an observer \emph{cannot} act on the internal degrees of freedom, then from the observer's perspective clock $C_i$ undergoes superselection -- since any of the operators the observer uses to act on $C_i$ must be block-diagonal in the degeneracy sectors.

Another way in which the subsystem can change is purely internal to the observer itself. There may be a good physical reason why an observer would be restricted to acting within some subset of its own degeneracy sectors. 
For example, for the quadratic Hamiltonian observer described in Sect.~\ref{sect:degpovm}, the two degeneracy sectors correspond to positive and negative frequency modes of the clock, 
and it may be desirable to restrict to the positive frequency mode sector (see for example~\cite{Susskind:2023rxm}).

In any case, it is clear that there are various scenarios one can consider, and one needs operational input to choose between them. 
What should be clear is that, depending on the particular scenario, we will get different algebras of observables, and hence this will be an extra souce to consider in the context of subsystem relativity \ref{sect:subsystem relativity}.

In Sect.~\ref{sect:degclock2}, we have assumed there is no superselection and therefore we need to take the sector-swapping operators into account. 
Here, we discuss what happens if we take the gauge-invariant algebra to be superselected across the $\lambda$-sectors. 

Recalling from Sect.~\ref{sect:degpovm} that the covariant frame POVM decomposes across the $\lambda$-degeneracy sectors of frame $R$, 
$E_R(X)=\sum_\lambda\int_{X\subset\mathbb{R}}\dd{s}\ket{s,\lambda}\!\bra{s,\lambda}$, we see that the relational observables in Eq.~\eqref{eq:relobs} decompose across the $\lambda$-sectors:
\begin{equation}
    O^\rho_R(\hat{a}_S)=\sum_\lambda O^\rho_{R,\lambda}(\hat{a}_S)=\sum_\lambda\int_\mathbb{R}\dd{s}\hat{U}_{SR}(s)\left(\hat{a}_S \otimes \ket{\rho,\lambda}\!\bra{\rho,\lambda}\right)\hat{U}_{SR}^\dag(s),
\end{equation}
where $O^\rho_{R,\lambda}(\hat{a}_S)=(\mathds{1}_S \otimes \Pi_\lambda) \dirac{R}{\rho}{\hat{a}_S}=\dirac{R}{\rho}{\hat{a}_S}(\mathds{1}_S \otimes \Pi_\lambda)$. 
Clearly, the frame reorientations decompose similarly and thereby give rise to a reducible representation of the translation group on $\mathcal{H}_R$,
\begin{equation}
    \hat{U}_{R}(s) = \sum_\lambda \hat{U}_{R,\lambda}(s), \qquad \hat{U}_{R,\lambda}(s):=\exp(-is\Pi_\lambda \hat{G}_R).
\end{equation}
In other words, the entire gauge-invariant algebra \eqref{eq:gaugeinvalg} for the superselected situation decomposes across the degeneracy sectors
\begin{equation}
    \mathcal{A}^{ss}_{\rm inv}=\bigoplus_\lambda\mathcal{A}_{\rm inv}^\lambda=\bigoplus_\lambda\Big\langle O^\rho_{R,\lambda}(\hat{a}_S), \hat{U}_{R,\lambda}(s)\,\big|\,\hat{a}_S\in\mathcal{A}_S;\, s\in\mathbb{R}\Big\rangle.
\end{equation}
In particular, note that $\mathds{1}_S \otimes \Pi_\lambda\in\mathcal{A}^{ss}_{\rm inv}$, so $\mathcal{A}_{\rm inv}^\lambda$ is a proper subalgebra of $\mathcal{A}^{ss}_{\rm inv}$.

The gauge-invariant algebra is superselected across the $\lambda$-sectors and thus reducibly represented on $\mathcal{H}_{\rm kin}$. Indeed, since the charge $\hat{Q} = \sum_\lambda c_\lambda\Pi_\lambda$ commutes with every element in $\mathcal{A}^{ss}_{\rm inv}$, it is part of its center. 
Hence, no observable in $\mathcal{A}^{ss}_{\rm inv}$ can map between the $\lambda$-sectors, leading to the superselection rule 
\begin{equation}
    \dirac{R}{\rho}{\hat{a}_S}=\oplus_\lambda O_{R,\lambda}^\rho(\hat{a}_S),\qquad\qquad  \hat{U}_R(s) = \oplus_\lambda \hat{U}_{R,\lambda}(s).
\end{equation}
Interactions  will ruin this superselection rule if they do not commute with the projectors $\Pi_\lambda$.

For instance, in the case of a quadratic clock Hamiltonian $\hat{H}_C=-\hat{p}_C^2$, as briefly discussed in Sect.~\ref{sect:degpovm} and as they appear in relativistic dispersion relations $H=-p_t^2+\abs{\vec{p}}^2+m^2$ and minisuperspace models, 
the observables will get superselected across the positive and negative frequency sectors \cite{Hoehn:2020epv}. Interactions can lift this superselection; e.g.\ in a closed FRW model with massive scalar field, positive and negative frequency modes mix \cite{Hohn:2011us}.

Invoking the argument in App.~\ref{app_ginvalg} per $\lambda$-sector entails that, if $\mathcal{A}_S$ is von Neumann, then so are $\mathcal{A}^{ss}_{\rm inv}$ and each of the $\mathcal{A}_{\rm inv}^\lambda$. 
The individual $\mathcal{A}_{\rm inv}^\lambda$ may be factors (when considered as algebras acting within their corresponding $\lambda$-sectors), depending on some conditions. 
For example, they are when $\mathcal{A}_S$ is a type $\rm{III}_1$ factor and $\hat{H}_S$ is a modular Hamiltonian as in the case of perturbative quantum gravity.

Moreover, due to the decomposition \eqref{hphysdecomp}, we obtain a reducible physical representation $r$ of the gauge-invariant algebra (here expressed in co-invariant language)
\begin{equation}
    r(\mathcal{A}^{ss}_{\rm inv})=\bigoplus_\lambda r\left(\mathcal{A}_{\rm inv}^\lambda\right).
\end{equation}
Hence, coherent superpositions across $\hat{Q}$ charge sectors in the physical Hilbert space are indistinguishable from corresponding classical mixtures  when probed with observables from $r(\mathcal{A}_{\rm inv})$.

While we started with one frame $R$, we can think of the different charge sectors as corresponding to different QRFs $R_\lambda$. The covariant POVM $E_{R,\lambda}(X)=\Pi_\lambda E_R(X)$ models $R_\lambda$ on the frame Hilbert space $\mathcal{H}_{R}^{\lambda}$. 
The $\lambda$-sector $\mathcal{H}_\lambda$ of the physical Hilbert space can thus be viewed as the sector of the theory in which this frame $R_\lambda$ exists.  A given observer may only have access to a frame with fixed charge $\lambda$, e.g.\ a clock with only positive frequencies in relativity. 
Such an observer can then only probe the $\lambda$-sector and will be oblivious to what happens outside it.

\subsubsection{Page--Wootters formalism for degenerate frames}

When the frame spectrum is degenerate, a reduction map like Eq.~\eqref{PWred} can be defined making use of the decomposition of the physical Hilbert space in its degeneracy sectors \eqref{hphysdecomp} through $\mathcal{R}_R(\rho):\mathcal{H}_{\rm phys}\rightarrow\bigoplus_\lambda\mathcal{H}_{|R,\lambda}$, 
where $\mathcal{H}_{|R,\lambda}$ are the reduced Hilbert spaces of the $\lambda$-sector and
\begin{equation}
    \label{eq:PWreddegSum}
    \mathcal{R}_R(\rho) := {\oplus_\lambda} \mathcal{R}_{R,\lambda}(\rho), \qq\qquad {\mathcal{R}_R^\dag(\rho):=\oplus_\lambda} \mathcal{R}_{R,\lambda}^\dag(\rho) \,.
\end{equation}
Sector-wise everything works as before and so 
\begin{equation}
    \label{jklv}
    \begin{split}
        \mathcal{R}_R(\rho)\mathcal{R}_R^\dag(\rho)&=\oplus_\lambda\mathcal{R}_{R,\lambda}(\rho)\mathcal{R}_{R,\lambda}^\dag(\rho)=\oplus_\lambda\Pi_{|R,\lambda}, \\
        \mathcal{R}^\dag_R(\rho)\mathcal{R}_R(\rho)&=\oplus_\lambda\mathcal{R}_{R,\lambda}^\dag(\rho)\mathcal{R}_{R,\lambda}(\rho)=\mathds{1}_{\rm phys}\,
    \end{split}
\end{equation}
where  $\Pi_{|R,\lambda}=\bra{\rho,\lambda}\Pi_{\rm phys}\ket{\rho,\lambda}=\Pi_{|R}$ for all $\lambda$, as all reduced spaces are isomorphic copies. 
So far, we have invoked the setting of co-invariants. Using Eq.~\eqref{MR1}, it is related to the PW-reduction in RAQ language
\begin{equation}
    \label{PWreddeg}
    \mathcal{R}_{R,\lambda}(\rho)=\mathcal{R}'_{R,\lambda}(\rho)M^\dag\,,\qquad\text{with}\qquad\mathcal{R}'_{R,\lambda}(\rho):= \mathds{1}_S \otimes \bra{\rho,\lambda}\,.
\end{equation}
Thus, only the reduction maps per $\lambda$-superselection sector $\mathcal{R}_{R,\lambda}(\rho)$ are invertible \cite{Hoehn:2020epv}.
Specifically, the reduction theorems in Eqs.~\eqref{obsredthm} and~\eqref{redalg} only hold per $\lambda$-sector,
\begin{equation}
    \mathcal{R}_{R,\lambda}(\rho)\,r(\mathcal{A}^\lambda_{\rm inv})\mathcal{R}^\dag_{R,\lambda}(\rho) =\Pi_{|R}\big\langle \hat{a}_S,\hat{U}_S(s)\,\big|\,\hat{a}_S\in\mathcal{A}_S;\,s\in\mathbb{R}\big\rangle\Pi_{|R}.
\end{equation}
Since the orientation states \eqref{eq:degclockstate} satisfy the same covariance property \eqref{eq:clockcov} as in the non-degenerate case, the reduced form of this algebra will be the same for each superselection sector.

Every $\lambda$-sector also has its own relational Schr\"odinger equation Eq.~\eqref{Schrod}, but again it will take the same form in each sector. For example, for quadratic Hamiltonians, $\tau$-time will run forward in \emph{both} the positive and negative frequency sectors \cite{Hoehn:2020epv}.

The reduction maps also act on the sector swaps, i.e.\ 
elements of $\mathcal{B}(\mathbb{C}^{m})$ in $\eqref{eq:AinvDegenerate}$. Taking a single sector swap as {$S^R_{\lambda'\lambda}$ of the same frame, we have that due to orthogonality when we reduce with respect to the same frame that 
\begin{equation}
    \label{eq:reductionSectorSwap}
    R_{R, \lambda_1}(\rho) S^R_{\lambda_2\lambda_3}R_{R, \lambda_4}^\dag(\rho) = \delta_{\lambda_1 \lambda_2} \delta_{\lambda_3\lambda_4}\Pi_{|R}.
\end{equation}
Hence, sector swaps of the frame we reduce to vanish under the reduction to a single degeneracy sector  due to them being {$\lambda$-block} off-diagonal. 
Nevertheless, they will generally not vanish when we perform a global reduction as in \eqref{eq:PWreddegSum}{, as this can lead to sector-wise off-diagonal conjugation with the reduction maps}. 
In this case, the reduced algebra will still have swap operators between sectors of the frame we reduce to.

In contrast, if we reduce a sector swap of some other frame $R'$ for instance, then
\begin{equation}
    \label{eq:reductionOtherSectorSwap}
    R_{R, \lambda}(\rho) S^{R'}_{\sigma'\sigma}R_{R, \lambda}^\dag(\rho) 
    = S^{R'}_{\sigma'\sigma}\Pi_{\vert R}.
\end{equation}
Sector swaps of other frames than the one we reduce to do not vanish, regardless of whether we perform a sector-wise or global reduction.

\subsection{Changing degenerate frames}
\label{sect:degclockchange}

Let us discuss how we can perform QRF transformations, as in Sect.~\ref{sect:QRFchanges}, between degenerate frames. Since the reduction maps \eqref{eq:PWreddegSum} are  invertible per sector, QRF transformations can be defined on a combined sector $(\lambda_1, \lambda_2)$ of the two degenerate frames. 
We will restrict the coming discussion to this situation, which can be thought of as a superselection case of Sect.~\ref{sect:degSuperselection}. 
One can define a larger QRF transformation by taking direct sums of the ones we will discuss. This larger transformation is invertible because they are sector-wise invertible, in the same way as \eqref{jklv}.

Suppose Alice has access to the superselection sector $\lambda_1$ of frame $R_1$, while Bob only has access to superselection sector $\lambda_2$ of $R_2$. They can then only compare observables in the subalgebra
\begin{align}
    \label{eq:algebraDegTwo}
    \mathcal{A}_{\rm inv}^{\lambda_1,\lambda_1}&:= \left(\mathcal{A}_S \otimes \mathcal{B}(\mathcal{H}_{1,\lambda_1})\otimes\mathcal{B}(\mathcal{H}_{2,\lambda_2})\right)^{C}\\
    &= \Big\langle O^{\rho_i}_{R_i,\lambda_i}(\hat{a}_S), \hat{U}_{i,\lambda_i}(s) \,\Big|\,\hat{a}_S\in\mathcal{A}_S\otimes\mathcal{B}(\mathcal{H}_{j,\lambda_j});\, s\in\mathbb{R}\Big\rangle\,\qquad i,j=1,2, \,\,i\neq j, \nonumber
\end{align}
as it contains all those observables which can be written as relational observables and reorientations relative to either of the frames $R_{1,\lambda_1}$ and $R_{2,\lambda_2}$. 
This is a subalgebra of both $\mathcal{A}_{\rm inv}^{\lambda_1}$ and $\mathcal{A}_{\rm inv}^{\lambda_2}$, in fact, it is their overlap $\mathcal{A}_{\rm inv}^{\lambda_1,\lambda_2}=\mathcal{A}_{\rm inv}^{\lambda_1}\cap\mathcal{A}_{\rm inv}^{\lambda_2}$. 
This will become important in  Ch.~\ref{ch:crossedProduct} when Alice and Bob with different frames cannot compare the full density operators they have respectively access to but only the part residing in the overlap of the algebras.

The physical Hilbert space splits into superselection sectors \eqref{hphysdecomp} relative to both frames \cite{Hoehn:2020epv}
\begin{eqnarray}
    \mathcal{H}_{\rm phys}=\bigoplus_{\mu_1}\mathcal{H}_{\mu_1}=\bigoplus_{\mu_2}\mathcal{H}_{\mu_2},
\end{eqnarray}
where we use $\mu_i$ as the dummy summation variable over the superselection sectors of frame $R_i$, to distinguish it from the specific sectors $\lambda_i$. 
The domain of the physical representation $r(\mathcal{A}_{\rm inv}^{\lambda_1,\lambda_2})$ is the overlap of the two sectors $\mathcal{H}_{\lambda_1,\lambda_2}:=\mathcal{H}_{\lambda_1}\cap\mathcal{H}_{\lambda_2}$, i.e.\ the subsector where both frames $R_{1,\lambda_1}$ and $R_{2,\lambda_2}$ exist and we can thus compare and relate their corresponding relational descriptions. 

As the ``quantum coordinate maps'' in Eq.~\eqref{PWreddeg} are now defined per superselection sector for each frame, we also have that the two observers can only compare states in the sector overlap $\mathcal{H}_{\lambda_1,\lambda_2}$, i.e.\ frame changes are defined here \cite{Hoehn:2020epv} (see also \cite{Hohn:2018toe,Hohn:2018iwn}):
\begin{equation}
    \begin{tikzcd}[column sep=5em, row sep=3em]
        & \mathcal{H}_{\lambda_1,\lambda_2} \arrow[swap]{dl}{\mathcal{R}_{1,\lambda_1}(\rho_1)} \arrow{dr}{\mathcal{R}_{2,\lambda_2}(\rho_2)} & \\
        \mathcal{H}_{\lambda_2|1}=\Pi_{|1}\left(\mathcal{H}_S\otimes \mathcal{H}_{2,\lambda_2}\right) \arrow[swap]{rr}{V_{1,\lambda_1 \to 2,\lambda_2}(\rho_1,\rho_2) = \mathcal{R}_{2,\lambda_2}(\rho_2) \circ \mathcal{R}_{1,\lambda_1}^\dag(\rho_1)} & & \mathcal{H}_{\lambda_1|2}=\Pi_{|2}\left(\mathcal{H}_S\otimes\mathcal{H}_{1,\lambda_1}\right)
    \end{tikzcd}
\end{equation}
The doubly superselected clock change transformation \eqref{clockchange} thus becomes
\begin{equation}
    \begin{split}
        V_{1,\lambda_1\to2,\lambda_2}(\rho_1,\rho_2) &:=\mathcal{R}_{2,\lambda_2}(\rho_2)\circ\mathcal{R}_{1,\lambda_1}^\dag(\rho_1) \\
        &=\int_\mathbb{R}\dd{s}\ket{s+\rho_1,\lambda_1}_1\otimes\bra{\rho_2-s,\lambda_2}_2\otimes \hat{U}_S(s).
    \end{split}
\end{equation}
As before, it is a controlled, hence non-local unitary.

By combining sectors in the reduction maps appropriately, one can also transform sector swaps from one perspective to another. Furthermore, a full QRF transformation could be carried out by summing over all sector-wise ones.

\subsection{Subsystem relativity for degenerate frames} 
\label{sect:degrelativity}

Suppose again that Alice has access to superselection sector $\lambda_1$ of frame $R_1$, while Bob only has access to superselection sector $\lambda_2$ of $R_2$. 
As they can only compare observables in the subalgebra $\mathcal{A}_{\rm inv}^{\lambda_1,\lambda_2}$ \eqref{eq:algebraDegTwo}, we consider subsystem relativity within it. Defining for $i=1,2$, $i\neq j$,
\begin{equation}
    \mathcal{A}^C_{SR_i,\lambda_i}:=\left(\mathcal{A}_S\otimes\mathcal{B}(\mathcal{H}_{i,\lambda_i})\otimes \mathds{1}_{j,\lambda_j}\right)^C
\end{equation}
with $\mathds{1}_{j,\lambda_j}$ the identity on the subspace $\mathcal{H}_{j,\lambda_j}$, we clearly have 
\begin{equation}
   \mathcal{A}^C_{SR_1,\lambda_1}\cap\mathcal{A}^C_{SR_2,\lambda_2}= \mathcal{A}_S^C.
\end{equation}
That is, Alice and Bob can again only compare internal relational observables of $S$ and, as before, when $\mathcal{A}_S$ is a Type $\rm{III}_1$ von Neumann factor {on which the modular Hamiltonian $\hat{H}_S$ acts ergodically (as in de Sitter space \cite{Chandrasekaran:2022cip,Chen:2024rpx})}, then this overlap contains only $c$-numbers. 
It is also clear that this conclusion carries over to physical representations of these algebras, similarly to Eq.~\eqref{physoverlap}.

We noted in Sect.~\ref{sect:subsystem relativity} that internal QRF perspectives $\mathcal{R}_i(\tau)$ are (direct sums/integrals of) TPSs on the physical Hilbert space $\mathcal{H}_{\rm phys}$ and that changing QRF changes such a TPS. 
Perspective maps $\mathcal{R}_{i,\lambda_i}$ of degenerate frames are similarly (direct sums/integrals of) TPSs, however, only on the corresponding superselection sector $\mathcal{H}_{\lambda_i}\subset\mathcal{H}_{\rm phys}$. 
Since changes from Alice's to Bob's perspective are defined on intersections $\mathcal{H}_{\lambda_1,\lambda_2}=\mathcal{H}_{\lambda_1}\cap\mathcal{H}_{\lambda_2}$, the frame change means that we switch from understanding the subsystem structure of $\mathcal{H}_{\lambda_1,\lambda_2}$ 
in terms of the TPS of its ambient space $\mathcal{H}_{\lambda_1}$ to understanding it in terms of the TPS of the distinct ambient space $\mathcal{H}_{\lambda_2}$.

\section{Periodic frames}
\label{sect:periodic}

Thus far, we have only considered \emph{monotonic} frames, i.e.\ those which record distinct orienations for any value of $\RR$. 
We shall now briefly consider \emph{periodic} frames instead, i.e.\ those with periodic orientations on the finite interval $[0,\rho_{\text{max}})$, with 
a periodic clock being a natural example as thoroughly investigated in~\cite{Chataignier:2024eil}. Below we shall quickly review some of the relevant details.

A periodic frame $R_{\text{per}}$ is not a complete reference frame for a full group $\RR$ of orientations. Rather, it can only be used to fix the gauge up to some discrete subgroup $\ZZ$ generated by reorientations by the amount $\rho_{\text{max}}$. 
As such, the periodic frame is a QRF for the quotient group $\rm{U}(1)=\RR/\ZZ$. Its generator $\hat{G}_{R_{\text{per}}}$ is the quantisation of the generator of a representation of $\rm{U}(1)$, and so must have a discrete spectrum of eigenvalues, which may be written in the form
\begin{equation}
    \label{periodicspec}
    \sigma_{R_{\text{per}}} = \qty{\omega \qty(n_\mu+\frac{\varphi}{2\pi})\Bigm\vert n_\mu\in\ZZ},
\end{equation}
where $\varphi\in\RR$, $\omega = \frac{2\pi}{\rho_{\text{max}}}$, and $\mu$ ranges over some finite or infinite set of labels. 
A non-trivial phase $\varphi$ means that the frame transforms under a \emph{projective} unitary representation of $\rm{U}(1)$, since we have $e^{-i\hat{G}_{R_{\text{per}}}\rho_{\text{max}}} = e^{-i\varphi}$. 
For simplicity, let us restrict to the case where $\varphi=0$, so that the representation is genuinely unitary (this restriction may be relaxed as described in~\cite{Chataignier:2024eil}). 
We shall also assume without loss of generality that $\rho=\rho_{\text{max}}$ is the smallest non-zero value for which $e^{-i\hat{G}_{R_{\text{per}}}\rho}= \mathds{1}$, which in terms of the spectrum means that the $\{n_\mu\}$ are coprime. 
As a further simplifying assumption, we take the spectrum to be non-degenerate, so that the Hilbert space of $R_{\text{per}}$ is $\mathcal{H}_{R_{\text{per}}}=L^2(\sigma_{R_{\text{per}}})$.

As in the monotonic case, one may then define orientation states as follows (setting the arbitrary phase, as in Eq.~\eqref{eq:orientationStates}, to $g(\epsilon_\mu)=0$):
\begin{equation}
    \ket{\rho}_{\text{per}} = \sum_{\varepsilon_\mu\in \sigma_{R_{\text{per}}}} e^{-i\varepsilon_\mu \rho }\ket{\varepsilon_\mu},
\end{equation}
where $\ket{\varepsilon_\mu}$ is the $\hat{G}_{R_{\text{per}}}=\varepsilon_\mu$ eigenstate. We have $e^{-is\hat{G}_{R_{\text{per}}}}\ket{\rho}_{\text{per}} = \ket{\rho+s}_{\text{per}}$ and  $\ket{\rho}_{\text{per}}=\ket{\rho+\rho_{\text{max}}}_{\text{per}}$. 
These states form a resolution of the identity
\begin{equation}
    \mathds{1} = \frac1{\rho_{\text{max}}}\int_0^{\rho_{\text{max}}} \dd{\rho}\dyad{\rho}_{\text{per}}\,,
\end{equation}
thus furnishing a $\rm{U}(1)$-covariant frame POVM. A general operator acting on the fields and the periodic frame, i.e.\ an $\hat{a}_S\in\mathcal{A}_S\otimes \mathcal{B}(\mathcal{H}_{R_{\text{per}}})$, may be written in the form
\begin{equation}
    \hat{a}_S = \frac1{\rho_{\text{max}}}\int_0^{\rho_{\text{max}}}\dd{s}\hat{a}_S(s,s') \otimes \dyad{s'}_{\text{per}}, \qquad \hat{a}_S(s,s')\in \mathcal{A}_S.    
\end{equation}
Much of the discussion then proceeds similarly to the case of the monotonic frame; we refer the reader to~\cite{Chataignier:2024eil} for more details.

Let us in particular give an outline of some relevant properties of the invariant subalgebra $(\mathcal{A}_S\otimes \mathcal{B}(\mathcal{H}_{R_{\text{per}}}))^{G_S+G_{R_{\text{per}}}}$. For now $\mathcal{A}_S$ will refer abstractly to the algebra of `system' operators; 
we will shortly specialise to the case where the system algebra is type III.

It is instructive to note that we can construct this subalgebra in three steps. First, we can impose invariance under the group $\ZZ$ of evolutions by integer multiples of $\rho_{\text{max}}$. Since the frame is invariant under this group, we can restrict our attention to the system, for which we go to the subalgebra
\begin{equation}
    \mathcal{A}_S^{\rho_{\text{max}}} := (\mathcal{A}_S)^{e^{-i\hat{G}_S \rho_{\text{max}}}} \subset \mathcal{A}_S,
\end{equation}

While the above was general, let us know assume there is a modular flow such that we can take the crossed product of $\mathcal{A}^{\rho_{\text{max}}}_S$ with this modular flow. To this end, let us for the moment assume that $R_{\rm per}$ is an \emph{ideal} periodic frame, which means that we allow all $n_\mu\in\mathbb{Z}$ in Eq.~\eqref{periodicspec} with the consequence that $\braket{\rho}{\rho'}_{\rm per}\propto\delta(\rho-\rho')$ and $\mathcal{H}_{\rm R_{\rm per}}\simeq L^2(\rm{U}(1))$, as appropriate 
for a $\rm{U}(1)$-crossed product. Indeed, note that now modular flow is a representation of the leftover $\rm{U}(1)=\RR/\ZZ$ of period $\rho_{\text{max}}$, so this crossed product may be written $\mathcal{A}_S^{\rho_{\text{max}}}\rtimes \rm{U}(1)$. 
This algebra is guaranteed to have a trace, because the crossed product makes modular flow inner.

This crossed product would thus correspond to employing a periodic frame whose spectrum is given by $\omega\ZZ$. The third step in the construction of $(\mathcal{A}_S\otimes \mathcal{B}(\mathcal{H}_{R_{\text{per}}}))^{G_S+G_{R_{\text{per}}}}$ is therefore to project the spectrum of the frame down to $\sigma_{R_{\text{per}}} \subseteq \omega\ZZ$ 
(analogous to the projection onto the spectrum employed when considering non-ideal monotonic frames). 

One should then also represent this on a physical Hilbert space (which may be constructed as demonstrated in~\cite{Chataignier:2024eil}). For reasons that are essentially analogous to the case of a monotonic frames explained in Sect.~\ref{sect:vN}, 
one would end up with a normal and faithful (so long as there is at least one other frame in the full system) representation of a Type II${}_1$ (if $\sigma_{R_{\text{per}}}$ is bounded below) or Type II${}_\infty$ (if not) von Neumann algebra $\mathcal{A}_{SR_{\text{per}}}^C$ (assuming the invariant subalgebra is itself Type II). 
As such, one can construct density operators and traces by similar formulae to those we will give for the monotonic case in  Ch.~\ref{ch:crossedProduct}.

\section{Conclusion}

This chapter partially served as an introduction to quantum reference frames or more specifically the perspective-neutral formalism.
While generalisations to general groups exist \cite{delaHamette:2021oex,Araujo-Regado:2025ejs,Ludescher:2026xsw}, for the purposes of this dissertation the one-dimensional translation group suffices.
For example, the one-dimensional temporal translation group is the relevant group regarding modular crossed products and the gravitational entropy discussion of Sect.~\ref{sect:dS} and the next chapter.
We both treated frames with continuous non-degenerate and degenerate spectrum, mostly following \cite{Hoehn:2019fsy,Hoehn:2020epv}, and a discrete spectrum \cite{Chataignier:2024eil}; for each case showing 
that the gauge-invariant algebra can be understood as a crossed product algebra.

Moreover, we can now almost complete the diagram \eqref{eq:PNEmpty} by including the specific maps:
\begin{equation}
    \label{diag:fullQRF}
    \begin{tikzcd}[column sep=4em, row sep=5em, every label/.append style = {font = \small}]
        & (\mathcal{H}_\mathrm{kin}, \mathcal{A}_\mathrm{kin}) 
        \arrow[ddr, bend left=50]{}{T_2}
        \arrow[ddl, bend right=50, swap]{}{T_1}
        \arrow[d, shift left = 1.5ex, "$G$-twirl \\ + \\ $r(.)$", align=center]{}{}
        \arrow[d, shift right = 1.5ex, swap, "$\Pi_\mathrm{phys}$ \\ + \\ completion", align=center]{}{}
        & \\
        & (\mathcal{H}_\mathrm{phys}, \mathcal{A}_\mathrm{phys}) 
        \arrow[swap]{dl}{\mathcal{R}_1'(\rho_1)} 
        \arrow{dr}{\mathcal{R}_2'(\rho_2)} & \\
        (\mathcal{H}_{|1}, \mathcal{A}^\mathrm{phys}_{SR_2 | R_1}) \arrow[swap]{rr}{V_{1 \to 2}'(\rho_1,\rho_2) \,=\, \mathcal{R}'_2(\rho_2) \circ \mathcal{R}_{1}'{}^\dag(\rho_1)} & & 
        (\mathcal{H}_{|2}, \mathcal{A}^\mathrm{phys}_{SR_1 | R_2})
    \end{tikzcd}
\end{equation}
Proving the outer arrows involving the $T_i$-maps \eqref{eq:TCLPW} used by CLPW \cite{Chandrasekaran:2022cip}, shows its equivalence to the PN approach. 
This will be left for the next chapter.

In terms of novel results, we showed how the PN formalism can be formulated using the co-invariant method, and proved that it is equivalent to the more common method of RAQ. 
This equivalence will allow us to show in the next chapter that CLPW employed nothing but QRFs, as mentioned in the previous paragraph.
The main new result of this chapter is Sect.~\ref{sect:crux}: the gauge-invariant algebra should be understood as a crossed product algebra. Thereby we also had to apply the PN toolset to the specific case of von Neumann algebras, which had not been done in the literature yet.
What the consequences are of this revelation for constructing density matrices and computing entropies in perturbative quantum gravity is the focus of the next chapter.
It will be the subsystem relativity discussed in Sect.~\ref{sect:subsystem relativity} which makes the entropy associated to an observer, or really algebra, observer dependent, giving the title to said chapter.

\chapter{On the observer dependence of gravitational entropy}
\label{ch:crossedProduct}

This chapter directly follows on the observation of the previous chapter that starting from a type III von Neumann factor algebra, as in perturbative quantum gravity, the algebra of gauge-invariant observables, constructed by dressing to a QRF to impose the gauge constraint, is a von Neumann crossed product algebra 
of type II. Because the algebra is type II, a trace can be defined along with density operators, allowing to compute well-defined entropies -- a QRF intrinsically regularises the entropy. 
This will be the main aim of this chapter.

The setup we consider is that of perturbative quantum gravity in the limit $\GN \to 0$, as studied in the original papers \cite{Chandrasekaran:2022cip,Jensen:2023yxy}.
In the absence of boundaries, these studies invoke local observers equipped with  quantum clocks to ``dress'' the QFT degrees of freedom with those of the clocks to deparametrise the QFT modular flow. When there is a boundary, an 
ADM Hamiltonian appears that is conjugate to a boundary time variable that similarly serves as a clock for dressing. 
We will show that such observers with clocks are nothing but QRFs and hence that the discussion of crossed products in gravity has a natural interpretation in terms of QRFs; we will make that connection precise 
by linking the approach in \cite{Chandrasekaran:2022cip} to the Page--Wootters approach -- PW = CLPW. Essentially by proving the outer structure of \eqref{diag:fullQRF}, showing that the $T$-maps used by CLPW 
are equivalent to the PW reduction of the physical Hilbert space.

We will briefly discuss why one would want to impose the boost constraint, a second-order constraint, on the linearised theory in the first place, but a deeper explanation 
is the main topic of Ch.~\ref{ch:linearisation}.

After making the connection with QRFs precise, we can unleash the extent of the QRF machinery for the translation group constructed during the past decade. 
Therefore, we will generalise the setup of \cite{Chandrasekaran:2022cip,Jensen:2023yxy} to encompass an arbitrary number of clocks in the subregion and its causal complement and looking at different algebras 
depending on operational limitations of the observer -- i.e.~which clocks they can access, which we also discussed in Sect.~\ref{sect:subsystem relativity}. 
The properties of the quantum clock in these discussions will also be extended to those having continuous but degenerate spectrum, and we briefly consider the case of a periodic clock. 

We will formulate how to construct a trace on the type II algebra of observables. The idea behind this is to find a `tracial state', i.e.~a state for which its modular operator is unity on an appropriate Hilbert space. 
The previous constructions of \cite{Chandrasekaran:2022cip,Jensen:2023yxy} do not work for our setting because of 
the presence of the additional clocks; there will not be a tracial state lying in the physical Hilbert space. We will need to introduce an auxiliary Hilbert space on which we can construct the tracial state.
This requires us to make use of properties from relative modular theory \cite{Takesaki:1970aki,10.1007/BF02392041,Takesaki1979,Takesaki2002a,takesaki2013theory} to pull back the trace to our pertinent physical Hilbert spaces, generalising the results from \cite{Chandrasekaran:2022cip,Jensen:2023yxy} which we recover as a special case.

Once the trace is found, we can construct density operators for these algebras. In fact, we will construct exact density operators for any state of the Hilbert space under consideration. 
This significantly generalises the framework of \cite{Chandrasekaran:2022cip,Jensen:2023yxy} which dealt with two clocks and the special case of separable states only. Therefore, we will also prove 
that their results can be found within our framework.

Furthermore, we will discuss a notion of a semiclassical regime and show that it leads to the generalised entropy formula, also generalising results of \cite{Chandrasekaran:2022cip,Jensen:2023yxy}, 
and consider linear corrections to this formula. The complete opposite regime, dubbed the "anti-semiclassical regime", is also discussed.

Finally, we end with an example showcasing subsystem relativity within our setup through a quantum version of gravitational Shapiro time delay.
This example explicitly shows how the entropy between two observers can differ, thus giving reason to the title of this chapter.

The contents of this chapter follow the papers \cite{DeVuyst:2024pop} and \cite{DeVuyst:2024uvd}.

\section{Introduction}

Recall from Sect.~\ref{sect:divergingEntropy} the discussion surrounding the generalised entropy of a subregion in perturbative quantum gravity. 
We concluded two things: the entanglement entropy of a subregion $\mathcal{U}$ diverges due to the type III von Neumann algebra structure of the algebra associated 
to $\mathcal{A}$, and the subregion must be defined in a diffeomorphism-invariant manner. Subsequently, in Ch.~\ref{ch:qrfReview} we considered the formalism of QRFs applied to the translation group and showed 
that the gauge-invariant algebra of relational observables and reorientations is a type II von Neumann algebra. 
We will now build upon these results, inspired by the discussion of \cite{Chandrasekaran:2022cip} explained in Sect.~\ref{sect:dS}.

Although they did not explicitly state it, much of the construction of CLPW is carried out \emph{within the perspective} of a reference frame, 
via a so-called Page-Wootters {(PW)} reduction~\cite{Page:1983uc,1984IJTP...23..701W}. This reduction is a key part of the \emph{perspective-neutral} 
approach to QRFs \cite{delaHamette:2021oex,Hoehn:2023ehz,Hoehn:2019fsy,Hoehn:2020epv,AliAhmad:2021adn,Hoehn:2021flk,Giacomini:2021gei,Castro-Ruiz:2019nnl,delaHamette:2021piz,Vanrietvelde:2018dit,Vanrietvelde:2018pgb,Hoehn:2021flk,Suleymanov:2023wio}. 
Thus, the observation that~\cite{Chandrasekaran:2022cip} was secretly a paper about quantum reference frames may be summarised by the equation\footnote{Of course,~\cite{Chandrasekaran:2022cip} makes many non-trivial additional observations, 
so this equation should not be interpreted too literally.}
\begin{equation}
    \text{PW} = \text{CLPW}.
    \label{Equation: PW=CLPW}
\end{equation}
We will explain this connection in more detail later. 

In this chapter, we will study how this construction depends on the properties of the clock used in the crossed product by making use of the QRFs discussed in Ch.~\ref{ch:qrfReview}.
We mentioned there is not a one-fits-all formalism because QRFs may have different meanings and roles in different contexts, e.g.\ the role a QRF assumes in an operational quantum information scenario with agents is typically a distinct one from their role in gauge systems. These approaches thus differ in scope and this is reflected in differences in how they implement the relevant symmetries.  
The particular context of a given problem should dictate which formalism is employed. Here, we are interested in computing entropies of quantum states satisfying the gravitational constraints; for this purpose the perspective-neutral 
formalism~\cite{delaHamette:2021oex,Hoehn:2023ehz,Hoehn:2019fsy,Hoehn:2020epv,Chataignier:2024eil,Hohn:2018toe,Hohn:2018iwn,AliAhmad:2021adn,Hoehn:2021flk,Carrozza:2024smc,Giacomini:2021gei,Castro-Ruiz:2019nnl,delaHamette:2021piz,Vanrietvelde:2018dit,Vanrietvelde:2018pgb,Suleymanov:2023wio,DeVuyst:2024pop,DeVuyst:2024uvd,Hoehn:2023axh,Araujo-Regado:2025ejs,Suleymanov:2025nrr,Ludescher:2026xsw} is the appropriate one, 
as it is distinguished by imposing constraints on states as well as operators, and it is the one we will use.
As discussed, he approach parallels the description of an abstract manifold in terms of local coordinate patches, where the manifold itself is perspective-neutral, and each set of local coordinates is a different frame perspective. There is a natural version of `quantum covariance', 
implemented by unitary maps switching between each of the frame perspectives. The formalism as we employ it here is thus a (simplified) version of quantum geometry, which is another reason why it is particularly suited to quantum gravity.

In gravity, diffeomorphism invariance prevents a na\"ive formulation of physical subsystems associated with fixed spacetime subregions. Gravitational QRFs allow us to evade this problem -- instead of focusing on fixed subregions, one instead defines \emph{dressed}, \emph{covariant}, \emph{dynamical} subregions, 
in terms of the quantum coordinates provided by the QRFs. The degrees of freedom inside the subregion are also defined relative to these quantum coordinates. An immediate consequence of this is that such a physical subsystem depends heavily on which QRF is used to define it -- and there are very many possible choices one can 
make for the QRF~\cite{Goeller:2022rsx,Carrozza:2022xut,Carrozza:2021gju}. For example, one could give an observer a clock, as in~\cite{Chandrasekaran:2022cip}. But one could use any other covariant dynamical degrees of freedom as a QRF: for example, the location at which a certain field takes on a particular value would give a 
quantum coordinate, and thus a QRF (for example as in~\cite{Kaplan:2024xyk}, or in~\cite{Chen:2024rpx,Kudler-Flam:2024psh} where a slow-rolling inflaton field was used). One can also think of edge modes~\cite{Donnelly_2016,Speranza:2017gxd,Freidel:2020xyx,Freidel:2020svx} as QRFs \cite{Carrozza:2021gju,Carrozza:2022xut,Kabel:2023jve,Araujo-Regado:2024dpr, AliAhmad:2024wja}. 

Perhaps, it is then not surprising that as a QRF is a set of degrees of freedom playing the role of the observer; there are many QRFs in the universe, and hence many different entropies. We will describe how these entropies can drastically differ, in a way that depends on the precise nature of the QRF one uses. The observer-dependence of entropy may be alternately stated as a \emph{relativity} of entropy. 
This is extremely natural in gravity, where it seems entropy, like almost everything else, must depend on the frame of reference. 
Technically, it is a consequence of \emph{subsystem relativity}: the observation that different QRFs decompose a composite system subject to gauge symmetries in different ways into gauge-invariant subsystems \cite{Hoehn:2023ehz,Franzmann:2024rzj,AliAhmad:2021adn,delaHamette:2021oex,Castro-Ruiz:2021vnq,DeVuyst:2024pop}. 
Hence multiple QRFs can be used to define physical subsystems. Since using different QRFs (or different combinations of QRFs) results in different physical subsystems, it also leads to different values for entropies \cite{Hoehn:2023ehz}: an observer dependence of gravitational entropy. 

Two aspects regarding entropy relativity are worthwhile to emphasise. 
First, the observer dependence of gravitational entropy for a subregion does \emph{not} mean that the entropy for a black hole or a cosmological horizon depends on the QRF. 
Gravitational entropy relativity pertains to what different QRFs describe as the \emph{field} degrees of freedom and it turns out that these correspond to distinct gauge-invariant subalgebras. 
Horizon entropy, on the other hand, includes the entropy of \emph{all} degrees of freedom (in particular also the other clocks) in- or outside the horizon and this turns out not to depend on the QRF. 
It is the entropy associated with this gauge-invariant algebra that all observers agree on. 
So, the observer dependence only comes in when we \emph{restrict} which QRFs one can use to measure the fields in the subregion. The choice of QRFs one restricts to is a purely operational input in our approach.

Second, an observer dependence of entropy can also arise for \emph{classical} reference frames. Although we consider a system with many QRFs, we will always assume that each QRF has access to the fields within a single fixed subregion. More generally, 
different QRFs will have access to different subregions; this will clearly be a source of observer-dependence in the entropy, since the state of the fields in one subregion can be completely different from that in another. 
However, such an observer-dependence of entropy is not one special to internal QRFs but already arises for classical external frames whose dynamics is not included in the description. The paradigmatic example of this concerns the different descriptions of quantum 
states by inertial and Rindler observers owing to the \emph{differing} regions and thus degrees of freedom to which they each have access. This leads to a dependence of entropy on such non-dynamical (in this sense external) observers that can be extended to general 
spacetimes \cite{Marolf:2003sq,Ju:2023bjl,Ju:2023dzo}. On the other hand, the observer-dependence in the entropy that we study in this chapter is qualitatively very different and refers to the quantum field degrees of freedom within the \emph{same} subregion. 
It is a consequence of QRFs being \emph{dynamical} frames and will have to do with their intrinsic properties, and correlations with the other degrees of freedom present in the system.

We will generalise the framework of~\cite{Chandrasekaran:2022cip,Jensen:2023yxy} to the case where there are many QRFs in the universe, including those with degenerate energy spectra, and (briefly) periodic clocks. 
We will find the density operators for a subregion relative to any arbitrary subset of these QRFs. Our formulae for the density operators holds for arbitrary states, in contrast with previous work, and furthermore it is exact. 
We will also compute the corresponding von Neumann entropies of these density operators in a generalisation of the semiclassical regime described by~\cite{Chandrasekaran:2022cip,Jensen:2023yxy}, 
and some leading order corrections to this regime in a specific example. In addition, we will consider what we call an \emph{anti}-semiclassical regime, in which a given QRF does not allow one to observe much 
about the state of the subregion. Finally, we will discuss how different regimes can apply to different QRFs within the \emph{same} state, thus leading to an explicit demonstration of the observer dependence of gravitational entropy.

Before we head to the roadmap, let us briefly explain the difference with \cite{Fewster:2024pur}. 
The key difference is that the authors of the latter invoke the so-called operational approach to QRFs \cite{Carette:2023wpz,Loveridge:2017pcv}, which constructs gauge-invariant algebras but does not implement constraints on states. 
However, in quantum gravity, constraints are imposed on states as well, and going this extra step means invoking the perspective-neutral approach to QRFs and is what allows us to establish `equation'~\eqref{Equation: PW=CLPW}. 
Another difference is that we study multiple observers, traces and entropies. Notwithstanding, at the kinematical algebraic level,  \cite{Fewster:2024pur} is compatible with our approach.

We begin by describing how the perspective-neutral formalism for quantum clocks applies to perturbative quantum gravity in \textbf{Section~\ref{sect:CLPW}}, describing how the PW framework was implicitly used by CLPW \cite{Chandrasekaran:2022cip} when describing states 
and observables on which constraints have been imposed, a fact which we summarise with the informal slogan \eqref{Equation: PW=CLPW}.
This emphasises the role of QRFs in the diffeomorphism-invariant, specifically a one-dimensional subgroup, definition of subsystems in perturbative quantum gravity. 
In particular, we reproduce the construction of a gauge-invariant gravitational subregion algebra as the crossed product of a type III QFT algebra with its modular flow.

Next, in \textbf{Sect.~\ref{Section: arbitrary number of observers}}, we obtain the density operator in this algebra corresponding to an arbitrary physical state of the full system. This proceeds by first constructing a trace on the algebra, and then deriving the appropriate density operator. In the interest of clarity, several details of the derivation are confined to App.~\ref{Appendix: density operator details}, and we focus at first on clocks with non-degenerate energy spectra. Unlike previous approaches (except for the companion work~\cite{DeVuyst:2024pop}), we allow for arbitrary entanglement between the clocks and the fields, and we also allow the use of multiple clocks in the definition of the subsystem. If one is using more than one clock, we explain how one may `partial trace' out a given clock to obtain the density operator of the subsystem that would be obtained by removing that clock. We also show how our formula reduces to that of previous work~\cite{Chandrasekaran:2022cip,Jensen:2023yxy}, in the case of a `classical-quantum' state as used in that work (although our formula applies much more generally). And we comment on a subtlety that arises when there are no `complementary clocks', i.e.\ clocks outside of the subsystem under consideration.

In \textbf{Sect.~\ref{sect:rhoDeg}}, we extend the analysis to degenerate clocks, i.e.\ those whose energy spectra are degenerate. In the interest of simplicity, we restrict attention to the case where the multiplicity of the energy is independent of the energy.
This was reviewed in Sect.~\ref{sect:degQRF} of Ch.~\ref{ch:qrfReview}.
As we will explain, defining a physical subsystem in the presence of these degeneracies necessitates some extra operational input. In particular, in many physical scenarios, \emph{superselection} over the different degeneracy sectors of the clocks can occur. In different settings, this superselection either will or will not apply to each of the clocks. 
Depending on this, the physical subsystem one should consider is associated with different algebras of observables, and hence different density operators (and eventually different entropies). We show how to derive the density operators in a variety of different such cases.

Having found the density operators for the physical subsystems corresponding to gravitational subregions relative to quantum clocks, one can in principle compute the von Neumann entropies of these subsystems. However, for a general state this calculation is somewhat intractible, and to make progress it helps to restrict to states within certain regimes. The most powerful of these in the present context is the \emph{semiclassical} regime, which we describe in \textbf{Sect.~\ref{sec_entropy}}. This regime is characterised by a clock which behaves almost classically relative to the QFT, in the sense that the time it reads is very sharply peaked at a certain value, with negligible physical fluctuations. An alternative way to state this is that the fluctuations of the QFT Hamiltonian are suppressed relative to fluctuations of the clock Hamiltonian. We explain how the von Neumann entropy of the density operators found in the previous sections reduces to the generalised entropy of the gravitational subregion, at leading order in the semiclassical approximation. Unlike previous works such as~\cite{Chandrasekaran:2022cip,Jensen:2023yxy}, we do not require the clocks and fields to be in a product state; rather we allow arbitrary entanglement (so long as this is consistent with the semiclassical assumptions). We also explain how our result reduces to that of~\cite{Chandrasekaran:2022cip,Jensen:2023yxy} in the special case of the states investigated in those papers. We furthermore compute the linear corrections to the semiclassical approximation, finding that these do not vanish in general (but they do for states with no entanglement between the fields and the clocks, in agreement with~\cite{Faulkner:2024gst}). 
In the interest of clarity, many details of the derivations of these results are confined to App.~\ref{app:crossedProduct}.

Of course, semiclassical states form only a small subset of the full Hilbert space, and it is worth also considering states that fall under other regimes. One simple scenario, which we dub the `anti-semiclassical' regime, is the opposite of the semiclassical regime in that it is characterised by clocks whose times are subject to such large fluctuations that they cannot be meaningfully used to aid in observations of the fields. In \textbf{Sect.~\ref{sect:antiSemiclassical}} we discuss this regime, and derive the density operators and von Neumann entropies of corresponding states. In particular, we show how these may be computed by  formulae that involve simply partially tracing out the anti-semiclassical clock.

\textbf{Sect.~\ref{sect:observerDependence}} employs all of the results previously established in the chapter to demonstrate several examples of the observer dependence of gravitational entropy. 
First, we explore an explicit case study involving a superposition of clocks experiencing Shapiro time delay after moving past a massive body at different distances -- a type of `gravitational interferometer'. Some mathematical technicalities may be found in App.~\ref{sect:BCH}. 
We then describe an example of how superselection over clock degeneracy sectors can lead to observer dependence in the entropy, via a mechanism which is independent of those explored with the gravitational interferometer. Next, in a given system, some clocks may be subject to semiclassical approximation, while others are subject to an anti-semiclassical approximation, while still others fall somewhere in between. This again leads to observer-dependent entropies: for the semiclassical clocks the generalised entropy formula applies, while for the others it does not. Up to this point in the chapter, we focus on monotonic clocks, meaning those whose times are always strictly increasing. Our final example of observer dependence in the entropy comes from introducing \emph{periodic} clocks, which were recently investigated in the perspective-neutral framework in~\cite{Chataignier:2024eil}. As we will discuss, periodic clocks dress field degrees of freedom in different ways to monotonic clocks, and this leads to different entropy functionals, with different statistical dependences on these degrees of freedom.

We end the chapter in \textbf{Sect.~\ref{Section: Conclusion}} with a summary of its achievements, and a brief discussion of some open questions. In particular, we speculate on the consequences of accounting for a larger group of gravitational gauge symmetries, the inclusion of QRFs that transform under them, and how this will lead to more intricate manifestations of subsystem relativity and the observer dependence of gravitational entropy.

\section{Realisation in perturbative quantum gravity: PW = CLPW}
\label{sect:CLPW}

In the simplest setting of the PN approach, we factorise the kinematical Hilbert space and kinematical algebra in those associated to the system $S$, which we ultimately want to describe, 
and one or more reference subsystems. Subsequently, we want to inquire under which conditions we can realise Hamiltonian constraints of the type in Eq.~\eqref{2clockconstraint} 
\begin{equation}
    \label{2clockconstraint2}
    \hat{H} = \hat{H}_S + \hat{H}_1 + \hat{H}_2
\end{equation}
in quantum gravity. (Below we will generalise this to an arbitrary number of clocks.) While such constraints and clocks arise naturally in minisuperspace, e.g.\ see \cite{kiefer2007quantum,Ashtekar:1993wb,Bojowald:2010qpa},\footnote{For the use of clock QRFs in that case, see for example \cite{Hohn:2018toe,Hoehn:2020epv,Hohn:2011us}.} we are here after the more interesting case when $S$ is a QFT encoding gravitons, as well as possibly several species of matter degrees of freedom. Specifically, we are interested in scenarios in which $\hat{H}_S$ is a modular Hamiltonian and a type transition of the $S$ algebra occurs along with an intrinsic UV-regularisation of entanglement entropies. In this regard, we have to clarify suitable conditions under which \begin{itemize} 
\item[(a)] it is legitimate to consider only a single constraint, where the gauge diffeomorphism group of gravity is infinite-dimensional, and 
\item[(b)] modular flow aligns with a temporal spacetime diffeomorphism. 
\end{itemize}
This will thus be a hybrid scenario of a field-theoretic system with quantum mechanical clock QRF. For a full account of the bulk diffeomorphism group, field-theoretic frames are needed \cite{Goeller:2022rsx,Carrozza:2022xut,Hoehn:2023axh}.

\subsection{Subregions and constraints in perturbative quantum gravity}
\label{sect:linearisationConditions}

\emph{The following is a summary of the relevant parts of the next chapter regarding gravity to put the results of Ch.~\ref{ch:qrfReview} in the gravitational context. 
The reader interested in more details might simply choose to wait until Ch.~\ref{ch:linearisation} instead.
}

The fact that there are no interactions between $S$ and the clocks in Eq.~\eqref{2clockconstraint2} already suggests that, in a gravitational setting, we must be ignoring backreaction and thus considering a perturbative regime. The background spacetime will also permit us to associate the system $S$ with the field degrees of freedom inside some subregion defined relative to that background structure in the spirit of the algebraic approach \cite{haag2012local,WittenRevModPhys.90.045003} (though see \cite{Witten:2023xze} for a background-independent proposal). 

In the remainder of this work, we thus consider quantum gravity around a background in the $\kappa\to0$ limit, where $\kappa=\sqrt{32\pi \GN}$. Accordingly, we shall be mostly interested in the degrees of freedom of the linearised theory, though, as we explain below, the crossed product generating constraints are of second order in $\kappa$ \cite{Jensen:2023yxy,Kudler-Flam:2023qfl,DeVuyst:2024grw,Kaplan:2024xyk}. This background can be a vacuum spacetime, or one sourced by matter, and the gravity theory may be general relativity or some more general gravity theory \cite{DeVuyst:2024grw}. For the moment, we assume that this background possesses a Killing horizon as this is the case when it is known that the modular flow of a KMS state of the QFT has a geometric interpretation as a spacetime diffeomorphism, addressing (b) above, namely the one corresponding to the boost Killing vector field generating the horizon \cite{haag2012local,Bisognano:1975ih,WittenRevModPhys.90.045003,Sewell:1982zz,sorce2024analyticity}. We comment on more general proposals below.

In this background, we consider two subregions $\mathcal{U}$ and $\mathcal{U}'$ that are causal complements of one another. For example, in \cite{Chandrasekaran:2022cip}, $\mathcal{U}$ and $\mathcal{U}'$ are two complementary static patches in de Sitter space or the left and right exterior region in a maximally extended asymptotically flat Schwarzschild spacetime. In \cite{Kudler-Flam:2023qfl} this was extended to several other types of black hole spacetimes and in \cite{Jensen:2023yxy} it was proposed that $\mathcal{U}$ could be a general subregion in a generic spacetime. 

We denote the QFT Hilbert space of the global spacetime encoding gravitons and matter degrees of freedom with $\mathcal{H}_S$ and identify the algebra $\mathcal{A}_\mathcal{U}\subset\mathcal{B}(\mathcal{H}_S)$ generated by all the bounded QFT operators with exclusive support in $\mathcal{U}$ and invariant under \emph{linearised} bulk diffeomorphisms, as well as any matter gauge symmetry, with the system algebra, i.e.
\begin{equation}
    \mathcal{A}_S=\mathcal{A}_\mathcal{U}\,.
\end{equation}
At leading order in $\kappa$, only the graviton field will transform non-trivially under spacetime diffeomorphisms if the background is a vacuum one \cite{Jensen:2023yxy,DeVuyst:2024grw}. In that case, one can extract the gauge-invariant graviton data via standard methods, such as transverse-traceless modes. When the background is sourced by a non-trivial matter content, typically both matter and gravitons will transform non-trivially under linearised diffeomorphisms \cite{DeVuyst:2024grw}, and gauge-invariant observables can in this case be formulated using dressing methods such as in \cite{Donnelly:2015hta,Donnelly:2016rvo,Frob:2022ciq,Frob:2023gng}.
In line with the general expectation for asymptotically scale invariant quantum field theories, we shall henceforth assume that $\mathcal{A}_S$ is a type $\rm{III}_1$ von Neumann factor \cite{Fredenhagen:1984dc,Buchholz:1986bg,Buchholz:1995gr,haag2012local,Yngvason_2005}. Hence, its commutant $\mathcal{A}_S'$ is also a type $\rm{III}_1$ factor and Haag duality \cite{haag2012local,WittenRevModPhys.90.045003} tells us that we can identify it with the corresponding algebra $\mathcal{A}_{\mathcal{U'}}$ associated with the causal complement $\mathcal U'$.

So far, we have described the linearised theory in $\kappa$. In order to obtain the modular crossed product algebra, we in fact have to go one order higher because on-shell of the background equations of motion, 
the first-order classical constraint associated with any Killing field is identically a boundary term which will be proven in Ch.~\ref{ch:linearisation}
\begin{equation}
    C^{(1)}[\kappa\xi]=\int_\Sigma C^{(1)}_{\kappa\xi}=\int_{\partial\Sigma}B^{(1)}_{\kappa\xi}\,,
\end{equation}
where $C_{\kappa\xi}^{(1)}$ is the first-order constraint current associated with Killing field $\xi$, $B^{(1)}_{\kappa\xi}$ is some boundary term (the first-order ADM Hamiltonian in general relativity) and $\Sigma$ is a global Cauchy slice \cite{DeVuyst:2024grw} (see also \cite{fischer1980structure,Abbott:1981ff} for the case of pure vacuum general relativity). In particular, for spatially closed spacetimes, $C^{(1)}[\kappa\xi]$ vanishes \emph{identically}.

The classical constraint associated with $\xi$ only has a non-trivial bulk contribution at second order in $\kappa$ 
\begin{equation}\label{2ndordercon}
    C^{(2)}[\kappa\xi]=H_\xi-\int_{\partial\Sigma} B^{(2)}_{\kappa\xi}\,,
\end{equation}
where (on-shell of the first-order equations of motion and boundary conditions) $H_\xi$ is given by the Killing boost Hamiltonian 
\begin{equation}\label{boostgen}
H_\xi=\int_\Sigma (\epsilon^0)^\mu T_{\mu\nu}\xi^\nu\,,
\end{equation}
with $\epsilon^0$ the volume form of the background metric $g_0$ and $T_{\mu\nu}$ a stress-energy tensor of all fields, including gravitons \cite{DeVuyst:2024grw}. 
The crux is that in the quantum theory $\beta \hat{H}_\xi$ for some $\beta\geq0$ is the modular Hamiltonian associated with some global QFT state $\ket{\psi}_S\in\mathcal{H}_S$ that is cyclic and separating for $\mathcal{A}_S=\mathcal{A}_\mathcal{U}$ \cite{haag2012local,Bisognano:1975ih,WittenRevModPhys.90.045003,Sewell:1982zz,sorce2024analyticity}, and we identify it as the system Hamiltonian:
\begin{equation}
    \hat{H}_S=\hat{H}_\xi\,.
\end{equation}
The boundary piece can be interpreted as the second-order ADM Hamiltonian \cite{DeVuyst:2024grw,Kudler-Flam:2023qfl,Faulkner:2024gst}, 
\begin{equation}
    H_{\rm ADM}^{(2)}=\int_{\partial\Sigma}B^{(2)}_{\kappa\xi}\,,
\end{equation}
and it is given by a sum of Hamiltonians, one for each disconnected piece of the asymptotic boundary. For example, in the maximally extended asymptotically flat Schwarzschild spacetime, there is a left and a right asymptotic boundary and $H_{\rm ADM}^{(2)}=H_R-H_L$ \cite{Chandrasekaran:2022cip}, so that the classical constraint reads
\begin{equation}
    C^{(2)}[\kappa\xi]= H_S-H_R+H_L
\end{equation}
and reproduces the form Eq.~\eqref{2clockconstraint2} with the left and right ADM Hamiltonians assuming the role of the clock Hamiltonians. The relative minus sign between $H_R$ and $H_L$ traces back to the fact that the Killing flow generated by the boost field $\xi$ is future-pointing in the right region and past-directed in the left one (see Fig.~\ref{Figure: Schwarzschild both side boost}). 
It is important that $H_{R,L}$ is \emph{linear} in the second-order metric perturbations \cite{DeVuyst:2024grw,Kudler-Flam:2023qfl}, which means that its spectrum is unbounded in both directions and so $\hat{H}_L, \hat{H}_R$ correspond to \emph{ideal} clock QRFs on the boundary.\footnote{More precisely, this requires a regularisation of the ADM Hamiltonians, $\hat{H}_{R,L}\to \hat{H}_{R,L}-M_0$ to account for the diverging black hole mass $M_0$ as $\GN\to0$. 
$\hat{H}_{R,L}$ are not necessarily non-degenerate on the Hilbert space of second-order fluctuation variables. However, one can refactorise the Hilbert space of the second-order fluctuations such that $\hat{H}_{R,L}$ act only on a $L^2(\mathbb{R})$ factor of it, thereby turning it into an ideal clock Hamiltonian. See \cite[section 5]{Chandrasekaran:2022cip} for discussion. } 

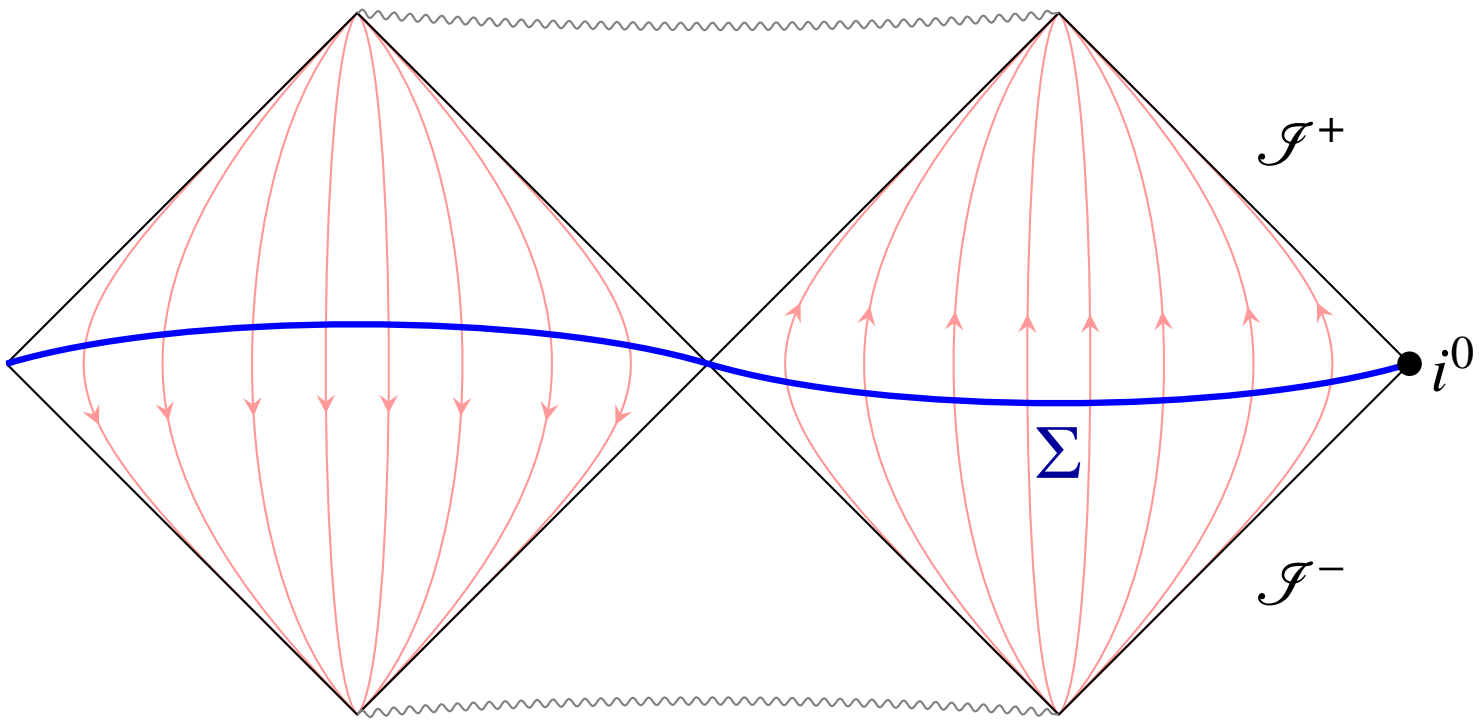
\begin{figure}
    \centering
    \begin{tikzpicture}[scale=1.16]
        \begin{scope}[red!40!white]
            \foreach \i in {0.3,1,1.85,2.6} {
                \draw[postaction={decorate,decoration={markings,mark=at position .57 with {\arrow[scale=1.1]{stealth}}}}] (2,2) .. controls ({2-0.8*\i},{2-0.8*\i}) and ({2-0.8*\i},{0.8*\i-2}) .. (2,-2);
                \draw[postaction={decorate,decoration={markings,mark=at position .57 with {\arrow[scale=1.1]{stealth}}}}] (2,2) .. controls ({2+0.8*\i},{2-0.8*\i}) and ({2+0.8*\i},{0.8*\i-2}) .. (2,-2);

                \draw[postaction={decorate,decoration={markings,mark=at position .57 with {\arrow[scale=1.1]{stealth}}}}] (6,-2) .. controls ({6-0.8*\i},{0.8*\i-2}) and ({6-0.8*\i},{2-0.8*\i}) .. (6,2);
                \draw[postaction={decorate,decoration={markings,mark=at position .57 with {\arrow[scale=1.1]{stealth}}}}] (6,-2) .. controls ({6+0.8*\i},{0.8*\i-2}) and ({6+0.8*\i},{2-0.8*\i}) .. (6,2);
            }
        \end{scope}
        \draw (0,0) -- (2,2) -- (6,-2) -- (8,0) -- (6,2) -- (2,-2) -- (0,0);
        \draw[decorate,decoration={snake,amplitude=0.7pt,segment length=3pt},gray] (2,2) .. controls (3,1.9) and (5,1.9) .. (6,2);
        \draw[decorate,decoration={snake,amplitude=0.7pt,segment length=3pt},gray] (2,-2) .. controls (3,-1.9) and (5,-1.9) .. (6,-2);
        \draw[very thick, blue] (4,0) .. controls (3,0.3) and (1,0.3) .. (0,0);
        \draw[very thick, blue] (4,0) .. controls (5,-0.3) and (7,-0.3) .. (8,0) node[midway,below,blue!60!black] {\large$\Sigma$};
        \fill (8,0) circle (0.07) node[right] {$i^0$};
        \node[above right] at (7,1) {$\mathscr{I}^+$};
        \node[below right] at (7,-1) {$\mathscr{I}^-$};
    \end{tikzpicture}
    \caption[Killing flow lines of the maximally extended Schwarzschild spacetime]{Depicted is the maximally extended Schwarzschild spacetime together with its time Killing flow lines. The Killing boost Hamiltonian $H_\xi$ simultaneously maps the Cauchy slice $\Sigma$ forwards in time in the right region and backwards in time in the left region. The role of the clocks can here be played by the ADM Hamiltonian defined the right and left asymptotic boundary $H_{\rm ADM}^{(2)}=H_R-H_L$ with the relative minus sign accounting for the opposite directions of the Killing vector $\xi$ in both regions.}
    \label{Figure: Schwarzschild both side boost}
\end{figure}

When the spacetime is spatially closed, such as de Sitter space, on the other hand, no intrinsic gravitational ADM boundary clocks are present and the second-order constraint would just be given by $\hat{H}=\hat{H}_S$. It turns out that the modular flow generated by $\hat{H}_S$ acts ergodically on $\mathcal{A}_\mathcal{U}=\mathcal{A}_S$ \cite{Chandrasekaran:2022cip,Chen:2024rpx} and this means that the content of $\mathcal U$ that is invariant under this constraint is trivial
\begin{equation}
    \mathcal{A}_S^H=\mathbb{C} \mathds{1}\,.
\end{equation}
To remedy this issue, CLPW introduced an observer equipped with a quantum clock in each of the two complementary static patches $\mathcal U,~\mathcal U'$ such that each timelike worldline connects the past with the future tip of the respective static patch \cite{Chandrasekaran:2022cip}. 
This shifts the stress-energy tensor in Eq.~\eqref{boostgen} by the clock contributions, $H_\xi\to H_\xi+ H_1- H_2$, where $i=1,2$ labels the clock Hamiltonians in the two patches. In this case, there is no reason for $\hat{H}_i$ to be unbounded or non-degenerate and so the clocks need not be ideal. When the worldlines coincide with Killing flow lines generated by the cosmological horizon boost vector field, 
these clocks measure that boost time and the relative minus sign between the clock Hamiltonians again accounts for the relative orientation between the direction of time evolution in the two patches \cite{DeVuyst:2024grw,Jensen:2023yxy,Chandrasekaran:2022cip,Witten:2023xze} (see Fig.~\ref{Figure: de Sitter boost}). This once more reproduces a Hamiltonian constraint of the form Eq.~\eqref{2clockconstraint2} and in this case one does obtain non-trivial boost-invariant algebras for both $\mathcal U,~\mathcal U'$ from the crossed product construction. Clearly, the observers' clocks are QRFs of exactly the type we described in Sect.~\ref{sect:POVMs}.

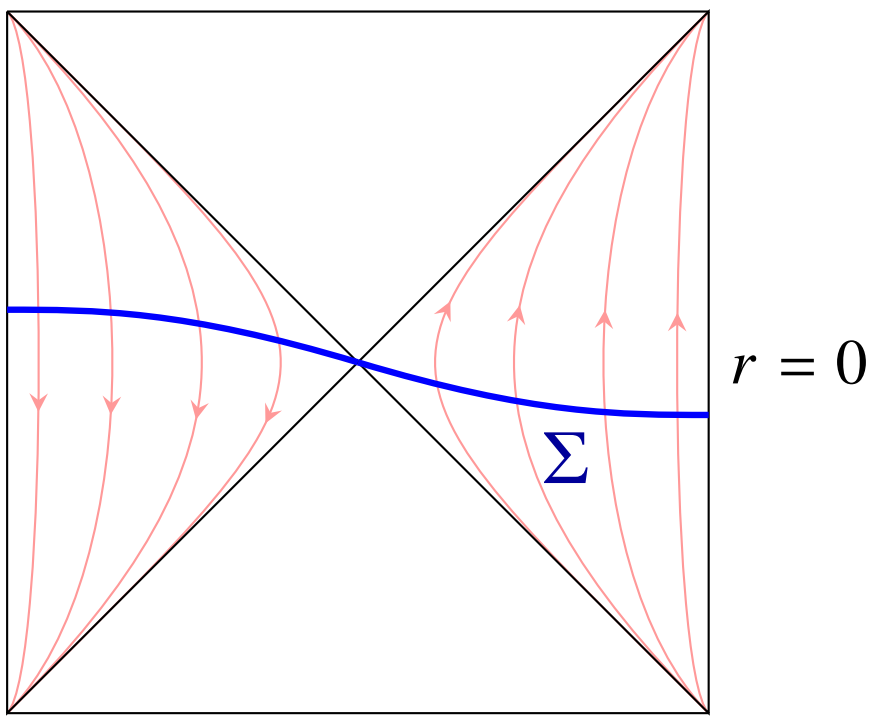
\begin{figure}
    \centering
    \begin{tikzpicture}[scale=1.16]
        \begin{scope}[red!40!white]
            \foreach \i in {0.3,1,1.85,2.6} {
                \draw[postaction={decorate,decoration={markings,mark=at position .57 with {\arrow[scale=1.1]{stealth}}}}] (2,2) .. controls ({2+0.8*\i},{2-0.8*\i}) and ({2+0.8*\i},{0.8*\i-2}) .. (2,-2);

                \draw[postaction={decorate,decoration={markings,mark=at position .57 with {\arrow[scale=1.1]{stealth}}}}] (6,-2) .. controls ({6-0.8*\i},{0.8*\i-2}) and ({6-0.8*\i},{2-0.8*\i}) .. (6,2);
            }
        \end{scope}
        \draw (2,2) -- (6,-2) -- (6,2) -- (2,-2) -- (2,2);
        \draw (2,2) -- (6,2);
        \draw (2,-2) -- (6,-2);
        \draw[very thick, blue] (4,0) .. controls (5,-0.3) and (5.5,-0.3) .. (6,-0.3) node[midway,below,blue!60!black] {\large$\Sigma$};
        \draw[very thick, blue] (4,0) .. controls (3,0.3) and (2.5,0.3) .. (2,0.3);
        \node[right] at (6,0) {$r=0$};
    \end{tikzpicture}
    \caption[Killing flow lines of the static patch in de Sitter]{The static patch of de Sitter space depicted with its Killing flow lines. The killing flow generated by $H_\xi$ moves the cauchy slice $\Sigma$ forwards in time in the right patch but backwards in time in its complement, the left patch. 
    The clocks measuring the boost time would be $\hat{H}_1$ in the right patch and $\hat{H}_2$ in the left patch respectively. One can think of them being localised along the $r=0$ worldlines. The backwards evolution in the complement leads to a relative minus sign between the two clock Hamiltonians.}
    \label{Figure: de Sitter boost}
\end{figure}

Operationally, we can assume that each observer can probe the observables in the vicinity of their worldline. The timelike tube theorem \cite{Borchers1961,Araki:1976zv,Strohmaier:2023hhy,Strohmaier:2023opz,Witten:2023qsv} asserts that they can then also access the entire algebra associated with the `timelike envelope' of their wordline. This is the causal region defined by all the events that can be reached by deforming the original worldline, while keeping its endpoints fixed and preserving the timelike nature of the worldline. For an observer in de Sitter space, this envelope will agree with its entire static patch. The timelike tube theorem thereby supports an operational interpretation of the entropies that will be associated with such regions. 

Let us now come to two related questions, namely (a) above and:
\begin{itemize}
    \item[(c)] why should one impose second-order constraints, Eqs.~\eqref{2clockconstraint2} and~\eqref{2ndordercon}, when we are taking the $\kappa\to0$ limit and are thus interested in the linear-order theory?
\end{itemize}
We will discuss these questions and answer options at length in the next chapter based on \cite{DeVuyst:2024grw}. In a nutshell, there is an essentially unambiguous answer 
for spatially closed spacetimes in general relativity with isometries: a linearised solution is a valid approximation to an exact solution  \emph{if and only if} all second-order Killing 
symmetry generators, called Taub charges \cite{Taub1,taub2011variational}, vanish \cite{fischer1980structure,Arms:1982ea,Marsden_lectures}. The boost constraint happens to be one of 
those and crucially there is just a \emph{finite number} of them, one for each independent Killing field. When the first-order in $\kappa$ fields do not satisfy these constraints, the linearised 
solution cannot be integrated to an exact one. However, we can safely ignore all other infinitely many second-order diffeomorphism constraints as far as a consistent embedding of the linearised 
theory into the full non-linear theory is concerned.  
The constraints Eqs.~\eqref{2clockconstraint2} and~\eqref{boostgen} are thus to be understood as one of a finite number of necessary and sufficient 
stability conditions for perturbation theory to avoid spurious solutions. This is the output of the subject of linearisation instabilities \cite{Deser:1973zza,Moncrief1,Moncrief:1976un,Arms1,Arms:1979au,Arms:1986vk,Saraykar:1981qm}. 
While these are classical results, there are strong arguments for also imposing these constraints as stability conditions in the quantum theory \cite{Moncrief:1978te,Moncrief:1979bg,Losic:2006ht,Higuchi:1991tk,Higuchi:1991tm,Kaplan:2024xyk}. 
Furthermore, the original instability theorems pertain to general relativity, however, it appears likely that similarly strong results  hold in arbitrary generally covariant theories in spatially closed spacetimes \cite{DeVuyst:2024grw}. 
Finally, the isometries  are now typically broken down by the presence of the observers to a form $\mathbb{R}\times G$, for some compact group $G$ \cite{Chandrasekaran:2022cip}, where $\mathbb{R}$ corresponds to the boost translations. 
Given the compactness of $G$ and the direct product structure, expanding the QRFs to account for $G$ \cite{delaHamette:2021oex} will however not affect the crossed product type transition or the discussion qualitatively otherwise. 
In that sense, it is legitimate to ignore them here.\footnote{In the operational approach to QRFs, which does not impose constraints on states, these isometries have been encompassed in the crossed products of \cite{Fewster:2024pur}; 
such crossed products were also considered in \cite{AliAhmad:2024eun}. Encompassing them in an approach that does impose constraints on states also, as likely appropriate in gravity, would build upon \cite{delaHamette:2021oex}. }

In the absence of isometries or the presence of boundaries (with interesting boundary conditions), no instabilities arise and no second-order constraint is necessary in order to ensure consistency of the 
first-order theory \cite{DeVuyst:2024grw,Deser:1973zzb,choquet1979maximal,fischer1980structure,Arms:1982ea,Marsden_lectures}.
One must thus argue differently why one would still want to consider second-order constraints of the form Eq.~\eqref{2clockconstraint2} and why considering only a single constraint or finite number of them, 
as done in practice, is legitimate. As we argue in Ch.~\ref{ch:linearisation}, this will depend on whether one is also interested in certain second-order observables, 
such as in \cite{Kudler-Flam:2023qfl,Faulkner:2024gst,KirklinGSL}, though strictly speaking this case still stands on arguably less robust grounds than the spatially compact one with isometries. 

It is also not known in general under which conditions modular flow of a QFT algebra admits a geometric interpretation. However, there is a `geometric modular flow conjecture' asserting that the diffeomorphism generated by a vector field that appears boost-like near the boundary of a general subregion in a spacetime with or without isometries will agree infinitesimally with the modular flow of \emph{some} KMS state and so can be used for building crossed products \cite{Jensen:2023yxy,sorce2024analyticity}.

In the sequel, we shall simply work with constraints of the form Eq.~\eqref{2clockconstraint2}, without further specifying whether we work in a spacetime with or without boundary and whether or not an exact boost Killing field exists.  
We note the various levels of justification for considering such constraints mentioned above (with an essentially unambiguous justification for spatially closed spacetimes with boost isometries). 
Henceforth, we also assume that $\hat{H}_S$ is a modular Hamiltonian, while $\hat{H}_i$ could thus be an internal or ADM boundary clock Hamiltonian, depending on the situation.

\subsection{PW = CLPW}
\label{sect:PWCLPW}

Let us now clarify more precisely that what CLPW \cite{Chandrasekaran:2022cip} and follow-up works such as Jensen--Sorce--Speranza (JSS) \cite{Jensen:2023yxy} call an observer is precisely a temporal QRF according to the perspective-neutral approach reviewed in the previous chapter. 
We will briefly demonstrate that the description of constrained states and observables used in these works is equivalent to the (expanded form of the) Page-Wootters (PW) formalism underlying that approach, as reviewed in Sect.~\ref{sect:PW}. This is the basis for the informal slogan in the title of this section. We will build upon this observation in subsequent sections to generalise the construction to arbitrarily many observers/QRFs. 

\subsubsection{Map to co-invariant representation is Page-Wootters reduction}\label{sect:PW=CLPW}

\begin{figure}
\centering
    \begin{tikzcd}[column sep=3em, row sep=3em]
    & \mathcal{H}_\text{ext}
    \ar[blue, dr,"\prod_{i}\Pi_i"]
    \ar[orange, dl,"\hat{H}^{\text{ext}}=0", swap]
    &
    \\
    \mathcal{H}^{\text{ext}}_{\text{phys}} 
    \ar[blue, dr, "\prod_{i}\Pi_i"']
    && 
    \mathcal{H}_\text{kin}
    \ar[orange, dl,"\hat{H}=0"]
    \\
    & \mathcal{H}_\text{phys}
    &
    \\
    &\phantom{\mathcal{H}}&
    \end{tikzcd}
    \qquad 
    \begin{tikzcd}[column sep=3em, row sep=3em]
    & \mathcal{A}^\text{ext}_{SC}
    \ar[blue, dr,"\prod_{i}\Pi_i"]
    \ar[orange, dl,"\hat{H}^{\text{ext}}=0", swap]
    &
    \\
    \mathcal{A}^{H^\text{ext}}_{SC} 
    \ar[blue, dr, "\prod_{i}\Pi_i"']
    && 
    \mathcal{A}_{SC}
    \ar[orange, dl,"\hat{H}=0"]
    \\
    & \mathcal{A}^H_{SC}
    \ar[black, d, "r"]
    &
    \\
    &
    r(\mathcal{A}^H_{SC})
    &
    \end{tikzcd}
    \caption[Commutative diagram of imposing the constraints]{Commutative diagram showing two orders in which constraints may be imposed.  CLPW \cite{Chandrasekaran:2022cip} and JSS \cite{Jensen:2023yxy} move counterclockwise from the top, imposing non-idealness (bounded energy) of the clocks only after the constraint is implemented.  Our approach starts with the kinematical Hilbert space $\mathcal{H}_{\rm kin}$, where clocks already have the final restriction on their energy spectra in place, and imposes the constraint on this.  This diagram shows a comparison at the gauge invariant level, culminating on the physical Hilbert space. An analogous diagram  instead implements the gauge constraint via gauge fixing, for instance culminating in the reduced perspective of frame $C_2$, as we do in the main text below. The diagram on the right shows the similar two orders of imposing the constraints on the algebras.}
    \label{fig: commutative constraints}
\end{figure}
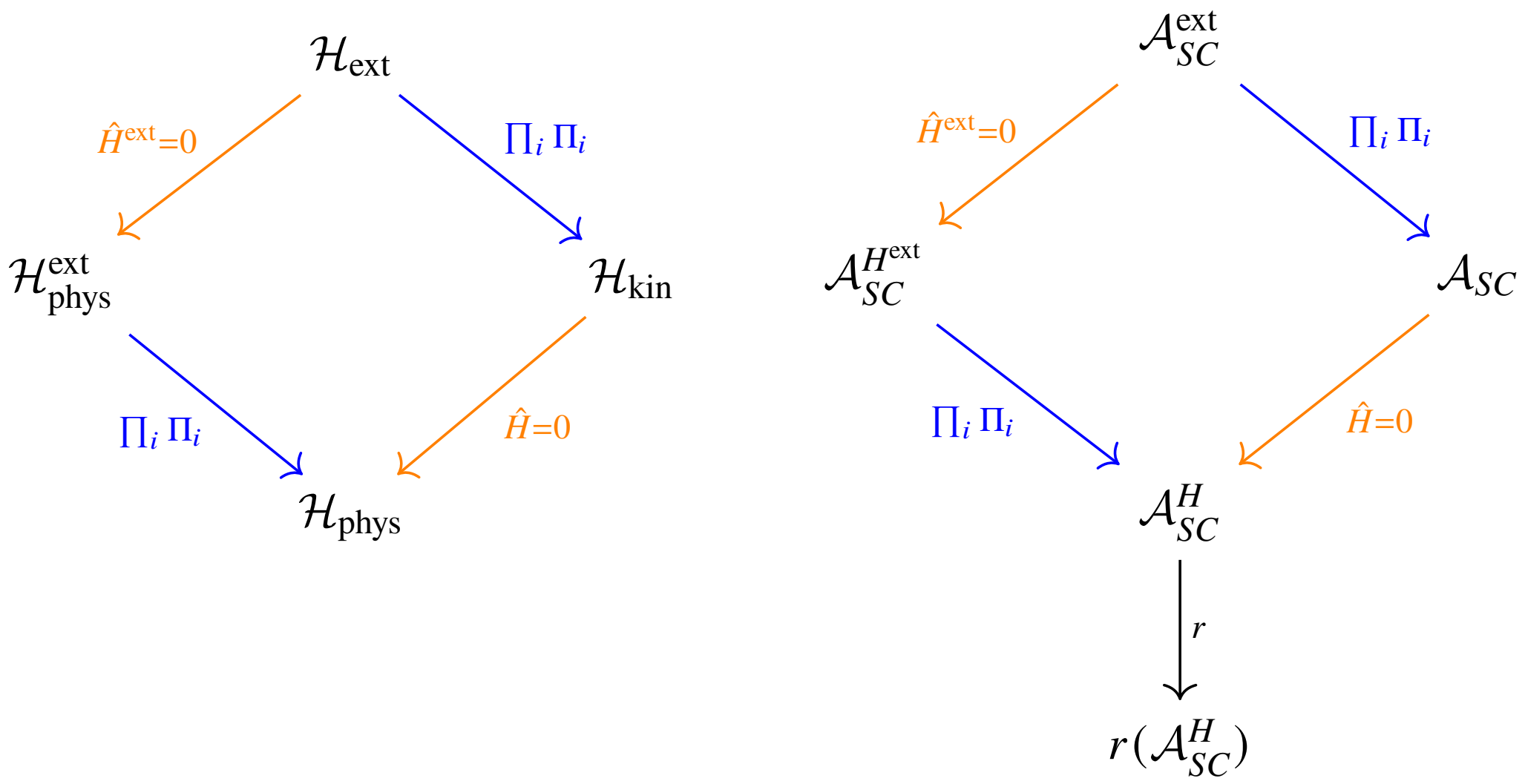

In both \cite{Chandrasekaran:2022cip,Jensen:2023yxy} the clocks are first treated as ideal, and only after deriving the relevant density operators are projectors included to enforce the energy bounds of the observer Hamiltonian (in their case, reducing the spectra from the full real line to values on a half-line).  The perspective-neutral approach reviewed in Sect.~\ref{sect:POVMs}, by contrast, directly begins with a kinematical Hilbert space on which the clock frames already have their final energy restrictions and thus may already be non-ideal (having limited spectral ranges), and then  implements the constraint by mapping states and operators to the physical Hilbert space and/or gauge-fixed `reduced' Hilbert spaces corresponding to the internal frame perspectives.  Relative to us, we therefore say that \cite{Chandrasekaran:2022cip,Jensen:2023yxy} consider an `extended' kinematical Hilbert space and constraint operator to start with, which we indicate with the label `ext':
\begin{equation}
    \label{extcon}
    \mathcal{H}_{\text{ext}}:= \mathcal{H}_{S}\otimes L^2(\mathbb{R})_1 \otimes L^2(\mathbb{R})_{2}, \qquad \hat{H}^{\text{ext}}:=\hat{H}_{S}+\hat{H}^{\text{ext}}_{1}-\hat{H}^{\text{ext}}_{2}.
\end{equation}
The relative minus sign again accounts for the different relative direction of time evolution in $\mathcal{U},~\mathcal{U}'$, assuming clock $C_2$ lives in $\mathcal{U}'$.
$\hat{H}^{\text{ext}}_{1}$ and $\hat{H}^{\text{ext}}_{2}$ are therefore unbounded ideal clock frame Hamiltonians. The final output of both routes coincides, as we now explain, see Fig.~\ref{fig: commutative constraints}. 

The relation to our Hamiltonians is given by
\begin{equation}
    \hat{H}_i=\Pi_i\,\hat{H}_i^{\rm ext}
\end{equation}
with projector onto the ultimately permitted energy intervals of clock $C_i$
\begin{equation}
    \label{piext}
    \Pi_i=\sum_\alpha\Theta(\epsilon_{\rm max}^{i,\alpha}-\hat{H}_i)\Theta(-\epsilon^{i,\alpha}_{\rm min}+\hat{H}_i)\,,
\end{equation}
where $\alpha$ sums over the different possible non-overlapping intervals (in \cite{Chandrasekaran:2022cip} only a single interval was used). Similarly, we have
\begin{equation}
    \mathcal{H}_{\rm kin}=\Pi_1\,\Pi_2\left(\mathcal{H}_{\rm ext}\right)=\mathcal{H}_S\otimes\mathcal{H}_1\otimes\mathcal{H}_2,
\end{equation}
with $\mathcal{H}_i=\bigoplus_\alpha L^2(\sigma_i^\alpha)$, where $\sigma^\alpha_i=[\epsilon_{\rm min}^{i,\alpha},\epsilon_{\rm max}^{i,\alpha}]$, and for the clock states
\begin{equation}\label{tprojection}
    \ket{t}_i=\Pi_i\,\ket{t}_i^{\rm ext}\,.
\end{equation}
Note that the projection does not affect the covariance properties in Eq.~\eqref{eq:clockcov}, but is responsible for the clock state fuzziness in Eqs.~\eqref{eq:chi} and~\eqref{eq:fuzzy}.

In the case of  ideal frames, the  Hilbert space of co-invariants, as discussed in \cite[section 4.2]{Chandrasekaran:2022cip} is isomorphic to a simple tensor product of the QFT Hilbert space and one frame factor, say that of clock $C_1$; it thus removes clock $C_2$ in the complementary patch $\mathcal{U}'$.  This is implemented via a certain $T$ map
from (extended) kinematical states to a representation of co-invariants. Let us directly generalise it to non-ideal clocks and show that it is equivalent to Page-Wootters reduction. The map is
\begin{equation}
    \label{eq: T map}
T_2: \mathcal{H}_{\rm kin}\longrightarrow
\mathcal{H}_{S}\otimes \mathcal{H}_1\,,
\end{equation}
reading in our notation and conventions \cite[Eq.~(4.10)]{Chandrasekaran:2022cip}
\begin{eqnarray}\label{eq:isom}
    T_2\ket{\psi}=\int_\mathbb{R}\dd{t}e^{-it(\hat{H}_S+\hat{H}_1)}\ket{\psi(t)}\,,
\end{eqnarray}
where $\ket{\psi}\in\mathcal{H}_{\rm kin}$ and $\ket{\psi(t)}=\left(\bra{t}_2\otimes \mathds{1}_{S1}\right)\ket{\psi}$.
Clearly, using the clock covariance in Eq.~\eqref{eq:clockcov}
\begin{eqnarray}\label{PWred2}
    T_2\ket{\psi}=\mathcal{R}'_2(0)\,\Pi_{\rm phys}\,\ket{\psi}\underset{\eqref{MR1}}{=}\mathcal{R}_2(0)M\ket{\psi}\,,
\end{eqnarray}
where $\Pi_{\rm phys}$ is the coherent group averaging map Eq.~\eqref{eq:piphys} (updated in the obvious way to accommodate two clocks) and $\mathcal{R}'_2(0)$ is the Page-Wootters reduction map as in Eq.~\eqref{R1}, however, for clock $C_2$ reading $\tau_2=0$. The ideal case of CLPW is recovered by setting $\Pi_i=\mathds{1}_i$. Hence, the $T$ map from the (extended) kinematical Hilbert space to a co-invariant representation invoked by CLPW \cite[Eq.~(4.10)]{Chandrasekaran:2022cip} is equivalent to first going perspective-neutral via group averaging (or $M$) and then ``jumping into the clock $C_2$'s perspective when it reads $\tau_2=0$'' via a Page-Wootters reduction.

Written this way, it is clear that the action of $T_2$ implements the constraint Eq.~\eqref{2clockconstraint2} in the form ${\hat{H}=\hat{H}_S+\hat{H}_1-\hat{H}_2}$. Nevertheless, it is  somewhat instructive to double check that this also holds for non-ideal clocks,
\begin{equation}
    T_2 \hat{H} \ket{\psi}=0\,,\qquad \forall\,\ket{\psi}\in\mathcal{H}_{\rm kin}\,,
\end{equation}
which we briefly do in App.~\ref{app_doublecheck}. Hence,
\begin{eqnarray}
    T_2\hat{H}_2\ket{\psi} = T_2(\hat{H}_S+\hat{H}_1)\ket{\psi} = (\hat{H}_S+\hat{H}_1)T_2\ket{\psi}\,.\label{tihi}
\end{eqnarray}
Now $\Pi_2=\mathds{1}$ on $\mathcal{H}_{\rm kin}$. However, by Eq.~\eqref{tihi}, this turns into a non-trivial projector for the internal frame perspective
\begin{eqnarray}\label{TP}
T_2\Pi_2\ket{\psi}=\Pi_{|2}T_2\ket{\psi}\,,
\end{eqnarray}
where we recover Eqs.~\eqref{pi1} and~\eqref{eq:reducedProjector} (with the appropriate minus signs for $H=\hat{H}_S+\hat{H}_1-\hat{H}_2$)
\begin{eqnarray}\label{eq:nontrivialProj}
    \Pi_{|2}=\sum_\alpha\Theta(\epsilon_{\rm max}^{2,\alpha}-\hat{H}_S-\hat{H}_1)\Theta(-\epsilon^{2,\alpha}_{\rm min}+\hat{H}_S+\hat{H}_1)\,.
\end{eqnarray}
In other words, we recover the reduced Hilbert space in $C_2$-perspective of Sect.~\ref{sect:QRFchanges}
\begin{eqnarray}\label{eq:reducedHilbertSpace}
   \mathcal{H}_{|2}\equiv T_2\left(\mathcal{H}_{\rm kin}\right) = \mathcal{R}_2(\tau)\left(\mathcal{H}_{\rm phys}\right) = \Pi_{|2}\left(\mathcal{H}_{S} \otimes \mathcal{H}_{1}\right)\,,
\end{eqnarray}
i.e.\ a subspace of $\mathcal{H}_S\otimes\mathcal{H}_1$ when $C_2$ is non-ideal and so $\Pi_{|2}$ is a non-trivial projector. By contrast, when $C_2$ is ideal, $\Pi_{|2}=\mathds{1}_{S1}$, and we recover the \emph{initial} result of \cite[section 4.2]{Chandrasekaran:2022cip}. 

In particular, had we started like CLPW with $\mathcal{H}_{\rm ext}$, first implemented the constraint $\hat{H}^{\rm ext}$ via $T^{\rm ext}_2$ (defined in the obvious way) and \emph{then} imposed the restrictions $\Pi_i$ on the clock energy spectra, we would find in place of Eq.~\eqref{TP}
\begin{equation}\label{text1}
    T_2^{\rm ext}\Pi_1\Pi_2\ket{\psi}_{\rm ext}=\Pi_1\Pi_{|2}T_2^{\rm ext}\ket{\psi}_{\rm ext}\,,
\end{equation}
 where $\Pi_i$ is now a non-trivial projector on $\mathcal{H}_{\rm ext}$. However, thanks to Eq.~\eqref{tprojection},
 \begin{equation}\label{text2}
     T_2^{\rm ext}\Pi_1\Pi_2\ket{\psi}_{\rm ext}=T_2\ket{\psi}\,,
 \end{equation}
with $\ket{\psi}\in\mathcal{H}_{\rm kin}$, and so it is clear that the two routes in Fig.~\ref{fig: commutative constraints} give the same end result. Thus, CLPW's and JSS's observers are nothing but clock QRFs according to the perspective-neutral formalism.

\subsubsection{Reduction of observable algebras} 
\label{sect:algebraReduction}

Let us briefly consider the reduction of the observable algebras $\mathcal{A}^H_{SC_1}$ and \\ $\mathcal{A}^H_{S'C_2}:=\left(\mathcal{A}_S'\otimes \mathds{1}_1\otimes\mathcal{B}(\mathcal{H}_2)\right)^H=(\mathcal{A}^H_{SC_1})'$, corresponding to $\mathcal U$ and $\mathcal U'$, respectively, which are commutants within $\mathcal{A}_{\rm kin}^H$, and check that the procedure by CLPW agrees with the procedure of the perspective-neutral formalism. To determine the representation on the space of co-invariants, CLPW set \cite[section 4.2]{Chandrasekaran:2022cip}
\begin{equation}
    \mathcal{A}T_2\ket{\psi}:=T_2\mathcal{A}_{\rm kin}^H\ket{\psi}\,,
\end{equation}
which we have adapted to our conventions and notation and extended to clocks that are not necessarily ideal. Using Eq.~\eqref{coinvrep}, we thus have
\begin{equation}
\begin{split}
    \mathcal{A}T_2\ket{\psi}&=\mathcal{R}_2(0)M\mathcal{A}_{\rm kin}^H\ket{\psi}=\mathcal{R}_2(0){r}(\mathcal{A}^H_{\rm kin})\Ket{\psi}\\
    &=\mathcal{R}_2(0){r}(\mathcal{A}^H_{\rm kin})\mathcal{R}_2^\dag(0)\mathcal{R}_2(0)\Ket{\psi}\,,
    \end{split}
\end{equation}
so that
\begin{equation}
    \mathcal{A}=\mathcal{R}_2(0){r}(\mathcal{A}^H_{\rm kin})\mathcal{R}^\dag_2(0)\,
\end{equation}
agrees with the Page-Wootters reduced algebras as in \cite[Theorem~3]{Hoehn:2019fsy}. Hence, by Eqs.~\eqref{wrong2}:
\begin{equation}
    \label{eq: T2 reduce SC1}
\begin{split}
    \mathcal{A}^\mathrm{phys}_{SC_1|C_2}&:=\mathcal{R}_2(0){r}(\mathcal{A}^H_{SC_1})\mathcal{R}_2^\dag(0) =\Pi_{|2}\mathcal{A}^H_{SC_1}\\
    &=\Pi_{|2}\Big\langle O_{C_1}^{\tau_1}(\hat{a}_S), e^{-is\hat{H}_1}\,\Big|\,\hat{a}_S\in\mathcal{A}_S; s\in\mathbb{R}\Big\rangle''
    \end{split}
\end{equation}
and by Eq.~\eqref{projalgeb}:
\begin{equation}
    \label{eq: T2 reduce SC2}
    \mathcal{A}^\mathrm{phys}_{S'C_2|C_2}:=\mathcal{R}_2(0){r}(\mathcal{A}^H_{S'C_2})\mathcal{R}_2^\dag(0)
    =\Pi_{|2}\Big\langle \hat{a}',e^{-is(\hat{H}_S+\hat{H}_1)}\,\Big|\,\hat{a}'\in\mathcal{A}_S';s\in\mathbb{R}\Big\rangle''\,\Pi_{|2}\,.
\end{equation}
Both algebras now act on the reduced space in $C_2$-perspective $\mathcal{H}_{|2}$. From the arguments in App.~\ref{app_ginvalg} and Sect.~\ref{sect:vN} it follows that both $\mathcal{A}^\mathrm{phys}_{SC_1|C_2}$ and $\mathcal{A}^\mathrm{phys}_{S'C_2|C_2}$ are type $\rm{II}$ von Neumann factors; they are of type $\rm{II}_1$ if the respective clock has an energy bound from below, 
otherwise they are type $\rm{II}_\infty$, see \cite{Chandrasekaran:2022cip} and Sect.~\ref{Section: arbitrary number of observers}. Furthermore, Haag duality (including the clocks) is preserved by reduction: on $\mathcal{H}_{|2}$ we have
\begin{equation}
    \mathcal{A}^\mathrm{phys}_{SC_1|C_2}=(\mathcal{A}^\mathrm{phys}_{S'C_2|C_2})'
\end{equation}
because the commutant of $\mathcal{A}^H_{SC_1}$ on $\mathcal{H}_S\otimes\mathcal{H}_1$ is $\big\langle \hat{a}',e^{-is(\hat{H}_S+\hat{H}_1)}\,\big|
\, \hat{a}'\in\mathcal{A}'_S; s\in\mathbb{R}\big\rangle''$ and these commutant relations are preserved by projection with $\Pi_{|2}$, yielding $\mathcal{H}_{|2}$ via Eq.~\eqref{eq:reducedHilbertSpace} \cite[EP7, p.~21]{Joneslec}.

Thanks to Eqs.~\eqref{text1} and~\eqref{text2} it can be easily checked that the reduced algebras $\mathcal{A}_{SC_1|2}$ and $\mathcal{A}_{S'C_2|2}$ coincide with the reduced algebras in CLPW upon implementing the clock energy restrictions \cite[Sect.~4.2]{Chandrasekaran:2022cip}.\footnote{In fact, CLPW perform another unitary conjugation in $C_2$-perspective to put $A^\text{phys}_{SC_1|2}$ into a standard crossed product form \eqref{eq:cross}, a step we refrain from here.} 

We will now move on to generalise the construction by CLPW in \cite{Chandrasekaran:2022cip} and JSS in \cite{Jensen:2023yxy} to arbitrarily many observers with clocks using the perspective-neutral framework. 
We will later demonstrate in Sect.~\ref{Section: comparison with previous} how to recover the density operators and entropies obtained in these references from our more general formalism.

\section{Subregion density operators with non-degenerate clocks}
\label{Section: arbitrary number of observers}

Let us now consider a system consisting of quantum fields living in a Hilbert space $\mathcal{H}_S$, and some arbitrary number $n\in\mathbb{N}$ of observers carrying clocks $C_i$, $i=1,\dots,n$, each with non-degenerate continuous spectra $\sigma_i\subset\RR$, 
and so Hilbert spaces $\mathcal{H}_i = L^2(\sigma_i)$ (see Fig.~\ref{Figure: observers in subregion}). We focus initially on the case where the clocks are non-degenerate. Thus the total kinematical Hilbert space is 
\begin{equation}
    \mathcal{H}_{\text{kin}} = \mathcal{H}_S\otimes\bigotimes_{i=1}^n\mathcal{H}_i.
\end{equation}
From here onward, we will now mostly invoke the language of co-invariants when describing constrained states and observables, but, as described in Sect.~\ref{sect:POVMs}, 
using RAQ would lead to an equivalent formulation. 

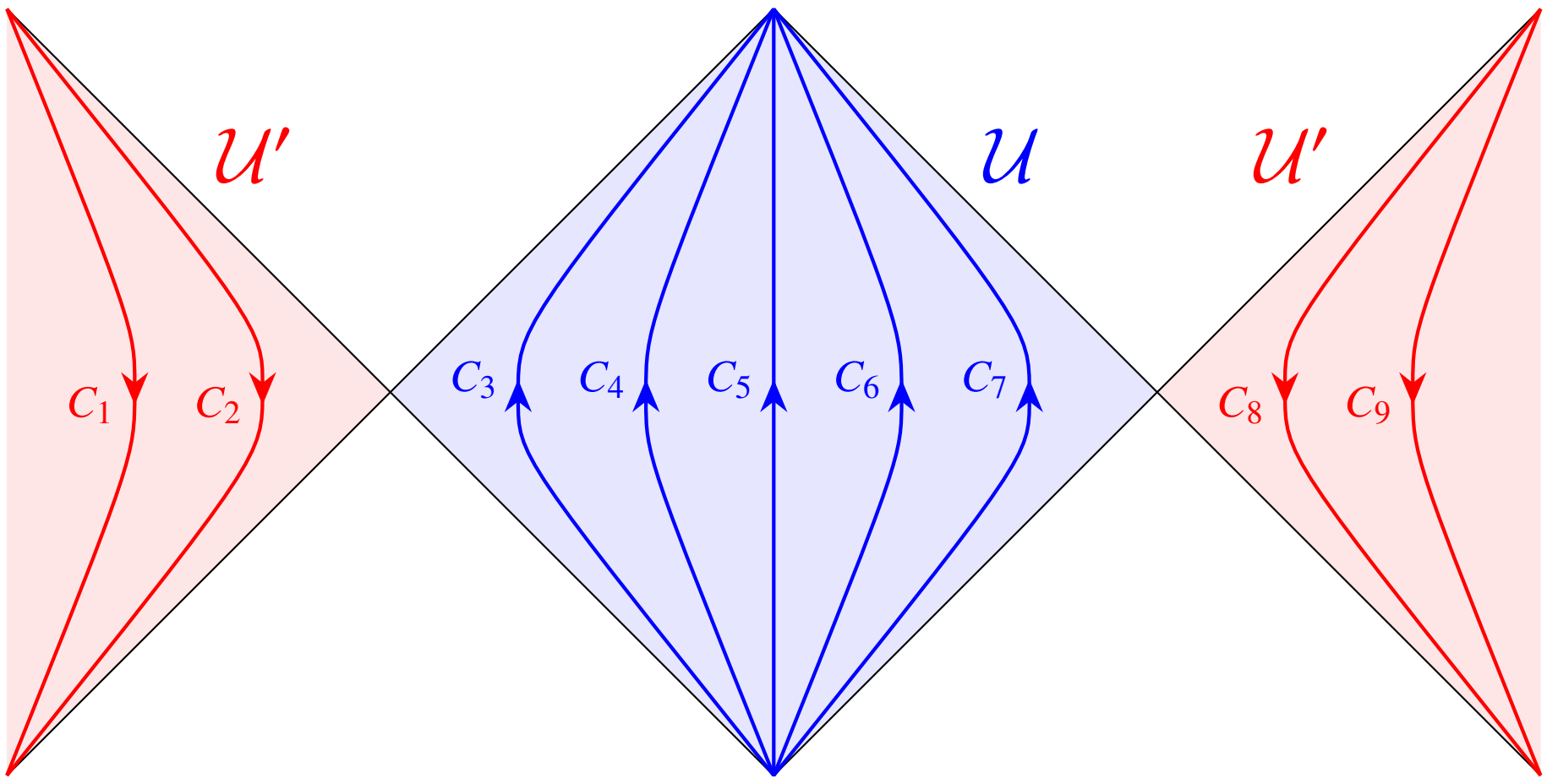
\begin{figure}
    \centering
    \begin{tikzpicture}
        \fill[blue!10] (3,0) -- (6,3) -- (9,0) -- (6,-3) -- cycle;
        \fill[red!10] (3,0) -- (0,3) -- (0,-3) -- cycle;
        \fill[red!10] (9,0) -- (12,3) -- (12,-3) -- cycle;
    
        \draw (0,-3) -- (6,3) -- (12,-3);
        \draw (0,3) -- (6,-3) -- (12,3);

        \begin{scope}[blue, thick]
            \foreach \i in {3,4,5,6,7} {
                \draw (6,3) .. controls ({1+\i},0.5) .. ({1+\i},0);
                \draw[-{Stealth[scale=1.1,angle'=45]}] (6,-3) .. controls ({1+\i},-0.5) .. ({1+\i},0.1) node[left] {\footnotesize$C_\i$};
            }
        \end{scope}
        \begin{scope}[red, thick]
            \foreach \i in {8,9} {
                \draw (12,-3) .. controls ({2+\i},-0.5) .. ({2+\i},0);
                \draw[-{Stealth[scale=1.1,angle'=45]}] (12,3) .. controls ({2+\i},0.5) .. ({2+\i},-0.1) node[left] {\footnotesize$C_\i$};
            }
            \foreach \i in {1,2} {
                \draw (0,-3) .. controls ({\i},-0.5) .. ({\i},0);
                \draw[-{Stealth[scale=1.1,angle'=45]}] (0,3) .. controls ({\i},0.5) .. ({\i},-0.1) node[left] {\footnotesize$C_\i$};
            }
        \end{scope}

        \node[above right, blue] at (7.5,1.5) {\Large$\mathcal{U}$}; 
        \node[above right, red] at (1.5,1.5) {\Large$\mathcal{U}'$}; 
        \node[above left, red] at (10.5,1.5) {\Large$\mathcal{U}'$}; 
    \end{tikzpicture}
    \caption[Low energy gravitational system made up of an effective QFT and an arbitrary number of clocks $C_i$ in a subregion $\mathcal{U}$ and its complement $\mathcal{U}'$]{We consider a low energy gravitational system made up of field degrees of freedom described by an effective QFT, and an arbitrary number of clock degrees of freedom, each of which is carried by a quantum reference frame $C_i$. 
    The clocks are taken to measure time along the modular flow of some fixed QFT state $\ket{\psi_S}$ with respect to the algebra $\mathcal{A}_{\mathcal{U}}$ of QFT operators in a fixed spacetime 
    region $\mathcal{U}$. Heuristically (but not always literally), one may imagine that the clocks evolve along some worldlines resembling the integral curves of a boost in $\mathcal{U}$ or its 
    complement $\mathcal{U}'$. By the timelike tube theorem \cite{Borchers1961,Araki1963AGO,Witten:2023qsv,Strohmaier:2023opz}, each QRF in $\mathcal{U}$ has access to the full regional QFT algebra $\mathcal{A}_S$.}
    \label{Figure: observers in subregion}
\end{figure}

We will assume in this section that all the observers have access to field observables in some fixed spacetime subregion $\mathcal{U}$ or its complement $\mathcal{U}'$. 
Heuristically, one may imagine that the observers are travelling along some worldlines in $\mathcal{U}$ or $\mathcal{U}'$, and that they are somehow able to measure the fields in the vicinities of their worldlines. 
The timelike tube theorem \cite{Borchers1961,Araki1963AGO,Witten:2023qsv,Strohmaier:2023opz} is then what permits them to measure the fields in the rest of $\mathcal{U}$ or $\mathcal{U}'$ (under certain conditions), 
as briefly mentioned in Sect.~\ref{sect:linearisationConditions}.

Each observer will also be assumed to have some amount of access to the degrees of freedom of the clocks of the other observers. At the present level of abstraction, exactly how much access is essentially just an operational specification. But we can use physical and heuristic principles to motivate this specification (although note that the following is non-rigorous and should be taken with a grain of salt). Indeed, suppose we continue to use the picture of observers travelling along worldlines. If an observer Alice can act with the fields in the vicinity of another observer Bob's worldline (invoking the timelike tube theorem), then she also ought to be able to act on Bob with his Hamiltonian -- because the local gravitational constraints allow us to rewrite this Hamiltonian as a field operator supported in Bob's neighbourhood. Also, Alice ought to be able to measure time differences of Bob's clock -- because such time differences can be written in terms of the metric proper time along his worldline (again ultimately due to the gravitational constraints). At the kinematical level, we can just allow her to measure the absolute time of his clock, which will reduce to time differences after imposing gauge invariance. So, Alice can act with all operators on Bob's clock's Hilbert space. More generally, we will assume each observer can act with the full set of operators on some subset $R$ of the available clocks (including their own).\footnote{It should be noted that this line of reasoning will \emph{not} necessarily lead to the same structure in the case of \emph{degenerate} clocks, which we explore further in Sect.~\ref{sect:rhoDeg}.} Despite the heuristic reasoning given here, in the interest of generality we will not make any assumptions about whether the clocks in $R$ are located inside or outside $\mathcal{U}$.

At the level of the low energy gravitational system we are describing, the diffeomorphism, i.e.~gauge constraints of gravity, act on both the fields and the clocks. 
As we emphasised before, for simplicity we assume that there is a single gauge constraint of the form 
\begin{equation}
    \hat{H} = \hat{H}_S+\sum_{i=1}^n \hat{H}_i,
\end{equation}
where $\hat{H}_S$ is the generator of some diffeomorphism acting on the fields and preserving $\mathcal{U}$ and $\mathcal{U}'$, 
and $\hat{H}_i$ is the Hamiltonian of clock $C_i$. The remaining pertinent gauge constraints are assumed to have been already imposed at the level of $\mathcal{H}_\text{kin}$, also see next chapter.
While $\hat{H}_S$ throughout Sect.~\ref{sect:POVMs} could have been arbitrary, 
in particular here we will take it to be the generator of a boost $\xi$ as described in Sect.~\ref{sect:CLPW}, which we will take to correspond to the modular flow of some state of the fields in $\mathcal{U}$; 
since the algebra of the fields is type III, this is necessarily an outer automorphism, so $\hat{H}_S$ cannot be expressed in terms of an operator localised to $\mathcal{U}$.

Let $R\subset \{C_i|i=1,\dots,n\}$ be some subset of the available clocks (which could be for example the set of clocks contained in the region $\mathcal{U}$), and let $R^c := \{C_i|i=1,\dots,n\}\setminus R$ be its complement. 
We are interested in the observables accessible with the clocks $C_i\in R$. As in the previous sections, the algebra of such observables may be formulated as the gauge-invariant subalgebra of kinematical operators acting on the fields and the clocks in $\mathcal{U}$: 
\begin{equation}
    \mathcal{A}_{SR}^H = (\mathcal{A}_S\otimes \mathcal{B}(\mathcal{H}_R))^H,
\end{equation}
where $\mathcal{H}_R=\bigotimes_{C_i\in R}\mathcal{H}_i$, and $\mathcal{A}_S$ is the algebra of field observables with support in $\mathcal{U}$. Picking any particular $C_i\in R$, we can decompose this algebra as
\begin{equation}
    \mathcal{A}_{SR}^H = \Big\langle O^\tau_{C_i}(\hat{a}), \hat{U}_i(t) \,\Big|\, \hat{a} \in \mathcal{A}_S\otimes\mathcal{B}(\mathcal{H}_{R_{\bar{i}}}); t\in \RR\Big\rangle'',
\end{equation}
where $R_{\bar{i}}=R\setminus C_i$, $\mathcal{H}_{R_{\bar{i}}}=\bigotimes_{C_j\in R_{\bar{i}}}\mathcal{H}_j$, and \eqref{eq:relobs}
\begin{equation}
    O^\tau_{C_i}(\hat{a}) = \int_{\mathds{R}} \dd{t} \hat{U}_H(t) (\hat{a} \otimes \dyad{\tau}_i ) \hat{U}_H^\dagger(t) ,\qquad \hat{U}_H(t) = e^{-i t \hat{H}},
\end{equation}
with $\ket{\tau}_i$ being the clock states for $C_i$, and we are omitting identity factors and often rearranging tensor factors to simplify the notation.

The corresponding algebra of physical observables is $r(\mathcal{A}^H_{SR})$, acting on the physical \\ Hilbert space $\mathcal{H}_{\text{phys}}$, obtained by imposing the constraint $\hat{H}=0$ as described in the previous chapter.

Recall the setup from Sect.~\ref{sect:linearisationConditions} where $\hat{H}_S$ generates the modular flow with respect to $\mathcal{A}_S$. We will also take $R^c$ to be non-empty.
Again, intuitively, imposing the constraint $\hat{H}=0$ means that each of the clocks $C_i$ measures \emph{modular time} with respect to $\ket{\psi_S}$ and $\mathcal{A}_{\mathcal{U}}$. 
One may heuristically think of the QRFs as evolving along worldlines generated by the modular flow of the QFT (see Fig.~\ref{Figure: observers in subregion}). We can imagine that each of the clocks located within 
$\mathcal{U}$ is capable of measuring the fields in the vicinity of its worldline, which implies they can measure everything in $\mathcal{A}_{\mathcal{U}}$ by the timelike tube theorem~\cite{Borchers1961,Araki1963AGO,Witten:2023qsv,Strohmaier:2023opz}. 
This motivation does not apply to clocks located outside of $\mathcal{U}$ -- but there is no reason we cannot also use those clocks in what follows.
As described previously in Sect.~\ref{sect:vN} (whose argument extends to arbitrarily many clocks), 
these assumptions guarantee that
\begin{equation}
    r:\mathcal{A}^H_{SR} \to r(\mathcal{A}^H_{SR})
    \label{eq:physicalRep}
\end{equation}
is a faithful representation, and that $r(\mathcal{A}^H_{SR})$ is a type II factor which we will confirm later, also see Sect.~\ref{sect:vN}. Our aim in this section is to 
compute the density operator in the algebra $r(\mathcal{A}^H_{SR})$ corresponding to a physical state $\Ket{\phi}\in\mathcal{H}_{\text{phys}}$. 
In the interest of readability, some key details are reserved for App.~\ref{Appendix: density operator details}.

\subsection{Density operator for one clock}

Because the case of multiple clocks gets rather technical quickly, let us first consider the case where we dress the QFT operators to one clock $C_i$ only, 
hence $R = \{C_i \}$. As for the case of $R$ containing multiple clocks, the first step is to construct a trace.\footnote{Some of the derivations and proofs will be left for the case of multiple clocks in $R$ from Sect.~\ref{Section: trace} onwards.}

We write down the trace for the gauge-invariant kinematical algebra $\mathcal{A}_{SC_i}^H$ (in all cases each of the algebras we are dealing with is a factor, and so have a unique trace up to multiplication by a state-independent constant \cite{Sorce:2023fdx}):
\begin{equation}
    \Tr(\cdot) = e^{S_{0,i}}\bra{\psi_S}\bra{0}_i (\cdot) e^{-\beta H_i} \ket{\psi_S}\ket{0}_i.
    \label{Equation: trace single}
\end{equation}
Here, {$\ket{0}_i$ is the $t = 0$ clock state \eqref{eq:orientationStates} and} $e^{S_{0,i}}$ is some arbitrarily chosen normalisation constant, with $S_{0,i}\in\RR$ (we will give a proper interpretation of this constant later in Sect.~\ref{Subsection: normalisation and type}). 
This functional satisfies all of the required properties of a trace: faithfulness, normality, semifiniteness and the cyclic property (see \cite{Takesaki1979,Witten:2021unn,Chandrasekaran:2022cip,Jensen:2023yxy,Sorce:2023fdx} among many others). 
It may be thought of as a state on the algebra in which the clock $C_i$ is in thermal equilibrium with the fields in the KMS state $\ket{\psi_S}$.

With this trace one can define the density operator for a physical state on $\mathcal{A}_{SC_i}^H$. That is, given a $\Ket{\phi}\in\mathcal{H}_{\text{phys}}$, 
one can define an operator $\rho_\phi\in\mathcal{A}_{SC_i}^H$ such that\footnote{Note that, thanks to the faithfulness of the trace, $\rho_\phi$ is uniquely defined regardless of whether $r$ is faithful.}
\begin{equation}
    \Tr(\rho_\phi \hat{a}) = \Mel{\phi}{r(\hat{a})}{\phi}, \qquad \forall \hat{a} \in\mathcal{A}_{SC_i}^H.
\end{equation}
The following convenient formula for $\rho_\phi$, which holds for any $\tau$, may be confirmed by direct substitution into the above:\footnote{Showing that this is indeed an operator in $\mathcal{A}^H_{SC_i}$ requires the following fact. Suppose $\mathcal{M}$ is a von Neumann algebra acting on a Hilbert space containing states $\ket{\alpha},\ket{\beta},\ket{\gamma}$, with $\ket{\alpha}$ cyclic and separating. Then $\Delta^{-\frac12}_{\alpha}S_{\beta|\alpha}^\dagger S_{\gamma|\alpha}\Delta^{-\frac12}_\alpha$ is an element of $\mathcal{M}$, where $\Delta_\alpha$ is the modular operator of $\alpha$, and $S_{\beta|\alpha},S_{\gamma|\alpha}$ are the relative Tomita operators from $\ket{\alpha}$ to $\ket{\beta},\ket{\gamma}$ respectively (with respect to $\mathcal{M}$). 
This may be shown using, for example, the formulas in~\cite[App. C]{Jensen:2023yxy}, and it is also explicitly demonstrated in App.~\ref{Appendix: density operator details}.}
\begin{equation}
    \rho_\phi = e^{\beta (\hat{H}_S+\hat{H}_i)-S_{0,i}} \int_{\mathbb{R}} \dd{t} e^{-it \hat{H}_i} O^\tau_{C_i}(S^\dagger_{\phi_{|i}(\tau+t)|\psi_S}S_{\phi_{|i}(\tau)|\psi_S}),
\end{equation}
where $S_{\phi_{|i}(t)|\psi_S}$ is the relative Tomita operator \eqref{eq:tomitaRel} between $\ket{\psi_S}$ and the state $\ket*{\phi_{|i}(t)}$ of the system in the perspective of 
$C_i$, for the algebra $\mathcal{A}_{S}$, defined by
\begin{equation}
    S_{\phi_{|i}(t)|\psi_S} \hat{a}_S \ket{\psi_S} = \hat{a}_S^\dagger \ket*{\phi_{|i}(t)} = \hat{a}_S^\dagger \mathcal{R}_i(t)\Ket{\phi}.
\end{equation}
In this way, our formula links the density matrix of the physical state $\Ket{\phi}$ with the modular properties of the QFT in the perspective of $C_i$.

Next, we find the density operator of the state $\Ket{\phi}$ in the \emph{physical} algebra $r(\mathcal{A}_{SC_i}^H)$. To do so, we show later that the trace defined on $\mathcal{A}_{SC_i}^H$ 
leads to a trace on its physical representation $r(\mathcal{A}_{SC_i}^H)$, and furthermore that the corresponding physical density operator is none other than the physical representation of $\rho_\phi$: 
\begin{equation}
    \label{eq:physRhoOne}
    \rho_\phi^{\text{phys}} := r(\rho_\phi) = r\qty(e^{\beta \hat{H}_S}) e^{-S_{0,i}} \int_{\mathbb{R}}\dd{t} V_{i}(t+i\beta) \mathcal{O}^\tau_{C_i}(S^\dagger_{\phi_{|i}(\tau+t)|\psi_S}S_{\phi_{|i}(\tau)|\psi_S}).
\end{equation}
We can map this into an operator in $\mathcal{A}^\mathrm{phys}_{S|C_i}$ (i.e.\ the corresponding algebra in the perspective of $C_i$, defined in~\eqref{Equation: reduced algebra}) using the 
isomorphism between the perspective-neutral and reduced Hilbert spaces:
\begin{equation}
    \label{eq:redRhoOne}
    \begin{split}
        \rho_{\phi|i}(\tau) &= \mathcal{R}_i(\tau)\rho_\phi^{\text{phys}}\mathcal{R}_i^\dagger(\tau)\\
        &= \Pi_{|i}e^{-\beta \sum_{j\ne i} \hat{H}_j-S_{0,i}} \int_{\mathbb{R}}\dd{t} e^{it(\hat{H}_S+\sum_{j\ne i}\hat{H}_j)} S^\dagger_{\phi_{|i}(\tau+t)|\psi_S}S_{\phi_{|i}(\tau)|\psi_S},
    \end{split}
\end{equation}
where \eqref{pi1}
\begin{equation}
    \label{proj}
    \Pi_{|i} = \int_{\sigma_i} \dd{\eps} \delta(\hat{H}_S + \sum_{j \neq i} \hat{H}_j + \eps),
\end{equation}
projecting on the subspace for which $\hat{H}_S + \sum_{j \neq i} \hat{H}_j \in - \sigma_i$, commutes with the rest of this expression. We should point out at this stage the conceptual usefulness of this formula: everything 
now is expressed in the perspective of $C_i$. There is therefore a self-contained story which can be told entirely from the perspective of the clock. It should also be noted that the 
reduced perspective density operator obeys the relational Liouville equation
\begin{equation}
    \rho_{\phi|i}(\tau') = e^{-i(\tau'-\tau)(\hat{H}_S+\sum_{j\ne i} \hat{H}_j)} \rho_{\phi|i}(\tau)e^{i(\tau'-\tau)(\hat{H}_S+\sum_{j\ne i} \hat{H}_j)}.
\end{equation}
Thus, this story is consistent with the relational quantum dynamics picture alluded to earlier {and in particular the PW formalism.}

As we will show in Sect.~\ref{Section: comparison with previous}, our formula for the density operator recovers the more specialised cases investigated in~\cite{Chandrasekaran:2022cip,Jensen:2023yxy}  under the assumptions made there.  
In fact, it is a generalisation of the construction in \cite{Chandrasekaran:2022cip,Jensen:2023yxy} which was applied to product states (and projections thereof with $\Pi_{|i}$), whereas our formula holds for arbitrary global physical states.

Armed with the density operator of the state $\Ket{\phi}$, we can now in principle find its entanglement entropy with
\begin{equation}
    S[\phi] = -\Mel{\phi}{\log\rho_\phi^{\text{phys}}}{\phi} = -\mel*{\phi_{|i}(\tau)}{\log \rho_{\phi|i}(\tau)}{\phi_{|i}(\tau)}.
\end{equation}
In practice, however, the logarithm of the density operator is not simple to compute. Later, we will describe a semiclassical regime in which the calculation simplifies, 
as well as a few examples that fall outside of this regime.

\subsubsection{Normalisation and the type of the algebra}
\label{Subsection: normalisation and type}

Let us comment on the meaning of the constant $S_{0,i}\in\RR$ that went into the definition of the trace in Eq.~\eqref{Equation: trace}. 
The density operator of a state, and its entropy, depend on this constant. Indeed, if we were to change $S_{0,i}\to S_{0,i}'$, 
then the density operators given above would also change by a factor $\exp(S_{0,i}-S_{0,i}')$, and the entropy of any state $\Ket{\phi}$ would change via
\begin{equation}
    S[\phi] \to S[\phi] + S_{0,i}'-S_{0,i}.
\end{equation}
Thus, the freedom to choose $S_{0,i}$ reflects an overall (state-independent) ambiguity in the definition of the entropy. Note that $S[\phi_1]-S[\phi_2]$ is 
invariant under $S_{0,i}\to S_{0,i}'$, for any two states $\Ket{\phi_1},\Ket{\phi_2}$, so the difference in entropies of two states is completely unambiguous.

There are various ways to fix the constant $S_{0,i}$, and so remove the ambiguity entirely. One way is to pick a particular reference state, and choose $S_{0,i}$ such that the entropy 
of the reference state vanishes. For example, if the trace defined above is \emph{finite}, meaning $\Tr(\mathds{1})$ converges, then the ambiguity in $S_{0,i}$ can be fixed by setting
\begin{equation}
    \label{normal1}
    \Tr(\mathds{1}) = e^{S_{0,i}} \bra{0}_ie^{-\beta \hat{H}_i}\ket{0}_i = 1,
\end{equation}
i.e.\ 
\begin{equation}
    \label{normal2}
    S_{0,i} = -\log \frac{Z_i}{2\pi}, \qq{where} Z_i := 2\pi\bra{0}_ie^{-\beta \hat{H}_i}\ket{0}_i = \int_{\sigma_i} \dd{\varepsilon} e^{-\beta \varepsilon}.
\end{equation}
Note that the $\varepsilon$-integral in $Z_i$ needs to converge, which means there must be a lower bound on the energy spectrum $\sigma_i$ of the clock. With this normalisation, 
the maximally mixed state (i.e.\ the state with maximal entropy) on the gauge-invariant algebra $\mathcal{A}_{SC_i}^H$ has vanishing entropy (indeed, the density operator of this state 
is just the identity $\mathds{1}$, and $-\Tr(\mathds{1}\log\mathds{1})=0$). This is what was done in~\cite{Chandrasekaran:2022cip}.

A point of subtlety here is that the maximally mixed state on the gauge-invariant \emph{kinematical} algebra $\mathcal{A}_{SC_i}^H$ may not in fact correspond to a physical state of the system. 
Indeed, given a state on the \emph{physical} algebra $r(\mathcal{A}_{SC_i}^H)$, which is in general a functional $\Psi:r(\mathcal{A}_{SC_i}^H)\to \CC$, the corresponding state on the gauge-invariant algebra is given by $\Psi_r: \hat{a} \mapsto \Psi(r(\hat{a}))$. 
But it may be the case that the maximally mixed state on $\mathcal{A}_{SC_i}^H$ cannot be written as $\Psi_r$ for any choice of $\Psi$. The maximally mixed state on the physical algebra will typically have a smaller 
entropy than the maximally mixed state on the gauge-invariant algebra, because there are fewer degrees of freedom at play after imposing the constraint $\hat{H}=0$. 

More generally, since the trace defined on the gauge-invariant kinematical algebra $\mathcal{A}_{SC_i}^H$ descends to one on its physical representation $r(\mathcal{A}_{SC_i}^H)$, see Sect.~\ref{Section: trace}, this means that fixing the normalisation 
for the kinematical trace via Eqs.~\eqref{normal1} and~\eqref{normal2} also fixes the normalisation of the \emph{physical} trace for $r(\mathcal{A}_{SC_i}^H)$. 
Since traces in von Neumann algebras are unique up to scaling (e.g., see \cite{Sorce:2023fdx}), this fixes the entropy of the maximal 
entropy state when the algebra is of type $\rm{II}_1$, and the previous paragraph indicates that this may not be zero if normalised kinematically. Alternatively, one can directly 
normalise the trace at the physical level to remedy this. Further discussion of the subtleties and ambiguities involved in normalising the traces of the various algebras will be discussed in the multiple-clock case.

\subsection{Trace on the observable algebra using multiple clocks}
\label{Section: trace}

Instead of $R$ containing only one clock as above, let us now generalise to an arbitrary amount of clocks. The additional 
difficulty lies in how to deal with the remaining clocks in $R$ after picking one to use to dress the operators. First, we need to create a trace on 
the relevant algebra again.
To create one, we use the basic property of a modular operator $\Delta_\Psi$, namely \eqref{eq:KMScondition} with $s = 0$
\begin{equation}
    \expval{\hat{a} \hat{b}}{\Psi} = \expval{\hat{b} \Delta_\Psi \hat{a}}{\Psi}.
\end{equation}
If we can find a $\ket{\Psi}$ for which $\Delta_\Psi$ acts as an identity on a, possibly projected, Hilbert space, 
then we propose the trace to be the expectation value of any operator in this state $\Tr(.):= \expval{.}{\Psi}$. 
This will define a good trace for the type II algebra $r(\mathcal{A}^H_{SR})$ due to faithfulness of the representation \eqref{eq:physicalRep} 
and the uniqueness of the trace up to scaling. To make the extension to multiple clocks, it will be necessary to introduce auxiliary Hilbert spaces $\mathcal{H}_j^*$ for every $C_j \in R_{\bar{i}}$ 
to be able to build $\ket{\Psi}$. Afterwards, we can map back from this extended Hilbert space to the physical Hilbert space by making use of the relative modular operator.

The necessity to introduce auxiliary Hilbert spaces is a quite non-trivial generalisation of the constructions in \cite{Chandrasekaran:2022cip,Jensen:2023yxy} stemming from 
the fact that we are adding additional clocks on top of the quantum fields and gravitons described by $S$. The tracial state will therefore not lie in the physical Hilbert space but in 
some extended one.

The first step is to write down a trace on $\mathcal{A}^H_{SR}$. To this end, let us define a `thermofield double' for the clocks in $R_{\bar{i}}$:
\begin{equation}
    \ket*{\psi_{R_{\bar{i}}}} = \bigotimes_{C_j\in R_{\bar{i}}}\int_{\sigma_j} \dd{\epsilon_j} e^{-\beta \epsilon_j/2} \ket{\epsilon_j}\otimes \bra{\epsilon_j} \in \bigotimes_{C_j\in R_{\bar{i}}} \mathcal{H}_j\otimes \mathcal{H}_j^*.
    \label{Equation: thermofield double}
\end{equation}
This is a (non-normalisable -- so technically speaking it is an abuse of notation to write $\ket*{\psi_{R_{\bar{i}}}}\in\bigotimes_{C_j\in R_{\bar{i}}} \mathcal{H}_j\otimes \mathcal{H}_j^*$) state for two copies of each of the clocks in $R_{\bar{i}}$. It is cyclic and separating for $\mathcal{B}(\mathcal{H}_{R_{\bar{i}}})$  (unless otherwise stated we always take operators to act on the first copy of the Hilbert space $\mathcal{H}_j$, rather than $\mathcal{H}_j^*$), with Tomita operator given by (as confirmed in App.~\ref{Appendix: density operator details})
\begin{equation}
    S_{\psi_{R_{\bar{i}}}} (\ket{\varphi}\otimes\bra{\zeta}) = e^{\beta \hat{H}_{R_{\bar{i}}}/2} \ket{\zeta} \otimes \bra{\varphi}e^{-\beta \hat{H}_{R_{\bar{i}}}/2}.
\end{equation}
One then finds the modular operator
\begin{equation}
    \Delta_{\psi_{R_{\bar{i}}}} = S_{\psi_{R_{\bar{i}}}}^\dagger S_{\psi_{R_{\bar{i}}}} = \exp(-\beta(\hat{H}_{R_{\bar{i}}}-\hat{H}_{R_{\bar{i}}^*})),
\end{equation}
where the ${}^*$ denotes that the operator acts on the second copy of the clocks. We then set $\ket*{\psi_{SR_{\bar{i}}}}=\ket{\psi_S}\otimes\ket*{\psi_{R_{\bar{i}}}}$. The state $\ket*{\psi_{SR_{\bar{i}}}}$ is cyclic and separating for $\mathcal{A}_S\otimes \mathcal{B}(\mathcal{H}_{R_{\bar{i}}})$. It has a Tomita operator
\begin{equation}
    S_{\psi_{SR_{\bar{i}}}} = S_{\psi_S}\otimes S_{R_{\bar{i}}},
\end{equation}
where $S_{\psi_S}$ is the Tomita operator associated with the QFT state $\ket{\psi_S}$, and modular operator
\begin{equation}
    \Delta_{\psi_{SR_{\bar{i}}}} = \Delta_{\psi_S}\otimes\Delta_{R_{\bar{i}}} = \exp(-\beta(\hat{H}_S+\hat{H}_{R_{\bar{i}}}-\hat{H}_{R_{\bar{i}}^*})).
\end{equation}

Consider the state
\begin{equation}
    \ket{\Psi} = \ket*{\psi_{SR_{\bar{i}}}}\otimes e^{-\beta H_i/2}\ket{0}_i \in \mathcal{H}_S \otimes  \bigotimes_{C_j\in R_{\bar{i}}} \big(\mathcal{H}_j\otimes \mathcal{H}_j^* \big)\otimes \mathcal{H}_i.
    \label{Equation: Psi tracial state}
\end{equation}
$\mathcal{A}_{SR}^H$ acts on the Hilbert space containing this state. 

As shown in App.~\ref{Appendix: density operator details}, $\ket{\Psi}$ is separating for this action, and it is cyclic over a subspace
\begin{equation}
    \widetilde{\mathcal{H}}_{SR_{\bar{i}}R_{\bar{i}}^*C_i} = \widetilde{\Pi}(\mathcal{H}_S \otimes  \bigotimes_{C_j\in R_{\bar{i}}} \big(\mathcal{H}_j\otimes \mathcal{H}_j^* \big)\otimes \mathcal{H}_i),
\end{equation}
where 
\begin{equation}
    \widetilde{\Pi} = \int_{\mathds{R}} \dd{\tau} \exp(-i\tau(\hat{H}_S + \hat{H}_{R_{\bar{i}}} - \hat{H}_{R_{\bar{i}}^*} + \hat{H}_i)) \braket{\tau}{0}_i \equiv \tilde{\Pi}[\hat{H}_S + \hat{H}_{R_{\bar{i}}} - \hat{H}_{R^*_{\bar{i}}} + \hat{H}_i,\sigma_i].
    \label{Equation: trace projection widetilde Pi}
\end{equation}
This is a projector similar to the Page--Wootters one \eqref{eq:reducedProjector}; it enforces the condition that when acting on a state, the value of $\hat{H}_S + \hat{H}_{R_{\bar{i}}} - \hat{H}_{R^*_{\bar{i}}} + \hat{H}_i$ must lie in the spectrum $\sigma_i$ of clock $C_i$.

Due to these properties, there is a Tomita operator for $\ket{\Psi}$ and $\mathcal{A}_{SR}^H$, defined on a dense subspace of $\widetilde{\mathcal{H}}_{SR_{\bar{i}}R_{\bar{i}}^*C_i}$; it may be written explicitly as
\begin{equation}
    S_\Psi = \int_{\mathds{R}} \dd{t} e^{\beta \hat{H}_i/2} \ket{t}_i\exp(-it(\hat{H}_S + \hat{H}_{R_{\bar{i}}} - \hat{H}_{R_{\bar{i}}^*}))S_{\psi_{SR_{\bar{i}}}} \bra{-t}_i e^{-\beta \hat{H}_i/2}.
    \label{Equation: Psi tracial Tomita}
\end{equation}
From this, the modular operator of $\ket{\Psi}$ may be derived:
\begin{equation}
    \Delta_\Psi = S_\Psi^\dagger S_\Psi = \widetilde{\Pi}.
\end{equation}
Upon restriction to $\widetilde{\mathcal{H}}_{SR_{\bar{i}}R_{\bar{i}}^*R_i}$, one observes that $\Delta_\Psi$ is just the identity operator. A direct confirmation of these formulae may be found in App.~\ref{Appendix: density operator details}.

These properties suffice to show that 
\begin{equation}
    \Tr(\hat{a}) = e^{S_{0,R}}\mel{\Psi}{\hat{a}}{\Psi}
    \label{Equation: trace}
\end{equation}
defines a trace on $\mathcal{A}_{SR}^H$, where $S_{0,R}$ is some normalisation constant (the motivation for this notation will hopefully become clear later). Indeed, this functional is clearly normal, since it is the expectation value in a Hilbert space state. It is faithful because $\ket{\Psi}$ is separating. It obeys the cyclicity property because $\Delta_\Psi$ is the identity on the subspace over which $\ket{\Psi}$ is cyclic:
\begin{equation}
    \Tr(\hat{a}\hat{b}) = e^{S_{0,R}}\mel{\Psi}{\hat{a}\hat{b}}{\Psi} = e^{S_{0,R}}\mel{\Psi}{\hat{a}\Delta_\Psi \hat{b}}{\Psi} = e^{S_{0,R}}\mel{\Psi}{\hat{b}\hat{a}}{\Psi} = \Tr(\hat{b}\hat{a}).
\end{equation}
Finally, it is semifinite; for an example of a finite trace operator, consider
\begin{equation}
    \hat{a} = \int_{\mathds{R}}\dd{t}\bigotimes_{C_j\in R}\Theta(\hat{H}_j)\ket{t}_j\bra{t}_j\Theta(\hat{H}_j)\,\in\mathcal{A}_{SR}^H.
\end{equation}
Then one may show that
\begin{equation}
    \Tr(\hat{a}) = e^{S_{0,R}}\prod_{C_j\in R}\int_{\sigma_j \cap \RR_+} \dd{\epsilon_j}e^{-\beta \epsilon_j},
\end{equation}
and all the integrals converge.  Given $\Tr$, we can define also a trace $\Tr_r$ on $r(\mathcal{A}_{SR}^H)$ by using the fact that the representation $r$ restricted to $\mathcal{A}_{SR}^H$ is faithful (cf.\ Sect.~\ref{sect:vN}):
\begin{equation}
    \Tr_r(r(\hat{a})) = \Tr(\hat{a}).
\end{equation}

The gauge-invariant algebra $\mathcal{A}^H_{SR}$ is {a} type II factor. Moreover, if $R$ contains more than one clock, 
then $\mathcal{A}^H_{SR}$ is type $\mathrm{II}_\infty$. This is because 
\begin{equation}
    \Tr(\mathds{1}) = \Tr_r(\mathds{1}) = e^{S_{0,R}} \braket{\Psi}{\Psi} = e^{S_{0,R}}\braket*{\psi_{R_{\bar{i}}}}{\psi_{R_{\bar{i}}}} \bra{0}_ie^{-\beta \hat{H}_i}\ket{0}_i.
    \label{eq:traceId}
\end{equation}
In particular, when $R$ includes more than one frame it is proportional to $\braket*{\psi_{R_{\bar{i}}}}{\psi_{R_{\bar{i}}}}$, where $\ket*{\psi_{R_{\bar{i}}}}$ 
is the thermofield double state defined in Eq.~\eqref{Equation: thermofield double} -- but this state has infinite norm.\footnote{This has happened because the clocks we are using have 
infinite-dimensional Hilbert spaces, and $\mathcal{A}_{SR}^H$ contains subalgebras such as $\left(\mathcal{B}(\mathcal{H}_1)\otimes\mathcal{B}(\mathcal{H}_2)\right)^{H_1+H_2}$, 
which are direct sums of type $\rm{I}_\infty$ factors (with the centre generated by $\hat{H}_1+\hat{H}_2$). If one were to use clocks with finite-dimensional Hilbert spaces such as in~\cite{Chataignier:2024eil}, 
one could have a maximally mixed state.}

\subsection{Density operator}
\label{subsec: density operator}

Next, given a physical state $\Ket{\phi}$, we wish to find the density matrix $\rho_\phi$ in the algebra $r(\mathcal{A}_{SR}^H)$. The density operator is defined to obey
\begin{equation}
    e^{S_{0,R}}\mel{\Psi}{r^{-1}(\rho_\phi)\hat{a}}{\Psi} = \Tr(r^{-1}(\rho_\phi) \hat{a}) = \Tr_r(\rho_\phi r(\hat{a})) = \Mel{\phi}{r(\hat{a})}{\phi}.
    \label{Equation: definition of density operator}
\end{equation}
In fact, the density operator is given by
\begin{equation}
    r^{-1}(\rho_\phi) = e^{-S_{0,R}}\Delta_{\phi|\Psi},
\end{equation}
i.e.\ the relative modular operator from $\ket{\Psi}$ to $\Ket{\phi}$, intertwined through the representation $r$, scaled by $e^{-S_{0,R}}$. Indeed, one may easily verify that such an operator suffices for equality between the left hand and right hand sides in~\eqref{Equation: definition of density operator}. Moreover, it is generally true that for any two states $\phi,\Psi$ with $\Psi$ cyclic and separating for an algebra, $\Delta_\Psi^{-1/2}\Delta_{\phi|\Psi}\Delta_\Psi^{-1/2}$ is an element of the algebra --- in our case $\Delta_\Psi$ is the identity, which confirms that the $r^{-1}(\rho_\phi)$ given above is an element of $\mathcal{A}^H_{SR}$. 

So to derive the density operator, let us first give the relative Tomita operator; it is
\begin{equation}
  S_{\phi|\Psi} = \Pi_{\text{phys}} \int_{\mathds{R}}\dd{t}\ket{t}_i S_{\phi_{|i}(0)|\psi_{SR_{\bar{i}}}}\bra{0}_i \exp(-i(t+i\beta/2)(\hat{H}_S+\hat{H}_{R_{\bar{i}}}-\hat{H}_{R_{\bar{i}}^*}+\hat{H}_i)),
  \label{Equation: phi Psi relative tomita}
\end{equation}
where $\ket*{\phi_{|i}(\tau)} = \mathcal{R}_i(\tau)\Ket{\phi}$ is the reduced state when clock $C_i$ reads $\tau$, and $S_{\phi_{|i}(0)|\psi_{SR_{\bar{i}}}}$ is a relative Tomita operator for the algebra $\mathcal{A}_S\otimes\mathcal{B}(\mathcal{H}_{R_{\bar{i}}})$. One may employ this formula to obtain
\begin{equation}
    \begin{split}
        \Delta_{\phi|\Psi} &= S^\dagger_{\phi|\Psi} S_{\phi|\Psi} \\
        &= e^{\beta \hat{H}_i/2}\int_{\mathds{R}} \dd{t} e^{-it\hat{H}_i} O_{C_i}^\tau(\Delta_{\psi_{SR_{\bar{i}}}}^{-1/2} S_{\phi_{|i}(\tau+t)|\psi_{SR_{\bar{i}}}}^\dagger S_{\phi_{|i}(\tau)|\psi_{SR_{\bar{i}}}}\Delta_{\psi_{SR_{\bar{i}}}}^{-1/2}) e^{\beta \hat{H}_i/2},
    \end{split}
\end{equation}
which holds for any $\tau$. A full derivation is given in App.~\ref{Appendix: density operator details}. The density operator is thus given by
\begin{equation}
    \label{Equation: perspective neutral density operator}
    \begin{split}
        \rho_\phi &= e^{-S_{0,R}}r(\Delta_{\phi|\Psi}) \\
        &= e^{-S_{0,R}}\hat{V}_i(i\beta/2)\int_{\mathds{R}}  \dd{t} \hat{V}_i(t) \mathcal{O}_{C_i}^\tau(\Delta_{\psi_{SR_{\bar{i}}}}^{-1/2} S_{\phi_{|i}(\tau+t)|\psi_{SR_{\bar{i}}}}^\dagger S_{\phi_{|i}(\tau)|\psi_{SR_{\bar{i}}}}\Delta_{\psi_{SR_{\bar{i}}}}^{-1/2}) \hat{V}_i(i\beta/2).
    \end{split}
\end{equation}
Note that the unusual combination of Tomita and modular operators appearing inside $\mathcal{O}^\tau_i(\dots)$ is in fact an element of $\mathcal{A}_S\otimes\mathcal{B}(\mathcal{H}_{R_{\bar{i}}})$, which is also shown in App.~\ref{Appendix: density operator details}.

The $\rho_\phi$ we have just found is the density operator at the perspective-neutral level. To find the density operator in the perspective of a particular $C_i\in R$, we can simply conjugate $\rho_\phi$ with the reduction map $\mathcal{R}_i(\tau)$. 
To be precise, because $\mathcal{R}_i(\tau)$ is an isometry, we can define a trace on the algebra $\mathcal{A}^\mathrm{phys}_{SR_{\bar{i}}|C_i}$ via
\begin{equation}
    \Tr_{|i}(\cdot) = \Tr_r(\mathcal{R}_i(\tau)^\dagger(\cdot)\mathcal{R}_i(\tau)),
\end{equation}
and it is easy to verify that the density operator of the perspective-reduced state $\ket*{\phi_{|i}(\tau)}$ with respect to this trace is given by $\rho_{\phi|i}(\tau) = \mathcal{R}_i(\tau) \rho_\phi \mathcal{R}_i(\tau)^\dagger$. In App.~\ref{Appendix: density operator details}, it is shown that
\begin{equation}
    \rho_{\phi|i}(\tau) = \Pi_{|i} e^{-S_{0,R}-\beta (\hat{H}_{R^c}+\hat{H}_{R_{\bar{i}}^*})} \int_{\mathds{R}} \dd{t} e^{it(\hat{H}_S+\sum_{ j\ne i }\hat{H}_j)} S_{\phi_{|i}(\tau+t)|\psi_{SR_{\bar{i}}}}^\dagger S_{\phi_{|i}(\tau)|\psi_{SR_{\bar{i}}}}.
    \label{eq:reducedDensityIntermed}
\end{equation}
Note that the $\hat{H}_{R_{\bar{i}}^*}$ that appears in this formula will be cancelled out by contributions from the relative Tomita operators, and there will be no overall action on the second copy of the clocks in $R_{\bar{i}}$. 
To confirm this, let us decompose the reduced state $\ket*{\phi_{|i}(\tau)}$ as
\begin{equation}
    \ket*{\phi_{|i}(\tau)} = \sum_I \ket*{\phi^I_S(\tau)}\otimes \ket*{\tilde\phi^I(\tau)},
    \label{Equation: reduced perspective bipartite decomposition}
\end{equation}
where $I$ is some continuous or discrete label, $\ket*{\phi^I_S(\tau)}\in\mathcal{H}_S$, and $\ket*{\tilde\phi^I(\tau)}\in\bigotimes_{i\ne j}\mathcal{H}_j$. Then one has
\begin{equation}
    \label{eq:reducedDensityOperator}
    \begin{split}
        \rho_{\phi|i}(\tau) = &\Pi_{|i} e^{-S_{0,R}-\beta \hat{H}_{R^c}} \\
        &\int_{\mathds{R}} \dd{t} e^{it(\hat{H}_S+\sum_{ j\ne i}\hat{H}_j)} \sum_{I,J} S_{\phi_S^I(\tau+t)|\psi_S}^\dagger S_{\phi_S^J(\tau)|\psi_S}\otimes \tr_{R^c}(\ket*{\tilde\phi^I(\tau+t)}\bra*{\tilde\phi^J(\tau)}).
    \end{split}
\end{equation}
Here, $\tr_{R^c}$ is the standard matrix trace on $\bigotimes_{j\in R^c}\mathcal{B}(\mathcal{H}_{j})$ (used as a partial trace), 
and the relative Tomita operators are for the algebra $\mathcal{A}_{S}$.  
This is explicitly shown in App.~\ref{Appendix: density operator details}. 
As claimed, the $\hat{H}_{R_{\bar{i}}^*}$ has dropped out.

\subsection{Partial trace over a clock}
\label{Subsection: partial trace}

Suppose the set $R$ contains at least two clocks. We can imagine removing one particular clock $C_i\in R$ from this set, and asking how this affects our observations. We clearly have $r(\mathcal{A}_{S\,R\setminus C_i}^H)\subset r(\mathcal{A}_{SR}^H)$, so the set of operators we are allowed to act with is reduced -- since we can no longer dress to $C_i$, or reorient it. 

A good way to understand the effect of removing $C_i$ is to consider the consequences for the density operator. One may note that the density operator $\rho^R\in r(\mathcal{A}_{SR}^H)$ uniquely determines the density operator $\rho^{R\setminus C_i}\in r(\mathcal{A}_{S\,R\setminus C_i}^H)$ for the set of clocks $R\setminus C_i$, via the condition that the expectation values agree. Indeed, let $\Tr^R$ and $\Tr^{R\setminus C_i}$ denote the traces for the two sets of clocks; then we have
\begin{equation}
    \Tr^R(\rho^R \hat{a}) = \Tr^{R\setminus C_i}(\rho^{R\setminus C_i} \hat{a}), \qquad \forall \hat{a}\in r(\mathcal{A}_{S\,R\setminus C_i}^H).
\end{equation}
This equation determines a map from density matrices in $r(\mathcal{A}_{SR}^H)$ to the corresponding density matrices in $r(\mathcal{A}_{S\,R\setminus C_i}^H)$. This map should be understood as a generalised partial trace (in the same way in which the traces constructed above are generalised matrix traces), which integrates out the degrees of freedom of $C_i$.

We may explicitly write down the partial trace. Indeed, pick a $C_j\in R$ with $C_i\ne C_j$, and let
\begin{equation}
    \rho^R = r(\tilde\rho^R), \qquad \rho^{R\setminus C_i} = r(\tilde\rho^{R\setminus C_i})
\end{equation}
denote the density operators for $R$ and $R\setminus C_i$ respectively (note that since $r$ is faithful on each algebra, each of $\tilde\rho^R,\tilde\rho^{R\setminus C_i}$ are uniquely determined by $\rho^R,\rho^{R\setminus C_i}$ respectively). 
Then for $\hat{a} = r(\tilde a)\in r(\mathcal{A}_{S\,R\setminus C_i}^H)$ we have
\begin{equation}
    \begin{split}
        \Tr^R(\rho^R \hat{a}) &= e^{S_{0,R}}\qty\big(\bra*{\psi_{SR_{\bar{j}}}}\otimes\bra{0}_je^{-\beta \hat{H}_j/2}) \tilde\rho^R \tilde a\qty\big(\ket*{\psi_{SR_{\bar{j}}}}\otimes e^{-\beta \hat{H}_j/2}\ket{0}_j)\\
        &= e^{S_{0,R}}\qty\big(\bra*{\psi_{SR_{\overline{ij}}}}\otimes\bra{0}_je^{-\beta \hat{H}_j/2}) \tr_i(e^{-\beta \hat{H}_i}\tilde\rho^R) \tilde a\qty\big(\ket*{\psi_{SR_{\overline{ij}}}}\otimes e^{-\beta \hat{H}_j/2}\ket{0}_j)\\
        &= e^{S_{0,R}-S_{0,R\setminus C_i}} \Tr^{R\setminus C_i}\qty(r(\tr_i(e^{-\beta \hat{H}_i}\tilde\rho^R))\hat{a}),
    \end{split}
\end{equation}
where $R_{\overline{ij}}=R\setminus \{C_i,C_j\}$, and $\tr_i$ denotes the ordinary Hilbert space trace for $\mathcal{H}_i$. Therefore, the partial trace over clock $C_i$ is given by
\begin{equation}
    \Tr^R_{C_i}: \rho^R \mapsto e^{S_{0,R}-S_{0,R\setminus C_i}} r\qty(\tr_i(e^{-\beta \hat{H}_i}r^{-1}(\rho^R))).
\end{equation}
One observes that the constants $S_{0,R}$ and $S_{0,R\setminus C_i}$ are related to the overall normalisation of the partial trace. In some circumstances, we can use this relationship to constrain these constants in a canonical way, by considering the partial traces of certain operators. 

Consider, for example, the operator $\mathcal{O}^{\tau_j}_j(\dyad{\tau_i}_i)$, which conditions on the difference in times of clock $C_i$ and $C_j$ being $\tau_j-\tau_i$. Then one may show that
\begin{equation}
    \Tr^R_{C_i}(\mathcal{O}^{\tau_j}_{C_j}(\dyad{\tau_i}_i)) = \frac1{2\pi} e^{S_{0,R}-S_{0,R\setminus C_i}} \mathds{1} \int_{\sigma_i} \dd{\epsilon_i}e^{-\beta \epsilon_i}.
\end{equation}
If the spectrum of $\hat{H}_i$ is bounded below, we see that this is finite and proportional to the identity. This is independent of the particular time difference $\tau_j-\tau_i$ that we condition on, which, physically speaking, makes intuitive sense: if we trace out the clock $C_i$, then it should not matter how we condition on its time relative to the other clocks. If we pick $S_{0,R}$ and $S_{0,R\setminus C_i}$ such that
\begin{equation}
    S_{0,R} - S_{0,R\setminus C_i} = -\log(\frac1{2\pi}\int_{\sigma_i}\dd{\epsilon_i} e^{-\beta \epsilon_i}),
\end{equation}
then we in fact have
\begin{equation}
    \Tr^R_{C_i}(\mathcal{O}^{\tau_j}_{C_j}(\dyad{\tau_i}_i)) = \mathds{1}.
    \label{Equation: partial trace canonical normalisation}
\end{equation}
This provides a canonical way to pick the constants $S_{0,R}$ and $S_{0,R\setminus C_i}$. 

In particular, suppose all the clocks in $R$ have spectrum bounded below, and let us enforce the following conditions: the trace on the algebra $r(\mathcal{A}_{SC_i}^H)$ obeys $\Tr^{C_i}(\mathds{1})=1$ for all $C_i\in R$; and the partial traces all obey~\eqref{Equation: partial trace canonical normalisation}. Then this uniquely determines
\begin{equation}
    S_{0,R} = -\sum_{C_i\in R}\log(\frac1{2\pi}\int_{\sigma_i}\dd{\epsilon_i} e^{-\beta \epsilon_i}).
\end{equation}

\subsection{Comparison with previous work}
\label{Section: comparison with previous}

We now pause to compare our density operator expressions \eqref{eq:reducedDensityOperator} to those obtained in \cite{Chandrasekaran:2022cip} (CLPW) and \cite{Jensen:2023yxy} (JSS) in similar settings.  To some extent this amounts to a mere translation between conventions, and where the treatments overlap we use this as a consistency check. However we also comment on some differences of methodology and generalisations available in our construction (aside from the primary generalisation to include an arbitrary numbers of reference frames, which we here eschew for sake of comparison).  Some details are placed in App.~\ref{app: comparison to prior work}.

We wish to compare our density operator expressions to the those of CLPW and JSS in the case that there are only two frames, which we denote $C_1$ and $C_2$.  
We will consider the kinematical algebra $\mathcal{A}^H_{SC_1}$ and its physical or gauge-fixed representations. 
The first major methodological difference in our approach was noted already in Sect.~\ref{sect:PWCLPW} and illustrated in Fig.~\ref{fig: commutative constraints}.  
This is that both JSS and CLPW always begin with ideal clocks (having unbounded spectrum).  After computing density operators for semiclassical states, they then implement projections to limit the spectra of one or both clocks to the positive real line, effectively turning these from ideal to non-ideal clocks. 
Our approach, by contrast, has been to begin with a kinematical Hilbert space on which the clocks are already non-ideal, and then implement the gauge constraint by mapping states and operators to the physical Hilbert space and/or gauge-fixed `reduced' Hilbert spaces.

Another hindrance to direct comparison of our density operator expressions is that we have written ours, by default, in the perspective of a frame whose reorientations are \textit{part of} the algebra under consideration, which in this case means taking the perspective of clock $C_1$ and not $C_2$.  
This can be thought of as an alternate choice of gauge fixing, via a map that is unitarily related to the $T_2$ map of \eqref{eq: T map} (which was introduced in Eq.~4.10 of \cite{Chandrasekaran:2022cip}).  In our language, the $T_2$ map is a reduction `to the perspective' of frame $C_2$ in orientation $\ket{\tau_2=0}$, which leaves the algebra $\mathcal{A}^H_{SC_1}$ intact in its usual form, apart from stripping the identity factor on $\mathcal{H}_2$ and, in the case of non-ideal $C_2$, 
implementing an additional projection for compatibility with the bounds of the $C_2$ sprectrum (compare Eqs.~\eqref{eq: T2 reduce SC1} and \eqref{eq: T2 reduce SC2}).   Note that regardless of which clock perspective we adopt, we are presently considering the algebra $\mathcal{A}^H_{SC_1}$ and its representation under different gauge fixings, as opposed to alternative choices of algebra (e.g. $\mathcal{A}^H_{SC_1}$ versus $\mathcal{A}^H_{SC_2}$ or $(\mathcal{A}^H_{SC_1})'$). Both CLPW and JSS consider states of the form 
\begin{equation}
    \label{eq: JSS product state}
    \ket*{\hat{\Phi}}_{|2}=\ket{\Phi}\otimes\ket{f}_{1},
\end{equation}
which are completely unentangled.\footnote{More specifically, we would say such states are unentangled between factors $S$ and $C_1$, as seen from the perspective of clock $C_2$, at least up to the effect of the projector $\Pi_{|2}$ which must ultimately be implemented if $C_2$ is non-ideal.}
We therefore proceed by mapping states of this form to the perspective of frame $C_1$, at which point we can apply our density operator expressions from Sect.~\ref{subsec: density operator}. Another frame change map then returns this density operator to the perspective of clock $C_2$, at which point we will have expression directly analogous to those of CLPW and JSS. 
The details of this computation are shown in App.~\ref{app: comparison to prior work}. The result \eqref{eq: final density op C' perspective, appendix} can be written
\begin{equation}
    \label{eq: final density op C2 perspective, main text}
    \begin{split}
        \rho_{\hat{\Phi}|2}
        &= 2\pi N  f(\hat{H}_1)\Pi_{|2}\Pi^{(\mathbb{R}\rightarrow\sigma_{1})}_{1}e^{-i\hat{T}^{\text{ext}}_{1}\hat{H}_S} \\
        &S^\dagger_{\phi_S|\psi_{S}}  
        \Pi^{\text{ext}}_{|2}
        S_{\phi_S|\psi_{S}}
        e^{i\hat{T}^{\text{ext}}_{1}\hat{H}_S}\Pi^{(\sigma_{1}\rightarrow\mathbb{R})}_{1}f^*(\hat{H}_{1})e^{\beta (\hat{H}_S+\hat{H}_{1})}.
    \end{split}
\end{equation}
The operators in the center of this expression all act on the extended/ideal Hilbert space for clock $C_1$, and the operators $\Pi_{1}^{\mathbb{R}\rightarrow \sigma_{1}}:= \int_{\sigma_{1}}\dd\epsilon \ket{\epsilon}\bra{\epsilon}^{\text{ext}}$ 
and $\Pi_{1}^{\sigma_{1}\rightarrow \mathbb{R}}:= \int_{\sigma_{1}}\dd\epsilon \ket{\epsilon}^{\text{ext}}\bra{\epsilon}$ return this extended operator to the non-ideal clock $C_1$ Hilbert space.  
In the case that clock $C_2$ is ideal, \ref{eq: final density op C2 perspective, main text} can be written
\begin{equation}
    \label{eq: density op when C2 ideal, main text}
    \begin{split}
        \rho^{(\sigma_{2}= \mathbb{R})}_{\hat{\Phi}|2} &= 2\pi N \Pi^{(\mathbb{R}\rightarrow\sigma_{1})}_{1} e^{\beta \hat{H}^{\text{ext}}_{1}/2} f(\hat{H}^{\text{ext}}_{1})e^{-i \hat{T}_{1}^{\text{ext}} \hat{H}_S } \\
        &\Delta_{\Psi_S}^{-1/2}\Delta_{\phi_S|\psi_{S}}\Delta_{\Psi_S}^{-1/2}e^{i \hat{T}_{1}^{\text{ext}} \hat{H}_S }f^*(\hat{H}^{\text{ext}}_{1})e^{\beta \hat{H}^{\text{ext}}_{1}/2}\Pi^{(\sigma_{1}\rightarrow\mathbb{R})}_{1}.
    \end{split}
\end{equation}
Up to conventional normalisation constant, and swapping $\hat{H}^{\text{ext}}_{1}\rightarrow \hat{q}$ and $\hat{T}_{1}^{\text{ext}}\rightarrow-\hat{p}$\footnote{The minus sign on $\hat{p}$ here comes from the fact that when $\hat{q}$ is the frame contribution to the constraint instead of $\hat{H}_{1}$, 
algebra elements are dressed as $e^{i\hat{p} \hat{H}_S}\hat{a} e^{-i\hat{p}\hat{H}_S}$ instead of $e^{-i\hat{T}^{\text{ext}}_{1} \hat{H}_S} \hat{a} e^{i\hat{T}^{\text{ext}}_{1} \hat{H}_S}$.}, this is seen to be equivalent to JSS~\cite[equation 5.13]{Jensen:2023yxy}.  
On the other hand, when $C_2$ is not ideal, equation \eqref{eq: final density op C2 perspective, main text} represents a non-trivial generalisation.  An important asymmetry between the clock frames is that when only clock $1$ is non-ideal, the density operator for the algebra $\mathcal{A}_{SC_1}^{H}$ can be obtained directly by projection (with $\Pi_{1}$) from the ideal case.  
This is the method employed by both JSS and CLPW, and it is essentially what equation \eqref{eq: density op when C2 ideal, main text} expresses.  
By contrast, when $C_2$ is non-ideal, direct projection with $\Pi_{|2}$ would not result in the correct density matrix.  This stems from the fact that this projector is an element of the commutant algebra rather than the algebra itself, 
and the projected algebra is not a subalgebra of the ideal algebra. This is discussed in more detail in App.~\ref{app: alternate method}, where we further verify expression \eqref{eq: final density op C2 perspective, main text} by giving an alternate derivation of the density operator, 
essentially modifying the method employed by JSS in~\cite[appendix E]{Jensen:2023yxy}.

While both JSS and CLPW discuss the possibility of non-ideal complementary frames, they only report explicit density operator expressions for states that are approximate product states, meaning they satisfy ($\Pi_{|2}\ket{\Phi_S}\otimes \ket{f}_{1} \approx \ket{\Phi_S}\otimes \ket{f}_{1}$).  Thus their results are not incorrect, but our expressions are more general in the case of non-ideal complementary frame.

\subsection{The need for a complementary frame}
\label{subsec: need for complementary frame}

In \cite[section 4.3]{Chandrasekaran:2022cip}, when considering the algebra of observables in a static patch of de Sitter, it was noted that there is a stark difference between the case of including only a single observer to dress the patch algebra, 
versus including an additional observer associated with the complement patch.  In either case, the original subsystem algebra is a type III$_1$ factor.  When both observers are included, the dressed algebra becomes a type II von Neumann factor as $r(\mathcal{A}_{SR}^H)$  
is von Neumann on the physical Hilbert space. To see this, we can map this algebra into the perspective of a 
different clock $C_j\not\in R$, obtaining $\Pi_{|j}\mathcal{A}_{SR}^H$ (see Eq.~\eqref{wrong2}). Since $\mathcal{A}_{SR}^H$ is a von Neumann algebra acting on the kinematical Hilbert space {that commutes with $\Pi_{|j}$}, 
its projection onto $\mathcal{H}_{|j}$ is also a von Neumann algebra, and we may conclude that $r(\mathcal{A}_{SR}^H)$ is a von Neumann algebra on the physical Hilbert space (with $r$  even being faithful).
If the complement observer is absent, i.e.~when we are using all the clocks, $R=\{C_1,\dots,C_n\}$. this transition to type II occurs for the gauge-invariant algebra at the kinematical level, but the representation of this algebra on the physical Hilbert space fails altogether to be von Neumann.\footnote{See Sect.~\ref{sect:vN}.}

One way to see this is that when we are using all the clocks, $R=\{C_1,\dots,C_n\}$, there are no clocks in the complement available to make the above argument. In fact, in this case $r(\mathcal{A}_{SR}^H)$ is \emph{not} a von Neumann algebra. 
Note that the same algebra in the perspective of some clock $C_i$ is spanned by operators of the form $\Pi_{|i} \hat{a} e^{-it(\hat{H}_S+\sum_{j\ne i} \hat{H}_j)}
\Pi_{|i}$  with $\hat{a} \in\mathcal{A}_{S}\otimes \bigotimes_{j\ne i}\mathcal{B}(\mathcal{H}_j)$. Thus, its commutant on $\mathcal{H}_{|i}$ is generated by gauge-invariant operators of the form $\Pi_{|i} \hat{a}'$, where $\hat{a}'\in\mathcal{A}_{S}'$. 
But the gauge-invariant subalgebra of $\mathcal{A}_{S}'$ is just $\mathbb{C}\mathds{1}$ by the ergodicity of modular flow, so the commutant just consists of multiples of $\Pi_{|i}$. 
Mapping this back to the perspective-neutral level, one finds $r(\mathcal{A}_{SC_1\dots C_n}^H)' = \mathbb{C}\mathds{1}$, and hence the bicommutant is just the full algebra of bounded operators on the physical Hilbert space:
\begin{equation}
    r(\mathcal{A}_{SC_1\dots C_n}^H)'' = \mathcal{B}(\mathcal{H}_{\text{phys}}).
\end{equation}
Clearly $r(\mathcal{A}_{SC_1\dots C_n}^H)''\ne r(\mathcal{A}_{SC_1\dots C_n}^H)$, so $r(\mathcal{A}_{SC_1\dots C_n}^H)$ is not a von Neumann algebra.

An operational interpretation of this result can be obtained from von Neumann's bicommutant theorem, which says that the bicommutant of an algebra is equivalent to its closure in some operator topology.\footnote{The weak, strong, ultraweak and ultrastrong topologies are all valid here.} 
This means that any operator in the bicommutant may be approximated to arbitrary precision by an operator in the original algebra. In the present case, this means that \emph{any} physical operator may be implemented to arbitrary precision by a combination 
of dressed observables and reorientations in $r(\mathcal{A}_{SC_1\dots C_n}^H)$. There is a trace on $r(\mathcal{A}_{SC_1\dots C_n}^H)''$ -- it is just the ordinary Hilbert space trace over $\mathcal{H}_{\text{phys}}$. 
The density operator of any pure physical state $\Ket{\phi}\in\mathcal{H}_{\text{phys}}$ is just $\Ket{\phi}\!\Bra{\phi}$, and its entropy is $0$.

We can also make another argument for this by using a restricted bicommutant: the bicommutant with respect to the set of gauge-invariant 
kinematical operators.\footnote{The von Neumann nature of these kinematical algebras refers explicitly to their representation on the kinematical Hilbert space, with the relevant commutant being with respect to the full set of bounded operators $\mathcal{B}(\mathcal{H}_{\text{kin}})$.  
However we are free to consider other commutant operations, such as that with respect to a restricted set of operators like the gauge-invariant kinematical operators $\mathcal{B}(\mathcal{H}_{\text{kin}})^H$.} None of these algebras are closed under this restricted bicommutant, because at least the bounded functions 
of the constraint itself are appended by the operation.  If these are the \textit{only} operators which this bicommutant appends, then the representation on the physical Hilbert space will remain von Neumann, since the bounded functions of the constraint map trivially to the identity component ($c$-numbers) on the physical Hilbert space.
When the action of $\hat{H}_S$ is ergodic on $\mathcal{A}_S'$, as is true in the case of de Sitter patches \cite{Chandrasekaran:2022cip,Chen:2024rpx}, the gauge-invariant commutant of $\mathcal{A}_{SC_1\dots C_n}^{H}$ will contain none of the elements $\hat{a}'\in \mathcal{A}_S'$, or dressed versions thereof, unless at least one clock $C_{n+1}$ is left over.  With an additional clock present, 
elements of the form $O^\tau_{C_{n+1}}(\hat{a}')$ are part of the gauge-invariant commutant, so that dressed elements of $\mathcal{A}_S'$ are excluded from the gauge-invariant bicommutant.  In the absence of this additional clock, the bicommutant always adds elements of the form $O^\tau_{C_1}(\hat{a}')$ (for example).  
Thus it is apparent that algebras of the form $\mathcal{A}_{SC_1\dots C_n}^{H}$ will never be von Neuman when represented on the physical Hilbert space unless there is at least one complementary clock.  It has been observed \cite{Kaplan:2024xyk} that the need for a complement observer is likely connected to the failure of convergence of all single-particle 
states in a de Sitter group-averaging inner product \cite{Marolf:2008hg}.  Both are the result of pathologically `unbalanced' de Sitter configurations, which at the classical level manifest as a linearisation instability \cite{DeVuyst:2024grw} (see next chapter).

It is perhaps not surprising that the properties of a local algebra for an observer depends on the contents of the rest of the universe in gauge theory -- after all the gauge constraints are non-local conditions on the theory (although we note that the authors of~\cite{Chandrasekaran:2022cip} took an alternative viewpoint, and a complete interpretation of the discussion above remains open).
The constraint $\hat{H}=0$ is a global one and thereby restricts what each observer has access to in a way that depends on all subsystems affected by the constraint. 
Indeed, the physical representation $r(\mathcal{A}_{SR}^H)$, expressed in the perspective of $C_i\in R$, involves by Eq.~\eqref{Equation: reduced algebra} the projector $\Pi_{|i}$ in Eq.~(\ref{pi1},~\ref{proj}), which encodes implicit information also 
about clocks outside of $R$. In fact, even in situations where some local structure in gravitational constraints is taken into account, it turns out that finding subregions that are independent of one another is rather hard \cite{Folkestad:2023cze,Soni:2024oim}.

In any case it is somewhat physically unrealistic to have access to all of the clocks in the universe, so we will continue in the 
rest of the chapter to assume that $R^c$ is non-empty.

\section{Subregion density operators with degenerate clocks}
\label{sect:rhoDeg}

So far, we have been dealing with clocks whose Hamiltonian is non-degenerate when computing the density operators in Sect.~\ref{Section: arbitrary number of observers}. Let us now generalise our construction to the case where the clock Hamiltonians have degenerate spectra, in order to investigate the consequences of this degeneracy for density operators and later entropies. 
We will keep the nature of the degeneracy general but do assume it is eigenvalue independent.

In comparison to Sect.~\ref{Section: arbitrary number of observers}, each clock $C_i$ is now assigned a label $\lambda_i$ for its degeneracy sectors. Similarly to Sect.~\ref{sect:degclock2}, we can extend those results to include multiple degenerate clocks. For instance,
the total kinematical Hilbert space decomposes as 
\begin{equation}
    \mathcal{H}_{\text{kin}} = \mathcal{H}_S\otimes \bigoplus_\Lambda \bigotimes_{i=1}^n\mathcal{H}_i^{\lambda_i},
\end{equation}
where $\Lambda$ denotes the collection of degeneracy sector labels $\{\lambda_i\}$ for all clocks. Through \eqref{eq:degClockH} per clock this can alternatively be written as 
\begin{equation}
    \mathcal{H}_{\text{kin}} = \mathcal{H}_S\otimes \bigotimes_{i=1}^nL^2(\sigma_i) \otimes \mathbb{C}^{m_i}.
\end{equation}
Again, each factor $\mathbb{C}^{m_i}$ may be viewed as a Hilbert space for a set of internal degrees of freedom of clock $C_i$.

As explained in Sect.~\ref{sect:degSuperselection}, there are multiple subalgebras one can consider. In the rest of this subsection we will explore what happens in the different cases. First, we will treat the case where there is no superselection whatsoever. Then we will see what happens when all the clocks are subjected to superselection. There are of course a multitude of intermediate cases where only some clocks are superselected, but to avoid overcomplicating the narrative we will not explicitly study these. It is straightforward to see how these intermediate cases mix the properties of two cases we study. Finally, we will see what happens when we additionally \emph{restrict} the sector of a particular clock.

\subsubsection{No superselection}

Let us first consider the case where there is no superselection. The algebra of observables for a set of clocks $R$ may then be written (without yet imposing gauge-invariance)
\begin{equation}
    \mathcal{A}_{SR} = \mathcal{A}_S\otimes \bigotimes_{C_j\in R} \mathcal{B}(L^2(\sigma_j))\otimes \mathcal{B}(\mathbb{C}^{m_j}).
\end{equation}
The gauge-invariant subalgebra may then be written (rearranging tensor factors for convenience)
\begin{equation}
    \mathcal{A}^H_{SR} = \qty\Big(\mathcal{A}_S\otimes \bigotimes_{C_j\in R} \mathcal{B}(L^2(\sigma_j)))^H\otimes \bigotimes_{C_j\in R}  \mathcal{B}(\mathbb{C}^{m_j}).
    \label{eq:degClockAlgebra}
\end{equation}
The first factor is equivalent to the algebra in the non-degenerate case, while the latter factor is just a matrix algebra. The trace on the full $\mathcal{A}^H_{SR}$ may be constructed as the tensor product of the traces on the two tensor factors. Since the latter tensor factor is a finite type I algebra, the Type of $\mathcal{A}^H_{SR}$ is the same as in the non-degenerate case, i.e.\ if $R$ contains only a single clock of energy bounded below, then $\mathcal{A}^H_{SR}$ is type II${}_1$, otherwise it is type II${}_\infty$.

As previously, the trace may be written as the expectation value in a state $\ket{\Psi}$. This state may be constructed like Eq.~\eqref{Equation: Psi tracial state}, except we have to additionally include maximally mixed states over two copies of the multiplicity Hilbert spaces $\mathbb{C}^{m_j}$. Thus,
\begin{equation}
    \ket{\Psi} = \ket{\psi_S} \otimes\ket*{\psi_{R_{\bar{i}}}}\otimes e^{-\beta \hat{H}_i/2}\ket{0}_i \otimes \bigotimes_{C_j\in R} \sum_{\lambda_j=1}^{m_j} \ket{\lambda_j}_j\otimes\ket{\lambda_j}_j,
\end{equation}
where $\ket{\lambda_j}_j$,~$\lambda_j=1,\dots,m_j$ is an orthonormal basis of $\mathbb{C}^{m_j}$ labelling the degeneracy sectors. Let us now set
\begin{equation}
    \ket*{\psi_{SR_{\bar{i}}}} = \ket{\psi_S} \otimes\ket*{\psi_{R_{\bar{i}}}} \otimes \bigotimes_{C_j\in R_{\bar{i}}} \sum_{\lambda_j=1}^{m_j} \ket{\lambda_j}_j\otimes\ket{\lambda_j}_j,
\end{equation}
so that
\begin{equation}
    \ket{\Psi} = \ket*{\psi_{SR_{\bar{i}}}}\otimes e^{-\beta H_i/2}\ket{0}_i \otimes \sum_{\lambda_i=1}^{m_i} \ket{\lambda_i}_i\otimes\ket{\lambda_i}_i.
\end{equation}

One then finds that a relative Tomita operator for $\mathcal{A}_{SR}^H$ from $\ket{\Psi}$ to a physical state $\Ket{\phi}$ may be written
\begin{equation}
    \label{Equation: phi Psi relative tomita degenerate no superselection}
    \begin{split}
        S_{\phi|\Psi} = \Pi_{\text{phys}} \sum_{\lambda_i,\lambda'_i}\int_{\mathds{R}} \dd{t} &\ket{t}_i\otimes \ket{\lambda_i}_i S_{\phi_{|i}(0,\lambda'_i)|\psi_{SR_{\bar{i}}}}\bra{0}_i\otimes\bra{\lambda'_i}_i\otimes\bra{\lambda_i}_i \\
        &\exp(-i(t+i\beta/2)(\hat{H}_S+\hat{H}_{R_{\bar{i}}}-\hat{H}_{R_{\bar{i}}^*}+\hat{H}_i)),
    \end{split}
\end{equation}
Here, $S_{\phi_{|i}(0,\lambda'_i)|\psi_{SR_{\bar{i}}}}$ is a relative Tomita operator for 
\begin{equation}
    \mathcal{A}_{R_{\bar{i}}S} = \mathcal{A}_S\otimes \bigotimes_{C_j\in R_{\bar{i}}} \mathcal{B}(L^2(\sigma_j))\otimes \mathcal{B}(\mathbb{C}^{m_j}),
\end{equation}
from $\ket*{\psi_{SR_{\bar{i}}}}$ to
\begin{equation}
    \ket*{\phi_{|i}(0,\lambda'_i)} = \bra{\lambda'_i}_i \mathcal{R}_i(0)\Ket{\phi} = \mathcal{R}_{i,\lambda'_i}(0)\Ket{\phi}.
\end{equation}
As before, we may use Eq.~\eqref{Equation: phi Psi relative tomita degenerate no superselection} to deduce the density operator. One finds
\begin{equation}
    \label{Equation: degenerate density operator without superselection}
    \begin{split}
        \rho_\phi &= \sum_{\lambda_i,\lambda_i'} e^{-S_{0,R}}\hat{V}_i(i\beta/2) \\
        &\int_{\mathds{R}}  \dd{t} \hat{V}_i(t) \mathcal{O}_{C_i}^\tau(\Delta_{\psi_{SR_{\bar{i}}}}^{-1/2} S_{\phi_{|i}(\tau+t,\lambda'_i)|\psi_{SR_{\bar{i}}}}^\dagger S_{\phi_{|i}(\tau,\lambda_i)|\psi_{SR_{\bar{i}}}})  \hat{V}_i(i\beta/2)\otimes r\qty(\ket{\lambda_i'}\bra{\lambda_i}).
    \end{split}
\end{equation}
In computing the entropy of such a density operator, one would have to account for the correlations between the different degeneracy sectors.

\subsubsection{Superselection for all clocks}
\label{sect:superAll}

Suppose now that we are in a situation where superselection occurs for all the clocks, just like in Sect.~\ref{sect:degSuperselection}. This means that we are not allowed to act with operators which change the degeneracy sectors of the clocks.

In this case, the gauge-invariant algebra of the QFT and a set of clocks $R$ decomposes:
\begin{equation}\label{superselectedalgebra}
    \mathcal{A}^H_{SR} = \bigoplus_{\Lambda_R} \mathcal{A}^H_{SR,\Lambda_R},
\end{equation}
where $\Lambda_R = \{\lambda_i\mid C_i\in R\}$. Each $\mathcal{A}^H_{SR,\Lambda_R}$ is the gauge-invariant algebra within a degeneracy sector of the clocks in $R$. Each $\mathcal{A}^H_{SR,\Lambda_R}$ is structurally equivalent to the algebra $\mathcal{A}^H_{SR}$ for non-degenerate clocks.

Due to the degeneracy, $\mathcal{A}^H_{SR}$ is not a factor. However, each $\mathcal{A}^H_{SR,\Lambda_R}$ is a type II factor, and thus has a unique trace up to a constant factor. 
For simplicity, we will choose this constant factor to be the same in each sector, which amounts to imposing that the constant $S_{0,R}$ in Eq.~\eqref{Equation: trace} is sector independent. 
Then Eq.~\eqref{Equation: trace} defines the trace on the full algebra $\mathcal{A}^H_{SR}$.

A direct sum of algebras of the same type, also has that type. Thus if $R$ contains only a single clock of energy bounded below, then $\mathcal{A}^H_{SR}$ is type II${}_1$, otherwise it is type II${}_\infty$.

The direct sum structure descends also to the physical Hilbert space:
\begin{equation}
    \mathcal{H}_{\text{phys}} = \bigoplus_{\Lambda_R} \mathcal{H}_{\text{phys}}^{\Lambda_R},
\end{equation}
Here, for convenience we are choosing only to decompose relative to the degeneracy sector labels of $R$, but each $\mathcal{H}_{\text{phys}}^{\lambda_R}$ may of course be further decomposed relative to the degeneracy sector labels of $R^c$. 
Each $\mathcal{A}^H_{SR,\lambda_R}$ has a physical representation $r(\mathcal{A}^H_{SR,\lambda_R})$ acting on $\mathcal{H}_{\text{phys}}^{\Lambda_R}$.

The point now is that we can exploit this direct sum structure to compute the density operator sector by sector. In particular, let us decompose the physical state as
\begin{equation}
    \label{eq:physicalStateDeg}
    \Ket{\phi} = \sum_{\Lambda_R} \sqrt{p^{\Lambda_R}} \Ket*{\phi^{\Lambda_R}},
\end{equation}
where $p^{\Lambda_R}\ge 0$ is chosen such that $\Ket*{\phi^{\Lambda_R}}\in\mathcal{H}_{\text{phys}}^{\Lambda_R}$ is normalised. Explicitly, we have
\begin{equation}
    p^{\Lambda_R} = \Bra{\phi}\Pi^{\Lambda_R}\Ket{\phi}, \qq{and} \Ket*{\phi^{\Lambda_R}} = \frac1{\sqrt{p^{\Lambda_R}}} \Pi^{\Lambda_R}\Ket{\phi},
    \label{eq:degReducedStates}
\end{equation}
where $\Pi^{\Lambda_R}=\bigotimes_{C_i\in R}\Pi_{\lambda_i}$ is the projector onto the $\Lambda_R$ degeneracy sector. Then, working sector by sector, the density matrix corresponding to $\Ket{\phi}$ is given by
\begin{equation}
    \rho_\phi = \sum_{\Lambda_R} p^{\Lambda_R} \Pi^{\Lambda_R} \rho_\phi^{\Lambda_R},
    \label{Equation: degenerate density operator}
\end{equation}
where
\begin{equation}
    \label{Equation: degenerate density operator with superselection}
    \rho_\phi^{\Lambda_R} = e^{-S_{0,R}}\hat{V}_i(i\beta/2) 
    \int_{\mathds{R}} \dd{t} \hat{V}_i(t) \mathcal{O}_{C_i}^\tau(\Delta_{\psi_{SR_{\bar{i}}}}^{-1/2} S_{\phi^{\Lambda_R}_{|i}(\tau+t)|\psi_{SR_{\bar{i}}}}^\dagger S_{\phi^{\Lambda_R}_{|i}(\tau)|\psi_{SR_{\bar{i}}}}\Delta_{\psi_{SR_{\bar{i}}}}^{-1/2}) \hat{V}_i(i\beta/2).
\end{equation}
Here,
\begin{equation}
    \label{eq:PWDeg}
    \ket*{\phi^{\Lambda_R}_{|i}(\tau)} = \mathcal{R}_i(\tau) \Ket*{\Phi^{\Lambda_R}}
\end{equation}
is the state in the perspective of $C_i$, in the $\Lambda_R$ sector.

The entropy may now similarly be decomposed sector by sector. Indeed, we have
\begin{equation}
    \log\rho_\phi = \sum_{\Lambda_R} \Pi^{\Lambda_R} \qty(\log p^{\Lambda_R} + \log\rho_\phi^{\Lambda_R}),
\end{equation}
which implies that
\begin{equation}
    S[\phi] = -\Bra{\phi}\log\rho_\phi\Ket{\phi} = -\sum_{\Lambda_R} p^{\Lambda_R} \log p^{\Lambda_R} + \sum_{\Lambda_R} p^{\Lambda_R} S^{\Lambda_R}[\phi],
    \label{Equation: degenerate entropy}
\end{equation}
where $S^{\Lambda_R}[\phi] = -\Bra*{\phi^{\Lambda_R}}\log \rho_\phi^{\Lambda_R}\Ket*{\phi^{\Lambda_R}}$ is the entropy in the $\Lambda_R$ sector. The first term on the right hand side above is a Shannon entropy for the probability distribution of the sectors, while the second term is the entropy \emph{averaged over} the sectors.

To go further with the computation of the entropy amounts to evaluating $S^{\Lambda_R}[\phi]$. However, within each sector this is just equivalent to evaluating the entropy in the non-degenerate case. Thus, the entropy in the superselecting case may be computed by applying non-degenerate arguments sector by sector, and then applying Eq.~\eqref{Equation: degenerate entropy}.

\subsubsection{Fixing the sector for one clock}

Let us suppose we fix the sector of a single clock $C_i$ to $\lambda_i$. This amounts to restricting to the Hilbert space
\begin{equation}
    \Pi_{\lambda_i}\mathcal{H}_{\text{kin}} = \mathcal{H}_S\otimes \mathcal{H}_i^{\lambda_i}\otimes\bigotimes_{j\ne i} \mathcal{H}_j.
\end{equation}
Similarly, the algebra of operators (in both the no superselection and superselection cases) is restricted to $\Pi_{\lambda_i}\mathcal{A}_{SR}^H\Pi_{\lambda_i}$. 
The trace on this algebra may be simply constructed as the restriction of the trace on the original larger algebra $\mathcal{A}_{SR}^H$. 
Similarly, if $\rho$ is the density operator on the larger algebra, then $\Pi_{\lambda_i}\rho\Pi_{\lambda_i}$ is the density operator on the restricted algebra.

Thus, we can straightforwardly write down the density operator in either of the two cases, using the previous results~\eqref{Equation: degenerate density operator without superselection} and~\eqref{Equation: degenerate density operator}. In the case of no superselection for the other clocks, we obtain:
\begin{equation}
    \rho_\phi = e^{-S_{0,R}}\Pi_{\lambda_i}\hat{V}_i(i\beta/2)\int_{\mathds{R}}  \dd{t} \hat{V}_i(t) \mathcal{O}_{C_i}^\tau(\Delta_{\psi_{SR_{\bar{i}}}}^{-1/2} S_{\phi_{|i}(\tau+t,\lambda_i)|\psi_{SR_{\bar{i}}}}^\dagger S_{\phi_{|i}(\tau,\lambda_i)|\psi_{SR_{\bar{i}}}}) \hat{V}_i(i\beta/2).
\end{equation}

In the case of superselection, we simply restrict the sum in Eq.~\eqref{Equation: degenerate density operator} to those $\Lambda_R$ consistent with $\lambda_i$. The $\rho_\phi^{\Lambda_R}$ are still given by Eq.~\eqref{Equation: degenerate density operator with superselection}.

\section{Semiclassical regime}
\label{sec_entropy}

In the preceding sections we have worked out explicit expressions for density operators associated with a variety of gauge-invariant subalgebras in the presence of a variety of types of clock frames. We now turn to the computation of entanglement entropies associated with such algebras.
For a general state $\Ket{\phi}$, it does not seem possible to go further than the implicit expression 
\begin{equation}
    S[\phi] = -\bra*{\phi_{|i}(\tau)}\log\rho_{\phi|i}(\tau)\ket*{\phi_{|i}(\tau)} 
\end{equation}
for the entropy. To make progress we will first consider a restricted (but physically important) class of states: those falling within a semiclassical regime defined by the following two assumptions. 
(We will focus on the case of non-degenerate clocks, but the results of this section may be straightforwardly generalised to the density operators for degenerate clocks given in Sect.~\ref{sect:rhoDeg}.)
\begin{itemize}
    \item First, we assume that there is an $\epsilon>0$ such that for any $\hat{a}\in\mathcal{A}_{S}\otimes\bigotimes_{C_j\in R_{\bar{i}}}\mathcal{B}(\mathcal{H}_{C_j})$ 
    \begin{equation}
        \abs{\Mel{\phi}{\mathcal{O}_{C_i}^\tau(\hat{a}) \hat{V}_i(t)}{\phi}}\ll \abs{\Mel{\phi}{\mathcal{O}_{C_i}^\tau(\hat{a})}{\phi}} \qq{if} \abs{t} > \order{\epsilon}.
        \label{Equation: semiclassical condition 1}
    \end{equation}
    In other words, the expectation values of dressed observables are peaked when no overall reorientation of $C_i$ is being done. One can roughly speaking think of this as a condition that ``the state $\Ket{\phi}$ is peaked around a particular orientation for $C_i$''. 
    Of course, unlike the above equation, this na\"ive statement is not gauge invariant. The correct and more precise statement is that there is some degree of freedom (or collection of degrees of freedom) in the state $\Ket{\phi}$ which is capable of keeping track of reorientations of $C_i$, 
    and which is peaked around `no reorientation'. This is easiest to see if we set $\hat{a}=\mathds{1}$; the above equation then means that reorienting the clock by a little bit $\epsilon$ results in an almost orthogonal state. Allowing $\hat{a}$ to be general means that this happens independently of the action of any dressed operators.
    \item Second, consider the operator $r(e^{it\hat{H}_S})$, i.e.\ the physical representation of evolution by the QFT Hamiltonian.
    Then we assume
    \begin{equation}
        r(e^{it\hat{H}_S})\Ket{\phi}\approx e^{it\mathcal{E}}\Ket{\phi} \qq{if} \abs{t} <\order{\epsilon},
        \label{Equation: semiclassical condition 2}
    \end{equation}
    for some constant 
    \begin{equation}
        \mathcal{E} = \Expval{r(\hat{H}_S)}{\phi}.
    \end{equation}
    Thus, within times of $\order{\epsilon}$, the QFT degrees of freedom only evolve by an overall phase. Put another way, the system is in an approximate eigenstate of $\hat{H}_S$ (of course, it could also be an exact eigenstate of $\hat{H}_S$, such as the vacuum).
\end{itemize}
In combination, by Eq.~\eqref{Equation: semiclassical condition 1} there is an effectively fixed time (the orientation of $C_i$), which, by Eq.~\eqref{Equation: semiclassical condition 2}, acts as a \emph{classical} parameter on which the \emph{quantum} state of the fields depends. This is why we call this a \emph{semiclassical} regime. 

An alternative formulation of these assumptions is as follows:
\begin{equation}
    (\Delta H_S)^2_\phi \ll (\Delta H_i)^2_\phi,
    \label{Equation: semiclassical fluctuation hierarchy}
\end{equation}
i.e.\ the variance of the QFT Hamiltonian is suppressed relative to the variance of the clock Hamiltonian. Indeed, by the first assumption above we have $(\Delta H_i)^2_\phi\sim 1/\epsilon^2$, and if we define 
\begin{equation}
    \eta = \norm{\epsilon(r(\hat{H}_S)-\mathcal{E})\Ket{\phi}} = (\Delta H_i)^{-1}_\phi (\Delta H_S)_\phi,
\end{equation}
then the second assumption amounts to taking $\eta\ll 1$, which reduces to Eq.~\eqref{Equation: semiclassical fluctuation hierarchy}. Another equivalent way to state these assumptions is that the orientation of $C_i$ must be sufficiently peaked that fluctuations in the QFT Hamiltonian are suppressed.

With these assumptions in place, we are basically allowed to ignore (in a controlled manner) the QFT Hamiltonian $\hat{H}_S$ in certain places, when computing the entropy $S[\phi]$. To heuristically set the stage for justifying this statement (and indeed for explaining what it means), consider the algebra whose entropy we are computing:\footnote{Since we are heuristic here and for the general case, we do not add the extra projectors $\Pi_{|i}$, or alternatively, one can think of $C_i$ being ideal. 
In App.~\ref{Appendix: semiclassical approximation details} they are taken into account.}
\begin{equation}
    \mathcal{A}^\mathrm{phys}_{SR_{\bar{i}}|C_i} = \Big\langle \hat{a}, e^{-it(\hat{H}_S+\sum_{j\ne i}\hat{H}_j)}\,\Big|\, \hat{a} \in \mathcal{A}_{S}\otimes\mathcal{B}(\mathcal{H}_{R_{\bar{i}}})\,; t \in \mathds{R} \Big\rangle''.
\end{equation}
Suppose we were to remove $\hat{H}_S$ from the right hand side. Then what we would end up with would be a rather different algebra, which (since the modified reorientation operator would now commute with field operators, and since the Hamiltonians of the frames in $R_{\bar{i}}$ may be absorbed into the $\mathcal{B}(\mathcal{H}_{R_{\bar{i}}})$ factor) can be written as
\begin{equation}
    \widehat{\mathcal{A}} = \Big\langle \hat{a}, e^{-it(\sum_{j\ne i}\hat{H}_j)} \,\Big|\, \hat{a} \in \mathcal{A}_{S}\otimes\mathcal{B}(\mathcal{H}_{R_{\bar{i}}})\,; t \in \mathds{R}\Big\rangle''
    = \mathcal{A}_{S}\otimes \mathcal{B}(\mathcal{H}_{R_{\bar{i}}}) \otimes \langle\hat{H}_{R^c}\rangle''.
    \label{Equation: semiclassical algebra}
\end{equation}
The approximation for the entropy $S[\phi]$ that we will give will have the interpretation of a kind of entropy with respect to this algebra (but not a von Neumann entropy -- indeed the algebra is type III, being the tensor product of the type III algebra $\mathcal{A}_{S}$ with some other algebra).

\subsubsection*{Some intuition from the product state}

To gain some intuition first, let us consider the case where the reduced state in the perspective of $C_i$ is well-approximated by a product state between the 
QFT and the rest of the frames and we do not suppress $\hat{H}_S$:\footnote{Note that $\ket*{\phi_{|i}(t)}$ must be in the image of $\Pi_{|i}$, restricting which kinds of product states are allowed here.}
\begin{equation}
    \ket*{\phi_{|i}(t)} \approx \ket*{\phi_S(t)}\otimes\ket*{\tilde\phi(t)}.
    \label{eq:productState}
\end{equation}
Thus, we can remove the indices $I,J$ in Eq.~\eqref{eq:reducedDensityOperator}.

It turns out that the sharp peaking described by Eq.~\eqref{Equation: semiclassical condition 1} translates directly to a sharp peaking in the $t$ integral in our expression for the 
density operator\footnote{Indeed, suppose $\hat{a},\hat{b} \in\mathcal{A}_{S}\otimes\bigotimes_{C_j\in R_{\bar{i}}}\mathcal{B}(\mathcal{H}_{j})$. Then we have
\begin{equation}
    \mel*{\psi_{SR_{\bar{i}}}}{\hat{b} S_{\phi(t+\tau)|\psi_{SR_{\bar{i}}}}^\dagger S_{\phi(\tau)|\psi_{SR_{\bar{i}}}}\hat{a}}{\psi_{SR_{\bar{i}}}} = \Mel{\phi}{\mathcal{O}_{C_i}^\tau(\hat{a}\hat{b})\hat{V}_i(t)^\dagger}{\phi},
\end{equation}
and Eq.~\eqref{Equation: semiclassical condition 1} implies that this is suppressed for $\abs{t}>\order{\epsilon}$. 
But since $\ket*{\psi_{SR_{\bar{i}}}}$ is cyclic for $\mathcal{A}_{S}\otimes\bigotimes_{C_j\in R_{\bar{i}}}\mathcal{B}(\mathcal{H}_{j})$, 
it must be true that the operator $S_{\phi(t+\tau)|\psi_{SR_{\bar{i}}}}^\dagger S_{\phi(\tau)|\psi_{SR_{\bar{i}}}}$ itself is suppressed for $\abs{t}>\order{\epsilon}$.} 
in Eqs.~\eqref{eq:physRhoOne} and \eqref{eq:redRhoOne}.
To be precise, the integral is dominated by contributions from $\abs{t}< \order{\epsilon}$. 
At these peaks, Eq.~\eqref{Equation: semiclassical condition 2} means that the QFT part of the integrand may be treated as constant in $t$, and factored out of the integral. 
As a result, the density operator takes the following approximate form (in the perspective of $C_i$):
\begin{equation}
    \rho_{\phi|i}(\tau) \approx e^{-S_{0,R}}\Delta_{\phi_S(\tau)|\psi_S} e^{-\beta\sum_{C_i\in R^c}\hat{H}_i} \rho_{R|i}(\tau).
\end{equation}
Here, $\Delta_{\phi_S(\tau)|\psi_S}$ is the relative modular operator from the QFT {KMS state} $\ket{\psi_S}$ to the state $\ket{\phi_S(\tau)}$ in the perspective of $C_i$, and
\begin{equation}
    \rho_{R|i}(\tau) = \Pi_{|i}\int_{\mathds{R}} \dd{t} e^{it(\hat{H}_S+\sum_{j\ne i}\hat{H}_j)}
    \braket*{\phi_S(\tau)}{\phi_S(\tau+t)} \tr_{R^c}\qty\big(\ket*{\tilde\phi(\tau+t)}\!\!\bra*{\tilde\phi(\tau)})
\end{equation}
has the interpretation of a density operator for the clocks in $R$, from the perspective of $C_i$.\footnote{More precisely, consider the algebra $\mathcal{A}_{R|i}^{\text{phys}} = \Pi_{|i}\mathcal{A}_{R|i}\Pi_{|i}$, 
where $\mathcal{A}_{R|i}$ is generated by $\hat{a} \in \bigotimes_{j\in R_{\bar{i}}}\mathcal{B}(\mathcal{H}_{j})$ and $\exp(-it\hat{H}_S+\sum_{j\ne i}\hat{H}_j)$. 
This algebra describes the clocks in $R$ from the perspective of $C_i$ (including reorientations of $C_i$). A trace on the algebra can be defined by
\begin{equation}
    \Tr\qty\Big(\hat{a}e^{it(\hat{H}_S+\sum_{C_j\in R^c}\hat{H}_j)}) = \tr_{R_{\bar{i}}}(\hat{a}) \delta(t),
\end{equation}
where $\hat{a} \in \bigotimes_{j\in R_{\bar{i}}}\mathcal{B}(\mathcal{H}_{j})$. 
Using this trace, one may show that $\rho_{R|i}(\tau)$ is the density operator of the physical state $\Ket{\phi}$ with respect to the algebra $\mathcal{A}_{R|i}^{\text{phys}}$.}

The various terms in the density operator approximately commute with each other, which makes finding a simplified expression for its logarithm, and hence the entropy, relatively straightforward. One finds
\begin{equation}
    S[\phi] \approx S_{0,R} - S_{\text{rel}}(\phi_S(\tau)||\psi_S) - \beta \sum_{C_i\in R}\expval{\hat{H}_i}_{\phi} + S_R[\phi],
    \label{Equation: intro semiclassical entropy}
\end{equation}
where\footnote{The second equality is only well-defined when $\phi_S$ is separating and requires Connes' cocycle theorem (e.g., see \cite{Jensen:2023yxy}). When $\phi_S$ is not separating, $S_{\text{rel}}(\phi_S(\tau)||\psi_S)$ is infinite \cite{WittenRevModPhys.90.045003}.} 
\begin{align}
    S_{\text{rel}}(\phi_S(\tau)||\psi_S) &= -\bra{\phi_S(\tau)}\log\Delta_{\psi_S|\phi_S(\tau)}\ket{\phi_S(\tau)} \\
    &= \bra{\phi_S(\tau)}\log \Delta_{\phi_S(\tau)|\psi_S}\ket{\phi_S(\tau)} + \beta \mel{\phi_S(\tau)}{\hat{H}_S}{\phi_S(\tau)}.
\end{align}
is the relative entropy of $\ket{\phi_S(\tau)}$ compared to the {KMS} state $\ket{\psi_S}$, with respect to the algebra $\mathcal{A}_{S}$~\cite{Araki:1976zv},\footnote{Despite appearances, this term is $\tau$-independent.} and 
\begin{equation}
    S_R[\phi] = -\bra*{\tilde\phi(\tau)}\log\rho_{R|i}(\tau)\ket*{\tilde\phi(\tau)}
\end{equation}
is the entanglement entropy of the clocks in $R$. This generalises a result of~\cite{Chandrasekaran:2022cip} to the case in which one is allowed to dress observables to arbitrarily many clocks.

Let us now give a bit more detail on when exactly one can expect the semiclassical approximation to work. The sharp peaking in the $t$ integral in Eq.~\eqref{eq:reducedDensityOperator} cannot come from the QFT part of the state, by Eq.~\eqref{Equation: semiclassical condition 2}. 
The only term which can be responsible for it is the part involving the frames, i.e.\ $\tr_{R^c}(\ket*{\tilde{\phi}(\tau+t)}\!\!\bra*{\tilde{\phi}(\tau)})$. In particular, due to the partial trace $\tr_{R^c}$ it is the frames in the \emph{complement} $R^c$ which are responsible for the semiclassical regime (perhaps slightly unintuitively). 
{Note that $\tr_{R^c}(\ket*{\tilde{\phi}(\tau+t)}\!\!\bra*{\tilde{\phi}(\tau)})$ contains a transition amplitude for the complementary clocks and this must be sharply peaked around $t=0$.} To be specific, the {complementary clocks} must have support over a wide range of energies (this is a gauge-invariant condition). 
For example, there could be just one clock in the complement, whose wave function in the energy eigenbasis is slowly varying (this is essentially the scenario studied in \cite{Chandrasekaran:2022cip,Jensen:2023yxy}, except that those authors reduce with respect to a clock in $\mathcal{U}'$ and so the `slowly varying' property would refer to a clock in $\mathcal{U}$). 
On the other hand, there could be many clocks in $R^c$, each of which has an arbitrarily narrow range of energies. Collectively, these clocks would have a total energy supported over a broad range, and in a ``thermodynamic limit'' in which the number of clocks in the complement becomes very large, 
by the law of large numbers the term $\tr_{R^c}(\ket*{\tilde{\phi}(\tau+t)}\!\!\bra*{\tilde{\phi}(\tau)})$ would become sharply peaked in $t$; this would therefore give suitable conditions for a semiclassical approximation. 
It should be noted that this latter example is the natural case in realistic physical situations -- there are, after all, many clocks in the universe!

\subsubsection*{More general case}

Let us now generalise the result above without relying on the state being separable.
Suppose we were to also take the formula~\eqref{eq:reducedDensityIntermed} for the density operator in the perspective of $C_i$, and remove $\hat{H}_S$ wherever it appears. We would end up with\footnote{Here, in writing $\hat{\rho}_\phi(\tau)$ we leave off any remnant of the projector $\Pi_{|i}$, because for reasons discussed in App.~\ref{Appendix: semiclassical approximation details}, we can ignore this in the following discussion of the semiclassical entropy.}
\begin{equation}
    \hat\rho_{\phi}(\tau) = e^{-S_{0,R}-\beta (\hat{H}_{R^c}+\hat{H}_{R_{\bar{i}}^*})} \int_{\mathds{R}} \dd{t} e^{it\sum_{j\ne i}\hat{H}_j} S_{\hat\phi(\tau+t)|\psi_{SR_{\bar{i}}}}^\dagger S_{\hat\phi(\tau)|\psi_{SR_{\bar{i}}}},
    \label{Equation: rho hat}
\end{equation}
where
\begin{equation}
    \ket*{\hat\phi(\tau+t)} = e^{-it\sum_{j\ne i}\hat{H}_j}\ket*{\phi_{|i}(\tau)}
\end{equation}
is the state we would get by evolving the reduced state $\ket*{\phi_{|i}(\tau)}$ with the `modified reorientation operator' $\sum_{j\ne i} \hat{H}_j$.  
Under the semiclassical assumptions made above, it turns out that the entropy may be approximated as follows (a derivation is given in App.~\ref{Appendix: semiclassical approximation details}):
\begin{equation}
    S[\phi] = -\bra*{\phi_{|i}(\tau)}\log\rho_{\phi|i}(\tau)\ket*{\phi_{|i}(\tau)} 
    \approx-\bra*{\hat\phi(\tau)}\log\hat\rho_{\phi}(\tau)\ket*{\hat\phi(\tau)}.
    \label{Equation: hat entropy}
\end{equation}
As alluded to above, the QFT Hamiltonian $\hat{H}_S$ has more or less been eliminated from the right hand side. 

Let us now consider the quantum information theoretic meaning of this approximate result. To this end, consider the Hilbert space
\begin{equation}
    \widehat{\mathcal{H}} = \mathcal{H}_S\otimes\mathcal{H}_{R_{\bar{i}}} \otimes \mathcal{H}_{R_{\bar{i}}}^*\otimes L^2(\sigma_{R^c}).
\end{equation}
This includes field degrees of freedom in $\mathcal{H}_S$, and degrees of freedom of two copies of the frames in $R_{\bar{i}}$ --- but it also contains an additional degree of freedom for the total energy of the frames in $R^c$. 
Any element of $\widehat{\mathcal{A}}$ may be written as a $\mathcal{A}_S \otimes \mathcal{B}(\mathcal{H}_{R_{\bar{i}}})$-valued function of $\hat{H}_{R^c}$. Writing such an element as $a(\hat{H}_{R^c})$ where $a:\sigma_{R^c}\to \mathcal{A}_S\otimes \mathcal{B}(\mathcal{H}_{R_{\bar{i}}})$, we can define a faithful, normal representation of $\widehat{\mathcal{A}}$ on $\widehat{\mathcal{H}}$ as follows:
\begin{equation}
    a(\hat{H}_{R^c}) (\ket{\varphi}\otimes \ket{E}) = a(E)\ket{\varphi} \otimes \ket{E},
\end{equation}
where $\ket{\varphi}\in\mathcal{H}_S\otimes\mathcal{H}_{R_{\bar{i}}}\otimes\mathcal{H}_{R_{\bar{i}}}^*$, operators are taken to act on the first copy of the frames in $\mathcal{H}_{R_{\bar{i}}}$ and $\ket{E}$ is an energy $E$ eigenstate in $L^2(\sigma_{R^c})$. It is easy to verify that the following (non-normalisable) state is cyclic/separating for this representation:
\begin{equation}
    \ket*{\widehat{\Psi}} = \ket{\psi_S} \otimes \bigotimes_{C_j\in R_{\bar{i}}} \int_{\sigma_j} \dd{E_j} \ket{E_j}\otimes\bra{E_j} \otimes \frac1{\sqrt{2\pi}}\int_{\sigma_{R^c}} \dd{E} \ket{E}.
    \label{Equation: semiclassical Psi}
\end{equation}
The expectation value in this state gives a faithful normal weight on the algebra:
\begin{equation}
    \widehat\Psi:\widehat{\mathcal{A}} \to\CC, \qquad a(\hat{H}_{R^c}) \mapsto \frac1{2\pi}\int_{\sigma_{R^c}}\dd{E} \bra*{\psi_S} \tr_{R_{\bar{i}}}\qty(a(E)) \ket*{\psi_S}.
\end{equation}
This weight may be thought of as one in which the fields are in the KMS `vacuum' $\ket{\psi_S}$, the frames in $R_{\bar{i}}$ are maximally mixed, and the energy of the complementary frames $R^c$ is uniformly distributed.

In App.~\ref{Appendix: semiclassical approximation details}, it is shown that the modular operator of $\ket*{\widehat\Psi}$ is $\Delta_{\widehat\Psi}=e^{-\beta \hat{H}_S}$, and that moreover the relative modular operator from $\ket*{\widehat\Psi}$ to $\ket*{\hat\phi(\tau)}$ is related to~\eqref{Equation: rho hat} by
\begin{equation}
    \Delta_{\hat\phi(\tau)|\widehat\Psi} = e^{S_{0,R}+\beta \hat{H}_{R^c}}\hat\rho_\phi(\tau).
    \label{Equation: semiclassical relative modular}
\end{equation}
Using these results in the formula for the entropy, we find
\begin{align}
    S[\phi] &\approx S_{0,R} + \beta \bra*{\hat\phi(\tau)}\hat{H}_{R^c}\ket*{\hat\phi(\tau)} - \bra*{\hat\phi(\tau)}\log \Delta_{\hat\phi(\tau)|\widehat\Psi} \ket*{\hat\phi(\tau)} \label{Equation: entropy decomp (not separating)}\\
     &= S_{0,R} + \beta \bra*{\hat\phi(\tau)}\qty(\hat{H}_S+\hat{H}_{R^c})\ket*{\hat\phi(\tau)} + \bra*{\hat\phi(\tau)}\log \Delta_{\widehat\Psi|\hat\phi(\tau)} \ket*{\hat\phi(\tau)},\label{Equation: entropy decomp}
\end{align}
where the second line holds when $\ket*{\hat\phi(\tau)}$ is separating for the algebra above, and then follows from $\log\Delta_{\hat\phi(\tau)|\widehat\Psi} = \log\Delta_{\widehat\Psi} + \log\Delta_{\hat\phi(\tau)} - \log\Delta_{\widehat\Psi|\hat\phi(\tau)}$.  
The first term in this entropy formula reflects an overall state-independent ambiguity, coming from the choice of normalisation in the trace. 
The second term may be rewritten as the expectation of $-\beta \hat{H}_R$ in the state $\Ket{\phi}$. The final term may be recognised as a relative entropy between $\ket*{\widehat\Psi}$ and $\ket*{\hat\phi(\tau)}$ with respect to the algebra above. Overall, the entropy in the semiclassical regime may be written
\begin{equation}
    S[\phi] \approx S_{0,R} - \beta \expval{\hat{H}_R}_\phi - S_{\text{rel}}(\hat\phi(\tau)||\widehat\Psi). 
    \label{Equation: semiclassical entropy}
\end{equation}

\subsection{Shannon entropy contribution from energy of complementary clocks}
\label{Subsection: complementary energy}

The `effective' algebra $\widehat{\mathcal{A}}$ represented in equation \eqref{Equation: semiclassical algebra} has a non-trivial center generated by $\hat{H}_{R^c}$, the total Hamiltonian of the complementary clocks. It turns out that the relative modular operator $\Delta_{\hat\phi(\tau)|\widehat\Psi}$ commutes with $\hat{H}_{R^c}$, and thus may be decomposed as a direct integral over the eigenspaces of $\hat{H}_{R^c}$. This results in a contribution to the entropy $S[\phi]$ that takes the form of a classical Shannon entropy for the probability distribution corresponding to measurements of $\hat{H}_{R^c}$.

More precisely, the projection-valued measure for measurements of $\hat{H}_{R^c}$ is $P(E)\dd{E}$, for which
\begin{equation}
    P(E) = \delta\qty\big(E- \sum_{\mathclap{C_j\in R^c}} \hat{H}_j) = \frac1{2\pi} \int_{\mathds{R}} \dd{t}  e^{it(E-\sum_{C_j\in R^c} \hat{H}_j)}.
    \label{Equation: complementary energy pvm}
\end{equation}
From this, we may write down the Born probability distribution for measurements of $\hat{H}_{R^c}$:
\begin{equation}
    p_E = \bra*{\hat\phi(\tau)}P(E)\ket*{\hat\phi(\tau)}.
\end{equation}
Furthermore, the expectation values of operators $\hat{a} \in \mathcal{A}_S\otimes \mathcal{B}(\mathcal{H}_{R_{\bar{i}}})$ may be written
\begin{equation}
    \bra*{\hat\phi(\tau)}\hat{a}\ket*{\hat\phi(\tau)} = \int_{\sigma_{R^c}}\dd{E} p_E \phi_E(\hat{a}),
\end{equation}
where\footnote{Here we are assuming for simplicity that $p_E\ne 0$ for all $E\in \sigma_{R^c}$. It is straightforward to account for the case where this does not hold, by simply excluding values of $E$ for which $p_E=0$ in the following arguments.}
\begin{equation}
    p_E\phi_E(\hat{a}) = \bra*{\hat\phi(\tau)}P(E)\hat{a}\ket*{\hat\phi(\tau)}
\end{equation}
This functional $\phi_E$ defines a state on $\mathcal{A}_S\otimes\mathcal{B}(\mathcal{H}_{R_{\bar{i}}})$, and it may be straightforwardly confirmed that the relative modular operator from 
\begin{equation}
    \ket*{\bar\psi} = \ket{\psi_S} \otimes \bigotimes_{C_j\in R_{\bar{i}}} \int_{\sigma_j} \dd{E_j} \ket{E_j}\otimes\bra{E_j}
\end{equation}
to $\phi_E$ takes the form
\begin{equation}
    \Delta_{\phi_E|\bar\psi} = \frac1{p_E}e^{-\beta \hat{H}_{R_{\bar{i}}^*}} S_{\hat\phi(\tau)|\psi_{SR_{\bar{i}}}}^\dagger P(E)S_{\hat\phi(\tau)|\psi_{SR_{\bar{i}}}}.
    \label{Equation: energy conditioned relative modular}
\end{equation}
Note that $\bar\psi$ is the tensor product of the QFT KMS state $\ket{\psi_S}$ with a maximally mixed state for the frames in $R_{\bar{i}}$.

Using the identity
\begin{equation}
    S_{\hat\phi(\tau+t)|\psi_{SR_{\bar{i}}}} = e^{-it\hat{H}_{R^c}}S_{\hat\phi(\tau)|\psi_{SR_{\bar{i}}}}e^{it\hat{H}_{R_{\bar{i}}}},
\end{equation}
we may also write
\begin{equation}
    \begin{split}
        \Delta_{\hat\phi(\tau)|\widehat\Psi} &= 
        e^{-\beta \hat{H}_{R_{\bar{i}}^*}} \int_{\mathds{R}} \dd{t} e^{it\sum_{j\ne i}\hat{H}_j} S_{\hat\phi(\tau+t)|\psi_{SR_{\bar{i}}}}^\dagger S_{\hat\phi(\tau)|\psi_{SR_{\bar{i}}}}\\
        &=e^{-\beta \hat{H}_{R_{\bar{i}}^*}} \int_{\mathds{R}} \dd{t} e^{it\hat{H}_{R^c}} S_{\hat\phi(\tau)|\psi_{SR_{\bar{i}}}}^\dagger e^{it\hat{H}_{R^c}}S_{\hat\phi(\tau)|\psi_{SR_{\bar{i}}}}\\
        &=2\pi \int_{\sigma_{R^c}}\dd{E} P(E) e^{-\beta \hat{H}_{R_{\bar{i}^*}}}S_{\hat\phi(\tau)|\psi_{SR_{\bar{i}}}}^\dagger P(E)S_{\hat\phi(\tau)|\psi_{SR_{\bar{i}}}}.
    \end{split}
\end{equation}
Recognising the integrand as $P(E) p_E \Delta_{\phi_E|\bar\psi}$, and using the facts that the integrand commutes with $\hat{H}_{R^c}$, and $P(E)P(E') = \delta(E-E')P(E)$, we may write
\begin{equation}
    \begin{split}
        \log \Delta_{\hat\phi(\tau)|\widehat\Psi} &= \int \dd{E} P(E) \log(2\pi p_E \Delta_{\phi_E|\bar\psi})\label{Equation: relative modular E integral}\\
        &= \log(2\pi) + \int \dd{E} P(E) \qty(\log p_E + \log \Delta_{\phi_E|\bar\psi}).
    \end{split}
\end{equation}
Substituting this into the entropy formula, we find
\begin{equation}
    S[\phi] \approx S_{0,R} - \log(2\pi) + \beta\expval*{\hat{H}_{R^c}}{\hat\phi(\tau)} - \int_{\sigma_{R^c}} \dd{E} p_E \log p_E - \int_{\sigma_{R^c}} \dd{E} p_E \phi_E(\log\Delta_{\phi_E|\bar\psi}).
\end{equation}
The third term appearing above is the promised Shannon entropy of $\hat{H}_{R^c}$. In the case that $\phi_E$ is separating for $\mathcal{A}_S\otimes\mathcal{B}(\hat{H}_{R_{\bar{i}}})$, we may rewrite the final term in terms of relative entropies as we have done previously. The result is
\begin{equation}
    S[\phi]\approx S_{0,R}-\log (2\pi) - \beta \expval{\hat{H}_R}_\phi - \int_{\sigma_{R^c}} \dd{E} p_E \log p_E - \int_{\sigma_{R^c}} \dd{E} p_E S_{\text{rel}}(\phi_E||\bar\psi).
\end{equation}
The final term now readily can be identified as the relative entropy from $\bar\psi$ of the state $\phi_E$, \emph{averaged over} $E$, according to the probability distribution $p_E$. The structure of this formula is reminiscent of the entropies in~\cite{Donnelly_2012, Donnelly_2015}, as is to be expected for algebras with non-trivial center.

\subsection{Generalised entropy}
\label{Subsection: generalised entropy}

By arguing as in~\cite{Jensen:2023yxy}, one may view Eq.~\eqref{Equation: semiclassical entropy} as a kind of gravitational generalised entropy, with an expected area term. However, our formula holds more generally than has been previously considered. First, we are allowing the state $\ket*{\phi_{|i}(\tau)}$ to be arbitrarily entangled between the QFT and the clocks (insofar as this is compatible with the semiclassical assumptions above), whereas for example~\cite{Chandrasekaran:2022cip, Jensen:2023yxy} considered only the case where $\ket*{\phi_{|i}(\tau)}$ factorises as a product state between the QFT and the clocks. Second, we are computing the entropy one gets with respect to arbitrary subsets $R$ of clocks (whereas previously only a single clock has been involved). The resulting entropy then in fact differs from the generalised entropy, depending on which clocks $R$ we use. To see this, let us proceed with a rough outline of the arguments of~\cite{Jensen:2023yxy}; for further details of the assumptions involved we refer the reader to that paper. We introduce some kind of UV regulator on the fields, such that the QFT algebra $\mathcal{A}_S$ is no longer type III. Then $\widehat{\mathcal{A}}$ itself is no longer type III, which means that it has well-defined density operators for states (and weights). In terms of these density operators, the modular and relative modular operators factorise as follows:
\begin{equation}
    \Delta_{\widehat\Psi} = \rho_{\widehat\Psi} (\rho'_{\widehat\Psi})^{-1}, \qquad \Delta_{\hat\phi(\tau)|\widehat\Psi} = \rho (\rho'_{\widehat\Psi})^{-1}.
\end{equation}
Here $\rho_{\widehat\Psi}$ and $\rho$ are the UV regulated density operators of $\widehat\Psi$ and $\hat\phi$ respectively, while $\rho'_{\widehat\Psi}$ is the UV regulated density operator of $\widehat\Psi$ with respect to the commutant of $\widehat{\mathcal{A}}$. 
Since $\Delta_{\widehat\Psi} = e^{-\beta \hat{H}_S}$ we can determine these operators in terms of $\hat{H}_S$. 
As specified at the beginning of Sect.~\ref{Section: arbitrary number of observers}, $\hat{H}_S$ is the generator of a diffeomorphism acting on the fields, and as such may be written in terms of the energy momentum tensor of the fields $\hat{T}^{ab}$ as follows:
\begin{equation}
    \hat{H}_S = \hat{H}_\xi - \hat{H}'_\xi, \qq{where} H_\xi = \int_\Sigma \dd{\Sigma_a}\xi_b \hat{T}^{ab} \qq{and} \hat{H}'_\xi = -\int_{\Sigma'} \dd{\Sigma_a}\xi_b \hat{T}^{ab}.
\end{equation}
Here, $\Sigma,~\Sigma'$ are Cauchy surfaces for $\mathcal{U}$ and its causal complement $\mathcal{U}'$, and $\xi$ is the vector field corresponding to the diffeomorphism generated by $\hat{H}_S$. Thus we may write
\begin{equation}
    \rho_{\widehat\Psi} = \frac{e^{-\beta \hat{H}_\xi}}{Z_\xi},\qquad
    \rho'_{\widehat\Psi} = \frac{e^{-\beta \hat{H}'_\xi}}{Z_\xi},
\end{equation}
where we have introduced a normalisation constant $Z_\xi$. We thus have
\begin{equation}
    \log\Delta_{\hat\phi(\tau)|\Psi} = \log \rho + \beta \hat{H}'_\xi + \log Z_\xi.
\end{equation}
Using this in~\eqref{Equation: entropy decomp (not separating)}, one finds
\begin{equation}
    S[\phi] \approx S_{0,R} - \log Z_\xi + \beta \bra*{\hat\phi(\tau)}(\hat{H}_{R^c}-\hat{H}'_\xi)\ket*{\hat\phi(\tau)} - \bra*{\hat\phi(\tau)}\log\rho\ket*{\hat\phi(\tau)}.
\end{equation}
We may use the freedom in the factor $e^{-{S_{0,R}}}$ appearing in the trace~\eqref{Equation: trace} to set $S_{0,R} = \log Z_\xi$, thus eliminating the first two terms. The last term is the (UV regulated) von Neumann entropy $S_{\widehat{\mathcal{A}}}[\hat\phi(\tau)]$ of the state $\ket*{\hat\phi(\tau)}$ with respect to the algebra $\widehat{\mathcal{A}}$, i.e.\ of the fields in $\mathcal{U}$, the frames $R_{\bar{i}}$, and the complementary frame energy $\hat{H}_{R^c}$. To address the middle term, we use the conjecture of~\cite{Jensen:2023yxy} that $\xi$ essentially behaves as a boost near the boundary of $\mathcal{U}$, from which it follows that
\begin{equation}
    \beta \hat{H}_\xi' = \beta \hat{H}_{R_{\text{out}}} -\frac{\hat{A}}{4\GN}
\end{equation}
is a constraint in the gravitational theory. Here, $\hat{H}_{R_{\text{out}}}=\sum_{C_j\in R_{\text{out}}} \hat{H}_j$ is the total Hamiltonian of all the frames $R_{\text{out}}$ outside $\mathcal{U}$, 
while $\hat{A}$ is the area of the boundary of $\Sigma$, i.e.\ the codimension 2 corner of $\mathcal{U}$, and $\GN$ is Newton's constant. Note that under our present assumptions, $R^c$ and $R_{\text{out}}$ need not be the same set of clocks. 
Putting this all together (and using also the fact that $\hat{H}_{R^c}-\hat{H}_{R_{\text{out}}} = \hat{H}_{R_{\text{in}}} - \hat{H}_R$, where $\hat{H}_{R_{\text{in}}}$ is the total Hamiltonian of the frames \emph{inside} of $\mathcal{U}$), we get
\begin{equation}
    S[\phi] \approx \expval{\frac{\hat{A}}{4\GN}}_{\hat\phi(\tau)} + S_{\widehat{\mathcal{A}}}[\hat\phi(\tau)] - \beta\expval{\hat{H}_{R_{\text{in}}}-\hat{H}_R}_\phi.
    \label{Equation: generalised entropy}
\end{equation}
Thus, we obtain something very much like a gravitational generalised entropy, with a couple of frame-dependent caveats. The most obvious caveat is in the final term, 
which gives the difference in energies between the frames located in $\mathcal{U}$, and the frames making up the set $R$. This term disappears in the case $R=R_{\text{in}}$, although of course the above formula holds more generally than this. 
The other caveat is that the second term is not just an entropy of the QFT but also of the frames. As such, it is sensitive to the way in which the frames are entangled with each other, and with the QFT.

\subsection{Special case: separable QFT and frames}
\label{Subsection: separable state}

A special case occurs when the state $\ket*{\hat\phi(\tau)}$ is approximately separable between the fields and the frames:\footnote{This is a similar discussion as to around Eq.~\ref{eq:productState}, but here we start from the formula for multiple clocks.}
\begin{equation}
    \ket*{\hat\phi(\tau)} \approx \ket*{\phi_S(\tau)}\otimes\ket*{\tilde\phi(\tau)}, \qq{where} \ket*{\phi_S(\tau)}\in\mathcal{H}_S, \, \ket*{\tilde{\phi}(\tau)}\in\mathcal{H}_{R_{\bar{i}}}\otimes\mathcal{H}_{R^c}.
    \label{Equation: approximate product state}
\end{equation}

Our results apply in the presence of arbitrary entanglement, but previous works such as~\cite{Chandrasekaran:2022cip,Jensen:2023yxy} exclusively employed states of this product form in the semiclassical limit. However, even though the semiclassical assumptions restrict the kind of entanglement allowed, such product states~\eqref{Equation: approximate product state} only make up a small subset of the full set of semiclassical states, for which generically the fields and the frames will be non-trivially entangled. In the interest of making contact with these earlier papers, let us show how our results specialize to the case~\eqref{Equation: approximate product state}.

In a product state, the relative entropy term in the entropy may be further decomposed into contributions from $\ket*{\phi_S(\tau)}$ and $\ket*{\tilde\phi(\tau)}$. Indeed, the state $\ket*{\widehat\Psi}$ is also separable, which allows us to decompose the relative modular operator as
\begin{equation}
    \Delta_{\hat{\phi}(\tau)|\widehat\Psi} \approx \Delta_{\phi_S(\tau)|\psi_S}\otimes\Delta_{\tilde\phi(\tau)|\widetilde\Psi},
\end{equation}
where
\begin{equation}
    \ket*{\widetilde\Psi} = \bigotimes_{C_j\in R_{\bar{i}}} \int_{\sigma_j} \dd{E_j} \ket{E_j}\otimes\bra{E_j} \otimes \frac1{\sqrt{2\pi}}\int_{\sigma_{R^c}} \dd{E} \ket{E}.
\end{equation}
We can explicitly confirm this by using a decomposition as in~\eqref{eq:reducedDensityOperator} to write
\begin{equation}
    \begin{split}
    \Delta_{\hat\phi(\tau)|\widehat\Psi} &= e^{S_{0,R}+\beta \hat{H}_{R^c}} \hat\rho_\phi(\tau) \\
    &\approx \Delta_{\phi_S(\tau)|\psi_S} \otimes \int_{\mathds{R}} \dd{t} e^{it\sum_{j\ne i}\hat{H}_j } \tr_{R^c}(\ket*{\tilde\phi(\tau+t)}\bra*{\tilde\phi(\tau)}),
    \end{split}
\end{equation}
and we may identify the latter factor as $\Delta_{\tilde\phi(\tau)|\widetilde\Psi}$. Actually, it may be confirmed that taking expectation values in $\ket*{\widetilde\Psi}$ gives a trace on $\mathcal{B}(\mathcal{H}_{R_{\bar{i}}})\otimes\{\hat{H}_{R^c}\}''$ (although certainly not the only one since this is not a factor). Since $\Delta_{\tilde\phi(\tau)|\widetilde\Psi}$ is an element of this algebra, it is thus actually the density operator of the state $\ket*{\hat\phi(\tau)}$ with respect to this trace and algebra. We write this as $\rho_{\phi,R_{\bar{i}}}(\tau)=\Delta_{\tilde\phi(\tau)|\widetilde\Psi}$ to denote that it is the density operator of the frames. Using these results in the formula for the entropy~\eqref{Equation: semiclassical entropy}, one finds
\begin{equation}
    \begin{split}
    S[\phi] &\approx S_{0,R} + \beta \bra*{\hat\phi(\tau)}\hat{H}_{R^c}\ket*{\hat\phi(\tau)} - \bra*{\hat\phi(\tau)}\log \Delta_{\phi_S(\tau)|\psi_S} \ket*{\hat\phi(\tau)} + S_R[\phi] \\
     &= S_{0,R} - \beta \expval{H_R}_\phi - S_{\text{rel}}(\phi_S(\tau)||\psi_S) + S_R[\phi],
     \label{Equation: separable semiclassical entropy}
    \end{split}
\end{equation}
where the second line holds if $\ket*{\phi_S(\tau)}$ is separating with respect to $\mathcal{A}_S$, and
\begin{equation}\label{eq: frame entropy contribution}
    S_R[\phi] = -\bra*{\tilde\phi(\tau)}\log\rho_{\phi,R_{\bar{i}}}(\tau)\ket*{\tilde\phi(\tau)}
\end{equation}
is the entropy of the clocks. 

It should be noted that $S_R[\phi]$, as written above, appears to depend on a choice of $C_i\in R$ -- but it is actually independent of this choice, to leading order in the semiclassical approximation. To see this, consider the (type I) algebra
\begin{equation}
    r(\mathcal{B}(\mathcal{H}_R)^H) = \langle\mathcal{O}^\tau_{C_i}(\hat{a}), \hat{V}_i(t) \mid \hat{a}\in \mathcal{B}(\mathcal{H}_{R_{\bar{i}}}), t\in \RR\ \rangle'',
\end{equation}
which acts at the perspective-neutral level. On the right-hand side, we have decomposed this algebra with respect to a particular $C_i\in R$, but clearly the algebra itself is independent of the choice of $C_i$. By the semiclassical and separability assumptions, the expectation value of a general element of this algebra may be approximated as:
\begin{equation}
    \Bra{\phi} \mathcal{O}^\tau_{C_i}(\hat{a}) \hat{V}_i(t) \Ket{\phi} = \bra*{\phi_{|i}(\tau)} \hat{a} e^{it\hat{H}_S}e^{it\sum_{j\ne i}\hat{H}_j}\ket*{\phi_{|i}(\tau)} \approx \bra*{\phi_{|i}(\tau)} \hat{a} e^{it\mathcal{E}}e^{it\sum_{j\ne i}\hat{H}_j}\ket*{\phi_{|i}(\tau)}
\end{equation}
The operators $\hat{a} e^{it\sum_{j\ne i}\hat{H}_j}$ span the algebra $\mathcal{B}(\mathcal{H}_{R_{\bar{i}}})\otimes\langle\hat{H}_{R^c}\rangle''$. Thus the density operator for $r(\mathcal{B}(\mathcal{H}_R)^H)$ may be obtained by pulling back the density operator $\rho_{\phi,R_{\bar{i}}}(\tau)$ for $\mathcal{B}(\mathcal{H}_{R_{\bar{i}}})\otimes\{\hat{H}_{R^c}\}''$ through the homomorphism
\begin{equation}
    \mathcal{O}^\tau_{C_i}(\hat{a}) \hat{V}_i(t) \leftrightarrow \hat{a} e^{it\mathcal{E}}e^{it\sum_{j\ne i}\hat{H}_j}.
\end{equation}
One obtains
\begin{equation}
    \rho_{\phi,R} = \int_{\mathds{R}}  \dd{t} e^{-it\mathcal{E}} r(e^{-itH_R}) \mathcal{O}_{C_i}^\tau\qty(\tr_{SR^c}(e^{-i t\hat{H}_{R^c}}\ket*{\phi_{|i}(\tau)}\bra*{\phi_{|i}(\tau)})).
\end{equation}
Moreover, the von Neumann entropies of the density operators $\rho_{\phi,R}$ and $\rho_{\phi,R_{\bar{i}}}(\tau)$ will be approximately equal. Now, 
\begin{equation}
    \mathcal{O}_{C_i}^\tau\qty(\tr_{SR^c}(e^{-i t\hat{H}_{R^c}}\ket*{\phi_{|i}(\tau)}\bra*{\phi_{|i}(\tau)})) = \tr_{SR^c}(\mathcal{O}_{C_i}^\tau\qty(e^{-i t\hat{H}_{R^c}}\ket*{\phi_{|i}(\tau)}\bra*{\phi_{|i}(\tau)})),
\end{equation}
and
\begin{align}
    \mathcal{O}_{C_i}^\tau\qty(e^{-i t\hat{H}_{R^c}}\ket*{\phi_{|i}(\tau)}\bra*{\phi_{|i}(\tau)})
    &=\mathcal{O}_{C_i}^\tau\qty(e^{-i t\hat{H}_{R^c}}V_{j\to i}(\tau,\tau)\ket*{\phi_{|j}(\tau)}\bra*{\phi_{|j}(\tau)}V_{j\to i}^\dagger(\tau,\tau)) \nonumber \\
    &=\mathcal{O}_{C_i}^\tau\qty(V_{j\to i}(\tau,\tau)e^{-i t\hat{H}_{R^c}}\ket*{\phi_{|j}(\tau)}\bra*{\phi_{|j}(\tau)}V_{j\to i}^\dagger(\tau,\tau)) \nonumber \\
    &=\mathcal{O}_{C_j}^\tau\qty(e^{-i t\hat{H}_{R^c}}\ket*{\phi_{|j}(\tau)}\bra*{\phi_{|j}(\tau)})
\end{align}
for any $C_j\in R$, so $\rho_{\phi,R}$ is independent of the choice of $C_i$. Therefore, $S_R[\phi]$, which was above formulated as the von Neumann entropy of $\rho_{\phi,R_{\bar{i}}}[\phi]$ in \eqref{eq: frame entropy contribution}, may be alternatively formulated as the von Neumann entropy of $\rho_{\phi,R}$, which is independent of the choice of $C_i$.

Note also that the Shannon entropy of $\hat{H}_{R^c}$ is contained within the frame entropy $S_R[\phi]$. Indeed, one may decompose the frame density operator as follows:
\begin{equation}
    \begin{split}
    \rho_{\phi,R_{\bar{i}}}(\tau) &= \int_{\mathds{R}} \dd{t} e^{it\sum_{j\ne i}\hat{H}_j } \tr_{R^c}(\ket*{\tilde\phi(\tau+t)}\bra*{\tilde\phi(\tau)}) \\
    &= \int_{\mathds{R}} \dd{t} e^{it \hat{H}_{R^c} } \tr_{R^c}(e^{-it \hat{H}_{R^c}}\ket*{\tilde\phi(\tau)}\bra*{\tilde\phi(\tau)}) \\
    &\approx 2\pi \int_{\hat{H}_{R^c}}\dd{E} P(E) p_E \rho_{R_{\bar{i}},E},
    \end{split}
\end{equation}
where
\begin{equation}
    p_E = \ev*{P(E)}{\hat\phi(\tau)} \approx \ev*{P(E)}{\tilde\phi(\tau)}
\end{equation}
is the probability distribution of $\hat{H}_{R^c}$, and
\begin{equation}
    p_E\rho_{R_{\bar{i}},E} = \tr_{R^c}(P(E)\ket*{\tilde\phi(\tau)}\bra*{\tilde\phi(\tau)}).
\end{equation}
Note that $\rho_{R_{\bar{i}},E}$ is the reduced density operator of the frames in $R_{\bar{i}}$, conditioned on the energy of the frames in $R^c$ being $E$. Using this decomposition, one finds
\begin{equation}
    \label{Equation: separable shannon}
    \begin{split}
    S_R[\phi] &= -\int_{\sigma_{R^c}}\dd{E}\bra*{\tilde\phi(\tau)}P(E)\log(2\pi p_E \rho_{R,E})\ket*{\tilde\phi(\tau)} \\
    &= -\log(2\pi) - \int_{\sigma_{R^c}}\dd{E}p_E\log p_E + \int_{\sigma_{R^c}}\dd{E} p_E S_{R_{\bar{i}},E}[\phi],
    \end{split}
\end{equation}
where 
\begin{equation}
    S_{R_{\bar{i}},E}[\phi] = -\tr_{R_{\bar{i}}}\qty(\rho_{R_{\bar{i}},E}\log\rho_{R_{\bar{i}},E})
\end{equation}
is the entanglement entropy of the frames in $R_{\bar{i}}$, conditioned on $\hat{H}_{R^c}=E$. Thus the total frame entropy $S_R[\phi]$ contains a term corresponding to the Shannon entropy of $\hat{H}_{R^c}$, as well as an average of $\hat{H}_{R^c}$-conditioned entanglement entropies of the frames in $R_{\bar{i}}$.

After UV regularisation, an approximate product state of the form~\eqref{Equation: approximate product state} has an approximate product density operator $\rho=\rho_S\otimes \rho_{\phi,R_{\bar{i}}}(\tau)$, where $\rho_S$ is the density operator of the fields in $\mathcal{U}$, and $\rho_{\phi,R}(\tau)$ is the density operator of the frames. The term $S_{\widehat{\mathcal{A}}}[\hat\phi(\tau)]$ in the generalised entropy~\eqref{Equation: generalised entropy} then may be written as the sum of the von Neumann entropies of these two density operators, and one finds
\begin{equation}
    S[\phi] \approx \expval{\frac{\hat{A}}{4\GN}}_{\hat\phi(\tau)} + S_{\text{QFT}}[\hat\phi(\tau)] + S_R[\phi]- \beta\expval{\hat{H}_{R_{\text{in}}}-\hat{H}_R}_\phi.
    \label{Equation: generalised entropy product}
\end{equation}
Here $S_{\text{QFT}}[\hat\phi(\tau)]$ is the von Neumann entropy of $\rho_S$, i.e. the entanglement entropy of the fields in $\mathcal{U}$. One may observe that the frame dependence of this formula has been entirely relegated to the final two terms.

\subsection{Linear order correction and entanglement}
\label{Section: semiclassical linear correction}

All of the formulas for the entropy discussed above hold to leading order in the semiclassical approximation; at higher orders in $\eta$ there are corrections to these formulas. In App.~\ref{Appendix: linear corrections}, it is shown that, to $\order{\eta}$, the entropy receives corrections of the following form:
\begin{align}
    S[\phi] &= S_0[\phi] - 2\pi \int_{\sigma_{R^c}} \dd{E} \int_0^\infty\dd{\lambda} \phi_E\qty(\frac1{\lambda+\Delta_{\phi_E|\bar\psi}}(\hat{H}_S-\mathcal{E}) \partial_E\qty(p_E \Delta_{\phi_E|\bar\psi})\frac1{\lambda+\Delta_{\phi_E|\bar\psi}}) \nonumber \\
    &\quad + \order{\eta^2},
    \label{Equation: linear correction}
\end{align}
where $S_0[\phi]$ is the leading order contribution discussed above, and $p_E,\phi_E,\bar\psi$ were defined in Sect.~\ref{Subsection: complementary energy}. 

The nature of this linear order correction is a little difficult to decipher from this expression. To get something a bit easier to digest, let us introduce again a UV regulator on the fields as in Sect.~\ref{Subsection: generalised entropy}, such that all algebras have well-defined density operators. Then we can write 
\begin{equation}
    \Delta_{\phi_E|\bar\psi} = \rho_E (\rho'_{\bar\psi})^{-1},
\end{equation}
where $\rho_E$ is the density operator for $\phi_E$ in the algebra $\mathcal{A}_S\otimes\mathcal{B}(\mathcal{H}_{R_{\bar{i}}})$, and $\rho'_{\bar\psi}$ is the density operator for $\bar\psi$ in its complement; as in Sect.~\ref{Subsection: generalised entropy}, we have $\rho'_{\bar\psi} = e^{-\beta \hat{H}_\xi'}/Z_\xi$. 
With this decomposition, it is shown in App.~\ref{Appendix: linear corrections} that one may perform the $\lambda$ integral in~\eqref{Equation: linear correction} to obtain
\begin{equation}
  S[\phi] = S_0[\phi] - 2\pi\int_{\sigma_{R^c}}\dd{E}\qty[\partial_E\qty\Big(p_E \qty\big(\phi_E\qty(\hat{H}_\xi)-\mathcal{E})) - p_E\phi_E\qty(\hat{H}_\xi'\partial_E \log\qty(p_E\rho_E))] + \order{\eta^2}.
    \label{Equation: linear correction UV regulated}
\end{equation}
Thus, the linear order correction depends in a non-trivial way on the correlations between the energies of the QFT degrees of freedom and the complementary clocks, and other statistical properties of the state.

In the special case in Sect.~\ref{Subsection: separable state}, the state is assumed to exactly factorise between the QFT and clocks, as in~\eqref{Equation: approximate product state}. We then have that $\phi_E$ factorises as $\phi_E=\phi_S\otimes \tilde\phi_E$, where $\phi_S$ is the state on $\mathcal{A}_S$ given by
\begin{equation}
    \phi_S (\hat{a}) = \bra*{\phi_S(\tau)}\hat{a}\ket*{\phi_S(\tau)},
\end{equation}
and $\tilde\phi_E$ is the frames part of the state, conditioned on the complementary frame energy being $E$. Similarly, with a UV cutoff in place, the density operator factorises $\rho_E = \rho_S\otimes \tilde\rho_E$, with $\rho_S\in\mathcal{A}_S$ and $\tilde\rho_E\in\mathcal{B}(\mathcal{H}_{R_{\bar{i}}})$. The integrand in~\eqref{Equation: linear correction UV regulated} may then be written\footnote{To show this one needs to use $\tilde\phi_E(\partial_E\log \tilde\rho_E) = 0$.}
\begin{equation}
    \phi_S(\hat{H}_S-\mathcal{E}) \,\partial_Ep_E.
\end{equation}
But the first factor on the right hand side vanishes by the definition of $\mathcal{E}=\phi(\hat{H}_S)=\phi_S(\hat{H}_S)$. So the linear order correction to the entropy vanishes, if we use a UV regulator. 
Because the QFT algebra is hyperfinite, this continues to be true even without the UV regulator.\footnote{Indeed, the von Neumann entropy is a relative entropy with respect to the trace, and the relative entropy on a hyperfinite algebra is the limit of the relative entropies on its approximating algebras~\cite{Araki:1976zv} (which are the UV regulated algebras in this case).} 
Thus there are no linear order corrections for a separable state of the form considered in Sect.~\ref{Subsection: separable state}. This is in agreement with~\cite{Faulkner:2024gst}.

On the other hand, if the state is non-trivially entangled, there will generically be a non-zero linear correction. To make this a bit more obvious, let us assume that $p_E$ vanishes at the boundary of $\sigma_{R^c}$ (this is compatible with the semiclassical assumptions; indeed, if $\sigma_{R^c}=\RR$, then a normalisable state requires this assumption to hold). Then the first term in~\eqref{Equation: linear correction UV regulated} can be integrated and seen to vanish. Let us also assume the state is such that $\rho_E$ is independent of $E$. Then, integrating by parts, one may verify that
\begin{equation}
  S[\phi] = S_0[\phi] - 2\pi\int_{\sigma_{R^c}}\dd{E}p_E\partial_E \phi_E(\hat{H}_\xi') + \order{\eta^2}.
    \label{Equation: linear correction UV regulated special case}
\end{equation}
Now note that $\phi_E(\hat{H}_\xi')$ can depend arbitrarily on $E$, so long as 
\begin{equation}
  \mathcal{E} = \int_{\sigma_{R^c}}\dd{E}p_E\phi_E(\hat{H}_\xi-\hat{H}_{\xi}').
\end{equation}
The semiclassical approximation remains valid if $\partial_E \phi_E(\hat{H}_\xi')=\order{\eta}$ (so that the second term in~\eqref{Equation: linear correction UV regulated special case} is $\order{\eta}$). Clearly, these conditions allow for a non-zero contribution at linear order.

One may thus in principle use the linear order part of the entropy as a diagnostic for whether there is entanglement between the QFT and clocks. 
It should also be noted that for non-ideal clocks, exactly factorising states are much harder to come by, due to the non-trivial projection operator $\Pi_{|i}$ defining the reduced Hilbert space. In any case we should typically expect linear corrections to the entropy.

\subsection{Comparison with previous work}

At this stage, we may directly specialise our entropy formula to the states studied in~\cite{Chandrasekaran:2022cip,Jensen:2023yxy}, 
which were of the product state form as in Sect.~\ref{Subsection: separable state}. As described in Sect.~\ref{Section: comparison with previous}, in those works there were only two clocks $C_1,C_2$ present. In the perspective of one of the clocks (without loss of generality $C_1$) a product state of the form
\begin{equation}
    \ket*{\phi_{|1}(\tau)} = \ket*{\phi_S}\otimes\ket{f_2}
\end{equation}
was assumed, where $\ket*{\phi_S}\in\mathcal{H}_S$ and $\ket{f}\in\mathcal{H}_2$. The entropies of the algebras $r(\mathcal{A}^H_{SC_1})$ and $r(\mathcal{A}^H_{SC_2})$ where then studied.

It was also assumed in~\cite{Chandrasekaran:2022cip,Jensen:2023yxy} that the energy wave function $f_2(E) =\bra{E}_2\ket{f_2}$ of the clock $C_2$ is slowly varying as a function of $E$. This implies that its time wave function $\tilde{f}_2(t) = \bra{t}_2\ket{f_2}$ is rapidly varying. Changing to the perspective of clock $C_2$, we have
\begin{equation}
    \ket*{\phi_{|2}(\tau)} = \int_{\mathds{R}} \dd{t} \tilde{f}_2(t) e^{it\hat{H}_S}\ket*{\phi_S} \otimes \ket{-t}_1.
\end{equation}
Another assumption of~\cite{Chandrasekaran:2022cip,Jensen:2023yxy} was that $\hat{H}_S$ approximately commutes with the relative modular Hamiltonian from $\psi_S$ to $\phi_S$. 
For us, this translates to our second semiclassical assumption, that $\ket*{\phi_S}$ is in an approximate eigenstate of $\hat{H}_S$, i.e.\ $e^{it\hat{H}_S}\ket*{\phi_S}\approx e^{it\mathcal{E}}\ket*{\phi_S}$. To be a bit more precise about the nature of the wave function $\tilde{f}_2(t)$, we are assuming that it is rapidly varying enough that this approximate $\hat{H}_S$ eigenstate assumption is reliable in integrals of the above form. Alternatively expressed in terms of energies, the assumption is that the variance of $\hat{H}_2$ is much larger than the variance of $\hat{H}_S$. We can then write
\begin{equation}
    \ket*{\phi_{|2}(\tau)} \approx\ket*{\phi_S} \otimes \ket{f_1},\qq{where} \ket{f_1}= \int_{\mathds{R}} \dd{t} \tilde{f}_2(t) e^{it\mathcal{E}} \ket{-t}_1.
\end{equation}
Thus, we see that the assumption of approximate separability applies to the state in the perspective of both $C_1$ and $C_2$. Note that the energy wave functions of the two clocks are related by
\begin{equation}
    f_1(E) = \bra{E}_1\ket{f_1}= \int_{\mathds{R}} \dd{t} \tilde{f}_2(t) e^{it(\mathcal{E}+E)} = f_2(E+\mathcal{E})
    \label{Equation: f1 vs f2}
\end{equation}
(we set $f_{1,2}(E)=0$ if $E\not\in\sigma_{1,2}$). So $f_1(E)$ is also slowly varying.

The first part of our semiclassical assumption can now be seen to apply to either clock. Indeed, for any $\hat{a}\in\mathcal{A}_S$,
\begin{equation}
    \begin{split}
        \Bra{\phi}\mathcal{O}^\tau_{C_i}(\hat{a})\hat{V}_i(t)\Ket{\phi} &\approx \bra{\phi_S} \hat{a} e^{it\hat{H}_S}\ket{\phi_S} \bra{f_j}{e^{it\hat{H}_j}}\ket{f_j} \\
        &\approx \bra{\phi_S} \hat{a} \ket{\phi_S} \int_{\sigma_{C_j}}\dd{E} \abs{f_j(E)}^2 e^{it(E+\mathcal{E})},
    \end{split}
\end{equation}
where $(i,j)\in\{(1,2),(2,1)\}$. Due to $f_j(E)$ being slowly varying, the right hand side is sharply peaked at $t=0$, as required. Thus, both of our semiclassical assumptions are satisfied, and we can apply the semiclassical entropy formulae.

In particular, the entropy of the algebra $r(\mathcal{A}_{SC_i}^H)$ may be written (invoking Eqs.~\eqref{Equation: separable semiclassical entropy} and~\eqref{Equation: separable shannon}, using $\hat{H}_{R^c}=\hat{H}_j$ so $p_E=\abs{f_j(E)}^2$, and noting $R_{\bar{i}}=\emptyset$)
\begin{equation}
    S[\phi] \approx S_{0,C_i} - \beta \expval{\hat{H}_i}_\phi - S_{\text{rel}}(\phi_S||\psi_S) -\log(2\pi) + S_{\text{obs}},
\end{equation}
where
\begin{equation}
    S_{\text{obs}} = - \int_{\sigma_i}\dd{E} \abs{f_i(E)}^2\log\abs{f_i(E)}^2 = - \int_{\sigma_j}\dd{E} \abs{f_j(E)}^2\log\abs{f_j(E)}^2
\end{equation}
(the second equality holds because of~\eqref{Equation: f1 vs f2}). In the case where the spectrum of $C_i$ is bounded below, the algebra is type II$_{1}$, and we may normalise the trace such that $\Tr(\mathds{1})=1$; 
as described in Sect.~\ref{Section: trace}, this amounts to fixing the constant $S_{0,C_i}$ such that it obeys~\eqref{normal2}. In the particular case that the spectrum is of the form $\sigma_i = [0,\infty)$, 
we have $S_{0,C_i} = \log\beta + \log(2\pi)$. Writing $\hat{H}_i=\hat{H}_{\text{obs}}$, we then have
\begin{equation}
    S[\phi] \approx - \beta \expval{\hat{H}_{\text{obs}}}_\phi - S_{\text{rel}}(\phi_S||\psi_S) + S_{\text{obs}} + \log \beta,
\end{equation}
which agrees with, for example,~\cite[Eq.\ (5.30)]{Jensen:2023yxy}.

\section{Anti-semiclassical regime}
\label{sect:antiSemiclassical}

In the previous section, we described a semiclassical regime in which the fluctuations of a given clock $C_i$ are much smaller than the fluctuations of the QFT. In this regime, the von Neumann entropy for the algebra of $r(\mathcal{A}_{SR}^H)$ was shown to agree with the expected gravitational generalised entropy formula (after imposing a UV cutoff).

However, this semiclassical regime only concerns a very small corner of the Hilbert space. For most physical states, the clocks will fluctuate to roughly the same degree as the fields. The generalised entropy formula~\eqref{Equation: generalised entropy} should not be expected to hold non-semiclassically, but it is interesting to ask how to extrapolate it away from this regime. In Sect.~\ref{Section: semiclassical linear correction}, we described how the entropy changes at linear order away from the semiclassical regime.

In contrast, in this section we will describe a regime which is very far away from the semiclassical one. In particular, we will consider states for which the fluctuations of the time of $C_i$ are much \emph{larger} than the fluctuations of the other degrees of freedom. This is precisely the opposite of the semiclassical case, and for this reason we call this the `anti-semiclassical' regime. Since the time of the clock is fluctuating so much, it turns out to be of rather little use for making observations of the other degrees of freedom (we make this more precise below). This enables a simplification of the entropy formula -- but a different simplification to the semiclassical one.

Thus, we will have described two regimes, semiclassical and anti-semiclassical. It would be very useful to understand how to interpolate between them, a task we leave to future work. 

As with the semiclassical regime, we can more precisely define the anti-semiclassical regime by examining expectation values of operators in the algebra. In particular, let $\hat{a} \in \mathcal{A}_{S}\otimes\bigotimes_{C_j\in R_{\bar{i}}}\mathcal{B}(\mathcal{H}_{C_j})$, and consider the expectation value of $\mathcal{O}_{C_i}^\tau(\hat{a})\hat{V}_i(t)$. The anti-semiclassical assumption is that this expectation value is well-approximated by taking $\Ket{\phi}$ to be an approximate eigenstate of the clock Hamiltonian $r(\hat{H}_i)$, with energy $\bar{E}$:
\begin{equation}
    \Mel{\phi}{\mathcal{O}_{C_i}^\tau(\hat{a}) \hat{V}_i(t)}{\phi}\approx e^{-it\bar{E} } F(t)\Mel{\phi}{\mathcal{O}_{C_i}^\tau(\hat{a}) }{\phi}.
    \label{Equation: anti-semiclassical assumption}
\end{equation}
Here, $F(t)$ is some real (at leading order we can absorb any phase of $F(t)$ into the $e^{-it\bar{E}}$ term) 
slowly varying function of $t$, reflecting the fact that $\Ket{\phi}$ is not an exact eigenstate. 
Since $\Ket{\phi}$ is in an approximate eigenstate of $r(\hat{H}_i)$, the time read by the clock has very large fluctuations, 
as required. Note that if we set $\hat{a}=\mathds{1}$, and consider the complex conjugate of both sides in combination with $t\to -t$, we can observe that $F(t)=F(-t)$.
Further, if $\Ket{\phi}$ were an exact eigenstate, one would find $\abs*{\Mel{\phi}{\hat{V}_i(t)}{\phi}} \approx 1$ for a very large range of times $t$, which would be obviously the opposite of \eqref{Equation: semiclassical condition 1}.

There has to be a timescale involved in the above assumption; it turns out to be given by $\beta$. In particular, we assume that~\eqref{Equation: anti-semiclassical assumption} holds for $t < \beta$, and that for $t>\beta$ the left hand side of ~\eqref{Equation: anti-semiclassical assumption} is very close to vanishing. This timescale will be required to obtain a simplified entropy formula. 

Recall that the semiclassical regime can be understood as applying when the fluctuations of the QFT Hamiltonian are sufficiently suppressed relative to those of the clock Hamiltonian, as in~\eqref{Equation: semiclassical fluctuation hierarchy}. The anti-semiclassical regime will hold when instead
\begin{equation}
    (\Delta H_i)^2_\phi \ll \beta^{-2}.
\end{equation}
Thus, the fluctuations of the clock Hamiltonian should be less than thermal vacuum fluctuations of the QFT Hamiltonian.

The assumption~\eqref{Equation: anti-semiclassical assumption} then implies that 
\begin{equation}
    S_{\phi_{|i}(\tau+t)|\psi_{SR_{\bar{i}}}}^\dagger S_{\phi_{|i}(\tau)|\psi_{SR_{\bar{i}}}} \approx e^{it\bar{E} } F(t)
    \Delta_{\phi_{|i}(\tau)|\psi_{SR_{\bar{i}}}},
    \label{Equation: anti-semiclassical consequence}
\end{equation}
as can be confirmed by considering matrix elements of both sides in between states of the form $\hat{a}$ for $\hat{a}\in\mathcal{A}_{S}\otimes\bigotimes_{C_j\in R_{\bar{i}}}\mathcal{B}(\mathcal{H}_{C_j})$, and using the fact that $\ket*{\psi_{SR_{\bar{i}}}}$ is cyclic.

Using this in~\eqref{eq:reducedDensityIntermed}, we find
\begin{equation}
    \rho_{\phi|i}(\tau) \approx \Pi_{|i} e^{-S_{0,R}-\beta (\hat{H}_{R^c}+\hat{H}_{R_{\bar{i}}^*})} W \Delta_{\phi_{|i}(\tau)|\psi_{SR_{\bar{i}}}},
\end{equation}
where
\begin{equation}
    W = \int_{\mathds{R}} \dd{t} e^{it(\hat{H}_S+\sum_{j\ne i}\hat{H}_j+\bar{E})} F(t) =\int_{\mathds{R}} \dd{t} e^{-it(\hat{H}_S+\sum_{j\ne i}\hat{H}_j)} \Mel{\phi}{\hat{V}_i(t)}{\phi}.
\end{equation}
Due to the slowly varying nature of $F(t)$, the support of $W$ is sharply peaked around states for which $\hat{H}_S+\sum_{j\ne i}\hat{H}_j+\bar{E} = 0$. 

Note that $\Delta_{\phi_{|i}(\tau)|\psi_{SR_{\bar{i}}}}$ is approximately gauge-invariant; indeed
\begin{equation}
    \label{Equation: anti-semiclassical commutation}
    \begin{split}
    e^{it(\hat{H}_S+\sum_{j\ne i}\hat{H}_j+\bar{E})} F(t)\Delta_{\phi_{|i}(\tau)|\psi_{SR_{\bar{i}}}} 
    &\approx e^{it(\hat{H}_S+\sum_{j\ne i}\hat{H}_j)}S_{\phi_{|i}(\tau+t)|\psi_{SR_{\bar{i}}}}^\dagger S_{\phi_{|i}(\tau)|\psi_{SR_{\bar{i}}}}\\
    &= S_{\phi_{|i}(\tau)|\psi_{SR_{\bar{i}}}}^\dagger S_{\phi_{|i}(\tau-t)|\psi_{SR_{\bar{i}}}} e^{it(\hat{H}_S+\sum_{j\ne i}\hat{H}_j)}\\
    &\approx \Delta_{\phi_{|i}(\tau)|\psi_{SR_{\bar{i}}}}e^{it(\hat{H}_S+\sum_{j\ne i}\hat{H}_j+\bar{E})} F(t).  
    \end{split}
\end{equation}
where to get the last line we used the Hermitian conjugate of~\eqref{Equation: anti-semiclassical consequence} with $t\to -t$. Thus, mapping back to the perspective-neutral level, the density operator is given by \\
$\rho^R_\phi = \mathcal{R}_i(\tau)^\dagger\rho_{\phi|i}(\tau)\mathcal{R}_i(\tau)=r(\tilde\rho^R_\phi)$, where
\begin{equation}
    \tilde\rho^R_\phi \approx e^{-S_{0,R}+\beta(\hat{H}_S+\hat{H}_R-\hat{H}_{R_{\bar{i}}^*})} \int_{\mathds{R}} \dd{t} e^{itH_i}\Mel{\phi}{\hat{V}_i(t)}{\phi} \Delta_{\phi_{|i}(\tau)|\psi_{SR_{\bar{i}}}}.
    \label{Equation: anti-semiclassical R rho}
\end{equation}
This is the density operator of the system relative to a set of clocks $R$. 

At this stage let us consider two cases. Suppose first that $R$ contains at least one other clock than $C_i$, and recall from Sect.~\ref{Subsection: partial trace} that the corresponding density operator $\rho^{R\setminus C_i}_\phi$ of the system relative to the set of clocks $R\setminus C_i$ may be found as the partial trace of $\rho^R_\phi$ as follows:
\begin{equation}
    \label{Equation: anti-semiclassical R minus C_i rho}
    \begin{split}
        \rho^{R\setminus C_i}_\phi &= e^{S_{0,R}-S_{0,R\setminus C_i}}r\qty\Big[\tr_i(e^{-\beta \hat{H}_i}\tilde\rho^R_\phi)] \\
    &\approx e^{-S_{0,R\setminus C}+\beta(\hat{H}_S+\hat{H}_{R_{\bar{i}}}-\hat{H}_{R_{\bar{i}}^*})} \tr_i\qty(\int_{\mathds{R}} \dd{t} e^{it\hat{H}_i}\Mel{\phi}{\hat{V}_i(t)}{\phi}) \Delta_{\psi_{|i}(\tau)|\psi_{SR_{\bar{i}}}}.
    \end{split}
\end{equation}
Noting that
\begin{equation}
    \tr_i\qty(\int_{\mathds{R}} \dd{t} e^{it\hat{H}_i}\Mel{\phi}{\hat{V}_i(t)}{\phi})=2\pi\int_{\sigma_i}\dd{E} \Mel{\phi}{\delta(r(\hat{H}_i)-E))}{\phi} = 2\pi,
\end{equation}
we can substitute~\eqref{Equation: anti-semiclassical R minus C_i rho} back into~\eqref{Equation: anti-semiclassical R rho} to obtain
\begin{equation}
    \rho^R_\phi \approx \frac1{2\pi} e^{S_{0,R\setminus C_i}-S_{0,R}+\beta \hat{H}_i} \rho_\phi^{R\setminus C_i}\int_{\mathds{R}} \dd{t}\hat{V}_i(-t)\Mel{\phi}{\hat{V}_i(t)}{\phi} . 
\end{equation}

In the other case, where $R$ contains only a single clock, we have that $\Delta_\psi^{-1/2}\Delta_{\psi_{|i}(\tau)|\psi_S}\Delta_\psi^{-1/2}$ is an approximately gauge-invariant element of $\mathcal{A}_S$, and therefore (under the assumption that gauge transformations act ergodically on $\mathcal{A}_S$) at leading order a multiple of the identity. Moreover, its expectation value in the state $\ket{\psi_S}$ is $1$ -- so we must have $\Delta_\psi^{-1/2}\Delta_{\psi_{|i}(\tau)|\psi_S}\Delta_\psi^{-1/2}\approx\mathds{1}$. Substituting this in to~\eqref{Equation: anti-semiclassical R rho} yields
\begin{equation}
    \rho^R_\phi \approx \frac1{2\pi} e^{-S_{0,R}+\beta \hat{H}_i} \int_{\mathds{R}} \dd{t}V_i(-t)\Mel{\phi}{\hat{V}_i(t)}{\phi}. 
\end{equation}
The two cases are rather similar, and can be treated on equal grounds if we set $S_{0,\emptyset}=0$ and $\rho_\phi^{\emptyset}=\mathds{1}$. Let us do so in the following.

Note that
\begin{equation}
    \frac1{2\pi}\int_{\mathds{R}} \dd{t}V_i(-t)\Mel{\phi}{\hat{V}_i(t)}{\phi} = r\qty\Big[\int_{\sigma_i}\dd{E} \dyad{E}_i p_i(E)], 
\end{equation}
where $\ket{E}_i$ are energy eigenstates for $C_i$, and $p_i(E) = \Mel{\phi}{r(\dyad{E}_i)}{\phi}$ is the probability density for the energy of $C_i$ in the state $\Ket{\phi}$. Thus, the density operator may be written
\begin{equation}
    \rho^R_\phi \approx e^{S_{0,R\setminus C_i}-S_{0,R}+\beta \hat{H}_i}r\qty\Big[\int_{\sigma_i}\dd{E} \dyad{E}_i p_i(E)]\rho_\phi^{R\setminus C_i},
\end{equation}
Thus, the density operator for the system relative to $R$ can essentially be computed in terms of the density operator for the system relative to $R\setminus C_i$, and the probability density for the energy of the clock $C_i$. The clock $C_i$ and the rest of the degrees of freedom are separable in this density operator; indeed, all but the last factor above make up an operator acting on $C_i$. This means there are no additional correlations between the system and $C_i$ which need to be taken into account.

This is a direct way to see that the anti-semiclassical clock $C_i$ is fairly useless for observing the system; 
the state of the system relative to $R$ is basically determined by the state of the system relative to $R\setminus C_i$, 
so we do not gain any new information by using $C_i$ (other than its own energy's probability density). This also further implies the leading order contribution to the entropy 
of $\Ket{\phi}$ with respect to $r(\mathcal{A}^H_{S C_i})$ will be independent of the QFT part, so long as the energy window of the clock is sufficiently small. Essentially, the peaking in energy causes the time of the clock 
to have very large fluctuations, which destroys all hopes of using it to gain any information about the field degrees of freedom.

The entropy of $\rho_\phi^R$ has a similar decomposition. Indeed the logarithm of the density operator may be written (here we use the assumption that~\eqref{Equation: anti-semiclassical assumption} holds on timescales less than $\beta$, so that $e^{\beta \hat{H}_i}$ approximately commutes with the other contributions to the density operator)
\begin{equation}
    \log \rho_\phi^R \approx S_{0,R\setminus C_i}-S_{0,R} + \beta \hat{H}_i + r\qty\Big[\int_{\sigma_i}\dd{E}\dyad{E}_i \log p_i(E)] +\log \rho_\phi^{R\setminus C_i},
\end{equation}
and with this, we can compute the entropy as
\begin{equation}
    S^R[\phi] = -\Mel{\phi}{\log \rho_\phi^R}{\phi} \approx S_{0,R}-S_{0,R\setminus C_i}-\beta \bar{E} - \int_{\sigma_i}\dd{E} p_i(E) \log p_i(E) + S^{R\setminus C_i}[\phi]
    \label{Equation: anti-semiclassical entropy}
\end{equation}
(note that $S^{\emptyset}[\phi]=0$). Thus, the entropy decomposes as the sum of $-\beta\bar{E}$, a Shannon entropy for the energy of the clock $C_i$ and the entropy of the system relative to $R\setminus C_i$, plus some constants.

In the particular case where $R=\{C_i\}$ contains only one clock, the formula simplifies to 
\begin{equation}
    S^R[\phi] \approx S_{0,R}-\beta \bar{E} - \int_{\sigma_i}\dd{E} p_i(E) \log p_i(E).
    \label{Equation: anti-semiclassical entropy one clock}
\end{equation}
This (leading order contribution to the) entropy does not depend on the state of the fields at all. If $\sigma_i$ is bounded below such that the algebra of operators is type II$_1$ as described earlier, then it is interesting to comment on what happens if we substitute in the canonical normalisation~\eqref{normal2}. One finds 
\begin{equation}
    S^R[\phi] \approx - \int_{\sigma_i}\dd{E} p_i(E) (\log p_i(E)-\log s_i(E)),
    \label{Equation: anti-semiclassical entropy one clock Boltzmann}
\end{equation}
where
\begin{equation}
    s_i(E) = e^{-\beta E}\Big/\int_{\sigma_i}\dd{E}'e^{-\beta E'}
\end{equation}
is the Boltzmann distribution for the clock at inverse temperature $\beta$. We may recognise $S^R[\phi]$ as (minus) the classical relative entropy between this Boltzmann distribution and the actual probability distribution of the clock's energies.

\section{Observer dependence of gravitational entropy}
\label{sect:observerDependence}

As we have explained, to define a meaningful entanglement entropy for the subregion $\mathcal{U}$, one needs to describe it relative to one or more of the clocks. 
The picture one obtains clearly depends on the choice of clocks that we employ. This phenomenon is known as `subsystem relativity' \cite{Hoehn:2023ehz,AliAhmad:2021adn,delaHamette:2021oex,Castro-Ruiz:2021vnq}, 
and was explained in detail in Sects.~\ref{sect:QRFchanges} and \ref{sect:subsystem relativity}. 
One only needs to make the necessary notational adjustments, such as $C \to H$ for a Hamiltonian constraint, and $R_i$ now represents a set of quantum clocks instead of a single QRF.

It will be interesting to extend these observations to a gravitational context and our exploration of gravitational entanglement entropies is a first step in this direction. 
Let us discuss how subsystem relavity comes about in this setup, and then consider multiple manifestations including examples.

\subsection{The frame dependence of gravitational entropy}
\label{sect:relativitySources}

The two versions of subsystem relativity have two different sets of repercussions for the observer dependence of subsystem entropies.
Causality implies that observers travelling along wordlines in $\mathcal{U}$ (cf.~Fig.~\ref{Figure: observers in subregion}) will at most 
have access to the degrees of freedom in $\mathcal{U}$ and the analogue applies to the observers in the causal complement $\mathcal{U}'$. For the QFT (and graviton) degrees of freedom, 
this is essentially encapsulated by the timelike tube theorem \cite{Borchers1961,Araki1963AGO,Witten:2023qsv,Strohmaier:2023opz}, while for the clocks it depends on our operational assumptions because they are 
independent quantum mechanical degrees of freedom. 

Let us denote by $R_\mathcal{U}$ and $R_{\mathcal{U}'}$ all the clocks in $\mathcal{U}$ and $\mathcal{U}'$, respectively, and suppose for a moment that all observers in $\mathcal{U}$ somehow have access to all of 
$R_{\mathcal{U}}$, and similarly those in $\mathcal{U}'$ have access to all of $R_{\mathcal{U}'}$. 
The weaker version of subsystem relativity then entails that all observers in $\mathcal{U}$ and $\mathcal{U}'$ agree, 
up to non-local unitaries, on the description of their full regional physical algebras $r(\mathcal{A}_{\mathcal{U}R_{\mathcal{U}}}^H)$ and $r(\mathcal{A}_{\mathcal{U}'R_{\mathcal{U}'}}^H)$, respectively. 
This includes the full regional density operator, associated with some global physical state, and so the full regional entanglement entropy is then observer-independent. 
The various contributions to it coming from different subsystems will, however, typically look different relative to different frames owing to the non-locality of the 
QRF transformation~\eqref{clockchange}. If $\mathcal{U}$ is a region whose boundary is a horizon, such as a black hole interior or a static patch in de Sitter, this implies that 
horizon entropy is observer independent.\footnote{{In semiclassical regimes, this horizon entropy can be expressed as a generalised entropy, where the area term comes from the relative entropy contribution in 
Eq.~\eqref{Equation: intro semiclassical entropy}. The observer-independence of the total horizon entropy means also that all observers will agree on the area contribution, provided the semiclassical regime holds in each of 
their perspectives (so that the area term can be defined).}}  

The above also happens within a region: Alice and Bob will agree on the entanglement entropy of any subset of QFT and clock degrees of freedom they jointly have access to, because 
both are decomposing $r(\mathcal{A}^H_{SC_{\rm Alice}C_{\rm Bob}})$ differently in $\mathcal{A}^\mathrm{phys}_{SC_{\rm Bob}|C_{\rm Alice}}$ and $\mathcal{A}^\mathrm{phys}_{SC_{\rm Alice}|C_{\rm Bob}}$ respectively 
which are all unitarily related. In particular, when they both have access to all the clocks, so they consider the full patch algebra, the resulting horizon entropy is frame independent. 
This was the situation of Fig.~\ref{fig:fullPatch} in Sect.~\ref{sect:subsystem relativity}. 
Again, since the reduced density operator looks different in both perspectives, the various contributions to the entropy it will look different.
Thus we emphasise once more that the relativity of gravitational entropy discussed here is not a statement about relativity of horizon area or horizon entropy. 

However, a given observer Alice may not have access to all the clocks in her region $\mathcal{U}$ but only the one $C_{\text{Alice}}$ she carries along. 
Then she only has access to the algebra $r(\mathcal{A}_{\mathcal{U}C_{\text{Alice}}}^H)$ encoding the QFT relative to her clock frame and the entanglement entropy 
she will ascribe to $\mathcal{U}$ will be the one defined by the density operator in this algebra corresponding to a given global physical state. Even if she did have 
access to more clocks, this would be the entropy contribution she associates with just the QFT degrees of freedom in $\mathcal{U}$. A second observer Bob, travelling along a 
distinct worldline in $\mathcal{U}$ and carrying a clock $C_{\text{Bob}}\neq C_{\text{Alice}}$, will similarly assign the regional QFT entanglement entropy to the algebra $r(\mathcal{A}_{\mathcal{U}C_{\text{Bob}}}^H)$ he has access to. 
The strong version of subsystem relativity now implies that these observer algebras overlap trivially (for vacuum modular flows) and so the two observers see entirely different dressed QFT degrees of freedom. 
This was the situation of Fig.~\ref{fig:subsystemRel}.

This brings us to one of the main points of the chapter: the QFT entanglement entropy of the subregion $\mathcal{U}$ depends on which set of clocks $R$ we are using, 
even when the state of the overall system is fixed. Since the QFT degrees of freedom include the gravitons, this means that gravitational entropy is QRF- and thus observer-dependent.
In a sense, this is not too surprising: different clocks will naturally have access to different sets of degrees of freedom, which carry different information. Our work makes this precise. 

It is also important to point out that this result is, in gravity, both essential (because of the triviality of the algebra when no clocks are used and the flow is ergodic), 
and entirely consistent with the general notion that all physical quantities should be defined in a relational manner, i.e.\ in relation to a given reference frame/observer. 
Indeed, as explained above, the dressed observables $\mathcal{O}_{C_i}^\tau(\hat{a})$ capture the behaviour of the operators $a$ from the perspective of the clock $C_i$. 
Here, we argue that the entanglement entropy is no different: it measures the information content of the region $\mathcal{U}$ from the perspective of a clock.

As an extreme example, in Sect.~\ref{Subsection: semiclassical vs nonsemiclassical} we consider the case that a semiclassical approximation is valid when dressing to one clock, while the anti-semiclassical regime is valid when dressing to another, 
within a fixed physical state.

More generally, there can be many different sources for this entropy relativity. Another extreme example, arises when at least one of the observers uses a clock subject to a degenerate Hamiltonian whose degeneracy does not depend on the energy. 
This can lead to a superselection of $\mathcal{H}_{\rm phys}$ and $r(\mathcal{A}_{SC_i}^H)$ across the degeneracy sectors, as described in Sect.~\ref{sect:degSuperselection}. 
For example, doubly degenerate clock Hamiltonians arise typically in 
relativistic dispersion relations in the form $\hat{H}_i = \pm \hat{p}_i^2/2m_i$ and, depending on one's operational assumptions, this leads to a superselection across positive and 
negative frequency mode sectors \cite{Hoehn:2020epv}. This means that two observers who carry along two such relativistic clocks but only have access to their respective positive frequency 
sectors (the forward evolving branch), can only compare their descriptions in the overlap of the two corresponding superselection sectors, i.e.\ $\mathcal{H}_{C_i,+}\cap\mathcal{H}_{C_j,+}\subset\mathcal{H}_{\rm phys}$. 
The two observers can thus not compare their full respective density operators, but only `half' of each, and in general this means that the full QFT entanglement entropies accessible by the two clock frames will differ. 
Similar conclusions hold for any clocks that only exist on some subspace of the physical Hilbert space.
We explain this in more detail in Sect.~\ref{sec:degClockExample}.

Entropy relativity will also typically arise for states in which the two clocks carried by the two observers in question are not isomorphic. 
For example, one observer could carry a monotonic clock $C_1$ (thus a translation group QRF), 
while the other carries a periodic clock $C_2$ - thus a $\rm{U}(1)$-QRF as in Sect.~\ref{sect:periodic} - such as a harmonic oscillator. 
The overall constraint will still be a translation group generator, which means that $C_2$ is an `incomplete' QRF; it has a reorientation isotropy group $H\simeq\ZZ$ 
and this means that it can only resolve properties of the QFT that are periodic themselves \cite{Chataignier:2024eil,delaHamette:2021oex}. 
This leads to an additional averaging that will typically affect the entanglement entropy, see Sect.~\ref{Subsection: periodic vs monotonic}.

But clocks can also be non-isomorphic when they are both monotonic, e.g.\ when they feature different spectra $\sigma_i$. This can lead to differing degrees of fuzziness of their clock states, given by Eq.~\eqref{eq:fuzzy}, and hence a different `coarse graining' of the QFT degrees of freedom, 
which again leads to differences in the respectively observed entanglement entropies. For instance, Alice may carry an ideal clock, while Bob carries one with bounded spectrum. 
Depending on the presence of other observers, $r(\mathcal{A}_{SC_{\rm Alice}}^H)$ may be of type $\rm{II}_\infty$, while $r(\mathcal{A}_{SC_{\rm Bob}}^H)$ is of type $\rm{II}_1$, so that there will exist a maximal entropy state for the regional QFT for Bob but not for Alice. 
Entropy differences, however, also arise when the clock spectra are bounded in different ways.
This case will be illustrated in a simple example in the Sect.~\ref{sect:Shapiro}, along with the most general source of entropy relativity: differing entanglement structures between the perspectives owing to subsystem relativity. 
This source arises for \emph{any} two clocks, i.e.\ also for isomorphic ones. Namely, in one perspective the QFT and frames may appear to be in a product state, but they will typically be entangled from the perspectives of other clocks. 
The reason for this is rooted in a general trade-off between superpositions and entanglement under QRF transformations \cite{Hoehn:2019fsy,Hoehn:2020epv,Giacomini:2017zju,Castro-Ruiz:2019nnl,AliAhmad:2021adn,Hoehn:2023ehz,delaHamette:2020dyi}.

However, before we study the above examples case by case, one might first wonder whether the normalisations $S_{0,R}$ can spoil this picture of subsystem relativity.

\subsection{Normalisations and subsystem relativity}

Any comparison of entropies between different algebras will be sensitive to how we normalise the traces of these algebras. For the algebras discussed in this chapter, 
the normalisations are parametrised by the numbers $S_{0,R}$, and these contribute overall state-independent constants to the entropies, as previously discussed. 
Thus, in order to technically speaking have a full comparison of the entropies for different choices of $R$, one needs to have fixed these constants.
In special cases there are canonical ways to do so; for example, when $R$ contains a single clock whose energy spectrum is bounded below, we may pick $S_{0,R}$ such that the trace of the identity is $1$, 
as discussed at~\eqref{normal2}. One may also in certain cases use the partial trace to relate the trace normalisations of different algebras,
as described in Sect.~\ref{Subsection: partial trace}. But in the general case, there does not seem to be any canonical way to pick these normalisations.

One might therefore be concerned that the ambiguity in the constants $S_{0,R}$ will muddy our proposed picture of observer dependence in the entropy. 
The reason this is not the case is that these constants are necessarily \emph{state independent}. Thus, even if one does not have a canonical way to fix these constants, 
the entropy functionals one gets for different sets of clocks $R$ will depend on the state in fundamentally different ways, and this dependence cannot be absorbed into the constants. 
Thus, the state dependence of the entropies is unambiguous, and it is strictly speaking this state-dependence that we will now discuss.

\subsection{Case study: gravitational interferometer}
\label{sect:Shapiro}

We first consider an example which we dub the ``gravitational interferometer'' for reasons explained below.  Technical details such as the density matrix computations will be relegated to App.~\ref{app: grav interferometer}.
With this case study we want to explicitly show a feasible setup in which we can identify a manifestation of subsystem relativity, namely the observer dependence 
of gravitational entropy. This relativity refers to what different observers would attribute to the QFT degrees of freedom alone. 
Concretely, we will work with two clocks $C_1, C_2$ in the same subregion $\mathcal{U}$ and one clock $C_3$ in the complementary region $\mathcal{U}'$.  
These regions could be complementary static patches of a de Sitter space, the left and right exteriors of a maximally extended Schwarzschild spacetime, 
or possibly the more general regions as suggested by JSS \cite{Jensen:2023yxy}.  
With this in mind, we will use the words ``patch'' and ``subregion'' interchangeably, while acknowledging that the latter scenario is on less rigorous 
footing regarding assumptions about the constraint and QFT modular flow \cite{DeVuyst:2024grw}.  
For purposes of this discussion we take for granted that the necessary ingredients are in place.

We will consider the algebra of field operators in subregion $\mathcal{U}$, dressed with respect to one or the other clock.  On the perspective-neutral level, these are $r(\mathcal{A}^H_{SC_1})$ and $r(\mathcal{A}^H_{SC_2})$. 
These algebras encode the gauge-invariant degrees of freedom that each observer ascribes to the QFT degrees of freedom alone. The entropy associated with these will thus correspond to the entropy each observer assigns to the QFT (including graviton) degrees of freedom within $\mathcal{U}$. 
It may be that they each only have access to these degrees of freedom. This is the minimum guaranteed by the timelike tube theorem \cite{Borchers1961,Araki1963AGO,Strohmaier:2023hhy,Strohmaier:2023opz}; it depends on operational assumptions whether they may also have access to other clocks in the same patch. Even if they do, these algebras account for what they each assign to the QFT alone.  
Crucially, although these pertain to the fields in the same subregion, they are inequivalent gauge-invariant algebras\footnote{Refer back to Sect.~\ref{sect:subsystem relativity}.}
\begin{equation}\label{eq: unequal subsystem algebras}
    r(\mathcal{A}^H_{SC_1}) \neq r(\mathcal{A}^H_{SC_2}) 
\end{equation}
whose overlap is described by Eq.~\eqref{physoverlap} and may be trivial as in Eq.~\eqref{trivial} when the modular Hamiltonian $\hat{H}_S$ has an ergodic action on the regional QFT algebra.  Consequently, since the density operators are defined with respect to distinct algebras, 
so will the entropy turn out to be unequal under the same global state. At the reduced level, this means that operators, in particular the density operators, cannot be transformed into each other by conjugation with a unitary QRF transformation \eqref{clockchange}.

We now describe the setup.  We take the three clocks to be non-ideal, 
such that individual clock states are normalisable.  We will first consider a situation where, 
from the perspective of clock $C_1$, the state on the other factors is entirely unentangled (i.e.~a product state).  
This will decidedly \textit{not} be the case from the perspective of clock $C_2$, so with this class of wave functions it will be easy to emphasise 
the role of differing entanglement structure between the two perspectives. We will then consider a more specific state within this class in which the second clock 
is in a simple superposition of clock orientation states when seen from the perspective of the first clock. The third, complementary clock will also be taken to be a simple clock state.  
Regarding the configuration of states on $C_1$ and $C_2$, this situation can be achieved by a gravitational interferometer experiment where we have a 
clock split into two branches where in one branch the clock has a flyby to a massive object. Due to the stronger gravitational field close to the massive object, the time reading of the 
flyby clock will be dilated. Bringing both branches together then results in the desired superposition (see Fig.~\ref{Figure: interferometer}). In effect, 
this is just a quantum version of Shapiro time delay \cite{PhysRevLett.13.789}.  

\begin{figure}
    \centering
    \begin{tikzpicture}[scale=0.5]
        \draw[fill=black!10] (-1,0) circle (3) node {\parbox{2cm}{\centering\large massive \\ object}};
        
        \draw[thick,blue,-{Stealth[scale=1.1,angle'=45]}] (6,-4) -- (6,-3)
            .. controls (6,-2) and (7,-2) .. (7,-1)
            -- (7,0.3);
        \draw[thick,blue] (7,0) -- (7,1)
            .. controls (7,2) and (6,2) .. (6,3)
            -- (6,4);
        
        \draw[thick,blue,-{Stealth[scale=1.1,angle'=45]}] (6,-4) -- (6,-3)
            .. controls (6,-2) and (5,-2) .. (5,-1)
            -- (5,0.3);
        \draw[thick,blue] (5,0) -- (5,1)
            .. controls (5,2) and (6,2) .. (6,3)
            -- (6,4);

        \draw[thick,blue,-{Stealth[scale=1.1,angle'=45]}] (13,-4) -- (13,0.3);
        \draw[thick,blue] (13,0) -- (13,4);

        \node[below] at (6,-4.3) {\large $C_2$};
        \node[below] at (13,-4.3) {\large $C_1$};
        \node[right] at (6,-3.5) {$\ket{0}_2$};
        \node[right] at (6,+3.5) {$\ket{\tau_2}_2+\ket{\tau_2+\Delta\tau}$};

        \draw [semithick,decorate,decoration={brace,amplitude=5pt,raise=-4,mirror}]
  (7.6,-1.7) -- (7.6,1.7);
        \node[right] at (7.6,0) {$\tau_2+\Delta\tau$};
        \draw [semithick,decorate,decoration={brace,amplitude=5pt,raise=-4}]
  (4.4,-1.7) -- (4.4,1.7);
        \node[left] at (4.4,0) {$\tau_2$};
    \end{tikzpicture}
    \caption[Gravitational interferometer via flyby encounter]{
        Clock $C_2$ starts at time reading 0 and is then split into two branches where one branch makes a flyby encounter with a massive object while the other is kept far away (or we accelerate them by different amounts). Due to time dilation, the flyby branch will lack behind in time by an amount $\Delta \tau$ w.r.t.~the other branch. After recombination of both branches, we thus achieve a superposition of two clock states. Meanwhile, clock $C_1$ just evolves as is without splitting into multiple branches.
    }
    \label{Figure: interferometer}
\end{figure}
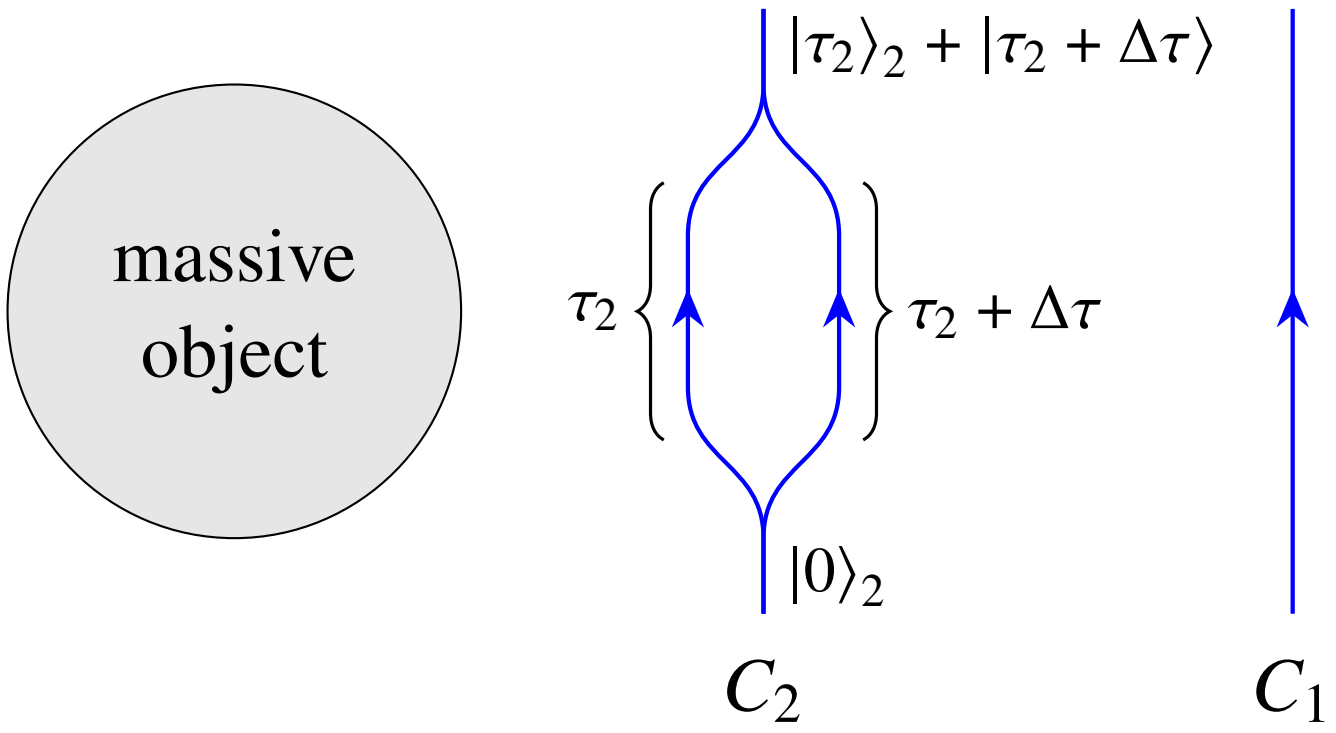

We start with a state which from $C_1$-perspective is in a full product state between all components
\begin{equation}
    \ket*{\phi_{\vert 1}} = \sqrt{N} \Pi_{\vert 1} (\ket{\phi_S} \otimes \ket{f}_2 \otimes \ket{g}_3).
    \label{eq:interferometer}
\end{equation}
In this expression, $\ket{f}_2 \in \mathcal{H}_2$ and $\ket{g}_3 \in \mathcal{H}_3$ are both normalised on their respective factors, 
with overall normalisation constant $N$ such that the perspectival state is also normalised.  Furthermore, without loss of generality we will set the gauge parameters 
to zero: $\tau_i = 0 = \tau_j$. Eventually we will take $\ket{f}_2$ to be the superposition and $\ket{g}_3$ to be a pure clock state, but we will leave it general for now. 
We also let $f$ and $g$ represent the energy-basis wave functions on their respective factors.  In App.~\ref{app:  approximate product states} it is shown that a frame change \eqref{clockchange} to 
the perspective of clock $C_2$ results in the reduced state
\begin{equation}
    \ket*{\phi_{\vert 2}} := V_{1 \to 2}(0,0) \ket*{\phi_{\vert 1}} = \sqrt{2\pi N} f(-\hat{H}_S-\hat{H}_1-\hat{H}_3) \Pi_{\vert 2} (\ket{\phi_S} \otimes \ket{0}_1 \otimes \ket{g}_3).
    \label{eq:interferometerChange}
\end{equation}
Using these two expressions for the same global state, the reduced density operators for the algebras $\mathcal{A}^\mathrm{phys}_{S|C_1}$ and $\mathcal{A}^\mathrm{phys}_{S|C_2}$ are likewise 
computed in App.~\ref{app: grav interferometer}. The results are reported together in Eq.~\eqref{eq: rho1 and rho2}, in the perspectives of $C_1$ and $C_2$, respectively.  We report these here with the simplifying assumption 
that $\phi_S$ lies in the canonical cone of $\psi_S$, such that consequently $J_{\phi_S \vert \psi_S} = J_{\psi_S}$ and we obtain the polar decomposition $S_{\phi_S \vert \psi_S} = J_{\psi_S} \Delta_{\phi_S \vert \psi_S}^{1/2}$ \cite{Jensen:2023yxy}.\footnote{This choice turns 
out to be not that restricting, as one can apply a unitary from the commutant algebra to such a state to reach any other cyclic-separating state.} This technical restriction also entails that $J_{\phi_S | \psi_S} \hat{H}_S J_{\psi_S | \psi_S} = -\hat{H}_S$, simplyifying some expressons.
With these choices, we obtain the reduced density operators 
\begin{subequations}
    \begin{align}
    \label{eq: rho1 before approx}
    \rho_{\phi \vert 1} &= 2 \pi  N e^{-S_{0,1} -\beta(\hat{H}_2+\hat{H}_3)} \Pi_{|1} \Delta^{1/2}_{\phi_S \vert \psi_S} \\
    &\int_{\sigma_2}\dd \epsilon_2 \Pi(-\bar{H}_1-\epsilon_2,\sigma_3)
    |f(\epsilon_2)|^2|g(-\bar{H}_1-\epsilon_2)|^2  
    \Delta^{1/2}_{\phi_S \vert \psi_S}\Pi_{|1}, \nonumber \\
    \label{eq: rho2 before approx}
    \rho_{\phi \vert 2} &= 2 \pi N e^{-S_{0,2}-\beta(\hat{H}_1+\hat{H}_3)} f(\bar{H}_2)
    \Pi_{|2}\Delta^{1/2}_{\phi_S \vert \psi_S} \\
    &\int_{\sigma_1} \dd \epsilon_1 \Pi(-\bar{H}_2-\epsilon_1,\sigma_3)
    |g(-\bar{H}_2-\epsilon_1)|^2
    \Delta^{1/2}_{\phi_S \vert \psi_S}\Pi_{|2} f^*(\bar{H}_2). \nonumber
    \end{align}
\end{subequations}
In the expressions above, $\bar{H}_i := \hat{H}_i - \hat{H}$ denotes the constraint-equivalent of $\hat{H}_i$ on $\mathcal{H}_{|i}$, and as usual the non-trivial projectors $\Pi(-\bar{H}_i - \eps_j, \sigma_k)$ restrict $-\bar{H}_i - \eps_j$ to eigenspaces in the spectral range $\sigma_k$.

The two non-trivial projectors within the integrals will generally render entropy computations difficult. 
Therefore, to have both of them act approximately trivially we take clock $C_3$ to be effectively ideal.  There are situations in which an 
ideal clock in the complement does appear naturally. For instance, when the spacetime has a boundary in the complement, then $\hat{H}_3$ could be the second-order ADM boundary Hamiltonian 
which is unbounded, cf.~Sect.~\ref{sect:linearisationConditions}. In essence, $\sigma_3$ is taken to be much larger (in both directions) than any other scale in the problem 
such that the projector onto $\sigma_3$ range can be safely ignored. We also now take the wave function of this clock to be a normalised clock 
state $\ket{g}_3 = \sqrt{2\pi / \norm{\sigma_3}} \ket{\tau_3}$, with $\norm{\sigma_3} := \int_{\sigma_i} \dd{\eps_i}$ the spectral range. 
Then the modulus just becomes a constant: $\abs*{g(E_3)}^2 = \norm{\sigma_3}^{-1}$. With these simplifications, the integral between the relative modular 
operators in \eqref{eq: rho1 before approx} gives $\norm{\sigma_3}^{-1}$, while that in \eqref{eq: rho2 before approx} gives $\norm{\sigma_1}\norm{\sigma_3}^{-1}$. 
We acquire the two density operators 
\begin{subequations}
    \begin{align}
        \label{eq:density1}
        \rho_{\phi \vert 1} &\approx 2 \pi N \norm{\sigma_3}^{-1} e^{-S_{0,1}-\beta(\hat{H}_2+\hat{H}_3)} \Pi_{|1} \Delta_{\phi_S \vert \psi_S}  \Pi_{|1},  \\
        \rho_{\phi \vert 2} &\approx 2\pi  N\norm{\sigma_1} \norm{\sigma_3}^{-1} e^{-S_{0,2}-\beta(\hat{H}_1 + \hat{H}_3)} 
        f(\bar{H}_2) \Pi_{|2} \Delta_{\phi_S \vert \psi_S} \Pi_{|2} f^*(\bar{H}_2).
        \label{eq:density2}
    \end{align}
\end{subequations}

These density operators \eqref{eq:density1} and \eqref{eq:density2} are very similar, but still indicate some aspects of subsystem relativity. The wave function $f$ has disappeared 
from \eqref{eq:density1} altogether while it is still present in \eqref{eq:density2}. Therefore properties such as entanglement entropy of the algebra $\mathcal{A}^\mathrm{phys}_{S|C_2}$ will depend on $f$, while the same is not true for $\mathcal{A}^\mathrm{phys}_{S|C_1}$ 
even in the same physical state. This is appropriate considering that the former algebra contains (for example) reorientations of clock $C_2$ while the latter excludes these.
One can even vary the wave function $f$ in order to vary the entanglement entropy relative to clock $C_2$ while leaving the one relative to clocks $C_1$ invariant.
An additional manifestation of subsystem relativity is evident in the role of the two projectors $\Pi_{|1}$ and $\Pi_{|2}$. These indicate different `coarse-grainings' of the dressed QFT degrees of freedom, 
which are essentially represented in the density operators through the relative modular operator $\Delta_{\phi_S|\psi_S}$. Taking these algebras to represent what can be 
learnt about the QFT state on the same subregion `from the perspective' of each clock, we see that the differences, based on both the clock state and its properties, can be stark and physically significant.

At this point, one might object that taking the limit where $C_3$ becomes ideal leads to unreasonable clock states as these are not normalisable. However, this limit does not cause trouble because the 
reduced states $\ket*{\phi_{\vert 1}}$ and $\ket*{\phi_{\vert 2}}$ are normalised as states on their respective reduced Hilbert spaces (not necessarily on each individual kinematical factor). 
The projectors $\Pi_{\vert 1}$ and $\Pi_{\vert 2}$ keep the unbounded $\sigma_3$ integral in check and the normalisation constant $N$ can be adapted accordingly.

Recalling that both algebras $\mathcal{A}^\mathrm{phys}_{S|C_i}$ here include not only the dressed QFT operators but also the reorientations of the clock $C_i$ (see Table \ref{Table: different algebras}), one can 
ask whether it is possible to further decompose these algebras' entropies into a simple sum of contributions associated with QFT and frames, separately. For states with arbitrary entanglement structure this is certainly not possible.  But 
states of the form \eqref{eq:interferometer} represent a case where such a decomposition might be expected, particularly when the projectors $\Pi_{|i}$ may be ignored, since then the frame and QFT factors are unentangled across unambiguous 
tensor factors.  Note, however, that in the case at hand, the algebras themselves do not respect this tensor product decomposition of the reduced Hilbert space (manifesting a property described in~\cite{WittenRevModPhys.90.045003}: entanglement is a 
property not just of states but of algebras).  The semiclassical conditions discussed in Sect.~\ref{sec_entropy} provide a scenario where such a decomposition is nevertheless possible, see also the comparison with \cite{Chandrasekaran:2022cip,Jensen:2023yxy} described in Sect.~\ref{Section: comparison with previous}.

To compute the entropy beyond semiclassical order, we now consider the specific example of Shapiro time delay under consideration. We thus let $\ket{f}_2$ be a superposition of two clock states, i.e.
\begin{equation}
    \ket{f}_2 = \sqrt{N_2} \qty\big(\ket{\tau_2}_2 + \ket{\tau_2 + \Delta \tau}_2), \quad f(E) = \sqrt{\frac{N_2}{2\pi}} e^{-i \tau_2 E} (1 + e^{-i \alpha E / \norm{\sigma_2}}),
    \label{eq:superposf}
\end{equation}
with the dimensionless parameter $\alpha := \Delta \tau \norm{\sigma_2}$ and the $\alpha$-dependent normalisation constant
\begin{equation}
    N_2 :=\frac{\pi}{\norm{\sigma_2}\left(1+\frac{\sin(\alpha\epsilon_2^{\text{max}}/\norm{\sigma_2})}{\alpha}-\frac{\sin(\alpha\epsilon_2^{\text{min}}/\norm{\sigma_2})}{\alpha}\right)},
\end{equation}
which reduces to $\pi/ (2\norm{\sigma_2}) $ when $\alpha \to 0$. That this normalisation constant depends on $
\alpha$ is due to the non-orthogonality of non-ideal clocks. We also note down the expression for the state in the other perspective \eqref{eq:interferometerChange}
\begin{align}
    \label{eq:stateV}
    \ket*{\phi_{\vert 2}} \propto &\Pi_{|2} \\
    &e^{i\hat{H}_S \tau_2} \qty(\ket{\phi_S}\otimes\ket{-\tau_2}_1\otimes\ket*{\tau_3-\tau_2}_3 + e^{i\hat{H}_S \Delta\tau}\ket{\phi_S}\otimes\ket{-\tau_2-\Delta\tau}_1\otimes\ket*{\tau_3-\tau_2-\Delta\tau}_3), \nonumber
\end{align}
where $\Delta \tau$ is the time delay caused by the flyby procedure shown in Fig.~\ref{Figure: interferometer}.
To show that superposition in one perspective ($C_1$) generally leads to entanglement under a QRF transformation (to $C_2$ perspective) \cite{Hoehn:2019fsy,Hoehn:2020epv,Giacomini:2017zju,Castro-Ruiz:2019nnl,AliAhmad:2021adn,Hoehn:2023ehz,delaHamette:2020dyi}. The density operator associated to this state is \eqref{eq:density2}
\begin{equation}
    \rho_{\phi \vert 2} \approx \frac{N N_2 \norm{\sigma_1}}{\norm{\sigma_3}} e^{-S_{0,2}-\beta(\hat{H}_1 + \hat{H}_3)} 
    e^{-i\tau_2\bar{H}_2} (1+e^{-i\alpha\bar{H}_2 / \norm{\sigma_2}}) \Pi_{|2} \Delta_{\phi_S \vert \psi_S} \Pi_{|2}  (1+e^{i\alpha\bar{H}_2 / \norm{\sigma_2}}) e^{i\tau_2\bar{H}_2}.
    \label{eq:density2Shapiro}
\end{equation}

While the entropy for \eqref{eq:density1} can be computed straightforwardly, namely the \\ $f$-independent
\begin{equation}
    \label{eq:entropy1}
    S[\phi_{\vert 1}] = S_{0,1} - \log(2\pi N \norm{\sigma_3}^{-1}) + \beta \expval*{\hat{H}_2 + \hat{H}_3}_{\phi_{\vert 1}} - \expval*{\log(\Pi_{|1} \Delta_{\phi_S \vert \psi_S}\Pi_{|1})}_{\phi_{\vert 1}},
\end{equation}
this is not true for \eqref{eq:density2Shapiro} owing to the non-commutativity between $\hat{H}_S$ and $\Delta_{\phi_S \vert \psi_S}$. 
Nevertheless, the non-commutative part can be written in the form $e^{Y} e^X e^{Y^\dagger}$ on which we need to apply the BCH-formula. 
In general, this leads to an infinite series of terms unless we have more specific information about the commutator. Luckily, there is a way to  
expand this into a small parameter if such one appears in $Y$, which is here the case when we take $\alpha \ll 1$, representing the superimposed clock approximately be a single clock state. 
The details are worked out in App.~\ref{sect:BCH}. First expanding
\begin{equation}
    \begin{split}
    \rho_{\phi \vert 2} &\approx \frac{2\pi N \norm{\sigma_1}}{\norm{\sigma_2} \norm{\sigma_3}}  e^{-S_{0,2}-\beta(\hat{H}_1 + \hat{H}_3)} e^{-i\tau_2\bar{H}_2} \\
    &\quad \left(1 - i \frac{\alpha}{2 \norm{\sigma_2}} \bar{H}_2 \right) \Pi_{|2} \Delta_{\phi_S \vert \psi_S} \Pi_{|2}  \left(1 + i \frac{\alpha}{2 \norm{\sigma_2} } \bar{H}_2 \right) e^{i\tau_2\bar{H}_2},
    \end{split}
\end{equation}
and then applying formula \eqref{eq:linearBCH} by making the identifications 
\begin{equation}
    X \equiv \log(\Pi_{|2} \Delta_{\phi_S \vert \psi_S} \Pi_{|2}), \quad Y \equiv \log(1 - i \frac{\alpha}{2 \norm{\sigma_2}} \bar{H}_2) = - i \frac{\alpha}{2 \norm{\sigma_2}} \bar{H}_2 + \mathcal{O}(\alpha^2).
\end{equation}
This specific piece up to first order in $\alpha$ is hence determined by
\begin{equation}
    \label{eq:entropyBCH}
    \begin{split}
         \log(e^Y e^X e^{Y^\dagger}) 
        &= \log(\Pi_{|2} \Delta_{\phi_S \vert \psi_S} \Pi_{|2}) + i \frac{\alpha}{2 \norm{\sigma_2}} \comm{\hat{H}_S}{\log(\Pi_{|2} \Delta_{\phi_S \vert \psi_S} \Pi_{|2})} + \mathcal{O}(\alpha^2) \\
        &= \log(\Pi_{|2} \Delta_{\phi_S \vert \psi_S} \Pi_{|2}) -  
        \frac{1}{2} \Delta \tau \dv{}{t} \log(\Pi_{|2} \Delta_{\phi_S(t) \vert \psi_S} \Pi_{|2}) \eval_{t = 0} \\
        &= \frac{1}{2} \left(\log(\Pi_{|2} \Delta_{\phi_S \vert \psi_S} \Pi_{|2}) + \log(\Pi_{|2} \Delta_{\phi_S(-\Delta \tau) \vert \psi_S} \Pi_{|2}) \right) + \mathcal{O}(\alpha^2).
    \end{split}
\end{equation}
Technically, this does not capture all the non-commutativity since there is also the conjugation by the unitary $e^{i\tau_2\bar{H}_2}$, but this can simply be taken outside the $\log$ as $\log(U (\cdot)U^\dagger) = U \log(\cdot) U^\dagger$. This leads to the entropy
\begin{align}
    \label{eq:entropy2}
    S[\phi_{\vert 2}] = S_{0,2}
    &- \log(2\pi N \norm{\sigma_1}\norm{\sigma_2}^{-1} \norm{\sigma_3}^{-1}) + \beta \expval*{\hat{H}_1 + \hat{H}_3}_{\phi_{\vert 2}} \\
    &- \frac{1}{2} \left(\expval*{\log(\Pi_{|2}\Delta_{\phi_S(-\tau_2) \vert \psi_S}\Pi_{|2})}_{\phi_{\vert 2}} + \expval*{\log(\Pi_{|2}\Delta_{\phi_S(-\tau_2 - \Delta \tau) \vert \psi_S}\Pi_{|2})}_{\phi_{\vert 2}} \right) + \mathcal{O}(\alpha^2). \nonumber
\end{align}
The $f$-dependence in this expression creeps in through the dependence on $\Delta \tau$. Also note that by taking the expectation value in the state \eqref{eq:stateV}, the result is in fact not dependent on $\tau_2$.

Given expressions \eqref{eq:entropy1} and \eqref{eq:entropy2} we can discuss the two sources of entropy relativity in more detail:
\begin{enumerate}
    \item $\mathbf{\alpha \to 0:}$ in the limit that $\alpha \to 0$, with $\Delta \tau \to 0$ and $\norm{\sigma_2}$ fixed, we have that $\ket{f}_2$ \eqref{eq:superposf} becomes a pure clock state with constant modulus. The density operator $\rho_{\phi \vert 2}$ \eqref{eq:density2} then becomes of the same form as $\rho_{\phi \vert 1}$ \eqref{eq:density1}, and the same holds for their respective entropies \eqref{eq:entropy2} and \eqref{eq:entropy1}. The only difference in entropy in this case then stems from the different fuzzinesses of the clocks. In the case the clocks are non-isomorphic, i.e.~$\sigma_1 \neq \sigma_2$, the terms 
    $\log(\Pi_{\vert 1} \Delta_{\phi_S \vert \psi_S} \Pi_{\vert 1} )$ and $\log(\Pi_{\vert 2} \Delta_{\phi_S \vert \psi_S} \Pi_{\vert 2} )$ functionally differ in the sense that the QFT degrees of freedom are coarse-grained in different ways;
    \item $\mathbf{\sigma_1 = \sigma_2:}$ when the clocks are isomorphic, then the projected modular operators will be functionally the same. When we let $\ket{f}_2$ be a superposition $\alpha \neq 0$, the entropy associated to $\ket*{\phi_{\vert 2}}$ \eqref{eq:stateV} has an extra term proportional to a commutator \\
    $i \alpha \expval*{\comm*{\log(\Pi_{\vert 2} \Delta_{\phi_S \vert \psi_S} \Pi_{\vert 2} )}{\hat{H}_S}}_{\phi_{\vert 2}}$  \eqref{eq:entropyBCH} as a consequence of the different entanglement structure from the product state $\ket*{\phi_{\vert 1}}$ \eqref{eq:interferometer}.
\end{enumerate}

In conclusion, by studying the quantum version of Shapiro time delay we exemplified two possible sources for entropy relativity. The first one is the case when the clocks are non-isomorphic, which also shows up at the semiclassical level. 
For the second one with different entanglement structures in the reduced states, we had to go beyond the semiclassical level and look at an expansion to first order in a small parameter to see the different entropy contributions.

\subsection{Degenerate clocks}
\label{sec:degClockExample}

Let us now discuss the case in which the two observers, Alice and Bob, occupy the same spacetime region and carry each a degenerate clock described by a Hamiltonian $\hat{H}_C\propto \hat{p}^2$, as also considered in \cite{Hoehn:2020epv}. We will illustrate that in this case,  subsystem relativity also applies across degeneracy sectors when we consider the full patch algebra, i.e.~including \emph{all} clocks in their 
subregion -- provided we make an operational restriction as described in Sect.~\ref{sect:degSuperselection}. We thus have
a constraint of the form
\begin{equation}
    H = \hat{H}_S + \frac{\hat{p}_A^2}{2m_A} + \frac{\hat{p}_B^2}{2m_B} - \hat{H}_3,
\end{equation}
where $\hat{H}_3$ is a non-degenerate, non-ideal clock and the minus sign reflects the opposite time direction in the complementary region, in which we assume clock $C_3$ to be located. 

As explained in Sects.~\ref{sect:degclock2} and~\ref{sect:degclockchange}, the physical Hilbert space decomposes into a direct sum of degeneracy sectors. Since Alice's clock $C_A$ and Bob's clock $C_B$ are both doubly degenerate, having each a positive and negative frequency sector, the physical Hilbert space consists of four sectors
\begin{equation}
    \mathcal{H}_\text{phys} = \mathcal{H}_{++} \oplus \mathcal{H}_{+-} \oplus \mathcal{H}_{-+} \oplus \mathcal{H}_{--},
\end{equation}
where the first label refers to the sector of $C_A$ and the second one to that of $C_B$. Starting with a physical state $\Ket{\Phi}$, this can be reduced to either observer's perspective in one of the four sectors through the PW reduction maps $\mathcal{R}_i^{\lambda \lambda'}(\tau)$ leading to four states $\ket*{\phi_{\vert i}^{\lambda \lambda'}}$. QRF transformations are then performed within one sector overlap, i.e.~$V_{i, \lambda \to j, \lambda'}(\tau_i,\tau_j)$ within $\Lambda_R = \lambda \lambda'$  (cf.\ Sect.~\ref{sect:degclockchange}).

For the algebras, we will consider the case where $R = \{C_A, C_B\}$ and $R^c=\{C_3\}$ where each observer only has access to the full +-sector of their own clock $R_i$, $i=A,B$, which means they have access to the parts of both sectors of the other clock $R_{\bar{i}}$ that overlap with their own $+$-sector. Thus, we will operationally restrict the gauge-invariant algebras associated to each observer and it is quite common to only permit one frequency sector each. Namely, we impose that each observer only has access to their clock's positive frequency/right moving modes and does not have access to the degeneracy sector swap operators in $ \bigotimes_{C_j \in R} \mathcal{B}(\mathbb{C}^{m_j})$ for neither of the clocks; this restriction thus entails an operational superselection that may be justified in different ways, as we described in Sect.~\ref{sect:degSuperselection}. We emphasise that this is not a necessary restriction, but  we want to see what the repercussions for entropy relativity are.

In this case, the operationally restricted gauge-invariant algebras can be written as a direct sum over the superselection sectors, as in Eq.~\eqref{superselectedalgebra}. They are of the form
\begin{equation}
    \mathcal{A}_A = \mathcal{A}^H_{SR,++} \oplus \mathcal{A}^H_{SR,+-}, \quad 
    \mathcal{A}_B = \mathcal{A}^H_{SR,++} \oplus \mathcal{A}^H_{SR,-+}\,.
\end{equation}
With this decomposition of the algebra, the entropy can then be calculated according to \eqref{Equation: degenerate entropy} by looking at the contributions per sector $S^{\Lambda_R}[\phi]$. Notice that we are dealing with an algebra of type II$_\infty$ because we have more than one clock in $R$ \eqref{eq:traceId} despite the clock spectra being bounded from below $\sigma_A = \sigma_B = \mathbb{R}_+$. Our above assumption also means that Alice and Bob do not have access to the identity component $\mathbb{C}\mathds{1}_{\lambda\lambda'}$ on the remaining sectors, as otherwise they could rescale states and observables there. This has important consequences for the probabilities $p^{\Lambda_R}$ in \eqref{Equation: degenerate entropy} which will have to be reinterpreted as conditional probabilities, as we explain below.

The algebras on the physical level are then obtained by acting with $r(.)$ which is ensured to be faithful since $R^c$ is non-empty, containing clock $C_3$, cf.~Sect.~\ref{sect:vN}. Density matrices and entropies are to be computed per sector, as explained in Sect.~\ref{sect:superAll}, in the same way as the nondegenerate case. Note that the non-trivial overlap between both only consists of one overlap sector
\begin{equation}
    r(\mathcal{A}_A) \cap r(\mathcal{A}_B) = r(\mathcal{A}^H_{SR,++}).
\end{equation}
This situation thus differs from the gravitational interferometer example in Sect.~\ref{sect:Shapiro}, where $R$ contained only one clock for each observer's perspective and the overlap between the two happened to be trivial (when $\hat{H}_S$ has an ergodic action, see Eq.~\eqref{trivial}), unlike here.

As a consequence, Alice and Bob can only meaningfully compare states/observables on this overlap. The density matrix $\rho_\phi$ will have a part $\rho_\phi^{++}$ that lies in this algebra and can be probed by both Alice and Bob. While the two will use distinct observables from $r(\mathcal{A}^H_{SR,++})$ to probe this state, their description of it will be related by a unitary QRF transformation $V_{A,+ \to B,+}(\tau_A,\tau_B)$, and so the entropy contribution of the $++$-sector will be the same for both observers
\begin{equation}
    S^{++}_A[\phi] =  S^{++}_B[\phi].
\end{equation}

The situation changes on the other halves of their respective algebras. Alice will be able to access the $\rho_\phi^{+-}$ part of the full density matrix whilst Bob will have access to $\rho_\phi^{-+}$. There is no a priori reason for these density matrices to be the same or even lead to the same entropies. It is easy to engineer setups in which this is indeed true, such that 
\begin{equation}
    S^{+-}_A[\phi] \neq S^{-+}_B[\phi].
\end{equation}
Thence, this case of observer dependence is sourced by what we may call subsystem relativity across the degeneracy sectors, cf.~Sect.~\ref{sect:degrelativity}.
The easiest example of such an engineered setup is if one chooses $C_3$ to be nearly ideal, just as we did for the interferometer Eqs.~(\ref{eq:density1},~\ref{eq:density2}), and picks reduced states of the form
\begin{equation}\label{eq:degclockstateex}
    \ket*{\phi^{\Lambda_R}_{\vert i}} \propto \Pi_{\vert i} ( \ket*{\phi_S^{\Lambda_R}} \otimes \ket{\tau_{\bar{i}}}\otimes \ket{\tau_3}), \qquad \Lambda_R \in \{+-, -+ \}.
\end{equation}
Recall that an ideal clock $C_3$ is not necessarily an entirely unreasonable assumption, as the ADM boundary Hamiltonian (for second-order metric perturbations) is the Hamiltonian of an ideal clock as  mentioned in Sect.~\ref{sect:linearisationConditions}. As $C_3$ is, by assumption, in the causal complement of the current region of interest, we may thus simply assume that the complementary region is one with an asymptotic boundary such that $C_3$ is an ADM boundary clock.

The states \eqref{eq:degclockstateex} can be mapped back to the gauge-invariant level through the inverse PW-reduction maps \eqref{eq:PWDeg}. For this simple state it can be shown that $S^{\Lambda_R}[\phi]$ only depends on the chosen QFT-state $\ket*{\phi_S^{\Lambda_R}}$. To have a different entropy one just chooses a QFT-state with differing properties in the distinct sector overlaps, $\ket*{\phi_S^{+-}} \neq \ket*{\phi_S^{-+}}$.

Finally, let us consider the coefficients $p^{\Lambda_R}$ in \eqref{Equation: degenerate entropy}. Since Alice and Bob both only have access to two out of four sectors, they can only access two out four coefficients through \eqref{eq:degReducedStates}. These probabilities can only be probed `relative to their existence', so they will rather be conditional probabilities $p^{\Lambda_R}_i$ instead. By this we mean that, for example, Alice needs to renormalise as
\begin{equation}
    p^{\Lambda_R}_A = \frac{p^{\Lambda_R}}{p^{++} + p^{+-}}, \qquad \Lambda_R \in \{++,+-\},
\end{equation}
with the $p^{\Lambda_R}$ from \eqref{eq:degReducedStates}.
These are the conditional probabilities relative to Alice and Bob and should  be thought of as what they would measure, given what they have access to by assumption.
They will generally differ per observer: $\{p^{++}_A, p^{+-}_A \}$ for Alice and  $\{p^{++}_B, p^{-+}_B \}$ for Bob. Even though they both have full access to the $++$-sector, their conditional probabilities need not be equal $p^{++}_A \neq p^{++}_B$ since the weights given by the other sector need not be equal $p^{+-}_A \neq p^{-+}_B$ either, and for most global states will not be. This leads to additional operational differences in the entropy  \eqref{Equation: degenerate entropy}: the conditional Shannon entropy, the first contribution, will be different because their conditional probability distributions will generally differ. There will also be a difference in the second piece of \eqref{Equation: degenerate entropy}, where the entropy contributions per sector are multiplied by these conditional probabilities. Hence, the last piece can be reinterpreted as a conditional expectation value of the overall von Neumann entropy of the state accessible to either observer.

This examples serves to illustrate that there can be several sources of entropy relativity, depending on the exact operational assumptions to which we subject the different observers with clocks.

\subsection{Semiclassical vs.\ non-semiclassical clocks}
\label{Subsection: semiclassical vs nonsemiclassical}

It is entirely possible in a given state for a semiclassical regime to apply to one clock but not to another; indeed it could be that an anti-semiclassical regime applies to the other clock. One would have to apply two different entropy formulas for the two clocks (one would be the generalised entropy~\eqref{Equation: generalised entropy}, and the other would be~\eqref{Equation: anti-semiclassical entropy}), and the two formulas would not agree with each other. Indeed, the generalised entropy clearly depends on the state of the fields, whereas~\eqref{Equation: anti-semiclassical entropy one clock} does not. 

Let us now give a slightly more explicit demonstration of this phenomenon. Consider a system with three ideal clocks $C_1,C_2,C_3$, and suppose the state $\Ket{\phi}$ in the perspective of clock $C_3$ is a product state of a QFT state $\ket{\phi_S}\in\mathcal{H}_S$, and clock states $\ket{\phi_1}\in\mathcal{H}_1$ and $\ket{\phi_2}\in\mathcal{H}_2$:
\begin{equation}
    \ket*{\phi_{|3}(0)} = \ket{\phi_S}\otimes\ket{\phi_1}\otimes\ket{\phi_2}.
\end{equation}
The variances of the Hamiltonians $\hat{H}_S,\hat{H}_1,\hat{H}_2$ may be computed in this state as the variances in the respective factors $\ket{\phi_S},\ket{\phi_1},\ket{\phi_2}$:
\begin{equation}
    \begin{split}
            (\Delta H_S)^2 &= \expval{(\hat{H}_S-\expval{\hat{H}_S}_{\phi_S})^2}_{\phi_S},\\
            (\Delta H_1)^2 &= \expval{(\hat{H}_1-\expval{\hat{H}_1}_{\phi_1})^2}_{\phi_1},\\
            (\Delta H_2)^2 &= \expval{(\hat{H}_2-\expval{\hat{H}_2}_{\phi_2})^2}_{\phi_2}.
    \end{split}
\end{equation}
Now, let us choose these states such that
\begin{equation}
    (\Delta H_2)^2 \ll \beta^{-2},\qquad (\Delta H_S)^2 \ll (\Delta H_1)^2.
\end{equation}
This is of course possible, because the spectra of each of $\hat{H}_S,\hat{H}_1,\hat{H}_2$ are unbounded above and below. Moreover, these imply that a semiclassical regime applies to clock $C_1$, but an anti-semiclassical regime applies to clock $C_2$, as required.
Then, as explained in Sect.~\ref{sect:antiSemiclassical}, the entropy of $r(\mathcal{A}^H_{\mathcal{U}C_2})$, i.e.\ the entropy of $\mathcal{U}$ as measured by $C_2$, 
contains \emph{no} contributions from the QFT degrees of freedom.

\subsection{Periodic vs.\ monotonic clocks}
\label{Subsection: periodic vs monotonic}

In the final example, let us consider a periodic clock, which was discussed in Sect.~\ref{sect:periodic}.
So let us now qualitatively and briefly explain how the entropies will differ when using a periodic clock vs a monotonic clock. 
The essential point is that in the intermediate algebra $\mathcal{A}_S^{t_{\text{max}}}\rtimes \rm{U}(1)$ used in the construction of $\mathcal{A}_{SC_{\text{per}}}^H$, 
we must restrict to periodic system observables before ever involving the clock. This will clearly change the way in which the entropy functional for a periodic clock depends on the state, 
relative to that of a monotonic clock. This is a clear source of entropy relativity (see further discussion in~\cite{Chataignier:2024eil}). 

Let us now consider what happens when $\mathcal{A}_S$ is the algebra of QFT operators in a subregion. In this case, the above construction typically simplifies significantly, because the spectrum of the vacuum modular flow is purely continuous, and hence $\mathcal{A}_S^{t_{\text{max}}}=\mathbb{C}\mathds{1}$ is trivial. Consider, for example, the vacuum modular Hamiltonian of a Rindler wedge, i.e.\ the boost generator. In any QFT there are no bounded operators that evolve periodically under a boost (of course there are operators which create particles of a certain fixed boost charge -- but such operators are \emph{unbounded} and thus not elements of $\mathcal{A}_S$). In this case, the invariant subalgebra simplifies to $\mathcal{B}(\mathcal{H}_{C_{\text{per}}})^{H_{\text{per}}}$. Therefore, the periodic clock cannot be used \emph{by itself} to measure anything in the QFT. In this sense, a periodic clock is even worse than an anti-semiclassical monotonic one for observing the QFT, and in this case the only contributions to the entropy associated with the periodic clock arise from its own internal degrees of freedom.

The situation changes when we allow the system algebra $\mathcal{A}_S$ to contain more than just operators acting on the QFT. For example, it could be $\mathcal{A}_S=\mathcal{A}_{\mathcal{U}}\otimes\mathcal{B}(\mathcal{H}_C)$, where $\mathcal{A}_{\mathcal{U}}$ is the algebra of the QFT in a subregion $\mathcal{U}$, while $\mathcal{H}_C$ is the Hilbert space of another clock, which we take to be ideal and \emph{monotonic}. Note that now $\hat{H}_S$ is the modular Hamiltonian of the QFT plus the energy of clock $C$. Then clearly $\mathcal{A}_S^{t_{\text{max}}}$ is non-trivial: it contains as a subalgebra the crossed product of $\mathcal{A}_{\mathcal{U}}$ with the clock $C$.\footnote{In fact, $\mathcal{A}_S^{t_{\text{max}}}$ is in this case type III$_{\lambda}$, where $\lambda = e^{-2\pi/T}$. This is because the modular flow of this algebra is outer, but it acts periodically with period $T$, which is exactly the definition of type III$_\lambda$. This is consistent with the following: it may be confirmed that $\mathcal{A}_S^{t_{\text{max}}}$ contains as a subalgebra the crossed product of $\mathcal{A}_{\mathcal{U}}$ with periodic modular flow, which is type III${}_\lambda$~\cite[Lemma XVIII.4.17]{takesaki2013theory}.}
Then the invariant algebra $(\mathcal{A}_S\otimes\mathcal{H}_{C_{\text{per}}})^{H_S+H_{C_{\text{per}}}}$ contains more than just clock observables, and so the corresponding entropy has contributions from the QFT. On the other hand, this algebra is equivalent to the crossed product of $\mathcal{A}_{\mathcal{U}}\otimes\mathcal{B}(\mathcal{H}_{C_{\text{per}}})$ with the monotonic clock $C$, which we already know is type II$_\infty$. The entropy would be equivalent to the one seen by the monotonic clock $C$, so there would be no meaningful consequences of the periodicity of $C$.

\section{Conclusion}
\label{Section: Conclusion}

The basic idea underlying this chapter has been that the apparent importance of QRFs in a rigorous definition of entropy in quantum gravity~\cite{leutheusser2023causal,leutheusser2023emergent,Witten:2021unn,Chandrasekaran:2022cip,Chandrasekaran_2023,Kudler-Flam:2024psh,Jensen:2023yxy,Ali:2024jkx,Klinger:2023tgi,Faulkner:2024gst,AliAhmad:2023etg,KirklinGSL,Kudler-Flam:2023qfl,Witten:2023xze, Kudler-Flam:2023hkl,Gesteau:2023hbq,Balasubramanian:2023dpj,Soni:2023fke,AliAhmad:2023etg,Aguilar-Gutierrez:2023odp,Gomez:2023wrq,Gomez:2023upk,Klinger:2023tgi,Klinger:2023auu} leads one to an inevitable conclusion: gravitational entropy is observer dependent. 
Our goal has been to explore this phenomenon. We have built upon and given a much more detailed and technical exposition of the methods used in our shorter companion paper~\cite{DeVuyst:2024pop}. We argued that many parts of the framework~\cite{Chandrasekaran:2022cip} introduced coincide with the perspective-neutral framework for QRFs \cite{DeVuyst:2024pop,delaHamette:2021oex,Hoehn:2023ehz,Hoehn:2019fsy,Hoehn:2020epv,Chataignier:2024eil,AliAhmad:2021adn,Hoehn:2021flk,Giacomini:2021gei,Castro-Ruiz:2019nnl,delaHamette:2021piz,Vanrietvelde:2018dit,Vanrietvelde:2018pgb,Hoehn:2021flk,Suleymanov:2023wio,Carrozza:2024smc}, 
which generalises the Page-Wootters formalism \cite{Page:1983uc,1984IJTP...23..701W}, and we summarised this coincidence with the informal equation ``$\text{PW} = \text{CLPW}$''. We considered observers carrying clocks of a more general nature than previously considered, in the sense that they can have degenerate energies, they can be periodic or monotonic, and they can be arbitrarily entangled with other degrees of freedom. Furthermore, we showed how the entropies of a subregion relative to arbitrarily many clocks reproduces the generalised entropy formula in a semiclassical regime, and we also considered corrections to this regime. 
We also explored its opposite, the anti-semiclassical regime. Finally, we investigated several explicit examples of the phenomenon of observer-dependent entropies, explaining how it can manifest from using different kinds of clocks, but also from using clocks whose states have different properties (such as the degree of their entanglement with other degrees of freedom, or the magnitude of their energy fluctuations).

Our main tools were the perspective-neutral QRF formalism, crucial for establishing the PW side of the equation, and the mathematical theory of von Neumann algebras. 
To that end, we had explained how these two frameworks fit together in Ch.~\ref{ch:qrfReview}. We have given full, detailed derivations of algebras, traces, density operators, and entropies 
for the gravitational subsystems defined using quantum clocks.

A particular focus of our work was a system with an effective QFT coupled to multiple observers/QRFs in the $\GN \to 0$ limit, each carrying its own clock, and we studied the way in which the gravitational entropy of a subregion can depend on which observers are being used. We noted that the total entropy of \emph{all} the 
degrees of freedom in a subregion, including all the observers, does not depend on which observer is used to compute it -- because each observer sees the same algebra (up to the unitary QRF transformations we described in Sect.~\ref{sect:QRFchanges}). 
Thus, horizon entropies such as the black hole entropy~\cite{Kudler-Flam:2023hkl} are observer independent. On the other hand, if we are interested in the experience of a particular observer (or subset of observers) in the subregion, operational considerations 
mean one should restrict to the degrees of freedom accessible to these observers alone -- and, due to subsystem relativity, it is the entropy of this restricted set of degrees of freedom which depends on the choice of observers. 
{In particular, what two distinct observers, equipped with distinct clocks and travelling along different worldlines within the same subregion (cf.~Fig.~\ref{Figure: observers in subregion}), `see' as the entanglement entropy of the QFT degrees of freedom (including gravitons) 
is highly observer dependent and we have provided examples of this. This is what we mean by the observer dependence of gravitational entropy. }

\subsection{Outlook}

Before ending, let us speculate on three other possible sources of observer dependence in the entropy. 

First, in this chapter we have made the simplifying assumption that the clocks and fields are non-interacting (since we are taking the total Hamiltonian to decompose as a sum of QFT Hamiltonian and clock Hamiltonians).
This is quite unrealistic as to a certain extent it is these interactions which allow the observers to measure the fields at all: each observer carries some measurement apparatus whose state evolves according to its coupling with the QFT (this is the subject of quantum measurement theory~\cite{QuantumMeasurement,fewster2023measurement,Fewster:2018qbm}).
More realistic clocks would have to backreact non-negligibly on the fields; depending on the kinds of interactions, one would thus have modified notions of physical subsystems and thus different entropies. Interacting QRFs have not been studied in much detail in the 
literature (see~\cite{Hohn:2011us,Marolf:2009wp,Hoehn:2023axh,Smith2019quantizingtime,Smith:2019imm,Castro-Ruiz:2019nnl,Ludescher:2026xsw} for some exceptions). It would be interesting to see whether much headway can be made in the gravitational setting, 
though there are challenges~\cite{Hohn:2011us,Marolf:2009wp,Hoehn:2023axh,Dittrich:2016hvj}. 
Additionally, turning on interactions changes the constraint via $\hat{H}\to \hat{H}+\hat{H}_{\text{int}}$ which can lead to drastical changes of the physical Hilbert space of a gauge theory under an arbitrarily small perturbation to the constraints {(e.g., see \cite{Marolf:2009wp} for a simple example)}, so understanding this could be quite complicated.

Next, when considering degenerate clocks, we have for simplicity restricted to the case where the multiplicity of each energy level is independent of the energy. This again will not be 
the case for more realistic clocks. The first law of thermodynamics relates the energy-dependence of this multiplicity (via the canonical ensemble entropy of the clock) to its \emph{temperature}. Thus, allowing for a non-trivial dependence of this kind could allow one to derive 
an observer dependence of the entropy arising from the temperature of the clocks. Again, this would be interesting to investigate.

Finally, in this chapter we considered QRFs transforming only under a single gauge transformation -- the modular boost of the subregion. We moreover only implemented the single constraint corresponding 
to this particular gauge symmetry. We emphasise that we did not give a concrete justification for why this makes sense, although we did discuss it briefly in Sect.~\ref{sect:linearisationConditions}. Of course, the gravitational 
gauge group is \emph{much} larger than one-dimensional; it is the full spacetime diffeomorphism group. Moreover, observers will typically not just carry clocks -- they will also carry other objects such as (for example) rods and Lorentz frames. 
{(A treatise of classical dynamical frames in gravity can be found in \cite{Goeller:2022rsx,Carrozza:2022xut} and some extension to the quantum realm appears, e.g., in \cite{Kabel:2023jve,Kabel:2024lzr,Blommaert:2019hjr,Nitti:2024iyj,Aguilar-Gutierrez:2026svf,Chen:2026kui}.)}
These will transform non-trivially under other diffeomorphisms, and are required for dressing more complicated field observables. Thus, at some point one will need to address these other gauge symmetries and their corresponding constraints. 
An intermediate step to the full diffeomorphism group would be to impose constraints generating a larger subgroup than the boost $\RR$ considered in this chapter. An obvious question is how the setup we have explored can be generalised to crossed products and QRFs for 
more general locally compact groups, and for more general higher-dimensional symmetry groups as investigated in \cite{delaHamette:2021oex,AliAhmad:2024eun,Fewster:2024pur}. See~\cite{KirklinGSL} for an application of the perspective-neutral formalism to perturbative quantum 
gravity with a \emph{two}-dimensional group of diffeomorphisms, which allowed for an extension of the generalised second law beyond the semiclassical regime.

Moreover, this would then be another source of observer dependence in the entropy: one observer could carry just a clock and a ruler, another could carry a clock and a tetrad, etc. 
Depending on what the observer carries, it will be able to witness different field observables, and thus measure a different entropy. 
A basic example would be a QRF transforming under $\operatorname{SO}(3)$ or its double cover $\operatorname{SU}(2)$ (which is natural for example in the case of the de Sitter static patch, whose symmetry group is $\RR\times \operatorname{SO}(3)$, with $\RR$ being the boost). 
Representations of $\operatorname{SU}(2)$ are labeled by their spin $j$, and it is natural to expect that the entropy depends on the value of the observer spin. 
We anticipate that subsystem relativity should generalise in some form to QRFs associated with the diffeomorphism group and thereby cause a generic entropy relativity in gravity. 
This is presumably connected with the recent observation that events and localisation in quantum gravity are observer/QRF-dependent \cite{Kabel:2024lzr,Nitti:2024iyj}, as this means that different QRFs will not agree on what the subsystem is.

Somewhat related to this, the trajectory of the observer carrying the quantum clock is usually taken as classical in most works on gravitational crossed product algebras. 
There is an interesting recent development \cite{Kolchmeyer:2024fly}, where this setting was generalised to also describing the location of the observers in a quantum manner in 2d de Sitter space. 
This allows their associated subregions to overlap. Such an expanded description of a quantum observer also constitutes a QRF (with additional degrees of freedom than just the clock) and it would be interesting to extend our observations to that case. 
We leave investigation of this and related questions to future work.

Another possible direction is to understand how the thermodynamics of a gravitational subregion might depend on the choice of observers, which is certainly the case in simpler quantum mechanical systems~\cite{Hoehn:2023ehz}. Horizon entropies are known to obey a 
generalised second law~\cite{Wall_2012}, a proof of which has recently been extended to the current setup of von Neumann algebras and observers \cite{Faulkner:2024gst,Ali:2024jkx,KirklinGSL}. But, as we stated above, horizon entropies are not observer dependent. 
It is thus natural to ask whether a generalised second law can be proven for the entropy of the subsystem consisting of the degrees of freedom in a subregion relative to some \emph{subset} of observers, instead of the full horizon entropy. One complicating factor here is that, 
in the presence of interactions between the observers and the fields, such a subsystem can freely exchange heat with its complement (unlike in the case of the horizon entropy, where causality implies heat can only radiate \emph{out} of the subsystem). 
Presumably, however, since we are neglecting any such interactions, a version of the generalised second law can be proved {also for subsets of observers}. See \cite{KirklinGSL} for progress in this direction.

Finally, although we have sometimes used in this chapter a heuristic picture of QRFs evolving along worldlines, a QRF need not be of this nature. In particular, in gravity and gauge theory it is very natural to use \emph{dynamical edge modes} as 
reference frames~\cite{Carrozza:2021gju,Carrozza:2022xut,Goeller:2022rsx,Araujo-Regado:2024dpr,Kabel:2023jve,Gomes:2016mwl}. These are degrees of freedom which do not live on a worldline in the subregion, but rather on the \emph{boundary} of the subregion. 
The similarity between the construction of the extended phase space used in the study of classical edge modes~\cite{Donnelly_2016}, and the crossed product von Neumann algebra described in~\cite{Chandrasekaran:2022cip} and the present work, has already been 
pointed out~\cite{Jensen:2023yxy,Klinger:2023tgi,Klinger:2023auu,Ciambelli:2023mir,Elliot}. There are different sets of dynamical edge modes one could use on any given boundary \cite{Carrozza:2022xut,Carrozza:2021gju,Araujo-Regado:2024dpr}. Much as a choice of clock 
in this chapter yields a particular physical representation of the crossed algebra, a choice of dynamical edge modes yields a particular map from the physical phase space of a classical field theory to its extended phase space. It would be interesting to understand 
this from the point of view of QRFs, and in light of the results of this chapter. Indeed, in the quantum theory different choices of dynamical edge modes are different choices of QRF, and so should result in different entropies.

\chapter{Linearisation (in)stabilities and crossed products}
\label{ch:linearisation}

In the previous chapter, considered the implementation of the boost constraint on a spacetime subregion containing quantum fields and linearised gravitons 
in the $\GN\to 0$ limit. As we will see, because the gravitational action is multiplied by $1/\GN$ while the matter action does not have this prefactor, 
the first order in $\sqrt{\GN}$ constraint is purely gravitational, and turns out to vanish identically for symmetric spacetimes. The first non-trivial order is thus the second order, at which 
the graviton Hamiltonian quadratic in the first-order perturbation enters along with the clock degrees of freedom coming from a matter action. 
This is the boost constraint considered in the previous chapters, and is thus of second order.

This seems puzzling at first: why would we need a second-order constraint 
when only considering linearised fields. The answer lies in avoiding linearisation instabilities - first studied in the general relativity (GR) community by Fischer, Marsden, Arms and Moncrief \cite{fischer1980structure,Arms:1982ea,Marsden_lectures,Arms:1986vk,Deser:1973zza,Moncrief1,Moncrief:1976un,Moncrief:1978te,Moncrief:1979bg,Arms1,Arms:1979au}.
As we will discuss, when expanding the metric around a certain background, then for any Killing vector there is an associated global quantity called the \emph{Taub charge}. 
These Taub charges have to vanish in order for our perturbative solutions to approximate the real solution appropriately. Both the first- and second-order 
metric perturbations enter these equations. Nevertheless, in spacetimes for which Cauchy slices have no boundaries, the second-order metric perturbation dependence drops out and the Taub charges 
become a non-trivial quadratic equation for the first-order perturbation which must vanish -- one of them is the boost constraint.

Furthermore, we will discuss why only a finite number of Taub charges need to be implemented and that the only Taub charge necessary to facilitate the type transition is the one 
associated to the Killing vector generating time translations. We also show how the quantum clock Hamiltonians fit into this formalism.

Since linearisation instabilities are not only for gravitational theories but for any gauge theory, we construct the first formulation of 
linearisation instabilities in covariant phase space language \cite{Witten_Crnkovic,Lee:1990nz, Wald:1993nt, Jacobson:1993vj, Wald:1999wa, Iyer:1994ys, Iyer:1995kg}. 
This provides a universal language for studying instabilities applicable to any theory with a local gauge symmetry and non-linear equations of motion perturbed around symmetric solutions. 
To show this, we apply this new construction to both gravity and various gauge theories, showing that it reproduces known results from the literature.

The contents of this chapter together with App.~\ref{app:linearisation} are the contents of \cite{DeVuyst:2024grw}.

\section{Introduction}

In the previous chapters, we established the novel insight that in perturbative quantum gravity a relational descriptions of quantum field degrees of freedom, including gravitons, leads to an intrinsic regularisation of entanglement entropies  without the need to introduce an explicit UV regulator.
Physically, this regularisation was realised through the crossed algebra construction which dresses the algebra of regional QFT observables either to the worldline of an observer with a clock or to the boundary, while also including the clock or boundary ADM Hamiltonian. This algebra is then invariant under a constraint of the form
\begin{equation}
    \label{lin:2clockconstraint}
     C = H_{\rm QFT} + \sum_i H_i\,,
\end{equation}
where $H_{\rm QFT}$ denotes the modular Hamiltonian (i.e.\ the generator of modular flow) of the regional algebra and its complement, and $i$ runs over the different observers with clocks and/or disconnected components of a global boundary when the spacetime is not spatially closed, see Ch.~\ref{ch:crossedProduct}.

Modular flow depends on a choice of KMS (or vacuum) state for the global QFT and does not in general admit a geometric interpretation. It does, however, admit such an interpretation in the case of a bifurcate Killing horizon, in which case the modular Hamiltonian $H_{\rm QFT}$ coincides with the boost Hamiltonian  
associated with that horizon \cite{haag2012local,Bisognano:1975ih,Sewell:1982zz,sorce2024analyticity} (see \cite{Jensen:2023yxy,sorce2024analyticity} for a conjecture going beyond this case). 
This construction can thus be realised in de Sitter space with its cosmological horizon, as well as in black hole spacetimes. When the spacetime has an asymptotic boundary, the sum in Eq.~\eqref{lin:2clockconstraint} contains a boost ADM Hamiltonian for each disconnected piece of the global boundary.

As pointed out in Ch.~\ref{ch:crossedProduct} and \cite{DeVuyst:2024pop,DeVuyst:2024uvd,Fewster:2024pur,AliAhmad:2024wja}, the observer and boundary clocks constitute quantum reference frames (QRFs) for the modular flow; in particular, the crossed product algebra is generated by the relational observables describing the boost evolution of the 
regional degrees of freedom relative to a clock QRF and the reorientation transformations of that QRF \cite{DeVuyst:2024pop,DeVuyst:2024uvd}. In an effort to go beyond the idea of explicitly introducing observers with clocks, \cite{Chen:2024rpx,Kudler-Flam:2024psh} instead extracted suitable clock degrees of freedom from an inflaton field. 
However, also these are  dynamical reference frames in the classical theory \cite{Goeller:2022rsx,Carrozza:2022xut} and QRFs in the quantum case. Thus, the regional QFT degrees of freedom in perturbative quantum gravity have a well-defined renormalised\footnote{\label{footnote: renormalised entropy}We say \textit{renormalised} entropy because for the relevant type II von Neuman algebras, the entropies are defined up to a state-independent additive constant.  Said another way, these algebras have well-defined entropy differences.  
In the case of type $\rm{II}_1$ factors, there is a maximum entropy state that is conventionally set to have entropy of zero (all other entropies then being negative), while for type $\rm{II}_\infty$ factors there is no maximal entropy state.  
Type $\rm{I}$ factors, such as those familiar from finite dimensional quantum mechanics, are further set apart by also having minimal entropy states.  For information on von Neumann algebras and type classifications we refer the reader to \cite{WittenRevModPhys.90.045003,Sorce:2023fdx,Takesaki1979,Witten:2021unn} and App.~\ref{app:vonNeumann}.} entropy when described relative to a (modular gauge flow associated) QRF, but not otherwise.

Most works on the modular crossed product in gravity demonstrate that \emph{if} one imposes boost constraints of the schematic form \eqref{lin:2clockconstraint} then one finds a type reduction in the regional von Neumann algebras.
What, in our opinion, has been somewhat lacking in the literature is an explicit justification for why one should impose such constraints on the perturbative quantum gravity theory (with  exceptions \cite{Jensen:2023yxy,Kudler-Flam:2023qfl,Kaplan:2024xyk} that we comment on below). Of course, CLPW note, for instance, that isometries are gauge in spatially closed universes,
\footnote{Sometime this distinction is given to spatially \textit{compact} universes rather than spatially \textit{closed} universes with the understanding that spacetimes with physical boundaries are excluded by fiat.  The relevant criterion is then whether or not spatial slices have an asymptotic boundary, which occurs only in the noncompact case.} so that one must impose their generators as constraints \cite{Chandrasekaran:2022cip}. 
But there are still subtleties to address. The reason, as we shall see, is that these constraints \eqref{lin:2clockconstraint} can \emph{not} be realised as linearised gauge constraints in the linearised theory in which we are ultimately interested in the strict $\GN\to0$ limit: the bulk contribution of linearised constraints associated with Killing fields vanishes \emph{identically}. Instead, they turn out to be second-order constraints. 
Consequently, it must be clarified why
\begin{itemize}
    \item[(a)] one should impose second-order constraints when exploring the linearised theory, 
    \item[(b)] it is legitimate to consider only a single (or finitely many) second-order constraint(s) as in Eq.~\eqref{lin:2clockconstraint} while the diffeomorphism gauge group of gravity is infinite-dimensional, and
    \item[(c)] one should impose such constraints in spacetimes with boundaries where isometries are typically not gauge.
\end{itemize}
Given the physical significance of the observation by CLPW  in \cite{Chandrasekaran:2022cip}, it appears to be of some importance to clarify how one should understand the crossed product-generating constraints from the point of view of perturbation theory. This chapter is our attempt to provide such an explanation.  

Exact solutions in general relativity are hard to come by, so one typically expands around exact symmetric solutions, as these are analytically the most tractable. Ironically, it turns out that perturbation theory is not well-defined without further ado for exactly these physically relevant cases. 
This challenge is known as linearisation  (in)stabilities in general relativity \cite{fischer1980structure,Arms:1982ea,Marsden_lectures,Arms:1986vk,Deser:1973zza,Moncrief1,Moncrief:1976un,Arms1,Arms:1979au,Moncrief:1978te,Moncrief:1979bg,Saraykar:1981qm,Saraykar2,Deser:1973zzb,choquet1979maximal,Khavkine:2013iei,Altas:2019qcv} and provides the bulk of the clarification.

As we shall see, in spatially closed spacetimes with Killing horizons (such as the de Sitter case of \cite{Chandrasekaran:2022cip}), there exists an essentially unambiguous justification for (a) and (b). More precisely, in spatially closed spacetimes with Killing symmetries a linearised classical solution can be integrated to an exact one \emph{if and only if} all the second-order Killing symmetry gauge generators, called \emph{Taub charges} \cite{Taub1,taub2011variational,Taub2},  are imposed to vanish, such as in Eq.~\eqref{lin:2clockconstraint}. If a linearised solution does not satisfy these constraints, it is spurious and thereby unphysical, rendering the perturbative expansion inconsistent. The results are conical singularities in the space of exact solutions to general relativity, see Fig.~\ref{Figure: linearisation  instability singularities}: linearised solutions not obeying the Taub charge constraints correspond to vectors at a background solution that are not tangential to the space of solutions. Crucially, there is thus only a \emph{finite number} of second-order constraints that must be imposed to avoid inconsistencies, one for each independent Killing field, and one can safely ignore all other high-order diffeomorphism constraints as $\GN\to0$.

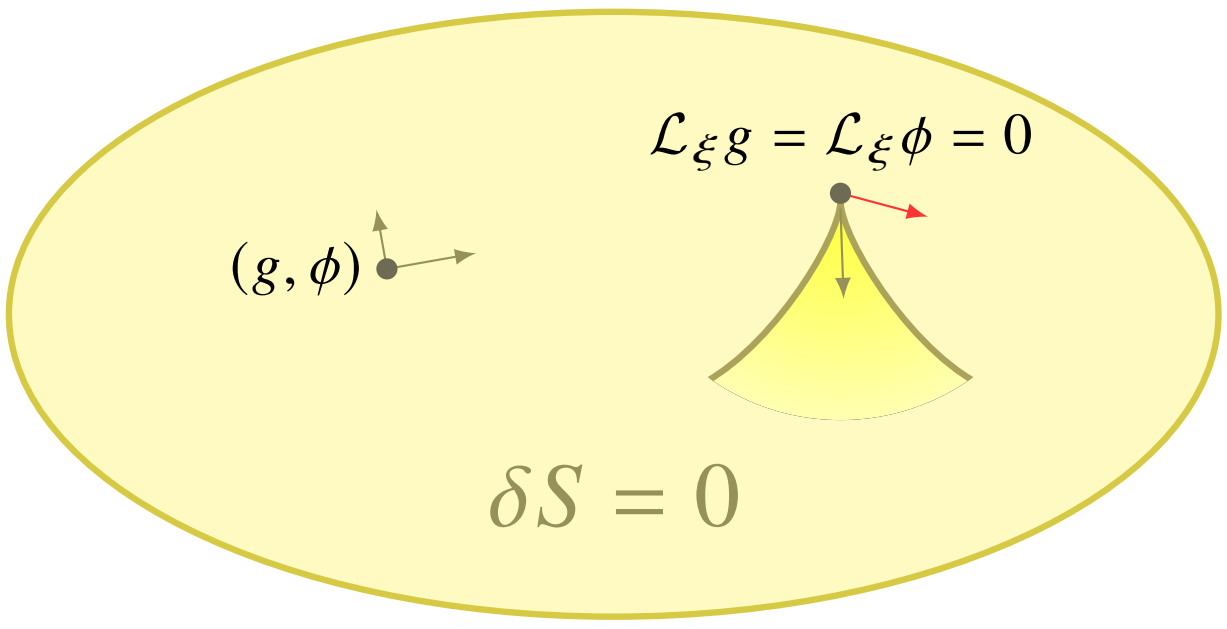
\begin{figure}
    \centering
    \begin{tikzpicture}
        \draw[yellow!80!black,very thick,fill=yellow!30] (0.5,0.5) ellipse (4 and 2);
        \begin{scope}
            \clip (1,0) .. controls (1.5,0.2) and (2,1) .. (2,1.25) -- (2,1.3) -- (2,1.25)
            .. controls (2,1) and (2.5,0.2) .. (3,0) -- (2,-1);
            \fill[inner color=yellow!80, outer color=yellow!30] (2,1.3) circle (1.5);
        \end{scope}
        \begin{scope}
            \clip (2,1.3) circle (1.5);
            \draw[very thick,yellow!60!black] (1,0) .. controls (1.5,0.2) and (2,1) .. (2,1.25) -- (2,1.3) -- (2,1.25)
            .. controls (2,1) and (2.5,0.2) .. (3,0);
        \end{scope}
        \draw[yellow!50!black,shift={(2,1.2)},rotate=-88,-latex] (0,0) -- (0.6,0);
        \draw[red!80!white,shift={(2,1.3)},rotate=-15,-latex] (0,0) -- (0.6,0);
        \fill[yellow!30!black] (2,1.3) circle (0.07) node[black,above] {\small$\lie_\xi g = \lie_\xi \phi = 0$};
        
        \draw[yellow!50!black,shift={(-1,0.8)},rotate=10,-latex] (0,0) -- (0.6,0);
        \draw[yellow!50!black,shift={(-1,0.8)},rotate=100,-latex] (0,0) -- (0.4,0);
        \fill[yellow!30!black] (-1,0.8) circle (0.07) node[black,left] {\small$(g,\phi)$};
        \node[yellow!50!black] at (0.5,-0.7) {\Large$\delta S = 0$};
    \end{tikzpicture}
    \caption[Space of solutions to the Einstein equations on spatially closed spacetimes]{Depicted is the space of solutions to the Einstein equations on spatially closed spacetimes. Away from configurations with Killing symmetries, this space has the structure of a smooth (but infinite-dimensional) manifold. However, it is singular near configurations with Killing symmetries due to linearisation  instabilities. These give extra constraints on linearised perturbations, making certain perturbations spurious/unphysical (such as the vector shown in red), and hence reducing the dimension of the solution tangent space around such symmetric configurations. The overall space of solutions may thus be understood as stratified with cusp-like conical singularities at the symmetric configurations as shown.}
    \label{Figure: linearisation  instability singularities}
\end{figure}

These are rigorous classical results. While we cannot make an equally strong statement in the quantum theory for lack of an exact non-perturbative theory to which we can relate the perturbative expansion, there are strong arguments for the necessity and sufficiency of imposing the corresponding quantum Killing generators also as constraints in the quantum theory to avoid inconsistent solutions \cite{Moncrief:1978te,Moncrief:1979bg,Higuchi:1991tk,Higuchi:1991tm,Losic:2006ht}. Notably, these arguments already led Moncrief to suggest in \cite{Moncrief:1978te,Moncrief:1979bg} that one should include internalised observers to address thermodynamical questions in de Sitter space. The gravitational crossed product algebras and ensuing entropy discussions can be viewed as a realisation of this idea.

One might still wonder why it then suffices to consider only the boost Hamiltonian in Eq.~\eqref{lin:2clockconstraint} to discuss intrinsically regulated regional entanglement entropies. The answer is that the presence of the clocks breaks the isometry group down to one of the form $\mathbb{R}\times G$, where $\mathbb{R}$ denotes the boost time translations and $G$ is some compact Lie group depending on the spacetime \cite{Chandrasekaran:2022cip,Chen:2024rpx}. One could include QRFs also for the extra $G$-factor \cite{delaHamette:2021oex} in order to ensure invariance under all Taub charge constraints. However, owing to the direct product structure and the compactness of $G$, this will not influence the von Neumann type conversion \cite{Fewster:2024pur,AliAhmad:2024eun,Klinger:2026tws}.

We will also see that the case of spacetimes with an asymptotic boundary or without Killing symmetries is different:  no instabilities arise \cite{Deser:1973zzb,choquet1979maximal,fischer1980structure,Arms:1982ea} and the justification for imposing the second-order constraint in Eq.~\eqref{lin:2clockconstraint} on the linearised theory has to be sought elsewhere.\footnote{Here we are restricting the discussion to spatially connected spacetimes. In spacetimes with multiple connected components, there will be separate linearisation  instabilities in each spatially closed component with Killing symmetries.} In a partial response to (c), they are the bulk gauge constraint contribution to the Hamiltonian associated with the boost field but not needed for consistency of the linearised theory. Of course, there is nothing stopping one from imposing these constraints if one wishes to go to higher order. However, one must now be careful not to open Pandora's box (b): why Eq.~\eqref{lin:2clockconstraint} but not any of the infinitely many other second-order constraints? As we will argue, it depends on whether or not one is interested also in a limited number of certain second-order degrees of freedom. But overall, this case  stands on arguably weaker grounds as far as the $\GN\to0$ limit is concerned.

To be sure, it was previously noted in \cite{Jensen:2023yxy,Kaplan:2024xyk} that the crossed product-generating boost constraints of CLPW \cite{Chandrasekaran:2022cip} can be understood in terms of linearisation  instabilities. The second-order nature was also explicitly emphasised on more general grounds in \cite{Jensen:2023yxy} and for black hole spacetimes in~\cite{Kudler-Flam:2023qfl} (though no connection with linearisation  instabilities was made). However, the matter as regards (a--c) has in our view not been sufficiently settled. Therefore, we revisit this discussion and provide a more explicit and comprehensive connection of gravitational crossed product algebras with the study of linearisation  (in)stabilities, in the hope to bring some clarity about the status of justification of the relevant constraints under various conditions. This will further lead us to revisit the case of general subregions in spacetimes without isometries \cite{Jensen:2023yxy} with perhaps a slightly different point of view.  Our discussion will also be more general, as it encompasses not only general relativity but arbitrary generally-covariant theories, thus also arbitrary matter content, and backgrounds with or without matter. All of these lead to boost constraints of the form Eq.~\eqref{lin:2clockconstraint}. 

Our work also offers novelties for the study of linearisation  (in)stabilities. While the bulk of the original literature is formulated in a canonical ADM language and focused on vacuum general relativity \cite{fischer1980structure,Arms:1982ea,Marsden_lectures,Deser:1973zza,Moncrief1,Moncrief:1976un,Deser:1973zzb,choquet1979maximal}, or general relativity with specific matter content such as Maxwell \cite{Arms1}, scalar \cite{Saraykar:1981qm,Saraykar2}, or Yang-Mills fields \cite{Arms:1979au,Arms:1982ea,Altas:2021htf}, our main construction will instead be based on the modern language of the covariant phase space \cite{Kijowski:1973gi,Kijowski:1976ze} and cover arbitrary gauge-covariant theories with  generally-covariant theories as a special case. Linearisation instabilities arise generically in any gauge-covariant theory with non-linear equations of motion on spatially closed spacetimes. Besides illustrating our results in general relativity with various matter content, we will also exemplify them in pure Yang-Mills and Chern-Simons theories, showing moreover that no instabilities arise in their special Abelian incarnations: Maxwell and Abelian Chern-Simons theory, both of which have linear equations of motion. Covariant frameworks for exploring linearisation  instabilities in more generality have appeared before in \cite{Arms:1986vk} and \cite{Khavkine:2013iei}, however, neither invoking covariant phase space language. As far as we are aware, our work appears to be the first to explore the subject of linearisation  (in)stabilities systematically with the powerful covariant phase space tools. 

Instabilities in general gravity theories have begun to be explored in \cite{Altas:2017fcp,Altas:2018dci} and our results  provide a comprehensive framework for this. Crossed products also arise in lower-dimensional gravity models such as Jackiw-Teitelboim (JT) gravity \cite{Penington:2023dql,Kolchmeyer:2023gwa}. In line with our discussion, the existence of singularities in the space of solutions of JT gravity on circular Cauchy slices has recently been established in \cite{Alonso-Monsalve:2024oii} using the covariant phase space (but no connection with linearisation  instabilities was made).

One point to stress is that the price to pay for the generality of our results is a certain formality. This is the standard level of formality in general covariant phase space discussions and means that we will not delve into such details as proving (non-)existence results for solutions of certain partial differential equations arising from the field equations. This, however, would be necessary in order to rigorously establish the occurrence or absence of an instability. The prime reason for the limited scope of the original canonical literature on linearisation  (in)stabilities \cite{fischer1980structure,Arms:1982ea,Marsden_lectures,Arms:1986vk,Deser:1973zza,Moncrief1,Moncrief:1976un,Arms1,Arms:1979au,Moncrief:1978te,Moncrief:1979bg,Saraykar:1981qm,Saraykar2,Deser:1973zzb,choquet1979maximal} is that these works proved such existence results, which depend on the details of the field equations at hand. These older results are thus stronger in the latter sense, while our results elucidate the universal structure behind linearisation  (in)stabilities, showing in particular how one can overcome theory-specific arguments in a unifying manner. 

The rest of this chapter is organised as follows: we begin with a somewhat more traditional and explicit exposition of linearisation (in)stabilities in perturbative general relativity with matter on a vacuum background in \textbf{Sect.~\ref{sec:gravitonsandmatter}}; this part does not invoke the covariant phase space. 

In \textbf{Sect.~\ref{ssec_modflow}}, we connect this discussion with modular crossed products. 

In \textbf{Sect.~\ref{sec_matter}}, we briefly explain what changes when matter is included in the background and which challenges arise to generalising certain arguments to that case. 

In \textbf{Sect.~\ref{sec: Constraints in the covariant phase space}}, we  exhibit our general covariant phase space analysis of linearisation  (in)stabilities in arbitrary gauge-covariant theories. In this section, we also illustrate the results in general relativity  (minimally and non-minimally) coupled to various sources of matter, comment briefly on higher curvature theories and discuss connections with modular flow. 

The gauge theory examples are discussed in \textbf{Sect.~\ref{sec: gauge theory examples}}, and in \textbf{Sect.~\ref{sec_generalregions}} we comment on the case of general subregions in gravity, before concluding in \textbf{Sect.~\ref{sec_conc}}. 

For better legibility, we have moved some details into App.~\ref{app:linearisation}.

\section{Gravitons and matter on a matter-free background}
\label{sec:gravitonsandmatter}

We begin by exploring gravitons and matter on a vacuum background. To this end, we consider Einstein gravity (minimally or non-minimally) coupled to matter governed by the action 
\begin{equation}\label{fullaction}
    S[g,\phi]=\frac{2}{\kappa^2}\int_\mathcal{M}\epsilon(R-2\Lambda)+S_M[g,\phi]+S_\partial[q,\phi_\partial]\,,
\end{equation}
where $\kappa=\sqrt{32\pi \GN}$ and $\GN$ is Newton's constant. In our discussion, the Einstein-Hilbert term could, in fact, be replaced with a general gravity action (e.g., see \cite{Altas:2017fcp,Altas:2018dci}), but for definiteness we restrict to Einstein gravity and $D+1=4$ dimensions. Here, $S_M$ is the matter action (later to include the clock QRFs), where in standard covariant phase space convention $\phi$ is a collective label for all matter degrees of freedom and  $S_\partial$ is a suitable boundary term that is typically of order $O(\kappa^{-2})$ (e.g.\ the Gibbons-Hawking-York term), where $q$ is the induced boundary metric and $\phi_\partial$ the pullback of the matter fields to the boundary. For the moment, we will consider the matter non-perturbatively\footnote{By this we mean non-perturbative in the matter sector, in the sense that the matter equations of motion can be fully non-linear on a fixed background. To the order at which we work they do not couple to the graviton.  If one were to go to higher order, the matter field would also receive corrections through their coupling to the graviton field.} and, as usual, of order $O(\kappa^0)$, so that $S_M$ is taken to be \emph{a priori} devoid of $\kappa$ and thus of order $O(\kappa^0)$ too.

Let us now investigate the expansion (going back to at least \cite{Taub1})
\begin{equation}
    g_{\mu \nu}=g_{\mu \nu}^0+\kappa h_{\mu \nu}+\frac{1}{2}\kappa^2 k_{\mu \nu}+O(\kappa^3)
\end{equation} 
of the metric around some exact vacuum background solution $g_{\mu \nu}^0$; $\kappa$ is our formal expansion parameter, while the symmetric tensor $h_{\mu \nu}$ denotes the graviton field and $k_{\mu \nu}$ is the symmetric second-order metric perturbation. Formally, we can think of $h_{\mu \nu},k_{\mu \nu}$ as the first and second derivative along some curve $g_{\mu \nu}(\kappa)$ in field space (not yet necessarily tangential to the space of solutions), i.e.\ $h_{\mu \nu}=\frac{\dd{g_{\mu \nu}}}{\dd{\kappa}}\big|_{\kappa=0}$ and $k_{\mu \nu}=\frac{\dd^2{g_{\mu \nu}}}{\dd{\kappa}^2}\big|_{\kappa=0}$. Including $k_{\mu \nu}$ will become important later.

\subsection{Expanding the Einstein equations}

Next, we expand the Einstein equations up to second order around the background, as this will give rise to the constraints. We will not explicitly discuss the matter equations of motion. Writing $E_{\mu \nu}=\frac{4}{\kappa^2}G_{\mu \nu}-T_{\mu \nu}$, where $G_{\mu \nu}$ is the Einstein tensor (including any cosmological constant) and $T_{\mu \nu}$ the $O(\kappa^0)$ matter stress-energy tensor (though $E_{\mu \nu}$ could in fact also be the gravity equations of motion of a general gravity theory \cite{Altas:2017fcp,Altas:2018dci}), we can expand schematically
\begin{equation}
    E_{\mu \nu}[g;\phi]=\frac{1}{\kappa^2}E^{(0)}_{\mu \nu}[g_0]+\frac{1}{\kappa}E^{(1)}_{\mu \nu}[g_0;h]+E_{\mu \nu}^{(2)}[g_0;h;k;\phi]+O(\kappa)\approx 0\,,
\end{equation}
where $\approx$ denotes on-shell equality and 
\begin{equation}\label{eoms}
\begin{aligned}
    E_{\mu \nu}^{(0)}[g_0]&=4G_{\mu \nu}^{(0)}=4G_{\mu \nu}[g_0]\,,\\
    E_{\mu \nu}^{(1)}[g_0;h]&=4G^{(1)}_{\mu \nu}(h)\,,\\
    E_{\mu \nu}^{(2)}[g_0;h;k;\phi]&=2G^{(1)}_{\mu \nu}(k)-T^{(0)}_{\mu \nu}+2G_{\mu \nu}^{(2)}(h,h)\\
    &=2G^{(1)}_{\mu \nu}(k)-T_{\mu \nu}[g_0;\phi]+2G_{\mu \nu}^{(2)}(h,h)\,,
\end{aligned}
\end{equation}
and 
\begin{equation}\label{Einsteintensor}
\begin{aligned}
    G_{\mu \nu}[g]&=G_{\mu \nu}^{(0)}+\kappa G^{(1)}_{\mu \nu}(h)+\frac{1}{2}\kappa^2\left(G_{\mu \nu}^{(2)}(h,h)+G^{(1)}_{\mu \nu}(k)\right)+O(\kappa^3)\\
    T_{\mu \nu}[g;\phi]&=T^{(0)}_{\mu \nu}+\kappa T^{(1)}_{\mu \nu}(h)+O(\kappa^2)
\end{aligned}
\end{equation}
are the $\kappa$-expansions of the Einstein and stress-energy tensors. As regards the notation: when we write square brackets, $A[g;\phi;\ldots]$, we mean that $A$ is a functional of the fields $g,\phi,\ldots$; when we write round brackets, $A^{(i)}(h),A^{(i)}(h,h)$, we mean that $A^{(i)}$ is a multilinear object in its arguments $h_{\mu \nu}$; in this latter notation, we leave the functional dependence on background metric and matter (which here is $O(\kappa^0)$) implicit. For example, $G^{(2)}_{\mu \nu}(h,h)$ is quadratic in the gravitation field $h_{\mu \nu}$ and $G^{(2)}_{\mu \nu}$ should be read as a matrix operator on the space of  metric perturbation variables. It will become important that the vector operator $G^{(1)}_{\mu \nu}$ (see \cite[Sect.\ 1]{fischer1980structure} for an explicit expression) in the linearised $\kappa G^{(1)}_{\mu \nu}(h)$ and quadratic $\kappa^2 G^{(1)}_{\mu \nu}(k)$ expansion terms of the Einstein tensor are identical.

The equations of motion are then solved order by order, $E^{(i)}_{\mu \nu}=0$. For our discussion, it will become central whether or not, given $g^0,h$ solving the two lowest-order equations, $E^{(2)}_{\mu \nu}=0$ and the matter equations of motion can be solved for $k_{\mu \nu}$ and $\phi$ (given possibly some suitable gauge fixing).

\subsection{Expanding the action}

Let us for the moment focus exclusively on the linearised theory. 
Its equations of motion, $E^{(1)}_{\mu \nu}=0$, are obtained by expanding the action in Eq.~\eqref{fullaction} to second order in $h_{\mu \nu}$ (and first order in $k_{\mu \nu}$) around the background solution and keeping only the lowest non-trivial order in $\kappa$. As $S_M[g,\phi]=O(\kappa^0)$, 
this means expanding $S[g^0+\kappa h+\kappa^2 k,\phi]$ up to order $O(\kappa^0)$, yielding (e.g.\ see \cite{Christensen:1979iy})\footnote{The $O(\kappa^{-1})$ term vanishes on account of the (vacuum with cosmological constant) background equations of motion $E^{(0)}[g_0]=0$ and we have dropped the constant $O(\kappa^{-2})$ background term. Furthermore, the term linear in the second-order metric perturbation $k_{\mu \nu}$ also drops out on account of the background equations of motion.}
\begin{equation}
    \label{expaction}
    \begin{split}
        S[h,\phi]&= 2\int_\mathcal{M}\epsilon^0\left[\frac{1}{4}\tilde h^{\mu \nu}\left(-g^0_{\mu \rho}g^0_{\sigma \nu}(\nabla^0)^\alpha\nabla_\alpha^0+2R^0_{\mu \rho}g^0_{\sigma \nu}-2R^0_{\mu \rho \nu \sigma}\right)h^{\rho \sigma}\right. \\
        &\left.-\frac{1}{2}(\nabla^0)^\rho\tilde h_{\rho \mu}(\nabla^0)^\sigma\tilde h_\sigma{}^\mu 
        -\tilde h^{\mu \rho}\left(R^0_{\rho \sigma}-\frac{1}{4}g^0_{\rho \sigma}R^0\right)h^\sigma{}_\mu-\frac{1}{2}\Lambda\tilde h^{\mu \nu}h_{\mu \nu}\right] \\
        &+S_M[g^0,\phi]+\tilde S_\partial[q^0,\delta q,\phi_\partial]+O(\kappa)\,,
    \end{split}
\end{equation}
where quantities equipped with a ${}^0$ superscript refer to the background (e.g., $\epsilon^0$ is the background volume form),
\begin{equation}
    \tilde h_{\mu \nu}=h_{\mu \nu}-\frac{1}{2}g^0_{\mu \nu}h
\end{equation}
is the usual trace-reversed graviton field, $h=(g^0)^{\mu \nu}h_{\mu \nu}$ is the trace of $h_{\mu \nu}$, and $\tilde S_\partial$ is the second-order expansion around the $q^0$ background with $\delta q$ the boundary fluctuation of the metric; this term too is of order $O(\kappa^0)$ and depends on the boundary conditions. Altogether, this corresponds to a theory of uncoupled fields $h,\phi$ propagating on the background spacetime $(\mathcal M,g^0)$.

\subsection{Diffeomorphisms, isometries and constraints}

Under infinitesimal diffeomorphisms, generated by a vector field $\kappa\xi$, we have the field variations
\begin{equation}
    \delta_{\kappa\xi}g_{\mu \nu}=\kappa\mathcal L_\xi g^0_{\mu \nu}+\kappa^2\mathcal L_\xi h_{\mu \nu}+O(\kappa^3)\quad \Rightarrow \quad \delta_{\kappa\xi}h_{\mu \nu}=\nabla^0_\mu\xi_\nu+\nabla^0_\nu\xi_\mu+\kappa\mathcal L_\xi h_{\mu \nu}+O(\kappa^2)\,,\label{variation}
\end{equation}
where indices are raised and lowered with the background metric $g^0$ and
\begin{equation}\label{variation2}
\delta_{\kappa\xi}\phi=\kappa\mathcal{L}_\xi\phi\,.
\end{equation}
In other words, at the $\kappa$-order of the expanded action in Eq.~\eqref{expaction}, only the graviton field $h_{\mu \nu}$ transforms non-trivially under infinitesimal diffeomorphisms, $\delta_{\kappa\xi}h_{\mu \nu}=\nabla^0_\mu\xi_\nu+\nabla^0_\nu\xi_\mu+O(\kappa)$. It can be checked that, for compactly supported $\xi$ with vanishing support on the boundary $\partial\mathcal M$, the action Eq.~\eqref{expaction} is invariant and a covariant phase space analysis (e.g., see \cite{Hollands:2012sf,Donnelly:2016rvo} for the asymptotically flat case) reveals that such field variations amount to degenerate directions of the presymplectic form in field space, leading to the linearised gauge constraint currents
\begin{equation}\label{lincon}
    C_{\kappa\xi}=4G_{\mu \nu}^{(1)}(h)\,\xi^\mu(\epsilon^0)^\nu+O(\kappa)\,.
\end{equation}
Here, $(\epsilon^0)_\nu=\partial_\nu\sins\epsilon^0$ is the contraction of the background volume form with a coordinate basis vector. This expression agrees with the linear term of the full theory constraint associated with $\kappa\xi$ in a $\kappa$-expansion, see Sect.~\ref{sec: Constraints in the covariant phase space} and \cite{Jensen:2023yxy}. While matter is already diffeomorphism-invariant at leading order in $\kappa$, one can construct the physical graviton observables using standard methods, such as extracting the transverse-traceless modes.

The gauge constraints of the linearised theory thus depend linearly on the graviton field and not at all on the matter (incl.\ clock QRFs). As such, they cannot correspond to the desired constraints of the form Eq.~\eqref{lin:2clockconstraint}.

In particular, note that if $\xi$ is a compactly supported Killing vector of the background metric $g^0$, then the constraint \begin{equation}\label{vanish}
    C[\kappa\xi]=\int_\Sigma C_{\kappa\xi}=0+O(\kappa)
\end{equation}
vanishes identically (i.e.\ even off-shell) at the order under consideration \cite{fischer1980structure}.  This is because $\xi$ (if compactly supported) is a gauge symmetry of the background spacetime and consistent with Eq.~\eqref{variation} which entails that in this case $\delta_{\kappa\xi}h_{\mu \nu}=0+O(\kappa)$. For compactly supported Killing fields, the first non-trivial constraints are guaranteed to arise at second order \cite{fischer1980structure,Arms:1982ea}; these can be viewed as the first non-trivial order of the constraint $C[\xi]$ as opposed to $C[\kappa\xi]$ and such rescaled constraints are legitimate for Killing fields given that they leave the background invariant. We paraphrase the proof of Eq.~\eqref{vanish}, which is crucial in the study of linearisation  instabilities, in App.~\ref{app_isolin}; it is instructive for understanding why this method of proof is difficult to extend to non-trivial matter backgrounds and generalised gravity theories. As we will see in Sect.~\ref{sec: Constraints in the covariant phase space}, these difficulties can be easily overcome with a general covariant phase space analysis. 

Compatible with this result, it is shown in \cite{Abbott:1981ff,Altas:2019qcv} that for (not necessarily compactly supported) Killing fields, the integrand $C_{\kappa\xi}$ is essentially a total divergence, on-shell of the background equations of motion $E^{(0)}[g_0]=0$ (but off-shell of $E^{(1)}[g_0;h]=0$): 
\begin{equation}\label{totald}
    \xi^\mu G^{(1)}_{\mu \nu}(h)=(\nabla^{(0)})^\mu F_{\mu \nu}(h)\,,
\end{equation}
where 
\begin{equation}\label{Feq}
    F_{\mu \nu}(h)=\xi^\rho(\nabla^{(0)})^\sigma K_{\nu \mu \rho \sigma}(h)-K_{\nu \sigma \rho \mu}(h)(\nabla^{(0)})^\sigma\xi^\rho
\end{equation}
with
\begin{equation}
    K_{\nu \mu \rho \sigma}=\frac{1}{2}\left(g^0_{\mu \rho}\tilde h_{\nu \sigma}+g^0_{\nu \sigma}\tilde{h}_{\mu \rho}-g^0_{\mu \sigma}\tilde{h}_{\nu \rho}-g^0_{\nu \rho}\tilde{h}_{\mu \sigma}\right)\,,
\end{equation}
so that, crucially, $F_{\mu \nu}=-F_{\nu \mu}$ is antisymmetric. This means that\footnote{For the pullback $(\epsilon^0)_\nu(\nabla^{(0)})_\mu F^{\mu \nu}\big|_\Sigma$ we can always choose the coordinate system such that $\partial_0$ is normal and $\partial_i$ tangential to $\Sigma$. Then, by antisymmetry, $(\epsilon^0)_\nu(\nabla^{(0)})_\mu F^{\mu \nu}\big|_\Sigma=(\epsilon^0)_0(\nabla^{(0)})_iF^{i0}\big|_\Sigma$ is a total spatial derivative associated with the induced metric, so that Stokes' theorem applies. The integral is coordinate independent, however.}
\begin{equation}\label{boundaryterm}
C[\kappa\xi]=\int_\Sigma C_{\kappa\xi}=4\int_\Sigma(\epsilon^0)_\nu(\nabla^{(0)})_\mu F^{\mu \nu}+O(\kappa)=4\int_{\partial\Sigma} (\epsilon^0)^{\mu \nu}F_{\mu \nu}(h)+O(\kappa)
\end{equation}
is a pure boundary term at the order under consideration, where $(\epsilon^0)_{\mu \nu}=\partial_\mu\sins\partial_\nu\sins \epsilon^0$. The leading boundary term is the first-order contribution to the usual ADM charges.  For example, for a flat background $g^0=\eta$ with $\Lambda=0$ and flat coordinates, one obtains the ADM energy for a timelike Killing field normal to $\Sigma$,
\begin{equation}
\int_{\partial\Sigma} (\epsilon^0)^{\mu \nu}F_{\mu \nu}(h)=\int_{\partial\Sigma}\epsilon_{\partial\Sigma}n_i(\partial_j h_{ij}-\partial_i h)\,,
\end{equation}
where $n_i$ is the unit normal to $\partial\Sigma$ \cite{Abbott:1981ff}. Similarly, one obtains the other Poincar\'e generators and in (A)dS backgrounds the corresponding Killing symmetry generators from Eq.~\eqref{boundaryterm}.\footnote{In de Sitter one may choose a flat slicing and integrate over a partial Cauchy slice inside the cosmological horizon \cite{Abbott:1981ff}.}

In particular, if the spacetime is spatially  closed this constraint $C[\kappa\xi]$ vanishes identically at this order, Eq.~\eqref{vanish}. It is perhaps worthwhile to stress that this result is distinct from the statement that the Hamiltonian in generally-covariant theories is \emph{on-shell} a pure boundary term that does not vanish. Indeed,  if $\xi$ is timelike, Eq.~\eqref{boundaryterm}, which is an identity \emph{off-shell} of the (linearised) equations of motion, says that the corresponding Hamiltonian \emph{constraint} is a pure boundary term that thus has to vanish on-shell. Where terms of the form Eq.~\eqref{totald} appear within higher-order constraints (evaluated on higher-order metric perturbations, e.g.\ as in Eq.~\eqref{2ndorder}) they correspond to order-by-order contributions to the ADM charge(s). The relation of the two statements will become clearer in our covariant phase space discussion in Sect.~\ref{sec: Constraints in the covariant phase space}.

The observation in Eq.~\eqref{totald} is gleaned from an explicit expansion of the Einstein tensor, rendering this line of argument tedious to generalise to include matter backgrounds or more general gravity theories. Instead, we will directly extend the identity \eqref{boundaryterm} to arbitrary generally-covariant theories (and matter gauge theories) in Sect.~\ref{sec: Constraints in the covariant phase space} using simple arguments invoking the powerful covariant phase space language.

This result already suggests that the static patch boost constraint of CLPW for de Sitter must be a second-order constraint, in line with the fact that Hamiltonians are usually at least quadratic in the variables they describe. However, how does one justify this constraint on the linear graviton theory, given that such higher-order gauge constraints do \emph{not} arise from the quadratic (in $h_{\mu \nu}$) action \eqref{expaction} and to obtain them one would have to expand the action to higher order in $\kappa$? In particular, imposing them at the order at which we are working would be tantamount to considering the Killing vector field $\xi$ (as opposed to its infinitesimal version $\kappa\xi$ above). By eqs.\ \eqref{variation} and~\eqref{variation2} these result in the field variations
$\delta_\xi h_{\mu \nu}=\mathcal L_\xi h_{\mu \nu}$ and $\delta_\xi\phi=\mathcal L_\xi \phi$, which typically leave the action \eqref{expaction} invariant but do not correspond to degenerate directions of the presymplectic form. They would thus rather correspond to \emph{physical} transformations 
if we took the theory defined by \eqref{expaction} at face value. For example, suppose $(\mathcal{M},g^0=\eta)$ is Minkowski space, so that the action in Eq.~\eqref{expaction} describes fields propagating on a standard Minkowski background for which Poincar\'e symmetries are not gauge symmetries. While these are not compactly supported, the same conclusion applies to a  field theory of a non-interacting $h$ and $\phi$ on a de Sitter background, where isometries are compactly supported.

\subsection{Linearisation (in)stabilities}

The justification for imposing isometry constraints on the linearised theory comes from considering the conditions under which its solutions approximate those of the untruncated theory.
Since the integral $C[\kappa\xi]$ is a boundary term even off-shell of $E^{(1)}_{\mu \nu}=0$ for Killing fields, this will also be true if we replace $h_{\mu \nu}$ in Eq.~\eqref{boundaryterm} with the second-order variable $k_{\mu \nu}$, which too is symmetric. Regarding our hierarchy of equations of motion in Eq.~\eqref{eoms}, this entails for 
Killing fields
\begin{equation}\label{2ndorder}
E^{(2)}_{\mu \nu}\approx0\quad\Rightarrow\quad \int_\Sigma\left(-2G^{(2)}_{\mu \nu}(h,h)+T_{\mu \nu}^{(0)}\right)\xi^\mu(\epsilon^0)^\nu\approx 2\int_{\partial\Sigma}(\epsilon^0)^{\mu \nu}F_{\mu \nu}(k)+O(\kappa)\,.
\end{equation}
The bulk integrals on the left-hand side are called \emph{Taub charges} \cite{taub2011variational,Taub1,Taub2} and there is one for each independent Killing field. 

On-shell of the equations of motion following from Eq.~\eqref{expaction} (i.e.\ the linearised gravity equations of motion $E^{(1)}_{\mu \nu}\approx0$ and the matter equations of motion), the charge current is divergence-free
\begin{equation}\label{divfreecur}
(\nabla^{(0)})^\mu\left(2G^{(2)}_{\mu \nu}(h,h)-T_{\mu \nu}^{(0)}\right)\xi^\nu=0\,.
\end{equation}
This is clear for the matter stress-energy, and for the second-order Einstein tensor this follows from an expansion of the Einstein equations \cite{Abbott:1981ff,Wald:1984rg}. Regarding gauge invariance of the Taub charges under linearised diffeomorphisms, it is clear from Eq.~\eqref{variation2} that the matter contribution is invariant. For the graviton contribution, this is more subtle because $G^{(2)}_{\mu \nu}(h,h)$, unlike its linear-order (on-shell) counterpart $G^{(1)}_{\mu \nu}(h)$, is not invariant \cite{Wald:1984rg}. However, it can be shown that its contraction with a Killing field is invariant up to a boundary term \cite[App.~B]{Altas:2019qcv}:
\begin{equation}
\xi^\mu\delta_{\kappa\zeta}G^{(2)}_{\mu \nu}(h,h)=-(\nabla^{(0)})^\mu F_{\mu \nu}(\delta_{\kappa\zeta} h)\,,
\end{equation}
with $F_{\mu \nu}$ given in Eq.~\eqref{Feq} and $\zeta$ an arbitrary spacetime vector field. Thus, the Taub charges are gauge-invariant, i.e.\ invariant under linearised small diffeomorphisms generated by compactly supported $\zeta$. They are, however, not necessarily invariant under large diffeomorphisms.

The second-order on-shell equality Eq.~\eqref{2ndorder} implies distinct repercussions regarding conservation and stability for the cases when there is or is not a boundary of spacetime.

\subsubsection{Instabilities in spatially closed spacetimes with isometries}\label{sssec_instacompact}

In the study of linearisation  stability, one considers the space of solutions to the Einstein equations with some matter content and aims to characterise the conditions under which a perturbative solution at linear order around an exact background solution can be integrated into another nearby exact solution. More precisely, considering the perturbative solution as a vector at the background solution, one examines the precise necessary and sufficient conditions for the linearised solution to be tangential to some curve of exact solutions 
\cite{Deser:1973zza,Moncrief1,Moncrief:1976un,Moncrief:1978te,Moncrief:1979bg,Arms1,Arms:1979au,fischer1980structure,Arms:1982ea,Marsden_lectures,Saraykar:1981qm,Higuchi:1991tk,Higuchi:1991tm,Losic:2006ht}; such perturbative solutions are called `integrable'. This provides a precise definition for what it means for a linearised solution to approximate an exact one. A background solution  is called linearisation  stable if \emph{every} linearised solution around it is integrable.

Let us first consider the case of spatially closed spacetimes, i.e.\ ones with compact Cauchy slices without boundary, before discussing spacetimes with asymptotic structures in the next subsection. In that case, it has been shown that an exact solution $g_0$ in vacuum is linearisation  stable if and only if $g_0$ admits no Killing symmetries \cite{Moncrief1,Moncrief:1976un,fischer1980structure,Arms:1982ea,Marsden_lectures}. The space of solutions of the Einstein equations has a smooth manifold-like structure in a neighborhood of such $g_0$ \cite{fischer1980structure,Arms:1982ea,Marsden_lectures}. When $g_0$ does admit isometries, $g_0$ is linearisation  unstable and a linearised solution $h$ is tangent to the space of solutions if and only if all its corresponding Taub charges vanish \cite{fischer1980structure,Arms:1982ea,Marsden_lectures,Arms:1986vk}. Such isometric solutions correspond to conical singularities in the space of solutions, see figure~\ref{Figure: linearisation  instability singularities} (the term conical refers to the fact that the equations defining these singularities are quadratic). Similar results hold for spacetimes with reasonable matter content, such as Maxwell theory \cite{Arms1}, Yang-Mills theory \cite{Arms:1979au,Arms:1982ea,Altas:2021htf} and some scalar field theories \cite{Saraykar:1981qm,Saraykar2}. These latter results have been established for graviton and matter perturbations around a background that includes matter, unlike in the present section, and we will discuss this case briefly in Sect.~\ref{sec_matter}, presenting some challenges, and then separately in more detail in Sect.~\ref{sec: Constraints in the covariant phase space} at a general covariant phase space level where these challenges are overcome.

Let us provide some intuition for our case of a vacuum background and non-perturbative matter. In the absence of a boundary, Eq.~\eqref{2ndorder} tells us that the Taub charges must vanish on-shell of $E^{(2)}_{\mu \nu}=0$:
\begin{equation}\label{2ndorder3}
\int_\Sigma\left(-2G^{(2)}_{\mu \nu}(h,h)+T_{\mu \nu}^{(0)}\right)\xi^\mu(\epsilon^0)^\nu\approx0+O(\kappa)\,.
\end{equation}
Importantly, the second-order metric perturbation $k_{\mu \nu}$ has dropped out. Eq.~\eqref{divfreecur} implies that the Taub charges are conserved for closed Cauchy slices, but they do not vanish automatically \cite{Arms:1986vk,Moncrief1,Moncrief:1976un,Moncrief:1978te,Moncrief:1979bg,fischer1980structure,Arms:1982ea,Marsden_lectures,Altas:2018dci,Altas:2019qcv}. For a timelike Killing field $\xi$, the corresponding Taub charge records the energy of the graviton and matter fields as measured by an observer with worldline tangential to $\xi$; indeed, $-G_{\mu \nu}^{(2)}$ is usually defined to be the graviton (pseudo) stress-energy tensor \cite{Wald:1984rg}. The modular Hamiltonian in the crossed product constructions will be one such charge. We will come back to this in Sect.~\ref{ssec_modflow}. 

The Taub charges are related to the second-order part and thus first non-vanishing contribution of the diffeomorphism constraints associated with isometries as follows
\begin{equation}\label{2ndorderconstraint}
    C^{(2)}[\kappa\xi]=\int_\Sigma\left(2G^{(2)}_{\mu \nu}(h,h)-T_{\mu \nu}^{(0)}+2hG^{(1)}_{\mu \nu}(h)\right)\xi^\mu(\epsilon^0)^\nu\,,
\end{equation}
where the contribution $2hG^{(1)}_{\mu \nu}(h)$ with $h=h_{\mu \nu}(g^0)^{\mu \nu}$ comes from the variation of the volume form. In fact, this form of the constraint assumes scalar matter; for tensorial matter (including gauge fields) there are additional contributions \cite{Seifert:2006kv}. We will come back to this more systematically using the covariant phase space language in Sect.~\ref{sec: Constraints in the covariant phase space} and this will also generalise the Taub charges. For the moment, it suffices to note that, on-shell of the linearised Einstein equations $E^{(1)}_{\mu \nu}=4G^{(1)}_{\mu \nu}(h)=0$, the Taub charges coincide with (minus) the second-order diffeomorphism constraints associated with Killing fields.

Thus, the Taub charges constitute non-trivial second-order constraints on $h_{\mu \nu}$ and $\phi$ because $T^{(0)}_{\mu \nu}=T_{\mu \nu}[g_0;\phi]$. However, $h_{\mu \nu}$ is supposed to be the output of the linearised equations $E^{(1)}_{\mu \nu}\approx0$ and $\phi$ is determined by solving the matter equations of motion of the linearised theory in Eq.~\eqref{expaction}, both of which are oblivious to Eq.~\eqref{2ndorder3}. This is the instantiation of a linearisation  instability: if the linearised solution $h_{\mu \nu}$, together with $\phi$, does not already solve Eq.~\eqref{2ndorder3}, it cannot be extended to higher orders, rendering it inconsistent with exact solutions of the full theory. 
Hence, in order to avoid spurious solutions at linear order, one has no option but to impose the conditions in Eq.~\eqref{2ndorder3} for each linearly independent  Killing field $\xi$ already at that order. These second-order \emph{linearisation stability conditions} are thus \emph{necessary} at linear order. 

Are there additional second-order constraints ensuring stability -- and what if we go to even higher orders? Will further non-trivial stability conditions arise? The (in a non-linear theory) surprising feature is that, for example in vacuum general relativity, as well as general relativity coupled to electromagnetic or Yang-Mills fields, it can be shown that the second-order stability conditions are, in fact, also \emph{sufficient} \cite{fischer1980structure,Arms:1982ea,Marsden_lectures}, and crucially there is thus just a finite number of them. 

To gain some intuition for the sufficiency of the second-order stability constraints, we paraphrase  arguments from \cite{Arms:1986vk,Taub2}. The precise argument depends on the detailed equations of motion. Note that the second-order equations of motion $E^{(2)}_{\mu \nu}\approx0$ in Eq.~\eqref{eoms} are \emph{linear} in the second-order metric perturbation $k_{\mu \nu}$. When the operator $G_{\mu \nu}^{(1)}$ -- viewed as a linear map from the vector space $\mathcal{S}_2$ of symmetric two-tensor fields to itself -- is surjective, $E^{(2)}_{\mu \nu}\approx0$ can be solved for $k_{\mu \nu}$ and so $g^0$ is linearisation  stable. When $G_{\mu \nu}^{(1)}$ fails to be surjective, it may happen that for fixed $h$, $2G_{\mu \nu}^{(2)}(h,h)-T_{\mu \nu}^{(0)}$ in Eq.~\eqref{eoms} lies outside the image of $G_{\mu \nu}^{(1)}$. $E^{(2)}_{\mu \nu}\approx0$ can then only be solved for $k_{\mu \nu}$ provided
\begin{equation}\label{Taub}
    P\left(2G_{\mu \nu}^{(2)}(h,h)-T_{\mu \nu}^{(0)}\right)=0\,,
\end{equation}
where $P$ is the projector onto the complement of the image of $G_{\mu \nu}^{(1)}$ in $\mathcal{S}_2$. For vacuum general relativity and general relativity coupled to Yang-Mills fields it turns out that $P$ is precisely given by the Taub charges in Eq.~\eqref{2ndorder3} and thus finite-dimensional.\footnote{More precisely, $P$ is the projector onto the subspace of $\mathcal{S}_2$ spanned by $\xi_{(\mu} n_{\nu)}$, with $\xi$ varying over the Killing fields and $n_\mu$ the unit normal to $\Sigma$, and orthogonality is defined by the $L^2$-inner product constituted by the integral in Eq.~\eqref{2ndorder3}. See \cite{arms1981symmetry,Gotay:1997eg} for arguments why such a projector is quite generally given by $L^2$-inner products with background symmetry generators in non-linear field theories with gauge symmetries.} 

To address higher orders, we need to expand also the matter fields perturbatively. For only the following paragraph, we use the notation 
\begin{equation}\label{expansion2}
    g_{\mu \nu}=g_0+\sum_{n\geq1}\frac{\kappa^n}{n!} h^{(n)},\qquad\qquad \phi=\sum_{n\geq0}\frac{\kappa^n}{n!}\varphi^{(n)}\,,
\end{equation}
where $\varphi^{(0)}$ is a solution to the matter equations of motion following from Eq.~\eqref{expaction}. It will get corrected at higher orders where matter will start interacting with the metric perturbations; $\varphi^{(n)}$ shall denote a solution to the matter equations of motion obtained by expanding the matter action $S_M[g,\phi]+S_\partial[q,\phi_\partial]$ in Eq.~\eqref{fullaction} to order $n$ in $\kappa$. Note that $\varphi^{(n)}$ depends only on the metric perturbations up to order $n$ and matter perturbations up to order $n-1$.

Now, by power counting in $\kappa$, the $n$th-order Einstein equations for $n\ge2$ are of the schematic form
\begin{align}
    E^{(n)}_{\mu \nu}&[g_0;\ldots;h^{(n)}; \varphi^{(0)};\ldots;\varphi^{(n-2)}]
    =\frac{4}{n!}G^{(1)}_{\mu \nu}(h^{(n)}) \\
    &-T_{\mu \nu}^{(n-2)}[g_0;h^{(1)};\ldots; h^{(n-2)};\varphi^{(0)};\ldots;\varphi^{(n-2)}]
    +\tilde{G}_{\mu \nu}^{(n)}[g_0;h^{(1)};\ldots;h^{(n-1)}]\approx0\,. \nonumber
\end{align}
It is clear that this has a solution for $h^{(n)}$, provided
\begin{equation}
    P\left(\tilde{G}_{\mu \nu}^{(n)}[g_0;h^{(1)};\ldots;h^{(n-1)}]-T_{\mu \nu}^{(n-2)}[g_0;h^{(1)};\ldots; h^{(n-2)};\varphi^{(0)};\ldots;\varphi^{(n-2)}]\right)=0\,.
\end{equation}
The linearised solution $h=h^{(1)}$ is integrable to an exact one (assuming analyticity and convergence) if these stability conditions are obeyed for all $n$. Note that $\tilde{G}^{(n)}_{\mu \nu}$ is \emph{linear} in $h^{(n-1)}$ for $n>2$. The remarkable fact for vacuum general relativity and general relativity coupled to Yang-Mills fields is that all of these conditions for $n>2$ can be solved for the higher-order metric perturbations $h^{(2)},h^{(3)},\ldots$ once $E^{(1)}_{\mu \nu}\approx0$ and Eq.~\eqref{Taub} is solved for $h=h^{(1)}$ \cite{fischer1980structure,Arms:1982ea,Marsden_lectures}.

\subsubsection{(In)stabilities in spacetimes with boundary}

In spacetimes with an asymptotic boundary, such as asymptotically flat or anti-de Sitter spacetimes, it depends on the boundary conditions whether or not instabilities arise at background solutions with isometries, and whether or not the Taub charges are conserved. If we permit an asymptotic fall-off of the second-order metric perturbations $k_{\mu \nu}=O(1/r^x)$ with $x>d-3$, then the boundary term in Eq.~\eqref{2ndorder} vanishes again (for $r\to\infty$) and we recover Eq.~\eqref{2ndorder3} (the volume form comes with a $r^{d-2}$ factor). Linearisation instabilities will then arise in the same way as in the case of spatially closed spacetimes with Eq.~\eqref{2ndorder3} once again constituting necessary\footnote{They are also likely sufficient in that case, though we are not aware of a proof.} stability conditions.\footnote{The conditions discussed here do not result in instabilities when the Taub charges vanish identically. For example, for a Minkowski background $g^0=\eta$, requiring a fall-off of the gravitons as $h_{\mu \nu}=O(1/r^x)$, $x>d-3$, yields a vanishing first-order ADM mass and the only solution for $h_{\mu \nu}$ compatible with that is the zero one \cite{Brill:1968ca,Deser:1968zzf}. The Taub charges are then trivially zero and no linearisation  instability occurs.} Singularities of the conical type will then again arise in the space of solutions. 

When $h_{\mu \nu}=O(1/r^y)$, we have $G^{(2)}_{\mu \nu}(h,h)=O(1/r^{2(y+1)})$ (e.g., see \cite{Altas:2019qcv} for an explicit expression), and so Eq.~\eqref{divfreecur} tells us that the Taub charges are conserved provided $y>(d-4)/2$ and also the matter drops off sufficiently quickly such that $T^{(0)}_{\mu \nu}=O(1/r^z)$ with $z>d-2$. For typical matter, $T_{\mu \nu}$ is at least bilinear in $\phi$, so that conservation is guaranteed for $\phi=O(1/r^{z/2})$. A counterexample is slow-roll inflation, which yields a stress-energy tensor linear in $\phi$ and conservation thus requires a faster drop-off. Without conservation one would have to impose vanishing Taub charge constraints on each Cauchy slice separately in order to avoid instabilities.

However, typically, one considers a drop-off of the metric, as well as its perturbations, of order $O(1/r^{d-3})$, in which case the ADM boundary charges in Eq.~\eqref{2ndorder} remain finite. The graviton contribution of the Taub charges remains conserved and for the matter contribution the same argument as in the previous paragraph applies.
That equation then does not constitute a constraint on the first-order variables; rather, it can be solved for the second-order variables $k_{\mu \nu}$ and manifests a second-order correction to the charges, e.g.\ to energy, momentum and angular momentum in asymptotically flat spacetimes \cite[Sect.~6]{Moncrief:1976un}. For such boundary conditions, no linearisation  instabilities arise. 
Indeed, this has been established for flat space in \cite{Deser:1973zzb} and more generally for asymptotically flat spacetimes in \cite{choquet1979maximal}, so that no singularities arise in the space of solutions, and it assumes the structure of a manifold also around symmetric background solutions. 

We note that this analysis can also be carried out for partial Cauchy slices. For example, $\Sigma$ may be the partial slice between the asymptotics and the event horizon in a black hole spacetime. This was already suggested by Moncrief \cite[Sect.~6]{Moncrief:1976un} and this is what has been done in the construction of modular crossed products for black holes in \cite{Chandrasekaran:2022cip,Kudler-Flam:2023qfl,Faulkner:2024gst,Chen:2024rpx}, a subject we shall return to in Sect.~\ref{subsec: diffeomorphism covariant Lagrangians}. Similarly, $\Sigma$ could be the partial Cauchy slice inside the cosmological horizon of some observer in de Sitter space  \cite{Abbott:1981ff}.

\subsection{Taub charges as generators of modular flow and crossed products}\label{ssec_modflow}

Let us now connect the discussion of linearisation  (in)stabilities with the recent wave of works on constructing subregion gravitational algebras in perturbative quantum gravity using so-called modular crossed products \cite{Chandrasekaran:2022cip,Jensen:2023yxy,Witten:2023qsv,Witten:2023xze,Witten:2021unn,Kudler-Flam:2023hkl,Kudler-Flam:2023qfl,Kudler-Flam:2024psh,DeVuyst:2024pop,Faulkner:2024gst,Aguilar-Gutierrez:2023odp,Chen:2024rpx,Gomez:2023upk,Gomez:2023wrq,Fewster:2024pur,Kolchmeyer:2024fly}. It was already briefly noted in \cite{Jensen:2023yxy,Kaplan:2024xyk} that the generating constraints of the modular crossed product in gravity can be understood in terms of linearisation  instabilities. Our discussion here will be more comprehensive and make this relation explicit.

In Ch.~\ref{ch:crossedProduct} we have seen that modular crossed products come with an intrinsic regularisation of regional entanglement entropies, leading to UV-finite entropies without the need of the introduction of an explicit UV cutoff. 
They resulted in new proofs \cite{Faulkner:2024gst} and more general forms \cite{KirklinGSL} of the generalised second law and in the observation that gravitational entropy is observer dependent, as discussed in the previous chapter \cite{DeVuyst:2024pop,DeVuyst:2024uvd}

The aim of this section is to explain how to understand these crossed product algebras from the point of view of linearisation  (in)stabilities and that the modular flow generator is a Taub charge as introduced above. Here, we shall restrict ourselves to spacetimes with a background possessing Killing symmetries. In Sect.~\ref{sec_generalregions}, we shall comment on proposals for modular crossed products associated with general subregions on backgrounds that do not necessarily admit isometries \cite{Jensen:2023yxy,Chen:2024rpx}. 

Within this background spacetime, we consider some subregion $\mathcal U$, taken to be the causal development of some partial Cauchy slice, as well as its causal complement $\mathcal U'$. For example, $\mathcal{U}$ and $\mathcal{U}'$ could be two complementary static patches in de Sitter space associated with two complementary observers traveling along geodesic worldlines coincident with flow lines of a time like Killing field \cite{Chandrasekaran:2022cip,Kolchmeyer:2024fly,Chen:2024rpx,Kudler-Flam:2023hkl}. Similarly, $\mathcal{U},~\mathcal{U}'$ could be regions split by a bifurcate Killing horizon in black hole spacetimes. For instance, maximally extended asymptotically flat Schwarzschild spacetimes were considered in \cite{Chandrasekaran:2022cip,Kudler-Flam:2023qfl,Chen:2024rpx}, Schwarzschild-de Sitter black holes in \cite{Kudler-Flam:2023qfl,Chen:2024rpx}, Schwarzschild- and Kerr-anti de Sitter black holes in \cite{Kudler-Flam:2023qfl}, and general Killing horizons in \cite{Kudler-Flam:2023qfl,Faulkner:2024gst,KirklinGSL}.

We now consider a quantum field theory including gravitons $h_{\mu \nu}$ and possibly several other species of fields (but not the second-order metric perturbations $k_{\mu \nu}$) in the global spacetime, whose Hilbert space we denote by $\mathcal H_{\rm QFT}$. Working in the $\kappa\to0$ limit, the setting in the above works thus corresponds to the quantum version of the theory defined by the expanded action in Eq.~\eqref{expaction}, i.e.\ the linearised theory on the gravity side. 
In particular, we are interested in invariance under linearised diffeomorphisms as in Eqs.~\eqref{variation} and~\eqref{variation2}. Thus, the algebra $\mathcal{A}_\mathcal{U}\subset\mathcal{B}(\mathcal{H}_{\rm QFT})$ associated with subregion $\mathcal{U}$ is assumed to be comprised of all bounded QFT observables with exclusive support in $\mathcal{U}$ that are invariant under all linearised diffeomorphisms, as well as any additional matter gauge symmetries. In the same vein, also the Hilbert space $\mathcal{H}_{\rm QFT}$ will henceforth be assumed to solve all the linearised diffeomorphism constraints, as well as matter gauge symmetry constraints. As linearised diffeomorphisms act exclusively on the graviton field (cf.~Eq.~\eqref{variation2}), this can be achieved by standard techniques such as extracting the transverse-traceless components; furthermore, the commutator of linearised diffeomorphism constraints is of order $O(\kappa^2)$ and so they obey an Abelian algebra at first order, greatly simplifying their imposition on states also. Somewhat more precisely, $\mathcal{A}_{\mathcal{U}}$ is assumed to be a type $\rm{III}_1$ von Neumann factor,\footnote{A factor is a subalgebra with trivial center, i.e.\ only multiples of the identity commute with all of $\mathcal{A}_\mathcal{U}$.} as generally expected for asymptotically scale invariant field theories \cite{Fredenhagen:1984dc,Buchholz:1986bg,Buchholz:1995gr,haag2012local,Yngvason_2005} and thus in particular closed under bicommutation. Similarly, its commutant is a type $\rm{III}_1$ factor and, assuming Haag duality \cite{haag2012local,WittenRevModPhys.90.045003}, we identify it with $\mathcal{A}_{\mathcal{U'}}$, i.e.\ the observable algebra associated with the causal complement $\mathcal U'$.

The type transition of the regional algebras now comes about by considering modular flow within them. We shall not review modular theory here (see App.~\ref{app:vonNeumann} and \cite{haag2012local,WittenRevModPhys.90.045003} for an introduction). 
For our purposes it suffices to mention that each such modular flow is associated with a global KMS (cyclic and separating) state and constitutes an outer automorphism of both $\mathcal{A}_{\mathcal{U}}$ and $\mathcal{A}_{\mathcal{U}'}$. Outer means that its generator, the modular Hamiltonian $\hat{H}$, is not contained in either of these two algebras and this is a characterising property of type $\rm{III}_1$ algebras. The crux is that the boost Hamiltonian for each Killing horizon with boost Killing vector $\xi$,
\begin{equation}\label{boost}
    H_\xi = \int_\Sigma(\epsilon^0)^\mu\xi^\nu T_{\mu \nu}\,,
\end{equation}
where $T_{\mu \nu}$ is the stress-energy tensor for all involved fields (including the pseudo-tensor $-G^{(2)}_{\mu\nu}$ for the gravitons), is a modular Hamiltonian  for the regions separated by the bifurcation surface and associated with a KMS state \cite{Bisognano:1975ih,Sewell:1982zz,sorce2024analyticity}; indeed, the boost symmetry leaves $\mathcal{U}$ and $\mathcal{U}'$ invariant. (More generally, it is an open problem when modular flow has a spacetime geometric interpretation \cite{sorce2024analyticity}.)

Now from Eq.~\eqref{boundaryterm} it is clear that the first order of $H_\xi$ is a pure boundary term, namely the first order ADM mass and this only depends on gravitons. In particular, the first order of $H_\xi$ vanishes identically for spatially closed spacetimes, such as de Sitter and can thus not be the modular Hamiltonian.
Instead, it is clear that the modular Hamiltonian $H_\xi$ is given by the \emph{second-order} contribution constituted by the corresponding \emph{Taub charge} in Eq.~\eqref{2ndorder}, which does not vanish automatically and, as noted below Eq.~\eqref{2ndorder3}, contains the stress-energy tensor of \emph{all} involved matter and graviton fields. This object does measure the energy of all fields along the Killing flow lines.

\subsubsection{Spatially closed case}

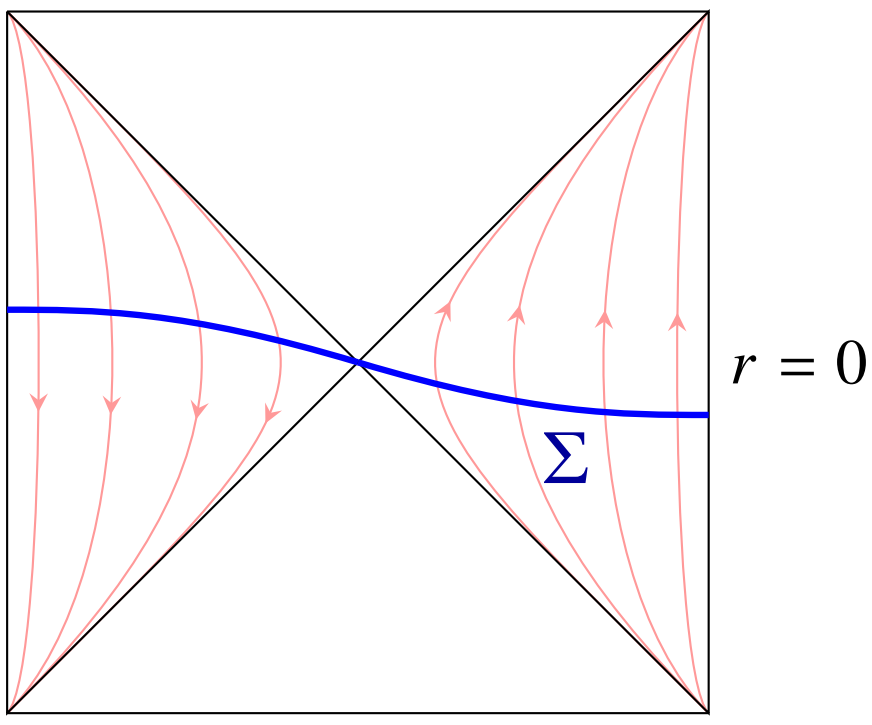
\begin{figure}
    \centering
    \begin{tikzpicture}[scale=1.16]
        \begin{scope}[red!40!white]
            \foreach \i in {0.3,1,1.85,2.6} {
                \draw[postaction={decorate,decoration={markings,mark=at position .57 with {\arrow[scale=1.1]{stealth}}}}] (2,2) .. controls ({2+0.8*\i},{2-0.8*\i}) and ({2+0.8*\i},{0.8*\i-2}) .. (2,-2);

                \draw[postaction={decorate,decoration={markings,mark=at position .57 with {\arrow[scale=1.1]{stealth}}}}] (6,-2) .. controls ({6-0.8*\i},{0.8*\i-2}) and ({6-0.8*\i},{2-0.8*\i}) .. (6,2);
            }
        \end{scope}
        \draw (2,2) -- (6,-2) -- (6,2) -- (2,-2) -- (2,2);
        \draw (2,2) -- (6,2);
        \draw (2,-2) -- (6,-2);
        \draw[very thick, blue] (4,0) .. controls (5,-0.3) and (5.5,-0.3) .. (6,-0.3) node[midway,below,blue!60!black] {\large$\Sigma$};
        \draw[very thick, blue] (4,0) .. controls (3,0.3) and (2.5,0.3) .. (2,0.3);
        \node[right] at (6,0) {$r=0$};
    \end{tikzpicture}
    \caption[Killing flow lines of the static patch in de Sitter]{Each static patch in de Sitter spacetime has an associated boost Killing symmetry.}
    \label{LinFigure: de Sitter boost}
\end{figure}

Let us for the moment focus on the spatially closed case, such as de Sitter (see Fig.~\ref{LinFigure: de Sitter boost}). As emphasised in \cite{Chandrasekaran:2022cip}, isometries are gauge in that case and the corresponding generators, including $H_\xi$, should thus be imposed as gauge constraints. Although $H_\xi$ cannot be seen at the purely linearised level, our above discussion makes clear why the second-order Taub charge $H_\xi$ should be imposed as a constraint on the linear graviton theory following from the action in Eq.~\eqref{expaction} nevertheless: it is one of the linearisation  stability conditions in Eq.~\eqref{2ndorder3} that are necessary and sufficient to eliminate spurious solutions of the linearised theory and our discussion around Eq.~\eqref{2ndorderconstraint} makes furthermore clear that it indeed is the second-order gauge constraint associated with $\xi$ on-shell of the linearised Einstein equations, $H_\xi=-C^{(2)}[\kappa\xi]$. Crucially, this provides a justification for considering only a \emph{finite number} of the infinitely many independent second-order constraints, namely one for each isometry; implementing other second-order constraints is not necessary for ensuring that the linear order is a valid approximation to an exact solution. 

Of course, the observation of necessity and sufficiency is one based on the classical theory. As we do not have a full quantum theory of gravity, it is currently not possible to rigorously prove, as in the classical case, that the quantum version of the Taub charge constraints must be imposed on the perturbative quantum theory also in order to guarantee a good approximation to the exact non-perturbative quantum theory. However, it is as strong an argument as currently feasible and, for example, in the case of scalar QED it is possible to make the case for second-order constraints on the linearised theory to avoid incorrect states in spatially closed spacetimes \cite[Sect.~6]{Higuchi:1991tk} (see also Sect.~\ref{ssec_QED}); similar arguments can be made for perturbative quantum gravity with matter around a de Sitter background \cite{Losic:2006ht}. See \cite{Moncrief:1978te,Moncrief:1979bg,Higuchi:1991tk,Higuchi:1991tm,Kaplan:2024xyk} for further discussion of linearisation  instabilities in quantum gravity.

There is one subtlety though: imposing the Taub charges as gauge constraints in spatially closed spacetimes, Eq.~\eqref{2ndorder3}, means also constructing the subalgebras of $\mathcal{A}_{\mathcal{U}}$ and its commutant that commute with $\hat{H}_\xi$. However, as observed in \cite{Chandrasekaran:2022cip,Chen:2024rpx}, $\hat{H}_\xi$ acts ergodically on the regional algebras in de Sitter space, which means that the only observables that are invariant under its action are multiples of the identity. 
Thus, no interesting physics is encoded in such a setup. To sidestep this issue, CLPW introduced an observer equipped with a clock in each static patch  \cite{Chandrasekaran:2022cip}; it is interesting to note that internalising observers to properly describe thermodynamic aspects of de Sitter space was already suggested by Moncrief in \cite{Moncrief:1978te,Moncrief:1979bg} based on his linearisation  instability analysis. The clocks are additional degrees of freedom, constituting internal quantum reference frames \cite{Hoehn:2019fsy,delaHamette:2021oex,Hoehn:2023axh,Giacomini:2017zju,Carette:2023wpz} for the time translations relative to which the QFT degrees of freedom can be dressed \cite{DeVuyst:2024pop,Fewster:2024pur}, and this modifies the gauge-invariant content of the theory.\footnote{Refer back to chapter \ref{ch:qrfReview}.} 
The idea is that the observer can measure quantum field degrees of freedom in the vicinity of their worldline, which, by the timelike tube theorem \cite{Borchers1961,Araki1963AGO,Witten:2023qsv,Strohmaier:2023hhy,Strohmaier:2023opz}, entails that they can probe the quantum field everywhere in $\mathcal U$. This gives physical meaning to dressing all the QFT observables to the worldline clock.

Let us briefly analyse how the introduction of clocks affects the discussion of stability. The most natural choice is to add the clocks at the same order in the $\kappa$-expansion as all the remaining matter degrees of freedom, hence, to already include it in the action \eqref{expaction} of the linearised theory
\begin{equation}
    S_M[g^0;\phi]\to S_M[g^0;\phi]+\sum_i S_i[g^0;t_i]\,,
\end{equation}
where $i$ runs over all the observer clocks in spacetime and $t_i$ labels their internal configuration degrees of freedom. For example, similarly to \cite{Witten:2023xze,Kolchmeyer:2024fly}, a clock action could read
\begin{equation}\label{eq: clock worldline action}
S_i=\int_{\gamma_i}\dd s\left(p_i\dot t-\sqrt{-g^0_{ss}}(H_i(t_i,p_i))\right)\,,
\end{equation}
where $s$ parametrises the observer's worldline $\gamma_i$ and $g^0_{ss}$ is the induced metric on the latter. This action is invariant under reparametrisations of $s$ and if $\gamma_i$ is one of the Killing flow lines associated with $\xi$ then this reparametrisation-invariance matches the invariance under diffeomorphisms generated by $\xi$. Extremizing $S_i$ tells us that $\gamma_i$ is a geodesic and the clock's contribution to the boost Hamiltonian is
\begin{equation}\label{clockham}
    H_i=\int_\Sigma (\epsilon^0)^\mu\xi^\nu T^{(0)}_{i,\mu \nu}\,,
\end{equation}
where $T^{(0)}_{i,\mu \nu}$ is the stress-energy tensor associated with $S_i$. More generally, $\gamma_i$ need not be a geodesic (especially not when including several observers  traveling along flow lines of the same Killing field in the same static patch), but Eq.~\eqref{clockham} accommodates such cases for different choices of clock action $S_i$. The precise form will not be important here and the clock Hamiltonian $H_i$ may be bounded or not \cite{Hoehn:2019fsy,Hoehn:2020epv,DeVuyst:2024uvd} or could even have discrete spectrum in the quantum theory \cite{Chataignier:2024eil}. The upshot is that the Taub boost charge in Eq.~\eqref{2ndorder3} that has to vanish on-shell of $E^{(2)}_{\mu \nu}\approx0$ now reads
\begin{equation}\label{taub1}
C=\int_\Sigma\left(-2G^{(2)}_{\mu \nu}(h,h)+T_{\mu \nu}^{(0)}\right)\xi^\mu(\epsilon^0)^\nu+\sum_i H_i=H_\xi+\sum_i H_i\approx0+O(\kappa)\,
\end{equation}
and on-shell of the first-order equations of motion this also coincides with the second-order gauge constraint associated with the boost vector field $\xi$. This recovers the form of the constraint in Eq.~\eqref{2clockconstraint}. Note that this still signals a linearisation  instability as before because all variables in Eq.~\eqref{taub1}, including the ones of the clocks, are already determined from the first-order equations of motion. Unless these first-order solutions already satisfy Eq.~\eqref{taub1}, they are spurious and not integrable to an exact one. Thus, once more it is necessary to impose Eq.~\eqref{taub1} as a stability condition. Of course, when there are additional isometries as in de Sitter, there will be further stability conditions to impose as gauge constraints.\footnote{It is likely that the insertion of the clocks does not change the fact that the vanishing of the Taub charges is also sufficient to guarantee integrability of the linearised solution, though we have not checked the conditions for this to hold.} Those will however not correspond to a modular flow and turn out not to play a role in the type transition of the regional algebras \cite{Chandrasekaran:2022cip}; invariance under those finitely many constraints can be achieved by invoking the more general quantum reference frames of \cite{delaHamette:2021oex}.  

Now what is a modular crossed product? We shall not provide details here as this goes beyond the scope of this chapter, instead only giving brief intuition (see \cite{Witten:2021unn,Chandrasekaran:2022cip,Jensen:2023yxy,Takesaki1979} for expositions). 
The addition of the clocks yields a non-trivial gauge-invariant regional algebra 
\begin{equation}\label{algebra}
    \mathcal{A}^C_{\mathcal U}:=\qty\Big(\mathcal{A}_{\mathcal{U}}\otimes\bigotimes_i\mathcal{B}(\mathcal{H}_i))^C\,,
\end{equation}
where $i$ runs over all the clocks inside $\mathcal U$, $\mathcal{H}_i$ is the kinematical Hilbert space factor associated with clock $i$ and $\mathcal{A}^C$ denotes the subalgebra of $\mathcal{A}$ that commutes with $\hat{C}$. 
It turns out that, while $\mathcal{A}_\mathcal{U}$ was assumed to be a type $\rm{III}_1$ von Neumann factor, $\mathcal{A}^C_\mathcal{U}$ is of type $\rm{II}$ \cite{DeVuyst:2024pop,DeVuyst:2024uvd} (see chapter \ref{ch:qrfReview} and also \cite{Chandrasekaran:2022cip,Jensen:2023yxy,Chen:2024rpx} for the case of a single clock in $\mathcal U$),\footnote{It is type $\rm{II}_1$ factor if only a single clock with bounded from below Hamiltonian resides in $\mathcal U$ and otherwise type $\rm{II}_\infty$.} which thus possesses a trace, density operators and renormalised entropies. 
Essentially, this happens because modular flow has become inner: while we noted before that $\hat{H}_\xi$ is not contained in $\mathcal{A}_\mathcal{U}$, $\hat{U}(t):=e^{-it\sum_i \hat{H}_i}$ is contained in $\mathcal{A}^C_\mathcal{U}$ for any $t\in\mathbb{R}$ and because this algebra is gauge-invariant, conjugating $\mathcal{A}^C_\mathcal{U}$ with $\hat{U}(t)$ is equivalent to conjugating it with $e^{it \hat{H}_\xi}$. An algebra with inner modular flow cannot be of type $\rm{III}$ \cite{Takesaki1979}.

The algebra in Eq.~\eqref{algebra} can be written as a set of relational observables describing the involved degrees of freedom relative to any one of the clocks (together with reorientations of the clock frame) \eqref{eq:gaugeinvalg}. Thus, the relational description ensures a naturally regularised entropy that is not available prior to imposing the linearisation  stability conditions. When one of the clocks in $\mathcal U$, say $j$, is an ideal one, meaning its energy spectrum is non-degenerate and takes value in the entire real line \cite{Hoehn:2019fsy}, then Eq.~\eqref{algebra} constitutes a so-called crossed product, 
$\mathcal{A}^C_\mathcal{U}=\qty\Big(\mathcal{A}_\mathcal{U}\otimes\bigotimes_{i\neq j}\mathcal{B}(\mathcal{H}_i))\rtimes_\alpha \mathbb{R}$, of $\mathcal{A}_\mathcal{U}\otimes\bigotimes_{i\neq j}\mathcal{B}(\mathcal{H}_i)$ with the modular flow $\alpha$ \cite{Witten:2021unn,Chandrasekaran:2022cip,Jensen:2023yxy,DeVuyst:2024uvd}.
Otherwise, when $H_j$ has non-degenerate spectrum, it is a subalgebra of a crossed product; refer back to Sect.~\ref{sect:crux}.\footnote{These considerations can also be extended to clocks with degenerate spectrum as in Sect.~\ref{sect:degQRF}.}

As discussed above, we assumed that all first-order diffeomorphism constraints as well as matter gauge constraints are already imposed on the quantum states in $\mathcal{H}_{\rm QFT}$ and regional algebras $\mathcal{A}_\mathcal{U}$; 
this is analogous to how in our discussion of classical instabilities we assumed the first-order equations of motion (and thus constraints) to be obeyed. We then focused on only a single second-order boost Hamiltonian constraint (or linearisation  stability condition), 
which turns out to be crucial for the type conversion of the regional von Neumann algebras. Of course, also all the other linearisation  stability conditions corresponding to the remaining second-order isometry constraints should be imposed on states and observables. 
As suggested in \cite{Chandrasekaran:2022cip}, these additional constraints should not affect the type conversion of the regional algebras and this has indeed been confirmed in \cite{Fewster:2024pur,AliAhmad:2024eun},\footnote{These works impose constraints only on the algebra, but not states, which suffices for establishing the type transition (at a kinematical level). The appropriate QRF framework for imposing constraints on both states and observables, as needed in gauge theory and gravity, can be found in \cite{delaHamette:2021oex}.} leading to an enlarged crossed product. Following \cite{Chandrasekaran:2022cip}, we have thus not further discussed these additional constraints, and we may assume that the algebra in Eq.~\eqref{algebra} already commute with those, and that quantum states solve these too.

\subsubsection{Black holes and boundaries}

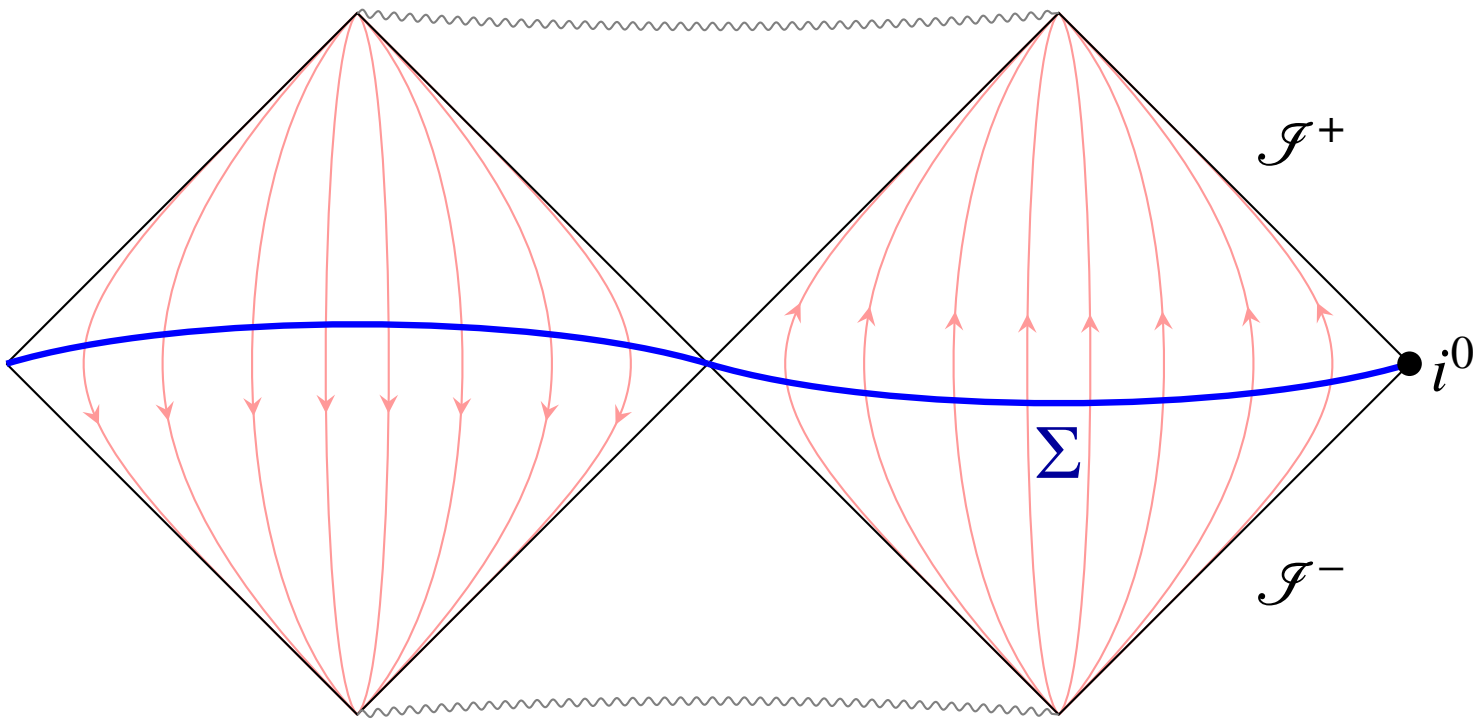
\begin{figure}
    \centering
    \begin{tikzpicture}[scale=1.16]
        \begin{scope}[red!40!white]
            \foreach \i in {0.3,1,1.85,2.6} {
                \draw[postaction={decorate,decoration={markings,mark=at position .57 with {\arrow[scale=1.1]{stealth}}}}] (2,2) .. controls ({2-0.8*\i},{2-0.8*\i}) and ({2-0.8*\i},{0.8*\i-2}) .. (2,-2);
                \draw[postaction={decorate,decoration={markings,mark=at position .57 with {\arrow[scale=1.1]{stealth}}}}] (2,2) .. controls ({2+0.8*\i},{2-0.8*\i}) and ({2+0.8*\i},{0.8*\i-2}) .. (2,-2);

                \draw[postaction={decorate,decoration={markings,mark=at position .57 with {\arrow[scale=1.1]{stealth}}}}] (6,-2) .. controls ({6-0.8*\i},{0.8*\i-2}) and ({6-0.8*\i},{2-0.8*\i}) .. (6,2);
                \draw[postaction={decorate,decoration={markings,mark=at position .57 with {\arrow[scale=1.1]{stealth}}}}] (6,-2) .. controls ({6+0.8*\i},{0.8*\i-2}) and ({6+0.8*\i},{2-0.8*\i}) .. (6,2);
            }
        \end{scope}
        \draw (0,0) -- (2,2) -- (6,-2) -- (8,0) -- (6,2) -- (2,-2) -- (0,0);
        \draw[decorate,decoration={snake,amplitude=0.7pt,segment length=3pt},gray] (2,2) .. controls (3,1.9) and (5,1.9) .. (6,2);
        \draw[decorate,decoration={snake,amplitude=0.7pt,segment length=3pt},gray] (2,-2) .. controls (3,-1.9) and (5,-1.9) .. (6,-2);
        \draw[very thick, blue] (4,0) .. controls (3,0.3) and (1,0.3) .. (0,0);
        \draw[very thick, blue] (4,0) .. controls (5,-0.3) and (7,-0.3) .. (8,0) node[midway,below,blue!60!black] {\large$\Sigma$};
        \fill (8,0) circle (0.07) node[right] {$i^0$};
        \node[above right] at (7,1) {$\mathscr{I}^+$};
        \node[below right] at (7,-1) {$\mathscr{I}^-$};
    \end{tikzpicture}
    \caption[Killing flow lines of the maximally extended Schwarzschild spacetime]{The Killing symmetry generating the horizon in the extended Schwarzschild spacetime is depicted on its Penrose diagram.}
    \label{LinFigure: Schwarzschild both side boost}
\end{figure}

When the spacetime does have an asymptotic boundary, the situation changes somewhat. Rather than Eq.~\eqref{2ndorderconstraint}, the second-order constraint associated with a boost Killing vector field now reads
\begin{equation}\label{BHcon0}
    C^{(2)}[\kappa\xi]=\int_\Sigma\left(2G^{(2)}_{\mu \nu}(h,h)-T_{\mu \nu}^{(0)}+2hG^{(1)}_{\mu \nu}(h)\right)\xi^\mu(\epsilon^0)^\nu+2\int_{\partial\Sigma}(\epsilon^0)^{\mu \nu}F_{\mu \nu}(k)\,
\end{equation}
and so on-shell of $E^{(1)}_{\mu \nu}=0$ it equates the corresponding bulk Taub charge/boost Hamiltonian with the second-order boundary ADM energy, Eq.~\eqref{2ndorder}, i.e.
\begin{equation}\label{BHcon}
    C=C^{(2)}[\kappa\xi]=-H_\xi+H^{(2)}_{\rm ADM}\,,
\end{equation}
where $H_{\rm ADM}^{(2)}$ is the surface integral in Eq.~\eqref{BHcon0}. For vacuum general relativity, this was already noted by Moncrief in \cite[Sect.~6]{Moncrief:1976un}. Note that in the case of a maximally extended Schwarzschild spacetime, as in Fig.~\ref{LinFigure: Schwarzschild both side boost}, or the two-sided AdS black hole, $H_{\rm ADM}^{(2)}=H_R-H_L$ consists of two pieces, one for the left and one for the right boundary (the relative minus sign arises because the boost time goes forward in the right half and backward in the left one). For example, Eq.~\eqref{BHcon} reproduces the boost constraint of a maximally extended Schwarzschild spacetime of \cite{Chandrasekaran:2022cip}. Owing to the boundary contribution, it is now no longer necessary to explicitly insert observers with clocks into the spacetime, the second-order ADM Hamiltonians can take over this role. Constructing the gauge-invariant algebra $\left(\mathcal{A}_\mathcal{U}\otimes\mathcal{B}(\mathcal{H}_R)\right)^C$
for the right region, where $\mathcal{H}_R$ denotes the Hilbert space of the second-order metric perturbations $k_{\mu \nu}$ on the right asymptotic boundary, one again finds that it is of type $\rm{II}_\infty$ because it is a crossed product since the spectrum of $\hat{H}_R$ is non-degenerate and unbounded. 

However, in this case, provided all the second-order ADM charges are non-vanishing, there is no linearisation  instability. Thus, it is in fact not necessary to impose the second-order constraint $C$ in order to guarantee that the linearised solution is tangential to an exact solution. The justification for imposing it (but not other second-order constraints) on the linearised theory nevertheless must thus come from elsewhere. We shall come back to this issue in Sect.~\ref{sec_generalregions} when discussing general subregions in perturbative quantum gravity. Essentially, one should impose some second-order constraints if one is interested in certain second-order variables like area fluctuations. We shall also discuss black holes in some more detail in Sect.~\ref{subsec: diffeomorphism covariant Lagrangians} using the covariant phase space language.

\section{Gravitons and matter on a background with matter}\label{sec_matter}

As mentioned in Sect.~\ref{sssec_instacompact}, in most studies of linearisation  instabilities that involve matter \cite{Arms1,Arms:1979au,Arms:1982ea,Saraykar:1981qm,Saraykar2,Arms:1986vk,Altas:2021htf}, one perturbs around a background solution $g_0$ that solves the Einstein equations sourced by some matter configuration $\phi_0$, which itself solves the corresponding matter equations of motion with metric $g_0$. In these works, one treats gravity and matter perturbations on an equal footing and, for mathematical simplicity, $\kappa$ and all matter coupling constants are ignored (or implicitly set to $1$). 

Let us now see how we can make this consistent with our setting in the $\kappa\to0$ limit in which crossed product algebras appear. In order to treat metric and matter perturbations on an equal footing, we must also expand the matter fields
\begin{equation}\label{matterpert}
    \phi = \phi_0+\kappa\varphi+\frac{1}{2}\kappa^2\psi+O(\kappa^3)
\end{equation}
to second order around the background solution $\phi_0$. To this end, it is convenient to scale the background matter fields $\phi_0$ such that their stress-energy tensor is of order $O(\kappa^{-2})$,\footnote{Such a rescaling has also been briefly mentioned
in the crossed product discussions in \cite[Sect.~4]{Chen:2024rpx} and \cite[footnote 7]{Jensen:2023yxy}.} which also means that $S_M[g_0,\phi_0]=O(\kappa^{-2})$. In order to mimic the discussion in \cite{Arms1,Arms:1979au,Arms:1982ea,Saraykar:1981qm,Saraykar2,Arms:1986vk,Altas:2021htf} and expand everything consistently in $\kappa$, we need to ensure this is done so that:
\begin{itemize}
    \item[({$\square$})] The background solution $(g_0,\phi_0)$ is an exact solution of the full non-linear gravity and matter theory, so that $\phi_0$ has no explicit $\kappa$-dependence. So when (possibly) rescaling the matter fields to ensure $S_M[g_0,\phi_0]=O(\kappa^{-2})$, no explicit $\kappa$-dependence should arise in $S_M$ aside from an overall $\kappa^{-2}$ factor that can be combined with the one from the Einstein-Hilbert action to a global one. 
\end{itemize}
When the matter theory is free and thus quadratic, this is easy to achieve by just rescaling $\phi\to\phi/\kappa$. However, when the matter theory contains interactions, this is more subtle but can be achieved by redefining the matter coupling constants. For example, suppose that we consider the Einstein-Yang-Mills system with \begin{equation} {S_M=-\frac{1}{2}\int_\mathcal{M}\Tr(F\wedge\star F)}
\end{equation}
where ${F=\dd A+g A\wedge A}$ and $g$ is the Yang-Mills coupling strength. In this case, we can rescale $A\to A/\kappa$ and redefine $\tilde{g}=g/\kappa$ as the new Yang-Mills coupling constant to achieve the condition in ({$\square$}). This describes a regime where the gravitational and Yang-Mills fields contribute approximately equally to the action and energy. When we consider a scalar field with quartic interactions, 
\begin{equation} \label{lambda4}
S_M=-\frac{1}{2}\int_\mathcal{M}\epsilon\left(g_{\mu\nu}\nabla^\mu\phi\nabla^\nu\phi-m^2\phi^2-\frac{2\lambda}{4!}\phi^4\right)\,,
\end{equation}
we can scale $\phi\to\phi/\kappa$ and declare $\tilde\lambda=\lambda/\kappa^2$ as a new coupling constant to meet ({$\square$}).\footnote{In some cases, as an alternative to ({$\square$}) (though not mimicking \cite{Arms1,Arms:1979au,Arms:1982ea,Saraykar:1981qm,Saraykar2,Arms:1986vk,Altas:2021htf}), we could also accept an explicit $\kappa$-dependence inside $S_M$ (while ensuring $S_M=O(\kappa^{-2})$) and suitably expanding also the matter action in $\kappa$. For example, this works in slow-roll inflation, where $V(\phi)\sim\phi$. However, in most cases, this will not be useful. For instance, in Eq.~\eqref{lambda4}, we could also scale $\phi\to\phi/\sqrt{\kappa}$, so that the contribution of the leading order is $-2\lambda/4!\kappa^2\phi^4$. However, its equations of motion would just yield $\phi=0$. If we did something analogous in a theory where the highest field power is odd, $2n+1>2$, we would get fractional powers of $\kappa$, ruining our uniform treatment of matter and gravity perturbations.}

When considering a background with matter, we will henceforth assume that ({$\square$}) is obeyed. This modifies the discussion surrounding Eq.~\eqref{eoms} in terms of where matter enters the expansion.
Equipping the rescaled stress-energy tensor with a tilde for distinction from the original one, we now have
\begin{equation}
    E_{\mu \nu}[g;\phi]=\frac{1}{\kappa^2}E^{(0)}_{\mu \nu}[g_0;\phi_0]+\frac{1}{\kappa}E^{(1)}_{\mu \nu}[g_0;\phi_0;h;\varphi]+E_{\mu \nu}^{(2)}[g_0;\phi_0;h;\varphi;k;\psi]+O(\kappa)\approx 0\,,
\end{equation}
with the Einstein equations at different order given by
\begin{equation}\label{eoms2}
\begin{aligned}
    E_{\mu \nu}^{(0)}[g_0;\phi_0]&=4G_{\mu \nu}^{(0)}-\tilde{T}^{(-2)}_{\mu \nu}=4G_{\mu \nu}[g_0]-\kappa^2\tilde{T}_{\mu \nu}[g_0,\phi_0]\,,\\
    E_{\mu \nu}^{(1)}[g_0;\phi_0;h;\varphi]&=4G^{(1)}_{\mu \nu}(h)-\tilde{T}^{(-1)}_{\mu \nu}(h;\varphi)\,,\\
    E_{\mu \nu}^{(2)}[g_0;\phi_0;h;\varphi;k;\psi]&=2G^{(1)}_{\mu \nu}(k)-\frac{1}{2}\tilde{T}^{(0)}_{\mu \nu}[g_0;\phi_0;h;\varphi;k;\psi]+2G_{\mu \nu}^{(2)}(h,h)\,,
\end{aligned}
\end{equation}
where the Einstein tensor is expanded as before in Eq.~\eqref{Einsteintensor}, but the expansion of the stress-energy tensor now becomes
\begin{equation}
    \tilde{T}_{\mu \nu}[g;\phi]=\frac{1}{\kappa^2}\tilde{T}^{(-2)}_{\mu \nu}+\frac{1}{\kappa} \tilde{T}^{(-1)}_{\mu \nu}(h;\varphi)+\frac{1}{2}\tilde{T}^{(0)}_{\mu \nu}[g_0;\phi_0;h;\varphi;k;\psi]+O(\kappa)\,
\end{equation}
with a second-order term schematically of the form
\begin{equation}
    \tilde{T}^{(0)}_{\mu \nu}[g_0;\phi_0;h;\varphi;k;\psi]= \tilde{T}^{(-1)}_{\mu \nu}(k;\psi) +\tilde{T}^{(0)}_{\mu \nu}\left((h;\varphi),(h;\varphi)\right) \,.
\end{equation}
We use the same notation as before, except that we now also have $\tilde{T}^{(-1)}_{\mu \nu}(h;\varphi)$, which is to be read as linear in the vector $(h;\varphi)$ of both the gravitons $h$ and matter perturbations $\varphi$, and $\tilde{T}^{(0)}_{\mu \nu}((h;\varphi),(h;\varphi))$, which is bilinear in that vector. Note that the vector operator $\tilde{T}^{(-1)}_{\mu \nu}$ is the same in both the $O(\kappa^{-1})$ and $O(\kappa^0)$ terms of the stress-energy expansion.

The equations of motion, $E^{(i)}_{\mu \nu}\approx0$ are once more solved order by order and the key question is whether or not, given $h,\varphi$ from the first-order Einstein and matter equations,  one can solve $E^{(2)}_{\mu \nu}\approx0$ and the second-order matter equations for $k,\psi$ (again, possibly given a suitable gauge fixing).

What about the linearised theory? Expanding $S[g,\phi]$ to order $O(\kappa^0)$, as before, yields an action that coincides with Eq.~\eqref{expaction}, except that the matter piece $S_M[g_0,\phi]$ is replaced by $S_M^{(2)}[h,\varphi]$, where the latter is the second-order expansion in the graviton and matter fluctuations of $S_M[g,\phi]$ (which is of $O(\kappa^{-2})$ due to our scaling) and that the -- for our discussion uninteresting -- boundary term is also suitably adjusted. This action will define the linearised theory of perturbations around the $(g_0,\phi_0)$ background. Note that this action will generally couple graviton and matter perturbations $h$ and $\varphi$, as already indicated in the expression for $E^{(1)}_{\mu \nu}$ above.

Notice also that the expansion in \eqref{matterpert} has the consequence that linearised diffeomorphisms now act non-trivially on the matter too at the order at which we are operating (unless $\phi_0$ is constant in spacetime). Indeed, we have in analogy to Eq.~\eqref{variation}
\begin{equation}\label{variation3}
\delta_{\kappa\xi}\phi=\kappa\mathcal L_\xi\phi_0+\kappa^2\mathcal L_\xi\varphi+O(\kappa^3)\qquad\Rightarrow\qquad \delta_{\kappa\xi}\varphi = \mathcal L_\xi\phi_0\,.
\end{equation}
Together with Eq.~\eqref{variation}, this is again a gauge symmetry of the expanded action and now leads to the constraints with matter contribution\footnote{Again, for non-trivial tensorial matter, there will be additional contributions \cite{Seifert:2006kv}, as we will discuss in App.~\ref{sect: EH with matter}.}
\begin{equation}\label{lincon2}
    C_{\kappa\xi}=\left(4G_{\mu \nu}^{(1)}(h)-\tilde{T}^{(-1)}_{\mu \nu}(h;\varphi)\right)\xi^\mu(\epsilon^0)^\nu+O(\kappa)\,.
\end{equation}
Again, this coincides with the linear expansion of the full-theory constraint. Gauge-invariant observables at leading order can be constructed as composite objects using dressing methods, e.g., by adapting constructions as in \cite{Donnelly:2015hta,Donnelly:2016rvo,Giddings:2018umg,Giddings:2022hba,Frob:2022ciq,Frob:2023gng}.\footnote{For example, it can be easily checked that inserting Eq.~\eqref{matterpert} (for scalar fields) into the dressed observables of \cite{Donnelly:2015hta,Donnelly:2016rvo,Giddings:2018umg} yields observables invariant under the variations in Eqs.~\eqref{variation} and \eqref{variation3} at order $\kappa$. }

Arguing for instabilities in this case requires some modifications. We explain in App.~\ref{app_isolin} why the arguments of \cite{fischer1980structure} establishing Eq.~\eqref{vanish} cannot be easily extended to backgrounds that include matter. Similarly, the derivation of Eq.~\eqref{boundaryterm} relies on an explicit $\kappa$-expansion of the vacuum Einstein equations and so this line of argument too is difficult to generalise to include matter backgrounds. Both of these challenges can be easily overcome using the modern covariant phase space language, as we shall see next.

\section{Constraints and instabilities in the covariant phase space formalism}
\label{sec: Constraints in the covariant phase space}

While the original literature on linearisation  instabilities was motivated by understanding the solution space and the consistency of perturbative expansions in general relativity, the topic applies to any gauge-covariant field theory with non-linear equations of motion. 
To highlight this, it is useful to reframe the preceding discussion of linearisation  instability using the modern covariant phase space formalism \cite{Witten_Crnkovic,Lee:1990nz, Wald:1993nt, Jacobson:1993vj, Wald:1999wa, Iyer:1994ys, Iyer:1995kg}, 
as opposed to the original formulation in the canonical phase space setting \cite{fischer1980structure,Arms:1982ea,Marsden_lectures,Arms:1986vk,Deser:1973zza,Moncrief1,Moncrief:1976un,Moncrief:1978te,Moncrief:1979bg,Arms1,Arms:1979au,choquet1979maximal,Saraykar:1981qm,Saraykar2}.   
This provides a unifying framework in which to consider local gauge transformations of any gauge-covariant Lagrangian, viewing diffeomorphism covariance as a special case. In the case of gravitational theories, this also allows us to sidestep the difficulties discussed in Sect.~\ref{sec_matter} regarding matter-sourced backgrounds.  
We will see in complete generality that the first-order constraint density associated with any background symmetry of a gauge-covariant Lagrangian is spacetime exact.  This is at the heart of linearisation  instability: if the spatial slices are closed, or if fall-off conditions entail that the relevant boundary terms vanish, 
it may become necessary to include higher-order constraints as restrictions on first-order fluctuations to ensure a valid truncation of the global theory.  We will not undertake a complete analysis in terms of existence and uniqueness of solutions to the relevant differential equations (for discussions of these aspects, see the original literature 
in the canonical formalism \cite{fischer1980structure,Arms:1982ea,Marsden_lectures,Arms:1986vk,Deser:1973zza,Moncrief1,Moncrief:1976un,Moncrief:1978te,Moncrief:1979bg,Arms1,Arms:1979au,choquet1979maximal,Saraykar:1981qm,Saraykar2,Moncrief:1977hy,Arms_1981}) but identify the universal structure of these scenarios.

There are two previous works that translate the study of linearisation instabilities into a covariant setting with the aim to generalise it to a general class of field theories. 
Reference \cite{Arms:1986vk} employs covariant equations at the level of our preceding discussion (though for more general theories), while \cite{Khavkine:2013iei} is based on de Rham cohomology. 
Neither invokes the covariant phase space formalism and, as far as we are aware, the present work appears to be the first to do so in the context of linearisation  (in)stabilities.

We begin by setting some notation and introducing key equation used in the covariant phase formalism. For a more thorough introduction on the covariant phase space, including 
a meaning of the objects introduced, we refer to App.~\ref{app:CPS}.

\subsection{Notations}
\label{subsec: notations}
We begin by establishing some notation.
As is common with modern covariant phase space computations, we consider differential forms to be part of the variational bicomplex \cite{anderson1992introduction}, on which a spacetime $p$-form and field-space $q$-form is referred to as a $(p,q)$-form.  The exterior derivatives on spacetime and on field space will be denoted $\sd$ and $\fd$, respectively, and we take these to commute.  We let $\sins$ and $\fins$ represent the interior product on spacetime and field space, respectively.  We will use $\Phi$ to collectively represent all the fundamental fields, both metric and matter.  A `hat' will designate vectors on field space, and as a special case $\hat{\xi}$ will represent the field-space lift of a spacetime vector field $\xi$, which is defined to induce the same infinitesimal diffeomorphism flow on fundamental fields:
\begin{equation}
    \hat{\xi}:=
    \int \extd^d x~ \sL_{\xi}\Phi^a\frac{\delta}{\delta \Phi^a(x)}.
\end{equation} 
The field-space Lie derivative and spacetime Lie derivative of forms can now both be written using Cartan's magic formula, which is employed liberally in covariant phase space manipulations: $\fL_{\hat{\xi}}:=\fd \hat{\xi}\fins+\hat{\xi}\fins \fd$ and $\sL_{\xi}:= \sd \xi\sins+\xi\sins \sd$.

We will sometimes explicitly indicate the functional dependence of certain quantities using the notation
\begin{equation}\label{eq: functional dependence notation}
    \mathcal{F}:=\mathcal{F}\left[A_1,...,A_N; B_1,...,B_M\right]
\end{equation}
where the semicolon conveys that $\mathcal{F}$ is both linear and completely antisymmetric in all arguments beyond it, a dependence which naturally arises from forms of field-space degree $M$. 

\subsection{General gauge-covariant Lagrangians}
\label{subsec: general gauge constraints}
Given a Lagrangian top form $L$ in $d$ dimensions, the usual variational principle can be expressed in terms of its field-space exterior derivative, leading to the fundamental relation
\begin{equation}\label{eq: variation L general}
    \fd L = E+\sd \theta,
\end{equation}
which identifies the equation of motion $(d,1)$-form, $E:=E_a[\Phi] \delta \Phi^a$, and the symplectic potential current $(d-1,1)$-form, $\theta:=\theta[\Phi;\delta\Phi]$.\footnote{The ambiguities associated with shifting $\theta$ by a closed form or shifting $L$ by a boundary term can be collectively resolved through proper consideration of the boundary conditions of the theory \cite{Harlow:2019yfa}.  We will discuss such boundary terms later in the case of diffeomorphism-covariant Lagrangians, but for the moment we only require $\theta$ to satisfy \eqref{eq: variation L general}.}  
Let $\hat{X}$ represent the field-space vector generating an infinitesimal gauge transformation corresponding to a local gauge parameter $X$:
\begin{equation}\label{eq: gauge action}
\hat{X}\fins\fd\Phi = \delta_X\Phi.
\end{equation}
For this to be a gauge symmetry it must leave the Lagrangian invariant up to a spacetime exact term, which we denote using $\alpha_X$:
\begin{equation}\label{eq: covariant L general}
    \hat{X}\fins\fd L =\sd \alpha_X.
\end{equation}
For such Lagrangians one can write down an associated  Noether current $(d-1,0)$ form, $J_X$, which is closed on-shell (i.e.\ closed when evaluated on field configurations satisfying $E=0$):\footnote{\label{footnote: J conserved}Currents such as $J_X$ are sometimes referred to as ``conserved'' due to their on-shell closure.  Under suitable fall-off conditions this is enough to entail an exactly conserved integral on spacelike slices via Stokes' theorem, but more generally deriving a conserved charge associated with $J_X$ can require the inclusion of boundary terms.}
\begin{subequations}
\begin{align}
    \label{eq: define J general}
    J_X &:=\hat{X}\fins \theta-\alpha_X,\\
    \label{eq: closed J general}
    \extd J_X &= -\hat{X}\cdot E.
\end{align}
\end{subequations}
Eq.~\eqref{eq: closed J general} follows from the definition $\eqref{eq: define J general}$ by employing \eqref{eq: variation L general} and \eqref{eq: covariant L general}. A classic result due to Wald \cite{Wald:1990mme} states that any identically closed form locally constructed from fundamental and background fields and finitely many of their derivatives, and which vanishes for vanishing fundamental fields, can be written as an exact form.  This implies a standard decomposition as
\begin{equation}\label{eq: decompose J general}
    J_X=C_X + \extd Q_X,
\end{equation}
where $Q_X$ is a $(d-2,0)$ form and $C_X$ is a constraint piece that vanishes on-shell. Such a decomposition is ambiguous under shifts of the form $C_X\to C_X+\dd{Y}_X$, $Q_X \to Q_X-Y_X$, where $Y_X$ vanishes on-shell. Any such choice is sufficient for purposes of establishing the identities below, but $C_X$ can be fixed by requiring it to depend  linearly on $X$ and not on its derivatives.
A field-space exterior derivative of this decomposition leads to
\begin{equation}\begin{split}\label{eq: delta C general 0}
    \delta C_{X} &=\delta(\hat{X}\cdot \theta) - \delta \alpha_{X} -\extd \delta Q_{X} \\
    &=-\hat{X}\cdot \omega + \fL_{\hat{X}}\theta-\delta \alpha_{X}-\extd\delta Q_{X}.
\end{split}\end{equation}
The second equality introduces the symplectic current $(d-1,2)$ form $\omega:=\delta \theta$ and uses Cartan's magic formula for field-space Lie derivatives.
The combination $\fL_{\hat{X}}\theta-\delta \alpha_{X}$ appearing in \eqref{eq: delta C general 0} can be seen to be on-shell closed.
\begin{equation}\begin{split}\label{eq: on-shell closed combination}
    \extd(\fL_{\hat{X}}\theta-\delta \alpha_{X})
    =\fL_{\hat{X}}(\extd\theta - \delta L) = -\fL_{\hat{X}} E.
\end{split}\end{equation}
This vanishes on-shell because $\hat{X}$ represents a gauge symmetry, so it necessarily preserves the on-shell condition.
Once again invoking \cite{Wald:1990mme}, we can decompose\footnote{See comments below Eq.~\eqref{eq: decompose J general} regarding the ambiguities associated with such decompositions.} this on-shell closed form as a piece which vanishes on-shell and a spacetime exact piece:
\begin{equation}\label{eq: define tilde C, tilde q general}
    \fL_{\hat{X}}\theta-\delta \alpha_{X} = \mathcal{C}_X + \extd \mathcal{Q}_X.
\end{equation}
Note that while $C_{X}$ and $Q_{X}$ from \eqref{eq: decompose J general} are a $(d-1,0)$-form and $(d-2,0)$-form, respectively, $\mathcal{C}_{X}$ and $\mathcal{Q}_{X}$ are a $(d-1,1)$-form and $(d-2,1)$ form, respectively. Inserting \eqref{eq: define tilde C, tilde q general} into Eq.~\eqref{eq: delta C general 0} and defining the $(d-2,1)$-form
\begin{equation}\label{eq: boundary term general}
    B_{X}:=\mathcal{Q}_{X}-\fd Q_{X}
\end{equation}
gives
\begin{equation}\begin{split}\label{eq: delta C general 2}
    \fd C_{X} 
    &=\mathcal{C}_{X}-\hat{X}\cdot \omega +\sd B_{X}\\
    &=\mathcal{C}_{X}[\Phi;\fd\Phi]- \omega[\Phi;\delta_X\Phi,\fd\Phi] +\extd B_{X}[\Phi;\fd\Phi].\\
\end{split}\end{equation}
Eq.~\eqref{eq: delta C general 2} is a key relation that we will manipulate.  When evaluated on solutions to the equations of motion, the $\mathcal{C}_X$ term vanishes, and for any field configuration that is symmetric under some gauge transformation $\hat{X}_s$ (meaning that $\hat{X}_s\fins\fd\Phi=\delta_{X_s}\Phi=0$ for all fields) then we also have $\omega[\Phi;\delta_{X_s}\Phi,\fd\Phi]=\omega[\Phi;0,\fd\Phi]=0$, leaving only the exact term $\sd B_{X_s}$.  If the field-space variations satisfy the linearised equations of motion, then $\extd B_{X_s}=0$.  In the context of diffeomorphism-covariant Lagrangians, Wald \cite{Wald:1993nt} used such an identity to prove the first law for perturbations around stationary black holes.  For our purposes, it is important that even for \textit{arbitrary} variations (around solutions where $\hat{X_s}\fins \fd\Phi=0$), $\fd C_{X_S}$ is always spacetime exact.  This fact plays an important role in our analysis of the perturbative constraints in the next subsection.

\subsection{Perturbative Constraints}
\label{subsec: perturbative constraints}

We are interested in a perturbative expansion of the gauge constraints\footnote{What we refer to as the gauge constraint $C_X$, defined in Eq.~\eqref{eq: decompose J general}, is more appropriately called a constraint \textit{density} from the point of view of the pre-phase space structure, because its integral on a Cauchy slice is what generates a gauge transformation.  We will only use the term ``density'' for $C_X$ when we wish to emphasise this distinction.} $C_X$ around a fixed background solution.  
Let $\Phi_\varepsilon$ represent some one-parameter smooth curve of field-space configurations parametrised by $\varepsilon$, and let $\hat{V}_\varepsilon$ be a field-space vector flowing tangential to this curve:
\begin{equation}\label{eq: define V}
\hat{V}_\varepsilon:=\frac{\extd \Phi^{a}_\varepsilon}{\extd \varepsilon}\frac{\delta}{\delta \Phi^a}.
\end{equation}
Field-space Lie derivatives along $\hat{V}_\varepsilon$ evaluated at $\varepsilon=0$ can be used to establish the terms of a perturbative expansion in $\varepsilon$. 
For the fundamental fields we write 
\begin{equation}\label{eq:fundamentalFieldExpansion}
\begin{split}
    &\Phi^{(n)}:=\left(\fL^{n}_{\hat{V}_\varepsilon}\Phi_\varepsilon\right)\big|_{\varepsilon=0},\\
    &\Phi_\varepsilon = \Phi^{(0)}+\varepsilon \Phi^{(1)}+\frac{1}{2} \eps^2\Phi^{(2)}+O(\varepsilon^3).
\end{split}\end{equation}
For $n>0$, the field perturbations are taken to be arbitrary (off-shell the $n$th-order equation of motion) unless explicitly stated below, but we stipulate that the $\Phi^{(0)}$ configurations always satisfy the equations of motion, constituting the perturbative background solution:
\begin{equation}\begin{split}\label{eq: background EOM}
    E[\Phi^{(0)};\delta\Phi]=0.\\
\end{split}\end{equation}
For any field-space $0$-form $\mathcal{F}$ we write $\mathcal{F}:=\mathcal{F}[\Phi_\varepsilon,\varepsilon]$ and
\begin{equation}\label{eq:fieldExpansion}
\begin{split}
    &\mathcal{F}^{(n)}:=\left(\frac{\sd}{\sd\varepsilon}\mathcal{F}[\Phi_\varepsilon,\varepsilon]\right)\big|_{\varepsilon=0}=\left(\fL_{\hat{V}_\varepsilon}+\frac{\partial}{\partial\varepsilon}\right)^{n}\mathcal{F}[\Phi_\varepsilon,\varepsilon]\big|_{\varepsilon=0},\\
    &\mathcal{F} = \mathcal{F}^{(0)}+\varepsilon \mathcal{F}^{(1)}+\frac{1}{2}\eps^2\mathcal{F}^{(2)}+O(\varepsilon^3).
\end{split}\end{equation}
We have here allowed for explicit dependence on $\varepsilon$ in addition to the implicit dependence through $\Phi_\varepsilon$. For example, this will occur in general relativity coupled to matter on a vacuum background, 
where $\kappa$ will assume the role of $\varepsilon$. To lighten notation, we will hereafter leave off the subscript $\varepsilon$ on both $\hat{V}_\varepsilon$ and $\Phi_\varepsilon$.  
It is important to note in what follows that while $\Phi$ will implicitly depend on $\varepsilon$ along some configuration-space curve as described above, the $\Phi^{(n)}$ for all integers $n\geq0$ do \textit{not} depend on $\varepsilon$, even implicitly.  
In the case that the constraint carries no explicit dependence on $\varepsilon$, with the help of Eq.~\eqref{eq: delta C general 2} we can write 
\begin{align}
    \label{eq: first order constraint, general}
    C_{X}^{(1)}&:=\left(\fL_{\hat{V}_\varepsilon}C_{X}\right)\big|_{\varepsilon=0}
     =(\hat{V}_\varepsilon\fins\fd C_{X})\big|_{\varepsilon=0}
     = \left(-\omega\left[\Phi;\delta_X \Phi,\frac{\extd \Phi}{\extd \varepsilon}\right]+ \sd B_{X}\left[\Phi; \frac{\extd \Phi}{\extd \varepsilon}\right]\right)\bigg|_{\varepsilon=0} \nonumber\\
     &= -\omega\left[\Phi^{(0)};\delta_X\Phi^{(0)}, \Phi^{(1)}\right]+ \sd B_{X}\left[\Phi^{(0)}; \Phi^{(1)}\right].
\end{align}
$C_{X}^{(1)}$ is the constraint density associated with $X$ in the linearised theory.
For the second-order constraint, we have\footnote{Here we take advantage of the linearity of $\omega$ and $\extd B$ in their latter arguments (those after the semicolons, in the notation of  \eqref{eq: functional dependence notation}) to write
\begin{equation}\begin{split}\label{eq: useful identity}
    \left(\frac{\extd}{\extd\varepsilon}\mathcal{F}[A_1...,A_n;B_1,...,B_m]\right)\bigg|_{\varepsilon=0}
    &=
    \left(\frac{\extd}{\extd\varepsilon}\mathcal{F}[A_1...,A_n;B^{(0)}_1,...,B^{(0)}_m]\right)\big|_{\varepsilon=0}\\
    &+\sum_{r=1}^{m}\mathcal{F}\left[A_1...,A_n;B^{(0)}_1,...,B^{(1)}_r,...,B^{(0)}_m\right].
\end{split}\end{equation}
Recall that $B^{(n)}:=\frac{\extd^n B}{\extd\varepsilon^n}\big|_{\varepsilon=0}$ for any field-space $0$-form $B$, and so $\frac{\extd}{\extd\varepsilon}(B^{(n)})=0$ for all non-negative integers $n$.}
\begin{align}
    \label{eq: second order constraint, general}
    C_X^{(2)} &:=(\fL^2_{\hat{V}_\varepsilon}C_{X})|_{\varepsilon=0} 
      =\left(\frac{\extd}{\extd\varepsilon}\left(\mathcal{C}_X\left[\Phi;\frac{\extd\Phi}{\extd\varepsilon}\right]-\omega\left[\Phi;\delta_X\Phi,\frac{\extd\Phi}{\extd \varepsilon}\right]
      +\sd B_X\left[\Phi;\frac{\extd\Phi}{\extd\varepsilon}\right]\right)\right)\bigg|_{\varepsilon=0} \nonumber\\
      &=
      \left(\frac{\extd}{\extd\varepsilon}\left(\mathcal{C}_X\left[\Phi;\Phi^{(1)}\right]
      - \omega\left[\Phi;\delta_X\Phi^{(0)},\Phi^{(1)}\right]
      +\sd B_X\left[\Phi;\Phi^{(1)}\right]
      \right)\right)\bigg|_{\varepsilon=0} \nonumber \\
      &-\omega\left[\Phi^{(0)};(\delta_X\Phi)^{(1)},\Phi^{(1)}\right]
      ~ -\omega\left[\Phi^{(0)};\delta_X\Phi^{(0)},\Phi^{(2)}\right]
      +\sd B_X\left[\Phi^{(0)};\Phi^{(2)}\right].
\end{align}
The last line isolates the dependence on the second-order perturbations $\Phi^{(2)}$.  These terms appear in the same form as the first-order constraint evaluated on $\Phi^{(2)}$ instead of $\Phi^{(1)}$.  This pattern repeats itself at higher orders; each `new' (highest-order) perturbation enters the constraint in precisely this form, which we codify by defining 
\begin{equation}\label{eq: universal piece}
    \tilde{C}_X[\Phi^{(0)},\mathcal{V}]:=\left(\mathcal{V}^a\frac{\delta}{\delta \Phi^a} \fins \delta C_X\right)\big|_{\varepsilon=0}
    =-\omega\left[\Phi^{(0)};\delta_X\Phi^{(0)},\mathcal{V}\right]
      +\sd B_X\left[\Phi^{(0)};\mathcal{V}\right]
\end{equation}
    and writing the $n$th-order constraint density as
\begin{equation}\begin{split}\label{eq: nth order constraint, general}
   C^{n}_X[\Phi^{(0)},...,\Phi^{(n)}]= \tilde{C}_X[\Phi^{(0)},\Phi^{(n)}] -\mathcal{F}^{(n)}_X[\Phi^{(0)},...,\Phi^{(n-1)}],
\end{split}\end{equation}
for some functional $\mathcal{F}^{(n)}_{X}$ of lower-order perturbations (with $\mathcal{F}_X^{(1)}=0$).  
An `instability' occurs if at some order $n$ all preceding constraints can be satisfied by some set $\Phi^{(0)},...,\Phi^{(n-1)}$, but the $n$th-order constraint cannot be solved for any $\Phi^{(n)}$.  
This would imply that additional restrictions must be placed on the solution space of the $(n-1)$th-order theory to ensure that its solutions are integrable to solutions of the full theory.  

A simple condition that could ensure this never occurs (at any order) is if the operator $\tilde{C}_X[\Phi^{(0)}, \cdot]$ has trivial cokernel at all points, implying that the vanishing of \eqref{eq: nth order constraint, general} can always be solved for $\Phi^{(n)}$ given any source function $\mathcal{F}_X^{(n)}$.

At the opposite extreme, an instability occurs immediately (at first order) if 
$\tilde{C}_X[\Phi^{(0)}, \cdot]$ is a total derivative term, and if the spatial slices are closed (or if relevant fall-off conditions are imposed).  In such scenarios, the integral of the first-order constraint density on a Cauchy slice vanishes identically.  For any non-trivial $\mathcal{F}_X^{(2)}$, integrating the second-order constraint density on a Cauchy slice then results in a non-trivial restriction on the first-order solution space.  This is a linearisation instability.

More generally the system might avoid either of the above two scenarios, but the question of whether the range of any $\mathcal{F}^{(n)}$ intersects the cokernel of $\tilde{C}_X[\Phi^{(0)}, \cdot]$ requires more detailed analysis, which we avoid.  However, the case of linearisation  instability is particularly relevant when considering perturbations around a background solution with a symmetry, as we now explain.

Suppose that the background solutions $\Phi^{(0)}$ are symmetric under some particular gauge transformation generated by $X_s$, meaning that $(\hat{X_s}\fins \delta\Phi)|_{\varepsilon=0}=\delta_{X_s}\Phi^{(0)}=0$ for all fields.   In this case, because $\omega[\Phi^{(0)};\delta_{X_s}\Phi^{(0)},\mathcal{V}]=\omega[\Phi^{(0)};0,\mathcal{V}]=0$, the first- and second-order constraint densities \eqref{eq: first order constraint, general} and \eqref{eq: second order constraint, general} become
\begin{align}
\label{eq: first order constraint, general symmetry}
     C_{X_s}^{(1)}&=\sd B_{X_s}\left[\Phi^{(0)}; \Phi^{(1)}\right],
\end{align}
and
\begin{align}
\label{eq: second order constraint, general symmetry}
     C_{X_s}^{(2)}&=
      \left(\frac{\extd}{\extd\varepsilon}\left(\mathcal{C}_{X_s}\left[\Phi;\Phi^{(1)}\right]
      +\sd B_{X_s}\left[\Phi;\Phi^{(1)}\right]
      \right)\right)\bigg|_{\varepsilon=0}
      -\omega\left[\Phi^{(0)};(\delta_{X_s}\Phi)^{(1)},\Phi^{(1)}\right]\\ \nonumber
      &~ +\sd B_{X_s}\left[\Phi^{(0)};\Phi^{(2)}\right].
\end{align}
Crucially, $\tilde{C}_{X_s}$ of \eqref{eq: universal piece} simplifies to an exact term, and we see that linearisation  instability will occur if the spatial slices are closed or if the solution space is restricted by boundary or fall-off conditions such that $B_{X_s}$ vanishes at the boundary.

We can also consider the case that the Lagrangian, and therefore constraints, depend explicitly on the perturbative parameter $\varepsilon$ (as in the case of gravity when the matter Lagrangian and gravitational Lagrangian differ by an explicit power of $\kappa^2$). To establish a perturbative expansion of the constraint, we assume the Lagrangian has been rescaled by a multiple of $\varepsilon$ such that the $\varepsilon\rightarrow 0$ limit gives a finite result.  
The general first- and second-order constraint densities are shown for such scenarios in App.~\ref{App: perturbative constraints with explicit dependence}.  When perturbing around a background with symmetry $X_s$, the modified constraints are relatively simple:
\begin{align}
\label{eq: first order constraint, general symmetry, varepsilon}
     C_{X_s}^{(1)}&=
     \sd B_{X_s}\left[\Phi^{(0)},\varepsilon=0; \Phi^{(1)}\right]
     +\frac{\partial C_{X_s}}{\partial\varepsilon}\bigg|_{\varepsilon=0},
\end{align}
and
\begin{align}
    \label{eq: second order constraint, general symmetry, varepsilon}
     &C_{X_s}^{(2)} =
     \left(\hat{V}_{X_s}\fins\fd
     \left(\mathcal{C}_{X_s}\left[\Phi,\varepsilon=0;\Phi^{(1)}\right]
      +\sd B_{X_s}\left[\Phi,\varepsilon=0;\Phi^{(1)}\right]\right)\right)\big|_{\varepsilon=0} \nonumber\\
      &-\omega\left[\Phi^{(0)},\varepsilon=0;(\delta_{X_s}\Phi)^{(1)},\Phi^{(1)}\right]
      +2\frac{\partial}{\partial\varepsilon}\left(\mathcal{C}_{X_s}\left[\Phi^{(0)},\varepsilon;\Phi^{(1)}\right]+\sd B_{X_s}\left[\Phi^{(0)},\varepsilon;\Phi^{(1)}\right]\right)\big|_{\varepsilon=0} \nonumber\\
       &+\sd B_{X_s}\left[\Phi^{(0)},\varepsilon=0;\Phi^{(2)}\right]
       +\frac{\partial^2 C_{X_s}}{\partial\varepsilon^2}\bigg|_{\varepsilon=0}.
\end{align}
In principle, this explicit dependence on the perturbative parameter can alter the conclusion that the first-order constraint density is spacetime exact when associated with a background symmetry.  However, if the explicit dependence is at least quadratic (as in the case of gravity when there is an explicit $\kappa^2$ difference between the Einstein-Hilbert Lagrangian and matter Lagrangian), \eqref{eq: first order constraint, general symmetry, varepsilon} is again spacetime exact.  Regardless, the second-order fields $\Phi^{(2)}$ again enter the second-order constraint only in an exact term.\footnote{One should keep in mind that when there is explicit $\varepsilon$ dependence in the action, the order (in $\varepsilon$) at which field equations are imposed is no longer simply indicated by the superscript on the various field $\Phi^{(n)}$.  For instance the field equation for $g^{(1)}$ is at a lower order than the field equation for a scalar field $\phi^{(1)}$ when the latter enters only in a matter Lagrangian at $\kappa^2$ higher order than the gravity Lagrangian.}

\section{Diffeomorphism-covariant Lagrangians}
\label{sect:diffCov}

We will now apply this formalism to generally-covariant theories. Our perturbative expansions follow in the same spirit as Hollands and Wald \cite{Hollands:2012sf} in the context of black hole and black brane stability in vacuum general relativity, though it should be noted that they were considering notions of dynamical and thermodynamic stability, neither of which is identical to the notion of linearisation  instability we are considering here. Our discussion is also more general by covering arbitrary generally-covariant theories with or without matter on vacuum or non-trivial matter backgrounds.

\subsection{Diffeomorphism constraints}
\label{subsec: diffeomorphism covariant Lagrangians}

We now consider diffeomorphisms as a special instance of a gauge symmetry under the formalism just established (Sect.~\ref{subsec: general gauge constraints} and \ref{subsec: perturbative constraints}); this section puts standard results into the context of our framework.  In this case, for any spacetime vector field $\xi$ we write the associated field-space vector as $\hat{X}=\hat{\xi}$ such that
\begin{equation}
    \hat{\xi}\fins \fd \Phi = \sL_\xi\Phi.
\end{equation}
We start with a diffeomorphism-covariant Lagrangian, which entails that 
\begin{equation}
    \hat{\xi}\fins\fd L = \sd(\xi\sins L).
\end{equation}
We can therefore take
\begin{equation}
    \alpha_\xi :=\xi\sins L,
\end{equation}
where $\alpha_{X}$ was defined for general gauge transformations in \eqref{eq: covariant L general}. Referring to Eqs.~\eqref{eq: define J general} and \eqref{eq: decompose J general}, we write the gauge current and its decomposition as 
\begin{equation}\label{eq: define J diffeos}
    J_\xi :=\hat{\xi}\fins\theta-\xi\sins L
    =C_\xi+\sd Q_\xi.
\end{equation}
Since we have not specified the Lagrangian (only that it is diffeomorphism covariant), we must likewise leave the form of $C_\xi$ and $Q_\xi$ unspecified for now, though we will give explicit examples (including tensorial matter) in App.~\ref{sect: EH with matter} (see \eqref{eq:resultsScalar} and \eqref{eq:resultsEM}). 
We next seek an analogous decomposition of the terms $\fL_{\hat{X}}\theta-\fd\alpha_{\hat{X}}$ (referring to Eq.~\eqref{eq: define tilde C, tilde q general} for the general gauge case).
The covariance of $\theta$ implies that\footnote{The extra piece $\widehat{\delta \xi}\fins\theta$, which only appears if we allow for field-dependent spacetime vector fields $\xi$, is necessary because $\theta$ is a field-space 1-form.  By contrast, covariance of the Lagrangian (a field-space 0-form) is always the statement that $\fL_\xi L=\sL_\xi L$.}
\begin{equation}
    \fL_\xi \theta = \sL_\xi \theta + \widehat{\delta \xi}\fins\theta.
\end{equation}
This means we can write
\begin{equation}\begin{split}
\label{eq: define mathcal Cxi, Qxi}
    \fL_{\hat{\xi}}\theta-\delta\alpha_{\xi}
    &=\sL_{\xi}\theta +\widehat{\fd\xi}\fins\theta - \delta (\xi\sins L)\\
    &=\sd(\xi\sins\theta) +\widehat{\fd\xi}\fins\theta - \delta\xi\sins L-\xi\sins E\\
    &=\sd(\xi\sins\theta)+ J_{\fd\xi}-\xi\sins E\\
    &\implies\\
    \mathcal{C}_{\xi}&:=C_{\fd\xi}-\xi\sins E,
    \qquad
    \mathcal{Q}_{\xi}:=Q_{\fd\xi}+\xi\sins\theta.
\end{split}\end{equation}
In the second equality we used $\fd L = E + \sd \theta$ and Cartan's magic formula for the spacetime Lie derivative of $\theta$.
Thereafter, we used the definition and decomposition of $J_{\delta\xi}$ from \eqref{eq: define J diffeos} with $\delta\xi$ in place of $\xi$.  Defining
\begin{equation}\label{eq: boundary term diffeos}
    B_\xi:=\mathcal{Q}_\xi-\fd Q_\xi
    =\xi\sins\theta+Q_{\fd\xi}-\fd Q_\xi,
\end{equation}
the variation of the diffeomorphism constraint $C_\xi$ then decomposes according to
\begin{equation}\begin{split}\label{eq: delta C diffeos}
    \delta C_{\xi} 
    &=-\hat{\xi}\cdot \omega + \mathcal{C}_{\xi}+\extd B_\xi\\
    &=-\hat{\xi}\cdot \omega +C_{\fd\xi}-\xi\sins E 
    +\sd(\xi\sins\theta+Q_{\fd\xi}-\delta Q_\xi).
\end{split}\end{equation}
This is the form of Eq.~\eqref{eq: delta C general 2} in the case of diffeomorphisms. Upon integrating on a (partial or complete) Cauchy slice $\Sigma$ this becomes
\begin{equation}\label{eq: integrated constraint}
    \fd \int_\Sigma C_\xi =\int_{\Sigma}\left(-\hat{\xi}\fins\omega +C_{\fd\xi}-\xi\sins E\right)
    +\int_{\partial\Sigma}\left(\xi\sins\theta+Q_{\delta\xi}-\fd Q_\xi\right).
\end{equation}
The role played by the boundary integral $\int_{\partial\Sigma}\xi\sins\theta$ requires some explanation.  As shown in \cite{Harlow:2019yfa}, in order to have a well-defined variational principle on regions with a (possibly asymptotic) boundary $\Gamma$, the total action might require a boundary term $\int_\Gamma \ell$.  The pullback of $\theta$ to $\Gamma$, when combined with $\fd \ell$, must then be spacetime exact up to a term which vanishes under imposition of the boundary conditions.  This entails the following decomposition of $\theta|_{\Gamma}$:
\begin{equation}\label{eq: theta decomposition}
    \theta|_\Gamma=-\fd\ell +\sd \beta -\mathcal{E},
\end{equation}
where $\mathcal{E}$ must vanish if boundary conditions are imposed.  When the boundary manifold $\partial\Sigma$ appearing in \eqref{eq: integrated constraint} is a cut of this boundary $\Gamma$, this decomposition can be employed to write\footnote{Here we assume that $\beta$ is `anomaly-free' along $\xi$, meaning that $\fL_\xi\beta = \sL_\xi \beta+\widehat{\fd\xi}\fins\beta$.}
\begin{equation}\label{eq: boundary integral decomposition}
    \int_{\partial\Sigma}\xi\sins \theta=
     \int_{\partial\Sigma}\left(-\fd(\xi\sins\ell-\hat{\xi}\fins\beta)+(\fd\xi\sins\ell-\widehat{\fd\xi}\fins\beta)+\hat{\xi}\fins\fd\beta-\xi\sins\mathcal{E}\right).
\end{equation}
Restricting to field-independent vector fields ($\delta\xi=0$), Eq.~\eqref{eq: integrated constraint} then becomes
\begin{equation}\begin{split}\label{eq: Hamilton's equation}
    \fd \int_\Sigma C_\xi =
    -\hat{\xi}\fins\Omega_\Sigma
    -\fd \mathcal{H}_\xi^{\partial \Sigma}
    -\int_{\Sigma}\xi\sins E 
    -\int_{\partial\Sigma}\xi\sins\mathcal{E}\, ,
\end{split}\end{equation}
where
\begin{equation}\begin{split}\label{eq: full symplectic form}
    \Omega_\Sigma :=\int_\Sigma\omega - \int_{\partial\Sigma}\delta\beta,
\end{split}\end{equation}
is the presymplectic form of the theory, which can be shown to be independent of the Cauchy slice $\Sigma$ when evaluated on shell (in which case we may leave off the subscript $\Sigma$), and
\begin{equation}\begin{split}\label{eq: full charge}
    \mathcal{H}_\xi^{\partial \Sigma} :=\int_{\partial \Sigma}\left(Q_\xi+\xi\sins\ell-\hat{\xi}\fins\beta\right)
\end{split}\end{equation}
is the charge associated with the flow along $\xi$.  On shell, the equations of motion and boundary conditions, Eq.~\eqref{eq: Hamilton's equation} shows that $\mathcal{H}_\xi$ generates this flow on the (pre)phase space.

\subsection{Perturbative constraints with matter-free background}

Suppose we want to develop a perturbative expansion of the diffeomorphism constraints where $\kappa=\sqrt{32\pi \GN}$ is treated as the perturbative parameter, taking the place of $\varepsilon$ in \\ Sect.~\ref{subsec: perturbative constraints}.  We can use the formalism and notation of that section, except that in this case the Lagrangian, and the constraints themselves, depend \textit{explicitly} on the perturbative parameter. This means that the constraints at each order are obtained as\footnote{We always rescale the constraint by a power of $\kappa$ such that the $\kappa\rightarrow 0$ limit gives a finite contribution.}
\begin{equation}
    C^{(n)}_{\xi}:=\left[\left(\hat{V}\fins\fd + \frac{\partial}{\partial\kappa}\right)^n C_\xi\right]\big|_{\kappa=0}.
\end{equation}
We write expressions for the first- and second-order diffeomorphism constraints in this case of general dependence in App.~\ref{App: perturbative constraints with explicit dependence}.  For a standard gravity action at $O(\kappa^{-2})$, coupled to an $O(\kappa^{-0})$ matter Lagrangian, things are fairly straightforward, as we now explain by outlining how to recover the results reported for that case in Sect.~\ref{sec:gravitonsandmatter}.  After rescaling the Lagrangian by $\kappa^2$, the explicit $\kappa$ dependence in the constraints is now quadratic, and the first- and second-order constraints are then simply
\begin{equation}
    C^{(1)}_{\xi}:=\left(\hat{V}\fins\fd C_\xi\right)\big|_{\kappa=0}
\end{equation}
and 
\begin{equation}
    C^{(2)}_{\xi}:=
    \left[(\hat{V}\fins\fd)^2 C_\xi\right]\big|_{\kappa=0}+\left(\frac{\partial^2 C_\xi}{\partial\kappa^2}\right)\big|_{\kappa=0}.
\end{equation}
Evaluation at $\kappa=0$ drops any dependence on the matter fields from both $\hat{V}\fins\fd C_\xi$ and $(\hat{V}\fins\fd)^2 C_\xi$.  These terms can thus be evaluated by considering only the gravity action.  The first-order term is always exact when evaluated on shell of a background Killing symmetry $\sL_{\xi_s} g^{(0)}_{\mu\nu}=0$, as can be inferred from 
\eqref{eq: first order constraint, general symmetry}.

In the second-order constraint, the $(\hat{V}\fins\fd)^2C_\xi|_{\kappa=0}$ can also be evaluated by considering only the part of the constraint associated with the gravity action, whereas the only role of the matter is in the $\left(\frac{\partial^2 C_\xi}{\partial\kappa^2}\right)\big|_{\kappa=0}$ term of the second-order constraint.  This can then be rewritten as
\begin{equation}
    C^{(2)}_{\xi}:=
    \left[\frac{\sd^2}{\sd\kappa^2} C^{(\text{gravity})}_\xi\right]\big|_{\kappa=0}+\left[\frac{\partial^2}{\partial\kappa^2} C^{(\text{matter})}_\xi\right]\big|_{\kappa=0}.
\end{equation}
It is shown explicitly in App.~\ref{app_lalala} how these terms combine to recover the standard expressions we derived already in Sect.~\ref{sec:gravitonsandmatter}, such as Eq.~\eqref{2ndorder}, yielding:
\begin{equation}
    C^{(2)}_{\xi_s}=\left(4G^{\mu(2)}_{~\nu}(h,h)-2 T^{\mu(0)}_{~\nu}\right)\xi_s^\nu\epsilon^{(0)}_{\mu}
      +\sd B_{\xi_s,\text{EH}}\left[g^{(0)},\Phi^{(2)}\right].
\end{equation}

\subsection{Perturbative constraints with matter background}

Next, we derive the (in)stability conditions for gravitons and matter on a background with non-trivial matter sources, treating $\kappa$ again as a formal parameter (taking the place of $\varepsilon$ in Sect.~\ref{subsec: perturbative constraints}). That is, we revisit the setting of Sect.~\ref{sec_matter} and generalise it to arbitrary generally-covariant theories using the covariant phase space formalism. This overcomes the challenges mentioned in Sect.~\ref{sec_matter} regarding the derivation of the statement that the first-order contribution of any diffeomorphism constraint associated with a Killing field is a pure boundary term, and hence vanishes identically in spatially closed spacetimes. This will assume that the isometries are also symmetries of the matter background.

We recall condition ({$\square$}) in Sect.~\ref{sec_matter} on the rescaling of the matter fields, which now means that, aside from an overall $\kappa^{-2}$ prefactor, there is no further explicit $\kappa$ dependence inside the Lagrangian $L$ (encompassing all field species).
This means that the constraint can be rescaled so that its $\kappa\rightarrow 0$ contribution is finite and no explicit $\kappa$ dependence remains.  Retaining the notation of \eqref{eq:fieldExpansion} but for the moment allowing the background configuration $\Phi^{(0)}:=\Phi|_{\kappa=0}$ to be off-shell, we can return to the expression \eqref{eq: delta C diffeos} to write the first-order constraint density as
\begin{equation}\begin{split}\label{eq: first order constraint, diffeo}
     C_{\xi}^{(1)}
     &= -\xi\sins E\left[\Phi^{(0)};\Phi^{(1)}\right] -\omega\left[\Phi^{(0)};\sL_\xi\Phi^{(0)}, \Phi^{(1)}\right]+ \sd B_{\xi}\left[\Phi^{(0)}; \Phi^{(1)}\right]\,,
\end{split}\end{equation}
while the second-order constraint density is
\begin{align}
    \label{eq: second order constraint, diffeo}
     C_\xi^{(2)}
      =&
      \left(\frac{\extd}{\extd\kappa}\left(-\xi\sins E\left[\Phi;\Phi^{(1)}\right]
      - \omega\left[\Phi;\sL_\xi\Phi^{(0)},\Phi^{(1)}\right]
      +\sd B_\xi\left[\Phi;\Phi^{(1)}\right]
      \right)\right)\bigg|_{\kappa=0} \nonumber\\
      &~
      -\xi\sins E\left[\Phi^{(0)};\Phi^{(2)}\right]
      -\omega\left[\Phi^{(0)};\sL_\xi\Phi^{(1)},\Phi^{(1)}\right]
      -\omega\left[\Phi^{(0)};\sL_\xi\Phi^{(0)},\Phi^{(2)}\right] \\
      &~ +\sd B_\xi\left[\Phi^{(0)};\Phi^{(2)}\right]. \nonumber
\end{align}
Evaluated on a background solution satisfying a symmetry $\sL_{\xi_s}\Phi^{(0)}=0$, these become
\begin{equation}\begin{split}\label{eq: first order constraint, diffeo with sym}
     C_{\xi_s}^{(1)}
     &= \sd B_{\xi_s}\left[\Phi^{(0)}; \Phi^{(1)}\right],
\end{split}\end{equation}
and
\begin{equation}\begin{split}\label{eq: second order constraint, diffeo with sym1}
     C_{\xi_s}^{(2)}
      &=
      -\xi_s\sins\left(E^{(1)}_a \Phi^{a(1)}\right)
      -\omega\left[\Phi^{(0)};\sL_{\xi_s}\Phi^{(1)},\Phi^{(1)}\right] \\
      &+\left(\frac{\extd}{\extd\kappa}\sd B_{\xi_s}\left[\Phi;\Phi^{(1)}\right]
      \right)\bigg|_{\kappa=0}
      +\sd B_{\xi_s}\left[\Phi^{(0)};\Phi^{(2)}\right].
\end{split}\end{equation}
In this form it is easy to see that when integrated on a closed slice, the second-order constraint \eqref{eq: second order constraint, diffeo with sym1} may result in a non-trivial condition on first-order solutions $\Phi^{(1)}$, and a linearisation  instability. This produces a result analogous to Eqs.~\eqref{2ndorder} and \eqref{2ndorderconstraint}, however, now for arbitrary generally-covariant theories on a possibly matter-sourced background, thus in particular encompassing the situation of Sect.~\ref{sec_matter} and resolving the challenges mentioned there.

For purposes of relating to the cross product construction, it is perhaps more informative to work directly with the integrated form \eqref{eq: Hamilton's equation} for a perturbative expansion.  Defining an expansion of the integrated constraint via
\begin{equation}\label{eq: perturbative integrated constraints}
C^{(n)}_{\xi,\Sigma}:=\left(\frac{\sd^n}{\sd\kappa^n}\int_\Sigma C_\xi\right)\big|_{\kappa=0}\,,
\end{equation}
we can write\footnote{Note that in these expressions, the boundary terms on $\partial\Sigma$ may contain multiple contributions if the boundary is disconnected, as will be the case in many important cases (e.g.\ two asymptotic boundaries, or one boundary and a bifurcate Killing horizon).} (off-shell at all orders, for generality)
\begin{equation}\begin{split}\label{eq: first order integrated}
    C_{\xi,\Sigma}^{(1)}
    =&-\Omega_{\Sigma}\left[\Phi^{(0)};\sL_\xi\Phi^{(0)},\Phi^{(1)}\right]-(\delta\mathcal{H}_{\xi,\partial\Sigma})\left[\Phi^{(0)};\Phi^{(1)}\right]\\
    &-\int_\Sigma \xi\sins E\left[\Phi^{(0)};\Phi^{(1)}\right]
    -\int_{\partial\Sigma}\xi\sins\mathcal{E}\left[\Phi^{(0)};\Phi^{(1)}\right],
\end{split}\end{equation}
and
\begin{align}\label{eq: first C2 expression}
    &C^{(2)}_{\xi,\Sigma}
    =-\frac{\sd}{\sd\kappa}(\delta\mathcal{H}_{\xi,\partial\Sigma})\left[\Phi;\Phi^{(1)}\right]\big|_{\kappa=0}-(\delta\mathcal{H}_{\xi,\partial\Sigma})\left[\Phi;\Phi^{(2)}\right] \nonumber\\
    &-\frac{\sd}{\sd\kappa}\Omega_{\Sigma}\left[\Phi;\sL_\xi\Phi^{(0)},\Phi^{(1)}\right]
    \big|_{\kappa=0}
    -\Omega_{\Sigma}\left[\Phi^{(0)};\sL_\xi\Phi^{(1)},\Phi^{(1)}\right]
    -\Omega_{\Sigma}\left[\Phi^{(0)};\sL_\xi\Phi^{(0)},\Phi^{(2)}\right] \nonumber\\
    &-\int_\Sigma \xi\sins \frac{\sd}{\sd\kappa}E\left[\Phi;\Phi^{(1)}\right]\big|_{\kappa=0}
    -\int_{\partial\Sigma} \xi\sins\frac{\sd}{\sd\kappa}\mathcal{E} \left[\Phi;\Phi^{(1)}\right]\big|_{\kappa=0} \nonumber\\
    &-\int_\Sigma \xi\sins E\left[\Phi^{(0)};\Phi^{(2)}\right]
    -\int_{\partial\Sigma} \xi\sins\mathcal{E} \left[\Phi^{(0)};\Phi^{(2)}\right].
\end{align}
If we work on-shell of the equations of motion at the preceding  order for each constraint and boundary conditions at the current order, the last line of \eqref{eq: first order integrated} and the last two lines of \eqref{eq: first C2 expression} can be dropped, and we do this henceforth. For the boundary conditions this means that we impose the same type of boundary conditions at all orders, in line with the fact that the entire exact solution space is defined via some fixed set of boundary conditions.

The first two terms of \eqref{eq: first C2 expression} may be grouped as (minus) the full second-order charge variation $\frac{\sd^2}{\sd\kappa^2}\mathcal{H}_{\xi,\Sigma}\big|_{\kappa=0}$, including terms both quadratic in $\Phi^{(1)}$ and linear in $\Phi^{(2)}$. Alternatively, we may choose to group terms quadratic in $\Phi^{(1)}$ with the other terms and isolate the boundary charge variation $(\delta\mathcal{H}_{\xi,\partial\Sigma})\left[\Phi;\Phi^{(2)}\right]$.  This is natural from the following perspective. First define
\begin{equation}\label{eq: C^[1]}
    C^{[1]}_{\xi,\Sigma}\left[\Phi;\frac{\sd\Phi}{\sd\kappa}\right]:=\frac{\sd}{\sd\kappa}\int_\Sigma C_\xi=\hat{V}\fins \fd\int_\Sigma C_\xi.
\end{equation}
Here, the superscript square bracket reflects the fact that this is just the first-order variation from \eqref{eq: perturbative integrated constraints} prior to evaluating at $\kappa=0$: $C^{(1)}_{\xi,\Sigma}=C^{[1]}_{\xi,\Sigma}\left[\Phi;\frac{\sd\Phi}{\sd\kappa}\right]\big|_{\kappa=0}=C^{[1]}_{\xi,\Sigma}\left[\Phi^{(0)};\Phi^{(1)}\right]$. The second-order integrated constraint can then be expressed as
\begin{equation}\begin{split}\label{eq: alternate C2 expression}
    C^{(2)}_{\xi;\Sigma}&=\frac{\sd}{\sd\kappa}C^{[1]}_{\xi;\Sigma}\left[\Phi;\Phi^{(1)}\right]\big|_{\kappa=0}+
    C^{[1]}_{\xi;\Sigma}\left[\Phi^{(0)};\Phi^{(2)}\right]\\
    &=\frac{\sd}{\sd\kappa}C^{[1]}_{\xi;\Sigma}\left[\Phi;\Phi^{(1)}\right]\big|_{\kappa=0}
    -\Omega_{\Sigma}\left[\Phi^{(0)};\sL_\xi\Phi^{(0)},\Phi^{(2)}\right]-(\delta\mathcal{H}_{\xi,\partial\Sigma})\left[\Phi^{(0)};\Phi^{(2)}\right]\\
    &\qquad\qquad-\int_\Sigma \xi\sins E\left[\Phi^{(0)};\Phi^{(2)}\right]
    -\int_{\partial\Sigma}\xi\sins\mathcal{E}\left[\Phi^{(0)};\Phi^{(2)}\right].
\end{split}\end{equation}
In the second equality we used the fact that $C^{[1]}_{\xi,\Sigma}\left[\Phi^{(0)};\Phi^{(2)}\right]$ is just the first-order constraint evaluated on second-order fields $\Phi^{(2)}$ in place of $\Phi^{(1)}$, the form of which can be taken from Eq.~\eqref{eq: first order integrated}.
Comparing Eqs.~\eqref{eq: first C2 expression} and \eqref{eq: alternate C2 expression} fully on-shell leaves us with two ways to express (the vanishing of) the second-order constraint:
\begin{equation}\label{eq: vanishing C2, v1}
    \frac{\sd^2}{\sd\kappa^2}\mathcal{H}_{\xi_s,\partial\Sigma}\big|_{\kappa=0} = -\Omega\left[\Phi^{(0)};\sL_{\xi_s}\Phi^{(1)},\Phi^{(1)}\right]\,,
\end{equation}
or
\begin{equation}\label{eq: vanishing C2, v2}
    (\fd\mathcal{H}_{\xi_s,\partial\Sigma})\left[\Phi^{(0)};\Phi^{(2)}\right]=\frac{\sd}{\sd\kappa}C^{[1]}_{\xi_s,\Sigma}\left[\Phi;\Phi^{(1)}\right]\big|_{\kappa=0}\,.
\end{equation}
The charge variations on the left hand side of these expressions differ in that the first is the full second-order variation of the boundary charge (containing terms quadratic in first-order perturbations as well as linear in second-order perturbations), while the second is only the variation depending on second-order fluctuations.   
The full content of these two equalities is the same, of course; it is merely a matter of moving quadratic charge variations between the left and the right hand side.\footnote{This is confirmed by looking at the off-shell difference between the two right hand sides:  
\begin{align}
    &\frac{\sd}{\sd\kappa}C^{[1]}_{\xi;\Sigma}\left[\Phi;\Phi^{(1)}\right]\big|_{\kappa=0}
    =-\Omega_\Sigma\left[\Phi;\sL_\xi\Phi^{(1)},\Phi^{(1)}\right]
    \\
    &\quad-\frac{\sd}{\sd\kappa}\left(\Omega_\Sigma\left[\Phi;\sL_\xi\Phi^{(0)},\Phi^{(1)}\right]+\int_\Sigma \xi\sins E\left[\Phi;\Phi^{(1)}\right]+\delta \mathcal{H}_{\xi,\partial\Sigma}\left[\Phi;\Phi^{(1)}\right]-\int_{\partial\Sigma}\xi\sins \mathcal{E}\left[\Phi;\Phi^{(1)}\right]\right)\big|_{\kappa=0}. \nonumber
\end{align}
On some boundaries and for some boundary conditions, the quadratic contribution to the charge variation may vanish identically on shell, in which case there is literally no difference.} 
The expression \eqref{eq: vanishing C2, v1} is in some sense more natural in that  the \textit{full} charge variation does not care about the splitting between orders, which could be parametrised differently, while the right hand side is directly expressed in terms of symplectic flow.  
The second expression clearly divides a boundary charge variation in $\Phi^{(2)}$ from a bulk integral that is quadratic in $\Phi^{(1)}$, and in some contexts provides an easy way to write down the form of that bulk integral explicitly. This discussion will become relevant when contemplating modular flow in such settings in Sects.~\ref{ssec_overall2ndorder} and~\ref{ssec_modularflowagain}. 

It is interesting to consider what happens when $\xi$ is \textit{not} a background symmetry. Then $\Phi^{(2)}$ also appears in a term $-\Omega_\Sigma\left[\Phi^{(0)};\sL_\xi\Phi^{(0)},\Phi^{(2)}\right]$, which generically ruins the known relationship between the bulk integral and a modular flow generator, and also the fact that the second-order fields only enter at the boundary.

Finally, we briefly mention as an example scenario, a particularly crucial case which was treated in the context of establishing first- and second-order constraints in \cite{Hollands:2012sf} and in the context of careful crossed product constructions in \cite{Kudler-Flam:2023qfl}: take $\Sigma$ to be a partial Cauchy surface extending from a bifurcate Killing horizon generated by $\xi_s$, to asymptotic spatial infinity.  In such scenarios, when $\xi_s$ is the horizon-generating Killing vector, the contribution to $\mathcal{H}^{\partial\Sigma}_{\xi_s}$ at spatial infinity is a linear combination of the ADM mass $M$ and black hole  angular momentum $J$.  The contribution at the bifurcate horizon (where $\xi_s=0$) is simply proportional to the black hole area $A$ (or in higher derivative gravity the ``Wald entropy'' \cite{Wald:1993nt}).  The first-order constraint becomes an expression of the first law of black hole mechanics, while the second-order constraint can be expressed either as
\begin{equation}\label{eq: BH first law second order 1}
    \Omega[\Phi^{(0)}; \sL_{\xi_s}\Phi^{(1)},\Phi^{(1)}]
    =\frac{\sd^2 M}{\sd\kappa^2}-\Omega_H\frac{\sd^2 J}{\sd\kappa^2} - 4 K \frac{\sd^2 A}{\sd\kappa^2},
\end{equation}
or, equivalently\footnote{See discussion below Eq.~\eqref{eq: vanishing C2, v2} for discussion of the difference between these charge variations.}
\begin{equation}\label{eq: BH first law second order 2}
    \frac{\sd}{\sd\kappa}C^{[1]}_{\xi_s,\Sigma}\left[\Phi;\Phi^{(1)}\right]\big|_{\kappa=0}
    =M^{(2)}-\Omega_H J^{(2)} - 4 K A^{(2)}\,.
\end{equation}

\subsection{Boundary preserving Killing symmetries}
\label{sec: boundrary preserving}

Let us next consider a variety of forms that the boundary charges can take. Under general conditions on the form of the Lagrangian,~\cite{Iyer:1994ys} showed (see also~\cite{Fursaev:1998hr}) that the charge $Q_\xi$ may be written in the form
\begin{equation}
    Q_\xi = \xi_\mu W^\mu[\Phi] - \fdv{L}{R_{\mu\nu\rho\sigma}}\epsilon_{\mu\nu}\nabla_\rho\xi_\sigma,
\end{equation}
for some $W(\Phi)$ that depends locally on the fields $\Phi$ and their derivatives. Here $L=L_{\text{EH}}+L_{\text{M}}$ is the total Lagrangian, which one may always write in the form
\begin{equation}
    L = L[g_{\mu\nu}, \nabla_\mu R_{\nu\rho\sigma\tau}, \dots,\nabla_{(\mu}\dots\nabla_{\nu)}R_{\rho\sigma\tau\epsilon},\phi,\nabla_\mu\phi,\dots,\nabla_{(\mu}\dots\nabla_{\nu)}\phi],
\end{equation}
i.e.\ as a local function of the metric $g$, the matter fields $\phi$, the Riemann tensor $R_{\mu\nu\rho\sigma}$, and the \emph{symmetrised} covariant derivatives of these objects. One can then take a kind of functional derivative of $L$ with respect to $R_{\mu\nu\rho\sigma}$, as if it were independent of $g$ and $\phi$; this defines
\begin{equation}
    \fdv{L}{R_{\mu\nu\rho\sigma}} = \pdv{L}{R_{\mu\nu\rho\sigma}}-\nabla_\tau\pdv{L}{\nabla_\tau R_{\mu\nu\rho\sigma}} + \dots + (-1)^m \nabla_{(\tau_1}\dots\nabla_{\tau_m)}\pdv{L}{\nabla_{(\tau_1}\dots\nabla_{\tau_m)}R_{\mu\nu\rho\sigma}}.
\end{equation}
For pure gravity, we have $\fdv{L}{R_{\mu\nu\rho\sigma}}= \frac2{\kappa^2}g^{\mu\rho}g^{\nu\sigma}$ and $W^\mu(\Phi)=0$, which reproduces~\eqref{eq: gravitational charge contribution}. A minimally coupled scalar field does not change this, as shown above. In Einstein-Maxwell theory we also have $\fdv{L}{R_{\mu\nu\rho\sigma}}= \frac2{\kappa^2}g^{\mu\rho}g^{\nu\sigma}$, but now we have $W^\mu(\phi)= -\frac12 F^{\alpha\beta}A^\mu\epsilon_{\alpha\beta}$ (as in~\eqref{eq:resultsEM}).

If $\xi$ vanishes on $\partial\Sigma$, then $W$ does not contribute there, so we have
\begin{equation}
    \mathcal{H}_\xi = A_\xi - \int \hat{\xi}\cdot\beta,
\end{equation}
where
\begin{equation}
    A_\xi = \int_{\partial\Sigma} Q_\xi = \int_{\partial\Sigma}\fdv{L}{R_{\mu\nu\rho\sigma}}\epsilon_{\mu\nu}\nabla_\rho\xi_\sigma.
\end{equation}
This happens for example on the boundary of the partial Cauchy surface whose domain of dependence is a de Sitter static patch, as shown in Fig.~\ref{Figure: static patch boost}.

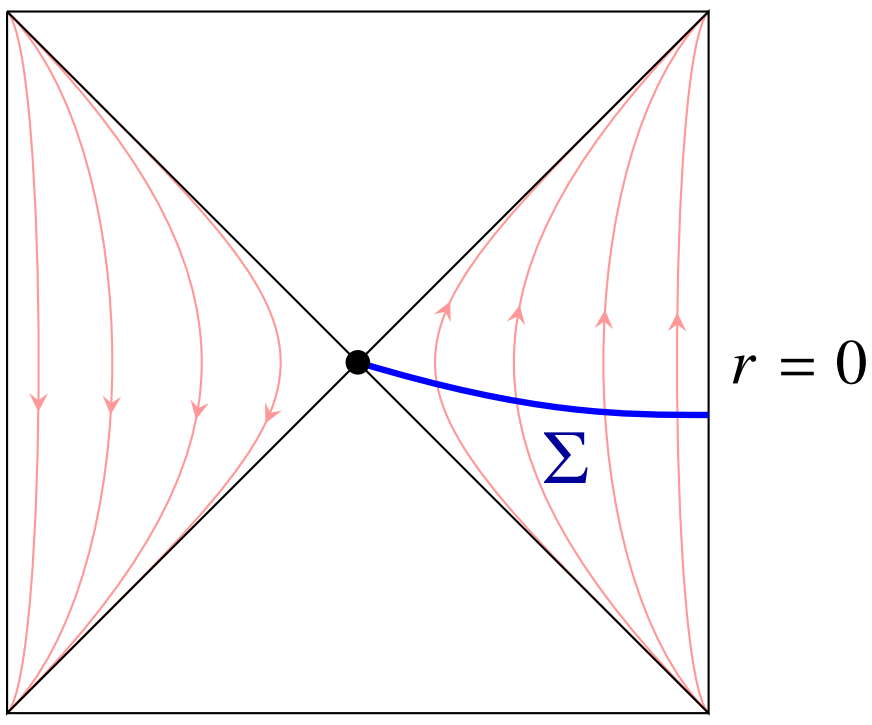
\begin{figure}
    \centering
    \begin{tikzpicture}[scale=1.16]
        \begin{scope}[red!40!white]
            \foreach \i in {0.3,1,1.85,2.6} {
                \draw[postaction={decorate,decoration={markings,mark=at position .57 with {\arrow[scale=1.1]{stealth}}}}] (2,2) .. controls ({2+0.8*\i},{2-0.8*\i}) and ({2+0.8*\i},{0.8*\i-2}) .. (2,-2);

                \draw[postaction={decorate,decoration={markings,mark=at position .57 with {\arrow[scale=1.1]{stealth}}}}] (6,-2) .. controls ({6-0.8*\i},{0.8*\i-2}) and ({6-0.8*\i},{2-0.8*\i}) .. (6,2);
            }
        \end{scope}
        \draw (2,2) -- (6,-2) -- (6,2) -- (2,-2) -- (2,2);
        \draw (2,2) -- (6,2);
        \draw (2,-2) -- (6,-2);
        \draw[very thick, blue] (4,0) .. controls (5,-0.3) and (5.5,-0.3) .. (6,-0.3) node[midway,below,blue!60!black] {\large$\Sigma$};
        \fill (4,0) circle (0.07);
        \node[right] at (6,0) {$r=0$};
    \end{tikzpicture}
    \caption[Boundary-preserving boost de Sitter spacetime]{The boost in de Sitter spacetime preserves the boundary of any of the static patch's Cauchy surfaces $\Sigma$.}
    \label{Figure: static patch boost}
\end{figure}

\subsubsection{Minimal vs non-minimal coupling, and higher-curvature theories}

Let us suppose $\xi$ is a constant surface gravity boost (see~\cite{Jensen:2023yxy}), and $\fdv{L}{R_{\mu\nu\rho\sigma}}=\frac2{\kappa^2}g^{\mu\rho}g^{\nu\sigma}$, as in the case of pure gravity and Einstein-Maxwell theory. Then $A_\xi$ is proportional to the area of $\partial\Sigma$. If we are in pure higher curvature gravity, $\fdv{L}{R_{\mu\nu\rho\sigma}}$ will contain extra contributions from the higher curvature terms in the gravitational action, so $A_\xi$ will not be proportional to the area but some other geometrical quantity. Let us focus for now on Einstein gravity.

For the case of a minimally coupled scalar field, and Einstein-Maxwell gravity, $\fdv{L}{R_{\mu\nu\rho\sigma}}$ is the same as in the pure gravity case, so $A$ is the area. It is reasonable to ask whether this is always the case. In fact, the answer is yes, \emph{so long as} the matter is minimally coupled. Let us be precise about what it means for matter to be minimally coupled to gravity. The Lagrangian of matter on a fixed background geometry may be written as a function of the matter fields and their partial derivatives:
\begin{equation}
    L_{\text{M}} = L_{\text{M}}[\phi,\nabla^{(0)}_\mu\phi,\dots,\nabla^{(0)}_{(\mu}\dots\nabla^{(0)}_{\nu)}\phi],
\end{equation}
where $\nabla^{(0)}$ is the background covariant derivative. Minimal coupling to gravity follows from replacing the symmetrised background covariant derivatives by symmetrised covariant derivatives of the dynamical metric $g$:
\begin{equation}
    \nabla^{(0)}_{(\mu}\dots\nabla^{(0)}_{\nu)}\phi \to \nabla_{(\mu}\dots\nabla_{\nu)}\phi,
\end{equation}
and also using the volume form of $g$ rather than the background volume form. With this \emph{minimal} coupling, one observes that the functional derivative of the matter Lagrangian with respect to $R_{\mu\nu\rho\sigma}$ vanishes, so we have
\begin{equation}
    A_\xi = -\int_{\partial\Sigma} Q_\xi = \int_{\partial\Sigma}\fdv{L_\text{EH}}{R_{\mu\nu\rho\sigma}}\epsilon_{\mu\nu}\nabla_\rho\xi_\sigma.
\end{equation}
Thus, $A_\xi$ is the same as in pure Einstein-Hilbert gravity, when matter is minimally coupled.

By contrast, when matter is not minimally coupled, $A_\xi$ will in general have extra contributions. For example, consider a scalar field conformally coupled to gravity, with Lagrangian
\begin{equation}
    L_{\text{M}} = \qty(-\frac12\nabla_\mu\phi\nabla^\mu\phi-\frac{D-2}{8(D-1)} R\phi^2)\epsilon.
\end{equation}
Then we have
\begin{equation}
    \fdv{L_\text{M}}{R_{\mu\nu\rho\sigma}} = - \frac{D-2}{8(D-1)}\phi^2 g^{\mu\rho} g^{\nu\sigma},
\end{equation}
so $A_\xi$ contains contributions from the scalar field on $\partial\Sigma$. 

\subsection{Stress tensors of the perturbative fields}

In the second-order constraint~\eqref{eq: alternate C2 expression}, some terms are integrals evaluated over the boundary $\partial\Sigma$, while by contrast the term $-\Omega_\Sigma[\Phi^{(0)};\lie_{\xi_s}\Phi^{(1)},\Phi^{(1)}]$ involves a bulk integral over $\Sigma$. This term is the canonical generator of the Killing symmetry $\xi_s$ in the linearised phase space.

For various reasons it can be useful to write this in terms of the integral of a stress tensor, as is often done in field theories. There is not a unique way to do this~\cite{Iyer:1994ys,Fursaev:1998hr}. One possibility involves the `gravitational' stress tensor $T_{\mu\nu}$, defined from the metric equations of motion via
\begin{equation}
    T^{\mu\nu} = 2E^{\mu\nu}_{(g)}.
\end{equation}
Another possibility, which we shall give a bit more detail on now, is what is known as a `canonical stress tensor'. The form $\omega[\Phi^{(0)};\lie_{\xi_s}\Phi^{(1)},\Phi^{(1)}]$ is linear in $\xi_s$ and its derivatives. Since we are assuming that $\xi_s$ is a Killing vector of the background metric, its components obey the first-order differential equation
\begin{equation}
    \lie_\xi g^{(0)}_{\mu \nu} = \nabla^{(0)}_\mu\xi_{s\,\nu} + \nabla^{(0)}_\nu\xi_{s\,\mu} = 0,
\end{equation}
where $\xi_{s\,\mu} = g_{\mu \nu}^{(0)}\xi_s^\nu$. Using this equation we can always rewrite any derivatives of $\xi_s$ normal to $\Sigma$ as linear combinations of $\xi_s$ and its derivatives tangent to $\Sigma$. Then, we can integrate 
\begin{equation}
    \int_\Sigma\omega[\Phi^{(0)};\lie_{\xi_s}\Phi^{(1)},\Phi^{(1)}]
\end{equation}
by parts, in order to write 
\begin{equation}
    -\Omega_\Sigma[\Phi^{(0)};\lie_{\xi_s}\Phi^{(1)},\Phi^{(1)}] = \int_{\Sigma} t_{\mu\nu}\xi_s^\mu \epsilon^\nu + \int_{\partial\Sigma} k_{\xi_s}
\end{equation}
for some $t_{\mu\nu}$, which is the canonical stress tensor, and some $k_\xi$, which is a boundary term resulting from the integration by parts.

\subsection{The overall second-order constraint as a sum of energies}
\label{ssec_overall2ndorder}

We will now write in a physically instructive form the overall second-order constraint~\eqref{eq: alternate C2 expression} associated with a Killing symmetry $\xi_s$ of the background configuration.

In~\eqref{eq: alternate C2 expression} there exist various boundary terms; there is one for each connected component of the boundary. Let us label the different such components by $a=1,2,\dots$, and use $H_a$ to denote the sum of the boundary terms with support on component $a$. If $a$ is fixed by the Killing symmetry, then the corresponding boundary term $H_a$ will simplify as explained in Sect.~\ref{sec: boundrary preserving}. If on the other hand $a$ is not fixed, $H_a$ will take a more complicated form -- but such components of the boundary are typically asymptotic, and global boundary conditions will be imposed at such components, thus simplifying $H_a$ in a separate, theory-dependent way. The partial Cauchy surface for a general subregion will have both kinds of components. For example, partial Cauchy surfaces for one side of the Schwarzschild black hole have one boundary component at the bifurcate horizon, which is fixed by the horizon generating Killing symmetry, and another  component at spacelike infinity, which is not. In general relativity, $H_a$ at the bifurcate horizon will be proportional to its area, and $H_a$ at spacelike infinity will be the ADM Hamiltonian.

Suppose some clocks exist in the interior of the subregion as described in Sect.~\ref{ssec_modflow}, which are only very weakly interacting with the fields, such that we can decompose
\begin{equation}
    -\Omega_\Sigma[\Phi^{(0)};\lie_{\xi_s}\Phi^{(1)},\Phi^{(1)}] = -\tilde\Omega_\Sigma[\Phi^{(0)};\lie_{\xi_s}\Phi^{(1)},\Phi^{(1)}]
    -\sum_i\Omega_i[\Phi^{(0)};\lie_{\xi_s}\Phi^{(1)},\Phi^{(1)}],
\end{equation}
where $\tilde\Omega_\Sigma$ is the contribution of the matter fields and gravitons, and $\Omega_i$ is the contribution of clock $i$. If we write things in terms of a stress tensor $T_{\mu\nu}$, then this corresponds to the decomposition
\begin{equation}
    T_{\mu\nu} = \tilde{T}_{\mu\nu} + \sum_i T^i_{\mu\nu},
\end{equation}
where $T^i_{\mu\nu}$ is the stress tensor of clock $i$ (localised at its worldline if we use the action~\eqref{eq: clock worldline action}), and $\tilde{T}_{\mu\nu}$ is the stress tensor of the rest of the matter fields and gravitons. In any case, one may write the bulk integral contribution to the second-order constraint as $\tilde{H}+\sum_i H_i$, where $\tilde{H}$ is the contribution of the matter/gravitons, and $H_i$ is the contribution of clock $i$.

Thus, one may write the total second-order constraint as a sum of energies
\begin{equation}
    \int_\Sigma C_{\xi_s}^{(2)} = \tilde{H} + \sum_i H_i + \sum_a H_a.
    \label{eq: energy decomposition}
\end{equation}
We may view each $H_a$ as the energy of an additional clock associated with the boundary component $a$. Because $H_a$ is formed using the second-order fields (unlike the other contributions to the constraint), the boundary clocks are effectively independent of the linearised degrees of freedom. So this constraint can really be viewed as the sum of the field energy $\tilde{H}$ with the energies of some clocks labeled by $i$ and $a$.

Note that there is some ambiguity in what we have so far said, because we have not specified which boundary terms are to be included in $\tilde{H}$, and which boundary terms go into the boundary energies $H_a$. One would get different decompositions, depending on how one chooses to define $\tilde{H}$. This is exactly analogous to what happened with Eqs.~\eqref{eq: vanishing C2, v1} and~\eqref{eq: vanishing C2, v2}; neither of these are \emph{a priori} better expressions of the second-order constraint, and both have their advantages. It is hard to say whether there is a \emph{correct} decomposition, in the general case.

For example, if one were to set it to be the canonical generator of $\xi_s$ on the fields, i.e.
\begin{equation}
    \tilde{H} = -\tilde\Omega_\Sigma[\Phi^{(0)};\lie_{\xi_s}\Phi^{(1)},\Phi^{(1)}],
\end{equation}
then each boundary energy would be given by
\begin{equation}
    H_a = -\frac{\sd}{\sd\kappa}(\fd \mathcal{H}^{\partial\Sigma_a}_{\xi_s})[\Phi;\Phi^{(1)}]|_{\kappa=0}
    -(\fd \mathcal{H}^{\partial\Sigma_a}_{\xi_s})[\Phi^{(0)};\Phi^{(2)}],
\end{equation}
where $\partial\Sigma_a$ is component $a$ of $\partial\Sigma$, and 
\begin{equation}\begin{split}\label{eq: full charge one boundary component}
    \mathcal{H}^{\partial\Sigma_a}_{\xi_s} :=\int_{\partial \Sigma_a}\left(Q_\xi+\xi\sins\ell-\hat{\xi}\fins\beta\right).
\end{split}\end{equation}
If, on the other hand, one chose for example to define $\tilde{H}$ in terms of the canonical stress energy:
\begin{equation}
    \tilde{H} = \int_\Sigma t_{\mu\nu}\xi_s^\mu \epsilon^\nu,
\end{equation}
one would have 
\begin{equation}
    H_a = -\frac{\sd}{\sd\kappa}(\fd \mathcal{H}^{\partial\Sigma_a}_{\xi_s})[\Phi;\Phi^{(1)}]|_{\kappa=0}
    -(\fd \mathcal{H}^{\partial\Sigma_a}_{\xi_s})[\Phi^{(0)};\Phi^{(2)}] + \int_{\partial\Sigma_a}k_{\xi_s}.
\end{equation}
In any case, the bulk term $\tilde H$ will only depend on the linear perturbations $\Phi^{(1)}$, whereas the boundary pieces $H_a$ will also include the second-order perturbations $\Phi^{(2)}$.

\begin{figure}
    \centering
    \begin{tikzpicture}[scale=1.16]
        \begin{scope}[red!40!white]
            \foreach \i in {0.3,1,1.85,2.6} {
                \draw[postaction={decorate,decoration={markings,mark=at position .57 with {\arrow[scale=1.1]{stealth}}}}] (2,2) .. controls ({2-0.8*\i},{2-0.8*\i}) and ({2-0.8*\i},{0.8*\i-2}) .. (2,-2);
                \draw[postaction={decorate,decoration={markings,mark=at position .57 with {\arrow[scale=1.1]{stealth}}}}] (2,2) .. controls ({2+0.8*\i},{2-0.8*\i}) and ({2+0.8*\i},{0.8*\i-2}) .. (2,-2);

                \draw[postaction={decorate,decoration={markings,mark=at position .57 with {\arrow[scale=1.1]{stealth}}}}] (6,-2) .. controls ({6-0.8*\i},{0.8*\i-2}) and ({6-0.8*\i},{2-0.8*\i}) .. (6,2);
                \draw[postaction={decorate,decoration={markings,mark=at position .57 with {\arrow[scale=1.1]{stealth}}}}] (6,-2) .. controls ({6+0.8*\i},{0.8*\i-2}) and ({6+0.8*\i},{2-0.8*\i}) .. (6,2);
            }
        \end{scope}
        \draw (0,0) -- (2,2) -- (6,-2) -- (8,0) -- (6,2) -- (2,-2) -- (0,0);
        \draw[decorate,decoration={snake,amplitude=0.7pt,segment length=3pt},gray] (2,2) .. controls (3,1.9) and (5,1.9) .. (6,2);
        \draw[decorate,decoration={snake,amplitude=0.7pt,segment length=3pt},gray] (2,-2) .. controls (3,-1.9) and (5,-1.9) .. (6,-2);
        \draw[very thick, blue] (4,0) .. controls (5,-0.3) and (7,-0.3) .. (8,0) node[midway,below,blue!60!black] {\large$\Sigma$};
        \fill (4,0) circle (0.07) node[above,shift={(0,0.1)}] {\large$\mathcal{B}$};
        \fill (8,0) circle (0.07) node[right] {$i^0$};
        \node[above right] at (7,1) {$\mathscr{I}^+$};
        \node[below right] at (7,-1) {$\mathscr{I}^-$};
    \end{tikzpicture}
    \caption[Cauchy surfaces in extended Schwarzschild spacetime]{In the extended Schwarzschild spacetime, any Cauchy surface $\Sigma$ for one side is bounded by spacelike infinity $i^0$ and the bifurcate horizon $\mathcal{B}$. The bifurcate horizon is fixed by the action of the Killing symmetry, where it acts as a boost. But the action is non-trivial at $i^0$ (it only appears so on the Penrose diagram due to the conformal compactification).}
    \label{Figure: Schwarzschild boost}
\end{figure}
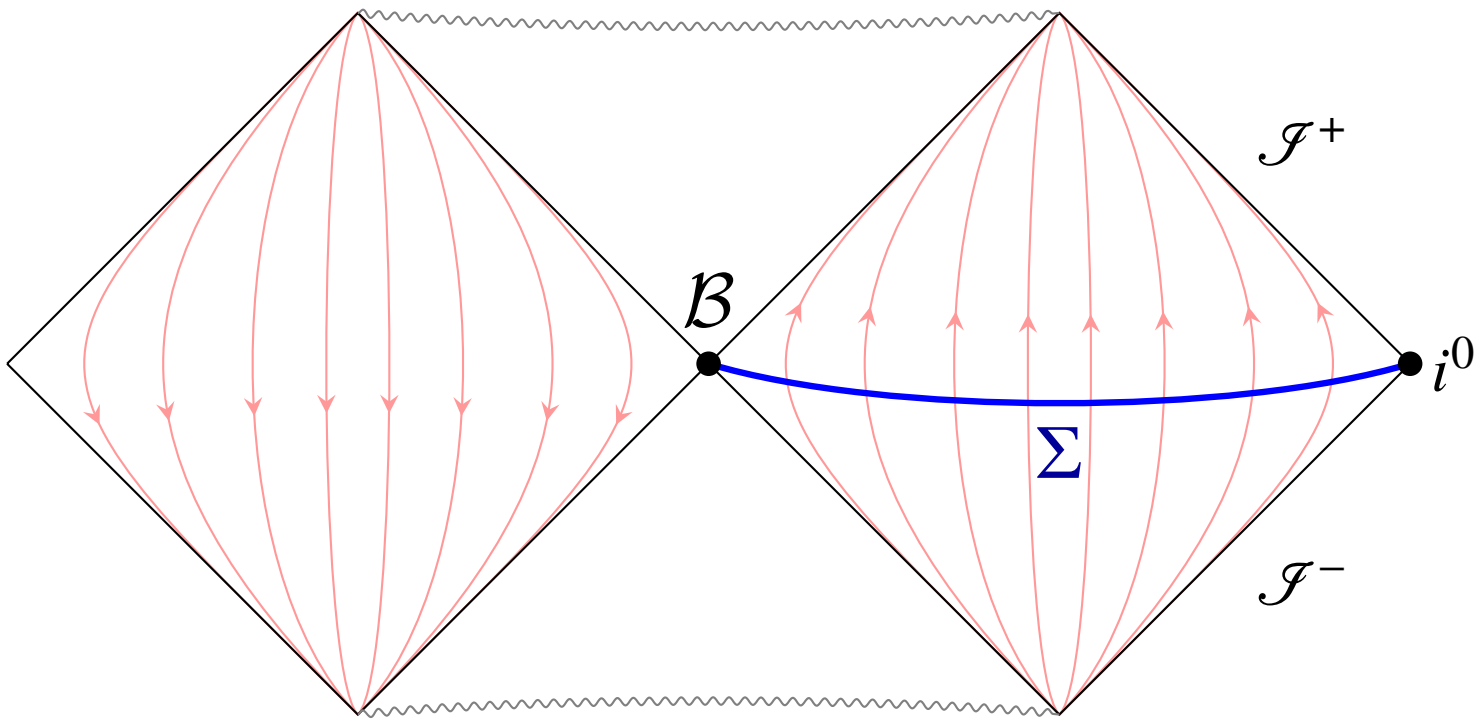

\subsection{Modular flow} 
\label{ssec_modularflowagain}

This sum of energies~\eqref{eq: energy decomposition} is the form of constraint used in~\cite{Chandrasekaran:2022cip,Jensen:2023yxy,Kudler-Flam:2023hkl,Kudler-Flam:2023qfl,Kudler-Flam:2024psh,DeVuyst:2024pop,DeVuyst:2024uvd,Faulkner:2024gst,Aguilar-Gutierrez:2023odp,Chen:2024rpx,Gomez:2023upk,Gomez:2023wrq,Fewster:2024pur,Kolchmeyer:2024fly}. As described in Sect.~\ref{ssec_modflow}, when $\xi_s$ is appropriately chosen, $\tilde{H}$ may be identified with a modular Hamiltonian of the fields~\cite{Sewell:1982zz} (excluding the second-order perturbation $\Phi^{(2)}$). The algebra of operators invariant under this constraint then has the structure of the crossed product with respect to modular flow (or a subalgebra thereof in the case of a non-ideal clock), and such an algebra is type II, and thus has well-defined traces and renormalised entropies. In a semiclassical regime, with an UV regulator, the methods of those papers allow one to roughly speaking approximate the entropy as
\begin{equation}
    S \approx \sum_a\expval{\hat{H}_a} + S_{\text{interior}},
\end{equation}
where $S_{\text{interior}}$ is the von Neumann entropy of the UV-regulated degrees of freedom inside the subregion. This is essentially a generalised entropy formula, with $\sum_a H_a$ taking the role of the area term.\footnote{See \cite{AliAhmad:2024saq} for related discussion of how the area term may be interpreted as a quantum conditional entropy using a non-commutative version of a quantum Bayes' law.}

In a general system, $\sum_a H_a$ will not always agree with the boundary area. Indeed, for the reasons discussed above, its form depends on, for example, whether there are higher-curvature terms in the action and whether there is non-minimally coupled matter. Its form also depends on the choice of boundary conditions imposed on the linearised fields at $\partial\Sigma$. 

Without boundary conditions on the linearised fields, $\sum_a H_a$ is subject to the usual \\ Jacobson--Kang--Myers ambiguities in the covariant phase space formalism~\cite{Iyer:1994ys,Jacobson:1993vj}, so we really do need to fix the boundary conditions in order to get an unambiguous answer for the entropy. Indeed, without appropriate boundary conditions, it is not clear whether one has even defined the subsystem whose degrees of freedom one wishes to study.

Some extra physical principles are required to choose the appropriate boundary conditions. For example, in general relativity with minimally coupled matter, we expect $\sum_a H_a$ to give an area term, so we might design our boundary conditions such that this is the case. By contrast, in higher-derivative theories, or with non-minimally coupled matter, we do not necessarily expect an area term. We need a different way to pick the right boundary conditions. This can be motivated by previous results. For example, if we want the entropy formula to be consistent with AdS/CFT, we might choose boundary conditions such that $\sum_a H_a$ agrees with the Camps-Dong entropy~\cite{Dong_2014,Camps:2013zua}. Alternatively, we may want the entropy formula to be consistent with a generalised second law; then we might choose boundary conditions such that $\sum_a H_a$ agrees with the Wall entropy~\cite{Wall_2015} (the Camps-Dong entropy and Wall entropy do not necessarily disagree). Of course, these would be somewhat indirect methods. There is probably a more fundamental principle which would enable one to pick good boundary conditions; we leave exploration of this for future work.

\section{Gauge theory examples}
\label{sec: gauge theory examples}

We will now illustrate the formalism of Sect.~\ref{sec: Constraints in the covariant phase space} through explicit non-gravitational gauge theories. The results will be discussed here, but explicit calculations we leave for App.~\ref{app: gauge theory examples}.

We will start with Yang-Mills theory, Maxwell, and then 3-dimensional non-Abelian \\ Chern-Simons theory. In both cases, the sole dynamical field is the Lie algebra-valued one-form $A$. We define the curvature spacetime 2-form as
\begin{equation}\begin{split}\label{eq: define F}
    F&:=[\DD,\DD]=\sd A + A\wedge A,
\end{split}\end{equation}
where $\DD:=\sd + A$ denotes the gauge-covariant derivative and $[\cdot,\cdot]$ is the Lie bracket on Lie algebra-valued forms, defined as $[A,\eta]:=A\wedge \eta -(-1)^p\eta\wedge A$ for spacetime $p$-forms $\eta$. 
The infinitesimal gauge transformation associated with a (possibly field-dependent) function $\lambda$ is\footnote{This choice of sign amounts to defining a gauge transformation to be the gauge group element $U = e^{-\lambda}.$}
\begin{equation}
    \delta_\lambda A = \DD\lambda.
\end{equation}
We will denote the field-space vector field generating this transformation as $\hat{X}=\hat{\lambda}$ such that
\begin{equation}\label{eq: infinitesimal gauge action}
    \hat{\lambda}\fins \fd A = \DD\lambda.
\end{equation}
For the perturbative constraint analysis, we will expand the one-form $A$ as in \eqref{eq:fundamentalFieldExpansion}
\begin{equation}
    A = A^{(0)} + \eps A^{(1)} + \frac{1}{2} \eps^2 A^{(2)}  + O(\eps^3).
\end{equation}

In the coming analysis it will be important that $\eps$ is not set equal to the couplings of the non-Abelian theories, i.e.~the Yang--Mills coupling $g$, and $(k/2\pi)^{-1/2}$ with $k$ the level of Chern--Simons theory. In fact, we will set these couplings to unity, in line with the literature \cite{Moncrief:1977hy,Arms1,Arms:1979au,Altas:2021htf,Khavkine:2013iei}. The reason being that unlike Einstein--Hilbert theory with global scaling $\kappa^{-2}$, this does not happen in these theories. The kinetic terms will be zero'th order in their coupling constant while the self-interaction vertices come with powers of the coupling constant. This is to be expected, as in the limit that the coupling is turned off, the gauge connection $A$ should become a free field. 
As a consequence, setting $\eps$ to one of these couplings would mean the lowest-order term $A^{(0)}$ would be a free field. Hence, it cannot be an exact solution to the full interacting theory. This remains true when combined with Einstein--Hilbert theory. There we can do the rescalings $A \to A / \kappa$ and $g \to \tilde{g} = g / \kappa$ to pull out an overall $\kappa^{-2}$ which then becomes global, as argued in Sect.~\ref{sec_matter}. In that case, setting $\eps = \kappa$ poses no problem, but for the same reasons as above it will be a problem when $\eps = \tilde{g}$ as those will still be present and not result in an overall scaling in front of both actions.

In its Abelian versions, one can set $\eps$ equal to the coupling constant. Because just as in gravity, one can pull an overall scaling out of the action, this is due to the lack of self-interaction of the gauge field. It even remains true when coupled to matter, such as in scalar QED where one can pull out an overall $e^{-2}$ through appropriate rescalings, and Einstein--Hilbert gravity where one rescales the metric with some power of the coupling.

\subsection{Yang--Mills}

We start with the Yang--Mills Lagrangian form
\begin{equation}
    \begin{split}
        L^{(\text{YM})} &= -\frac{1}{2} \Tr(F\wedge\star F),\\
    \end{split}
\end{equation}
with $\star$ the usual Hodge dual for a non-dynamical metric.
The constraint density of this theory, computed in App.~\ref{app:YM}, is 
\begin{equation}
    C^{(\text{YM})}_\lambda = \Tr(\lambda \DD \star F),
\end{equation}
with straightforward variation
\begin{equation}
    \delta C_{\lambda}^{\text{YM}}= \Tr\left((\delta\lambda) \DD\star F+\lambda\delta \DD\star F\right).
\end{equation}
Nevertheless, its form in terms of the decomposition \eqref{eq: delta C general 2} is more elucidating as it explicitly separates terms which vanish when the background is symmetric, those which vanish on background solutions, and a boundary term
\begin{equation}
    \begin{split}
        \delta C^{(\text{YM})}_{\lambda} 
    &=-\hat{\lambda}\cdot \omega^{(\text{YM})} + \mathcal{C}^{(\text{YM})}_{\lambda}+\sd B^{(\text{YM})}_\lambda\\
    &=-\hat{\lambda}\cdot \omega^{(\text{YM})} + \Tr(\delta\lambda ~\DD\star F)+\sd\Tr(\lambda \fd \star F)\,,
    \end{split}
\end{equation}
with presymplectic current
\begin{equation}
    \omega^{(\text{YM})} = \Tr(\delta A \wedge \star F).
\end{equation}
With the variation $\delta C^{(\text{YM})}_{\lambda}$ known, we can perform the perturbative constraint analysis of Sect.~\ref{subsec: perturbative constraints} by acting with the field-space Lie derivative along $\hat{V}$ as defined in \eqref{eq: define V} and \eqref{eq:fieldExpansion}. In particular, we will restrict ourselves to the case where the background field is a solution to the equations of motion and is symmetric, and additionally where the gauge transformation parameter is field independent. This amounts to the following three conditions:
\begin{equation}
    \DD^{(0)} \star F^{(0)} = 0, \quad \DD^{(0)}\lambda_s = 0, \quad \fdv{\lambda_s}{A} = 0.
\end{equation}
As shown in detail in App.~\ref{app:YM},
this leads to the following first- and second-order constraint densities
\begin{subequations}
\begin{align}
    \label{eq:YMConstraintFirst}
    C_{\lambda_s}^{(\text{YM},1)} &= \dd \Tr(\lambda_s \star \DD^{(0)} A^{(1)}), \\
    C_{\lambda_s}^{(\text{YM},2)} &= 2\Tr(A^{(1)} \wedge \comm{\star \DD^{(0)} A^{(1)}}{\lambda_s} ) 
    + \dd \Tr( \lambda_s \star \left(\DD^{(0)} A^{(2)} + \comm{A^{(1)}}{A^{(1)}} \right)).
    \label{eq:YMConstraintSecond}
\end{align}
\end{subequations}
As expected from (\ref{eq: first order constraint, general symmetry}, \ref{eq: second order constraint, general symmetry}) the first-order constraint density is a pure boundary term, and the second-order constraint density has the second-order perturbation $A^{(2)}$ appearing only in the boundary term. The latter means that when the boundary term vanishes after integrating $C_\lambda^{(\text{YM},2)}$ over a spatial slice, we are left with a non-trivial condition on the first-order perturbation $A^{(1)}$. This signals a linearisation  instability.

A similar analysis of linearisation  instabilities in Yang--Mills theory has been performed in \cite{Moncrief:1977hy} where they made use of the canonical formalism. Although we used the covariant phase space formalism, the result \eqref{eq:YMConstraintSecond} is consistent with \cite[Eq.~(4.10)]{Moncrief:1977hy} when written in component form. Other works exploring instabilities in the case of Yang--Mills theory are \cite{Arms1,Arms:1979au,Altas:2021htf,Khavkine:2013iei,Arms_1981,arms1981symmetry,Arms:1986vk} with conclusions compatible with ours.

\subsection{Maxwell theory and scalar  electrodynamics}\label{ssec_QED}

Pure Maxwell theory is characterised by the Lagrangian form
\begin{equation}
    L^{(\text{M})} = - \frac{1}{2} F \wedge \star F,
\end{equation}
where $F := \dd A$. Since this is just the Abelian version of the Yang--Mills case, we can straightforwardly use the results computed in the previous subsection. For instance, the constraint density and its variation are simply
\begin{equation}
    C_{\lambda}^{(\text{M})} = \lambda \dd \star F, \quad \delta C_{\lambda}^{(\text{M})} = \delta \lambda \dd \star F + \lambda \delta \dd \star F.
\end{equation}
Similarly, the variation respects the decomposition \eqref{eq: delta C general 2} and is given by 
\begin{equation}
    \begin{split}
        \delta C^{(\text{M})}_{\lambda} 
    &=-\hat{\lambda}\cdot \omega^{(\text{M})} + \mathcal{C}^{(\text{M})}_{\lambda}+\sd B^{(\text{M})}_\lambda\\
    &=-\hat{\lambda}\cdot \omega^{(\text{M})} + \delta\lambda ~\dd \star F +\sd(\lambda \fd \star F)\,,
    \end{split}
\end{equation}
where the Maxwell presymplectic current now takes the form
\begin{equation}
    \omega^{(\text{M})} = \delta A \wedge \star F.
\end{equation}
Taking further Lie derivatives along $\hat{V}$ and imposing the following three conditions
\begin{equation}
    \dd \star F^{(0)} = 0, \quad \dd \lambda_s = 0, \quad \fdv{\lambda_s}{A} = 0,
    \label{eq:maxwellConditions}
\end{equation}
leads us to the perturbative constraint densities
\begin{equation}
    C_{\lambda_s}^{(\text{M},1)} = \dd(\lambda_s \star F^{(1)}), \qquad 
    C_{\lambda_s}^{(\text{M},2)} = \dd(\lambda_s \star F^{(2)}).
\end{equation}
It is not surprising that the second-order constraint density depends only on second-order fields (pure Maxwell theory is linear after all), and in fact is simply proportional to the second-order equation of motion. Even in the absence of a boundary, the integrated constraint imposes no new condition on first-order fields and there is no instability. 

This changes when we add charged matter to the Lagrangian. In that case, it was argued by Higuchi \cite{Higuchi:1991tk} that the charge only appears at second-order in perturbation theory. Let us recast this statement using covariant phase space language.  We show some calculational details in the App.~\ref{app:sED}. The Lagrangian form of scalar electrodynamics (sED) in an arbitrary, fixed spacetime is
\begin{equation}
    L = -\frac{1}{2} F \wedge \star F - ((\DD \phi)^* \wedge \star \DD \phi - m^2 \phi^* \phi \eps), \quad \DD = \dd + iA,
\end{equation}
The current for this theory can be defined covariantly through
\begin{equation}
    \star j = \frac{1}{\sqrt{-g}} \fdv{S_\text{matter}}{A} = i (\phi^* \star \DD \phi - (\star \DD \phi)^* \phi),
    \label{eq:maxwellCurrent}
\end{equation}
which enters the equation of motion as 
\begin{equation}\label{eq: EOM  sED}
    \dd \star F = \star j.
\end{equation}
The addition of this current makes the theory non-linear, even in flat space.
Performing the usual analysis for the Noether current, it turns out to be 
\begin{equation}
    J_\lambda^{(\text{sED})} = \lambda (\dd \star F - \star j) - \dd(\lambda \star F),
\end{equation}
which leads to the identifications
\begin{equation}
    \label{eq:gaussLaw}
    C_\lambda^{(\text{sED})} = \lambda (\dd \star F - \star j), \quad Q_\lambda^{(\text{sED})} = -\lambda \star F.
\end{equation}
When we a consider perturbative analysis, the only background solution for the matter field which is left invariant under gauge transformations  is 
\begin{equation}
    \phi^{(0)} = 0.
\end{equation}
Consequently, the current \eqref{eq:maxwellCurrent} is only non-zero at second-order $j^{(2)}$ since every term is quadratic in the matter field.  The perturbative constraints become
\begin{equation}
    C_{\lambda_s}^{(\text{sED},1)} = \lambda_s ( \dd\star F^{(1)}), \qquad
    C_{\lambda_s}^{(\text{sED},2)} = \lambda_s ( \dd\star F^{(2)}-\star j^{(2)}),
\end{equation}
where $j^{(2)}$ is quadratic in $\phi^{(1)}$.  In the absence of a spatial boundary, the integrated second-order constraint then results in a non-trivial condition on the first-order solutions $\phi^{(1)}$, indicating a linearisation  instability.

\subsection{Chern--Simons}

For our last example, consider Chern--Simons theory in 3d locally being specified by
\begin{equation}
    L^{(\text{CS})} = \frac{1}{2}\Tr(A \wedge \dd{A} + \frac{2}{3} A \wedge A \wedge A).
\end{equation}
The constraint density that appears in this theory, see App.~\ref{app:CS}, is 
\begin{equation}
    C_{\lambda}^{(\text{CS})} = -  \Tr(\lambda F),
\end{equation}
which leads to its variation
\begin{equation}
    \begin{split}
        \delta C^{(\text{CS})}_{\lambda} &= - \Tr(\delta \lambda F + \lambda \delta F) \\
        &=-\hat{\lambda}\cdot \omega^{(\text{CS})} + \mathcal{C}^{(\text{CS})}_{\lambda}+\extd B^{(\text{CS})}_\lambda\\
        &=- \hat{\lambda}\cdot \omega^{(\text{CS})} - \Tr(\delta\lambda~ F)-\sd\Tr(\lambda~ \fd A),
    \end{split}
\end{equation}
with Chern--Simons presymplectic current
\begin{equation}
    \label{eq:CSpresymplcurrent}
    \omega^{(\text{CS})} = - \frac{1}{2} \Tr(\delta A \wedge \delta A).
\end{equation}
As in the Yang-Mills case, we can perturb around a background solution with a symmetry $\hat{\lambda}_s$, requiring
\begin{equation}
    F^{(0)} = 0, \quad \DD^{(0)}\lambda_s = 0, \quad \fdv{\lambda_s}{A} = 0.
\end{equation}
This results in the following two perturbative constraint densities
\begin{equation}
    \label{eq:CSconstraint1}
    C_{\lambda_s}^{(\text{CS,1})} = -  \dd \Tr(\lambda_s A^{(1)}), \qquad 
    C_{\lambda_s}^{(\text{CS,2})} =  \Tr( \comm{A^{(1)}}{\lambda_s} \wedge A^{(1)})
    -  \dd \Tr(\lambda_s A^{(2)}).
\end{equation}
Hence, we again have a pure boundary term for the first-order constraint density, and the second-order perturbation only appearing in the boundary term of the second-order constraint density which signals a linearisation  instability for spatially closed Cauchy slices or suitable boundary conditions. This is consistent with the observation in \cite{Khavkine:2013iei}.

Likewise, we can look at the Abelian version of this theory and find that the second-order constraint density
\begin{equation}
    C_{\lambda_s}^{(\text{ACS,2})} = -  \dd(\lambda_s A^{(2)}) = -  \lambda_s F^{(2)}
\end{equation}
is again simply proportional to the second-order equation of motion which now depends only on the second-order field, thus avoiding a linearisation  instability. This is not surprising as Abelian Chern--Simons theory can be represented as a linear theory.

\section{General subregions}
\label{sec_generalregions}

Let us briefly comment on imposing second-order constraints and crossed product algebras in the generic case of subregions in spacetimes without isometries, which has been considered in \cite{Jensen:2023yxy,Chen:2024rpx}. Our discussion applies, however, also to spacetimes with isometries and boundaries, as instabilities arise in neither of these cases (except for special boundary conditions in the boundary case).

\subsection{Second-order constraints without isometries}
\label{ssec_2connoiso}

A main proposal in \cite{Jensen:2023yxy} is that crossed product algebras and the ensuing von Neumann type conversion occur not only for Killing boost constraints but also for any second-order diffeomorphism constraint associated with a timelike vector that appears boost-like in the vicinity of the entangling surface of interest. This is based on a `geometric modular flow conjecture' saying that the action of such a boost-like constraint will agree infinitesimally with the modular flow of some KMS state (see also \cite{sorce2024analyticity}). It was further argued that one should impose such constraints for consistently embedding the perturbative solution into the full non-linear theory because any higher-order constraint contains contributions that will not commute with the observables of the linearised theory. Linearisation instabilities would thereby provide a misleading justification for only imposing second-order constraints associated with Killing symmetries.

Our exposition of linearisation  instabilities leads to a slightly different picture. In the absence of Killing fields or in the presence of boundaries, a consistent embedding of linearised solutions into the full theory is guaranteed without \emph{any} second-order constraint. There is no \emph{need} to impose higher-order constraints to ensure stability of the solutions and therefore that it is a valid approximation to an exact solution. When no Killing fields are present, conical singularities in the solutions space do not occur in the vicinity of such a solution and in the presence of boundaries they do not occur at all for reasonable boundary conditions \cite{fischer1980structure,Arms:1982ea,Deser:1973zzb,choquet1979maximal}. This is very different from the situation of spatially closed backgrounds with Killing fields, where the imposition of the second-order Taub charge constraints is a \emph{necessary and sufficient} condition for a consistent embedding. While it is true that higher-order constraints contain a dependence on the linearised variables, their non-commutation with linearised observables is suppressed by higher powers of $\kappa$ and so this does not cause problems. Rescaling second-order constraints by $1/\kappa$, and imposing them for vector fields that are not Killing, on the other hand, is asking too much of the linearised theory. 

One may of course impose the second-order boost-like constraints nevertheless. But then one has to justify why it suffices to consider only a single or finite number of second-order constraints and one does not effectively open Pandora's box, given that there are infinitely many second-order constraints, and it is \emph{a priori} unclear why it is consistent to ignore those. In which sense is the entropy discussion obtained by implementing only a finite number of constraints physically relevant in relation to a full diffeomorphism invariance at the given order? The hope is that additional second-order constraints will not affect the crossed product transition from a type $\rm{III}$ to a type $\rm{II}$ algebra \cite{Jensen:2023yxy}. While this appears reasonable, it is not obvious that this will always work. For example, the current generalised entropy discussions based on crossed product constructions invoke Haag duality for the region and its complement to fix the relevant subsystems. However, dressed observables lead to challenges for microcausality when a local dressing is not feasible \cite{Donnelly:2015hta,Donnelly:2016rvo,Hoehn:2025pmx} and this might become an issue when taking care of diffeomorphisms that move or deform the region and its complement, and it is not feasible to fully dress within the region.

By contrast, there is a clear answer to why it is consistent to ignore all but a finite number of second-order constraints for spatially closed spacetimes with Killing symmetries. In the next section, we shall provide a partial one also for the present case without Killing fields, based on whether or not one may be interested in higher-order observables. Nevertheless, this case remains on somewhat less firm grounds than the spatially closed case with isometries.

\subsection{Outline of an algebraic argument for second-order constraints}

Let us give an outline of an operational and algebraic argument for why one may want to impose second- and  higher-order constraints on more general backgrounds.

In the exact theory, all the constraints $C_\xi[\Phi]=0$ have to be imposed. Let us expand this equation order by order in the field perturbations, like we have been doing throughout the chapter:
\begin{equation}
    C_\xi[\Phi^{(0)}] + \kappa C^{(1)}[\Phi^{(0)},\Phi^{(1)}] + \frac12\kappa^2 C^{(2)}[\Phi^{(0)},\Phi^{(1)},\Phi^{(2)}] + \dots = 0.
\end{equation}
Thus, looking order by order in $\kappa$, which we treat as a formal parameter, we have a series of constraints $C^{(n)}=0$. Each constraint $C^{(n)}$ depends on $\Phi^{(i)}$ up to at most $i=n$. Let us fix the background to some on-shell configuration, $C_\xi[\Phi^{(0)}]=0$.

Previously in the chapter we have mostly been concerned with solving the constraints up to $n=2$. By contrast, here let us imagine that we solve the constraints to all orders. If we do so, we do not need to treat $\xi$ in a $\kappa$-dependent way. Indeed, if we were to use $\xi = \sum_k \kappa^k \xi^{(k)}$, then Taylor expanding $C_\xi[\Phi]=0$ would just result in a series of constraints which are linear combinations of the original ones $C^{(n)}=0$ above -- so imposing $C^{(n)}=0$ for all $n$ suffices to also satisfy the constraints for $\kappa$-dependent $\xi$. Simultaneously, we do not need to worry about whether the action of the diffeomorphism $\xi$ preserves the background -- since, if we wanted, we could just exchange $\xi$ for $\kappa\xi$, and get the same set of constraints $C^{(n)}=0$.

Let us comment on the fact that we are treating $\kappa$ as a formal parameter, rather than just a small number. This is an appropriate thing to do if we want to construct the strict $\kappa\to 0$ theory. As we vary $\kappa$, we change through different finite $\kappa$ theories, and for fixed $\Phi^{(i)}$, we get a trajectory through states in different theories (with different $\kappa$). Then, taking $\kappa\to 0$, and following along to the endpoint of this trajectory, we get a state in the strict $\kappa\to 0$ theory. For this to be consistent, we need the states to satisfy $C=0$ at all points along the trajectory, which is what requires us to impose $C^{(n)}=0$.

Suppose we are only interested in observables formed out of the leading-order perturbations of the fields $\Phi^{(1)}$. Let us call the algebra of such observables $\mathcal{A}^{(1)}$. We need to impose the constraints on such observables. However, the way in which we do this differs for each constraint, depending on whether that constraint depends on the higher-order fields $\Phi^{(i)}$ or not. In particular, the constraint $C^{(1)}$ only depends on $\Phi^{(1)}$, so in the algebra $\mathcal{A}^{(1)}$ we should impose this constraint by restricting to those observables which commute with $C^{(1)}$. On the other hand, $C^{(i)}$ for $i>1$ (generically) depends on the higher-order fields also, and, so long as there is sufficient kinematical freedom in the higher-order fields (and there are no linearisation  instabilities), we do not need to directly impose this constraint on the algebra $\mathcal{A}^{(1)}$. Indeed, we can simply just assume that the higher-order fields solve this constraint, for any possible configuration of $\Phi^{(1)}$. Thus, we (generically) only need to directly impose $C^{(1)}=0$, if we are only concerned with observables depending on $\Phi^{(1)}$.

In special cases, the higher-order constraints may simplify in such a way that they only depend on the lower-order fields. This is exactly what happens when the background $\Phi^{(0)}$ has isometries in a spatially closed universe; then, as explained previously in the chapter, for each isometry the corresponding $C^{(2)}$ only depends on the first-order perturbations $\Phi^{(1)}$. Now we can no longer satisfy $C^{(2)}=0$ by assuming that the higher-order fields solve it. We must instead impose it directly on the algebra $\mathcal{A}^{(1)}$, by restricting to observables which commute with it. Thus, in the case of backgrounds with isometries, observables in $\mathcal{A}^{(1)}$ should commute with $C^{(1)}$ for all $\xi$, and they should also commute with $C^{(2)}$ for $\xi$ which are isometries. This is an algebraic version of linearisation  instability.

To reiterate, when there are no linearisation  instabilities, $C^{(2)}$ need not be directly imposed on $\mathcal{A}^{(1)}$. However, we can make $C^{(2)}$ relevant again, for all $\xi$ and for all backgrounds by \emph{enlarging} the set of observables in which we are interested. In particular, suppose we now wish to consider observables which are allowed to depend on the \emph{second-order} parts of the fields $\Phi^{(2)}$, as well as the first-order parts $\Phi^{(1)}$. Let us call this algebra $\mathcal{A}^{(2)}$. Then, $C^{(1)}$ and $C^{(2)}$ now always depend on all the fields under consideration, and should hence always be imposed directly: we must restrict to observables in $\mathcal{A}^{(2)}$ which commute with both $C^{(1)}$ and $C^{(2)}$, for all $\xi$. Generically, the higher-order constraints $C^{(i)}=0$, $i>2$, need not be imposed directly (although, by the same reasoning as above, in special cases they may need to be imposed directly, if they simplify such that they only depend on the fields up to second order).

This appears to be a partial justification for imposing second-order constraints in general subregions, as for example is done in~\cite{Jensen:2023yxy,Faulkner:2024gst,Kudler-Flam:2023qfl,KirklinGSL}. There, the second-order fluctuations of the area of the boundary of a region are explicitly included in the algebra of observables -- meaning one should therefore impose $C^{(2)}$ directly, regardless of the presence of linearisation  instabilities. Ultimately, this is responsible for the crossed product structure of the algebras they considered. 

But there are still many things which are not completely clear: in particular, only one second-order observable is included (the area), and $C^{(2)}$ for only one $\xi$ is imposed (a boost). These two facts are no doubt related to each other. But more generally, it would be well motivated to include \emph{all} second-order observables, and to impose $C^{(2)}$ for all $\xi$. It remains to be seen whether this can be consistently done, as indicated in Sect.~\ref{ssec_2connoiso}. As an intermediate case, one might be interested in observables which already identically commute with $C^{(2)}$ for all but finitely many $\xi$. Then one would only have to directly impose $C^{(2)}$ for the finitely many left over $\xi$. This would somewhat simulate what happens in the case of linearisation  instabilities, where finitely many second-order constraints must be imposed on the first order variation $\Phi^{(1)}$. Again, it is not clear that there is a general systematic way to achieve this kind of setup.

\section{Conclusion}
\label{sec_conc}

In this chapter, we have explored the potential justifications for imposing the kinds of constraints which were employed in recent studies of the properties of von Neumann algebras of gauge-invariant observables in gravitational subregions -- namely that they are type II, and thus have well-defined von Neumann entropies (up to a state-independent constant). These studies were performed within the setting of perturbative gravity, but, as we have argued, the relevant constraints only appear at second order in perturbation theory. One needs to justify carefully why one should nevertheless impose them on the first-order fields.

In particular, we have pointed out that `linearisation instabilities' are a fairly robust justification for the imposition of these constraints. These occur in spatially closed spacetimes, when perturbing around backgrounds with symmetries. They are extra conditions that must be imposed on the linear-order perturbations of the fields, in order for the perturbative theory to be consistent with non-perturbative physics. More precisely, for each Killing symmetry there is an associated second-order constraint which is quadratic in the first-order field perturbations. There can only be finitely many independent Killing symmetries, so there are finitely many independent such constraints. Imposing these second-order constraints is typically a necessary and sufficient condition for the first-order field perturbations to be integrable to some exact field configuration.

We examined two cases: when the background matter is in a vacuum configuration, and when the background matter is non-trivial. We developed a uniform and systematic formalism for understanding the instabilities, using the powerful covariant phase space framework. Our methods reproduce known results in the case of general relativity minimally coupled to matter. But they are also capable of describing what happens in much more general theories. Our treatment applies equally well to diffeomorphisms and local Abelian or non-Abelian gauge symmetries, and we have described various examples of this. We have thus shed light on the universal structures underlying linearisation  instabilities in non-linear gauge theories and gravity.

Our results also make clear that linearisation  instabilities are not present if spacetime is not spatially closed (and reasonable boundary conditions are imposed), or the background configuration does not have symmetries. Then the first-order constraints are all that needs to be imposed on the linearised fields. So in this case the theory is linearisation  stable, meaning linearisation  instabilities cannot be used as a justification for imposing the second-order constraint on the first-order fields. 

Since linearisation  instabilities are only present in the spatially closed, symmetric background case, it is natural to ask what the justification would be for imposing these constraints in more general subregions. We provided some initial exploratory discussion on this issue. But it remains an important open question, and one which must be answered in order to obtain a full understanding of the scope of gravitational crossed product constructions.

In any case, we have also shown how second-order constraints may in general be written as a sum of several contributions: an integral over each component of the boundary $\partial\Sigma$ of the relevant Cauchy surface $\Sigma$, a contribution from any clocks or more general QRFs which may be present in $\Sigma$, and a bulk integral over $\Sigma$ containing contributions from the remaining fields. The boundary contributions are the only ones which depend on second-order perturbations. Imposing invariance under the full second-order constraint is what then leads to a crossed product algebra. This may be done for general gauge symmetries as well as gravitational ones, i.e.\ diffeomorphisms. But diffeomorphisms have a special status, because the modular flow of the fields is, in certain states, a diffeomorphism. Thus, in these cases the crossed product construction causes modular flow to be inner, which is what is responsible for the type III to type II conversion of the algebra of observables. It is unlikely that a similar type reduction will occur when imposing invariance under the constraints associated with general gauge symmetries. However, an interesting intermediate case is that of tetrad gravity, which has both diffeomorphisms and local Lorentz transformations as gauge symmetries. Modular flow, which typically acts as some kind of boost, would presumably have a non-trivial component within both of these kinds of gauge symmetry. We leave exploration of this to future work.

\chapter{On the relation between perspective-neutral, algebraic, and effective QRFs}
\label{ch:equivalence}

Up to now, we have only considered the perspective-neutral approach to QRFs as this is the one which connects most naturally 
to the gravitational algebra and entropy discussion in Ch.~\ref{ch:crossedProduct} due to treating the symmetries as gauge. Of course, there are other approaches, each having its own scope, strengths and weaknesses.
One particular difficulty of the PN approach is the explicit construction of the physical Hilbert space. This can be circumvented by relying on the algebraic approach to quantum mechanics instead, 
leading to the \emph{algebraic} \cite{QDSR,AlgebraicPoT,AlgebraicClocks} and \emph{effective semiclassical} formalisms \cite{EffectiveEq1, EffectiveEq2,EffectiveConstr, EffectiveConstrRel, Bojowald:2009jk, EffectivePoT1, EffectivePoT2, Hohn:2011us, SemiclassicalLie} of QRFs, which both 
also treat the symmetries as gauge. In fact, the latter preceded the PN approach.

In the algebraic approach, the focus is on the operator algebra and states are considered complex linear functionals on this algebra, whilst in the effective semiclassical approach 
we treat a quantum system with classical phase space techniques, at least semiclassically. In a similar vein as in the PN approach, 
the constraint can be implemented on the states and on the algebras through constructing Dirac observables and functionals which are positive on this algebra, such that a 
probabilistic interpretation can be acquired. QRFs are then introduced through means of a gauge fixing procedure.

The aim of this chapter is to discuss these two other approaches and prove their equivalence to the PN approach, at least for ideal QRFs, which we summarise in the diagram
\begin{equation}
    \label{eq:quinternity}
    \begin{tikzcd}[column sep=3em, row sep=6em, every label/.append style = {font = \small}]
        & \boxed{\mathrm{Perspective-neutral}}\arrow[Leftrightarrow,swap, font=<12pt>]{dl}{\omega_{R | \rho}(.) = \expval*{(\mathds{1}_S \otimes \dyad{\rho})(.)}{\Psi}} \arrow[Leftrightarrow, "\footnotesize Truncation preserves \\ \footnotesize Dirac observables", align=center,font=<large>]{dr}{} & \\
        \boxed{\mathrm{Algebraic}} \arrow[Leftrightarrow,swap]{rr}{\text{Truncate to } \hbar^{M/2}} & & \boxed{\mathrm{Effective~semiclassical}}
    \end{tikzcd}
\end{equation}
This will be established by showing that they lead to equivalent expectation values, and that similarly QRF transformations can be defined when multiple frames are present. 
In fact, the QRF transformations we will establish go beyond what was known in the literature surrounding the algebraic approach.

An application of this is to study the QRF covariance of uncertainties and covariances, which are simpler to compute in the 
algebraic and effective approaches than in the Hilbert state-based ones. In fact, the latter was considered in \cite{Suleymanov:2025nrr} and we show that similar results can be achieved 
quite straightforwardly through the effective approach in a more general way.

Finally, we pave the way for an equivalence beyond ideal frames, by discussing at length the properties of the physical projector and the 
gauge fixing operation. This leads to a better definition of changing reference frame/gauge in the algebraic picture.

Besides putting some order in the QRF landscape by proving the equivalence between these three, at least for ideal frames, it also provides a stepping stone to extending the QRF framework to QFTs where it becomes even harder to build the physical Hilbert space. 
The extension based on this equivalence will be discussed in the next chapter, and can essentially be thought of as combining the classical covariant phase space with the effective semiclassical approach we will discuss shortly.

The contents of this chapter are based on the paper \cite{DeVuyst:2025ezt}. Note that the review about the perspective-neutral approach, including 
QRF transformations, has been moved to Sect.~\ref{sect:trinity}.\footnote{We reintroduce factors of $\hbar$ throughout this chapter as this is important for the effective semiclassical approach.}

\section{Introduction}

Let us zoom out again and take a bird's eye view of the QRF formalism landscape. In Ch.~\ref{ch:intro}, we mentioned that there are several 
ways to deal with symmetries in quantum systems. They differ mostly in how symmetries are implemented, for instances are they treated as gauge or not. 
Hence, with seven \emph{a priori} distinct QRF approaches, the need for some order among them arises, and this will be the key topic of this chapter. 
What are the relations and the precise differences between them? And what are the precise scope and range of applicability of each approach? Given the different meanings ascribed to symmetries and QRFs in different physical contexts, 
it is clear that there can be no `one-fits-all' approach to QRFs and the inequivalence between some approaches is physically appropriate. For example, some key consequences of the different ways of implementing symmetries between the quantum information, 
operational and perspective-neutral approaches have been discussed in \cite[Sect.~II]{Hoehn:2023ehz} (see also \cite{Krumm:2020fws}) and will be further illustrated in \cite{Castro-Ruiz:2025yvi}. 
The perspectival and perspective-neutral approaches have been shown to be equivalent for the special case of \emph{ideal} QRFs \cite{Vanrietvelde:2018pgb,Krumm:2020fws,Hoehn:2021flk,delaHamette:2021oex}, characterised by featuring perfectly distinguishable orientation states but are inequivalent for non-ideal QRFs with fuzzy orientation states \cite{delaHamette:2021oex,Hoehn:2019fsy}. 
This is because the perspectival approach works in the case of fuzzy frames with Hilbert spaces that are bigger than permitted by gauge invariance \cite{delaHamette:2021oex,delaHamette:2020dyi}. 
However, one would hope that approaches treating symmetries in the same way (yet use different formalisms) ultimately agree on the description of physics. As noted, the effective, algebraic and perspective-neutral approaches share the feature of treating the external frame transformations as gauge and their relation is precisely the question we will set out to answer in this work.

In canonical formulations, treating symmetries as gauge means eliminating unobservable degrees of freedom by imposing quantum constraints \emph{\`a la} Dirac, recall Sect.~\ref{sect:DiracQuant}.
The three approaches we will henceforth be interested in implement this program in different ways:
\begin{enumerate}
    \item The \emph{perspective-neutral (PN) framework} \cite{delaHamette:2021oex,Hoehn:2023ehz,Hoehn:2019fsy,Hoehn:2020epv,Chataignier:2024eil,Hohn:2018toe,Hohn:2018iwn,AliAhmad:2021adn,Hoehn:2021flk,Carrozza:2024smc,Giacomini:2021gei,Castro-Ruiz:2019nnl,delaHamette:2021piz,Vanrietvelde:2018dit,Vanrietvelde:2018pgb,Suleymanov:2023wio,DeVuyst:2024pop,DeVuyst:2024uvd,Hoehn:2023axh,Araujo-Regado:2025ejs,Suleymanov:2025nrr} directly implements constraint quantisation at the Hilbert space level. The external, frame-independent, internally accessible physics is encoded in the physical Hilbert space built using solutions to the quantum constraints. This constitutes an internal QRF perspective-neutral structure that encodes and links all the internal QRF perspectives, much like a manifold links coordinate descriptions. Internal QRF perspectives are then created either by constructing relational observables or reduced Hilbert spaces, with explicit reduction maps connecting them to the perspective-neutral view.\footnote{The technique used to impose the constraint is that of \emph{Refined Algebraic Quantization }\cite{Giulini:1998kf,Giulini:1998rk,Landsman:1993xe,Higuchi:1991tm,Marolf:2000iq}, but the PN approach goes further by also linking it to the various perspectival spaces.}
    \item The \emph{effective semiclassical approach} \cite{EffectiveEq1, EffectiveEq2,EffectiveConstr, EffectiveConstrRel, Bojowald:2009jk, EffectivePoT1, EffectivePoT2, Hohn:2011us, SemiclassicalLie}
is based on canonical quantum phase space methods, where quantum states are replaced by the expectation values, variances, and higher-order moments that they assign to some 
complete collection of kinematical observables. This quantum phase space inherits a Poisson structure from expectation values of the commutator. One then employs the semiclassical approximation to truncate the degrees of freedom at some order in $\hbar$, and applies essentially classical methods for treating gauge freedom associated with frame transformations.
    \item The  \emph{algebraic approach} \cite{QDSR,AlgebraicPoT,AlgebraicClocks} is essentially an extension of the effective approach beyond the semiclassical approximation.\footnote{The distinct operational approach \cite{Miyadera_2016,Loveridge_2017,Loveridge:2017pcv,Carette:2023wpz,Fewster:2024pur,Riera:2024ehk,Glowacki:2024evf}, as well as the von Neumann algebra based approach in \cite{AliAhmad:2024wja,AliAhmad:2024vdw} may likewise be called algebraic approaches with their starting point also being observable algebras. The key difference is that these approaches do not implement constraints on states in contrast to here. When we refer to the algebraic approach, we strictly mean the constrained-based one formulated in \cite{QDSR,AlgebraicPoT,AlgebraicClocks}, as it was previously called that way.} As in the effective approach, one focuses on the algebra generated by a complete set of kinematical observables, with quantum states now provided by linear functionals on this algebra, characterised by the values they assign to kinematical algebra elements. Constraints are solved by placing restrictions on these values, while the freedom to choose a QRF perspective takes the form of gauge orbits on the space of quantum states.
 \end{enumerate}

Our key result is the equivalence of these three approaches in the
setting in which they can currently be jointly applied. This is essentially the case of \emph{ideal} QRFs associated with a one-dimensional gauge group, corresponding to a single constraint of the form
\begin{equation}\label{eq:con1}
    \hat{C} = \hat{G}_S  + \sum_i \hat{p}_i \,, 
\end{equation}
consisting of mutually commuting generators of the observed system $\hat{G}_S$ and one or more reference systems $\hat{p}_i$, describing their transformation under external frame transformations. In line with their idealness, the spectrum of the $\hat{p}_i$'s is the full real line $\sigma_i := \text{Spec}(\hat{p}_i) = \mathds{R}$. While our explicit argument is thus presented for a reference frame with a non-degenerate spectrum, we argue in detail that the equivalence still holds for reference frames with degenerate generators, degeneracy-sector-by-degeneracy-sector. The PN framework applies to general non-ideal reference frames (and general unimodular groups \cite{delaHamette:2021oex}), the configuration measurements of which need not be projective. In this case, the frame configurations correspond to a positive operator-valued measure  rather than a self-adjoint orientation operator. Because the algebraic and the effective semiclassical approaches in their current formulation explicitly rely on self-adjoint orientation observables, they require a non-trivial extension in order to cover non-ideal reference frames.  On the other hand, an advantage of the algebraic and effective approaches is that their current formulation naturally encompasses the case when the observed system $S$ and QRFs $i$  couple, leading to `interaction' terms in~\eqref{eq:con1}. A direct comparison of the three approaches for non-ideal frames and `interactions' thus requires additional work that we will comment on towards the end of this article.

A powerful feature of the PN framework is the availability of explicit transformations of both states and observables from one reference frame into another. Semiclassically, this is also true for expectation values of observables in the effective approach, where frame changes are formulated using gauge transformations \cite{EffectivePoT1,EffectivePoT2,Hohn:2011us}. Like its effective counterpart, the algebraic approach possesses a well-defined notion of frame-choice-related gauge transformations. However, up until now, the focus within this approach has been on fixing those freedoms to extract physically meaningful relations rather than on exploiting gauge flows to transform between frames. Here we use the equivalence between the three approaches and the QRF transformation machinery from the PN framework to further study frame transformations in algebraic and effective settings, finding that, at semiclassical order, the older effective frame changes \cite{EffectivePoT1,EffectivePoT2,Hohn:2011us} encode the same information as those of the PN framework. Since we formulate this for ideal QRFs, this also means that, at semiclassical order, the effective QRF transformations agree with those of the perspectival approach \cite{Giacomini:2017zju,delaHamette:2020dyi}, which, as noted above, agrees with the PN framework in that case. For non-ideal QRFs, however, we anticipate this agreement to break down due to the insistence of the effective approach on constraint implementation like the PN framework.

Altogether, our analysis therefore brings some clarity into the relation between four of the seven approaches to QRFs. The equivalence of the three constraint-based approaches and the fact that they have advantages in different settings can also be viewed as expanding the arsenal of mathematical tools for that case. The PN framework previously linked three \emph{a priori} distinct formulations of relational physics, namely that of relational observables on the gauge-invariant Hilbert space, the Page-Wootters formalism \cite{1984IJTP...23..701W,Page:1983uc} and a certain quantum deparametrisation, altogether dubbed the `trinity' \cite{Hoehn:2019fsy,Hoehn:2020epv,Chataignier:2024eil,delaHamette:2021oex}. 
Adding the effective and algebraic formulations to this, the trinity thus turns into a `quinternity', at least for ideal QRFs.

As an immediate physical application of the QRF transformations, we further explore the frame dependence of uncertainties and covariances. This effect was recently studied within the PN framework in~\cite{Suleymanov:2025nrr} in the example of a translationally invariant system, where it was found that  under a QRF transformation, the uncertainty of a system observable as computed in one perspective gains additional terms proportional to the covariance with other observables within the original frame.\footnote{Uncertainties (but not covariances) in the setting of the operational approach to QRFs  were also recently explored in \cite{Riera:2024ehk}.} We note that the effective semiclassical approach is especially well-suited for looking at frame dependence of uncertainties and covariances, which are the basic quantities of interest within this approach. In fact, some frame covariance effects of uncertainties and fluctuations already appeared in the earlier work \cite{EffectivePoT1,EffectivePoT2,Hohn:2011us}, though not in quite as general a form.  Using a new formulation of QRF transformations derived for the effective approach, we obtain general frame transformations for uncertainties and covariances, which reproduce the findings of~\cite{Suleymanov:2025nrr} when applied to the same translation-invariant model.

Lastly, we reconcile one further aspect that \emph{a priori} appears quite differently in the three approaches: broadly speaking, within the PN framework, the relational nature of physically meaningful information manifests itself through the existence of multiple maps from physical states to reduced Hilbert spaces complemented by maps from observed system's degrees of freedom to invariant observables -- these maps are labeled by the choice of a particular reference system and of its configuration. Within the algebraic and the effective semiclassical approaches to QRFs one focuses entirely on the values assigned by quantum states to \emph{a priori} non-invariant observables and relationality appears in the form of continuous gauge flows on those values that need to be fixed by specifying the values assigned by states to a reference observable. We explicitly reconcile these two manifestations of relationality by constructing a direct analogue of algebraic states within the PN framework.

Let us summarise the structure of the chapter: 

\textbf{Sect.~\ref{sect:approaches}} reviews the main features of the three approaches that are important to our discussion, emphasising the close relation between the algebraic approach and the effective semiclassical treatment. As an illustration, we apply all three formalisms to a one-dimensional translationally invariant system.  

\textbf{Sect.~\ref{sect:equivalence}} demonstrates the equivalence of the three approaches for ideal reference frames that are non-degenerate or have fixed degeneracy sectors. We do this by explicitly linking the Page--Wootters portion of the PN framework with the algebraic approach, which then also extends to the semiclassical effective construction. 

\textbf{Sect.~\ref{sect:switchingIdeal}} shows the relation between ideal QRF transformations in the PN framework and the older effective approach and uses this to derive them for the algebraic approach and extend them for the effective formalism.
The laws for transforming variances and moments of the effective treatment are then applied to the discussion of frame dependence of uncertainties and variances in \textbf{Sect.~\ref{sect:rel}}. 

In \textbf{Sect.~\ref{sect:generalGaugeFreedom}} we describe the way in which reference-frame-related gauge freedom within the PN framework can be shifted onto the generalised matrix elements of non-invariant operators in a way that parallels the gauge dependence of quantum states in the algebraic approach.

We summarise our findings and offer an outlook for future work in \textbf{Sect.~\ref{sect:discussion}}. 
The interested reader will find details of some of our calculations as well as additional examples in App.~\ref{app:equivalence}.

\section{Overview of the three approaches}
\label{sect:approaches}

The approaches discussed in this section will be used to treat quantum systems with a single constraint. We assume that the kinematical degrees of freedom of the system are represented on the kinematical Hilbert space $\mathcal{H}$, and that the constraint that generates the frame transformation has been promoted to a self-adjoint operator $\hat{C}$ on $\mathcal{H}$. 
All of the approaches attempt to implement the Dirac constraint quantisation condition
\cite{dirac1967lectures,Henneaux:1992ig}
\begin{align} 
    \hat{C} |\psi \rangle =0 \ .
\end{align}
The starting point of the upcoming analysis in terms of the kinematical Hilbert space and kinematical algebra factorisation 
is the same as in Sect.~\ref{sect:trinity} except for three additional assumptions
\begin{itemize}
    \item $\hat{G}_S = \hat{G}_S^* \in \mathcal{A}_S$
    \item $\hat{G}_R = \hat{G}_R^* \in \mathcal{A}_R$
    \item $\hat{a}\in \mathcal{A}_{\rm kin}$\ $\Rightarrow$ $\hat{a}=\sum_{i=1}^N \hat{a}_{S\,i} \hat{a}_{R\, i}$\ for some  $\hat{a}_{S\, i } \in \mathcal{A}_S$,  $\hat{a}_{R\, i } \in \mathcal{A}_R$\ and $N<\infty$.
\end{itemize}
These extra assumptions are not needed for the PN approach, for instance they are not satisfied when either or both $\mathcal{A}_S,\mathcal{A}_R$ is a von Neumann algebra with unbounded $\hat{G}_S,\hat{G}_R$, then for the third condition there can be elements for which $N \to \infty$ under the weak closure; 
they are specific to the algebraic approaches \cite{QDSR,AlgebraicPoT,AlgebraicClocks}.

Currently, a detailed comparison between the three approaches to QRFs is only possible when the reference frame is provided by a one-component canonical system, with extension of the algebraic approach to other scenarios still to be worked out. 
Therefore, much of our discussion in subsequent sections will focus on the case where $\mathcal{A}_R$\ is the algebra generated by complex polynomials of a canonical pair of observables, while the only assumption we will make about $\mathcal{A}_S$\ is that it contains the generator of system transformations $\hat{G}_S$ (see Eq.~\eqref{eq:DiracQConstraint} for the form of the constraint).

The PN approach has been merged with the reviews of the other chapters to chapter \ref{ch:qrfReview} in section \ref{sect:trinity}, so we 
only consider the algebraic and effective formalisms below.\footnote{However, the conventions of where to put factors of $2\pi \hbar$ differs with the original paper \cite{DeVuyst:2024uvd}. 
Since we exclusively use the RAQ method, we will not differentiate it with the co-invariant method as in chapter \ref{ch:qrfReview} by dropping the '.}

\subsection{Algebraic quantum reference frames}
\label{sec:AlgebraicMethod}

Let us now turn to the algebraic approach to QRFs.
This construction, originally proposed in \cite{QDSR}, works directly with the kinematical algebra $\mathcal{A}$, which is assumed to contain the constraint $\hat{C}$. 
The objective is to use a kinematical reference frame observable\footnote{There is a slight difference in terminology in these two constructions. In \cite{Hoehn:2019fsy,delaHamette:2021oex} the term ``clock'' (or more generally QRF) refers to a factor subsystem with the associated factor Hilbert space $\mathcal{H}_R$\ and factor algebra of observables $\mathcal{A}_R$, whereas in \cite{QDSR} ``clock'' (or more generally QRF) refers to a kinematical observable whose values correspond to the reading of time.} 
$\hat{Z}=\hat{Z}^*\in \mathcal{A}$ to cast the constrained system $(\mathcal{A}, \hat{C})$\ as an unconstrained system with a symmetry flow $(\mathcal{F}, D_\rho)$, where $\mathcal{F}$\ is a $*$-subalgebra of  $\mathcal{A}$ and $D_\rho$\ is a (possibly orientation-dependent) $*$-algebra derivation on $\mathcal{F}$\ induced by the adjoint action of $\hat{C}$,\footnote{That is $D_\rho(\hat{f})=\frac{1}{i\hbar} [\hat{f}, \hat{C}]$. However, $\mathcal{F}$\ captures unrestricted degrees of freedom so that $\hat{C}\notin\mathcal{F}$. 
Therefore, this derivation may be external to $\mathcal{F}$.} which is responsible for generating the coordinate transformation on $\mathcal{F}$. The assumption that $\hat{C} \in \mathcal{A}$\ has important consequences for the possible choices of $\mathcal{A}$. In the atypical case where $\hat{C}$\ is bounded, we can choose $\mathcal{A}$\ to be the $C^*$-algebra of all bounded kinematical operators. In general, however, $\mathcal{A}$\ must include some unbounded operators (for example, the constraint of~\eqref{eq:DiracQConstraint} where $\sigma_R=\mathds{R}$). 
In the rest of this section we introduce key concepts used in the algebraic construction of \cite{QDSR}, outline its structure and overview its main results. We refer interested readers to the more in-depth discussion in the original work, as well as in \cite{AlgebraicPoT} and \cite{AlgebraicClocks}.

\subsubsection{Physical states}

Concretely, reduction in \cite{QDSR} proceeds by selecting an appropriate subset of kinematical states. Here, a \emph{kinematical state} is a complex linear functional $\omega: \mathcal{A} \rightarrow \mathbb{C}$ which is normalised $\omega(\mathds{1})=1$. We will use $\Gamma$ to denote the space of all such states. In line with the algebraic treatment of quantum mechanics \cite{Strocchi}, a state $\omega$\ on an algebra $\mathcal{A}$\ is \emph{positive} if $\omega(\hat{a}^*\hat{a})\geq0$\ for all $\hat{a}\in \mathcal{A}$. A positive state allows one to define a probability distribution on the spectrum of each self-adjoint element of $\mathcal{A}$. Positivity is therefore key to interpreting states as giving predictions for physical measurements. However, for a constraint with ``$0$'' in the continuous part of its spectrum, it is generally not possible to construct a state out of its solution that is positive on the entire kinematical algebra. We will therefore not impose positivity on $\Gamma$: only some of its elements will have a physically meaningful interpretation.

Following \cite{QDSR}, we define the subalgebra of (strong) \emph{Dirac observables} as the commutant $\mathcal{A}_{\rm obs}:=\{ \hat{O} \in \mathcal{A} : [\hat{O}, \hat{C}] = 0 \}\subset \mathcal{A}$ (this is the direct analogue of $\mathcal{A}_\text{inv}$ in~\eqref{eq:gaugeinvalg}). Since elements of this subalgebra  are gauge invariant, they should be well-defined in any reduction of the constrained system, and we will require physically meaningful states to be positive on $\mathcal{A}_{\rm obs}$. 
Furthermore, in line with the Dirac constraint quantisation condition, we will require that physically meaningful states solve the constraint. We define the \emph{constraint surface} as $\Gamma_{C}:=\{ \omega \in \Gamma : \omega(\hat{a}\hat{C})=0 \, , \forall \hat{a}\in \mathcal{A} \}\subset \Gamma$, which consists of linear functionals that are right-multiplicative\footnote{Algebraically, the choice to use right- rather than left-multiplicative null states of $\hat{C}$\ is arbitrary. As we will see later, this choice nicely aligns with the convention where the Hilbert space inner product is complex-linear with respect to the argument on the right and complex anti-linear with respect to the argument on the left.} and zero-value with respect to $\hat{C}$. Thus, all elements of the right ideal $\mathcal{A}\hat{C}$\ are constrained to have zero value, and we will call $\mathcal{A}\hat{C}$\ the subalgebra of \emph{constraint elements}.

Every element $\hat{a}\in \mathcal{A}$\ generates a flow $S_{\hat{a}}$\ on the space of states via the commutator. Given any $\omega\in \Gamma$, the flow creates a one-parameter family of states $S_{\hat{a}}(\lambda)\omega$, $\lambda \in \mathbb{R}$, that satisfies
\begin{equation}
        \label{eq:AlgebraicSFlow}
    i\hbar \frac{d}{d \lambda} S_{\hat{a}}(\lambda) \omega (\hat{b}) = S_{\hat{a}}(\lambda) \omega ([\hat{b}, \hat{a}]) \ , \qquad {\rm and} \ S_{\hat{a}}(0) \omega = \omega \ .
\end{equation}
For a constraint element $\hat{a}\hat{C}$\ the corresponding flow is
\begin{equation}
    \label{eq:AlgebraicGaugeFlow}
    i\hbar \frac{d}{d \lambda} S_{\hat{a}\hat{C}}(\lambda) \omega (\hat{b}) = S_{\hat{a}\hat{C}}(\lambda) \omega ([\hat{b}, \hat{a}\hat{C}]) \approx_{\Gamma_{\hat{C}}}  S_{\hat{a}\hat{C}}(\lambda) \omega (\hat{a}[\hat{b}, \hat{C}]) \ ,
\end{equation}
where ``$\approx_{\Gamma_{C}}$'' indicates equality on the constraint surface $\Gamma_{C}$. By setting $\hat{b}=\hat{f}\hat{C}$, for some $\hat{f} \in \mathcal{A}$, it is not difficult to see that these flows preserve the constraint surface. Further, on $\Gamma_{C}$, the values assigned to Dirac observables $\hat{O} \in \mathcal{A}_{\rm obs}$\ are invariant along the flows. By analogy with the flows induced by classical (first-class) constraints on the classical constraint surface, we refer to all these flows as \emph{gauge}.\footnote{That a quantum constraint induces a gauge flow on the space of its solution states may seem counter-intuitive. After all, $\hat{C} |\psi \rangle = 0$\ immediately implies $e^{-i \lambda\hat{C}/\hbar} |\psi \rangle = |\psi \rangle$. However, an algebraic state $\omega$\ is the analog not of a Hilbert space state $|\psi\rangle$ but of an expectation value $\langle \psi| . | \psi \rangle$. For zero in the continuous part of the spectrum of $\hat{C}$, a null eigenstate of $\hat{C}$\ is not normalisable and does not define an expectation value on $\mathcal{A}$\ via the kinematical inner product.  Instead, one may resort to the physical inner product \eqref{eq:PhysicalIP}. Typically expectation values derived from it are only applied to operators that preserve the space of solutions to the constraint, rather than to the entirety of $\mathcal{A}$. We will see in Sect.~\ref{sect:generalGaugeFreedom} that one can reproduce this gauge flow at the Hilbert space level by extending the physical inner product to non-invariant observables.}

The gauge flows above define an equivalence relation: for $\omega, \omega' \in \Gamma$\ we say that $\omega' \thicksim_{C} \omega$\ if there are $\hat{a}_1, \hat{a}_2, \ldots \hat{a}_N \in \mathcal{A}$\ and $\lambda_1, \lambda_2, \ldots \lambda_N \in \mathbb{R}$ such that
\begin{equation}
\omega' = S_{\hat{a}_1\hat{C}}(\lambda_1)S_{\hat{a}_2\hat{C}}(\lambda_2) \ldots S_{\hat{a}_N\hat{C}}(\lambda_N) \omega \ .
\end{equation}
The collection of all gauge-equivalent states defines a gauge orbit
\begin{align}
\label{eq:algebraicGaugeOrbit}
    [\omega]_{C} :=\{\omega' \in \Gamma : \omega' \thicksim_{C} \omega \} \ . 
\end{align}
From our earlier observations, if $\omega \in \Gamma_{C}$, then its orbit lies entirely within the constraint surface $[\omega]_{C} \subset \Gamma_{C}$, and all states on the orbit assign identical values to all Dirac observables $\omega'(\hat{O})=\omega(\hat{O})$\ for all $\hat{O}\in \mathcal{A}_{\rm obs}$ for any $\omega'\in [\omega]_{C}$. We now come to a key definition of the algebraic construction of \cite{QDSR}. The space of \emph{physical states} is the space of gauge orbits that are positive on the algebra of Dirac observables
\begin{align} \label{eq:AlgPhysicalStates}
    \Gamma_{\rm phys} := \left\{ [\omega]_{C} \in \Gamma_{C}/\!\thicksim_{C}\ : \omega(\hat{O}^* \hat{O}) \geq 0,\ \forall \hat{O} \in \mathcal{A}_{\rm obs} \right\} \ .
\end{align}

As a side remark, note that we could have started with a different definition of gauge-equivalence class
\begin{equation}
[\omega]_{\rm obs} := \{ \omega' \in \Gamma : \omega'(\hat{O}) = \omega(\hat{O}),~\forall \hat{O} \in \mathcal{A}_{\rm obs} \} \ .
\end{equation}
For $\omega \in \Gamma_{C}$, clearly $[\omega]_{C} \subseteq [\omega]_{\rm obs}$, however the reverse is not in general true. Strong Dirac observables, beyond those constructed out of $\hat{C}$\ and $\mathds{1}$, may not be in the chosen operator algebra $\mathcal{A}$\ and, in the case of temporal reference frames for chaotic systems, may in fact not exist~\cite{Dittrich:2016hvj} . Here we have chosen to define physical states as gauge orbits rather than states on some complete set of gauge-invariant observables.

\subsubsection{Quantum reference frames through gauge fixing}
\label{sect:algebraicClock}

Definition~(\ref{eq:AlgPhysicalStates}) looks difficult to implement in practice: in order to construct a gauge orbit $[\omega]_{C}$\ one would need to integrate a potentially infinite number of gauge flows generated by $\mathcal{A}\hat{C}$. 
Fortunately, this definition is well-suited to analysing gauge-fixing conditions---additional conditions on states that are not preserved by the gauge flows, and therefore ``break'' them.

Gauge fixing in \cite{QDSR} is accomplished by fixing the value assigned to some kinematical reference observable $\hat{Z}$. For any such observable, its commutant $Z' := \{ \hat{a} \in \mathcal{A}: [\hat{a}, \hat{Z}] = \hat{0} \}\subset \mathcal{A}$\ contains all kinematical observables that can be specified simultaneously with $\hat{Z}$. The quotient $Z'/(\hat{Z}-\rho)Z'$\ can be interpreted as the algebra of observables compatible with $\hat{Z}$\ having value ``$\rho$'' (it is assumed that the spectrum of $\hat{Z}$\ is purely continuous and equal to $\mathbb{R}$). An \emph{algebraic reference frame} has been defined in \cite{QDSR} to consist of
\begin{itemize}
    \item the reference variable $\hat{Z}=\hat{Z}^*\in \mathcal{A}$, where the values $\omega(\hat{Z})$\ represent orientation readings;
    \item a \emph{fashionable algebra} $\mathcal{F} \subset Z'$, that is isomorphic to $Z'/(\hat{Z}-\rho)Z'$\ for every ``$\rho$''. 
\end{itemize}
For orientation $\rho\in \mathbb{R}$, the associated gauge-fixing conditions are
\begin{align} 
    \label{eq:AlgebraicGauge}
    \omega( (\hat{Z}-\rho) \hat{a} ) = 0 \ , \ \ \forall\ \hat{a}\in \mathcal{A} \ .
\end{align}
These conditions completely fix the gauge freedom if for each state $\omega\in \Gamma_{C}$\ that satisfies~(\ref{eq:AlgebraicGauge}) no non-vanishing gauge flow $S_{\hat{a}\hat{C}}$\ preserves all of the conditions~(\ref{eq:AlgebraicGauge}). If the gauge freedom is indeed completely fixed, then each $\omega$\ is the (locally) unique representative of the corresponding gauge orbit $[\omega]_{C}$.

We now list key conditions that are used in \cite{QDSR} to ensure the definition of physical states (\ref{eq:AlgPhysicalStates}) is consistent and that the reference frame gauge~(\ref{eq:AlgebraicGauge}) completely fixes all gauge flows. First, there are some conditions on the constraint itself
\begin{itemize}
    \item $\hat{C}^*=\hat{C}$;
    \item $\hat{C}$\ has no inverse in $\mathcal{A}$;
    \item $\hat{a}\hat{C}=\hat{0}$\ only for $\hat{a}=\hat{0}$.
\end{itemize}
These conditions essentially mean that $\hat{C}$\ is a self-adjoint operator with zero in the purely continuous part of the spectrum. Further there are conditions on the algebraic decomposition between frame and constraint degrees of freedom
\begin{itemize}
    \item $\hat{Z}^*=\hat{Z}$;
    \item The set $Z'\cup \{\hat{C}\}$\ algebraically generates $\mathcal{A}$;
    \item $Z'\cap \mathcal{A} \hat{C} = \{\hat{0}\}$.
\end{itemize}
These may seem quite restrictive, but, as we will see from concrete examples, they are not difficult to satisfy if $\hat{Z}$\ is part of a one-component canonical subsystem. The most restrictive condition is placed on the commutator
\begin{equation}
    [\hat{Z}, \hat{C}]=i\hbar \ .
\end{equation}
Furthermore, provided states satisfy some additional conditions, the algebraic gauge fixing~(\ref{eq:AlgebraicGauge}) can be applied to constraints of the form $\hat{C} = \hat{N} \hat{C}'$, where the right factor $\hat{C}'$\ rather than the original constraint $\hat{C}$\ is canonically conjugate to the reference variable $\hat{Z}$. 
This allows one to treat some models that include interactions between the system and the reference frame, as well as certain cases where the QRF is degenerate (see Sect.~\ref{sect:degenerateFrames}).

When the system is completely algebraically gauge fixed in this way, for each value $\rho \in \mathbb{R}$\ we can extend a positive algebraic state $\tilde{\omega}: \mathcal{F} \rightarrow \mathbb{C}$\ to a unique \emph{almost-positive} state $\omega_{Z|\rho}$\ on $\mathcal{A}$ such that
\begin{itemize}
    \item $\omega_{Z|\rho}(\hat{f})=\tilde{\omega}(\hat{f})$\ for all $\hat{f}\in \mathcal{F}$, in particular $\omega_{Z|\rho}(\hat{f}^*\hat{f})\geq 0$\ and $\omega(\mathds{1})=1$;
    \item It is a right solution of the constraint $\omega_{Z|\rho} \in \Gamma_{C}$, so that $\omega_{Z|\rho}(\hat{a}\hat{C})=0$\ for all $\hat{a}\in \mathcal{A}$;
    \item It is a left multiplicative state of the reference observable $\omega_{Z|\rho}(\hat{Z}\hat{a})=\rho\, \omega_{Z|\rho}(\hat{a})$ for all $\hat{a}\in \mathcal{A}$; 
    \item It is positive on Dirac observables $\omega(\hat{O}^*\hat{O})\geq0$\ for all $\hat{O}\in \mathcal{A}_{\rm obs}$;
    \item The flow induced by the adjoint action of the constraint itself, preserves all of the above conditions while uniformly shifting the reference orientation $S_{\hat{C}}(\rho')\omega_{Z|\rho}(\hat{Z})=\rho+\rho'$. 
\end{itemize}

An almost-positive state is thus a normalised linear functional on $\mathcal{A}$\ that, while not positive on the entirety of $\mathcal{A}$, is positive on two important subalgebras: Dirac observables $\mathcal{A}_{\rm obs}$, and kinematical observables compatible with the reference observable $\mathcal{F}$. The values assigned by the almost-positive representative $\omega_{Z|\rho}\in[\omega]_{C}$ of a physical state~\eqref{eq:algebraicGaugeOrbit} are then interpreted as the expectation values of the observed system's degrees of freedom $\hat{f} \in \mathcal{F} \subset \mathcal{A}$\ given the QRF's orientation is $\rho$.

\subsubsection{Algebraic treatment of an ideal QRF}\label{sec:AlgebraicIdealExample}

It is instructive to see how gauge-fixing conditions described in the previous section are satisfied by the constraint associated with a single ideal QRF. Sects.~\ref{sect:equivalence}, \ref{sect:switchingIdeal}, and~\ref{sect:rel} consider all three approaches in this precise scenario, where the constraint governing frame transformations is
\begin{equation}
    \label{eq:idealConstraint}
    \hat{C} = \hat{G}_S + \hat{p}_R \ .
\end{equation}
Here we assume that the system generator $\hat{G}_S=\hat{G}_S^*\in \mathcal{A}_S$\ commutes with the reference frame transformation generator $\hat{p}_R=\hat{p}_R^*\in \mathcal{A}_R$. The latter has a non-degenerate spectrum equal to $\mathbb{R}$\ and therefore possesses a canonically conjugate frame orientation observable $[\hat{q}_R, \hat{p}_R]=i\hbar $. The QRF subalgebra $\mathcal{A}_R\subset \mathcal{A}$\ consists of complex polynomials in $\hat{q}_R$\ and $\hat{p}_R$. The system subalgebra $\mathcal{A}_S\subset \mathcal{A}$ is the trivial extension of some sufficiently large algebra of operators on $\mathcal{H}_S$\ to the full kinematical Hilbert space $\mathcal{H}$. We do not make any further assumptions about $\mathcal{A}_S$.

Applying the algebraic method to this constraint we can verify that the conditions listed in Sect.~\ref{sect:algebraicClock} are satisfied. First, we check the  conditions that must be satisfied by the constraint element 
\begin{itemize}
    \item $\hat{C}^*=\hat{C}$\ is true by definition of $\hat{C}$;
    \item $\hat{a}\hat{C}=\hat{0}$\ implies $\hat{a}\hat{p}_R = - \hat{a}\hat{G}_S$. Suppose $\hat{a}$\ is non-zero and the highest power of $\hat{p}_R$\ in the expression for $\hat{a}$\ in terms of products of elements of $\mathcal{A}_S$\ and $\mathcal{A}_R$ is $N$. Then the highest power for $\hat{p}_R$\ in $\hat{a}\hat{p}_R$\ is $(N+1)$, while that for $(-\hat{a}\hat{G}_S)$\ is $N$, whereby the two cannot be equal unless $\hat{a}=\hat{0}$. Thus, $\hat{C}$\ is not a divisor of zero within $\mathcal{A}$\ as required;
    \item $\hat{C}$\ does not have an inverse in $\mathcal{A}$\ because $\hat{p}_R$\ does not have an inverse in $\mathcal{A}_R$.  Explicitly $\hat{C}^{-1}(\hat{G}_S + \hat{p}_R)=\mathds{1}$\ implies $\hat{C}^{-1}\hat{p}_R=\mathds{1}-\hat{C}^{-1}\hat{G}_S$\ and we can repeat the argument about the highest power of $\hat{p}_R$\ above.
\end{itemize}
In line with the original definition in \cite{QDSR}, we define our algebraic reference frame to consist of the reference observable $\hat{Z}=\hat{q}_R$, and the corresponding fashionable algebra $\mathcal{F} = \mathcal{A}_S$. Indeed, $(\hat{q}_R, \mathcal{A}_S)$ satisfies the conditions of an algebraic reference frame:
\begin{itemize}
    \item By construction $\hat{Z}^*=\hat{Z}$;
    \item It is straightforward to see that the commutant $Z'=\left\{\sum_{n=0}^N \hat{a}_{S\, n} \hat{Z}^n : \hat{a}_{S\, n} \in \mathcal{A}_S\right\}$. Clearly, $\mathcal{A}_S \subset Z'$\ as required. Furthermore, for any $\rho\in \mathbb{R}$, let $[\hat{a}]_\rho$\ denote the coset of $\hat{a}\in Z'$ \ relative to the ideal $(\hat{Z}-\rho)Z'$. Writing a general element of $Z'$
\begin{equation}
    \sum_{n=0}^N \hat{Z}^n\hat{a}_{S\, n} = \sum_{n=0}^N \rho^n\hat{a}_{S\, n} + \sum_{n=1}^N \hat{a}_{S\, n} \sum_{m=1}^n {n \choose m} (\hat{Z}-\rho)^m \ , 
\end{equation}
we see that $\left[ \sum_{n=0}^N \hat{Z}^n\hat{a}_{S\, n}\right]_\rho = \left[ \sum_{n=0}^N \rho^n\hat{a}_{S\, n}\right]_\rho$\ and the map $\alpha_\rho: Z'/(\hat{Z}-\rho)Z' \rightarrow \mathcal{A}_S$\ defined by $\left[ \sum_{n=0}^N \hat{Z}^n\hat{a}_{S\, n}\right]_\rho \mapsto  \sum_{n=0}^N \rho^n\hat{a}_{S\, n}$\ is a ($*$-algebra) isomorphism for each $\rho$:
\end{itemize}
Finally, we verify the properties that need to be satisfied by the constraint and the reference frame together.
\begin{itemize}
    \item By construction $[\hat{Z}, \hat{C}]=i\hbar $;
    \item Noting that $Z'$\ contains no elements that contain products of $\hat{p}_R$, while any element of the subalgebra $\mathcal{A}\hat{C}$\ has the form $\hat{a}\hat{G}_S + \hat{a}\hat{p}_R$,  and, unless $\hat{a} = \hat{0}$, must contain at least one such non-zero term, we see that $Z'\cap \mathcal{A}\hat{C} = \{\hat{0}\}$;
    \item A general element of $\mathcal{A}$\ can be generated by products of elements of $Z'$\ and powers of $\hat{p}_R=\hat{C} - \hat{G}_S$. Since $\hat{G}_S\in Z'$\ one can equivalently generate the whole algebra from the set $Z'\cup\{\hat{C}\}$.
\end{itemize}

\subsection{Semiclassical effective quantum reference frames}
\label{sect:effective}

Finally, we turn to the older effective approach to QRFs, \cite{EffectiveConstr,EffectiveConstrRel,EffectivePoT1,EffectivePoT2,Hohn:2011us}, which was originally only formulated for clocks, i.e.\ temporal QRFs, and so this work can be viewed as slightly extending it to other kinds of QRFs. It describes the physics through the dynamics of the expectation values and their higher-order moments on a quantum phase space by means of a perturbative expansion in $\hbar$ which is then cut off at the order of interest. These
\emph{canonical effective equations} were first developed for ordinary quantum mechanical systems in \cite{EffectiveEq1, EffectiveEq2}.\footnote{ The original construction in~\cite{EffectiveEq1, EffectiveEq2} assumed that the generators of the observable algebra $\mathcal{A}$\ satisfy canonical commutation relations. This was extended to generators forming a (semisimple) Lie algebra is~\cite{SemiclassicalLie} (see~\cite{Bojowald:2014uaa} for an application to a cosmological model).} They were applied to systems with a Hamiltonian constraint in \cite{EffectiveConstr, EffectiveConstrRel, Bojowald:2009jk} and to more general cosmological models with multiple clock (i.e.\ temporal QRF) choices in \cite{Hohn:2011us,EffectivePoT1, EffectivePoT2}; in particular, these latter references constitute the first ones in the literature exploring transformations between QRFs, albeit in a semiclassical setting. Effective temporal QRFs have since been used for defining relational dynamics and exploring semiclassical fluctuations (mostly) in quantum cosmology~\cite{Bojowald:2016fac, Amaral:2016hud, Brizuela:2019elx, Brizuela:2021yln, Marchetti:2020umh, Gielen:2021vdd, Balsells:2025iac}. 
However, as will be clear from our discussion throughout this chapter, it is also well-suited for constructing other types of QRFs.

Historically, the algebraic approach of \cite{QDSR} was directly inspired by the features of the effective semiclassical treatment, so the initial setup of the two approaches is nearly identical, with differences emerging in the description of the state space. In particular, the effective approach builds a convenient quantum phase space with Poisson structure that permits one to treat gauge flows in the usual classical manner, except that the quantum phase space has more dimensions (and constraints) because of the independent fluctuation variables. A core motivation for this approach was to sidestep explicit physical Hilbert space constructions in constrained systems, which can be notoriously arduous depending on the properties of the constraint. The effective approach is thus a particularly convenient tool for extracting (semiclassical) physics when an explicit physical Hilbert space formulation is not known, such as in the closed Friedman universe with massive scalar field, which is chaotic \cite{Hohn:2011us}.

\subsubsection{Effective quantum phase space}

We start with the same algebra of kinematical operators $\mathcal{A}$ as in the algebraic approach, except in the effective case, we additionally assume that it is generated by a finite set of generators $\{\hat{y}_i\}_{i=1, 2, \ldots, N}$\ and the identity $\mathds{1}$ that satisfy $\hat{y}_i^* = \hat{y}_i$\ and form a Lie algebra with respect to the associative commutator (see \cite{SemiclassicalLie})
\begin{align}\label{eq:GeneratorLieAlgebra}
[\hat{y}_i, \hat{y}_j] := \hat{y}_i\hat{y}_j - \hat{y}_j\hat{y}_i = \sum_{k=0}^N i\hbar \tensor{\alpha}{_{ij} ^k} \hat{y}_k \ ,
\end{align}
for some structure constants $\tensor{\alpha}{_{ij} ^k} \in \mathbb{R}$, where $\hat{y}_0:=\mathds{1}$. As in the algebraic construction above, we consider the quantum phase space $\Gamma$\ consisting of all normalised complex linear functions on $\mathcal{A}$ which are not necessarily positive.

The effective approach deals directly with the geometry of $\Gamma$. To that end we note that every element $\hat{a} \in \mathcal{A}$\ defines a scalar function $\langle \hat{a} \rangle$\ on $\Gamma$\ in a natural way $\langle \hat{a} \rangle (\omega) := \omega(\hat{a})$. Because the states $\omega \in \Gamma$\ are linear, this assignment of functions to operators is also linear $\langle \hat{a} + \hat{b} \rangle = \langle \hat{a} \rangle + \langle \hat{b} \rangle$. In the case of the polynomial algebra $\mathcal{A} = \mathbb{C} [\hat{y}_i; \mathds{1} ]$, a useful coordinate basis is formed by the functions associated with symmetrised monomials $\left\langle \hat{y}_1^{n_1} \ldots  \hat{y}_N^{n_N} \right\rangle_\text{Weyl}$, where the subscript ``Weyl'' stands for the totally symmetrised (or ``Weyl-'') ordering of individual generators inside the ``bracket''. The space of states $\Gamma$\ inherits a Poisson bracket from the associative commutator on $\mathcal{A}$\
\begin{equation}
    \acomm*{\expval*{\hat{a}}}{\expval*{\hat{b}}} = \frac{1}{i \hbar} \expval*{\comm*{\hat{a}}{\hat{b}}}, \quad \forall \hat{a},\hat{b} \in \mathcal{A}.
    \label{eq:quantumPoisson}
\end{equation}
which is well-defined on the above coordinate functions and extends to arbitrary smooth functions of those by linearity and the Leibniz rule. One can immediately see that the flow along the Poisson vector field $X_{\langle \hat{a} \rangle}$\ generated by function $\langle \hat{a} \rangle$\ is exactly the same as the flow $S_{\hat{a}}(\lambda)$\ defined by~(\ref{eq:AlgebraicSFlow}). For a system with a single constraint $\hat{C} \in \mathcal{A}$ we pass to the constraint surface $\Gamma_{C}$ defined, just like in the algebraic case, by setting all constraint functions $\langle \hat{a} \hat{C} \rangle = 0$. These constraint functions form a closed Poisson algebra
\begin{equation}
\{ \langle \hat{a} \hat{C} \rangle, \langle \hat{b} \hat{C} \rangle \} = \frac{1}{i\hbar} \langle [ \hat{a},  \hat{b} \hat{C}] \hat{C} \rangle + \frac{1}{i\hbar} \langle \hat{a} [\hat{C} ,  \hat{b} ] \hat{C} \rangle.
\end{equation}
Thus, the Poisson brackets between constraints vanish on $\Gamma_{C}$\ so that the corresponding flows preserve the constraint surface $X_{\langle \hat{b}\hat{C} \rangle}( \langle \hat{a}\hat{C} \rangle ) \approx_{\Gamma_{C}} 0$. These flows are treated as gauge so that the physical states are defined exactly as in~(\ref{eq:AlgPhysicalStates}).

Viewed geometrically, one has an infinite-dimensional state space $\Gamma$\ with a Poisson bracket which needs to be reduced by applying an infinite number of constraint conditions $\langle \hat{a} \hat{C} \rangle = 0$, and factoring out an infinite number of corresponding gauge flows $\{., \langle \hat{a} \hat{C} \rangle \}$.  
The distinct feature of the effective approach lies in using the semiclassical approximation to truncate this system to one with a finite number of degrees of freedom. We start by changing to a different coordinate basis on $\Gamma$, namely the expectation values of the generators $y_i:=\langle \hat{y}_i \rangle$, which we will call \emph{classical variables} (since $\hat{y}_i$\ should be the quantisation of a classically (over-)complete set of phase-space functions), 
and their moments which we will call \emph{quantum variables}
\begin{equation}
    \label{eq:QuantumVariables}
    \Delta(y_1^{n_1}y_2^{n_2}...y_N^{n_N}) := \left\langle  \widehat{\Delta y}_1^{n_1} \widehat{\Delta y}_2^{n_2} \ldots \widehat{\Delta y}_N^{n_N}\right\rangle_\text{Weyl} \ ,
\end{equation}
where $\widehat{\Delta y}_m:=(\hat{y}_m - \langle \hat{y}_m \rangle)$\ are the ``moment operators'', and we have again chosen to completely symmetrise their ordering. The sum $\sum_m n_m$\ is called the \emph{order} of the moment. We note that all first-order moments are identically zero, the lowest-order moments are therefore of order two. As the sole exception to the notation of~\eqref{eq:QuantumVariables}, second-order variances will be denoted as $(\Delta y_i)^2$ instead of $\Delta (y_i^2)$ to match previous literature and to make the interpretation of these quantities as uncertainties more explicit. The combination of classical and quantum variables forms an alternative set of coordinates that can be transformed to and from the symmetrised monomial coordinate functions. For example, $
(\Delta y_i)^2 = \langle \hat{y}_i^2 \rangle - \langle \hat{y}_i \rangle^2$, and conversely $\langle \hat{y}_i^2 \rangle = (\Delta y_i)^2 + y_i^2$.

It is clear that the classical variables obey the same Poisson relations as their classical counterparts. Thus, we can view the $N$-dimensional submanifold described by these variables (and setting all quantum variables to zero) as the classical phase space embedded in the quantum phase space. The rest of the infinite number of dimensions of the quantum phase space is then accounted for by all the quantum variables describing fluctuations. This infinite dimensionality of the quantum phase space is, of course, to be expected: for example, suppose that the total system is given classically by a two-dimensional phase space $\mathbb{R}^2$ with one canonical pair. The corresponding Hilbert space is $L^2(\mathbb{R})$, which is infinite-dimensional. The quantum phase space a priori encodes all of this information, including that contained in mixed states. Similarly, the reason for imposing infinitely many constraints on the quantum phase space is that a Hilbert space condition such as $\hat{C}\ket{\psi}=0$ means that not only $\langle\hat{C}\rangle=0$, but also that all its independent fluctuations vanish.

We now restrict to the semiclassical region of $\Gamma$\ that corresponds to ``sharply peaked'' states, in which the basic generators $\hat{y}_i$\ have small variances and higher-order moments. Formally we assume a hierarchy in powers of $\sqrt{\hbar}$. Let $\mathscr{O}$ denote the semiclassical order such that $\mathscr{O}(\hbar^n) = 2n$, then we assume 
\begin{equation}
    \mathscr{O}(\expval{\hat{y}_i}) = 0, \quad \text{and} \ \ \mathscr{O}(\Delta( y_1^{n_1} \ldots y_N^{n_N})) =  \sum_{m = 1}^N n_m \, .
    \label{eq:order}
\end{equation}
The order of a product of two or more quantum variables is the sum of their orders, and the leading order of a sum of functions of quantum variables is equal to that of the lowest-order term in the sum.
This hierarchy allows us to write down semiclassical expansions and consistently truncate our degrees of freedom and dynamical equations up to some order resulting in a finite-dimensional system. To that end, we write the constraint conditions in terms of the classical and quantum variable basis and discard terms of order larger than $M$. We will use $\mathscr{T}_M$ to denote truncation at order $M$, defined for a function $f$\ of classical and quantum variables~\eqref{eq:QuantumVariables} as (see~\cite{SemiclassicalLie})
\begin{equation}
    \label{eq:TruncOperator}
    \mathscr{T}_M(f) = 0, \quad \text{when } \mathscr{O}(f) > M,
\end{equation} 
and for any quantity allowing a series expansion we can write down the expansion in increasing order as\footnote{In this expression, partial derivatives w.r.t.~algebra generators are performed as if they were ordinary independent numerical variables.} 
\begin{equation}
    \expval*{P(\hat{a}_i)}_\text{Weyl} = P(a_i) + \sum_{m_1,...,m_n}^{+\infty} \frac{1}{m_1!...m_n!} \left(\frac{\partial^{m_1 + ... + m_n}}{\partial \hat{a}_1^{m_1} ... \partial \hat{a}_n^{m_n}} P(\hat{a}_i) \right) \eval_{\hat{a}_i = a_i} \Delta(a_1^{m_1}...a_n^{m_n}).
    \label{eq:effExpand}
\end{equation}

There is one additional subtlety in counting the semiclassical order: for an arbitrary $\hat{C} = f(\hat{y}_i)$, where $f$\ is some ordered polynomial, we have
\begin{equation}
\langle \hat{C} \rangle = f(y_i) + (\text{terms of order}\ \hbar) \ .
\end{equation}
Here $f(y_i)=:C_{\rm class}$\ is the classical expression for the constraint in terms of the classical variables. On the constraint surface, where we set $\langle \hat{C} \rangle =0$, we explicitly treat $C_{\rm class}$ as having semiclassical order two.

As an example, let us consider truncation at semiclassical order $M=2$. The degrees of freedom at this order are the $N$\ classical variables $\langle\hat{y}_i \rangle$\ and ${N+1 \choose N-1} = \frac{1}{2}N(N+1)$\ moments (for explicit counting see \cite{SemiclassicalLie}). Up to this order we need to include $N+1$\ constraints 
\begin{equation} \label{eq:EffectiveConstraintFunctions}
    \expval*{\hat{C}} = 0, \quad \text{and} \left \langle \widehat{\Delta y}_i \hat{C}\right\rangle = 0 \ ,
\end{equation}
which are to be expressed in terms of the classical and quantum variables. Assuming some regularity conditions, these constraint functions are functionally independent in the semiclassical region of $\Gamma$\ near the classical constraint surface (again see \cite{SemiclassicalLie}). 
The number of local degrees of freedom left once the constraints are imposed is equivalent to that of a system with one fewer generating element. The precise number of independent gauge flows generated by the constraints~(\ref{eq:EffectiveConstraintFunctions}) depends on the Lie algebra structure~(\ref{eq:GeneratorLieAlgebra}) and is generically fewer than the number of constraint functions due to the degeneracy of the Poisson bracket~(\ref{eq:quantumPoisson}).

\subsubsection{Reference gauge }
\label{sect:clockGauge}

In all constrained systems that have been treated in detail using the effective approach, reduction was accomplished by fixing the gauge flows. The procedure relies on the generator algebra containing a canonical pair of generators $[\hat{y}_1, \hat{y}_2]=i\hbar$, which commute with all other generators $\{\hat{y}_i\}_{i=3, \ldots N}$, such that $[\hat{y}_1, \hat{C}] \neq \hat{0}$. Here $\hat{y}_1$\ will play the same role as $\hat{Z}$\ in the algebraic approach of Sect.~\ref{sec:AlgebraicMethod}. Combining these conditions requires the polynomial form of $\hat{C}$\ to contain $\hat{y}_2$. 
Gauge fixing is accomplished by setting all moments of $\hat{y}_1$\ that do not involve $\hat{y}_2$\ to zero, for $n_1 \neq 0$
\begin{align}\label{eq:EffectiveGaugeCond}
    \Delta(y_1^{n_1}y_3^{n_3}y_4^{n_4}...y_N^{n_N}) = 0 \ ,
\end{align}
while the constraint functions~(\ref{eq:EffectiveConstraintFunctions}) themselves are used to eliminate $\langle \hat{y}_2 \rangle$\ and moments containing $\hat{y}_2$. For $\hat{C}$\ linear in $\hat{y}_2$ \cite{EffectiveConstr} and for a general class of constraints quadratic in $\hat{y}_2$\ \cite{EffectiveConstrRel, EffectivePoT1, EffectivePoT2, Hohn:2011us} analysed at order $\hbar$\ it was found that the above gauge-fixing conditions eliminate all gauge flows except one. 
For the case where $\hat C$ is a Hamiltonian constraint, the remaining gauge flow was interpreted as the flow encoding the dynamics in $\hat{y}_1$-gauge, by parametrising it relationally with time $y_1=\langle \hat{y}_1 \rangle$ (or, more precisely, with the real part of $y_1$ \cite{EffectivePoT1,EffectivePoT2}).
Similarly, when $\hat C$ generates a spatial (or some other kind of) gauge symmetry, the surviving gauge flow will be relationally parametrised by the (real part of the) QRF orientation variable $y_1$ and encodes the relations between the remaining degrees of freedom and the QRF in $\hat{y}_1$-gauge. 
For example, for a spatial translation, this would encode all the positions of the remaining degrees of freedom relative to the QRF.

Now, let us explicitly consider the leading-semiclassical order effective treatment of the system with a single ideal QRF \cite{EffectiveConstr, EffectiveConstrRel} governed by the constraint~\eqref{eq:idealConstraint}. Within the effective treatment we make the additional assumption that the system transformation generator $\hat{G}_S$ is (or can be approximated by) a polynomial in the generators $\hat{x}_i$, $i=1, \ldots, N$, associated with the system algebra $\mathcal{A}_S$. 
Following Sect.~\ref{sec:AlgebraicIdealExample} there is a canonically conjugate reference orientation observable $\hat{q}_R$. Together, they form the basis $\{\hat{y}_i\} = \{ \hat{q}_R, \hat{p}_R; \hat{x}_i \}$, where $[\hat{p}_R, \hat{x}_i]=0=[\hat{q}_R, \hat{x}_i]$.
The tower of effective constraints (\ref{eq:EffectiveConstraintFunctions}) at order two can be explicitly written in terms of the classical variables $y_i$, moments $(\Delta y_i)^2$, and variances 
$\Delta (y_i y_j)$. Denoting $C_{y_i} \equiv \expval*{\widehat{\Delta y}_i \hat{C}}$, we have
\begin{equation} 
    \label{eq:constraintTower}
    \begin{aligned}[c]
        C &= G_S + p_R, \\
        C_{p_R}  &= \left( \Delta p_R \right)^2  +  \mathscr{T}_2 \Delta \left( p_R G_S \right) , 
    \end{aligned}
    \qquad 
    \begin{aligned}[c]
        C_{q_R}  &= \Delta \left( q_R p_R \right) + \mathscr{T}_2 \Delta \left( q_R G_S \right) + \frac{1}{2} i \hbar , \\
        C_{x_i} &=  \Delta \left( p_R x_i \right) + \mathscr{T}_2 \Delta( x_i G_S ) + \frac{1}{2} \mathscr{T}_2 \expval*{\comm*{\hat{x}_i}{\hat{G}_S}} \ ,
    \end{aligned}
\end{equation}
for $i=1,...,N$. For compactness, we defined $\Delta(y_i G_S) := \expval*{\widehat{\Delta y}_i \widehat{\Delta G}_S}_{\rm Weyl}$. Depending on the functional form of $\hat{G}_S$, these quantities can contain higher-order contributions, so we use $\mathscr{T}_2$-maps to truncate at order two. For the case $y_i = x_i$ we need to account for the commutator $\comm*{\hat{x}_i}{\hat{G}_S}$\ in order to implement Weyl ordering, which again may contain higher-order terms that we drop upon truncation.

The reference frame gauge is achieved by implementing the conditions $\Delta(q_R y_i) = 0$ (\ref{eq:EffectiveGaugeCond}) with $y_i \neq p_R$, and by using the effective constraints 
to solve for $p_R$ and $\Delta(p_R y_i)$, with $y_i \neq q_R$. 
This gauge choice sets the fluctuations of the frame to zero, similarly to how the frames in the Schr\"odinger states in the Page--Wootters formalism \cite{Hoehn:2019fsy} no longer fluctuate upon invoking the conditioning (gauge-fixing) map $\mathcal{R}_R(\rho)$ in \eqref{PWred}.
Note that $\Delta(q_R p_R)$ is not gauge fixed to zero and is in fact determined by setting $C_{q_R}=0$\ and imposing~\eqref{eq:EffectiveGaugeCond}. We have $\expval*{\hat{q}_R \hat{p}_R} = \expval*{\hat{q}_R ( -\hat{G}_S)} = \expval*{\hat{q}_R} \expval*{ -\hat{G}_S} = \expval*{\hat{q}_R} \expval*{\hat{p}_R}$, so that
\begin{align}
 \Delta(q_R p_R) = \expval*{\hat{q}_R \hat{p}_R} - \expval*{\hat{q}_R} \expval*{\hat{p}_R} - \frac{1}{2} i \hbar = - \frac{1}{2} i \hbar.
    \label{eq:gaugeFixing}
\end{align}
As a consequence, such a gauge-fixed state cannot be positive on the entire kinematical algebra $\mathcal{A}$. In particular, the self-adjoint element $\frac{1}{2}(\hat{p}_R\hat{q}_R+\hat{q}_R\hat{p}_R)$\ has a complex expectation value
\begin{equation}
\frac{1}{2}\langle \hat{p}_R\hat{q}_R+\hat{q}_R\hat{p}_R \rangle = q_Rp_R + \Delta(q_Rp_R) = q_Rp_R - \frac{1}{2} i \hbar \ .
\end{equation}
This does not pose a problem with physical interpretation of the gauge-fixed state, however, as we only impose positivity on the independent $S$ degrees of freedom (the evolving degrees of freedom when $\hat{C}$ is a Hamiltonian constraint \cite{Hohn:2011us,EffectivePoT1, EffectivePoT2}).

Finally, we note that the effective constraint $C_{q_R} = \expval*{\widehat{\Delta q}_R \hat{C}}$ generates no flow on the surface where both constraint and gauge conditions are imposed. For any $\hat{a} \in \mathcal{A}$
\begin{equation}
    \acomm*{\expval*{\hat{a}}}{\expval*{\widehat{\Delta q}_R \hat{C}}}
    = \frac{1}{i\hbar}\expval*{ \widehat{\Delta q}_R \comm*{\hat{a}}{\hat{C}}} + \frac{1}{i \hbar} \expval*{ \comm*{\hat{a}}{\widehat{\Delta q}_R} \hat{C} } = 0. 
\end{equation}
In the final expression, the second term vanishes because it is a linear combination of the effective constraints~\eqref{eq:constraintTower}, while the first term vanishes because it is a linear combination of the gauge-fixing  conditions, after using the constraint to remove any $\hat{p}_R$ dependence in $[\hat{a}, \hat{C}]$: 
$\expval*{\hat{b}\hat{p}_R } = \expval*{-  \hat{b}\hat{G}_S}$ once~(\ref{eq:EffectiveConstraintFunctions}) is enforced.

\subsubsection{Comparison with algebraic reference gauge fixing}
\label{sssec_algeffequiv}

We conclude this subsection by noting that, in the cases treatable by the algebraic approach introduced in Sect.~\ref{sec:AlgebraicMethod}, the effective gauge-fixing conditions~(\ref{eq:EffectiveGaugeCond}) are equivalent to the algebraic gauge-fixing conditions~(\ref{eq:AlgebraicGauge}). Identifying $\hat{Z}=\hat{y}_1$, we see that, within the polynomial algebra assumed in the effective treatment, the commutant $Z'$\ is generated by $\hat{y}_1$\ and $\{\hat{y}_i\}_{i=3, \ldots N}$. Further identifying $\rho=\langle \hat{y}_1 \rangle$, the conditions
\begin{equation}
    \begin{split}
        \Delta(y_1^{n_1}y_3^{n_3}...y_N^{n_N}) &= \left\langle \left(\hat{y}_1 - \langle \hat{y}_1 \rangle\right)^{n_1} \prod_{m=3}^N (\hat{y}_m - \langle \hat{y}_m \rangle)^{n_m}\right\rangle_\text{Weyl}
\\
&= \left\langle (\hat{Z} - \rho )^{n_1} \left( \prod_{m=3}^N (\hat{y}_m - \langle \hat{y}_m \rangle)^{n_m} \right)_\text{Weyl} \right\rangle = 0 \ ,
    \end{split}
\end{equation}
are equivalent to $\langle (\hat{Z} - \rho )\hat{a} \rangle = 0$\ for all $\hat{a} \in Z'$. This extends to the entire kinematical algebra, since in the algebraic treatment we demand that $Z'\cup\{\hat{C}\}$\ algebraically generates $\mathcal{A}$. In particular, for any $\hat{a}\in \mathcal{A}$, there are $\hat{a}_1 \in Z'$\ and $\hat{a}_2\in \mathcal{A}$\ such that $\hat{a} = \hat{a}_1 + \hat{a}_2\hat{C}$. Thus, on the constraint surface
\begin{equation}
\langle (\hat{Z} - \rho )\hat{a} \rangle = \langle (\hat{Z} - \rho )\hat{a}_1 \rangle + \langle (\hat{Z} - \rho )\hat{a}_2 \hat{C} \rangle = 0\,,
\end{equation}
where the first term vanishes due to the gauge conditions~(\ref{eq:EffectiveGaugeCond}) and the second one due to the constraint conditions~(\ref{eq:EffectiveConstraintFunctions}). Thus, whenever the full algebraic gauge fixing of \cite{QDSR} can be accomplished, the effective treatment is its semiclassical truncation. However, the class of models analysed effectively to order $\hbar$ in \cite{EffectivePoT2,Hohn:2011us} includes some that do not currently have an exact algebraic (or, in the case of \cite{Hohn:2011us}, Hilbert space) treatment.

\subsection{Example: a translationally invariant system}
\label{sect:example}

To give the reader more familiarity with the three approaches, we will apply them to the model considered in \cite{Vanrietvelde:2018pgb}: 
$N$ interacting particles in one dimension with Hamiltonian 
\begin{equation}
    \label{eq:translationInvariantHam}
    \hat{H} = \sum_{i \in I} \frac{\hat{p}_i^2}{2m_i} + V(\{\hat{q}_i - \hat{q}_j\}),
\end{equation}
where the potential $V$ depends only on the relative positions, and with index set $I = \{A,B,...\}$\ containing $N$\ labels for the individual particles. Due to global translational invariance, this model has a momentum constraint of the form 
\begin{equation}\label{eq:momcon}
    \hat{C} = \sum_{i\in I } \hat{p}_i,
\end{equation}
which means the corresponding QRFs will be spatial (and which can be derived from a Lagrangian \cite{Vanrietvelde:2018pgb}).

In this model, each individual particle's kinematical algebra $\mathcal{A}_i$ is generated by the corresponding canonical pair $\{\hat{q}_i,\hat{p}_i\}$, and each particle can serve as an ideal reference frame for the remaining particles ($\sigma_i \equiv \text{Spec}(\hat{p}_i) = \mathbb{R}$).\footnote{One could also use composite variables as an ideal reference frame, for example, suitable linear combinations such as the center of mass degrees of freedom.} Let us start with the PN treatment of the system. In particular, due to the tensor product nature of the Hilbert space, a kinematical state can be written as \eqref{eq:kinematicalState}
\begin{equation} 
    \ket{\psi} = \int_{\mathds{R}} \dd{p}_A \int_{\mathds{R}} \dd{p}_{\bar{A}} \psi(p_A,p_{\bar{A}}) \ket{p_A}_A \ket{p_{\bar{A}}}_S.
\end{equation}
We have separated particle $A$, which will be used as the reference frame for the remaining particles $\bar{A} := I \setminus \{A\}$ making up the system $S$.\footnote{We use the shorthand $\dd{p}_{\bar{A}}$ to denote $\dd{p}_B \dd{p}_C...$} This state can  be mapped to a physical state using \eqref{eq:projector} 
\begin{equation}\label{eq:ExamplePhysStates}
    \Ket{\Psi} = 2\pi \hbar \int_{\mathds{R}} \dd{p}_{\bar{A}} \psi \left(-\sum_{i \in \bar{A}} p_i, p_{\bar{A}} \right) \ket{-\sum_{i \in \bar{A}} p_i}_A \ket{p_{\bar{A}}}_S.
\end{equation}

The orientation states for frame $A$, or indeed any particle, are simply the position states found through the Fourier transform \eqref{eq:orientationStates}
\begin{equation}
    \ket{q}_i = \frac{1}{\sqrt{2\pi \hbar}} \int_{\mathds{R}} \dd{p} e^{-i q p / \hbar} \ket{p}_i,
\end{equation}
which forms a complete orthogonal basis and for which the unitary transformations generated by $\hat{G}_i \equiv \hat{p}_i$ act covariantly \eqref{eq:clockcov}. 
Since these frames are ideal, the orientation operator is nothing but the position operator \eqref{eq:orientationObs} $\hat{R}_i \equiv \hat{q}_i$. By virtue of this, the relational observables associated with particle positions take the simple form \eqref{eq:idealDirac}
\begin{equation}
    \label{eq:idQRFposrel}
     \dirac{j}{\rho_j}{\hat{q}_i} = \hat{q}_i-\hat{q}_j + \rho_j \ ,
\end{equation}
which are the relative distances between pairs of particles. They measure the position of particle $i$ conditional on particle $j$ being in position $\rho_j$. 
Indeed, this can best be seen classically from the fact that Eq.~\eqref{eq:idQRFposrel} is gauge-invariant, thus having the same value in all gauges. Now gauge fixing the frame position to $\hat{q}_j=\rho_j$, yields $\dirac{j}{\rho_j}{\hat{q}_i}\big|_{\hat{q}_j=\rho_j}=\hat{q}_i$. Thus the relational observable measures the position of $i$ conditional on $j$ being in position $\rho_j$. 

Using the fact that $\comm*{\hat{p}_i}{\hat{C}} = 0$, relational momentum variables are identical to the individual particles' momenta
\begin{equation}
    \dirac{j}{\rho_j}{\hat{p}_i}= \hat{p}_i \ .
\end{equation}
Choosing $A$ as the origin of our reference frame corresponds to setting $j=A$\ and $\rho_A = 0$, giving us one particular way of generating the invariant algebra $\mathcal{A}_{\rm inv}$ \eqref{eq:gaugeinvalg}  
\begin{equation}
    \mathcal{A}_{\rm inv} = \langle \hat{q}_i - \hat{q}_A,\hat{p}_i, \hat{p}_A|i \in \bar{A} \rangle.
\end{equation}
Picking any other particle to serve as our reference frame leads to a different description of the same algebra.

The Page--Wootters construction of a QRF perspective (Sect.~\ref{sect:PW}) proceeds by conditioning the physical state on a particular orientation, here position, of the frame. This amounts to creating the relational states\footnote{Note that if $\psi$ were proportional to the identity, one would have $\ket{\psi_{|A}}
\propto \otimes_{i \in \bar{A}} \ket{-\rho_A}_i$.}
\begin{equation}
\label{eq:ExamplePageWoottersState}
    \ket{\psi_{|A}} = (\mathds{1}_S \otimes \bra{\rho_A}_A) \Ket{\Psi} 
    = 2 \pi \hbar \int_{\mathds{R}} \dd{p}_{\bar{A}} \psi \left(-\sum_{i \in \bar{A}} p_i, p_{\bar{A}} \right) e^{i \rho_A \sum_{i \in \bar{A}} p_i / \hbar} \ket{p_{\bar{A}}}_S. 
\end{equation}
With this choice, the relevant reduced algebra is
\begin{equation}
    \label{eq:redAlgebraEx}
    \mathcal{A}_{S | A}^\mathrm{phys} = \mathcal{A}_{S | A} =  \langle \hat{q}_i, \hat{p}_i | i \in \bar{A}\rangle,
\end{equation}
which consists of all bare canonical pairs except for the particle we picked to serve as our QRF. Note that $\Pi_{|i}$ is the identity for any $i \in I$ since 
they act as ideal frames.

In the algebraic approach of Sect.~\ref{sec:AlgebraicMethod}, one works directly with the gauge-generating constraint (\ref{eq:momcon}), avoiding the explicit construction of physical states~\eqref{eq:ExamplePhysStates}. 
The kinematical degrees of freedom of the model are captured by generalised algebraic states, $\omega \in \Gamma$, on the complex polynomial algebra $\mathcal{A}$\ generated by $\hat{q}_i$, $\hat{p}_i$. The constraint is enforced by restricting to states such that $\omega(\hat{a}\hat{C} ) = 0$\ for all $\hat{a} \in \mathcal{A}$, which defines the constraint surface $\Gamma_C\subset \Gamma$. 
With an eye toward using particle $A$\ as the reference, we can write these constraint conditions as
\begin{equation} \label{eq:ExampleAlgEliminateA}
\omega(\hat{a}\hat{p}_A ) = - \omega \left( \hat{a} \sum_{i\in \bar{A}}\hat{p}_i \right) \ ,
\end{equation}
using them to eliminate the values assigned by states to all polynomials involving $\hat{p}_A$. The states on $\Gamma_C$\ are generally still subject to an infinite number of gauge flows generated by elements of $\mathcal{A}\hat{C}$. For example, along the flow generated by $\hat{p}_A\hat{C}$\ on $\Gamma_C$\ the value of $\hat{q}_B$\ changes according to~\eqref{eq:AlgebraicGaugeFlow}
\begin{equation} 
\label{eq:ExampleAlgFlow}
    i\hbar\frac{d}{d\lambda} S_{\hat{p}_A \hat{C}} \omega (\hat{q}_B) = \omega \left( \left[ \hat{q}_B, \hat{p}_A\hat{C}\right] \right) = i\hbar\, \omega(\hat{p}_A) \approx_{\Gamma_C} -i\hbar\, \omega \left( \hat{a} \sum_{i\in \bar{A}}\hat{p}_i \right) \ .
\end{equation}
Importantly, the above flows preserve the values assigned by the states on $\Gamma_C$\ to Dirac observables. For example, $[\hat{p}_B, \hat{C}] =0$, so that along any gauge flow
\begin{equation}
    i\hbar\frac{d}{d\lambda} S_{\hat{a} \hat{C}} \omega (\hat{p}_B) = \omega \left( \left[ \hat{p}_B, \hat{a}\hat{C}\right] \right)
    = \omega \left( \left[ \hat{p}_B, \hat{a}\right] \hat{C}\right) \approx_{\Gamma_C} 0 \ .
\end{equation}

Dirac observables can in principle be used to characterise physically distinct states on $\Gamma_C$, however, the algebraic approach was explicitly designed to not assume that a sufficiently large Dirac observable algebra can be realised as a subalgebra of $\mathcal{A}$. 
Instead, a ``neutral'' perspective is assumed to exist in the form of the space of gauge orbits on the constraint surface $\Gamma_\text{phys}=\Gamma_C/\thicksim_C$. These orbits are the direct analogs of the physical states of the PN approach. 
In practice, we do not attempt to actually integrate the gauge flows such as~\eqref{eq:ExampleAlgFlow}, which would indeed be more complicated than constructing physical states. Instead the orbit space is sampled by restricting to a relational gauge. 
Since constraint~\eqref{eq:momcon} is of the form~\eqref{eq:idealConstraint}, the discussion of Sect.~\ref{sec:AlgebraicIdealExample} directly applies. Picking particle $A$ as the reference, we identify $\hat{Z}=\hat{q}_A$\ as the reference variable, its commutant $Z'$\ consists of polynomials generated by $\hat{q}_A$\ and $\{ \hat{q}_i, \hat{p}_i\}_{i\in \bar{A}}$. 
It is natural to use the algebra generated by just $\{ \hat{q}_i, \hat{p}_i\}_{i\in \bar{A}}$\ as the corresponding fashionable algebra $\mathcal{F}$.\footnote{See Sect.~III-D-3 of \cite{AlgebraicPoT} for a discussion of the freedom remaining in the choice of $\mathcal{F}$\ once the reference variable is fixed.} 
The gauge choice is completed by fixing the value of the reference variable $q_A=\rho$, which corresponds to additional conditions on the algebraic states $\omega(\hat{q}_A \hat{a})=\rho\, \omega(\hat{a})$\ for all $\hat{a} \in \mathcal{A}$.

The result of this construction is that the system, when viewed from within the $A$-frame, has the degrees of freedom characterised completely by the subalgebra $\mathcal{F}$, which is equivalent to the reduced algebra of the PN approach~\eqref{eq:redAlgebraEx}. (See Sect.~\ref{sec:frameDynamics} for the discussion of projection of the physical Hamiltonian flow into the gauge-fixed reference frame perspective.) Any state on $\mathcal{F}$\ corresponds to a unique gauge-fixed state on the entire algebra $\mathcal{A}$. We think of this state as the gauge-sampled representative of its corresponding orbit. This should be analogous to the sampling of a physical Hilbert state~\eqref{eq:ExamplePhysStates} by the Page-Wootters method~\eqref{eq:ExamplePageWoottersState}, and in Sect.~\ref{sect:equivalence} we establish this link concretely. The value of the reference variable $q_A$\ can be shifted by the residual symmetry transformation generated by $\hat{C}$, the flow of which restricted to $\mathcal{F}$\ is generated by $\displaystyle \left( -\sum_{i\in \bar{A}}\hat{p}_i \right)$. However, in its original form the algebraic construction possessed no direct way for transforming between gauge choices associated with a pair of \emph{different} subsystems (for example from particle $A$-frame to particle $B$-frame). Sect.~\ref{sect:switchingIdeal} leans on the PN approach to create an algebraic method for switching between ideal reference frames.

As already mentioned in Sect.~\ref{sect:effective}, the effective approach can, in essence, be thought of as the semiclassical formulation of the algebraic approach. Here the space of states is characterised by a particular collection of expectation values that they assign to the elements of $\mathcal{A}$: the classical variables $q_i:=\langle \hat{q}_i \rangle$, $p_i = \langle \hat{p}_i \rangle$, and the quantum variables of~\eqref{eq:QuantumVariables} comprised of all the mixed moments $\Delta(q_A^{n_A} p_A^{m_A} q_B^{n_B} p_B^{m_B}...)$. The dynamics on this phase space is generated via the quantum Poisson bracket of~\eqref{eq:quantumPoisson} by the quantum Hamiltonian function
\begin{equation}
    \label{eq:HQ}
    H_Q := \langle \hat{H} \rangle = \sum_{i \in I} \frac{p_i^2 + (\Delta p_i)^2}{2m_i} + \expval*{V(\{\hat{q_i} - \hat{q}_j\})},
\end{equation}
where the last term can be expanded similarly when the potential is known. For instance, if the potential were quadratic $V \sim (\hat{q}_i -\hat{q}_j)^2$, one would have the following terms appearing
\begin{equation}
    \expval{V} \sim (q_i - q_j)^2 + (\Delta q_i)^2 + (\Delta q_j)^2 - 2\Delta (q_i q_j).
\end{equation}
The constraint~\eqref{eq:momcon} gives rise to an infinite number of quantum constraint functions: the expectation value of the constraint
\begin{equation} \label{eq:ExampleEffectiveC}
    C = \langle \hat{C} \rangle =  \sum_{i \in I} p_i,
\end{equation}
as well as an additional constraint function $\langle \hat{a} \hat{C} \rangle$ for each linearly independent element $\hat{a} \in \mathcal{A}$. It is convenient to use moment operators to systematically generate the tower of constraint functions order-by-order within the semiclassical hierarchy. For example, at order $\hbar$, we get $2N$\ independent constraint functions in addition to $C$\ of~\eqref{eq:ExampleEffectiveC}
\begin{equation}
    \begin{split}
    &C_{q_i} := \langle \widehat{\Delta q_i} \hat{C} \rangle =  \Delta(q_i p_i) + \frac{1}{2}i \hbar + \sum_{j \neq i} \Delta(q_ip_j) , \\   
    &C_{p_i} := \langle \widehat{\Delta p_i} \hat{C} \rangle = (\Delta p_i)^2 + \sum_{j \neq i} \Delta(p_i p_j).
    \end{split}
\end{equation}
If we were to truncate the system to this order (corresponding to $\mathscr{T}_2$\ in \eqref{eq:TruncOperator}) then this set of $2N+1$ effective constraints contains all of the remaining independent constraints.

Picking $A$ as our reference frame, we can solve these constraints to eliminate $p_A$\ and its moments in exact analogy to~\eqref{eq:ExampleAlgEliminateA}
\begin{equation}
    \begin{split}
    p_A &= - \sum_{i \in \bar{A}} p_i, \\
    \Delta(p_A q_i) = - \sum_{j \in \bar{A}} \Delta(q_i p_j) - \frac{1}{2} i \hbar \ , \quad i &\neq A,  \quad
    \Delta(p_A p_i) = - \sum_{j \in \bar{A}} \Delta(p_i p_j). 
    \end{split}
\end{equation}
The algebraic $A$-gauge conditions truncated to this order correspond to setting $q_A=\rho$\ and $\Delta(q_A y_i) = 0$ where $y_i \neq p_A$.

\section{Equivalence of approaches for ideal quantum reference frames}
\label{sect:equivalence}

In this section we directly compare the three QRF approaches introduced in the previous section: the PN framework, the algebraic approach and the effective semiclassical treatment. The three methods still have different domains of applicability and, before we proceed with our comparison, we determine that their current overlap is precisely the case of the ideal reference frame~\eqref{eq:con1},~\eqref{eq:idealConstraint}, cf.~Sect.~\ref{sect:POVMs}. 
The equivalence we will establish pertains to this case and requires aligning a few assumptions made across the three approaches. In particular, as discussed in Sect.~\ref{sec:AlgebraicMethod}, the algebraic method for constructing a QRF setup assumes that there is some algebra $\mathcal{A}$\ of operators on the kinematical Hilbert space $\mathcal{H}$\ that contains the gauge generating constraint $\hat{C}=\hat{C}^*$\ and a reference orientation observable operator $\hat{Z}=\hat{Z}^*$, such that
\begin{equation}
    \label{eq:ZCconjugate}
    [\hat{Z}, \hat{C}] = i\hbar \ .
\end{equation}
Now, let us assume, following the PN framework construction of Sect.~\ref{sect:trinity} that $\mathcal{H}=\mathcal{H}_S \otimes \mathcal{H}_R$, and that $\hat{Z} \in \mathcal{A}_R$. 
By taking the trace of~(\ref{eq:ZCconjugate}) over the system degrees of freedom with an arbitrary normalised system state, we conclude that there must be some operator $\hat{\tilde{G}}_R$ on $\mathcal{H}_R$\ that is canonically conjugate to the restriction of  $\hat{Z}$\ to $\mathcal{H}_R$. (Since $\hat{Z} \in \mathcal{A}_R$, this restriction is trivial.) 
Trivially extending $\hat{G}_R =  \mathds{1}_S \otimes \hat{\tilde{G}}_R\in \mathcal{A}_R$\ we have
\begin{equation}
[\hat{Z}, \hat{G}_R] =  i\hbar  \ .
\end{equation}
We now define $\hat{G}_S:=\hat{C}-\hat{G}_R$\ to put the general algebraically treatable constraint into the same form as~(\ref{eq:DiracQConstraint}). Clearly, the existence of a canonical conjugate frame orientation observable $\hat{Z}$ means that the algebraic approach requires $\sigma_R=\mathbb{R}$, so that the frame is ideal. On the other hand, unlike our presentation of the PN framework in Sect.~\ref{sect:trinity}, the algebraic treatment allows $\hat{G}_S$ to explicitly depend on $\hat{Z}$. This is in principle also permitted in the PN framework, e.g.\ see \cite{Hoehn:2023axh} but not yet fully developed. Additionally, all three approaches apply to some factorisable constraints 
\begin{equation} \label{eq:factorcon}
\hat{C} = \hat{N} (\hat{G}_S+\hat{G}_R) \ \,,
\end{equation}
where $\hat N$ is some factor that may or may not have zero in its spectrum. For example, it may be the lapse factor in a Hamiltonian constraint, or, as we will discuss in Sect.~\ref{sect:degenerateFrames}, a factor in a constraint involving degenerate QRFs, such as relativistic internal clocks.
In order for such a constraint to be treatable by all three methods, we need $[\hat{N},\hat{G}_S+\hat{G}_R]=0$\ in addition to the same ideal frame conditions for the factor constraint $\hat{G}_S+\hat{G}_R$\ as before.

For the rest of this section (as well as in Sect.~\ref{sect:switchingIdeal} and~\ref{sect:rel}) we focus on the current common domain of the three approaches, namely, ideal QRFs, governed by the constraint~\eqref{eq:idealConstraint}. In this context, we first establish the equivalence between the PN and the algebraic approaches in Sect.~\ref{sect:algebraicIdealClock}, and then use the existing (semiclassical) connection between the algebraic and the effective approaches discussed in Sect.~\ref{sssec_algeffequiv} to relate the latter to the PN framework in Sect.~\ref{sect:effectiveIdealClock}. We look at the relation between the three approaches within the concrete example of the free Newtonian particle in Sect.~\ref{sect:NewtonianParticle}. In Sect.~\ref{sect:degenerateFrames}, we extend our equivalence argument to the case of degenerate ideal QRFs, such as relativistic internal clocks.

\subsection{Linking the algebraic approach with the PN framework}
\label{sect:algebraicIdealClock}

Here we shall establish the equivalence between the algebraic and PN approaches in the following sense: the PN framework provides a concrete Hilbert space realisation of the more abstract algebraic approach, thereby encoding equivalent physical data.

The end result of the algebraic QRF construction of Sect.~\ref{sec:AlgebraicMethod} in the case of an ideal QRF~\eqref{eq:idealConstraint} is the observed system subalgebra $\mathcal{F}=\mathcal{A}_S\subset \mathcal{A}$\ together with the flow generated by $\hat{C}$\ that transforms the observed system $S$\ along with the changes of orientation of the reference system $R$. 
The view of $S$ from the perspective of frame $R$\ when its orientation is $\rho$ is captured by the almost-positive states $\omega_{R|\rho}$.\footnote{{For convenience we slightly change notation here compared to Sect.~\ref{sec:AlgebraicMethod}. Algebraic gauge-fixed states will from now on be labeled using the subsystem label (e.g.\ $R$) rather than using the reference orientation observable (e.g.\ $q_R$).}}. 
These states are required to be positive on $\mathcal{A}_S$ but are otherwise allowed to take arbitrary values on its elements. 
However, the values they assign to all other elements of $\mathcal{A}$\ are completely fixed by constraint conditions and the gauge choice
\begin{equation}
    \label{eq:algebraicFrame}
    \omega_{R \vert \rho}(\hat{a} \hat{C}) = 0, \quad \omega_{R \vert \rho}(\hat{q}_R \hat{a}) = \rho \omega_{R \vert \rho}(\hat{a}), 
\end{equation}
for all $\hat{a} \in \mathcal{A}$. Given a system observable $\hat{a}_S\in \mathcal{A}_S$, the value $\omega_{R \vert \rho}(\hat{a}_S)$\ is the expectation value of measurement $a_S$\ when $R$ is in orientation $\rho$.

Sect.~\ref{sect:trinity} provides two methods for capturing the same $R$-perspective information within the PN framework: (1) by constructing a relational Dirac observable $O_R^{\rho}(\hat{a}_S)$~\eqref{eq:relobs} and evaluating its expectation value in a physical state and 
(2) by evaluating the expectation value of the non-invariant system observable using relational Page-Wootters states obtained by projection~\eqref{PWred}. 
As originally shown in~\cite{Hoehn:2019fsy} these two ways of jumping into $R$'s perspective are equivalent, with both methods leading to identical relational expectation values~\eqref{eq:PWExpVal}. 
Below we show that the same expectation value is also obtained if one uses an algebraic almost-positive state corresponding to frame $R$.

Given a kinematical system observable $\hat{a}_S \in \mathcal{A}_S$ and an algebraic solution-state to the constraint with the frame properties~\eqref{eq:algebraicFrame} (see Sect.~\ref{sect:algebraicClock}), 
the following equation holds (see App.~\ref{app:equivalenceAlgebraic} for details)
\begin{equation}
    \omega_{R \vert \rho'}(O_R^{\rho}(\hat{a}_S)) = \omega_{R \vert \rho'}( e^{-i(\rho' - \rho) \hat{G}_S / \hbar} \hat{a}_S e^{i(\rho' - \rho) \hat{G}_S / \hbar}).
\end{equation}
Note that in the above expression the orientation reading of the algebraic state $\rho'$ is not necessarily equal to the conditioning $\rho$ in the definition of the Dirac observable. When we do set $\rho'=\rho$, we immediately get
\begin{equation}
    \omega_{R \vert \rho}(O_R^{\rho}(\hat{a}_S)) = \omega_{R\vert \rho}(\hat{a}_S).
    \label{eq:equivalenceAlgebraic}
\end{equation}
We have therefore established that the expectation value of a kinematical system observable $\hat{a}_S$ evaluated in an algebraically gauge-fixed state $\omega_{R\vert \rho}$ coincides with the value assigned by that state to the corresponding relational
Dirac observable $O_R^{\rho}(\hat{a}_S) \in \mathcal{A}_\text{inv}$. At a formal level, comparing this with~\eqref{eq:PWExpVal}, this expectation value is also equivalent to the one obtained via Page-Wootters reduced states within the PN framework.

To see this last equivalence explicitly, we propose a concrete Hilbert space realisation of the algebraic reference frames 
\begin{equation}
    \omega_{R \vert \rho}(.) := \bra{\Psi}(\mathds{1}_S \otimes \dyad{\rho} ) (.) \ket{\Psi},
    \label{eq:stateReal}
\end{equation}
where $\Psi \in \mathcal{H}_\text{phys}$ is a physical state that corresponds to a solution of the constraint and the inner product is the kinematical one, denoted by the angular brackets instead. This expression coincides with conditioning the physical state on the ``bra'' side using~\eqref{PWred} and extending the resulting state back to the kinematical Hilbert space using the definite reference state $|\rho\rangle$. 
Clearly, because of the ``projector'' $\dyad{\rho}$ on the left of the argument and with a physical state on the right, 
this realisation obeys both of the algebraic frame and constraint properties (\ref{eq:algebraicFrame}).

Using an algebraic state of the form~\eqref{eq:stateReal}, we show in App.~\ref{app:equivalenceAlgebraic} that (\ref{eq:equivalenceAlgebraic}) slightly generalises and holds in the same form also for non-ideal QRFs. 
Although the expectation value in (\ref{eq:equivalenceAlgebraic}) is with respect to a gauge-fixed state; using the concrete Hilbert space realisation (\ref{eq:stateReal}), 
we can cast it as a physical expectation value. The key is to note that while $\Ket{\Psi}$ is a physical state, 
$(\mathds{1}_S \otimes \dyad{\rho}  ) \Ket{\Psi} \equiv \ket{\psi}$ is a kinematical state that group averages to the same physical state, i.e.\
$ \Pi_\mathrm{phys} \ket{\psi} = \Ket{\Psi}$. Explicitly, we have
\begin{equation}
    \begin{split}
    \Pi_\mathrm{phys} \ket{\psi} &= \int_\mathbb{R}  \dd{\rho'} \left(\mathds{1}_S \otimes \dyad{\rho + \rho'}{\rho} \right) e^{-i\rho' \hat{G}_S / \hbar} \Ket{\Psi} \\
    &= \int_\mathbb{R} \dd{\rho'} (\mathds{1}_S \otimes \dyad{\rho + \rho'}{\rho + \rho'} ) \Ket{\Psi} = \Ket{\Psi} \ ,
    \end{split}
\end{equation}
where we used $\hat{G}_S \Ket{\Psi} = - \hat{G}_R \Ket{\Psi}$, shifted $\rho' \to \rho' - \rho$, and used the resolution of the identity (\ref{eq:resid}). 
From the definition of the physical inner product (\ref{eq:PhysicalIP}) and~\eqref{eq:PWExpVal} we find
\begin{equation}
\label{eq:algDirac} 
    \begin{split}
    \Bra{\Psi} \dirac{R}{\rho}{\hat{a}_S} \Ket{\Psi} &= \mel{\psi}{\,\Pi_\mathrm{phys}\, \dirac{R}{\rho}{\hat{a}_S}}{\psi} \\ 
    &= \bra{\Psi} (\mathds{1}_S \otimes \dyad{\rho} ) \dirac{R}{\rho}{\hat{a}_S} \ket{\Psi} = \omega_{R \vert \rho}(\dirac{R}{\rho}{\hat{a}_S}) . 
    \end{split}
\end{equation}
We used the fact that $\dirac{R}{\rho}{\hat{a}_S}$ being a strong Dirac observable commutes with the projector $\Pi_\mathrm{phys}$. 
Finally, invoking again~\eqref{eq:PWExpVal}, we  arrive at the equalities
\begin{equation}
    \label{eq:Phys-to-PWexp}
    \begin{split}
   \omega_{R \vert \rho}(\dirac{R}{\rho}{\hat{a}_S}) &= \Bra{\Psi}O^\rho_R(\hat{a}_S) \Ket{\Psi} \\
    &= \expval*{\,\hat{a}_S\,}{\psi_{S| R}(\rho)}
     \\
    &=\bra{\Psi}(\mathds{1}_S \otimes \dyad{\rho} ) \hat a_S  \ket{\Psi} =\omega_{R \vert \rho}(\hat{a}_S)\,. 
    \end{split}
\end{equation}
(In the third expression above, the expectation value is taken within the perspectival Hilbert space, with $\hat{a}_S$ denoting the observable's action on $\mathcal{H}_S$.) Hence, we established that the Page--Wootters conditioning is the Hilbert space-based realisation (\ref{eq:stateReal}) of gauge-fixed states of the algebraic approach (and slightly generalises them to encompass non-ideal frames).

\subsection{Linking the semiclassical effective approach with the PN framework}
\label{sect:effectiveIdealClock}

In the effective semiclassical construction, the algebraic quantum state is replaced by the expectation values and moments it assigns to kinematical observables. The description of $S$\ from the perspective of $R$\ consists of the expectation values and moments of the observables of $S$\ up to some truncation order $M$, which are restricted to correspond to a positive state on $\mathcal{A}_S$\ but are otherwise free to take any values. The values of all other classical and quantum variables are then completely determined by the constraint functions $\langle\hat{a} \hat{C} \rangle = 0$ and gauge conditions~\eqref{eq:EffectiveGaugeCond}. To find the relational expectation value of a system observable $\hat{a}_S$, we would expand $\langle \hat{a}_S \rangle$\ in expectation values and moments as in~\eqref{eq:effExpand} to order $M$.

As established in Sect.~\ref{sssec_algeffequiv}, before truncation is performed, effective constraint functions and gauge conditions are exactly equivalent to their algebraic counterparts~\eqref{eq:algebraicFrame}. It then follows from~\eqref{eq:equivalenceAlgebraic} that
\begin{equation}
    \langle O_R^{\rho}(\hat{a}_S) \rangle = \langle \hat{a}_S \rangle \ ,
\end{equation}
when both sides are expanded in classical and quantum variables as in~\eqref{eq:effExpand} and the constraint and $R$-gauge conditions are imposed. It further follows that the equality still holds when both sides are truncated at semiclassical order $M$, giving us an effective version of agreement with the PN framework.

There is, however, a priori one important caveat. A truncated effective system possesses its own notion of invariant observables, namely the functions $h_\text{obs}$ that have a vanishing Poisson bracket~\eqref{eq:quantumPoisson} with the truncated system of constraints up to order $M$, when evaluated on the truncated constraint surface, that is, 
\begin{equation}\label{eq:effectiveObservables}
\mathscr{T}_M \left\{ \mathscr{T}_M(h_\text{obs}), \mathscr{T}_M( \langle \hat{a} \hat{C} \rangle ) \right\} \approx_{\Gamma_C}  0 \ ,  
\end{equation}
for any $\hat{a} \in \mathcal{A}$. We therefore need to explicitly verify that truncated expressions for the relational Dirac observables satisfy~\eqref{eq:effectiveObservables}, yielding invariant functions of the truncated effective QRF. 
As noted earlier, these observables are strong Dirac observables \cite{Hoehn:2019fsy} and from (\ref{eq:quantumPoisson}) it immediately follows that $\acomm*{\expval*{\dirac{R}{\rho}{\hat{a}_{S}}}}{\expval*{\hat{C}}} = 0$. Furthermore, we find
\begin{equation}
    \label{eq:effStrongDirac}
    \begin{split}
    \acomm*{\expval*{O_R^{\rho}(\hat{a}_S)}}{\expval*{\hat{a}\hat{C}}} 
    &= \frac{1}{i \hbar} \expval*{\comm*{O_R^{\rho}(\hat{a}_S)}{\hat{a} \hat{C}}}  \\
    &= \frac{1}{i \hbar} \expval*{\comm*{O_R^{\rho}(\hat{a}_S)}{\hat{a}} \hat{C}}
    + \frac{1}{i \hbar}  \expval*{\hat{a} \comm*{O_R^{\rho}(\hat{a}_S)}{\hat{C}}} \ ,
    \end{split}
\end{equation}
where the second term in the final expression is identically zero while the first term vanishes on the constraint surface.
Thus, the functions $\expval*{\dirac{R}{\rho}{\hat{a}_S}}$ are gauge invariant on the untruncated quantum phase space $\Gamma$. 

In order to show that this is still true after truncation up to the corresponding order, we use the result from~\cite{SemiclassicalLie} that the truncation operation commutes with the quantum Poisson bracket. That is, for any pair of functions $f$, $g$ of generator expectation values $\langle \hat{y}_i\rangle$\ and their moments~\eqref{eq:QuantumVariables} we have
\begin{equation}
    \mathscr{T}_M \acomm*{\mathscr{T}_M (f)}{\mathscr{T}_M (g) } 
    = \mathscr{T}_M \acomm*{f}{g}.
    \label{eq:truncPoisson}
\end{equation}
We have just shown that the right hand side in (\ref{eq:truncPoisson}) vanishes for the Poisson bracket between a Dirac observable and all effective constraints. 
Therefore, we find that the Poisson bracket between truncated Dirac observables and truncated constraints on the left hand side also vanishes, when evaluated on the constraint surface, to within the order of truncation. 
In other words, the following diagram commutes up to terms of semiclassical order $M+1$

\begin{equation}
    \begin{tikzcd}[column sep=6em, row sep=3em]
        \expval*{\dirac{R}{\rho}{\hat{a}_S}}, \expval*{\hat{C}} \arrow[shift right]{r}{\mathscr{T}_M} \arrow[swap]{d}{\acomm{.}{.}} & \mathscr{T}_M \expval*{\dirac{R}{\rho}{\hat{a}_S}}, \mathscr{T}_M \expval*{\hat{C}} \arrow{d}{\acomm{.}{.}} \\
        \acomm*{\expval*{\dirac{R}{\rho}{\hat{a}_S}}}{\expval*{\hat{C}}} \arrow[shift right, swap]{r}{\mathscr{T}_M} & \acomm*{\mathscr{T}_M \expval*{\dirac{R}{\rho}{\hat{a}_S}}}{\mathscr{T}_M \expval*{\hat{C}}} \approx {\mathscr{T}_M} \acomm*{\expval*{\dirac{R}{\rho}{\hat{a}_S}}}{\expval*{\hat{C}}}
    \end{tikzcd}
\end{equation}
Hence, within the truncated system, the truncated expectation values of relational Dirac observables $\mathscr{T}_M \expval*{\dirac{R}{\rho}{\hat{a}_S}}$ remain invariant  up to the order of truncation, providing a concrete link between effective QRFs and the PN framework.

\subsection{Example: free Newtonian particle}
\label{sect:NewtonianParticle}

To showcase the interplay between the three approaches in a concrete setting, let us consider a system of two particles governed by the following Hamiltonian constraint 
\begin{equation}
    {\hat{H}} = \frac{1}{2} \hat{p}_S^2 + \hat{p}_C  \,,
\end{equation}
which was treated according to the PN framework in \cite{Hohn:2018toe}. Because the constraint is also the Hamiltonian, the reference frame is temporal: we will refer to it as the \emph{clock} $C$ and use notation that is typical in discussion of relational dynamics \cite{Hoehn:2019fsy,Smith2019quantizingtime,giovannettiQuantumTime2015}; e.g., rather than $\rho$ we now use an evolution label $\tau$. 

We take the system and clock algebras to be generated by complex polynomials in canonical variables $[\hat{q}_S, \hat{p}_S] = i\hbar$\ and $[\hat{t}_C, \hat{p}_C] = i\hbar$, respectively. 
We immediately see that both $\hat{p}_S$\ and $\hat{p}_C$\ are strong Dirac observables. Let us examine the expressions and expectation values of the relational Dirac observables $\dirac{C}{\tau}{\hat{a_S}}$. 
For example, using~\eqref{eq:idealDirac} (see also \cite{Hohn:2018toe}),
\begin{equation}
    \label{eq:particleDirac}
    \dirac{C}{\tau}{\hat{q}_S} = e^{-i (\hat{t}_C - \tau) \hat{p}^2_S/(2\hbar) }\, \hat{q}_S e^{i(\hat{t}_C - \tau) \hat{p}^2_S/(2\hbar) } 
    =  \hat{q}_S - (\hat{t}_C - \tau)\hat{p}_S,
\end{equation}
which indeed commutes with the constraint. 

Now, let $\omega_{C \vert \tau}$ be an algebraic solution-state {satisfying} \eqref{eq:algebraicFrame}. Using \eqref{eq:particleDirac}, 
\begin{equation}
    \label{examplealg}
    \omega_{C \vert \tau}(\dirac{C}{\tau}{\hat{q}_S}) = \omega_{C \vert \tau}(\hat{q}_S) - \omega_{C \vert \tau}((\hat{t}_C - \tau)\hat{p}_S) 
    =  \omega_{C \vert \tau}(\hat{q}_S), 
\end{equation}
as expected from \eqref{eq:equivalenceAlgebraic}. 

For the effective approach we expand constraints and observables in quantum and classical variables as in~\eqref{eq:effExpand}. For example,
\begin{equation}
    \label{eq:NewtonianC_H}
    {H} = \frac{1}{2} p_S^2 + p_C + \frac{1}{2} (\Delta p_S)^2 
\end{equation}
and
\begin{equation} \label{eq:Newtonian_Oq_S}
\left\langle \dirac{C}{\tau}{\hat{q}_S} \right\rangle = q_S - (t_C - \tau)p_S - \Delta(t_C p_S) \ .
\end{equation}
Now fixing the gauge according to \eqref{eq:EffectiveGaugeCond} means setting $\Delta(t_C p_S)=0$ and further fixing $t_C=\tau$, we  obtain the effective analog of~\eqref{examplealg}
\begin{equation}
   \left\langle \dirac{C}{\tau}{\hat{q}_S} \right\rangle = q_S\,.
\end{equation}

Since the expression above is not truncated, and since $[\dirac{C}{\tau}{\hat{q}_S}, \hat{H}]=0$, we are guaranteed to find $\{\langle \dirac{C}{\tau}{\hat{q}_S} \rangle, H\}=0$\ for the Poisson bracket defined by~\eqref{eq:quantumPoisson}. As a particular example of relation~\eqref{eq:truncPoisson}, we can check that the bracket still vanishes after the $M=0$\ truncation (i.e.\ at the classical order), 
which is the only non-trivial truncation for~\eqref{eq:NewtonianC_H} and~\eqref{eq:Newtonian_Oq_S}. The truncated expressions are
\begin{equation}
    \mathscr{T}_0 \expval*{\dirac{C}{\tau}{\hat{q}_S}}  = q_S - (t_C - \tau) p_S \ ,  \quad \text{and} \quad \mathscr{T}_0 H = \frac{1}{2} p_S^2 + p_C \ .
\end{equation}
Given that the Poisson bracket between classical variables is identical to the classical canonical Poisson relations, it is now straightforward to verify $\mathscr{T}_0 \{ \mathscr{T}_0 \langle \dirac{C}{\tau}{\hat{q}_S} \rangle, \mathscr{T}_0 H \}=0$ as we expected based on~\eqref{eq:truncPoisson}.

\subsection{Dynamics within a reference frame}
\label{sec:frameDynamics}

As discussed at the start of Sect.~\ref{sect:trinity}, constraints associated with reference frame transformations fall into two broad categories: temporal, encoding reparametrisation invariance of time evolution, and spatial (broadly speaking), encoding redundancy of the kinematical description of the system's configuration. While constructing QRFs, both types of constraints can be treated in the same way, as we have in fact done up to this point. An important difference does arise when one defines time evolution of the constrained theory either on the physical Hilbert space or within a frame perspective.

In the case of a temporal constraint, typical for gravitational theories, the constraint itself is also the Hamiltonian of the total system $\hat{C} = \hat{H}$ (see the example of Sect.~\ref{sect:NewtonianParticle}). The Hamiltonian therefore has a vanishing action on physical states, which, in this case, correspond to entire time-evolution orbits of the system. 
Change over time only emerges when one selects a particular reference system, the orientations of which will parametrise the flow of time. In the PN framework, one can track change over the time read by clock $C$\ within the observed system $S$\ encoded in a physical state by evaluating one-parameter families of relational Dirac observables $\mathcal{O}^\tau_C(\hat{a}_S)$, as clock configuration $\tau$\ varies. 
Alternatively, one can jump into the clock frame perspective: the one-parameter family of $C$-frame states $|\psi_{|C}(\tau) \rangle = \mathcal{R}_C (\tau) \Ket{\Psi}$\ represents the time evolution of $S$\ relative to $C$\ encoded in $\Ket{\Psi}$. 
In both cases, time evolution is generated by the true (i.e. non-vanishing) system Hamiltonian $\hat H_S$. The crux is that if there are multiple clocks, the physical time evolution generator depends on the choice of that clock \cite{Hoehn:2019fsy,Hoehn:2020epv,Chataignier:2024eil,DeVuyst:2024uvd}. In the algebraic case, time evolution of $S$\ relative to clock $C$\ is similarly given by the one-parameter family of gauge-fixed states $\omega_{C|\tau} = S_{\hat{C}} (\tau-\tau_0) \omega_{C|\tau_0}$\ on $\mathcal{A}_S$, using the flow defined by~\eqref{eq:AlgebraicSFlow}. Analogously, on the truncated semiclassical phase space of the effective theory time evolution relative to $C$\ is given by the unique combination of Poisson flows $X_{\langle \hat{a}\hat{C}\rangle}(.)\equiv \{.,\langle \hat{a}\hat{C}\rangle\} $\ that preserves conditions~\eqref{eq:EffectiveGaugeCond} and uniformly increments the reading of the clock $q_c\equiv\langle \hat{q}_C \rangle$. Because time evolution governed by a Hamiltonian constraint is discussed at length elsewhere, we will not devote any more space to it here but instead refer the interested reader to in-depth discussions in~\cite{Hoehn:2019fsy, Hoehn:2020epv,Chataignier:2024eil} for the PN framework, in~\cite{AlgebraicPoT} for the algebraic approach, and in~\cite{EffectiveConstrRel, EffectivePoT1, EffectivePoT2,Hohn:2011us} for the effective semiclassical approach.

When the constraint is non-temporal and the constrained system does possess a separate true Hamiltonian $\hat{H}$\ governing time evolution, as in the translation-invariant example of Sect.~\ref{sect:example}, one may wonder how this evolution projects into the perspective of a reference frame. Once again, in the case of the PN framework this procedure is discussed in detail elsewhere (see for example~\cite{Hoehn:2023ehz, Vanrietvelde:2018pgb,Vanrietvelde:2018dit}). However, the primary literature on algebraic and effective QRFs is focused on implementing the Hamiltonian constraint and does not discuss time evolution in non-temporal QRFs. The purpose of the rest of this subsection is to fill this gap within the literature.

In particular, we assume that the Hamiltonian is a strong Dirac observable $[\hat{H}, \hat{C}]=0$, otherwise additional restrictions may be needed in order to have a well-defined physical time-evolution flow. For the purpose of applying the algebraic method, we will further assume $\hat{H} \in \mathcal{A}$ (although it is also possible to work with an outer derivation on $\mathcal{A}$, as long as it annihilates the constraint).\footnote{Specifically, for type III von Neumann algebras, the Hamiltonian need not be in the algebra.}  
As a Dirac observable, the Hamiltonian has a well-defined action on the physical Hilbert space of the PN framework and can be used to generate Schr\"odinger- or Heisenberg-picture time evolution directly on $\mathcal{H}_\text{phys}$\ or $\mathcal{A}_\text{phys}$. When jumping into the frame $R$ perspective, the Hamiltonian operator is projected like any other Dirac observable using~\eqref{redalg} 
\begin{equation}
    \label{eq:asr}
    \mathcal{R}_R(\rho) \mathcal{O}_R^\rho(\hat{a}_S) \mathcal{R}^\dagger_R(\rho) = \Pi_{|R} \hat{a}_S \Pi_{|R} =: \hat{a}_{S|R}.
\end{equation}
In the ideal reference frame scenario, the Hamiltonian, like any other element of $\mathcal{A}$, consists of products between polynomials in $\hat{q}_R$\ and $\hat{p}_R$\ and some elements $\hat{a}_{S\, i} \in \mathcal{A}_S$. 
Let $\hat{H} \equiv H(\hat{q}_R, \hat{p}_R; \hat{a}_{S\, i})$\ be ordered so that all $\hat{q}_R$s are on the left while the $\hat{p}_R$s are on the right of each term in the sum, then the $R$-perspective reduced Hamiltonian on $\mathcal{H}_{| R}$ is given by
\begin{equation}
    \label{eq:reducedH}
    \hat{H}_{|R:\rho} :=\mathcal{R}_R (\rho) \hat{H} \mathcal{R}^\dagger_R (\rho) = H(\rho,-\hat{G}_S,\hat{a}_{S\, i}) \, 
\end{equation}
The latter expression follows directly from definitions~\eqref{PWred} and~\eqref{PWinv}, and the properties of the physical projection $\hat{C} \Pi_\mathrm{phys} |\psi \rangle=0$\ and~\eqref{projS}. 
By construction, $e^{-it\hat{H}_{|R:\rho}/\hbar} = \mathcal{R}_R(\rho) e^{-it\hat{H}/\hbar} \mathcal{R}^\dagger_R(\rho)$, so that the projected Hamiltonian generates the projection of the time evolution onto the states of $S$\ relative to $R$. That is, for $ | \psi_{|R}(\rho) \rangle = \mathcal{R}_R(\rho) \Ket{\Psi}$, we have
\begin{equation}
    e^{-it\hat{H}_{|R:\rho}/\hbar} | \psi_{|R}(\rho) \rangle = \mathcal{R}_R(\rho) \left( e^{-it\hat{H}/\hbar} \Ket{\Psi} \right)\ .
\end{equation}

For an example, we consider again the model of Sect.~\ref{sect:example} and compute the form of the Hamiltonian~\eqref{eq:translationInvariantHam} when it is projected into a given particle's reference frame. For $R = A$, with $\rho_A=0$, we find 
\begin{equation}
    \begin{split}
    \label{eq:ExampleFrameAHam}
    \hat{H}_{|A:0} &=  \sum_{i \neq A} \frac{\hat{p}_i^2}{2m_i} + \frac{1}{2m_A} (- \sum_{i \neq A} \hat{p}_i)^2 + \left. V(\{\hat{q}_i - \rho_A \}_{i \neq A}) \right|_{\rho_A=0} \\
    &= \frac{1}{2} \sum_{i \neq A} \left( \frac{1}{m_i} + \frac{1}{m_A} \right) \hat{p}_i^2 + \sum_{\substack{i \neq j \\ i,j \neq A}} \frac{\hat{p}_i \hat{p}_j}{m_A} + V(\{\hat{q}_i\}_{i \neq A}).
    \end{split}
\end{equation}
Note that the potential only depends on the $\hat{q}_i - \rho_A$ since other relative position observables can be written as linear combinations: $\hat{q}_i - \hat{q}_j = \hat{q}_i - \rho_A - (\hat{q}_j - \rho_A)$. This result matches \cite[Eq.~(15)]{Vanrietvelde:2018pgb}.

In the algebraic and effective approaches the method for reducing time evolution is somewhat different but yields an equivalent result for an ideal QRF. Specifically, while the space of physical states, $\Gamma_\text{phys}$\ of~\eqref{eq:AlgPhysicalStates}, is not explicitly constructed, time evolution generated by $\hat{H}$\ is well defined when evaluated on Dirac observables $[\hat{O}, \hat{C}]=0$, via
\begin{equation} \label{eq:AlgebraicFrameEvolution}
i\hbar\frac{d}{dt} S_{\hat{H}} \omega ( \hat{O} ) = \omega ( \comm*{\hat{O}}{\hat{H}}) \ . 
\end{equation}
This flow is gauge-independent in the sense that expressions on both sides of the differential Eq.~\eqref{eq:AlgebraicFrameEvolution} are invariant under the flows~\eqref{eq:AlgebraicGaugeFlow} generated by the constraint when the state is a solution of the constraint, that is $\omega(\hat{a}\hat{C})=0$. The above flow is only unique up to the addition of arbitrary gauge flows: the Hamiltonian $\hat{H}' = \hat{H} + \hat{h}\hat{C}$\ for any $\hat{h} \in \mathcal{A}$\ generates an equivalent evolution of Dirac observables when evaluated in solution states.

When reducing the Hamiltonian to gauge-fixed states of a particular reference frame, one has to select the unique equivalent Hamiltonian $\hat{H}'$\ that preserves the algebraic gauge conditions  in~\eqref{eq:algebraicFrame}. (Constraint conditions are automatically preserved since $[\hat{H}', \hat{a}\hat{C}]=\left([\hat{H}, \hat{a}] + [\hat{h}, \hat{a}\hat{C}] + [\hat{h}\hat{C}, \hat{a}] \right) \hat{C}$\ vanishes on solution states.) From the algebraic decomposition conditions for a reference frame listed in Sect.~\ref{sect:algebraicClock}, it follows that any element of $\mathcal{A}$\ can be uniquely written as a sum $\hat{a} = \hat{a}_1 + \hat{a}_2\hat{C}$, for some $\hat{a}_1, \hat{a}_2 \in \mathcal{A}$, such that $[\hat{a}_1, \hat{q}_R]=0$. Decomposing the original Hamiltonian in this way 
\begin{equation}
\hat{H} = \hat{H}_{R} + \hat{h}_0 \hat{C} \ ,
\end{equation}
we see that $\hat{H}_R=\hat{H} - \hat{h}_0\hat{C}$\ is precisely the equivalent Hamiltonian that generates the flow which preserves frame $R$\ gauge conditions. Explicitly, using $[\hat{H}_R, \hat{q}_R]=0$,
\begin{equation}
i\hbar \frac{d}{dt} S_{\hat{H}_R} \omega \left( (\hat{q}_R - \rho) \hat{a} \right)  = \omega \left( \left[ (\hat{q}_R - \rho) \hat{a}, \hat{H}_R \right]\right) = \omega \left( (\hat{q}_R - \rho) \left[ \hat{a}, \hat{H}_R \right]\right) \ , 
\end{equation}
which vanishes on the states satisfying gauge conditions of frame $R$. 

Let us examine the form of $\hat{H}_R$\ for an ideal reference frame. Writing $\hat{H} \equiv H (\hat{q}_R, \hat{p}_R; \hat{a}_{S\, i})$\ with the same ordering as before, we note that any power of $\hat{p}_R$ can be written in the form
\begin{equation}
\hat{p}_R^n = \left(\hat{C}-\hat{G}_S \right)^n = \left( -\hat{G}_S \right)^n + \hat{a} \hat{C} \ ,
\end{equation}
for some $\hat{a}\in\mathcal{A}$, where we used the fact that $[\hat{G}_S, \hat{C}]=0$. Therefore, writing all powers of $\hat{p}_R$\ inside the expression for $\hat{H}$\ in this form, 
\begin{equation}
\hat{H} = H(\hat{q}_R, -\hat{G}_S; \hat{a}_{S\, i}) + \hat{b} \hat{C} \ ,
\end{equation}
for some $\hat{b}\in\mathcal{A}$. Since $[H(\hat{q}_R, -\hat{G}_S; \hat{a}_{S\, i}),\hat{q}_R]=0$, evidently $\hat{H}_R = H (\hat{q}_R, -\hat{G}_S; \hat{a}_{S\, i})$\ is the correct generator of time evolution as seen from the perspective of frame $R$. Evolving the value of an arbitrary relational observable $\hat{a}_S\in\mathcal{A}_S$\ in a gauge-fixed state using $\hat{H}_R$\ we get
\begin{equation}
    \begin{split}
        i\hbar \frac{d}{dt} S_{\hat{H}_R} \omega \left( \hat{a}_S \right) &= \omega \left( \left[ \hat{a}_S, H(\hat{q}_R, -\hat{G}_S; \hat{a}_{S\, i}) \right] \right)  \\ &=  \omega \left( \left[ \hat{a}_S, H(\rho, -\hat{G}_S; \hat{a}_{S\, i}) \right] \right) =  \omega \left( \left[ \hat{a}_S, \hat{H}_{|R:\rho} \right] \right) \ ,
    \end{split}
\end{equation}
where we used the fact that $\hat{q}_R$\ can be moved all the way to the left, since $[\hat{a}_S, \hat{q}_R]=0$, and applied the $R$-gauge conditions. The result is that the $R$-gauge time evolution in the algebraic approach is generated by a reduced Hamiltonian of the same form as~\eqref{eq:reducedH} of the PN construction. 
In particular, for the example of Sect.~\ref{sect:example}, the generator of time evolution in the particle $A$\ frame would be precisely the Hamiltonian of~\eqref{eq:ExampleFrameAHam}.

Finally, let us briefly outline the analogous construction in the effective semiclassical approach. The most general time evolution flow that is compatible with gauge freedom encoded in the constraint $\hat{C}$, is generated via the Poisson bracket~\eqref{eq:quantumPoisson} by 
\begin{equation}
H' = \langle \hat{H}\rangle + \alpha_0 \langle \hat{C} \rangle + \sum_i\alpha_i C_i \ ,
\end{equation}
where $C_i$\ are the various additional quantum constraint functions up to the appropriate order (such as~\eqref{eq:EffectiveConstraintFunctions}) and $\alpha_i$\ are arbitrary functions of the classical and quantum variables. 
In order to project the Hamiltonian flow within a particular reference frame one looks for a combination of $\alpha_i$s such that the flow $\{., H'\}$\ preserves the $R$-gauge conditions~\eqref{eq:EffectiveGaugeCond}. Using the equivalence between effective and algebraic constraints, gauge flows, and gauge conditions discussed in Sect.~\ref{sect:effective}, we can deduce that, in the case of an ideal QRF, $H' = \langle \hat{H}(\hat{q}_R, -\hat{G}_S; \hat{a}_{S\, i}) \rangle$\ provides the desired flow, which on the gauge fixing surface is equivalent to the flow generated by the expectation value $\langle \hat{H}_{|R:\rho} \rangle$\ of~\eqref{eq:reducedH}.

\subsection{Degenerate quantum reference frames}
\label{sect:degenerateFrames}

As noted around~\eqref{eq:factorcon}, the currently developed form of all three approaches to QRFs can also be applied to some factorisable constraints. (For details, see discussions in \cite{Hoehn:2020epv,Hohn:2018toe,Hohn:2018iwn,DeVuyst:2024uvd} for the PN formalism, in \cite{QDSR,AlgebraicPoT} for the algebraic one, and in \cite{EffectiveConstrRel,EffectivePoT1,EffectivePoT2,Hohn:2011us} for the effective one.) Let us now explore their relation for an interesting family of such cases.

So far we have assumed that the reorientation generator $\hat{G}_R$ in~\eqref{eq:DiracQConstraint} has a non-degenerate continuous spectrum. We will now permit it to have a degenerate spectrum, provided the degeneracy is independent of the eigenvalues (except for possibly a zero-measure set), the prime example being $\hat{G}_R\propto\hat{p}_R^2$ for some canonical momentum $\hat p_R$, which has a two-fold degenerate spectrum (except for the zero-measure set $p_R=0$). 
This case has been discussed at length in section \ref{sect:degQRF} of chapter \ref{ch:qrfReview}.
For definiteness, we now specialise to double degeneracy, which is physically the most interesting class. In this case, we may still invoke an ideal QRF orientation observable. We will exploit this to argue that the three approaches encode the same relational information per degeneracy sector in this case.

\subsubsection{Doubly degenerate frame reorientation operators}
\label{sssec_doubledeg}

For the remainder of this section we will consider constraints of the form,
\begin{equation}
    \label{eq:DegenerateC}
    \hat{C} = \hat{p}_R^2 - \hat{G}_S  \equiv \hat{C}_{+} \hat{C}_{-},
\end{equation}
where $\comm*{\hat{p}_R}{\hat{G}_S} = 0$,~$\hat{G}_S$\ is for simplicity assumed to be positive-semidefinite, and $\hat{C}_\pm = \hat{p}_R \pm \sqrt{\hat{G}_S}$. To make contact with the above, denote by $\Pi_+,~\Pi_-$ the projectors onto the subspaces of $\mathcal{H}_R=L^2(\mathbb{R})$ with $p_R\geq0$ and $p_R<0$, respectively. 
This leads to a decomposition into two sectors, $\mathcal{H}_+$ and $\mathcal{H}_-$, of the physical Hilbert space.
One can interpret the choice of the sector as left vs right movers if $\hat{C}$\ generates spatial translations, or as positive vs negative frequency modes if $\hat{C}$\ is a Hamiltonian constraint. A well-known example of the latter is the Hamiltonian constraint of a non-interacting relativistic particle.

Consider now the $+$-sector. We may then consider the constraint  on $\mathcal{H}_{\rm kin}^+:=\Pi_+\left(\mathcal{H}_{\rm kin}\right)$, where it takes the form $\hat{C}=\hat{N}\hat{C}_-$, with $\hat{N}=\hat{C}_+$ and $\hat{N}$ introduces no additional zero-solutions.\footnote{On the $+$-sector, $\hat{N}$ can only have zero in its spectrum for $p_R=G_S'=0$, a case which also yields zero for $\hat{C}_-$.} 
Since clearly $[\hat C_+,\hat C_-]=0$,~$\hat{C}$ takes the form~\eqref{eq:factorcon} on $\mathcal{H}^+_{\rm kin}$, and we may equivalently describe it in terms of the factor $\hat{C}_-$ alone. The corresponding physical Hilbert space is then $\mathcal{H}_+$. In fact, we may equivalently consider $\hat{C}_-$ as the constraint on the \emph{full} kinematical Hilbert space $\mathcal{H}_{\rm kin}$, again yielding $\mathcal{H}_+$ as the corresponding physical Hilbert space. 
At this point, $R$ has become an ideal QRF and we are entitled to employ the exact same techniques as before in each of the three approaches. By complete analogy, one obtains $\mathcal{H}_-$ as the physical Hilbert by considering $\hat{C}_+$ on $\mathcal{H}_{\rm kin}$ and, similarly, $R$ is an ideal QRF in this case. This will ensure sector-by-sector equivalence of the three approaches, provided that focusing on $\hat{C}_\pm$ captures the same information sector-wise as working with the full $\hat{C}$.

In the PN framework, this indeed holds true. The above discussion shows that one obtains the same physical Hilbert space, sector-wise, regardless of whether one works with $\hat{C}_\pm$ or $\hat{C}$. However, there is a difference in the type of QRF orientation observable for $R$: working with $\hat{C}_\pm$ we may invoke an ideal QRF as noted above yielding a covariant QRF orientation POVM for $\hat{C}_\pm$ but not for $\hat{C}$. 
For example, this is the route taken in \cite{Hohn:2018toe,Hohn:2018iwn} and the one we will also pursue here. On the other hand, working with $\hat{C}$ instead, one may construct a covariant QRF orientation POVM that is necessarily fuzzy due to the boundedness of $\hat{p}_R^2$, thus yielding a non-ideal QRF. 
This is the route taken in \cite{Hoehn:2020epv} and Sect.~\ref{sect:degQRF}. Despite these differences in the type of orientation observable for the QRF $R$, the two options yield the same relational observable algebras $\mathcal{A}^{\rm nd}_{\rm phys}$, sector-wise. 
To see this, first note that, for each degeneracy sector, an operator is a Dirac observable w.r.t.\ the pertinent $\hat{C}_\pm$ if and only if it is a Dirac observable w.r.t.\ the full constraint $\hat{C}$.\footnote{Indeed, suppose that $\hat{O}_\pm$ is a Dirac observable on $\mathcal{H}_\pm$, i.e.\ $[\hat{O}_\pm,\hat{C}_\mp]$ vanishes on $\mathcal{H}_\pm$ (as indicated in the main text, we focus here on observables leaving each degeneracy sector invariant). Then we also have that $[\hat O_\pm,\hat C]=\hat{C}_\pm[\hat O_\pm,\hat{C}_\mp]+[\hat{O}_\pm,\hat{C}_\pm]\hat{C}_\mp$ vanishes on $\mathcal{H}_\pm$ because both $[\hat{O}_\pm,\hat{C}_\mp]$ and $\hat{C}_\mp$ do. Similarly, if $[\hat O_\pm,\hat{C}]$ vanishes on $\mathcal{H}_\pm$, then so does $[\hat{O}_\pm,\hat{C}_\mp]$.} 
Second, with each choice of QRF orientation operator in the two cases, we dress the pertinent system algebra $\mathcal{A}_S$ to obtain the corresponding relational observables~\eqref{eq:relobs}. While the concrete relational observables are in general different for any given $\hat a_S\in\mathcal{A}_S$, the algebras that they form are the same. This is because we may now define the Page-Wootters reduction map $\mathcal{R}_R(\rho)$ sector-wise w.r.t.\ either choice of QRF orientation observable for $R$. 
Crucially, both are still unitaries sector-wise due to the arguments in Sect.~\ref{sect:PW}, and for both the reduction relation~\eqref{eq:asr} holds. Due to our assumption that $\hat{G}_S$ is positive-semidefinite, we have that $\Pi_{|R}=\mathds{1}_S$ in either case, which means that for both choices of orientation observable $\mathcal{A}_{\rm phys}^{\rm nd}\simeq\mathcal{A}_S$.
For example, if $\mathcal{A}_S=\mathcal{B}(\mathcal{H}_S)$ then we get the full algebra of bounded operators on $\mathcal{H}_{\rm phys}$ in either case because $\mathcal{H}_S\simeq\mathcal{H}_\pm$. One argues similarly when $\mathcal{A}_S$ is the algebra of complex polynomials in some generators. Hence, without loss of information, we may proceed sector-wise in identical manner to the previous sections describing the PN framework by invoking the ideal QRF orientation observable and using $\hat{C}_\pm$.\footnote{To encompass also cross-sector observables, one may consider the direct sum of the Page-Wootters reduction maps across the sectors, as in Sect.~\ref{sect:degSuperselection}.} 

A similar method of factorisation and separate treatment of each degeneracy sector is also used within the algebraic approach. For a constraint of the form~\eqref{eq:DegenerateC}, one would select one of its commuting factors $\hat{C}_\pm$\ and implement the algebraic constraint and gauge-fixing conditions of Sect.~\ref{sec:AlgebraicMethod} using the chosen factor in place of the original constraint $\hat{C}$. As discussed in~\cite{QDSR} and~\cite{AlgebraicPoT}, the substitution for the factor is valid as long as the Dirac observables of the original constraint are invariant along the gauge flows~\eqref{eq:AlgebraicGaugeFlow} generated by its factor. 
This condition can either be verified directly by finding a complete set of Dirac observables of $\hat{C}$\ or enforced by placing restrictions on the solution states one considers (see~\cite[Sect.~IV]{AlgebraicPoT} for a detailed discussion). 

In previous discussions of the effective approach, the degeneracy treatment is \emph{a priori} different  \cite{EffectiveConstrRel} (see also \cite{EffectivePoT1,EffectivePoT2}). Instead of factorising the constraint operator, \cite{EffectiveConstrRel} constructs the full tower of effective constraints \eqref{eq:EffectiveConstraintFunctions} and truncates at the desired order. 
One uses the constraints to eliminate the classical and quantum variables containing $\hat{p}_R$. Due to the two-fold degeneracy of the generator $\hat{p}_R^2$, one encounters a sign choice when performing this procedure, leading to a pair of disjoint constraint surfaces which are quantum extensions of the two classical constraint surfaces defined by $C_\pm = 0$.\footnote{See also the classical discussion about constraint factorisation and disjoint constraint surfaces in \cite{Hohn:2018toe,Hohn:2018iwn}.} 
At this point, gauge-fixing conditions can be imposed on each disjoint surface. Crucially, in Sect.~\ref{sec:degenerateEffective} below, we show that, for the constraints considered here and to order $\hbar$\ in the semiclassical expansion, the above procedure is, in fact, equivalent to first factorising the constraint and then treating each factor constraint using effective semiclassical methods separately.

Thus, since the individual degeneracy sectors within each approach behave identically to the ideal non-degenerate frame scenario~\eqref{eq:idealConstraint}, all results derived for non-degenerate ideal QRFs -- in particular the equivalence between the three approaches -- still hold sector-by-sector. 

If we want to simultaneously consider the full state space, which is the direct sum of all sectors, then we need to also take into account the sector swaps residing in $\mathcal{B}(\mathds{C}^2)$ \eqref{eq:AinvDegenerate}. Since these operators have not been considered in the algebraic approach yet, we refrain from asserting the equivalence conclusively for the case of including the cross-sector operators and leave this as an interesting future investigation.

\subsubsection{Constraint factorisation in the effective approach for the degenerate case}
\label{sec:degenerateEffective}

Here we show that, to order $\hbar$, working with the full constraint or its two factors individually is equivalent also in the effective approach. This then guarantees the sector-wise equivalence among the three approaches also for the doubly degenerate case. 

For compactness of notation, we define the square root operator $\hat{H} := \sqrt{\hat{G}_S}$. The constraint~\eqref{eq:DegenerateC} factorises as before 
\begin{equation}
    \label{eq:degFactor}
    \hat{C} = (\hat{p}_R - \hat{H}) (\hat{p}_R + \hat{H}) \equiv \hat{C}_+ \hat{C}_-.
\end{equation}
The square root $\hat{H}$ can be expanded about $\expval*{\hat{G}_S}$ to any semiclassical order, for instance, to linear order in $\hbar$ one finds 

\begin{equation}
    \hat{H} := \sqrt{\langle \hat{G}_S \rangle +  \widehat{\Delta G}_S}
    = \sqrt{\langle \hat{G}_S \rangle } + \frac{1}{2} \frac{1}{\sqrt{\langle \hat{G}_S \rangle }} \widehat{\Delta G}_S - \frac{1}{8} \frac{1}{\langle \hat{G}_S \rangle ^{3/2}} ( \widehat{\Delta G}_S )^2 +O( \hbar^{3/2} ) \ ,
\end{equation}

so that 
\begin{equation}
    H = \expval*{\hat{H}} =  \sqrt{\langle \hat{G}_S \rangle } - \frac{1}{8} \frac{1}{\langle \hat{G}_S \rangle ^{3/2}} ( \Delta G_S )^2 \ .
\end{equation}
Similar expressions can be found for the moments involving $\hat{H}$, such as $\left( \Delta H\right)^2$.
Since $\hat{G}_S$ is a combination of the system generators $\hat{x}_i$, in order to find expressions for $H$, $\left( \Delta H\right)^2$, and so on, in terms of the expectation values $x_i=\langle \hat{x}_i\rangle$ and the corresponding quantum variables~\eqref{eq:QuantumVariables} one would further expand quantities such as $(\Delta G_S)^2$ in terms of $x_i$\ and moments to the desired order. For compactness, we omit this explicit expansion.

To order $\hbar$ the effective system of constraints contains 
\begin{equation}
    \label{eq:DegenerateEffC}
    \langle \hat{C} \rangle = p_R^2 - H^2 + \left( \Delta p_R \right)^2 - \left( \Delta H \right)^2 = 0 \ ,
\end{equation}
and one constraint per generator of the reference and system algebras $\expval*{({\hat{y}_i - \expval*{\hat{y}_i}})\hat{C}}$. For our purposes, it will be sufficient to consider $\langle \hat{C} \rangle$\ and the following two constraints to order $\hbar$
\begin{subequations}
    \begin{align}
    \langle (\hat{p}_R - \langle \hat{p}_R \rangle )\hat{C} \rangle &= 2p_R\left( \Delta p_R \right)^2 - 2H\Delta (p_R H)=0  \ ,    \label{eq:DegenerateEffCp_R}
    \\
    \langle (\hat{H} - \langle \hat{H} \rangle )\hat{C} \rangle &= 2p_R\Delta (p_R H) - 2H\left( \Delta H \right)^2=0 \ . \label{eq:DegenerateEffCH}
    \end{align}
\end{subequations}
Of course~\eqref{eq:DegenerateEffCH} is a linear combination of the ``basic'' constraints~\eqref{eq:EffectiveConstraintFunctions} associated with the generators of $\mathcal{A}_S$: $\langle (\hat{H} - \langle \hat{H} \rangle )\hat{C} \rangle = \sum_j f_{ij} \langle (\hat{x}_i - \langle \hat{x}_i \rangle )\hat{C} \rangle$, where $f_{ij}$ are some functions of the system $S$\ variables.  

Eqs.~(\ref{eq:DegenerateEffC}--\ref{eq:DegenerateEffCH}) allow us to entirely eliminate the three reference degrees of freedom $p_R$,  $\left( \Delta p_R \right)^2$, and $\Delta (p_R H)$ in terms of the quantities associated with the observed system $S$. Combining~\eqref{eq:DegenerateEffCp_R} and~\eqref{eq:DegenerateEffCH} we quickly get
\begin{equation}
    p_R^2 \left( \Delta p_R \right)^2 = H^2 \left( \Delta H \right)^2 \ .
\end{equation}
Using~\eqref{eq:DegenerateEffC} to eliminate $p_R$\ we get a quadratic equation in $\left( \Delta p_R \right)^2$
\begin{equation} \label{eq:DegenerateEffQuadratic}
\left( H^2+\left( \Delta H \right)^2-\left( \Delta p_R \right)^2\right) \left( \Delta p_R \right)^2 = H^2 \left( \Delta H \right)^2 \ .
\end{equation}
We truncate this equation to order $\hbar$\ by dropping products between second-order moments to find\footnote{In fact, the full quadratic Eq.~\eqref{eq:DegenerateEffQuadratic} has two real solutions one of which is incompatible with the assumed semiclassical hierarchy and the other reduces to this solution when truncated at order $\hbar$. See~\cite{EffectiveConstrRel} for details.}
\begin{equation}\label{eq:DegenerateEffMom1}
\left( \Delta p_R \right)^2 = \left( \Delta H \right)^2 \ .
\end{equation}
Substituting~\eqref{eq:DegenerateEffMom1} into~\eqref{eq:DegenerateEffC} gives us two solutions for $p_R$
\begin{equation}\label{eq:DegenerateEffMomCfactor}
p_R = \pm H \ .
\end{equation}
Substituting both into either~\eqref{eq:DegenerateEffCp_R} or~\eqref{eq:DegenerateEffCH} yields
\begin{equation}\label{eq:DegenerateEffMom2}
\Delta (p_R H) = \pm \left( \Delta H \right)^2 \ .
\end{equation}
The two sets of solutions that we obtain are entirely equivalent to what we would get if we used one of the factors $\hat{C}_\pm$\ in place of the full constraint. Explicitly, to order $\hbar$:
\begin{equation}
    \begin{split}
        \langle \hat{C}_\pm \rangle &= p_R  \pm H  = 0  \ ,
        \\
        \langle (\hat{p}_R - \langle \hat{p}_R \rangle )\hat{C}_\pm \rangle &=  \left( \Delta p_R \right)^2 \pm \Delta (p_R H) = 0 \ , 
        \\
        \langle (\hat{H} - \langle \hat{H} \rangle )\hat{C}_\pm \rangle &= \Delta (p_R H) \pm \left( \Delta H \right)^2 = 0 \ , 
    \end{split}
\end{equation}
The above system is completely equivalent to the set of solutions~(\ref{eq:DegenerateEffMom1}--\ref{eq:DegenerateEffMom2}).

At order $\hbar$\ choosing subsystem $R$\ as the reference frame corresponds to the following gauge conditions \eqref{eq:EffectiveGaugeCond}
\begin{equation}
    \phi_0 := \left( \Delta q_R \right)^2 = 0, \qquad \phi_i := \Delta (q_R y_i)  = 0 ,
\end{equation}
with one $\phi_i$ for each generator $\hat{y}_i \in \mathcal{A}_S$.
The flow induced by $\langle \hat{C}_\pm \rangle$\ via the quantum Poisson bracket~\eqref{eq:quantumPoisson} preserves this gauge while advancing the gauge parameter $q_R=\langle \hat{q}_R\rangle$. 
To see this explicitly we note that $\{q_R, p_R\}=1$\ is the only non-vanishing Poisson bracket between $p_R$\ and the basic effective coordinates (see~\cite{EffectiveEq1}), so that, in particular, $\{ \left( \Delta q_R \right)^2, p_R\}=\{ \Delta (q_R y_i) , p_R\} = 0$. 
Since $R$ variables commute with system $S$\ variables we also have $\{\left( \Delta q_R \right)^2, H\}=0$. Finally, because $[ \hat{q}_R, \hat{H}]=0$, we also have, to order $\hbar$,  
\begin{equation}
\{ \Delta (q_R y_i), H\}= \sum_j f_{ij} \Delta (q_R y_j)  \ ,
\end{equation}
where $f_{ij}$\ are some functions of the expectation values of system $S$\ generators and their moments, so that the expression vanishes on the gauge-fixed surface within the constraint surface. Therefore, $\{C_\pm, q_R\}=1$, while $\{C_\pm, \phi_i\} = 0$\ on the surface defined by imposing both the quantum constraint and the reference gauge conditions.

\section{Quantum reference frame transformations}
\label{sect:switchingIdeal}

Some of the most interesting questions in the study of QRFs arise in scenarios where multiple reference frames are available. After all, one is essentially always free to make a different split into system and reference. 
While the descriptions relative to distinct reference frames will be different, the principle of covariance tells us that the physical laws should remain the same under such transformations and the question is whether this remains true also under changes of internal QRF. 
Different choices of QRF decompose the total composite system of interest (of which each QRF is a subsystem itself) in different ways into gauge-invariant subsystems. At the level of observable algebras, this means that different choices of QRF ascribe distinct subalgebras of the relational observable algebra to a given kinematical subsystem $S$. 
This is known as subsystem relativity in the literature \cite{AliAhmad:2021adn,Hoehn:2023ehz,delaHamette:2021oex,DeVuyst:2024pop,DeVuyst:2024uvd,Castro-Ruiz:2021vnq,Araujo-Regado:2025ejs} (see Sect.~\ref{sect:subsystem relativity}). 
In other words, what one calls a subsystem is an observer-dependent concept, and so are the quantities associated with a subsystem like its temperature and entropy. These relational subalgebras describing $S$ relative to distinct choices of QRF need not even necessarily be isomorphic when the QRFs have vastly different properties. 

In this section, we first recall the PN framework machinery for transforming between QRFs in~\ref{sect:PNswitching} from Sect.~\ref{sect:QRFchanges}, before using the links between the three approaches established in Sect.~\ref{sect:equivalence} to derive frame transformations in the algebraic case (in Sect.~\ref{sec:algebraicSwitching}) and to link them with the older semiclassical transformations \cite{EffectivePoT1,EffectivePoT2,Hohn:2011us} of the effective case (in Sect.~\ref{sec:effectiveSwitching}), which we then also generalise. For formulating the QRF transformations in the latter two approaches, we restrict to the case of a pair of ideal references frames $A$\ and $B$, so that the constraint has the form
\begin{equation}
    \label{eq:constraintIdeal}
    \hat{C} = \hat{G}_S + \hat{p}_A + \hat{p}_B.
\end{equation}
It is not difficult to convince oneself that the results of Sects.~\ref{sect:algebraicIdealClock} and \ref{sect:effectiveIdealClock} remain valid when two 
ideal frames are present as one could think of the second frame as being part of the system.

We defer the application of QRF transformations to our model previously discussed in Sect.~\ref{sect:example} to Sect.~\ref{sect:rel}.

\subsection{QRF transformations within the PN framework}
\label{sect:PNswitching}

QRF transformations within the PN framework for a setup of the type
\begin{equation}
    \mathcal{H}_\text{phys} = \mathcal{H}_S \otimes \mathcal{H}_A \otimes \mathcal{H}_B, \quad \ \hat{C} =  \hat{G}_S + \hat{G}_A + \hat{G}_B ,
\end{equation}
has generally been discussed in Sect.~\ref{sect:QRFchanges} already.

However, in order to compare with the algebraic and effective approaches below, let us now restrict $A, B$ to be ideal QRFs, with $\hat{G}_i=\hat{p}_i$, $i=A,~B$, as in~\eqref{eq:constraintIdeal}, so that in particular $\Pi_{|A}=\mathds1_S \otimes \mathds1_A$, $\Pi_{|B}=\mathds1_S \otimes \mathds1_A$,
 and (cf.~\eqref{Equation: reduced algebra}) 
\begin{equation}
    \label{eq:redalgAB}
    \mathcal{A}^\mathrm{phys}_{SB|A} =\mathcal{R}_A(\rho)\,\mathcal{A}_{\rm phys}\,\mathcal{R}^\dag_A(\rho)=\mathcal{A}_{SB}, 
    \qquad \mathcal{A}^\mathrm{phys}_{SA|B} =\mathcal{R}_B(\rho)\,\mathcal{A}_{\rm phys}\,\mathcal{R}_B^\dag(\rho)=\mathcal{A}_{SA}\,,
\end{equation}
where we additionally introduced $\mathcal{A}_{Si} := \langle \mathcal{A}_S \cup \mathcal{A}_i\rangle$ as the subalgebra generated by $\mathcal{A}_S$ and $\mathcal{A}_i$ only.
Each algebra consists of the bare operators, incl.~the frame generators as we assumed this to be the case from the onset. 
Let us now explore the effect of the QRF transformations on observables. 

We use the fact that \cite{Vanrietvelde:2018pgb,Vanrietvelde:2018dit,Hoehn:2019fsy,Giacomini:2017zju}
\begin{equation}
\label{eq:idealtransfp}
\begin{split}
    V_{A\to B}(\rho_A,\rho_B) \, \hat q_B \,V^\dag_{A\to B}(\rho_A,\rho_B)&= - \hat{q}_A + \rho_A + \rho_B \\
    V_{A\to B}(\rho_A,\rho_B) \, \hat p_B \,V^\dag_{A\to B}(\rho_A,\rho_B)&= -  \hat{p}_A  - \hat{G}_S .
\end{split}
\end{equation}
An arbitrary element of $\mathcal{A}^\mathrm{phys}_{SB|A}$ is (up to closure) a sum of products of operators $\hat{a}_S \otimes \hat{a}_B$, so let us focus on these. Assuming $\hat{a}_B \equiv a_B (\hat q_B,\hat p_B)$ can be expanded in powers of $\hat q_B,\hat p_B$, we find
\begin{equation}
    \label{eq:PNobstrans}
    V_{A\to B}(\rho_A,\rho_B) \left(\hat{a}_S\otimes\hat{a}_B\right)\,V^\dag_{A\to B}(\rho_A,\rho_B)  
    = O_A^{\rho_A}(\hat{a}_S) \, a_B( (\rho_B+\rho_A)-\hat q_A ,-\hat p_A - \hat G_S)\,  .
\end{equation}
Here we treat $O^{\rho_A}_A(\hat a_S)$ as an operator on the factor space $\mathcal{H}_S\otimes \mathcal{H}_A$. It is the \emph{kinematical} form (i.e.\ using incoherent group averaging) of relational observables in~\eqref{eq:relobs}, which, in the ideal case, reduces to the expression~\eqref{eq:idealDirac} that can be evaluated on the factor space $\mathcal{H}_S\otimes \mathcal{H}_A$. 
Note that $ O^{\rho_A}_A(\hat a_S)$ and $\hat a_B$ commute. Together with~\eqref{clockchangefig} it is then clear that expectation values transform as
\begin{align}
\label{eq:idealexpectransf}
    \bra{\psi_{SB|A}(\rho_A)}\,&\left(\hat a_S\otimes\hat a_B\right)\,\ket{\psi_{SB|A}(\rho_A)}=  \\&= \bra{\psi_{SA|B}(\rho_B)}\, \hat{O}^{\rho_A}_A(\hat a_S)\,a_B( (\rho_B+\rho_A)-\hat q_A,-\hat p_A - \hat G_S)\,\ket{\psi_{SA|B}(\rho_B)}\,.
    \nonumber
\end{align}
We will find the same relations in the algebraic and effective approaches below.

Finally, as regards subsystem relativity, note that the subalgebra $\mathcal{A}_S \otimes \mathds1_B$ of $\mathcal{A}^\mathrm{phys}_{SB|A}$ in~\eqref{eq:redalgAB} is the representation of 
\begin{equation}
    \mathcal{A}^{\rm rel}_{S|A} := \Big\langle O^\rho_A(\hat{a}_S)\, \Big| \, \hat{a}_S \in \mathcal{A}_S ; \, \rho \in \mathbb{R}  \Big\rangle, 
    \label{eq:AinvSA}
\end{equation}
on the physical Hilbert space but expressed in $A$-perspective. 
Similarly, $\mathcal{A}_S \otimes \mathds1_A$ is the representation of $\mathcal{A}_{S|B}^{\rm rel}$ in $B$-perspective. 
Setting $\hat{a}_B=\mathds1_B$ in~\eqref{eq:PNobstrans}, we see that $\mathcal{A}_S \otimes \mathds1_B $ does not map into $\mathcal{A}_S \otimes \mathds1_A $ under QRF transformations, reflecting the fact that the two algebras are distinct, cf.~\eqref{eq:alginter}. 
This leads to a host of QRF-dependent effects \cite{Hoehn:2023ehz,DeVuyst:2024pop,DeVuyst:2024uvd,Araujo-Regado:2025ejs,Giacomini:2017zju,Cepollaro:2024rss,Suleymanov:2025nrr}, the theme of Ch.~\ref{ch:crossedProduct}.

\subsection{Constructing frame transformations for the algebraic approach} 
\label{sec:algebraicSwitching}

We again focus on the case where both reference frames are ideal, as in \eqref{eq:constraintIdeal}. From the perspective of $A$, the observed system algebra $\mathcal{A}_{SB}$\ is generated by $\mathcal{A}_S\cup\mathcal{A}_B$, 
while from the perspective of $B$, the observed system is described by $\mathcal{A}_{SA}$\ and generated by $\mathcal{A}_S\cup\mathcal{A}_A$. 
Given a physical state $[\omega]_{C}$~\eqref{eq:algebraicGaugeOrbit}, the two descriptions correspond to two distinct almost positive states $\omega_{A|\rho_A}, \omega_{B|\rho_B}\in [\omega]_{C}$, sampling the physical state, each satisfying its own frame's gauge conditions~\eqref{eq:algebraicFrame}. 
How are the expectation values assigned by $\omega_{A|\rho_A}$\ and $\omega_{B|\rho_B}$\ related to each other? Given $\hat{a}_{SB}\in \mathcal{A}_{SB}$, relation~\eqref{eq:equivalenceAlgebraic} links its evaluation to a relational Dirac observable
\begin{equation}
    \label{eq:A_Frame_Obs}
     \omega_{A \vert \rho_A}( \hat{a}_{SB}) =
    \omega_{A \vert \rho_A}(\dirac{A}{\rho_A}{\hat{a}_{SB}}) \ .
\end{equation}
Since $O_A^{\rho_A}(\hat{a}_{SB})$ is a strong Dirac observable,  its value does not change along the gauge orbit that constitutes the algebraic physical state $[\omega]_{C}$, yielding the same result for both $A$-gauge and $B$-gauge sampling of $[\omega]_{C}$:
\begin{equation}
    \omega_{A \vert \rho_A}(\dirac{A}{\rho_A}{\hat{a}_{SB}}) =  \omega_{B \vert \rho_B}(\dirac{A}{\rho_A}{\hat{a}_{SB}}).
    \label{eq:changeOrbit}
\end{equation}
Combining~\eqref{eq:A_Frame_Obs} and~\eqref{eq:changeOrbit} we get the key relation for transforming algebraic data from $B$\ to $A$
\begin{equation}
    \omega_{A \vert \rho_A}( \hat{a}_{SB}) =  \omega_{B \vert \rho_B}(\dirac{A}{\rho_A}{\hat{a}_{SB}}). 
    \label{eq:algFrameChange}
\end{equation}
The transformation to $A$'s perspective is then achieved by evaluating the expression on the right hand side of~\eqref{eq:algFrameChange} in terms of elements of $\mathcal{A}_{SA}$\ which describe the observed system from $B$'s perspective. 

Before we take a closer look at~\eqref{eq:algFrameChange}, we note that, once again,  using the concrete Hilbert space realisation~(\ref{eq:stateReal}) of gauge-fixed algebraic states, this relation holds in exactly the same form also for non-ideal QRFs. This follows from the fact that we derived~\eqref{eq:A_Frame_Obs} in~\eqref{eq:Phys-to-PWexp} for states in~\eqref{eq:stateReal} without assuming an ideal QRF, while~\eqref{eq:changeOrbit} only assumes the two states belong to the same gauge orbit and clearly also holds in the non-ideal case.

Let us now return to $A,B$ being ideal QRFs, so that we do not need to assume states of the form~\eqref{eq:stateReal}. 
To make the frame transformation implied by~(\ref{eq:algFrameChange}) more explicit, we consider $\hat{a}_{SB} = \hat{a}_S \hat{a}_B$, where $\hat{a}_B$\ is ordered so that each of its monomial terms has all of the powers of $\hat{q}_B$\ on the left. 
We note that any polynomial in $\hat{q}_B$\ and $\hat{p}_B$\ can be brought to this ordering using the canonical commutation relation. Furthermore, the transformation for an arbitrary element of $\mathcal{A}_{SB}$\ follows, since (up to closure) it is a linear combination of terms of the form $\hat{a}_S\hat{a}_B$. 
As shown in detail in App.~\ref{sect:algebraicFrameSwitchting}, this gives us the following equation for transforming between a pair of ideal frames
\begin{equation}
    \omega_{A \vert \rho_A}(\hat{a}_S  \hat{a}_B)
    = \omega_{B \vert \rho_B}( O_A^{\rho_A}(\hat{a}_S) \, a_B(\rho_B + \rho_A - \hat{q}_A, -\hat{p}_A - \hat{G}_S) )  .
    \label{eq:algTransf}
\end{equation}
This is precisely the algebraic incarnation of~\eqref{eq:idealexpectransf} from the PN framework.
This identity allows us to compute the value assigned by a state in $A$-gauge to any observable of the form $\hat{a}_S \hat{a}_B$ in terms of the values assigned by the $B$-gauge sampling of the same physical state.

What originally was an element $a_B(\hat{q}_B, \hat{p}_B)$ on the left hand side is replaced by the same element but with 
its arguments transformed as on the right hand side. In particular, setting $a_S = \mathds{1}$, and $\hat{a}_B$ to $\hat{q}_B$ and $\hat{p}_B$ respectively, we find 
\begin{equation}
    \omega_{A \vert \rho_A}(\hat{q}_B) = \omega_{B \vert \rho_B}(\rho_B + \rho_A - \hat{q}_A), \qquad 
    \omega_{A \vert \rho_A}(\hat{p}_B) = \omega_{B \vert \rho_B}(- \hat{p}_A - \hat{G}_S).
    \label{eq:changeClockObs}
\end{equation}
This holds for all states, so we read off the transformations $(\hat{q}_B)_{A|\rho_A} \to (\rho_B + \rho_A - \hat{q}_A)_{B|\rho_B}$ and $(\hat{p}_B)_{A|\rho_A} \to (-\hat{p}_A - \hat{G}_S)_{B|\rho_B}$ which agree
with~\eqref{eq:idealtransfp} of the PN framework. Here, the shorthand notation $(.)_{A|\rho_A}$ simply means `evaluation in $A$-gauge', including $q_A = \rho_A$.

For any purely $S$ observable, where $\hat{a}_B = \mathds{1}$, relation~\eqref{eq:algTransf} looks exactly the same as~(\ref{eq:algFrameChange}). Expanding it using~\eqref{eq:idealDirac}, we find 
\begin{equation}
    \begin{split}
\label{eq:changeGenerator}
    \omega_{A \vert \rho_A}(\hat{a}_S) &= \omega_{B \vert \rho_B}(\dirac{\hat{a}_S}{A}{\rho_A})
    \\
    &= \omega_{B \vert \rho_B}( e^{-i(\hat{q}_A - \rho_A) \hat{G}_S / \hbar} \hat{a}_S e^{i(\hat{q}_A - \rho_A) \hat{G}_S / \hbar})  \\
    &= \omega_{B \vert \rho_B} ( \hat{a}_S) 
    + \omega_{B \vert \rho_B} \left( e^{-i(\hat{q}_A - \rho_A) \hat{G}_S / \hbar} \comm*{\hat{a}_S}{e^{i(\hat{q}_A - \rho_A) \hat{G}_S / \hbar}} \right). 
    \end{split}
\end{equation}
The same expression, of course, also follows from~\eqref{eq:idealexpectransf} in the PN framework.
We see that the expectation values assigned to pure $S$ observables differ between the two perspectives by additional terms whenever $\hat{a}_S$ does not commute with the system generator $\hat{G}_S$. 
Note that if $\hat a_S$ commutes with $\hat{G}_S$, then it lies exactly in the overlap~\eqref{eq:alginter} of the relational observable algebras describing $S$ relative to $A,~B$. 
Only in that case do the expectation value expressions taken in different reference frames agree.

\subsection{Effective semiclassical frame transformations}
\label{sec:effectiveSwitching}

The information one needs to relate when switching between effective QRFs is similar to the algebraic case. Physical states correspond to entire gauge orbits generated by the constraint functions on the quantum phase space defined by classical and quantum variables of the truncated system. 
Descriptions from $A$'s and $B$'s perspectives correspond to choosing different sample points along those gauge orbits \cite{EffectivePoT1,EffectivePoT2,Hohn:2011us}. Let us first reproduce the QRF transformations of the previous two subsections in the effective approach, 
before linking them with the older method of semiclassical frame changes described in \cite{EffectivePoT1,EffectivePoT2,Hohn:2011us}, which contains equivalent information.

Earlier in Sect.~\ref{sect:effectiveIdealClock}, we established that the expectation values of Dirac observables are gauge-invariant functions on the quantum phase space, and that this still holds true to the appropriate semiclassical order once truncation is performed.  
Hence, we can use the expectation values of relational Dirac observables~\eqref{eq:idealDirac} when changing frames just like we did for the algebraic frame transformation in Sect.~\ref{sec:algebraicSwitching}.  
In particular, both sides of relation~\eqref{eq:algFrameChange} can be expanded in expectation values of generators and their moments, and then truncated at some order $M$
\begin{equation}\label{eq:truncatedSwitching}
\mathscr{T}_M\left\langle \hat{a}_{SB} \right\rangle_{A\vert \rho_A} =  \mathscr{T}_M\left\langle \dirac{A}{\rho_A}{\hat{a}_{SB}} \right\rangle_{B\vert \rho_B} \ , 
\end{equation}
where the subscript ``$A|\rho_A$'' indicates that $A$-gauge conditions are imposed with $q_A=\rho_A$, and similarly for $B$. Furthermore, because the gauge and constraint conditions in the effective approach are identical to those of the algebraic approach (see Sect.~\ref{sssec_algeffequiv}), the argument from App.~\ref{sect:algebraicFrameSwitchting} leading up to~\eqref{eq:algTransf} also applies in the effective case giving us a truncated version of that relation
\begin{equation}
    \label{eq:truncatedSwitchingProduct}
\mathscr{T}_M\left\langle\hat{a}_S  \hat{a}_B\right\rangle_{A\vert \rho_A} 
    = \mathscr{T}_M\left\langle O_A^{\rho_A}(\hat{a}_S)\, a_B(\rho_B + \rho_A - \hat{q}_A, -\hat{p}_A - \hat{G}_S) \right\rangle_{B\vert \rho_B} ,
\end{equation}
which can be specialised to truncated versions of~\eqref{eq:changeClockObs} and~\eqref{eq:changeGenerator}. 
Thus, also in the effective approach one finds agreement with~\eqref{eq:idealexpectransf} of the PN framework (up to the chosen order $M$).

We note that, within the effective construction, $A$\ and $B$\ perspectives possess preferred sets of coordinates. 
Let $\{\hat{x}_i\}_{i=1, \ldots, N}$ be the basic observables that generate the system algebra $\mathcal{A}_S$, then $\mathcal{A}_{SB}$\ is generated by $\{\hat{y}_i\}_{i=1, \ldots, N+2} = \{\hat{x}_j; \hat{q}_B, \hat{p}_B\}$, while $\mathcal{A}_{SA}$\ is generated by $\{\hat{z}_i\}_{i=1, \ldots, N+2} = \{\hat{x}_j; \hat{q}_A, \hat{p}_A\}$. 
The preferred coordinates for describing physics relative to $A$\ are then the classical and quantum variables associated with the generators of $\mathcal{A}_{SB}$, namely $\{y_i\}$\ and $\{\Delta(y_1^{n_1} y_2^{n_2}\ldots )\}$, similarly for $B$'s perspective we should use $\{z_i\}$\ and $\{\Delta (z_1^{n_1} z_2^{n_2}\ldots )\}$. 
We can now use~\eqref{eq:truncatedSwitching} and~\eqref{eq:truncatedSwitchingProduct} to create explicit coordinate transformations for generator expectation values
\begin{equation} \label{eq:effectiveExpValSwitching}
   {(y_i)_{A\vert \rho_A} } = \left\langle \dirac{A}{\rho_A}{\hat{y}_i}\right\rangle_{B\vert \rho_B} \,,
\end{equation}
for their second-order moments
\begin{equation}
    \label{eq:effectiveMomentSwitching}
    \Delta(y_i y_j)_{A\vert \rho_A} = \expval*{(\dirac{A}{\rho_A}{\hat{y}_i}\dirac{A}{\rho_A}{\hat{y}_j})_\text{Weyl}}_{B\vert \rho_B} - \expval*{\dirac{A}{\rho_A}{\hat{y}_i}}_{B\vert \rho_B} \expval*{\dirac{A}{\rho_A}{\hat{y}_j}}_{B\vert \rho_B}  \ ,
\end{equation}
and so on for moments of all orders. The right hand side expressions in~\eqref{eq:effectiveExpValSwitching} and~\eqref{eq:effectiveMomentSwitching} need to be written in terms of the $B$-frame coordinates $z_i$\ and their moments. 
To that end, each expectation value needs to be expanded in the expectation values and moments of the kinematical generators $\{\hat{x}_i; \hat{q}_A, \hat{p}_A,\hat{q}_B, \hat{p}_B\} $\ as in~\eqref{eq:effExpand}, variables associated with $\hat{p}_B$ must be eliminated using the constraint conditions ($\langle \hat{a}\hat{p}_B \rangle = \langle \hat{a} (-\hat{p}_A - \hat{G}_S) \rangle$\ for all $\hat{a}$), while variables associated with $\hat{q}_B$\ are removed by $B$-gauge conditions~\eqref{eq:EffectiveGaugeCond}\ and $q_B=\rho_B$. We look at explicit examples of effective frame switching in Sect.~\ref{sect:translationalInvariant} and App.~\ref{app:spin}.

As mentioned in the introduction and emphasised throughout the chapter, the earlier work on (temporal) QRFs \cite{EffectivePoT1, EffectivePoT2, Hohn:2011us} already constructed explicit QRF transformations at the leading semiclassical order. To our knowledge it constitutes the first explicit construction of QRF transformations in the literature and it is worth briefly summarising the method it utilised and comparing to the method of this section. This earlier work considered two-component canonical systems governed by constraints of the form\footnote{This form of the constraint is inspired by the Wheeler-DeWitt equation of quantised homogeneous cosmological models. The first clock changes in the PN framework were also formulated in two-component models of this kind (with $V=0$) \cite{Hohn:2018toe,Hohn:2018iwn}.}
\begin{equation} \label{eq:EffectivePoTConstraint}
    \hat{C} = \hat{p}_A^2-\hat{p}_B^2 - V(\hat{q}_A, \hat{q}_B) \ ,
\end{equation}
where $V(\hat{q}_A, \hat{q}_B)$\ is an arbitrary interaction potential between the two component systems. We note that this model lacks a separate ``observed system'' component: from the perspective of $A$\ the observed system is simply $B$\ and vice versa. 
While the constraint is not of the simple form discussed in Sect.~\ref{sect:trinity}, one may still use the ideal QRF orientation observables $\hat q_A,\hat q_B$ for the two frames (which, however, is not exactly covariant with respect to $\hat C$); this is exactly what the effective treatment in the above references invoked. 
To order $\hbar$\ this system possesses five independent constraint conditions~\eqref{eq:EffectiveConstraintFunctions} $C$, $C_{q_I}$, $C_{p_I}$, $I=A, B$ (analogous to~\eqref{eq:constraintTower} but having a different form in terms of the classical and quantum variables due to the difference between constraints~\eqref{eq:EffectivePoTConstraint} and~\eqref{eq:idealConstraint}). Assuming the perspective of frame $I=A, B$ involves just three gauge-fixing conditions~\eqref{eq:EffectiveGaugeCond}
\begin{equation}\label{eq:EffectivePoTGauge}
\left( \Delta q_I\right)^2 = 0 \ , \quad \Delta(q_I q_J) = 0 \ , \quad \Delta( q_I p_J)=0 \ ,
\end{equation}
where $J\neq I$\ is the label for the other subsystem. One may then also completely fix the gauge by further setting $q_I=q_I^0=const$. The main idea for constructing an explicit transformation between the two QRF perspectives in those papers is the same as the one used here: given relational information from the perspective of $A$ the physical state corresponds to the entire gauge orbit generated by the constraint functions via the Poisson bracket~\eqref{eq:quantumPoisson}. Relational data from the perspective of $B$\ correspond to another point on the same gauge orbit---the one for which $B$-gauge conditions hold.

The method for actually computing the values assigned by the same physical state to relational data from the perspective of $B$\ used in~\cite{EffectivePoT1, EffectivePoT2, Hohn:2011us} is somewhat different from what was done earlier in this subsection. Instead of relying on the invariance of values of explicitly constructed relational Dirac observables, this older construction looked for a specific combination of constraint-generated flows that accomplish a suitable gauge transformation; namely, in the case of transforming from $A$\ to $B$\ we need\footnote{For convenience, in~\cite{EffectivePoT1, EffectivePoT2, Hohn:2011us} the last gauge condition listed in~\eqref{eq:EffectivePoTGauge} was replaced with $\Delta(q_A p_A)=-i\hbar/2$\ by using constraint functions and the first two gauge conditions. (See discussion leading up to~\eqref{eq:gaugeFixing}.)}
\begin{equation}
    \left\{ \begin{array}{l} \left(\Delta q_B \right) ^2 = w_1 \\ \Delta(q_B q_A) = 0 \\ \Delta( q_B p_A)=w_2 \end{array} \right. \longrightarrow \left\{ \begin{array}{l} \left(\Delta q_B \right) ^2 = 0 \\ \Delta(q_B q_A) = 0 \\ \Delta( q_B p_A)= 0 \end{array} \right. \ ,
\end{equation}
where $w_i$\ are the particular values taken by $B$'s moments in the $A$-gauge. 
If one wishes to completely fix the gauge, one will also need to implement $q_{B|A}\to q_B^0$, where $q_{B|A}$ is the value of $q_B$ in $A$-gauge. One then uses this specific combination of gauge flows to compute their effects on the classical and quantum variables of interest, in this way constructing a transformation from the full set of $A$-frame coordinates to the full set of $B$-frame coordinates, and, by construction, this must coincide with~\eqref{eq:truncatedSwitchingProduct}--\eqref{eq:effectiveMomentSwitching} if one applied it to constraints of the form discussed here. 
Indeed, both methods simply compare expectation values of the basic observables on the same two gauge-fixing surfaces.

While the explicit method for constructing QRF transformations used in~\cite{EffectivePoT1, EffectivePoT2, Hohn:2011us} is therefore different, the shared treatment of the physical state as a gauge orbit in the quantum phase space of the kinematical system ensures that the transformations derived using either method carry identical information. Thus, at semiclassical order, the QRF transformations of the PN framework agree with those of the effective approach (constructed with either method summarised here).

\subsection{Changes of degenerate QRFs}

So far, we assumed the QRFs involved in the transformations to be non-degenerate. Let us briefly discuss -- at a purely qualitative level -- what happens when the QRFs admit degenerate reorientation generators. For definiteness, let us assume we are given a constraint of the form 
 \begin{equation}
     \hat{C} =  \hat{G}_S + \hat{p}_A^2 - \hat{p}_B^2.
 \end{equation}
 We may then factorise it, similarly to~\eqref{eq:DegenerateC}, either with respect to $A$ or $B$ as $\hat C=\hat{C}^A_+\,\hat{C}^A_-=\hat{C}^B_+\,\hat{C}_-^B$. The corresponding projectors $\Pi_\pm^A,\Pi_\pm^B$ commute with one another, as well as with $\hat{C}$. 
 This means that the kinematical and physical Hilbert spaces decompose into four distinct sectors \cite{Hohn:2018iwn,DeVuyst:2024uvd,Hoehn:2020epv} 
 \begin{equation}
     \mathcal{H}_{\rm kin} =\bigoplus_{\lambda_A,\lambda_B=+,-}\, \mathcal{H}_{\lambda_A\lambda_B}^{\rm kin}\,, \qquad \mathcal{H}_{\rm phys} =\bigoplus_{\lambda_A,\lambda_B=+,-}\,\mathcal{H}_{\lambda_A\lambda_B}\,,
 \end{equation}
 where the $\hat{C}$-generated gauge transformations preserve each kinematical sector $\mathcal{H}_{\lambda_A\lambda_B}^{\rm kin}$. (Note that gauge-invariant observables are not restricted to preserve these sectors, cf.~\eqref{eq:AinvDegenerate}.) 
This is the quantum incarnation of the fact that classically the constraint surface is comprised of four disjoint pieces not linked by gauge orbits \cite{Hohn:2018iwn} (see also \cite{Hohn:2018toe}). Since all of our QRF transformations are based on gauge transformations,\footnote{This is manifest in the algebraic and effective approaches but also true for the QRF transformations of the PN framework of Sect.~\ref{sect:QRFchanges}. Indeed, recall that the PW reduction $\mathcal{R}_R(\rho)$ is a gauge fixing. Thus,~\eqref{clockchange} is a change of gauge and thereby corresponds to a gauge transformation. In the quantum theory, this was made manifest in \cite{Krumm:2020fws} and in the classical setting in \cite{Vanrietvelde:2018pgb,Vanrietvelde:2018dit,Hohn:2018iwn,Hohn:2018toe}. Note that the PN framework admits a second kind of QRF transformation, purely at the relational observable level, that switches the QRF dressing and is not related to gauge transformations \cite{delaHamette:2021oex,Hoehn:2023ehz,Carrozza:2021gju,Goeller:2022rsx}.} 
we have that we can only change QRF \emph{per $\lambda_A\lambda_B$ sector}. 
 
Indeed, for each QRF $R$ the PW reduction map is now defined per $\lambda_R$-sector, and so composing it with the inverse reduction of the other QRF as in~\eqref{clockchange} leads to QRF transformations per $\lambda_A\lambda_B$-sector \cite{Hoehn:2020epv,DeVuyst:2024uvd,Hohn:2018iwn,Hohn:2018toe}, see Sect.~\ref{sect:degclockchange}. Of course, one may take the direct sum of these maps to cover the entire physical Hilbert space and encompass observables that map between sectors. Similarly, in the algebraic and effective approaches, the expectation values $\omega(\hat{C}^i_\pm),\langle\hat C^i_{\pm}\rangle$, $i=A,B$, are gauge-invariant Dirac observables, so that the gauge flows leave the $\lambda_A\lambda_B$-sectors invariant and we can only switch QRFs sector-wise. Given the sector-wise equivalence of the three approaches discussed in Sect.~\ref{sssec_doubledeg}, as well as the agreement of their QRF changes for ideal QRFs discussed above, the sector-wise QRF changes in the degenerate case will likewise encode the same information for expectation values across the three approaches.

\section{Frame dependence of uncertainties and covariances}
\label{sect:rel}

Let us now consider a physical application of the QRF transformations formulated in Sect.~\ref{sect:switchingIdeal}. We will show that moments of observables, such as uncertainties $(\Delta a_i)^2$ and covariances $\Delta(a_ia_j)$ take different values in different frame perspectives -- these quantities are thus frame dependent. It is natural to consider their transformations within the effective approach, as they are the fundamental quantum variables of interest. Of course, as we have shown above, it does not matter which formalism is used to transform them.
Some frame transformation properties of uncertainties and covariances were explored within the effective approach in~\cite{EffectivePoT1, EffectivePoT2, Hohn:2011us}. One important feature of the models treated in this older work is that they all consisted of a pair of subsystems. In this case, the frame transformation involves a complete switch between which kinematical subsystem is observed and which serves as reference, so that the two frames did not both describe the same third kinematical subsystem $S$ as here. As a result, variables such as $(\Delta a_S)^2$, that could be compared in both perspectives did not arise. Instead, the most interesting effects caused by the frame transformations in~\cite{EffectivePoT1, EffectivePoT2, Hohn:2011us} were due to the interaction between the two subsystems. Frame dependence of uncertainties of the type recently explored in~\cite{Suleymanov:2025nrr} does not directly appear in those older transformations. While~\cite{Suleymanov:2025nrr} makes use of the PN framework, here we show how the use of the (equivalent) semiclassical effective expansion streamlines the process, leading to the same conclusions in an efficient way, while slightly generalising the argument.\footnote{An interesting exploration of uncertainties in the context of the distinct operational approach to QRFs has recently appeared in \cite{Riera:2024ehk}, also using quantum phase space techniques (albeit distinct ones). Frame dependence was however not analysed there.}

We consider a system with two ideal frames governed by a constraint of the form \eqref{eq:constraintIdeal}. As in Sect.~\ref{sec:effectiveSwitching}, we assume that the system algebra $\mathcal{A}_S$ is generated by a set of elements $\hat{x}_i$, that form a Lie algebra with respect to the commutator, and that $\hat{G}_S \equiv \hat{G}_S(\hat{x}_i)$. Let us apply the results of Sect.~\ref{sect:switchingIdeal} to look at the transformation of the uncertainty of an arbitrary system observable $\hat{a}_S \equiv a_S(\hat{x}_i) \in \mathcal{A}_S$.  
Starting from the definition of uncertainty and applying \eqref{eq:truncatedSwitching} and \eqref{eq:idealDirac} we find 
\begin{align}
    \label{eq:clockcovTransform}
    \mathscr{T}_M(\Delta a_S)^2_{A | \rho_A} 
    &= \mathscr{T}_M \left[ (\Delta a_S)^2_{B | \rho_B} + \left\langle e^{-i(\hat{q}_A - \rho_A) \hat{G}_S/\hbar}
    \comm*{\hat{a}_S^2}{e^{i(\hat{q}_A - \rho_A) \hat{G}_S/\hbar}}\right\rangle_{B | \rho_B} \right. \nonumber\\
     & \hspace{10pt}-\left\langle e^{-i(\hat{q}_A - \rho_A) \hat{G}_S/\hbar}
    \comm*{\hat{a}_S}{e^{i(\hat{q}_A - \rho_A) \hat{G}_S/\hbar}}\right\rangle_{B | \rho_B}^2  \\
    &\left. \hspace{10pt} -2 \left\langle \hat{a}_S \right\rangle_{B|\rho_B} \left\langle e^{-i(\hat{q}_A - \rho_A) \hat{G}_S/\hbar}
    \comm*{\hat{a}_S}{e^{i(\hat{q}_A - \rho_A) \hat{G}_S/\hbar}} \right\rangle_{B | \rho_B} \right].\nonumber
\end{align}
In particular, we observe that whenever $\comm*{\hat{a}_S}{\hat{G}_S} \neq 0$ (and so $O_{i}^\rho(\hat a_S)$, $i=A,B$ does \emph{not} reside in the intersection~\eqref{eq:alginter} of the relational system algebras), the uncertainty in the value of $a_S$, as viewed from $B$'s perspective, will differ from the uncertainty from $A$'s perspective by terms that depend on the covariances and uncertainties of the other operators including $\hat{q}_A$, 
as seen relative to frame $B$.

Making use of the nested commutator formula \cite[Eq.~(27)]{Hoehn:2019fsy} for ideal frames 
\begin{equation}
    \dirac{A}{\rho_A}{\hat{a}_S} = \sum_{n=0} \frac{(i \widehat{\Delta q}_A)^n}{\hbar^n n!}\comm*{\hat{a}_S}{\hat{G}_S}_n 
    = \hat{a}_S + \sum_{n=1} \frac{(i \widehat{\Delta q}_A)^n}{\hbar^n n!} \comm*{\hat{a}_S}{\hat{G}_S}_n,
\end{equation}
Eq.~\eqref{eq:clockcovTransform} can also be written in a more suggestive form as 
\begin{align} 
    &(\Delta a_S)^2_{A | \rho_A} = (\Delta a_S)^2_{B | \rho_B} + \sum_{n=1} \omega_{B|\rho_B}\left(\frac{(i \widehat{\Delta q}_A)^n}{\hbar^n n!} \comm*{\hat{a}_S^2}{\hat{G}_S}_n\right) \\ 
    &\quad - \omega_{B|\rho_B}^2\left(\sum_{n=1} \frac{(i \widehat{\Delta q}_A)^n}{\hbar^n n!}\comm*{\hat{a}_S}{\hat{G}_S}_n\right)  
    - 2 \omega_{B|\rho_B}(\hat{a}_S) \omega_{B|\rho_B}\left(\sum_{n=1} \frac{(i \widehat{\Delta q}_A)^n}{\hbar^n n!}\comm*{\hat{a}_S}{\hat{G}_S}_n\right).  \nonumber
\end{align}

In the following subsection we look at explicit examples of uncertainty and covariance transformations in the context of the translationally invariant system introduced in Sect.~\ref{sect:example}. We encourage the interested reader to also look at the example of effective frame transformations for a system with algebra generated by $\mathfrak{su}(2)$  discussed in App.~\ref{app:spin}.

\subsection{Back to the translationally invariant system}
\label{sect:translationalInvariant}

Consider again the translationally invariant system of particles from Sect.~\ref{sect:example}, where gauge symmetry is generated by constraint~\eqref{eq:momcon}. Let us begin by deriving the transformation for the uncertainty in the position of particle $C$\ as we go from frame $B$\ to frame $A$. In frame $A$, this uncertainty can be computed via
\begin{equation} 
    \label{eq:CSpread} 
    (\Delta q_C)^2_{A | \rho_A} = \left\langle \hat{q}_C^2 \right\rangle_{A | \rho_A} - \left\langle \hat{q}_C \right\rangle_{A | \rho_A}^2 \ .
\end{equation}
Using~\eqref{eq:truncatedSwitching}, we find
\begin{equation}
    \mathscr{T}_M \left\langle \hat{q}_C\right\rangle_{A \vert \rho_A} = \mathscr{T}_M \left\langle \dirac{A}{\rho_A}{\hat{q}_C} \right\rangle_{B \vert \rho_B}  = \mathscr{T}_M \left\langle\hat{q}_C - \hat{q}_A + \rho_A  \right\rangle_{B \vert \rho_B}. 
\end{equation}
By using the Dirac observable $\dirac{A}{\rho_A}{\hat{q}_C^2} = (\dirac{A}{\rho_A}{\hat{q}_C})^2$, we obtain the analogous expression for $\mathscr{T}_M \langle \hat{q}_C^2 \rangle_{A \vert \rho_A}$.  
Expanding expectation values through \eqref{eq:effExpand} now allows us to write the right hand side of \eqref{eq:CSpread} in terms of the quantum variables evaluated in frame $B$, yielding
\begin{equation}
    \label{eq:transformVariance}
    (\Delta q_C)^2_{A | \rho_A} 
    = (\Delta q_C)^2_{B | \rho_B} + (\Delta q_A)^2_{B | \rho_B} - 2 \Delta(q_A q_C)_{B | \rho_B}. 
\end{equation}
Since the expression for $\langle \dirac{A}{\rho_A}{\hat{q}_C^2} \rangle$\ only involves moments up to order two, the relation \eqref{eq:transformVariance} is valid for all orders of truncation $M\geq2$. 

Suppose particle $C$\ is well localised when seen in frame $B$. According to~\eqref{eq:transformVariance}, that same particle may well have a high uncertainty in position when described relative to frame $A$. For example, if in frame $B$ the correlation between the positions of $A$\ and $C$\ are small, while the uncertainty in the position of $A$\ is large, we get $(\Delta q_C)^2_{A | \rho_A} \approx (\Delta q_A)_{B | \rho_B}^2$, which can be large independently from $(\Delta q_C)^2_{B | \rho_B}$.

Similarly, by considering the Dirac observable $\dirac{A}{\rho_A}{\hat{q}_B \hat{q}_C} = \dirac{A}{\rho_A}{\hat{q}_B} \dirac{A}{\rho_A}{\hat{q}_C}$ we obtain the transformation of covariance between the positions of $B$\ and $C$, when we switch between frames $D$ and $A$
\begin{equation}
    \label{eq:clockcovTraGeneral}
    \Delta(q_B q_C)_{A | \rho_A} = \Delta(q_B q_C)_{D | \rho_D} + (\Delta q_A)^2_{D | \rho_D} - \Delta(q_A q_B)_{D | \rho_D} - \Delta(q_A q_C)_{D | \rho_D}.
\end{equation}
Specialising the above result for the case where $B=D$ we obtain, after imposing the $B$-gauge conditions on the right hand side,
\begin{equation}
    \label{eq:clockcovTra}
    \Delta(q_B q_C)_{A | \rho_A} = (\Delta q_A)^2_{B | \rho_B}  - \Delta(q_A q_C)_{B | \rho_B}.
\end{equation}
Again, if the correlations between particle $C$ and $A$ are small from $B$'s perspective, but particle $A$ is not localised in that frame; then there are non-zero 
correlations between particles $C$ and $B$ from $A$'s perspective: $\Delta(q_B q_C)_{A | \rho_A} \approx (\Delta q_A)^2_{B | \rho_B}$. In particular, this could mean that the positions of particles $C$ and $B$ are entangled when described in frame $A$ while the positions of $C$ and $A$ are uncorrelated when viewed from $B$.

We could derive similar transformations for the variances and covariances of the momenta and of mixtures of position and momenta  by selecting appropriate relational Dirac observables and  performing the effective expansion. This procedure reproduces the transformations reported in~\cite{Suleymanov:2025nrr}. In particular, Eqs.~(\ref{eq:transformVariance}, \ref{eq:clockcovTraGeneral}, \ref{eq:clockcovTra}) are the same as
\cite[Eqs.~(16-18)]{Suleymanov:2025nrr}, which invoked the PN framework machinery, that we showed is equivalent to the effective approach.\footnote{The authors of~\cite{Suleymanov:2025nrr} followed the procedure in~\cite{Vanrietvelde:2018pgb} for constructing the physical Hilbert space but did not directly invoke the frame change maps~\eqref{clockchange}. 
Instead, they expressed the physical momentum space wave function in different ways by solving the momentum constraint~\eqref{eq:momcon} for different momenta, circumventing the need for an explicit transformation from one frame to another. In fact, this is precisely the information contained in \cite[Eqs.~(24, 25, 35)]{Vanrietvelde:2018pgb}, and  writing the physical momentum wave function in different ways by solving for the momenta of different choices of QRF is exactly equivalent to explicitly using the QRF changes~\eqref{clockchange}.} In our treatment, on the other hand, we emphasise that all these relations stem from \eqref{eq:algFrameChange} which also works for more general systems, such as, for example, the one discussed in App.~\ref{app:spin}, where the system algebra is generated by $\mathfrak{su}(2)$. 

Finally, as a sanity check, let us show how the same equations follow directly from the equivalent PN framework using the QRF transformations \eqref{clockchange}. As an example, we will re-derive \eqref{eq:transformVariance}. We start by considering the reduced algebras \eqref{eq:redalgAB}, stemming from jumping into the perspectives of particle $A$ and $B$, respectively
\begin{equation}
    \mathcal{A}_{{\bar{A}}|A} = \langle \hat{q}_i, \hat{p}_i | i \in \bar{A} \rangle, \quad \mathcal{A}_{{\bar{B}}|B} = \langle \hat{q}_i, \hat{p}_i | i \in \bar{B} \rangle,
\end{equation}
where $\bar{i} := I \setminus \{i\}$, and
which can be transformed into each other through the QRF transformation \eqref{clockchange}. Applying this map to $\hat{q}_C$, or more precisely invoking~\eqref{eq:PNobstrans} for $\hat a_S=\hat q_C$ and setting $\hat a_B=\mathds1_B$ and recalling~\eqref{eq:idQRFposrel}, results in 
\begin{equation}
    \begin{split}
    V_{A \to B}(0,0)\, \hat{q}_C^2\, V^\dagger_{A \to B} (0,0) &= (V_{A \to B}(0,0) \,\hat{q}_C \,V^\dagger_{A \to B} (0,0))^2  \\
    &= (\hat{q}_C - \hat{q}_A)^2 = \hat{q}_C^2 + \hat{q}_A^2 - 2 \hat{q}_C \hat{q}_A. 
    \end{split}
\end{equation}
Taking the expectation value of the right hand side in a relational state corresponding to the $B$-frame $\ket*{\psi_{{\bar{B}} | B}(0)}$, is then equivalent to evaluating $\hat{q}_C^2$ in the corresponding relational state in $A$-gauge $\ket*{\psi_{{\bar{A}} | A}(0)}$, cf.~\eqref{eq:idealexpectransf}. 
Employing an expansion as in~\eqref{eq:effExpand} then  leads to the same expression as \eqref{eq:transformVariance}.

We note that this QRF dependence of uncertainties and covariances is entirely due to subsystem relativity manifested in~\eqref{eq:alginter} and discussed below~\eqref{eq:idealexpectransf}.

\section{From physical states to algebraic states and gauge flows}
\label{sect:generalGaugeFreedom}

In the preceding sections, we have demonstrated that the Hilbert space-based methods of the PN framework, the algebraic, and the related semiclassical effective constructions (at appropriate order) encode equivalent relational information when applied to an ideal, non-interacting QRF. 
As we have seen, the connection to the algebraic states is most direct through the Page-Wootters conditional states~\eqref{eq:stateReal}, which can be viewed as a form of gauge fixing. The Hilbert space version of this gauge fixing is accomplished via a projection to a ``Schr\"odinger'' reduced Hilbert space (see Eq.~(\ref{PWred})), which, unlike the projection to the physical Hilbert space, depends on the choice of gauge provided by a particular configuration of the chosen reference system. The algebraic version of this gauge is imposed on algebraic kinematical states---linear functionals on an algebra of kinematical observables---by way of restricting to states that are left-multiplicative with respect to the reference configuration observable (see Eq.~(\ref{eq:AlgebraicGauge})).

In this section, we reconcile two formal differences between these two approaches to fixing gauge. First, the Hilbert space-based approach involves constructions and maps between several Hilbert spaces beyond the original kinematical Hilbert space, whereas the algebraic approach only deals with states on the kinematical observable algebra. Second, reference gauge~(\ref{eq:AlgebraicGauge}) is explicitly designed to fix a large class of gauge flows~(\ref{eq:AlgebraicGaugeFlow}) on algebraic solution states of the constraint, whereas there are no gauge flows on Hilbert space solutions to the constraint, 
since its action on solutions is trivial. We will show that these differences ``melt away" once one focuses on generalised algebraic states constructed by extending the physical inner product~(\ref{eq:PhysicalIP}) so that it can be used to compute (generalised) matrix elements of kinematical observables through the choice of a gauge. Gauge flows manifest themselves as gauge choice dependence of the values assigned by extended states to non-invariant observables.

Sects.~\ref{sec:physIPextension} and~\ref{sec:GaugeFlowsExplained} discuss the above gauge choice in a very general way, making very few assumptions about the constrained system. Sects.~\ref{sec:ReferenceGauge} and~\ref{sec:ClockGaugeProjection} focus on the gauge associated with orientation of a reference system, assuming that the orientation space is the real line but without assuming that the reference system is ideal.

\subsection{Extensions of the physical inner product to non-invariant observables} 
\label{sec:physIPextension}

The key Hilbert space operation for constructing solutions to the constraint from kinematical states is the physical state map $\Pi_\mathrm{phys}$\ defined in~\eqref{eq:projector}.\footnote{To make comparison with QRF literature easier, we note that $\Pi_\mathrm{phys}$\ is often denoted as $\delta(\hat{C})$ (for example in~\cite{Hoehn:2019fsy}).} The result of applying $\Pi_\mathrm{phys}$\ to a state in $\mathcal{H}$ is a generalised state in $\mathcal{H}^*$, which can be evaluated on ``nicely-behaved'' elements of $\mathcal{H}$, formally this is done via the kinematical inner product.  As a functional on $\mathcal{H}$\ the result satisfies
\begin{equation}
\hat{C} \, \Pi_\mathrm{phys}| \psi \rangle = 0 \ ,
\end{equation}
in the sense that $\langle \phi | \hat{C} \Pi_\mathrm{phys}| \psi \rangle = 0$\ for all $|\phi \rangle, | \psi \rangle \in \mathcal{H}$\ that are in the domain of the Abelian algebra generated by $\hat{C}$.  From now on, we will shorten the notation: for equality of a pair of sequences of operations $A$\ and $B$\ we will simply write $A=B$, to mean that there are dense subsets $D_1, D_2 \subset \mathcal{H}$, such that $\langle \phi| A |\psi \rangle =\langle \phi| B |\psi \rangle$\ for all $|\phi\rangle \in D_1$\ and $|\psi \rangle \in D_2$. For example, it follows immediately that
\begin{equation}
    \label{eq:ExpCPiPhys}
e^{is\hat{C}/\hbar} \Pi_\mathrm{phys}= \Pi_\mathrm{phys}\ .
\end{equation}

In the Hilbert space methods of the PN framework $\Pi_\mathrm{phys}$\ forms the basis for both constructing solutions to the constraint~(\ref{eq:projector}) and defining the physical inner product~(\ref{eq:PhysicalIP}) between a pair of solution states $\Ket{\Psi_1}$\ and $\Ket{\Psi_2}$.\footnote{As we have done for the PN construction in Sect.~\ref{sect:trinity}, throughout Sect.~\ref{sect:generalGaugeFreedom} we assume that~\eqref{eq:PhysicalIP} defines a positive definite inner product.} 
We can use the physical inner product to compute expectation values and matrix elements of strong Dirac observables $\hat{O}$ relative to physical states
\begin{equation} 
    \label{eq:PhysIPMatrix}
    \Bra{\Psi_1} \hat{O} \Ket{\Psi_2} = \langle \psi_1 | \hat{O} \Pi_\mathrm{phys}| \psi_2 \rangle \ ,
\end{equation}
where $\ket{\psi_1}$\ and $\ket{\psi_2}$\ are any kinematical states such that $\Pi_\mathrm{phys}\Ket{\Psi_1} =\ket{\psi_1}$\ and $\Pi_\mathrm{phys}\ket{\psi_2} =\Ket{\Psi_2}$.
Since the final expression on the right involves states on the kinematical Hilbert space, it can be used to assign values also to kinematical observables that do not commute with $\hat{C}$. 
Of course, $\Pi_\mathrm{phys}$\ is many-to-one and there is an equivalence class of (generalised) states $| \psi_1 \rangle$\ and $| \psi_2 \rangle$ that give identical physical expectation values, but the choice of representative states does matter for non-Dirac observables. 
We can view a particular choice of such states as a gauge choice that allows us to extend evaluation of a physical matrix element in~\eqref{eq:PhysIPMatrix} to kinematical observables $\hat a$
\begin{equation}
\Bra{\Psi_1} \hat{a} \Ket{\Psi_2}_\Phi := \langle \Psi_1 | \Phi \hat{a}  | \Psi_2 \rangle \ ,
\end{equation}
where the gauge $\Phi$\ represents a particular choice of a representative state for each solution state, so that $|\psi_i \rangle = \Phi \Ket{\Psi_i}$\ with $\Pi_\mathrm{phys}|\psi_i\rangle =\Ket{\Psi_i}$, and the notation on the right hand side means that $\Phi\hat a$\ is to be evaluated in \emph{physical states} using the \emph{kinematical inner product}. 
In short, a gauge is a particular choice of representing the physical inner product via the kinematical inner product.

In situations of primary interest to us, the states $\Phi \Ket{\Psi_i}$\ will be constructed using fixed orientation states of the reference system~(\ref{eq:orientationStates}), which are typically generalised states in $\mathcal{H}^*_{R}$, rather than proper states in $\mathcal{H}_R$. For our purposes, then, a gauge is a linear map $\Phi$\ from the space of solutions to the constraint $\mathcal{H}_\text{phys}$\ to sufficiently nicely behaved elements of $\mathcal{H}^*$, the dual of the kinematical Hilbert space, such that for any pair of solutions we can use the kinematical inner product to evaluate
\begin{equation}
\langle \Psi_1 | \Phi | \Psi_2 \rangle = \overline{\langle \Psi_1 | \Phi | \Psi_2 \rangle} < \infty \ ,
\end{equation}
and $\Pi_\mathrm{phys}(\Phi \Ket{\Psi_i} ) = \Ket{\Psi_i}$, so that, on $\mathcal{H}$\ we have
\begin{equation} 
    \label{eq:GaugeCondition}
\Pi_\mathrm{phys}\, \Phi\, \Pi_\mathrm{phys}= \Pi_\mathrm{phys}\ ,
\end{equation}
and,  similarly,  on $\mathcal{H}_\text{phys}$,  we get $\Phi\, \Pi_\mathrm{phys}\, \Phi = \Phi$. Note that~(\ref{eq:GaugeCondition}) by itself already implies that $\langle . |\Phi| . \rangle$\ is a bounded complex-sesquilinear form on $\mathcal{H}_\text{phys}$, \emph{we therefore take~(\ref{eq:GaugeCondition}) to be the defining property of a gauge}.\footnote{Relation~\eqref{eq:GaugeCondition} features in the Hilbert space-based constructions of the PN framework in the form of the property that maps~\eqref{PWred} and~\eqref{PWinv} from $\mathcal{H}_\text{phys}$\ to the Schr\"odinger picture invert each other \cite{Hoehn:2019fsy,delaHamette:2021oex}.} In particular, it ensures that
\begin{equation} 
    \label{eq:GaugePhysIP}
\langle \Psi_1 | \Phi | \Psi_2 \rangle = \left( \Psi_1| \Psi_2 \right) \ ,
\end{equation}
and, more generally, for any Dirac observable $\hat{O}$, 
\begin{equation}\label{eq:RelOMatrix}
\langle \Psi_1| \Phi\, \hat{O} | \Psi_2\rangle = \Bra{\Psi_1} \hat{O}\, \Ket{\Psi_2} \ ,
\end{equation}
To show this explicitly, we note that there are $| \psi_i \rangle$\ in $\mathcal{H}$, such that $\Pi_\mathrm{phys}|\psi_i\rangle =\Ket{\Psi_i}$. Furthermore, $\hat{O}\Pi_\mathrm{phys}= \Pi_\mathrm{phys}\hat{O}$\ and we quickly get
\begin{equation}
\begin{split}
\langle \Psi_1| \Phi \, \hat{O} | \Psi_2 \rangle &= \langle \psi_1 |  \Pi_\mathrm{phys}\, \Phi \,\hat{O}\, \Pi_\mathrm{phys}|\psi_2\rangle 
\\ 
&= \langle \psi_1 |  \Pi_\mathrm{phys}\, \Phi \, \Pi_\mathrm{phys}\,\hat{O} |\psi_2\rangle 
\\
&= \langle \psi_1 |  \Pi_\mathrm{phys}\,\hat{O}  |\psi_2 \rangle \\
&= \Bra{\Psi_1} \hat{O}\, \Ket{\Psi_2} \ .
\end{split}
\end{equation}
Given a gauge $\Phi$, there will generally be some kinematical observables that do not commute with $\hat{C}$\ for which the generalised matrix elements $\langle \Psi_1| \Phi\, \hat{a} | \Psi_2 \rangle$\ can also be computed, where the value
does depend on the choice of $\Phi$\ and the gauge choice matters.
Our main example of a gauge is the reference frame gauge $\Theta(\rho)$\ defined in Sect.~\ref{sec:ReferenceGauge} by direct analogy with the reduction map~\eqref{PWred}. Before we discuss this example in detail, we first consider the general properties of gauge fixing applied to kinematical algebraic states.

\subsection{Gauge freedom of algebraic states} \label{sec:GaugeFlowsExplained}

The previous subsection introduced gauge freedom associated with evaluating expectation values and generalised matrix elements of kinematical observables with respect to physical states.  
In order to better understand this gauge freedom,  it will be convenient to focus on \emph{algebraic} states---linear assignments of complex values to a subset of kinematical operators. 
Since we will not specify the precise algebra of kinematical operators on which these states ought to be well-defined, we will refer to them as ``algebraic'' only loosely, in the sense that they are not Hilbert space states, 
but rather prescriptions for computing generalisations of matrix elements of operators. Specifically, any pair of states $\ket{\psi_i} \in \mathcal{H}$ can be used to define an algebraic state via the inner product
\begin{equation}
\tilde{\omega} (.) := \langle \psi_1 | . | \psi_2 \rangle \ .
\end{equation}
Assuming appropriate care is taken with the domains of evaluated operators, both $\ket{\psi_i}$ could also be elements of the dual space $\mathcal{H}^*$. 
Since the above state involves a single use of the (kinematical) inner product, by loose analogy, we will call such states \emph{pure}. 
More generally, such states can be combined into generalisations of \emph{mixed} states via linear combinations $\tilde{\omega}(.) = a\tilde{\omega}_1(.)+b \tilde{\omega}_2(.)$. 
(If we want to preserve normalisation and positivity, this sum needs to be convex.) 
Any solution to the constraint $\Ket{\Psi_2}$\ can be used to generate an algebraic \emph{solution state} by selecting an appropriate ``partner'' state $| \psi_1 \rangle$
\begin{equation}
\omega (.) := \langle \psi_1| . | \Psi_2 \rangle = \langle \psi_1 | (.) \Pi_\mathrm{phys}| \psi_2 \rangle \ ,
\end{equation}
for some $|\psi_2 \rangle$\ such that $\Pi_\mathrm{phys}|\psi_2 \rangle= \Ket{\Psi_2}$. 
Dropping the explicit reference to the ``bra'' and ``ket'' components of algebraic states, we will assume that a general solution state (not necessarily pure) has the form
\begin{equation}
    \label{eq:GeneralSolutionState}
\omega(.) = \tilde{\omega} ((.)\Pi_\mathrm{phys}) \ ,
\end{equation}
where $\tilde{\omega}$\ is some algebraic state within which the group averaging operation $\Pi_\mathrm{phys}$\ is well-defined. By analogy with the purely algebraic approach of Sect.~\ref{sec:AlgebraicMethod} we then have $\omega(\hat{a} \hat{C})=0$\ for all operators $\hat{a}$\ for which $\omega(\hat{a} \hat{C})$\ can be evaluated.\footnote{The symmetric alternative choice of $\omega(\hat{C}\hat{a})=0$\ for all $\hat{a}$, corresponds to $\omega(.):=\tilde{\omega}(\Pi_\mathrm{phys}(.))$.} 

Suppose we wanted to compute the matrix element of some kinematical observable $\hat{a}$\ relative to a pair of solution states $\Ket{\Psi_i}$\ in gauge $\Phi$. The corresponding expression is
\begin{equation}
\langle \Psi_1| \Phi \, \hat{a} | \Psi_2 \rangle  = \langle \psi_1 |  \Pi_\mathrm{phys}\, \Phi \,\hat{a}\, \Pi_\mathrm{phys}|\psi_2\rangle \ .
\end{equation}
This suggests that the general form of a $\Phi$-gauge solution state is
\begin{equation} 
    \label{eq:GaugeFixedSolution}
\omega(.) = \tilde{\omega} \left( \Pi_\mathrm{phys}\,\Phi \, (.)\, \Pi_\mathrm{phys}\right) \ ,
\end{equation}
for some appropriately well-behaved $\tilde{\omega}$. If $|\psi_1 \rangle$\ is in the domain of $\Pi_\mathrm{phys}$, the pure solution state $\omega(.) = \langle \psi_1 | (.) \Pi_\mathrm{phys}| \psi_2 \rangle$\ can always be viewed as having the gauge-fixed form~(\ref{eq:GaugeFixedSolution}) 
\begin{equation} \label{eq:PureSolutionState}
\omega(.)= \langle \psi_1 | \Pi_\mathrm{phys}\, \Phi (.) \Pi_\mathrm{phys}| \psi_2\rangle \ ,
\end{equation}
where $\Phi$\ is any gauge such that $\Phi (\Pi_\mathrm{phys}|\psi_1 \rangle) = \Ket{\Psi_1}$.

Suppose we have a pair of algebraic states that solve the constraint $\omega_{i}(.) = \tilde{\omega}_i ((.) \Pi)$, $i=1, 2$. We say that the two states are physically equivalent if
\begin{equation} 
    \label{eq:EquivalentStates}
\omega_1(\Pi_\mathrm{phys}\, \Phi (.)) = \omega_2(\Pi_\mathrm{phys}\, \Phi (.))
\end{equation}
for any gauge $\Phi$. As expected, for a pair of physically equivalent states we have
\begin{equation}
    \omega_1( \hat{O}) = \omega_2( \hat{O}) \ ,
\end{equation}
for any Dirac observable $\hat{O}$. To see this explicitly we use~(\ref{eq:GaugeCondition}) and the fact that $\hat{O}\Pi_\mathrm{phys}=\Pi_\mathrm{phys}\hat{O}$
\begin{equation}
\label{eq:ObservableInEquivStates}
\begin{split}
    \omega_1( \hat{O}) &= \tilde{\omega}_1 (\hat{O} \Pi_\mathrm{phys})
    \\
    &= \tilde{\omega}_1 (\Pi_\mathrm{phys}\hat{O}  )
    \\
    &= \tilde{\omega}_1 (\Pi_\mathrm{phys}\Phi\hat{O} \Pi_\mathrm{phys})
    \\
    &=\omega_1 (\Pi_\mathrm{phys}\Phi\hat{O} )
    \\
    &=\omega_2 (\Pi_\mathrm{phys}\Phi\hat{O} ) =\omega_2( \hat{O}) \ ,
\end{split}
\end{equation}
where $\Phi$\ is an arbitrary gauge and the last equality is obtained by following the preceding set of transformations in reverse. Definition~(\ref{eq:EquivalentStates}) together with property~(\ref{eq:GaugeCondition}) strongly suggest the form of the gauge transformation from $\Phi_A$-gauge to $\Phi_B$-gauge which (it is straightforward to check) preserves physical equivalence
\begin{equation} \label{eq:FormalGaugeTransform}
    \omega_B (.):= \omega_A(\Pi_\mathrm{phys}\, \Phi_B (.)) \ .
\end{equation}
This makes intuitive sense if we think of the pure algebraic states of the form~(\ref{eq:PureSolutionState}): we can change the gauge by first taking the state on the left to its invariant equivalence class via $\Pi_\mathrm{phys}$\ and then fixing the new gauge $\Phi_B$. The key objects guiding gauge transformations are then products of the form $\Phi_A \, \Pi_\mathrm{phys}\, \Phi_B$.\footnote{The transformations~\eqref{clockchange} between a pair of QRFs indeed has an equivalent form. Explicitly, using a pair of reference gauges $\Theta_{A, B}(\rho)$\ defined in~\eqref{eq:ThetaDef}, we have $\Theta_A(\rho_A) \Pi_\mathrm{phys}\Theta_B(\rho_B) = | \rho_A \rangle \left( \mathcal{R}_A^{\dag} (\rho_A)\circ \mathcal{R}_B(\rho_B) \right) \langle \rho_B |$, where here the order of operations is from left to right because we are applying gauge changes on the ``bra'' side of the algebraic state.}

These formal gauge transformations are in general discrete -- not part of any one-parameter family. 
In order to understand the local continuous gauge freedom implied by~(\ref{eq:EquivalentStates}), it is interesting to look at gauge transformations induced by unitary operators on the kinematical Hilbert space. 
Given a gauge $\Phi$\ and a pair of self-adjoint Dirac observables $\hat{O}_1$\ and $\hat{O}_2$\ we can construct another gauge $\Phi'=e^{i\hat{O}_1\hat{C}}\Phi e^{i\hat{O}_2\hat{C}}$. 
Since $e^{i\hat{O}_i\hat{C}}$\ map eigenstates of $\hat{C}$\ to other eigenstates of $\hat{C}$\ with the same eigenvalues, it follows that  $\langle \Psi_1| \Phi' \ket{\Psi_2}<\infty$. It is also straightforward to verify condition~(\ref{eq:GaugeCondition}). Now suppose we would like to transform a state $\omega$\ in $\Phi$\ gauge to its physically equivalent counterpart in the $\Phi'$\ gauge. Then, using~(\ref{eq:FormalGaugeTransform})
\begin{align}
\omega'(.) &= \omega \left( \Pi_\mathrm{phys}\Phi'(.) \right) = \omega \left( \Pi_\mathrm{phys}\, e^{i\hat{O}_1\hat{C}}\Phi e^{i\hat{O}_2\hat{C}} (.) \right)  \nonumber \\ &= \omega \left( \Pi_\mathrm{phys}\, \Phi e^{i\hat{O}_2\hat{C}} (.) \right) \ .
\end{align}
Furthermore, using the form~(\ref{eq:GaugeFixedSolution}) for $\omega$, we see that the transformation is simply accomplished by the unitary operator on the right
\begin{align}\label{eq:UnitaryGaugeTransform}
\omega'(.)&= \tilde{\omega} \left( \Pi_\mathrm{phys}\,  \Phi\, \Pi_\mathrm{phys}\, \Phi e^{i\hat{O}_2\hat{C}}\, (.) \,\Pi_\mathrm{phys}\right) 
\\
&= \tilde{\omega} \left( \Pi_\mathrm{phys}\, \,  \Phi\, e^{i\hat{O}_2\hat{C}}\, (.) \Pi_\mathrm{phys}\right) = \omega \left( e^{i\hat{O}_2\hat{C}} (.) \right) \ . \nonumber
\end{align}

Conversely, we can see that a broader class of invertible transformations preserves the physical equivalence class of solution states. Suppose that for some invertible operator $\hat{L}$\ we have $\omega(.)$\ physically equivalent to $\omega(\hat{L}(.)\hat{L}^{-1})$\ for any solution state $\omega$\ of the form~(\ref{eq:GeneralSolutionState}), then
\begin{equation}
\hat{L}\, \Pi_\mathrm{phys}\, \Phi (.)\, \hat{L}^{-1}\, \Pi_\mathrm{phys}= \Pi_\mathrm{phys}\, \Phi (.)\, \Pi_\mathrm{phys}\, 
\end{equation}
which can be satisfied by demanding $\hat{L}\, \Pi_\mathrm{phys}= \hat{L}^{-1}\, \Pi_\mathrm{phys}= \Pi_\mathrm{phys}$. A general class of such invertible operations is given by
\begin{equation}
\hat{L}=e^{i\lambda\hat{a}\hat{C}} \ ,
\end{equation}
which formally matches the gauge  flows $S_{\hat{a}\hat{C}}(\lambda)$ of the algebraic approach in~(\ref{eq:AlgebraicGaugeFlow}). We note that, if $\hat{a}$\ is not self-adjoint or does not commute with $\hat{C}$, the exponential $\hat{L}=e^{i\lambda\hat{a}\hat{C}}$\ will not in general be a densely defined operator, however, as a formal power series, 
it will satisfy the above condition. As in the case of the gauge transformation~(\ref{eq:UnitaryGaugeTransform}), only one of the factors matters here, since
\begin{equation}
    \begin{split}
    \label{eq:GeneralGaugeFlow}
\omega \left( e^{i\lambda\hat{a}\hat{C}}(.)e^{-i\lambda\hat{a}\hat{C}} \right) &= \tilde{\omega} \left( e^{i\lambda\hat{a}\hat{C}}(.)e^{-i\lambda\hat{a}\hat{C}}\Pi_\mathrm{phys}\right) \\ 
&= \tilde{\omega} \left( e^{i\lambda\hat{a}\hat{C}}(.)\Pi_\mathrm{phys}\right) 
= \omega \left( e^{i\lambda\hat{a}\hat{C}}(.) \right) \ .
    \end{split}
\end{equation}

We note that a non-pure algebraic solution state~(\ref{eq:GeneralSolutionState}) cannot in general be viewed as gauge fixed relative to some gauge of the form~(\ref{eq:GaugeFixedSolution}). This makes intuitive sense if we think of the example of a solution state that is a linear combination of a pair of states fixed with respect to different gauges
\begin{equation}
\begin{split}
\omega(.) &= a \omega_1(\Pi_\mathrm{phys}\,\Phi_1(.) \Pi_\mathrm{phys}) + b\omega_2(\Pi_\mathrm{phys}\,\Phi_2(.) \Pi_\mathrm{phys}) \\
&\neq \tilde{\omega}(\Pi_\mathrm{phys}\, \tilde{\Phi} (.) \Pi_\mathrm{phys}) \ .
\end{split}
\end{equation}
Similarly, while the transformation~(\ref{eq:GeneralGaugeFlow}), where $\hat{a}$\ is not a Dirac observable, does preserve gauge equivalence in the sense of~(\ref{eq:EquivalentStates}), it does not, in general, take the state to a state in a new well-defined gauge of the form~(\ref{eq:GaugeFixedSolution}). In other words, gauge-fixed algebraic states are special: a general algebraic state that solves the constraint, does not correspond to any particular coherent choice of a gauge.

We conclude the discussion of the general properties of gauges by noting that any valid gauge can be extended to a covariant family that resolves the identity.  
Suppose that we have a gauge $\Phi(0)$, such that it satisfies~(\ref{eq:GaugeCondition}) $\Pi_\mathrm{phys}\Phi(0) \Pi_\mathrm{phys}= \Pi_\mathrm{phys}$. Define a one-parameter family of gauges
\begin{equation}
\Phi(s) := e^{-is\hat{C}/\hbar} \Phi(0) e^{is\hat{C}/\hbar}
\end{equation}
This family is covariant in the sense of
\begin{equation} \label{eq:GaugeCovariance}
\Phi(s') = e^{-i\hat{C} (s'-s)/\hbar} \Phi(s) e^{i\hat{C}(s'-s)/\hbar} \ .
\end{equation}
The resolution of identity when restricted to $\mathcal{H}_\text{phys}$\ follows since
\begin{equation}
\begin{split}
\Pi_\mathrm{phys}&= \Pi_\mathrm{phys}\, \Phi(0)\, \Pi_\mathrm{phys}
\\ 
&= \int_{\mathbb{R}} ds\, e^{ is\hat{C}/\hbar}\, \Phi(0)\, \Pi_\mathrm{phys}
\\
&= \int_{\mathbb{R}} ds\, e^{ is\hat{C}/\hbar}\, \Phi(0)\, e^{ -is\hat{C}/\hbar}\, \Pi_\mathrm{phys}\\
&= \int_{\mathbb{R}} ds\,  \Phi(s)  \Pi_\mathrm{phys}.\label{eq:PhiGaugeIdResolution}
\end{split}
\end{equation}
Thus $\int_{\mathbb{R}} ds\,  \Phi(s) $\ is an identity on $\mathcal{H}_\text{phys}$.

\subsection{The reference system gauge} \label{sec:ReferenceGauge}

In this subsection, we construct the gauge $\Theta(\rho)$\ associated with setting the reference system to a particular orientation and look at its basic properties. We define this gauge as the projection to fixed orientation reference states $|\rho\rangle$ (see Eq.~(\ref{eq:orientationStates})),  which,  in the language of \cite{Hoehn:2019fsy},  can be written as
\begin{equation} \label{eq:ThetaDef}
 \Theta(\rho) := \mathds{1}_S \otimes |\rho \rangle \langle \rho |_R \ .
 \end{equation}
If for each $\rho$\ there is some self-adjoint operator $\hat{Z}_\rho$\ such that $\hat{Z}_\rho (|\psi \rangle_S \otimes |\rho \rangle_R)  = \rho (|\psi \rangle_S \otimes | \rho \rangle) $\ then we can also construct the `projection' (effect density) via group averaging
 \begin{equation}
 \Theta(\rho) = \frac{1}{2\pi\hbar} \int_{\mathbb{R}} ds\, e^{\pm is(\hat{Z}_\rho - \rho ) / \hbar} \ . 
\end{equation}
Whichever way this projection is constructed, we will assume that it is covariant as defined in~\eqref{eq:GaugeCovariance}\footnote{Note that for constraints~\eqref{eq:DiracQConstraint} that have no interaction between the $S$\ and $R$\ subsystems, $e^{- is\hat{C}/\hbar} \, \Theta(\rho)\, e^{is\hat{C}/\hbar} = e^{- is\hat{G}_R/\hbar} \, \Theta(\rho)\, e^{is\hat{G}_R/\hbar}$. Here we will not be using this stronger property.} and resolves the identity
\begin{equation}
    \label{eq:ThetaIdResolution}
    \int_{\mathbb{R}} d\rho\,  \Theta(\rho) = \mathds{1} \ .
\end{equation}
Note that the above condition holds on $\mathcal{H}$\ and is therefore stronger than~\eqref{eq:PhiGaugeIdResolution}.

We can now show that $\Theta(\rho)$\ indeed satisfies~(\ref{eq:GaugeCondition}) for arbitrary $\rho$,\footnote{As noted earlier, this type of identity appears within the PN framework when one considers the map from physical states to gauge-dependent Schr\"odinger states. 
In particular, using~\eqref{PWred} and~\eqref{PWinv}, one finds $ \mathcal{R}_R^{\dag}(\rho) \circ \mathcal{R}_R (\rho)= \Pi_\mathrm{phys}\Theta(\rho)$. Thus, the inversion relation $ \mathcal{R}_R^{\dag}(\rho) \circ \mathcal{R}_R (\rho)= \mathds{1}_\text{phys}$\ (Eq.~(42) in \cite{Hoehn:2019fsy}) immediately implies~\eqref{eq:PiThetaPi}.}
\begin{equation} \label{eq:PiThetaPi}
\Pi_\mathrm{phys}\, \Theta(\rho) \, \Pi_\mathrm{phys}= \Pi_\mathrm{phys}\ .
\end{equation}
To verify it step-by-step
\begin{align}
\Pi_\mathrm{phys}\, \Theta(\rho) \,\Pi_\mathrm{phys}&=  \int_{\mathbb{R}} ds\, e^{is\hat{C}/\hbar} \, \Theta(\rho) \,\Pi_\mathrm{phys}
\nonumber\\
&= \int_{\mathbb{R}} ds\, e^{is\hat{C}/\hbar}\,  \Theta(\rho) e^{-is\hat{C}/\hbar}\,\Pi_\mathrm{phys}
\nonumber\\
&= \int_{\mathbb{R}} ds\,  \Theta(\rho-s)\, \Pi_\mathrm{phys}
\\
&= \int_{\mathbb{R}} ds'\,  \Theta(-s')\, \Pi_\mathrm{phys}
\nonumber\\
&= \int_{\mathbb{R}} ds'\,  \Theta(s') \, \Pi_\mathrm{phys}= \Pi_\mathrm{phys}\ , \nonumber
\end{align}
where we have used~(\ref{eq:ExpCPiPhys}),  (\ref{eq:GaugeCovariance}), and (\ref{eq:ThetaIdResolution}) in that order. 

Following~(\ref{eq:GaugeFixedSolution}), we define an algebraic gauge-fixed state, corresponding to the reference subsystem having a fixed orientation $\rho$, as
\begin{align}\label{eq:PWGeneralGaugeState}
\omega_{R|\rho}(.) := \tilde{\omega} \left( \Pi_\mathrm{phys}\, \Theta(\rho) (.) \Pi_\mathrm{phys}\, \right) \ ,
\end{align}
where $\tilde{\omega}(.)$\ is an arbitrary algebraic kinematical state on which the above projective operations are well-defined. The core example is $\tilde{\omega} (.)=\langle \phi | . |\psi\rangle$ for some $|\phi \rangle, |\psi \rangle \in \mathcal{H}$\ that can be represented as Schwartz wave functions on the spectrum of $\hat{C}$.  Setting $|\phi \rangle =|\psi \rangle$\ matches our earlier definition of fixed reference states in the case of an ideal reference frame given in Eq.~(\ref{eq:stateReal}).

For the reference gauge, the covariance condition~(\ref{eq:GaugeCovariance}) also provides a simple example of a gauge transformation for an algebraic state of the type~(\ref{eq:UnitaryGaugeTransform}).  Using~(\ref{eq:GaugeCovariance}), gauges corresponding to two different reference orientations $\rho_1$\ and $\rho_2$\ are related by the transformation
\begin{equation}
\Theta(\rho_2)=e^{-i(\rho_2-\rho_1)\hat{C}/\hbar}\Theta(\rho_1)e^{i(\rho_2-\rho_1)\hat{C}/\hbar} \ .
\end{equation}
Given a solution state $\tilde{\omega}((.)\Pi_\mathrm{phys})$, the two gauge-fixed algebraic states that one obtains $\omega_{R|\rho_i}(.)=\tilde{\omega}(\Pi_\mathrm{phys}\Theta(\rho_i)(.)\Pi_\mathrm{phys})$\ are related by a unitary transformation 
\begin{equation}
    \omega_{R|\rho_2}(.) = \omega_{R|\rho_1}\left( e^{i(\rho_2-\rho_1)\hat{C}/\hbar}(.) \right)
\end{equation}
and are physically equivalent in the sense of Eq.~(\ref{eq:EquivalentStates}).

Suppose we have a system with two valid reference subsystems $A$\ and $B$. Given a state $\omega_{A|\rho_A}$\ gauge fixed by fixing the orientation of $A$\ to $\rho_A$\ of the form~(\ref{eq:PWGeneralGaugeState})\footnote{This also works for the weaker reference gauge-fixed states of the form~(\ref{eq:QDSRGeneralGaugeState}) considered in Sect.~\ref{sec:WeakRefGauge}.}, we would like to construct the corresponding state $\omega_{B|\rho_B}$\ gauge fixed by fixing the orientation of the quantum reference frame $B$\ to $\rho_B$. We follow the transformation~(\ref{eq:FormalGaugeTransform}) to define
\begin{align}\label{eq:GenericClockTransform}
    \omega_{B|\rho_B} (.) := \omega_{A|\rho_A} \left( \Pi_\mathrm{phys}\Theta_B (\rho_B) (.) \right)
\end{align}
(Compare this transformation to \cite[Eq.~(84)]{Hoehn:2019fsy} and \cite[Thm.~4]{delaHamette:2021oex}). It is not difficult to check that $\omega_{B|\rho_B} (.)$\ and $\omega_{A|\rho_A} (.)$\ are physically equivalent in the sense of~(\ref{eq:EquivalentStates}) and therefore, by the same argument as in~(\ref{eq:ObservableInEquivStates})
\begin{equation}
\omega_{B|\rho_B} (\hat{O}) := \omega_{A|\rho_A} (\hat{O}) \ ,
\end{equation}
for any Dirac observable $\hat{O}$.

\subsection{Evaluating kinematical and relational observables}
\label{sec:ClockGaugeProjection}

In this section, we show that the values assigned by our formal gauge-fixed algebraic states to relational Dirac observables of~\cite{Hoehn:2019fsy} match those assigned by these same states to kinematical observables which are dressed by the same quantum frame that was used to build the relational observables. This mimics our discussion in Sect.~\ref{sect:equivalence} and matches the main results of~\cite{Hoehn:2019fsy}. However, our present discussion elucidates these results from the novel vantage point of algebraic states. 

We first establish a few identities that will be useful for connecting our construction to results in \cite{Hoehn:2019fsy}. The projection onto the physically accessible subspace of the observed system~\eqref{projS} can be trivially extended to the entire kinematical Hilbert space $\mathcal{H}$
\begin{equation} 
    \label{eq:PiSys}
\hat{\pi}:= \Pi_{|R} \otimes \mathds{1}_R
\end{equation}
We use the ``hat'' to emphasise that this definition gives us a genuine (bounded) projection operator that is well-defined on the entire kinematical Hilbert space. 
Recall that, in this section, we are not assuming the reference frame to be ideal as was done in Sects.~\ref{sect:equivalence} through~\ref{sect:rel}. For any reference system where $\sigma_S\subseteq (-\sigma_R)$, which is always true for an ideal reference frame but also in some non-ideal cases, $\Pi_{|R}=\mathds{1}_S$~\cite{Hoehn:2019fsy}, so that $\hat{\pi}=\mathds{1}$. 

Using the Hilbert space form of $\Theta(\rho)$\ in~(\ref{eq:ThetaDef}), it is immediately clear that
\begin{equation}\label{eq:PiThetaCommute}
\Theta(\rho) \, \hat{\pi} =  \hat{\pi} \, \Theta(\rho) \ .
\end{equation}
The defining property~\eqref{projS} of $\Pi_{|R}$\ can be written using operations on the entire kinematical Hilbert space
\begin{equation} \label{eq:SystemProjectorIdentity2}
\Theta(\rho) \,\Pi_\mathrm{phys}\, \Theta(\rho)  = \Theta(\rho) \,\hat{\pi} \ .
\end{equation}
In the special case where $\sigma_S\subseteq (-\sigma_R)$\ this simplifies to $
\Theta(\rho)\, \Pi_\mathrm{phys}\, \Theta(\rho)  = \Theta(\rho)$. Finally, we establish that
\begin{equation} \label{eq:PiPiCommute}
\hat{\pi}\, \Pi_\mathrm{phys}= \Pi_\mathrm{phys}\, \hat{\pi} =\Pi_\mathrm{phys}\ .
\end{equation}
Explicitly,
\begin{align}
\hat{\pi}\, \Pi_\mathrm{phys}&=  \int_{\mathbb{R}} ds\,  \Theta(s)\, \hat{\pi}\, \Pi_\mathrm{phys}
\nonumber\\
&=  \int_{\mathbb{R}} ds\,  \Theta(s)\, \Pi_\mathrm{phys}\, \Theta(s)\, \Pi_\mathrm{phys}
\\
&= \int_{\mathbb{R}} ds\,  \Theta(s)\, \Pi_\mathrm{phys}= \Pi_\mathrm{phys}\ , \nonumber
\end{align}
where we have used~(\ref{eq:ThetaIdResolution}), (\ref{eq:SystemProjectorIdentity2}), (\ref{eq:PiThetaPi}), and, finally,~(\ref{eq:ThetaIdResolution}) again. The identity for the product in reverse order can be verified in an identical manner.

\subsubsection{Observables in gauge-fixed states}

Relational observables in \cite{Hoehn:2019fsy} are constructed via G-twirl, which is essentially an incoherent group averaging of kinematical operators
\begin{equation}\label{eq:GTwirl}
\mathcal{G}(\hat{a}) := \int_{\mathbb{R}} ds\, e^{ is\hat{C}/\hbar} \,\hat{a}\, e^{-is\hat{C}/\hbar} \ .
\end{equation}
Formally, $[\mathcal{G}(\hat{a}), \hat{C}]=0$, although, in general, the integral does not converge to a densely-defined operator (for example, the twirl is not defined if $[ \hat{a}, \hat{C} ] = 0$). Nevertheless, this operation successfully defines a class of relational Dirac observables via~\eqref{eq:relobs}, which we rewrite in the language of this section. For any $\hat{a}_S \in \mathcal{A}_S$ 
\begin{equation}\label{eq:RelationalObservable}
O^\rho_R(\hat a_S) := \mathcal{G}\left( \Theta(\rho) \hat{a}_S \right)
\end{equation}
is the relational observable for measuring the system variable $a_S$\ when the quantum reference frame $R$ is in orientation $\rho$. 
While~\eqref{eq:GTwirl} is not an algebra homomorphism on its domain within $\mathcal{A}$\ (that is, $\mathcal{G}(\hat{a}\hat{b}) \neq \mathcal{G}(\hat{a})\mathcal{G}(\hat{b})$, in general), \eqref{eq:RelationalObservable} does define a unital $*$-homomorphism when restricted to $\mathcal{A}^C_{S|R}$ in~\eqref{Equation: reduced algebra} and acting on $\mathcal{H}_{\rm phys}$~\cite{Hoehn:2019fsy,delaHamette:2021oex,Bartlett:2006tzx} (for ideal QRFs it is also kinematically a homomorphism).

Let $\omega_{R|\rho}(.)$\ be a gauge-fixed state corresponding to a particular orientation $\rho$ of the reference system as in Eq.~(\ref{eq:PWGeneralGaugeState}). 
We find that for any system observable $\hat{a}_S\in \mathcal{A}_S$, the value of $O^\rho_R(\hat a_S)$\ in such a state coincides with the value assigned by this state to the original kinematical system observable $\hat{a}_S$. That is
\begin{equation}
    \label{eq:RelOExpValue}
\omega_{R|\rho}\left( O^\rho_R(\hat a_S) \right) =\omega_{R|\rho}\left( \hat{a}_S \right) \ .
\end{equation}
This is straightforward to verify explicitly using~(\ref{eq:ExpCPiPhys}) and~(\ref{eq:PiThetaPi}):
\begin{equation}
    \begin{split}
 \Pi_\mathrm{phys}\, \Theta(\rho)\,O^\rho_R(\hat a_S)\,\Pi_\mathrm{phys}&= \Pi_\mathrm{phys}\, \Theta(\rho)\,\mathcal{G}\left( \Theta(\rho)\, \hat{a}_S \right) \,\Pi
\\
&=\Pi_\mathrm{phys}\, \Theta(\rho)\, \int_{\mathbb{R}} ds\, e^{ is\hat{C}/\hbar}\, \Theta(\rho)\, \hat{a}_S\, e^{-is\hat{C}/\hbar}\, \Pi_\mathrm{phys}
\\
&= \Pi_\mathrm{phys}\, \Theta(\rho)\, \int_{\mathbb{R}} ds\, e^{ is\hat{C}/\hbar}\, \Theta(\rho)\, \hat{a}_S\,  \Pi_\mathrm{phys}
\\
&= \Pi_\mathrm{phys}\, \Theta(\rho)\, \Pi_\mathrm{phys}\, \Theta(\rho)\, \hat{a}_S\,  \Pi
= \Pi_\mathrm{phys}\, \Theta(\rho)\, \hat{a}_S\,  \Pi_\mathrm{phys}\ . 
    \end{split}
\end{equation}
This establishes \eqref{eq:RelOExpValue}, matching~\eqref{eq:equivalenceAlgebraic}. Comparing the two results, we note that the derivation of~\eqref{eq:RelOExpValue} uses a stronger assumption about the form~\eqref{eq:PWGeneralGaugeState} of the algebraic state $\omega_{R|\rho}$, while, on the other hand, it does not rely on the QRF being ideal. 

Let us now construct the analogue of relation \eqref{eq:Phys-to-PWexp} derived using \eqref{eq:PWExpVal} (\cite[Thm.~4]{Hoehn:2019fsy}). We start by writing projected system observables in the language of this section. Using definition (43) of \cite{Hoehn:2019fsy}\footnote{Within our notation, $\hat{f}_S^\text{phys}$\ and $\mathcal{E}_S^{\rho} (\hat{f}_S^\text{phys})$\ of \cite{Hoehn:2019fsy}, 
correspond to $\hat{a}_{S|R}$\ (see \eqref{eq:asr}) and $\mathcal{O}^\rho_R (\hat{a}_S)$ (see \eqref{physrep}) respectively.} as well as our results (\ref{eq:PiThetaCommute}) and (\ref{eq:PiPiCommute}) 
\begin{align} \label{eq:ProjectedSObs}
\mathcal{O}^\rho_R (\hat{a}_S) &:= \Pi_\mathrm{phys}\,\Theta(\rho) \,\hat{\pi} \hat{a}_S \,\hat{\pi}
\nonumber \\
&= \Pi_\mathrm{phys}\,\hat{\pi}\,\Theta(\rho)  \, \hat{a}_S\, \hat{\pi}
\\
&=  \Pi_\mathrm{phys}\, \Theta(\rho) \, \hat{a}_S \,\hat{\pi} \ . \nonumber
\end{align}
(This is a generalisation of~\eqref{eq:asr} to non-ideal QRFs.) Eq.~(38) of \cite{Hoehn:2019fsy} defines the Page-Wootters inner product on the space of constraint solutions, and we immediately get
\begin{equation}
    \label{eq:PW=Phys}
\langle \Psi_1 | \Psi_2 \rangle_\text{PW} := \langle \Psi_1 |\Theta(\rho)| \Psi_2 \rangle 
=( \Psi_1 | \Psi_2 ) \ , 
\end{equation}
where the second equality is the basic property of a gauge~\eqref{eq:GaugePhysIP}. Using a pair of representative kinematical states satisfying $\Pi_\mathrm{phys}|\psi_i \rangle = \Ket{\Psi_i}$, we can express~\eqref{eq:PW=Phys} via the kinematical inner product, allowing us to relate physical matrix elements of projected relational observables of the system to the values assigned to kinematical system observables by algebraic solution states. Using~\eqref{eq:ProjectedSObs}, (\ref{eq:PiThetaPi}) and~(\ref{eq:PiPiCommute}),
\begin{equation}
    \begin{split}
( \Psi_1 |\mathcal{O}^\rho_R (\hat{a}_S)| \Psi_2 )  &\equiv \langle \Psi_1 |\mathcal{O}^\rho_R (\hat{a}_S)| \Psi_2 \rangle_\text{PW} 
\\
&=\langle \Psi_1 |\Theta(\rho)\,\mathcal{O}^\rho_R (\hat{a}_S)| \Psi_2 \rangle 
\\
&= \langle \psi_1| \Pi_\mathrm{phys}\, \Theta(\rho)\, \mathcal{O}^\rho_R (\hat{a}_S)\,\Pi|\psi_2 \rangle 
\\
&=  \langle \psi_1 |  \Pi_\mathrm{phys}\, \Theta(\rho)\, \Pi_\mathrm{phys}\, \Theta(\rho) \, \hat{a}_S\, \hat{\pi}\,  \Pi_\mathrm{phys}| \psi_2 \rangle
\\
&= \langle \psi_1| \Pi_\mathrm{phys}\, \Theta(\rho)\,  \hat{a}_S  \, \Pi_\mathrm{phys}| \psi_2 \rangle 
= \omega_{R|\rho} \left( \hat{a}_S \right) \ ,
    \end{split}
\end{equation}
where $\omega_{R|\rho}$\ is of the form~\eqref{eq:PWGeneralGaugeState}, with $\tilde{\omega} (.)=\langle \psi_1 | . |\psi_2\rangle$. We have essentially re-derived a version of Theorem 4 in \cite{Hoehn:2019fsy}.

\subsubsection{Weak reference gauge}
\label{sec:WeakRefGauge}

Almost-positive algebraic states introduced in Sect.~\ref{sect:algebraicClock} are right-null states of the constraint and left-multiplicative states of the reference observable. This suggests defining gauge-fixed states in a slightly weaker form than~(\ref{eq:GaugeFixedSolution}) and, correspondingly, (\ref{eq:PWGeneralGaugeState}), by dropping the $\Pi_\mathrm{phys}$\ projector on the left
\begin{align}\label{eq:QDSRGeneralGaugeState}
\omega_{R|\rho}(.) := \tilde{\omega} \left( \Theta(\rho) (.) \Pi_\mathrm{phys}\right) \ ,
\end{align}
where, again, $\tilde{\omega}$\ is an arbitrary kinematical state on which the above projective operations are well-defined.

With this weaker condition on the gauge-fixed state, we find that the analogue of~(\ref{eq:RelOExpValue}) holds only up to commutators of the relevant system observable with the projection operator $\hat{\pi}$. Following the same steps as in the proof of~(\ref{eq:RelOExpValue}) but, this time, using identities~(\ref{eq:SystemProjectorIdentity2})\ and~(\ref{eq:PiPiCommute}) at the end, we get
\begin{equation}
    \begin{split}
  \Theta(\rho)\,O^\rho_R(\hat a_S)\,\Pi_\mathrm{phys}&= \Theta(\rho)\,\mathcal{G}\left( \Theta(\rho)\, \hat{a}_S \right) \,\Pi_\mathrm{phys}
\\
&=  \Theta(\rho)\, \Pi_\mathrm{phys}\, \Theta(\rho)\, \hat{a}_S\,  \Pi_\mathrm{phys}
\\
&= \Theta(\rho)\, \hat{\pi} \hat{a}_S\,  \Pi_\mathrm{phys}
\\
&= \Theta(\rho)\, \hat{a}_S\,  \Pi_\mathrm{phys}+ \Theta(\rho)\, [\hat{\pi},\hat{a}_S]\,  \Pi_\mathrm{phys}\ .
    \end{split}
\end{equation}
Thus, for a gauge-fixed state~(\ref{eq:QDSRGeneralGaugeState}) we have
\begin{equation}
\omega_{R|\rho}\left( O^\rho_R(\hat a_S) \right) =\omega_{R|\rho}\left( \hat{a}_S \right) +
\omega_{R|\rho}\left( [\hat{\pi},\hat{a}_S] \right) \ .
\end{equation}
Of course, for an ideal reference frame, we have $\hat{\pi}=\mathds{1}$, and we recover~(\ref{eq:RelOExpValue}) for all system observables even with the weaker condition~(\ref{eq:QDSRGeneralGaugeState}).

\section{Discussion and outlook}
\label{sect:discussion}

The main purpose of this chapter is to bring into focus the strong relation between three different approaches to implementing quantum reference frames (QRFs) associated with gauge symmetries: the perspective-neutral (PN) approach \cite{delaHamette:2021oex,Hoehn:2023ehz,Hoehn:2019fsy,Hoehn:2020epv,Chataignier:2024eil,Hohn:2018toe,Hohn:2018iwn,AliAhmad:2021adn,Hoehn:2021flk,Carrozza:2024smc,Giacomini:2021gei,Castro-Ruiz:2019nnl,delaHamette:2021piz,Vanrietvelde:2018dit,Vanrietvelde:2018pgb,Suleymanov:2023wio,DeVuyst:2024pop,DeVuyst:2024uvd,Hoehn:2023axh,Araujo-Regado:2025ejs,Suleymanov:2025nrr}, 
the effective approach \cite{EffectiveConstr, EffectiveConstrRel, Bojowald:2009jk,EffectivePoT1,EffectivePoT2,Hohn:2011us}, 
and the algebraic approach \cite{QDSR,AlgebraicPoT,AlgebraicClocks}. Each of the three approaches has its own method for `jumping into a perspective' that corresponds to a specific orientation of a chosen reference frame.  
Within the PN framework this is accomplished through a (gauge-fixing) reduction map, while for the effective and algebraic approaches a perspective is set through imposing gauge-fixing conditions, which amounts to making the reference observable act like a multiple of the identity in the algebraic approach, corresponding to setting the frame fluctuations and covariances to zero within the effective approach (Sects.~\ref{sect:algebraicClock} and \ref{sect:clockGauge}). 

Despite their a priori differences, we explicitly find that the QRFs constructed using these three approaches carry equivalent physical information when the QRFs involved are ideal. 
This equivalence has two layers. First, evaluating the relational Dirac observables of the PN framework~\eqref{eq:relobs} using a relational algebraic state (i.e.\ gauge-fixed as in~\eqref{eq:algebraicFrame}) yields the same result~\eqref{eq:equivalenceAlgebraic} as the expectation value for the corresponding non-invariant system observable in the same relational state. 
Second, a concrete Hilbert space realisation~\eqref{eq:stateReal} of a gauge-fixed algebraic state is accomplished through the use of a  Page-Wootters-type projection that matches the algebraic reference gauge. The values assigned by this constructed algebraic state to non-invariant observables can be expressed both as physical expectation values~\eqref{eq:algDirac} of the relational Dirac observable and as a Page-Wootters state expectation value~\eqref{eq:Phys-to-PWexp}. 
Both of these results tell us that algebraic gauge fixing captures the same relational data as relational observables and relational states of the PN framework. The same result linking the effective approach with the PN formalism also holds at the appropriate semiclassical order due to the close relation between the algebraic and the effective QRF constructions.

The connection between the approaches established here immediately allowed us to use the PN framework machinery to develop explicit QRF transformations within the other two approaches in Sect.~\ref{sect:switchingIdeal}, 
in the case of the effective approach being equivalent in content to the older transformations in \cite{EffectivePoT1,EffectivePoT2,Hohn:2011us}.  We further believe that the links with algebraic and effective methods add valuable techniques to the perspective-neutral toolkit.  
Since the algebraic approach works with the space of linear functionals on the kinematical observable algebra,  it circumvents the need for constructing an explicit physical Hilbert space.  
It thus provides a promising venue for developing approximate methods that work ``locally'' - that is, for a subset of states of the reference systems. The effective semiclassical approach can be viewed as one such approximation scheme that applies as long as the expectation values of the basic generators and an (infinite) set of covariances and higher-order moments satisfy the semiclassical hierarchy.  
Furthermore, the effective approach provides a natural starting point for perturbative expansions in $\hbar$ to obtain quantum corrections, even when interactions between system and frame are present, in terms of experimentally interesting quantities -- the expectation values and moments of observables. 
Both the algebraic and the effective approaches naturally encompass couplings in the constraint between the QRF and observed systems, which is an underdeveloped feature within the PN framework.

We already see the usefulness of QRF transformations that utilise the effective approach in Sect.~\ref{sect:rel} where we look at the frame dependence of uncertainties and covariances. 
Given any observed system's observable $\hat{a}_S$\ that is not an invariant, so that $[\hat{a}_S, \hat{C}] \neq 0$, we find that the transformation of the associated uncertainty $(\Delta a_S)^2$ from one ideal frame,  
say Alice's,  into another ideal frame, say Bob's, depends on covariances between the system degrees of freedom and the orientation of Alice's frame~\eqref{eq:clockcovTransform}.  Applying our results to a translationally invariant system of interacting particles in one dimension (Sect.~\ref{sect:translationalInvariant}), we reproduce the corresponding QRF transformations of uncertainties and covariances reported in~\cite{Suleymanov:2025nrr} without using any explicit Hilbert space states.

Of course, as already emphasised, our strongest results linking the three approaches assume ideal reference frames. However, the PN framework extends to a general class of non-ideal reference frames that form a positive operator-valued measure  rather than a self-adjoint QRF orientation observable. The semiclassical effective approach has also been developed, 
at least to order $\hbar$, for a class of non-ideal reference frame models \cite{Hohn:2011us,EffectivePoT1,EffectivePoT2}, though this treatment still explicitly relies on using one of the ``ideal'' observables of the reference system to fix gauge freedom. On the other hand, extending the algebraic approach to non-ideal reference frames would involve a non-trivial modification of the procedure described in Sect.~\ref{sec:AlgebraicMethod}. 
The main obstacle when the reference frame is non-ideal, is that the reference operator $\hat{R}$ one obtains from \eqref{eq:orientationObs} is neither self-adjoint, nor does it have the reference states $\ket{\rho}$ \eqref{eq:orientationStates} as its eigenstates. This means, that in the algebraic approach, there is no $*$-invariant reference variable $\hat{R}$  to define left-multiplicative algebraic states \eqref{eq:algebraicFrame}. 
The most promising remedy is to follow our insights from Sect.~\ref{sect:generalGaugeFreedom} and work with generalised projections such as $\Pi_\mathrm{phys}$, $\Phi$, and $\Theta(\rho)$. Adding such operations either as elements of the kinematical algebra $\mathcal{A}$\ or its homomorphisms requires us to go beyond the simple polynomial $*$-algebra that have been used within the algebraic approach up to this point. 

Comparison becomes even more complicated when interactions between the observed system and the reference frame are introduced.\footnote{By which we really mean a constraint including terms consisting of products of operators associated to the system and frame algebra.}
Although progress has been made for interacting systems within the PN framework  \cite{Smith2019quantizingtime,Hoehn:2023axh,Castro-Ruiz:2019nnl}, the effective approach \cite{Hohn:2011us}, and in the algebraic approach \cite{AlgebraicPoT}, the cases they can handle are quite restricted and different from each other. Some form of gauge fixing of the type explored in the previous section is the most promising direction for applying quantum reference frame methods to interacting reference frames, where group averaging and the related G-twirling may be hard to perform explicitly. The idea would be to substitute these operations by constructing ``local'' transformations between gauges, for example where the formal transformation $\Phi_A \Pi_\mathrm{phys}\Phi_B$\ collapses into a collection of finite shifts of the form~\eqref{eq:UnitaryGaugeTransform}.

The main objective of this chapter was not only to show this equivalence but also to use it to motivate a tool which will be developed in the next chapter: the effective semiclassical quantum covariant phase space. 
As the name suggests, it is a combination of the effective semiclassical formalism discussed this chapter, and the covariant phase space formalism described utilised in Sect.~\ref{sec: Constraints in the covariant phase space}, in particular briefly introduced in Sect.~\ref{subsec: perturbative constraints}.
One stimulus for using the effective approach is that it circumvents the necessity of explicitly building $\mathcal{H}_\mathrm{phys}$ which is even more non-trivial than in the quantum mechanical case. A second stimulus is the result of this chapter: it is equivalent to the PN approach of QRFs, at least for ideal frames, and thus 
provides a way in for extending QRFs to the QFT setting. Taking the covariant phase space into account, we are thus looking for a classical variational principle which has the covariances as independent fields, in spirit with the effective approach. 
From the variation of the relevant action, we can determine the symplectic structure and the Poisson brackets between the higher-order quantum covariances. 
We leave a more detailed philosophy and exposition for the next chapter.

\chapter{Towards an effective covariant quantum phase space}
\label{ch:covariant}

In this chapter we will introduce a new tool aimed at studying symmetries, subregion structure, etc., in field theories semiclassically: the \emph{effective covariant quantum phase space}.
Essentially, it combines two methods we have used previously: the covariant phase space in Ch.~\ref{ch:linearisation} and the effective semiclassical phase space of Ch.~\ref{ch:equivalence}.
Its original intention was to extend the QRF framework to include field-theoretic frames, which is different from the situation in Ch.~\ref{ch:crossedProduct} where a QFT is described using a mechanical QRF, essentially 
because we only considered the one-dimensional temporal translations group.
In field theories, gauge groups are infinite-dimensional. Hence, to deparametrise these, we need to work with an infinite-dimensional frame -- a frame field.
Nevertheless, the toolset we construct in this chapter will be applicable more universally.

To include the key properties mentioned in Sect.~\ref{sect:introECQPS}, we will have to combine several objects from the QFT literature such as effective actions, path integrals, and the Schwinger--Keldysh formalism used in non-equilibrium QFT techniques.
What we will find is a new variational principle for an initial value problem, rather than a boundary value problem such as in the classical covariant phase space, in which the 
$n$-point correlators become independent and dynamical fields which can be interpreted as genuine expectation values contained in an action which is defined over a manifold of states instead of only the vacuum.
We will even see that our toolset yields a clear connection between the Berry curvature and the symplectic form.

This chapter sets the stage for this novel toolset: its construction and application to a simple mechanical system, showing that it works and that we can reconstruct results from the effective canonical quantum phase space studied in Ch.~\ref{ch:equivalence}, therefore, 
showing promise towards future generalisations. In this proof of principle, we have not discussed symmetries yet, so no QRFs either. Nevertheless, there is a clear way forward together with the results of Ch.~\ref{ch:equivalence}.

The contents of this chapter are based on upcoming work \cite{DeVuystEff}. Furthermore, whenever we use QFT methods, they are used in Minkowski spacetime. 
For the basics of the classical covariant phase space formalism, we refer to App.~\ref{app:CPS}.\footnote{Factors of $\hbar$ will be introduced where necessary.}

\section{Introduction}
\label{sect:covarIntro}

As we argued in Sect.~\ref{sect:introECQPS}, we would like to combine the effective canonical quantum phase space, introduced in Ch.~\ref{ch:equivalence}, with the covariant phase space, introduced in Ch.~\ref{ch:linearisation} and App.~\ref{app:CPS}.
Later, symmetries and QRFs can be dealt with through effective constraints and a gauge-fixing procedure. In Ch.~\ref{ch:equivalence} it was shown that, at least for ideal QRFs, this method is equivalent to the perspective-neutral approach.

The quantum effective action can provide a starting point for this route.
First of all, it is a classical action, in the sense that its variables are seen as classical (mean) fields -- a necessary input for the covariant phase space formulation. 
Second, even though the field is classical as a 1-point function, mimicking the `classical' variable from the canonical approach, it contains all quantum information in terms of loop contributions. 

Nevertheless, the quantum effective action is not enough. It is often employed only for the vacuum state and we want the other $n$-point functions to become dynamical variables as well, since these encode the higher-order moments which are independent and dynamical in the canonical formalism. 
Moreover, the partition function from a path integral over a single time interval from $t_0$ to $t_f$ does not in fact compute expectation values, it computes transition amplitudes which can be complex-valued, while we want real expectation values in the end. 
This led us to identify the three key properties (a-c) in Sect.~\ref{sect:introECQPS}.

We will address these points as follows:
\begin{enumerate}

\item[(a)] can be solved for by relying on the definition of the path integral as an evolution kernel and realising that the state information is encoded as boundary conditions on the path integral. This `restricted' path integral can then be recast as an unrestricted one where the wave functionals appear explicitly in its argument and lead to boundary contributions in the action. In fact, this is already necessary for the vacuum case and gives the necessary $i\eps$-prescription for the propagator of the vacuum \cite{Weinberg:1995mt,Woodard:2023vcw};

\item[(b)] Instead of using the quantum effective action, we can use the nPI effective action known from the non-equilibrium field theory literature \cite{PhysRevD.10.2428,Berges:2004pu,Berges:2004yj}. Just like the quantum effective action, which is 1PI, it encodes up to $n$-point functions as independent fields. The first ones who extended the 1PI case to the 2PI one, which includes the propagator as an independent field, were Cornwall, Jackiw, and Tomboulis in their seminal work \cite{PhysRevD.10.2428};

\item[(c)] The usual path integral formalism is an in-out formalism, which does not compute expectation values but rather transition amplitudes between an in-state at $t_i$ and an out-state at $t_f$ which are generally not equal. We will see that to define a genuine expectation value, one needs in fact two path integrals -- the Schwinger--Keldysh (SK) formalism \cite{Schwinger:1960qe,Keldysh1964,Vernon:1959vsj,CALDEIRA1983587}. One path integral is needed to evolve the ket while the other evolves the bra, this can be recast into a formalism in which the time integration is not over an interval but over a time contour $\mathcal{C}$ which starts at $t_0$, goes to a turning point $t_f$ and returns back to $t_0$. The time contour can be seen as a double copy of the single time interval, and to describe it mathematically one needs a doubling of the degrees of freedom. The actual physics can then be extracted by undoing the doubling. 
This is also important for point \textbf{(a)}, as state information now refers exclusively to the initial state at $t_0$ and can be accounted for by encoding it as an initial density matrix in the SK path integral. We thus have an in-in formalism.

\end{enumerate}

A remaining question, however, is what exactly the classical limit is of our formulation based on the SK path integral. Note that instead of a boundary value problem, we actually have an initial value problem. 
The time contour runs forwards from $t_0$ and eventually returns back to $t_0$ where the initial density matrix is inserted. The state information is thus encoded in quantities only defined at the initial time, and not at some final time. The usual Euler-Lagrange setup is not made for initial value problems, as it usually assumes that the variation on the initial and final point are fixed, and so is the covariant phase space also not built for initial value problems. 

With the final statement we really mean that when either the Euler--Lagrange framework or covariant phase space is applied to initial value problems, $\delta S = 0$ is not achieved by going on-shell of a fixed solution. The solution does not extremise the action. The variational principle is rather defined as extremisation up to quantities at the initial and final time, leading to the presymplectic potential in the covariant phase space. In the variational principle we will develop, we do genuinely get $\delta S = 0$ on-shell even though it is an initial value problem. Of course, there is nothing wrong with the Euler--Lagrange or covariant phase space formalism, at the end of the day they lead to the same equations of motion, regardless of whether you solve them as a boundary value or initial value problem. It is a matter about how to extremise the action.
 
It was first noticed by Galley in \cite{Galley:2012hx} and later expanded upon by Horowitz in \cite{Horowitz:2026pbz,Horowitz:2026forth} that to describe an initial value variational principle that leads to $\delta S=0$ on any solution, one indeed needs to double the set of degrees of freedom and in the end take the limit back to a single set. We will see that the boundary equations of motion will play a prominent role in our variational principle while the bulk equations of motion remain unchanged.

This doubling when going from a boundary value problem to an initial value problem can be intuitively understood in the following sense. In the usual covariant phase space, we obtain $\delta S = 0$ when we go on-shell and fix the initial and final position, i.e. we fix the boundary values. For an initial value problem, one would only annihilate the initial symplectic potential, and not the one at the final time. To make this equivalent to a boundary value problem, we need to have both boundary values to be the initial value -- we need to have a closed time path. Now, the `future' value of the position along the closed time path is also at the initial time, which was already fixed. To ensure determinism, we need a second condition such as fixing the initial velocities. 
Anyway, integrating along the closed time path means integrating once forward and once backward, and therefore we have a doubling of degrees of freedom along the time axis. 
For consistency, the equations of motion need to kill one degree of freedom, and it turns out this indeed happens as in \cite{Horowitz:2026pbz,Horowitz:2026forth}.

While we will formulate the bulk of what follows in terms of fields, a first example will be given for a generic mechanical system: a particle moving in some velocity-independent potential. We will perform the calculations for both the 1PI and 2PI effective actions using a Gaussian initial density matrix, compute the (pre)symplectic form and discuss how this indeed agrees with earlier findings by Jackiw and Kerman \cite{Jackiw:1979wf}, with generalisation by Bojowald et al. \cite{Berglund:2020har}. Especially the extraction of the canonical picture will be an important link to eventually define QRFs within this setup. 
We will explicitly show that when we apply our new tool, we recover the effective canonical quantum phase space results of \cite{Berglund:2020har}, thereby providing a working proof of principle for mechanical systems showing promise towards further generalisation to field theory, which should work qualitatively in a similar way.

There is a noteworthy technical challenge that we must overcome in relating our effective  covariant quantum phase space to the previously established canonical counterpart \cite{Berglund:2020har}. In the \emph{classical} covariant phase space one starts out with a presymplectic space. Quotienting by the degenerate directions of the presymplectic form then yields a phase space as a genuine symplectic manifold. In field theories, this is infinite-dimensional, while for mechanical systems it is finite-dimensional. By contrast, the effective canonical \emph{quantum} phase space, before semiclassical truncation, is an infinite-dimensional Poisson manifold even for mechanical systems as it encompasses all the infinite quantum moments as independent degrees of freedom besides the `classical' expectation values. In other words, the effective canonical quantum phase space is an entire foliation by symplectic leaves. We must thus accommodate this in our quantum variational principle and the effective covariant quantum phase space, which can therefore not start out from a presymplectic space when accommodating all states in contrast to its classical version. This holds true for both the field-theoretic and mechanical cases. 

In this work, we will only consider how to recover the semiclassically truncated effective canonical quantum phase space, where this will become more transparent, and we will restrict this part to mechanical systems, where this results in a finite-dimensional Poisson manifold (for field theory, the truncated theory would remain infinite-dimensional). In particular, truncating the canonical quantum phase space at second order in $\hbar$ yields a five-dimensional, and therefore odd-dimensional, Poisson manifold. Then, how do we recover this five-dimensional Poisson manifold from the covariant variational approach? We will show at the end that we will have to invoke a Casimir variable stemming from the uncertainty relation whose level sets give the sought-after symplectic foliation.

Furthermore, we will see that the resulting symplectic form coincides with a Berry curvature computation. This should not be surprising; recall that our variational principle is defined on a manifold of states, and varying over this manifold is achieved by varying over the parameters contained in the initial density matrix which are correlated with the initial conditions of the dynamical fields. Hence, there will be a connection between varying the state parameters and varying the dynamical fields at the initial time -- a link between the Berry curvature and the symplectic form. Indeed, similar considerations about the link between these two objects were considered in earlier papers in the context of holography and semiclassical gravity \cite{Belin:2018fxe,Kirklin:2019ror,Bhattacharya:2025cld}; however, in these works the Berry curvature of the boundary theory corresponded to the classical symplectic form in the bulk gravity theory.\footnote{That is, the leading order in $N$ of the boundary CFT is considered.} Here, by contrast, we do not consider holography and the Berry curvature will also encode quantum fluctuations.

Next steps would include an extension to scalar field theories and including symmetries. The latter are well-understood in both the canonical \emph{effective} story for mechanical systems and the covariant story for classical field theories.

Given the success of the classical covariant phase space for studying field theories subject to symmetries in a covariant manner, discussing (asymptotic) boundary structure and symmetries, etc.~\cite{Strominger2018,Compere2019,Ciambelli2022,Donnelly_2016},
the resulting tool should be a powerful way for studying the same subjects systematically in the semiclassical regime.

Let us give an overview of this chapter.

In \textbf{Sect.~\ref{sect:ECQPS}} we will study the case of Gaussian states generally and within the effective canonical quantum phase space picture by considering its second-order moments which a priori give rise to an odd-dimensional Poisson manifold.
We will discuss how a symplectic foliation is achieved. Afterwards, we will also compute the Berry connection and curvature associated to a coherent squeezed state, important for later.

An introduction to quantum effective actions, starting from the 1PI action and eventually reaching 2PI, is given in \textbf{Sect.~\ref{sect:effectiveActions}}. We will also review the background field method to compute the nPI effective action in terms of a loop expansion, and discuss how its self-consistent formulation is important for ensuring the propagators are physical.

We then expand on the effective action to include state information such that we can define an action principle over a manifold of states, and not just the vacuum, in \textbf{Sect.~\ref{sect:quantumState}}. Essentially, by going from a restricted path integral with boundary conditions to an unrestricted path integral with explicit insertions of the initial and final wave functions.

In \textbf{Sect.~\ref{sect:SK}} we explain how genuine expectation values are computed within the path integral formalism, requiring a time contour instead of a single interval, and doubling the degrees of freedom -- the SK formalism. An important limit will be the \textit{coincidence limit} in which the doubling is undone and the fields in the effective action become real-valued. The propagator including its equations of motion is discussed near the end.

Finally, in \textbf{Sect.~\ref{sect:variational}} we introduce a variational principle based on combining the SK formalism with initial state information inserted and the nPI effective formalism. This will then be applied to a mechanical system to derive the 1PI and 2PI (pre)symplectic form. We will see that there is a natural connection with the Berry curvature we had considered earlier, and that the effective canonical quantum phase space picture at semiclassical order can be retrieved from the 2PI result, proving consistency with \cite{Berglund:2020har}. This example highlights that we have a working proof of principle, ready for generalisation to more involved setups.

We gather some additional derivations throughout the sections in App.~\ref{app:covariant}, with an introduction to the covariant phase space left for App.~\ref{app:CPS}.

\section{The effective canonical quantum phase space and Gaussian states}
\label{sect:ECQPS}

This formalism has been introduced previously in Sect.~\ref{sect:effective}. We will often refer to 
objects which were defined then.

\subsection{Gaussian states}

In the end, we will apply our variational principle to the case of a Gaussian initial density matrix/state which is a generalisation of a coherent state. 
It is characterised by the density matrix \cite{RevModPhys.62.867}
\begin{equation}
    \label{eq:rhoGaussian}
    \mel{q_1}{\rho}{q_2} = \frac{1}{\sqrt{2\pi (\Delta q)^2}} \exp(-\frac{1}{2} \mqty(q_1 - q_0 & q_2 - q_0) \Sigma_0 \mqty(q_1 - q_0 \\ q_2 - q_0)  \\ 
    + ip_0 (q_1 - q_2) ),
\end{equation}
where 
\begin{equation}
     \Sigma_0 = \mqty(\frac{1+4U}{4(\Delta q)^2} - i \frac{\Delta(qp)}{(\Delta q)^2} & \frac{1-4U}{4(\Delta q)^2} \\ \frac{1-4U}{4(\Delta q)^2} & \frac{1+4U}{4(\Delta q)^2} + i \frac{\Delta(qp)}{(\Delta q)^2} ).
\end{equation}
which is derived in App.~\ref{app:gaussian}.
In this expression, we defined the quantity 
\begin{equation}
    \label{eq:U}
    U := (\Delta q)^2 (\Delta p)^2 - (\Delta(qp))^2 \geq \frac{1}{4},
\end{equation}
which is constrained according to the generalised uncertainty relation. It is an important quantity which can be used to distinguish pure coherent states from mixed states.
For instance, when the inequality is saturated $U = 1/4$, the off-diagonal terms vanish, implying that $\mel{q_1}{\rho_0}{q_2} = \braket{q_1}{\psi}\braket{\psi}{q_2}$, meaning that our state is a pure state. One can also see this by explicitly computing the purity
\begin{equation}
    \label{eq:purity}
    \Tr(\rho^2) = \frac{1}{2\sqrt{U}}.
\end{equation}
A Gaussian density matrix hence depends on the set of parameters 
\begin{equation}
    \lambda = (q_0, p_0, (\Delta q)^2, \Delta(qp), U) \equiv (q_0, p_0, (\Delta q)^2, \Delta(qp), (\Delta p)^2).
\end{equation}

\subsection{The second-order moments}
\label{sect:moments}

We noticed in the previous subsection that a general Gaussian density matrix is described by five parameters: the zero-order expectation values $q_0$ and $p_0$, together with the second-order moments $(\Delta q)^2$, $\Delta(qp)$, and $(\Delta p)^2$. 
Let us study the latter three more carefully.

Using their definitions in terms of the Weyl-ordered expectation values of $\hat{q}$ and $\hat{p}$ \eqref{eq:QuantumVariables}, together with the canonical commutation relation, we can find the three following Poisson brackets between them
\begin{equation}
    \label{eq:momentsBrackets}
    \begin{split}
    \acomm{(\Delta q)^2}{\Delta(qp)} &= 2 (\Delta q)^2, \\ \acomm{(\Delta q)^2}{(\Delta p)^2} = 4 \Delta (qp), &\qquad \acomm{\Delta(qp)}{(\Delta p)^2} = 2 (\Delta p)^2.
    \end{split}
\end{equation}
Note that this is a Poisson algebra with an odd number of degrees of freedom, so these relations cannot come from some symplectic geometry with a symplectic form as this requires an even number of dimensions.

To get a symplectic manifold, the usual approach is to find a function of the moments which has zero Poisson bracket with any of the moments, called the Casimir \cite{Weinstein1983,Silva1999}. Subsequently, the level sets of the Casimir foliate the Poisson manifold in a set of symplectic leaves, and on each leaf we can obtain a symplectic form. 
It turns out that for this symplectic algebra, which is the Sp(2) algebra, the Casimir is what we called $U$ \eqref{eq:U}, essentially the purity. On each level set of $U$, we can eliminate one moment, say $(\Delta p)^2$, by writing it in terms of the remaining moments and $U$, the latter being constant throughout the whole leaf. We thus have a foliation into two-dimensional leaves. The extremal leaf $U = 1/4$ is identified as the leaf of pure coherent states, saturating the uncertainty relation.

For this specific case, it was explained in \cite{Jackiw:1979wf,JalabertPastawski2001,Rammer2007,Berglund:2020har} how one can create a canonically conjugate pair through the symplectic reduction described above, by defining \cite{Berglund:2020har}
\begin{equation}
    (\Delta q)^2 = s^2, \qquad \Delta (qp) = s p_s, \qquad (\Delta p)^2 = p_s^2 + \frac{U}{s^2}.
\end{equation}
On a symplectic leaf, $s$ and $p_s$ define a conjugate pairing. The symplectic form associated to it is 
\begin{equation}
    \label{eq:MartinForm}
    \Omega_s = \delta p_s \delta s = \frac{1}{2(\Delta q)^2} \delta \Delta(qp) \delta (\Delta q)^2,
\end{equation}
which gives us the first of the Poisson brackets \eqref{eq:momentsBrackets}. We will later recover this from our new covariant variational principle using effective SK actions.

The moments are not only defined at the initial time, in fact, they can be defined for any time and come with their own set of equations of motion
which follow from $p = m\dot{q}$. 
Using the definition of the moments in terms of Weyl-ordered expectation values again \eqref{eq:QuantumVariables}, one finds
\begin{equation}
    \label{eq:eomVariance}
    \dv{t}(\Delta q)^2 = \frac{2}{m} \Delta(qp),
\end{equation}
and
\begin{equation}
       \dv{t} \Delta(qp) = \frac{1}{m} (\Delta p)^2 + \Delta(q \dot{p}), \qquad \dv{t} (\Delta p)^2 = 2\Delta(p \dot{p}).
\end{equation}
Note that a priori, one can keep taking time derivatives to create new brackets. Nonetheless, on-shell these relations close. For instance, for a quantum harmonic oscillator $\ddot{q} = -m\omega^2q$, such that
\begin{equation}
    \label{eq:eomMoments}
    \dv{t} \Delta(qp) \approx \frac{1}{m} (\Delta p)^2 - m \omega^2 (\Delta q)^2, \qquad \dv{t} (\Delta p)^2 \approx - 2 m \omega^2 \Delta(qp).
\end{equation}
In particular, one can prove that $U$ is conserved on-shell: $\dot{U} \approx 0$. This is just the statement that the purity remains constant under unitary time evolution.

This can also be applied to the Poisson brackets. One could start from one bracket, say the first one in \eqref{eq:momentsBrackets} and apply time derivatives to find an infinite tower of Poisson brackets. Even so, on-shell this tower reduces to a finite amount. Taking the example of the quantum harmonic oscillator again, one can use the equations of motion for the moments to find the two remaining brackets: 
\begin{align}
    \dv{t} \acomm{(\Delta q)^2}{\Delta(qp)} \approx \frac{1}{m}\acomm{(\Delta q)^2}{(\Delta p)^2} \approx \frac{4}{m} \Delta(qp),
\end{align}
and
\begin{equation}
    \begin{split}
    \acomm{\Delta(qp)}{(\Delta p)^2} &= \frac{1}{2}m \acomm{\dv{t} (\Delta q)^2}{(\Delta p)^2} \\
    &= \frac{1}{2} m \dv{t} \acomm{ (\Delta q)^2}{(\Delta p)^2} - \frac{1}{2} m \acomm{ (\Delta q)^2}{\dv{t} (\Delta p)^2} \\
    &\approx 2m \dv{t} \Delta(qp) - \frac{1}{2}m \acomm{(\Delta q)^2}{-2m\omega^2 \Delta(qp)}  \\
    &\approx 2m \left( \frac{1}{m} (\Delta p)^2 - m\omega^2 (\Delta q)^2 \right) + (m \omega)^2 2 (\Delta q)^2  
    \approx 2 (\Delta p)^2.
    \end{split}
\end{equation}

\subsection{Berry curvature}
\label{sect:berry}

We will see that for the variational principle we propose, we are required to vary with respect to the state parameters $\lambda$ in order to allow variations over the manifold of states. 
This is reminiscent of how the Berry connection \cite{Berry1984} and associated curvature is defined for a pure state, with the Uhlmann phase \cite{Uhlmann1986} the generalisation to mixed states, with applications to field theories in \cite{Belin:2018fxe,Kirklin:2019ror,Bhattacharya:2025cld}.

Let us start from a pure density matrix \eqref{eq:rhoGaussian} with $U = 1/4$, hence $\rho = \dyad{\Psi}$. Such states are called squeezed coherent states, and they can be represented as an operator acting on the ground state $\ket{\Omega}$ of the quantum harmonic oscillator 
\begin{equation}
   \label{eq:squeezedCoherent}
    \ket{\Psi} = N e^{-\frac{1}{2}i qp} e^{i(p \hat{q} - q \hat{p})} e^{-\frac{1}{2}\hat{q}\alpha \hat{q}} \ket{\Omega}, \qquad N = (2\pi G)^{-1/4}.
\end{equation}
in which $N$ is necessary for normalisation, and 
\begin{equation}
    \alpha = \frac{1}{2G} - 2 i \Pi.
\end{equation}
The four parameters characterising the state $\lambda=(q,p,G,\Pi)$ are generally time dependent. 

For comparison later, we also write down its position-basis wave function worked out in App.~\ref{app:squeezedPosition}
\begin{equation}
    \Psi(q') = N'e^{-\frac{1}{2}(\alpha + m \omega)(q'-q)^2 + i p (q' - q)}.
    \label{eq:berryWavefunc}
\end{equation}
for which $N'$ is some different normalisation constant.

Let us now compute the Berry connection for the coherent part
\begin{align}
    \label{eq:berryConnection}
    a &:= i \braket{\Psi(\lambda)}{\delta \Psi(\lambda)} = a_\text{coh} + a_\text{squ} +i \delta \ln N.
\end{align}
The first term is the Berry connection of a regular coherent state, that is, without the squeezing encoded in $\alpha$.
Note that we are varying with respect to the argument of an exponential operator, so we need to make use of Duhamel's formula \cite{Duhamel1856,Schur1891}
\begin{equation}
    \delta e^{f(\hat{a})} = \int_0^1 \dd{s} e^{(1-s) f(\hat{a})} \delta f(\hat{a}) e^{sf(\hat{a})},
\end{equation}
which in our case becomes 
\begin{equation}
    \begin{split}
        e^{-i(p \hat{q} - q \hat{p})}\delta e^{i(p \hat{q} - q \hat{p})} &= i\int_0^1 \dd{s} e^{ -is(p \hat{q} - q \hat{p})} (\hat{q} \delta p - \hat{p} \delta q) e^{is(p \hat{q} - q \hat{p})} \\
        &= i \int_{0}^1 \dd{s} ((\hat{q} + s q)\delta p - (\hat{p} + s p) \delta q) \\ &
        = i (\hat{q} \delta p - \hat{p} \delta q) + \frac{1}{2} i(q \delta p - p \delta q). 
    \end{split}
\end{equation}
This yields the Berry connection
\begin{equation}
    a_\text{coh} = i\expval{i(\hat{q} \delta p - \hat{p} \delta q) + \frac{1}{2} i(q \delta p - p \delta q)}{\Omega} + \frac{1}{2}\delta (qp) =  p \delta q .
\end{equation}
The variation of the squeezing parameters in $\alpha$, for which Duhamel's formula is trivial, leads to 
\begin{equation}
\begin{split}
    a_\text{squ} &= - \frac{i}{2} \delta  \alpha N \mel{\Psi}{ e^{-\frac{1}{2}i qp} \exp(i(p \hat{q} - q \hat{p})) \hat{q}^2 \exp(-\frac{1}{2}\hat{q}\alpha \hat{q})}{\Omega}  \\
    &= - \frac{i}{2} \delta \alpha \expval{(\hat{q} - q)^2}{\Psi}  \\
    &= - \frac{i}{2} \delta \alpha G =  \frac{i}{4} \delta \ln G - G \delta \Pi.
\end{split}
\end{equation}
Finally, the variation of $N$ yields 
\begin{equation}
    i \delta \ln N = -\frac{i}{4} \delta \ln G.
\end{equation}
Putting the results together, the Berry curvature is easily read off as 
\begin{equation}
    \label{eq:berryCurv}
    \delta a =  \delta p \delta q + \delta \Pi \delta G.
\end{equation}
The second term is consistent with \eqref{eq:MartinForm} when one identifies 
\begin{equation}
    \label{eq:JackiwForm}
    G = (\Delta q)^2, \qquad \Pi = \frac{\Delta(qp)}{2(\Delta q)^2}.
\end{equation}

A similar state $\ket{\psi_\pm,t}$ to \eqref{eq:squeezedCoherent} but parametrised in terms of \eqref{eq:rhoGaussian} with $U=1/4$ was used in Jackiw--Kerman's proposal based on Dirac's variational principle for quantum mechanics \cite{Dirac1930} using the action 
\begin{equation}
    \Gamma = \int_\mathbb{R} \dd{t} \mel{\psi_-,t}{i \hbar \partial_t - \hat{H}}{\psi_+,t},
\end{equation}
the same outcome of $\Pi$ being conjugate to $G$ was also found \cite{Jackiw:1979wf}. 
In particular, with $\lambda \equiv \lambda(t)$ the first term is akin to the Berry connection \eqref{eq:berryConnection}.

Later, we will see that there is a connection between the Berry curvature and the symplectic form. This is the reason why we added an extra phase factor in \eqref{eq:squeezedCoherent} which changes the Berry connection by a $\delta-$exact piece. This is an ambiguity left in the definition of the Berry connection which does not affect the Berry curvature, it is commonly called a $\rm{U}(1)$ gauge freedom, in analogy to Maxwell theory. This ambiguity reflects that a state is defined up to an arbitrary phase factor. So, 
\begin{equation}
    \ket{\Psi} \to e^{-i \zeta qp} \ket{\Psi},
\end{equation}
with $\zeta \in \mathbb{R}$, this induces the shift 
\begin{equation}
    \label{eq:BerryAmbigu}
    a \to a + \zeta \delta(qp), \qquad \delta a \to \delta a.
\end{equation}
If one had chosen $\zeta = -1/2$ to get rid of the overall phase factor in \eqref{eq:squeezedCoherent}, the resulting symplectic potential is its symmetric variant
\begin{equation}
    \theta' = \frac{1}{2}(p \delta q - q \delta p).
\end{equation}

\section{Quantum effective actions}
\label{sect:effectiveActions}

In light of the exposition of the effective canonical formalism, we would like to combine it with the covariant phase space approach in an attempt to create a toolkit which allows a systematic extension into the semiclassical regime of 
concepts like symmetries and subregions in generally covariant theories. We also believe it provides us with a way of treating QRFs in field theories.

First efforts to extend the effective canonical formalism to field theories were considered by Bojowald et al.~\cite{Bojowald:2014fca, Berglund:2020har}. Of course, that description remains canonical without manifest Lorentz covariance. 
Since that formalism is essentially a Hamiltonian system on a Poisson manifold, one could first try to restrict to a symplectic leaf and invert the Legendre transformation to obtain a Lagrangian description. However, this is not possible in general, certainly not in the presence of gauge symmetries \cite{10.1143/PTPS.110.321, Forger:2003jm, Khavkine:2014kya}. Besides, it remains ambiguous as to which pairs of moment variables we should consider to be canonical,
especially since there are also moments which mix the positions and the momenta. 

In the Lagrangian formalism, where we consider an action on field space, there are no independent momentum variables; the fields and their moments are the only variables we have and specify a QFT completely. Since every moment can be written as a combination of $n$-point correlation functions, we are essentially looking for a variational principle where these $n$-point correlation functions are our independent variables. 
An action that describes this setup is the n-particle irreducible (nPI) effective action 
\cite{1964JMP.....5...31D, Dahmen1967VariationalFO, Norton:1974bm, Kleinert:1982ki, Vasiliev1998, Calzetta:1999xh, Berges:2004pu, Berges:2004yj}, a generalisation of the 1PI effective action \cite{Heisenberg:1936nmg, Schwinger:1951ex} and mostly considered in non-equilibrium QFTs on a Minkowski background. Besides this requirement, we also need this action to be state-dependent as we want to define it on a suitable space of states viewed as linear functionals, just 
as in the canonical approach. This will force us to reconsider the overall premise of the path integral and use Weinberg's formulation to include the wave functionals describing the state. As an example, 
in Sect.~\ref{sect:variational} we will apply our formalism to Gaussian states, incl.~coherent states, of the quantum harmonic oscillator in this approach as it was argued in \cite{EffectiveEq1} that the pullback of the symplectic form to the manifold of coherent states should lead to quantum corrections.

It is clear that we are looking for a variational formalism of QFTs.\footnote{The formulation of action principles in quantum mechanics goes back to Dirac's work \cite{Dirac1930}. For a review, see \cite{Milton:2015lna}.}
Already at the quantum mechanical level starting from the quantum Hamiltonian $H_Q := \expval*{H(\hat{y}_i)}$,\footnote{Which defines evolution of the classical and quantum variables in the canonical quantum phase space if the initial Hamiltonian is not a constraint.} there are two natural questions we may pose:
\begin{enumerate}
    \item Given this Hamiltonian, is there an associated `quantum Lagrangian' which would give the quantum Hamiltonian after performing a Legendre transformation?
    \item What are the independent field variables in the covariant picture?
\end{enumerate}

It is not in general true that any Hamiltonian theory can be straightforwardly related to a theory with a corresponding Lagrangian \cite{10.1143/PTPS.110.321, Forger:2003jm, Khavkine:2014kya}. 
Especially in the presence of gauge symmetries, the Legendre transformation from Lagrangian to Hamiltonian formulation is not invertible because 
the Jacobi operator $iD^{-1}$ is not invertible 
\begin{equation}
    iD^{-1}(x,y) := \frac{\delta^2 S[\phi]}{\delta \phi(x) \delta \phi(y)}.
\end{equation} 
If this were possible then this requires an even amount of field variables on both sides stemming from the fact that they are functionals 
on the tangent and cotangent bundle of the same dimension respectively. The difference would then be that the action using this Lagrangian considers field histories whilst 
the Hamiltonian considers Cauchy data. Nevertheless, one could contemplate using the resulting Lagrangian in an action principle on the space of field histories. 
This should lead to a Poisson manifold after symplectic reduction with a single symplectic leaf.
However, the canonical effective phase space is a Poisson manifold with degenerate Poisson structure and already at semiclassical order
two ($\hbar$) its dimension is odd because of the mixed moments. For instance, having one classical pair leads to three quantum variables, its moments, making a total of five. At best we could consider inverting the Legendre transformation on 
its symplectic leaves. These symplectic leaves would be the level sets of a Casimir function representing the degenerate variable. This was performed, at least locally, in \cite{Berglund:2020har} 
where they argued its existence due to Weinstein's splitting theorem \cite{Weinstein1983} and Lie's normal form theorem \cite{Silva1999}, as explained in Sect.~\ref{sect:moments}. 
This suggests that the relation between the sought-after covariant quantum phase space and the canonical quantum phase space is not an obvious one.

Regarding the second question, in the covariant formalism we do not work with canonically conjugate variables, we only work with the $\hat{q}(t)$'s or more generally with fields $\hat{\phi}(x)$ in field theories, i.e. we work with their histories. 
Hence, we only have access to the \\ $\expval*{...(\hat{\phi}_i - \expval*{\hat{\phi}_i})^{m_i}...}$ 
subset of variables unless we include time derivatives like $\dot{\hat{\phi}}$, but these are not independent when considering an action principle on field space. From this point of view, we can only consider all the $n$-point correlation 
functions $\expval*{\hat{\phi}_1^{m_1}... \hat{\phi}_n^{m_n}}$ with which we can build the moments. Whether they vanish or not is determined by the state in which we are taking the expectation value. For instance, for the vacuum state this set is finite since they have to 
obey the symmetries of the original Lagrangian. Besides, the quantum variables in the canonical formalism have a clear $\hbar$-hierarchy when evaluated on a certain subclass of states.
It is not immediately obvious that something similar will happen in the covariant picture.

Following the philosophy of the semiclassical effective formalism, we are looking for a variational principle which governs the dynamics of the 
expectation values of the fields and their moments. We want such a description to be state dependent in the same way as the classical action, i.e.~we can solve the equations of motion and obtain a 
space of solutions in which the states differ by imposing different initial value and boundary conditions. 

As a first step in this direction, we consider the quantum or 1PI effective action which is an action in terms of the expectation values $\expval*{\hat{\phi}_i(x_i)}$, which would be our classical variables.
It goes back all the way to Heisenberg, Euler and Schwinger \cite{Heisenberg:1936nmg, Schwinger:1951ex} 
with its interpretation as a variational principle for quantum mechanics in \cite{Jackiw:1979wf, 10.1143/ptp/92.4.863}. As an effective action, it fully encodes the quantum theory in its tree-level diagrams only
where each building block is the fully summed Dyson series one. 1PI here means `1-particle irreducible' as it generates the diagrams which cannot be disconnected in two pieces by cutting one internal propagator. 
It is of the same kind in \cite{2017MPLA...3250100A} where they used it to define a Peierls bracket and gave it a geometric interpretation in terms of a symplectic form 
and a Poisson bivector. 

Although the 1PI effective action is in principle enough to extract all information, in spirit of the effective formalism we want to include the moments as independent field variables as well -- the quantum variables. For this purpose we want to include all higher-order correlation functions $\expval*{\phihat_1^{m_1}(x_1)... \phihat_n^{m_n}(x_n)}$ since they encode all fluctuations in a covariant manner. 
So, the variational principle would lead to a (possibly) coupled set of differential equations governing the dynamics of these correlation functions. Adding the 2-point function as a field variable has first been realised by Jackiw et al.~\cite{PhysRevD.10.2428}, leading to the
2PI effective action. In the last decades, this has been refined to the nPI effective action which includes 
all correlation functions up to order $n$ as a way of analysing non-equilibrium QFTs \cite{1964JMP.....5...31D, Dahmen1967VariationalFO, Norton:1974bm, Kleinert:1982ki, Vasiliev1998, Calzetta:1999xh, Berges:2004pu, Berges:2004yj}.

\subsection{The 1PI effective action}
\label{sect:1PI}

An \textit{effective action} $\Gamma[\phi]$ is a functional of fields constructed in a way such that it gives the same Green functions and $S$-matrix elements as those of the full theory dictated by $S[\phi]$ 
\cite{Peskin:1995ev, Weinberg:1996kr, 10.1093/acprof:oso/9780198509233.001.0001, Srednicki:2007qs, Schwartz:2014sze, Scrucca}.\footnote{We will restrict our discussion to having one field only.} 
Formally, one can write down an effective Lagrangian as 
$\Gamma[\phi] = \int \dd[4]{x} \mathcal{L}_\text{eff}[\phi]$ but which often turns out to be non-local and non-renormalisable. Of course, the reverse of the effective action would then be the UV completion $S[\phi]$ where the fields are local. Fields present in $S[\phi]$ but absent in $\Gamma[\phi]$ are said to be `integrated out', a nomenclature stemming from the path integral.

There are various methods of integrating out fields such as matching and the Schwinger proper time method \cite{Schwartz:2014sze}. However, here we will focus on one particular method which stems from integrating out all the fields: the \textit{1PI effective action}. 
A powerful result is that this action represents the full content of the quantum theory in terms of only `classical'/tree-level diagrams because all building blocks of the diagram represent the fully dressed ones -- the completely summed Dyson series. 
This includes the 1-point function $\expval*{\phihat}$, and therefore the 1PI effective action determines its dynamics.

To get the 1PI action from the original action, we add a current to the partition function $Z[J]$ and define the free energy $W[J]$\footnote{In this expression $S[\phi]$ can already represent a classical effective action containing ghost fields when gauge symmetries are present.}
\begin{equation}
    Z[J] = \int \mathcal{D}\phi~e^{iS[\phi] + i\int \dd[4]{x} J(x)\phi(x)} = e^{i W[J]} .
    \label{eq:genFunc}
\end{equation}
Just as $Z[J]$ is the generator of $n$-point correlation functions, $W[J]$ is the generator of all connected correlation functions/Feynman diagrams.
From this quantity, we find the 1PI effective action $\Gamma[\varphi]$ as the Legendre transform of $W[J]$ via 
\begin{equation}
    \Gamma[\varphi] = W[J_\varphi] - \int \dd[4]{x} J_\varphi(x) \varphi(x), \quad \fdv{W[J]}{J(x)} \eval{}_{J = J_\varphi} =: \varphi(x),
    \label{eq:LegendreRelation}
\end{equation}
where $J_\varphi$ is an implicit functional of $\varphi$ by inverting the right equation.\footnote{The similarity with the canonical case is apparent: $\pi$ satisfies a similar relation to $\dot{x}$ in $H[x,\pi] = L[x,\dot{x}_\pi] - \dot{x}_\pi \pi $.}
Of course, we also have the conjugate relation
\begin{equation}
    W[J] = \Gamma[\varphi_J] + \int \dd[4]{x} J(x) \varphi_J(x), \quad \fdv{\Gamma[\varphi]}{\varphi} \eval{}_{\varphi = \varphi_J} = - J.
    \label{eq:conjugateLegendre}
\end{equation}
Since $W[J]$ generates connected correlation functions, it follows from the Legendre transform that 
\begin{equation}
    \varphi_J(x) := \expval*{\phihat(x)}{\Omega(J)},
\end{equation}
which is the expectation value of $\phihat$ in the presence of a current on top of the vacuum $\ket{\Omega(J)}$, when the latter is interpreted as a valid physical state. Then given a $\phi_c$, the current $J_{\phi_c}$ is precisely 
the current in whose presence $\expval*{\phihat} = \phi_c$. Clearly, by setting $J = 0$ in (\ref{eq:conjugateLegendre}) we see that the vacuum expectation 
value $\varphi_0 = \expval*{\phihat}{\Omega}$ extremises the action and therefore solves the equation of motion stemming from $\Gamma[\varphi]$. The action is thus minimised  
by the expectation value of $\phi$ in the true vacuum of the theory. Away from the minimum, $\Gamma[\varphi]$ represents how the expectation value shifts in the presence 
of a non-zero current. Therefore, we have obtained an action which describes the dynamics of the 1-point function $\varphi(x)$. This is in line with the spirit of the effective 
canonical quantum phase space approach.\footnote{An important caveat: these are not true expectation values but rather transition amplitudes, as we will explain in Sect.~\ref{sect:SK}.}

Another way to interpret the source term is to see $J$ as a Lagrange multiplier enforcing the condition $\expval*{\phihat} = \varphi$ as explained in \cite{Jackiw:1979wf,Calzetta:2008iqa}. 
In the Jackiw--Kerman paper \cite{Jackiw:1979wf}, it was explained that through this picture, the quantum effective action is equivalent to Dirac's older quantum variational principle proposal for quantum mechanics \cite{Dirac1930}.

The 1PI effective action describes the full content of the quantum theory in terms of the tree-level diagrams only. For instance, the propagator is given by 
\begin{equation}
    \expval*{\phihat(x)\phihat(y)} =  \left[ \frac{\delta^2}{\delta \varphi(x_1) \delta \varphi(x_2)} \Gamma[\varphi] \right]^{-1} \eval{}_{\varphi = \varphi_0}
    =  \int \frac{\dd[4]{k}}{(2\pi)^4} \frac{e^{- i k \cdot (x-y)}}{k^2 + m^2 - \Sigma(k^2)}
    \label{eq:fullProp}
\end{equation}
with $\Sigma(k^2)$ representing all self-energy corrections. The inverse in the second quantity can be interpreted as stemming from the summation of the geometric series as the sum over all diagrams with two external legs 
and all possible ways of self-energy insertions\footnote{Technically, the drawn Feynman diagrams require an extra field to describe the wiggly lines.} 
\begin{equation}
    \expval*{\phihat(x)\phihat(y)} = 
    \begin{tikzpicture}[baseline=-0.5ex, scale=1.5]
        \begin{feynman}
            \vertex (v) at (0,0);
            \vertex (s) at (1.5,0);
            \diagram* {
            (v) -- [plain, fermion] (s)
            };
        \end{feynman}
    \end{tikzpicture}
    +
    \begin{tikzpicture}[baseline=-0.5ex, scale=1.5]
        \begin{feynman}
            \vertex (v) at (0,0);
            \vertex (s) at (2,0);
            \vertex (t) at (.5,0);
            \vertex (r) at (1.5,0);
            \diagram* {
            (v) -- [fermion] (s),
            (t) -- [photon, half left] (r)
            };
        \end{feynman}
    \end{tikzpicture}
    +
    \begin{tikzpicture}[baseline=-0.5ex, scale=1.5]
        \begin{feynman}
            \vertex (v) at (0,0);
            \vertex (s) at (2.5,0);
            \vertex (t) at (.5,0);
            \vertex (r) at (1.5,0);
            \vertex (t') at (1.0,0);
            \vertex (r') at (2.0,0);
            \diagram* {
            (v) -- [fermion] (s),
            (t) -- [photon, half left] (r),
            (t') -- [photon, half right] (r')
            };
        \end{feynman}
    \end{tikzpicture}
    + ...
\end{equation}
Similarly, the vertex functions generated by $\Gamma[\varphi]$ are also their fully dressed versions.

Let us show that the tree-level diagrams are indeed sufficient. For that purpose, we isolate the leading-order contributions in the limit $\hbar \to 0$. We restore units of $\hbar$ by writing $\exp(i \hbar^{-1} S[\phi])$ in the path integral (\ref{eq:genFunc}), 
then each propagator and loop comes with a factor of $\hbar$, whilst external states/sources and vertices come with $\hbar^{-1}$. 
The overall power of $\hbar$ associated to a Feynman diagram is simply $P-E-V$ with $P$ the number of propagators, $E$ the number of sources, and $V$ the number of vertices. By Euler's formula 
$P - E - V = L - 1$ with $L$ the number of closed loops. Thus, tree-level diagrams come with $\hbar^{-1}$ ($L = 0)$ and loop diagrams with $\hbar^{\geq 0}$. Disconnected diagrams generally do not follow this rule. 
Nevertheless, we can express the connected generating functional in a power series 
\begin{equation}
    W[J] = \sum_{L = 0}^{+\infty} \hbar^{L - 1} W_L[J],
    \label{eq:powerCounting}
\end{equation}
and the tree diagrams stem from taking the limit $\hbar \to 0$ since the dominant term will be the one without loops $L=0$.
A similar reasoning applies when we take the functional form of $\Gamma[\varphi]$ to be our action of the full quantum theory with $\varphi \to \phi$ to obtain $W_\Gamma[J]$. Then
\begin{equation}
    W_{\Gamma, 0}[J] = \lim_{\hbar \to 0} (-i\hbar) \ln \left[ \int \mathcal{D} \phi~e^{\frac{i}{\hbar} \left(\Gamma[\phi] + \int \dd[4]{x} J \phi \right)} \right].
\end{equation}
Taking the limit extracts the tree-level diagrams generated by $\Gamma[\phi]$ only and moreover forces the fields to satisfy their equation of motion. The path integral then results in $\phi \to \varphi_J$ given 
by condition (\ref{eq:conjugateLegendre}). So, extracting the tree-level diagrams is equivalent with performing the Legendre transformation.

Some extra considerations such as the case of free theories and its non-locality and non-renormalisability are discussed in the App.~\ref{app:free} and \ref{app:nonlocal} respectively.

\subsection{The background field method}
\label{sect:background}

In the computation of $\Gamma[\varphi]$ we have not yet included quantum fluctuations. This will be discussed now by making use of the \textit{background field method} \cite{Schwartz:2014sze, Scrucca}. 
This will be the main technique used to compute the nPI effective action later on.

In the background field method, we start from $S[\phi]$ and make the shift $\phi(x) \to \varphi(x) + \eta(x)$ where $\varphi(x)$ is a non-dynamical background field 
that satisfies the classical equation of motion. With non-dynamical we mean that it does not show up in the path integral measure and thus factors out. Hence, $S[\varphi]$ can be ignored and we can decompose
\begin{equation}
    S[\phi] \to S[\varphi + \eta] = S[\varphi] + S[\eta;\varphi].
\end{equation}
The idea is that the relevant action is $S[\eta;\varphi]$ with new interaction vertices for the fluctuation field $\eta(x)$ having $\varphi$-dependent 
coupling strengths, this is the meaning of the notation $S[\eta;\varphi]$. The effective action is then designed in such a way that it reproduces the 1PI graphs with the external $\eta$ fields. 
This method is essentially equivalent to performing a loop expansion which will now be generated by the self-interaction vertices associated to $\eta(x)$.

For the 1-loop correction, we now perform an expansion in $\phi$ around $\varphi$ up to second order
\begin{equation}
    \label{eq:backgroundField}
    \begin{split}
    \int \dd[4]{x} (\mathcal{L}[\phi] + J(x) \phi(x)) =
    &\int \dd[4]{x} (\mathcal{L}[\varphi] + J(x) \varphi(x)) \\
    &+
    \int \dd[4]{x} \left( \fdv{S[\phi]}{\phi(x)} \eval{}_{\phi = \varphi} + J(x) \right) \eta(x) \\
    &+ \frac{1}{2} \int \dd[4]{x} \dd[4]{y} \eta(x) \frac{\delta^2 S[\phi]}{\delta \phi(x) \delta \phi(y)} \eval{}_{\phi = \varphi} \eta(y) + ...
    \end{split}
\end{equation}
The linear term vanishes, courtesy of $\varphi$ obeying the classical equation of motion with source. The higher-order terms will contain the self-interaction vertices in $\eta(x)$. We hence obtain the path integral 
\begin{equation}
    \begin{split}
    Z[J] &= e^{i(S[\varphi] + \int \dd[4]{x} J(x) \varphi(x))} \\ 
    &\quad \int \mathcal{D}\eta(x) \exp(i \frac{1}{2} 
    \int \dd[4]{x} \dd[4]{y} \eta(x) \frac{\delta^2 S}{\delta \phi^2}[\varphi](x,y) \eta(y) + \text{vertices}).
    \end{split}
\end{equation}
Let us ignore the the self-interaction terms such that the path integral is purely Gaussian in $\eta(x)$. Let us denote the propagator for $\eta(x)$ by 
\begin{equation}
    iG_0(x,y;\varphi) = \left(\frac{\delta^2 S[\phi]}{\delta \phi(x) \phi(y)} \right)^{-1} \eval_{\phi = \varphi}
\end{equation}
which in general will depend on the background field $\varphi$. The Gaussian integral can now be performed via the general formula in $d$ dimensions
\begin{equation}
    \label{eq:GaussianPI}
    \int \mathcal{D}\eta(x)~e^{-\frac{1}{2}i \eta A \eta + iB \eta} = (-2\pi i)^{d/2} (\det A)^{-1/2} \exp(\frac{1}{2}i B^\dagger A^{-1}B).
\end{equation}
and yields 
\begin{equation}
    (\det G_0^{-1}(x,y;\varphi))^{\mp 1/2} = \exp( \mp \frac{1}{2}  \Tr \ln G_0^{-1}(x,y;\varphi)  ),
\end{equation}
where the power of the determinant depends on whether we are dealing with bosons or fermions, respectively. This term is equivalent to the resummation of all 1-loop vacuum bubbles with an arbitrary amount of external fields attached. Combining this with our previous result, we find 
\begin{equation}
    W[J] = S[\varphi] + \int \dd[4]{x} J(x) \varphi(x) 
    \pm \frac{1}{2} i \Tr \ln G_0^{-1}(x,y;\varphi)  .
\end{equation}
Finally, after performing the Legendre transform, we are left with the 1-loop effective action
\begin{equation}
    \Gamma^{\text{1-loop}}[\varphi] = S[\varphi] \pm \frac{1}{2} i \Tr \ln G_0^{-1}(x,y;\varphi) .
\end{equation}

In general, the effective action of the $n$-loop is denoted by  
\begin{equation}
    \Gamma^{\text{$n$-loop}}[\varphi] = S[\varphi] \pm \frac{1}{2} i \Tr \ln G_0^{-1}(x,y;\varphi) + \Gamma^n[\varphi].
\end{equation}
In this expression, $\Gamma^n[\varphi]$ represents all vacuum bubbles, starting from the 2-loop ones, that contribute to the path integral. These bubbles can be shown to exponentiate and appear additively in the effective action. The Feynman rules for these diagrams stem from the shifted action
\begin{equation}
    \label{eq:shiftedAction}
    S[\varphi + \eta] - S'[\varphi] \eta.
\end{equation}
The subtraction removes all tadpoles in $\eta$ since such terms can never contribute to Feynman diagrams that are 1PI. More rigorously, we would need to add counterterms $\Delta S$ and $\Delta J$ to the original action and to the current. These counterterms in the current can be chosen in such a way that $\expval{\eta(x)}_{J + \Delta J} = 0$  and 
$\varphi(x) = \expval{\phi(x)}_{J + \Delta J}$ as we would expect.

\subsection{The 2PI effective action}

We have seen that the 1PI effective action gives the dynamics for the 1-point function $\varphi := \expval{\phi}$ . The goal of the nPI effective action is to include all 
$n$-point correlation functions as independent field variables in a similar way, namely by adding an associated current and then performing the Legendre transformation w.r.t.~that current. 
This is similar to how the moments in the canonical effective phase space constitutes independent degrees of freedom. Nevertheless, let us start with the 2PI effective action pioneered in \cite{PhysRevD.10.2428}.

We want to construct a 2PI effective action $\Gamma[\varphi, G]$ where $\varphi$ represents 
a possible 1-point function of $\phihat$ and $G$ represents a possible 2-point function $\expval*{\mathcal{T} (\hat{\phi}(x) \hat{\phi}(y))}$ with $\mathcal{T}$ the time ordering. 
To construct the 2PI effective action, we add a bilocal source term $R(x,y)$ to the generating functional (\ref{eq:genFunc})
\begin{equation}
    Z[J,R] = \int \mathcal{D}\phi~e^{iS[\phi] + i\int \dd[4]{x} J(x)\phi(x) +  \frac{1}{2} i \int \dd[4]{x} \dd[4]{y} \phi(x) R(x,y) \phi(y)} = e^{i W[J,R]} ,
    \label{eq:2PIFunc}
\end{equation}
We split up the action in a freely propagating part $iD^{-1}_0(x-y)$ and an interacting one\footnote{Note that this form of the action is obtained through integrating by parts and omitting the boundary terms. This does in fact change the symplectic structure, as we will comment on later.}
\begin{equation}
    S[\phi] = \frac{1}{2}\int \dd[4]{x} \dd[4]{y} \phi(x) i D_0^{-1}(x-y) \phi(y) + S_\text{int} .
\end{equation}
stemming from splitting the full propagator as
\begin{equation}
    iD^{-1}(x,y;\phi) := \frac{\delta^2 S[\phi]}{\delta \phi(x) \phi(y)} = iD^{-1}_0(x - y) + \frac{\delta^2 S_\text{int}[\phi]}{\delta \phi(x) \phi(y)}.
    \label{eq:interactProp}
\end{equation}
Similarly to the 1PI effective action, we can perform a double Legendre transform to get the 2PI effective action $\Gamma[\varphi,G]$. First, define
\begin{equation}
    \label{eq:2PILegendre}
    \fdv{W[J,R]}{J(x)} = \varphi(x), \qquad \fdv{W[J,R]}{R(x,y)} = \frac{1}{2} (\varphi(x) \varphi(y) + G(x,y)) ,
\end{equation}
such that
\begin{equation}
    \label{eq:2PIfromW}
    \begin{split}
        \Gamma[\varphi, G] &:= W[J,R] - \int \dd[4]{x} J(x) \varphi(x) \\
        &\hspace{10pt} - \frac{1}{2} \int \dd[4]{x} \dd[4]{y} \varphi(x) R(x,y) \varphi(y) - \frac{1}{2} \int \dd[4]{x} \dd[4]{y} G(x,y) R(x,y).
    \end{split}
\end{equation}
Note that from the second Legendre transformation we obtain the interpretation of $G(x,y)$ as the connected 2-point function in presence of the currents $J, R$ 
\begin{equation}
    G(x,y) = \expval*{\mathcal{T}(\hat{\phi}(x) \hat{\phi}(y))} - \varphi(x) \varphi(y).
\end{equation}
Just as $\Gamma[\varphi]$ generates 1PI Feynman diagrams, $\Gamma[\varphi, G]$ generates 2PI Feynman diagrams. These diagrams differ from the 1PI case in the sense 
that we cannot split the diagram in two self-energy pieces when cutting two internal lines.\footnote{For nPI diagrams this would be the same definition but with cutting n internal lines.}

Physical solutions require vanishing sources, so one finds the stationarity conditions from
\begin{equation}
    \fdv{\Gamma[\varphi,G]}{\varphi(x)} = -J(x) - \int \dd[4]{y} R(x,y) \varphi(y) = 0 , \quad \fdv{\Gamma[\varphi,G]}{G(x,y)} = - \frac{1}{2} R(x,y)= 0,
    \label{eq:stationarity}
\end{equation}
after setting $J = 0 = R$, telling us again that the 1-point and 2-point function in the vacuum minimise the action. 

The 1PI effective action can be obtained from the 2PI one by setting $R = 0$, which is equivalent to the second stationarity condition. This would be the same as 
ignoring the second Legendre transform since there would be no bilocal source anymore. So, if the solution of that condition is $G_\text{cl}(x,y)$ one finds that 
\begin{equation}
    \fdv{\Gamma[\varphi,G]}{G(x,y)} \eval_{G = G_\text{cl}} = 0 \quad \Rightarrow \quad \Gamma[\varphi, G_\text{cl}] = \Gamma[\varphi],
    \label{eq:1PIReduction}
\end{equation}
where $\Gamma[\varphi]$ is the 1PI effective action.
A similar result will hold for the nPI case and plays a role in the $\hbar$-hierarchy. 

By performing a loop expansion by using the background field method just as for the 1PI effective action, one finds the following intermediate expression
\begin{equation}
    \label{eq:intermed}
    \Gamma^{\text{$n$-loop}}[\varphi, G] = S[\varphi] + \frac{1}{2}i \Tr \ln(D^{-1}(\varphi) - i R) - \frac{1}{2} \Tr(GR) + \Gamma_n[\varphi,G].
\end{equation}
To satisfy the second stationarity condition \eqref{eq:stationarity} to linear order, we use the substitution \cite{Berges:2004yj} 
\begin{equation}
    \label{eq:substitution}
    G^{-1} = D^{-1} - i R,
\end{equation}
which when plugged into \eqref{eq:intermed} yields the final expression
\begin{equation}
    \label{eq:2PI}
    \begin{split}
    \Gamma^{\text{$n$-loop}}[\varphi, G] &= S[\varphi] + \frac{1}{2} i \hbar \Tr \ln G^{-1} + \frac{1}{2} i \hbar \Tr D^{-1}(\varphi) G + \Gamma_n[\varphi, G] + \text{cst.} \\
    &= S[\varphi] + \frac{1}{2} i \hbar \Tr \ln G^{-1} + \frac{1}{2} i \hbar \Tr D^{-1}(\varphi) G + \Gamma_n[\varphi,G] - \frac{1}{2} i \hbar \Tr \mathds{1},
    \end{split}
\end{equation}
in which the constant is determined by the 1PI reduction requirement (\ref{eq:1PIReduction}). The $\Tr$ should be read as a functional trace in the sense of a combination of 
an integral over the spacetime points and a summation over any additional field indices. Analogously $\Gamma_n[\varphi,G]$ consists of all 2PI vacuum bubbles created by 
the shifted action (\ref{eq:shiftedAction}) and with internal propagators replaced by $G$, starting at the 2-loop level of order $\hbar^2$.\footnote{The counting here differs from the discussion near (\ref{eq:powerCounting}) because there an additional $\hbar^{-1}$ in front of the action is present.}

Note that the stationarity condition of $G$, obtained from varying \eqref{eq:2PI}, reads as follows
\begin{equation}
    G^{-1} = D^{-1} - \Sigma - iR.
\end{equation}
in which we defined
\begin{equation}
\label{eq:selfEnergy}
    \Sigma(x,y;\varphi,G) := 2i \fdv{\Gamma_n[\varphi,G]}{G(x,y)}
\end{equation}
Since $\Gamma_n[\varphi,G]$ only appears when there is a self-interaction that allows it, this term represents the proper self-energy, appearing in \eqref{eq:fullProp} as well.

As an example of $\Gamma_n[\varphi,G]$, consider a $\phi^4$-scalar field theory with interaction term
\begin{equation}
    \begin{split}
    \label{eq:quarticInter}
    S_\text{int}[\phi] &= - \frac{\lambda}{4!} \int \dd[4]{x} \phi^4(x), \\
    \Rightarrow \quad S[\phi ; \varphi] - S'[\varphi] \phi &= - \frac{\lambda}{6}  \int \dd[4]{x} \varphi(x) \phi^3(x) - \frac{\lambda}{4!} \int \dd[4]{x} \phi^4(x), 
    \end{split}
\end{equation}
where the cubic interaction vanishes if $\varphi(x)$ vanishes.
Then the leading-order contribution to $\Gamma_2[\varphi,G]$ of order $\hbar^2$ consists of two vacuum bubbles\footnote{The first term where we evaluate $G(x,y)$ at $x = y$ is reminiscent of the result from Bojowald et al. \cite{Bojowald:2014fca, Berglund:2020har}.}
\begin{equation}
    \label{eq:2loopBubbles}
    \begin{split}
    \Gamma_2[\varphi,G] &=  
    \begin{tikzpicture}[baseline=-0.5ex, scale=1.5]
        \begin{feynman}
            \vertex[dot] (v) at (0,0) {};
            \vertex (s) at (1,0);
            \vertex (t) at (-1,0);
            \diagram* {
            (v) -- [plain, half left] (s) -- [plain, half left] (v),
            (t) -- [plain, half left] (v) -- [plain, half left] (t)
            };
        \end{feynman}
    \end{tikzpicture}
    \quad
    + 
    \quad
    \begin{tikzpicture}[baseline=-0.5ex, scale=1.5]
        \tikzfeynmanset{
            every vertex={dot},
        }
        \begin{feynman}
            \vertex (v) at (0,0);
            \vertex (s) at (1,0);
            \diagram* {
            (v) -- [plain, half left] (s) -- [plain, half left] (v),
            (v) -- [plain] (s)
            };
        \end{feynman}
    \end{tikzpicture}
    \quad
    + \mathcal{O}(\hbar^3)  \\
    &= -\frac{\lambda}{8}\int \dd[4]{x} G(x,x)^2 + i \frac{\lambda^2}{12} \int \dd[4]{x} \dd[4]{y} \varphi(x) \varphi(y) G(x,y)^3  + \mathcal{O}(\hbar^3).
\end{split}
\end{equation}

\subsection{Self-consistent formulation}

A variational principle requires a choice of an action and on a space of histories that are appropriate to the physical system one wants to describe. In some cases, some of the dynamical variables that one would like to use to describe a system might be required to satisfy non-trivial relations among each other, as it typically happens in constrained systems. This is particularly relevant for defining a variational principle involving (second-order) moments, which are required to satisfy the uncertainty relation \eqref{eq:U}, or rather its extension to the field-theoretic propagator we discuss in Sect.~\ref{sect:skG}. A natural way to guarantee that is to restrict the variational principle to a space of histories satisfying \eqref{eq:U}. However, imposing such a non-trivial condition on the variations can possibly turn the space of variations into a non-linear cone, rendering a variational principle difficult.
To remedy this, an equally natural way of guaranteeing that \eqref{eq:U} is satisfied is to restrict to actions which inherently already imply that condition dynamically. This is in fact what one implicitly does when introducing Lagrange multipliers in constrained systems. It turns out that this is exactly the case for the 2PI effective action, as we explain below, which thus becomes our natural starting point for the definition of a variational principle for second-order moments.

Let us write the 2PI effective action in terms of a self-consistent generating equation \cite{Falls:2025sxu} also considered in the original paper \cite{PhysRevD.10.2428}. 
Starting with \eqref{eq:2PIFunc}
from which we define the 2PI effective action through the Legendre transformation \eqref{eq:2PIfromW}
with inverse Legendre transformations \eqref{eq:stationarity}.
It then follows that one can write
\begin{align}
    e^{i\Gamma[\varphi,G]} = \int \mathcal{D}\phi e^{iS[\phi] + i(\phi - \varphi)\cdot J + \frac{1}{2} i (\phi \cdot \phi - \varphi \cdot \varphi - G) \cdot R },
\end{align}
using shorthand notation where a $\cdot$ means integration over its arguments.
Now, using that 
\begin{equation}
    (\phi - \varphi) \cdot J = -(\phi - \varphi) \fdv{\Gamma}{\varphi} + 2 (\phi - \varphi) \cdot \fdv{\Gamma}{G} \cdot \varphi,
\end{equation}
one eventually finds 
\begin{equation}
    \label{eq:Falls2PI}
    e^{i \Gamma[\varphi,G]} = \int \mathcal{D}\phi e^{iS[\phi] - i(\phi - \varphi) \cdot \fdv{\Gamma}{\varphi} -i [(\phi - \varphi)^2 - G] \cdot \fdv{\Gamma}{G}}, 
\end{equation}
which is the 2PI Lorentzian analogue of \cite[Eq.~(2.5)]{Falls:2025sxu}.

Let us define the sourced expectation values as
\begin{equation}
    \expval*{\mathcal{O}[\phihat]} = e^{-i\Gamma[\varphi,G]} \int \mathcal{D} \phi e^{iS[\phi] - i(\phi - \varphi) \cdot \fdv{\Gamma}{\varphi} -i [(\phi - \varphi)^2 - G] \cdot \fdv{\Gamma}{G}}\mathcal{O}[\phi].
\end{equation}
One can show that this is indeed consistent with the usual
\begin{equation}
\expval*{\mathcal{O}[\phihat]} = e^{-iW[J,R]} \int \mathcal{D}\phi e^{iS[\phi] + i\phi \cdot J + \frac{1}{2} i \phi \cdot R \cdot \phi} \mathcal{O}[\phi].
\end{equation}
Then we can take functional derivatives of \eqref{eq:Falls2PI} to obtain a coupled set of equations, namely 
\begin{align}
    &-i\fdv{\varphi} e^{i\Gamma} = - (J + \varphi \cdot R) e^{i\Gamma}  \\
    &= -\int \mathcal{D} \phi e^{iS[\phi] - i(\phi - \varphi) \cdot \fdv{\Gamma}{\varphi} -i [(\phi - \varphi)^2 - G] \cdot \fdv{\Gamma}{G}}
    \fdv{\varphi} ((\phi - \varphi) \cdot \fdv{\Gamma}{\varphi} + [(\phi - \varphi)^2 - G] \cdot \fdv{\Gamma}{G}) \nonumber \\
    &= -\left(J + \expval*{\phihat - \varphi} \fdv[2]{\Gamma}{\varphi} + \expval*{\phihat} \cdot R + (\expval*{\mathcal{T}(\phihat - \varphi)^2} - G) \frac{\delta^2 \Gamma}{\delta \varphi \delta G} \right) e^{i\Gamma}, \nonumber
\end{align}
thus leading to 
\begin{equation}
    \label{eq:selfConsist1}
    0 = \expval*{\phihat - \varphi} \cdot \left(R + \fdv[2]{\Gamma}{\varphi}\right) + (\expval*{\mathcal{T}(\phihat - \varphi)^2} - G) \frac{\delta^2 \Gamma}{\delta \varphi \delta G}.
\end{equation}
The second equation follows from 
\begin{align}
    &-i\fdv{G} e^{i\Gamma} = - \frac{1}{2} R e^{i\Gamma}  \\
    &= -\int \mathcal{D} \phi e^{iS[\phi] - i(\phi - \varphi) \cdot \fdv{\Gamma}{\varphi} -i [(\phi - \varphi)^2 - G] \cdot \fdv{\Gamma}{G}}
    \fdv{G} ((\phi - \varphi) \cdot \fdv{\Gamma}{\varphi} + [(\phi - \varphi)^2 - G] \cdot \fdv{\Gamma}{G}) \nonumber \\
    &= -\left(\expval*{\phihat - \varphi} \frac{\delta^2 \Gamma}{\delta G \delta \varphi} + \frac{1}{2} R + [\expval*{\mathcal{T}(\phihat - \varphi)^2} - G] \fdv[2]{\Gamma}{G} \right) e^{i\Gamma},\nonumber
\end{align}
such that 
\begin{equation}
    \label{eq:selfConsist2}
    0=\expval*{\phihat - \varphi} \frac{\delta^2 \Gamma}{\delta G \delta \varphi} + [\expval*{\mathcal{T}(\phihat - \varphi)^2} - G] \fdv[2]{\Gamma}{G}.
\end{equation}
A solution to this set of equations is of course 
\begin{equation}
    \label{eq:FallsProp}
    \expval*{\phihat} = \varphi, \qquad \expval*{\mathcal{T}(\phihat - \varphi)^2} = G.
\end{equation}
Obviously, this interpretation already followed from the Legendre relations \eqref{eq:2PILegendre}. For mechanical systems, we see here explicitly that $G$ represents the bilocal variance, which in the effective semiclassical language of Sect.~\ref{sect:effective} would be defined as $(\Delta q)^2(t,t')$.

This follows from combining \eqref{eq:selfConsist1} and \eqref{eq:selfConsist2}, to find
\begin{equation}
    \expval*{\phihat - \varphi}^2 \cdot \left( R + \fdv[2]{\Gamma}{\varphi} \right) =  [\expval*{\mathcal{T}(\phihat - \varphi)^2} - G]^2 \fdv[2]{\Gamma}{G},
\end{equation}
containing two independent derivatives of $\Gamma$. This should be true for any $\Gamma$ and $R$ and is only satisfied if the prefactors and $R$ vanish.

Equation \eqref{eq:Falls2PI} is an important result.
It essentially tells us that condition \eqref{eq:U}, or its field-theoretic extension, is automatically guaranteed for actions which satisfy \eqref{eq:Falls2PI}. This stems from the fact that $G$ can be interpreted as the variance \eqref{eq:FallsProp} which satisfies \eqref{eq:U}.
In particular, an effective action stemming from a Legendre transformation on the path integral satisfies this self-consistent condition. This can be checked by taking functional derivatives of the original $Z[J,R]$ to define correlation functions that way. So, we need not worry about variations taken us possibly away from those $G$ not satisfying \eqref{eq:U} when we restrict to working with the 2PI effective action defined by a Legendre transformation.

\subsection{The nPI effective action}
\label{sect:nPI}

The generalisation is now clear, one adds an extra source term to (\ref{eq:2PIFunc}) per vertex function $V_n$ w.r.t.~which one performs a Legendre transformation 
\cite{1964JMP.....5...31D, Dahmen1967VariationalFO, Norton:1974bm, Kleinert:1982ki, Vasiliev1998, Calzetta:1999xh, Berges:2004pu, Berges:2004yj}.\footnote{This section largely follows \cite{Berges:2004pu, Berges:2004yj}.}
Their interpretation as expectation values of products of $n$ fields, i.e.~connected $n$-point functions, remains the same.
The resulting nPI effective action will still be of the form (\ref{eq:2PI}) where the last term contains all nPI vacuum bubbles starting at two loops. 
In those diagrams, propagators are replaced by $G$ and similarly vertices will be replaced by vertex functions $V_n$ introduced by the Legendre transformation. Hence, the vertex functions 
will only appear in that term $\Gamma_n[\varphi,G, V_3, V_4,...]$. Additionally, if the original action contains interactions $V_{0n}$ of $n$ fields, those will both appear in the third 
term of (\ref{eq:2PI}) since they contribute to $iD^{-1}$ (\ref{eq:interactProp}), and in $\Gamma_n[\varphi,G, V_3, V_4,...]$. The easiest way of computing the nPI action is by starting 
from the 2PI action, writing down the expansion to the desired amount of loops, and then performing the remaining Legendre transformations for the vertices.

Stationarity conditions now extend to each extra vertex function (\ref{eq:stationarity}) telling us that they represent the fully dressed vertices.
Similarly to the 2PI case, one finds for instance that $\Gamma[\varphi,G] = \Gamma[\varphi,G,V_{3}^\text{os}]$ where $V_{3}^\text{os}$ is the solution 
to its equation of motion (on-shell).
Moreover, because of the philosophy of effective actions all nPI actions including all loops are in theory equivalent to each other when the sources vanish; i.e.~they contain the 
description of the complete theory $\Gamma[\varphi] = \Gamma[\varphi, G] =...$ Of course, their loop expansions will differ.
 
One may now ask whether it makes sense to go to arbitrary high nPI actions and an arbitrary high amount of loops. It turns out there is a useful hierarchy answering this question \cite{Berges:2004pu}.
If we take a theory and consider it up to $L$ loops, then it is not worthwhile to include the vertex functions $V_{m > L}$ due to 
the following hierarchy in the absence of sources\footnote{Equalities from right to left should be read as solving the stationary condition for the vertex, plugging it into the effective action, and obtaining the left hand side as in \ref{eq:1PIReduction}.}
\begin{equation}
    \begin{split}
    \Gamma^{\text{1-loop}}[\varphi] &= \Gamma^{\text{1-loop}}[\varphi, G] = ..., \\
    \Gamma^{\text{2-loop}}[\varphi] &\neq \Gamma^{\text{2-loop}}[\varphi, G] = \Gamma^{\text{2-loop}}[\varphi, G, V_3] = ..., \\
    \Gamma^{\text{3-loop}}[\varphi] &\neq \Gamma^{\text{3-loop}}[\varphi, G] \neq \Gamma^{\text{3-loop}}[\varphi, G, V_3] = \Gamma^{\text{3-loop}}[\varphi, G, V_3, V_4] = ...    
    \end{split}
\end{equation}
Hence, when considering an $L$-loop approximation the $L$PI effective action is a complete, self-consistent description; all $(n \geq L)$PI effective actions are equivalent.\footnote{This hierarchy does not mean that the classical vertices $V_{0m}$ will also not appear, it only pertains to the $V_m$.} 

The proof of this hierarchy proceeds loop by loop where one employs the same tricks. We will leave this for App.~\ref{app:hierarchy}.

There is a comparison to be made with the canonical approach. There, the infinite tower of effective constraints was cut off up to the order of $\hbar$ we want to consider. 
Analogously in this approach, we can choose the order of $\hbar$ of our interest which translates in the amount of loops in the expansion. 
Once the amount of loops $L$ is determined, we can ignore all $V_{n > L}$ vertices which represent the $n$-point correlation functions as independent field variables. This is similar 
to neglecting all higher-order moments.

\section{Including the quantum state}
\label{sect:quantumState}

The nPI effective action largely follows the philosophy of the semiclassical effective formalism: we have an effective action which includes all correlation functions as independent variables and it admits 
a clear $\hbar$-hierarchy in terms of loop corrections to this action which determines which of the quantum variables are relevant. Though note that the 1PI variables already include all quantum information, in contrast to the canonical case. 
However, so far the nPI effective action only governs the expectation value w.r.t.~the vacuum state as stemming from the Legendre relation. 
Even though states can always be defined via the vacuum, the effective formalism does not directly work with states in a Hilbert space, so we require a way of circumventing this. In the end, we expect extra terms to the effective action 
encoding the state in which we are computing the expectation values. This will be of importance for the variational principle later -- they end up acting like a kind of Berry phase.

In order to take into account state dependence of the effective action, let us revisit the basic structure on which it is based: the path integral. 
The kernel between two states is the transition amplitude between those states and can be written as a restricted path integral, it takes the form
\begin{align}
    \label{eq:PI}
    \braket{\phi_f, t_f}{\phi_0,t_0} 
    = \int_{\phi(\vec{x}, t_0) = \phi_0(\vec{x})}^{\phi(\vec{x}, t_f) = \phi_f(\vec{x})} \mathcal{D}' \phi(\vec{x}, t)~\exp(i \int_{t_0}^{t_f} \dd{t} \int \dd[3]{x} \mathcal{L}[\phi(\vec{x}, t),\dot{\phi}(\vec{x}, t)]),
\end{align}
where $\mathcal{D}'$ signifies that because of the fixed boundary conditions, there is no integration at the initial and final time. In terms of the Wiener measure this means
\begin{equation}
    \label{eq:wiener}
    \mathcal{D}'\phi(\vec{x}, t) = \lim_{N \to +\infty} \prod_{j = 1}^{N} \dd{\phi_j}(\vec{x})
\end{equation}
which comes from the time-slicing with $\phi_0$ and $\phi_{N+1} = \phi_f$. 
Moreover, in the operator picture the Schr\"odinger states $\ket{\phi}$ are the eigenstates associated to the instantaneous field operator $\hat{\phi}(\vec{x})$ at $t = 0$, i.e.
\begin{equation}
    \hat{\phi}(\vec{x}) \ket{\phi} = \phi(\vec{x}) \ket{\phi}.
\end{equation}
Using a Heisenberg evolved field operator $\hat{\phi}(\vec{x},t)$, one can further derive the following relations
\begin{equation}
    \label{eq:timeEvolvedState}
    \hat{\phi}(\vec{x},t) \ket{\phi,t} = \phi(\vec{x},t) \ket{\phi,t}, \qquad \ket{\phi,t} = e^{i\hat{H}t} \ket{\phi}.
\end{equation}
These states also form a resolution of the identity
\begin{equation}
    \label{eq:resId}
    \mathds{1} = \int \mathcal{D}\phi(\vec{x}) \dyad{\phi} = \int \mathcal{D}\phi(\vec{x},t) \dyad{\phi,t},
\end{equation}
which are expressions we will employ liberally.

The formula \eqref{eq:PI} is in the position representation, but we can equally write down a path integral between any other states \cite{Weinberg:1995mt}. 
Consider the states $\ket{\psi_1}$ and $\ket{\psi_2}$. Generally, we would need to insert the wave functionals $\Psi_2^*[\phi_f(\vec{x})] = \braket{\psi_2}{\phi_f,t_f}$ and $\Psi_1[\phi_i(\vec{x})] = \braket{\phi_0,t_0}{\psi_1}$ at fixed times $t_f$ and $t_0$ respectively. 
Subsequently, we would need to perform a restricted path integral over the arguments of the wave functionals: $\phi_f(\vec{x})$ and $\phi_0(\vec{x})$
\begin{equation}
\label{eq:PIconstrained}
\begin{split}
    \braket{\psi_2}{\psi_1} &= \int \dd{\phi_0(\vec{x})} \dd{\phi_f(\vec{x})} 
    \braket{\psi_2}{\phi_f,t_f} \braket{\phi_f, t_f}{\phi_0,t_0} \braket{\phi_0,t_0} {\psi_1} \\ 
    &= \int \dd{\phi_0(\vec{x})} \dd{\phi_f(\vec{x})} \Psi_2^*(\phi_f(\vec{x}))  \Psi_1(\phi_0(\vec{x}))  \\ &\quad \int_{\phi(\vec{x},t_0) = \phi_0(\vec{x})}^{\phi(\vec{x},t_f) =\phi_f(\vec{x})} \mathcal{D}' \phi(\vec{x}, t)\exp(i \int_{t_0}^{t_f} \dd{t} \int \dd[3]{x} \mathcal{L}[\phi(\vec{x}, t),\dot{\phi}(\vec{x}, t)]).
\end{split}
\end{equation}
In a way, this can be seen as an expansion of $\ket{\psi_1}$ and $\ket{\psi_2}$ in a linear combination of the position eigenstates. In fact, this construction is necessary to define $S$-matrix elements between in- and out-states since these are obviously not position eigenstates.

However, we can equivalently implement the boundary conditions of the path integral by integrating over the 
unconstrained arguments $\phi(\vec{x},t)$ and set the arguments of the wave functionals equal to the boundary values, resulting in
\begin{equation}
    Z = \int \mathcal{D} \phi(\vec{x}, t) \Psi_2^*(\phi_f(\vec{x}))  \Psi_1(\phi_0(\vec{x})) 
    \exp(i \int_{t_0}^{t_f} \dd{t} \int \dd[3]{x} \mathcal{L}[\phi(\vec{x}, t),\dot{\phi}(\vec{x}, t)]).
    \label{eq:generalPI}
\end{equation}
In this expression, the Wiener measure now includes the two endpoints since they are unconstrained: $\mathcal{D} \phi(\vec{x}, t) =  \dd{\phi_0(\vec{x})} \dd{\phi_f(\vec{x})}  \mathcal{D}' \phi(\vec{x}, t)$.  
This formula can be further generalised by replacing the wave functions with a density matrix element $\mel{\phi_0,t_0}{\rho}{\phi_f,t_f}$.

In QFT, an obvious case to look at is the vacuum-to-vacuum amplitude $\braket{\Omega}{\Omega}$. The inclusion of these wave functionals is important in the sense that it naturally leads to the $i \eps$-description of the propagator. This is shown explicitly in \cite{Weinberg:1995mt} by writing the wave functional contribution  $\Psi_2^*(\phi_f(\vec{x}))  \Psi_1(\phi_0(\vec{x}))$, which only includes integrals over spatial directions, as an extra term contributing to the action after introducing an additional $t$-integral after taking the $t_0,t_f \to \pm \infty$ limit.
For a more direct computation, we refer to App.~\ref{app:QHO} in which we look at the vacuum-to-vacuum amplitude of the quantum harmonic oscillator \cite{Woodard:2023vcw}.
In essence, the additional terms act as boundary conditions on the Green function in a way such that when defining the contour in the complex plane, it picks out the contour associated to the Feynman propagator.

Writing the path integral this way, as an unconstrained one, does have consequences for the background field method of Sect.~\ref{sect:background}. If we expand $\phi$ around some mean-field $\varphi$ through 
\begin{equation}
    \label{eq:vacuumFluct}
    \phi(x) = \varphi(x) + \eta(x),
\end{equation}
then $\varphi(x)$ 
does not have to satisfy particular values at $t_0$ and $t_f$ anymore as they are integrated over as variables, though the initial wave functionals will actually set the boundary values for the mean field when going on-shell. As a mean field $\varphi(x)$ satisfies the sourced equation of motion, and from the operator viewpoint one would have that $\expval*{\hat{\phi}}$ satisfies the same equation of motion through the Ehrenfest theorem as $\varphi(x)$ does. A necessary consequence is then that $\expval{\hat{\eta}} = 0$, but more importantly that $\eta(\vec{x},t_0) = 0 = \eta(\vec{x},t_f)$ such that the fluctuations can not influence the state, which should be encoded by the mean field at this point. 
This consistency condition also follows if we had started from the restricted path integral \eqref{eq:PI} and then performed the expansion.
Subsequently, we can just continue viewing the path integral over the fluctuations as a vacuum path integral without worrying about extra linear terms due to the expansion.

\subsection{General form of the density matrix}

One can assume that the density matrix takes the following general form, using logarithms where necessary
\begin{equation}
\begin{split}
        \label{eq:initialMethod1}
        \mel{\phi_0,t_0}{\rho}{\phi_f,t_f} &= N~e^{i h[\phi]}, \\
        h[\phi] &=  \alpha_0 + \int \dd[4]{x} \alpha_1(x) \phi(x) + \int \dd[4]{x} \dd[4]{y} \alpha_2(x,y) \phi(x) \phi(y) + ...
\end{split}
\end{equation}
Here, $N$ should be the normalisation constant not containing any of the fields. 
The expansion coefficients $\alpha_i$ are only non-zero at $t = t_0, t_f$, so they will generally contain $\delta$-functions, hence $h[\phi]$ is an integral over the spatial directions only. $\alpha_0$ can be ignored since a field redefinition can absorb these contributions. 

As an immediate consequence, when only $\alpha_1$ and $\alpha_2$ are non-zero one can define new sources $J'(x) = J(x) - \alpha_1(x)$ and $R'(x,y) = R(x,y) - \alpha_2(x,y)$ in 
the 2PI action (\ref{eq:2PIFunc}) and conclude that the result will functionally be similar to the case when $\alpha_1 = 0 = \alpha_2$ \cite{Berges:2004yj}. The stationarity conditions (\ref{eq:stationarity}) now refer 
to vanishing sources $J'(x) = 0 = R'(x,y)$ which is thus equivalent to setting the original sources to $J(x) = \alpha_1(x)$ and $R(x,y) = \alpha_2(x,y)$, respectively to take the initial-time values into account.
This is a perfectly valid alternative picture to compute $n$-point functions and derive the effective action if the Legendre transformations are adjusted accordingly. We will not use this picture but explain it in more detail with an example in App.~\ref{app:shiftedSources}.

\subsection{Varying over the manifold of states}

In conclusion, including the wave functionals in the path integral to obtain a state-dependent action before Legendre transforming will provide us with a consistent way of constructing effective actions 
which extend over the space of states. This is in line with the philosophy of the effective formalism. Moreover, it also reminds us of the 
classical covariant phase space where the state space is the space of solutions. 

One might now ask why we would like to generalise to different states even though a QFT can be completely specified by all its correlation functions in the vacuum. This is certainly true, since the vacuum is a cyclic 
vector of the Hilbert space and hence any state can be written as some operators acting on the vacuum. For instance, if we take the vacuum state of the quantum harmonic oscillator $\ket{\Omega}$, then any state can be reached by 
acting with combinations of $\hat{a}$ and $\hat{a}^\dagger$. In particular, any correlation function in an arbitrary state can thus be brought back to a series of higher-order correlation functions in the vacuum: $\expval*{D(\hat{a},\hat{a}^\dagger)}{\alpha} = \expval{f^\dagger(\hat{a},\hat{a}^\dagger) D(\hat{a}, \hat{a}^\dagger) f(\hat{a},\hat{a}^\dagger)}{\Omega}$
with $D(\hat{a}, \hat{a}^\dagger)$ some polynomial in the operators and $\ket{\alpha} = f(\hat{a},\hat{a}^\dagger) \ket{\Omega}$.

First of all, considering just the vacuum is certainly valid reasoning and provides an alternative approach to extract all information for arbitrary quantum states. However, such an approach might be highly unpractical for our goals. 
Consider the coherent states for example \cite{Schrodinger:1926zz, PhysRev.130.2529, PhysRevLett.10.277}, such a state is created through $\ket{\alpha} = e^{\alpha \hat{a}^\dagger - \alpha^* \hat{a}} \ket{\Omega}$ where $\alpha \in \mathbb{C}$. This state is therefore created by an infinite power series 
of the creation and annihilation operators. As a consequence, writing any correlation function between two coherent states as a vacuum expectation value leads to an infinite series of correlation functions to arbitrary order. 
In the semiclassical approach we would like to eventually make a truncation in order to make the computation feasible. Even so, making a truncation in those expectation values would mean we are no longer dealing with fully coherent states while considering such a semiclassical 
state is essential to the truncation scheme. 
Hence, a computation by relating the correlation functions to ones in the vacuum is not very practical, thus we opted for the second approach: consider all states and not just the vacuum. This is a more direct way of extracting information about the correlation functions and ensures that we do not need to look at higher-order correlation functions 
when we consider the propagator for instance. Nevertheless, both methods do encode the same information.

Secondly, we want an approach that extends the classical covariant phase space to one where the action is state dependent but has the same functional form for all states.
So, we want to consider a manifold of states where each point gives a value for the action, and the solution space is then the space of all states which extremise this action, i.e.~those which satisfy 
the equations of motion. A unique state, e.g.~the vacuum, can be picked out by further imposing a complete set of initial value and boundary conditions. Thus, state dependence is rather implicit. 
By contrast, reducing everything to an expectation value in the vacuum requires picking out only a single point in the whole state space. 

The process where we single out the vacuum can be generalised to an arbitrary state by making the state dependence explicit through (\ref{eq:initialMethod1}). This leads to an action with state-dependent terms encoding the initial value conditions. 
Consequently, the variational principle on this action would uniquely pick out the state associated to those initial values. Although both approaches do encode the same information, 
it will be instructive to consider the explicit state-dependent case in order to find out what initial value conditions need to be satisfied in order to consider specific states. Because we end up varying the state parameters in our variational principle, we expect something akin to a Berry connection \eqref{eq:berryConnection} to show up.

In the end, leaving the state dependence implicit is more in spirit of the effective formalism where we are more interested in the overall structure of the solution space rather than the individual solutions themselves. This is what we want for the nPI effective action as well: the state in which the correlation functions are 
taken is hence determined by the initial conditions. The reverse is also true: the values for the correlation functions would then specify that state.

\section{Transition amplitudes vs expectation values: Schwinger--Keldysh}
\label{sect:SK}

Let us go back to the path integral expression \eqref{eq:PIconstrained}. We know that in the operator picture, $\mel{\psi_2}{\hat{a}}{\psi_1}$ is computed by inserting $a$ directly into the path integral. So, one might expect that computing an expectation value $\expval{\hat{a}}$ is just the path integral with equal initial and final state. While one can indeed do this, this will never be a genuine expectation value but always remain a transition amplitude. This can be seen from the fact that even though one inserts the same state, they are necessarily inserted at different times. The initial state evolved with the Hamiltonian into the final state is generally not the same as the initial state. This is what often happens in cosmology, where the in-vacuum is not necessarily equal to the out-vacuum due to the presence of interactions or other effects. This is why the regular path integral is also called the \textit{in-out formalism}. In \cite{Calzetta:2008iqa} it was also noted that the equations of motion stemming from the quantum effective action would be acausal. We hence need something different.

How to fix this lies in noting the following relation \cite{Horowitz:2026pbz}
\begin{equation}
    \expval{\hat{a}}(t) = \mel{\psi(t_0)}{\hat{U}^\dagger_H(t,t_0) \hat{a} \hat{U}_H(t,t_0)}{\psi(t_0)}, \qquad \hat{U}_H(t,t_0) = e^{-i \hat{H} (t-t_0)}.
\end{equation}
One requires the insertion of two evolution operators, one for the bra and one for the ket. Now, inserting identity operators twice and using the resolution of the identity \eqref{eq:resId} together with \eqref{eq:timeEvolvedState} yields \cite{Srednicki:2007qs,BenTov:2021jsf,RevModPhys.62.867}
\begin{equation}
    \begin{split}
    \expval{\hat{a}}(t) &= \int \mathcal{D}\phi_1 \mathcal{D}\phi_2 \braket{\psi(t_0)}{\phi_2} \mel{\phi_2}{e^{-i\hat{H}t_0} \hat{a}(t) e^{i\hat{H}t_0}}{\phi_1} \braket{\phi_1}{\psi(t_0)} \\ 
    &= \int \mathcal{D}\phi_1 \mathcal{D}\phi_2 \braket{\psi}{\phi_2,t_0} \mel{\phi_2,t_0}{ \hat{a}(t) }{\phi_1,t_0} \braket{\phi_1,t_0}{\psi},
    \end{split}
\end{equation}
finally inserting one more identity to the left of $\hat{a}(t)$ results in
\begin{equation}
    \label{eq:expa}
    \begin{split}
    \expval{\hat{a}}(t) &=\int \mathcal{D}\phi_1 \mathcal{D}\phi_2 \mathcal{D}\phi_f  \mel{\phi_1,t_0}{\rho}{\phi_2,t_0} \braket{\phi_2,t_0}{\phi_f,t_f} \mel{\phi_f,t_f}{ \hat{a}(t) }{\phi_1,t_0} \\ 
    &\equiv \Tr(\rho(t_0) \hat{a}(t)),
    \end{split}
\end{equation}
in which we generalised through $\rho = \dyad{\psi}$. 
It should be clear that this expression requires two path integrals and a doubling of fields. Starting at the right, we evolve the initial state at $t_0$ to $t$ where the operator insertion $\hat{a}$ happens, followed by a further evolution to $t_f$. Subsequently, the state at $t_f$ is evolved backwards to $t_0$ again. Note that the integral over $\phi_f$ is in fact not needed, it is merely there to make the forward-backward evolution explicit.

The expression \eqref{eq:expa} has been known to be a genuine expectation value computed using the \textit{in-in formalism} or \textit{Schwinger--Keldysh path integral}
\begin{equation}
    \label{eq:SKZ}
    Z_\mathcal{C} = \int \mathcal{D} \phi(\vec{x}, t) \mel{\phi_1,t_0}{\rho}{\phi_2,t_0} \exp(i \int_\mathcal{C} \dd[4]{x} \mathcal{L}[\phi(\vec{x}, t),\dot{\phi}(\vec{x}, t)]), 
\end{equation}
in which $\mathcal{D} \phi \equiv \mathcal{D} \phi_1 \mathcal{D} \phi_2$ and the time contour runs from $t_0 \to t_f \to t_0$. One can understand $\mathcal{C}$ as being two copies of the single time interval on which the field $\phi$ is pulled back to $(\phi_1,\phi_2)$ together with gluing conditions at the turning point. Then the action is
\begin{equation}
    S_\mathcal{C}[\phi] = S[\phi_1] - S[\phi_2] = \int_{t_0}^{t_f} \dd{t} \int \dd[3]{x} (\mathcal{L}[\phi_1(\vec{x}, t),\dot{\phi}_1(\vec{x}, t)] - \mathcal{L}[\phi_2(\vec{x}, t),\dot{\phi}_2(\vec{x}, t)]).
\end{equation}
Because the contour runs forwards and backwards, this is supplemented with the gluing condition $\phi_1(\vec{x},t_f) = \phi_2(\vec{x},t_f)$.\footnote{We will see later that this condition can be understood as stemming from a boundary equation of motion coming from the state insertions.}

The formalism was pioneered by both Schwinger \cite{Schwinger:1960qe} by describing Brownian motion in terms of an oscillator coupled to an external system, which is reminiscent of the Feynman--Vernon influence functional \cite{Vernon:1959vsj} and further work by Caldeira and Leggett \cite{CALDEIRA1983587}. Keldysh started from a similar motivation in \cite{Keldysh1964}. By now it has become a staple technique enjoying applications from non-equilibrium QFT to cosmology \cite{Berges:2004yj,Rammer2007,BalzerBonitz2013,Kamenev2011,LandsmanVanWeert1987,Das1997,LaineVuorinen2016,Jordan1986,Weinberg2005,CasalderreySolana2014}.
It has been used by Galley \cite{Galley:2012hx} to create a variational principle which not only works for non-conservative forces but also as an initial value variational principle instead of the usual boundary value Euler--Lagrangian variational principle. This was corroborated by Horowitz in \cite{Horowitz:2026pbz,Horowitz:2026forth}. This will indeed be of importance when considering our variational principle later on.

Starting from the SK path integral, the same steps as in Sect.~\ref{sect:effectiveActions} can be followed to construct effective SK actions. The main difference is the new time contour $\mathcal{C}$, and one finds expressions which are functionally identical but defined with the time contour in mind, with the wave functionals at initial and final times replaced with the density matrix at the initial time.
All expressions remain functionally the same as long as one takes into account the time contour $\mathcal{C}$ and gives the fields appropriate (Latin) contour indices, i.e.~in traces $\Tr_\mathcal{C}(.)$, for fields $\varphi_a$, for propagators $G_{ab}$, etc., as we will explain in Sect.~\ref{sect:2PIInitial}.

\subsection{The contour metric, SK coordinates and total derivatives}

In this section, we will derive some basic notation and quantities which will be useful for the computations which follow. For some reviews, see  \cite{Kamenev_2009,Haehl:2016pec,BenTov:2021jsf}.

First of all, the time contour is denoted by $\mathcal{C}$ and ranges from $t_0$ to $t_f$ and back to $t_0$. Field insertions on the forwards branch will be denoted by a $1$ while those on the backwards branch are denoted by $2$, collectively as Latin indices. 
The basic definition of integration along the contour $\mathcal{C}$ is
\begin{equation}
    \label{eq:Cintegration}
    \int_\mathcal{C} \dd{t} f(t) = \int_{t_0}^{t_f} \dd{t} f_1(t) - \int_{t_0}^{t_f} \dd{t} f_2(t)
\end{equation}
Note that if we sew this contour shut by imposing $f_1(t_0) = f_2(t_0)$, then the integral identically vanishes as long as $f(t)$ contains no poles within $\mathcal{C}$ when analytically continued.

The metric on this space of contour indices is 
\begin{equation}
    c^{ab} = \mqty(1 & 0 \\ 0 & -1),
\end{equation}
This can be derived from 
\begin{equation}
    \begin{split}
    \int_\mathcal{C} \dd{t} p(t)q(t) &= \int_{t_0}^{t_f} \dd{t} (p_1(t) q_1(t) - p_2(t) q_2(t)) \\
    &\equiv \int_{t_0}^{t_f} \dd{t} p_a(t) q^a(t) = \int_{t_0}^{t_f} \dd{t} p_a(t) q_b(t) c^{ab}.
    \end{split}
\end{equation}
Similarly, we can consider bilocal quantities such as 
\begin{align}
    \iint_\mathcal{C} \dd{t} \dd{t'} H(t,t') G(t,t') &= \iint_{t_0}^{t_f} \dd{t} \dd{t'} (H_{11} G_{11} - H_{12} G_{12} - H_{21} G_{21} + H_{22}  G_{22}) \nonumber \\
    &\equiv \iint_{t_0}^{t_f} \dd{t} \dd{t'} H_{ab} G^{ab} =  \iint_{t_0}^{t_f} \dd{t} \dd{t'}H_{ab} G_{cd} c^{ac} c^{bd}.
\end{align}
Hence, whenever we are  performing a trace, we will need to keep track of how multilocal the objects are, having a contour index per time argument
\begin{equation}
    \Tr_\mathcal{C}(A B) := \int_{t_0}^{t_f} \dd{t_1} ... \int_{t_0}^{t_f} \dd{t_n} A_{a_1...a_n}(t_1,...,t_n) B_{b_1...b_n}(t_1,...,t_n) c^{a_1 b_1}... c^{a_n b_n}.
\end{equation}

It is often more useful to perform a rotation in field space to define the so-called `classical' fields $\varphi_+$ and `quantum' fields $\varphi_-$, though we will not use this nomenclature. Essentially, one is taking the real and imaginary part 
\begin{equation}
    \varphi_+ := \frac{1}{2}(\varphi_1 + \varphi_2), \quad \varphi_- := \varphi_1 - \varphi_2,
\end{equation}
which is akin to picking a different representation for the contour metric
\begin{equation}
    \label{eq:metricSK}
    c^{ab} = \mqty(0 & 1 \\ 1 & 0)_\pm,
\end{equation}
and is nothing but the affine transformation
\begin{equation}
    \mqty(\varphi_1 \\ \varphi_2) = M \mqty(\varphi_+ \\ \varphi_-), \qquad M = \mqty(1 & \frac{1}{2} \\ 1 & -\frac{1}{2}).
\end{equation}
This nomenclature stems from the fact that, eventually, if one undoes the doubling by setting $\varphi_1 = \varphi_2 \equiv \varphi$, we get
\begin{equation}
    \varphi_+ \to \varphi, \qquad \varphi_- \to 0.
\end{equation}

This rotation is useful as, for instance for a harmonic oscillator, the action can be reduced to that of a `single' Lagrangian 
\begin{equation}
    S_\mathcal{C}[q] = \frac{1}{2}m \int_{t_0}^{t_f} (\dot{q}_+(t) \dot{q}_-(t) - \omega^2 q_+(t) q_-(t_2)),
\end{equation}
which might look atypical but is of the same form as the action of a complex Klein--Gordon field.

A similar rotation can be applied to the propagator
\begin{equation}
    G_K := G_{11} + G_{22}, \quad G_R := G_{11} - G_{21} \quad G_A := G_{11} - G_{12},
\end{equation}
which are the only three independent components of the propagator\footnote{Note that $G^{++} = G_{--}$, so $G^{ab}$ has the first diagonal element being zero in this representation.} 
\begin{equation}
    \label{eq:SKG}
    G_{ab} = \mqty(G_K & G_R \\ G_A & 0),
\end{equation}
because they satisfy the relation
\begin{equation}
    \label{eq:physicalG}
    G_{11} + G_{22} = G_{12} + G_{21}, \qquad G_R(t,t) + G_A(t,t) = 0,
\end{equation}
where the first equation only holds for $t \neq t'$.
Because of this form, any trace with $G$ can be decomposed into the sum of three blocks:
\begin{equation}
    \Tr(XG) = X_K G_K + X_R G_A + X_A G_R. 
\end{equation}
We will discuss these objects in more detail in Sect.~\ref{sect:skG}:

Next, let us consider integrals of total derivatives, they are computed as
\begin{equation}
    \int_\mathcal{C} \dd{t} f'(t) \equiv 
    \int_{t_0}^{t_f} \dd{t} [f'_1(t) - f'_2(t)] = [f_1(t_f) - f_2(t_f)] - [f_1(t_0) - f_2(t_0)].
\end{equation}
Imposing the gluing conditions, i.e.~$f_1(t_f) = f_2(t_f+\infty)$ we note that the integration of a total derivative over the timelike contour is equivalent to evaluating its primitive at $t_0$ and writing $''2'' - ''1''$, backwards branch - forwards branch, i.e.
\begin{equation}
    \label{eq:SKStokes}
    \int_\mathcal{C} \dd{t} f'(t) \equiv \lim_{\eps \to 0} \int_{t_0 +  i\eps}^{t_0 - i \eps} \dd{t} f'(t) = f_2(t_0) - f_1(t_0) = - f_-(t_0).
\end{equation}
This way, the physics can only depend on the initial conditions which are put at $t_0$ and not affected by the turning point $t_f$.

As far as symplectic geometry is concerned, working with the mechanical Lagrangian $L = m \dot{q}^2/2 - V(q)$, one would find that after a variation of the action
\begin{equation}
    \label{eq:contourPotential}
    \begin{split}
    \delta S_\mathcal{C} &= \int_{t_0}^{t_f} \dd{t} \dv{t} (m \dot{q}_1 \delta q_1 - m \dot{q}_2 \delta q_2) + ...  \\
    &= \int_{t_0}^{t_f} \dd{t} \dv{t} (m \dot{q}_a \delta q_b c^{ab}) + ...  \\
    &= \int_\mathcal{C} \dd{t} \dv{t}(m \dot{q} \delta q) + ...
    \end{split}
\end{equation}
Hence, the usual symplectic potential is found after first going back to writing our integral as an integral over the contour $\mathcal{C}$.

\subsection{The coincidence/physical limit}
\label{sect:coincidence}

Eventually, since the doubling of degrees of freedom is a mathematical trick, one wants to undo it and go back to the original amount of degrees of freedom. 
This \textit{coincidence} or \textit{physical limit} is defined by setting $\varphi_1 = \varphi_2 \equiv \varphi$. It was argued by Galley in \cite{Galley:2012hx} for a mechanical system that one gets the correct equations of motion if one imposes this limit after a first variation. 
Horowitz in \cite{Horowitz:2026pbz, Horowitz:2026forth} instead argued that this naturally happens from an initial value variational principle which takes into consideration the initial values of the solution, leading to $q_-(t) = 0 = \dot{q}_-(t)$ being the unique solution to its equation of motion. 
We will see this latter statement indeed pop up in our variational principle as well.

Nevertheless, these considerations only work when considering local quantities, such as in the 1PI effective action. 
If we want to go to the 2PI effective action or the more general nPI one, we need a systematic way of defining this limit. 
We will define one such way, based on imposing conditions on the sources such that the path integral as the evolution kernel becomes unitary in this limit. 
We will show this for the 1PI and 2PI case.

\subsubsection{1PI}

Let us return to the interpretation of the path integral as the evolution kernel, we can write \eqref{eq:PI} 
\begin{equation}
    \braket{\phi_f,t_f}{\phi_0,t_0} = \mel{\phi_f}{\hat{U}_{J}(t_f-t_0)}{\phi_i} = \int_{\phi(\vec{x}, t_0) = \phi_i(\vec{x})}^{\phi(\vec{x}, t_f) = \phi_f(\vec{x})} \mathcal{D}' \phi(\vec{x}, t)~e^{iS + i J \cdot \phi},
\end{equation}
where evolution is performed with a Hamiltonian including the source $J$. 

When going to the SK path integral, we instead introduce two a priori different sources: one on the forwards branch $J_1$ and one on the backwards branch $J_2$, resulting in the SK generating functional
\begin{equation}
    \label{eq:SKZJ}
    Z_\mathcal{C}[J] \equiv Z_\mathcal{C}[J_1,J_2] := \int \mathcal{D} \phi(\vec{x}, t) \mel{\phi_1,t_0}{\rho}{\phi_2,t_0} \exp(iS_\mathcal{C} + i J \cdot \phi),
\end{equation}

There is no problem if one considers matrix elements like $\mel{\phi_f}{\hat{U}_{J_1}(t_f-t_0)}{\phi_1}$ where the individual $\hat{U}_{J_1}(t_f-t_0)$ are still unitary operators. 
However, a problem arises when considering 
\begin{equation}
    \braket{\phi_1,t_0}{\phi_2,t_0} = \mel{\phi_2}{\hat{U}^\dagger_{J_2}(t_f-t_0)\hat{U}_{J_1}(t_f-t_0)}{\phi_1},
\end{equation}
which eventually should go to $\braket{\phi_1,t_0}{\phi_2,t_0}$ in the coincidence limit, when undoing the doubling. For this to be true 
\begin{equation}
    \label{eq:1PIcoincidence}
    \hat{U}^\dagger_{J_2}(t_f-t_0)\hat{U}_{J_1}(t_f-t_0) = \mathds{1},
\end{equation}
must hold, i.e~the total evolution along $\mathcal{C}$ should be the identity. This is clearly not true for arbitrary $J_a$.

We define the coincidence limit as the limit in which \eqref{eq:1PIcoincidence} holds. In terms of the sources, this is surely satisfied when 
\begin{equation}
    J_1 = J_2 \qquad \leftrightarrow \qquad J_- = 0.
\end{equation}
This will have consequences for the fields in SK coordinates, because now one of the sources vanishes, forcing one of the fields to go on-shell and undo the doubling.

First, note that on the contour
\begin{equation}
    \label{eq:SKJ}
    J_1 \phi_1 - J_2 \phi_2 = J_a \phi_b c^{ab} = J_+ \phi_- + J_- \phi_+,
\end{equation}
where we just used the different representation for the contour metric \eqref{eq:metricSK}. Hence, functional derivatives with respect to $J_\pm$ generate correlation functions for $\phi_\mp$. In particular 
\begin{equation}
    \label{eq:varphi-}
    \fdv{W_\mathcal{C}[J_+,J_-]}{J_+} = \varphi_-.
\end{equation}
The SK generating functional \eqref{eq:SKZJ} can also be written as a trace \cite{Calzetta:2008iqa}
\begin{equation}
    Z_\mathcal{C}[J_1,J_2] = e^{i W_\mathcal{C}[J_1,J_2]} = \Tr(\hat{U}^\dagger_{J_2}(t_f-t_0)\hat{U}_{J_1}(t_f-t_0) \rho(t_0)).
\end{equation}
It is thus apparent that in the coincidence limit we 
obtain $W_\mathcal{C}[J,J] = 0 = W_\mathcal{C}[J_+,0]$ by imposing \eqref{eq:1PIcoincidence} assuming $\rho(t_0)$ is trace class, or equivalently
$Z_\mathcal{C}[J,J] = 1 = Z_\mathcal{C}[J_+,0]$.
Consequently, because in \eqref{eq:varphi-} we derive with respect to $J_+$, evaluating $W_\mathcal{C}$ at $J_- = 0$ commutes with this functional derivative, yielding the result $\varphi_- = 0.$ Hence, the coincidence limit indeed undoes the doubling and we end up with one real field. 
That $Z_\mathcal{C}[J_1,J_2] = 1$ when undoing the doubling is yet another way to define the coincidence limit in terms of the sources, because then $J_1 = J_2$ must be imposed to assure the normalisation.

Furthermore, in the coincidence limit $\Gamma_\mathcal{C}[\varphi,\varphi] = 0 = \Gamma_\mathcal{C}[\varphi_+, 0]$. Since the equation of motion for $\varphi_\pm$ should be found from the variation with $\varphi_\mp$, we obtain
\begin{equation}
    E[q_-] = \fdv{\Gamma_\mathcal{C}[\varphi_+, \varphi_-]}{\varphi_+} = -J_-,
\end{equation}
which vanishes identically when $\varphi_- = 0$.
So, the solution $\varphi_- = 0$ is consistent with the coincidence limit $J_-$ and is an on-shell solution for all times, and it is the unique one.

This is indeed a perspective we will retrieve in our variational principle, akin to \cite{Horowitz:2026pbz,Horowitz:2026forth}. In those works, they defined a classical initial value action principle for mechanical systems, also by doubling the amount of degrees of freedom. 
After a first variation, one obtains boundary equations of motion which set $q_-(t_f) = 0 =\dot{q}_-(t_f)$. Since there are no additional sources in the bulk, the unique on-shell solution turns out to be $q_-(t) = 0 =\dot{q}_-(t)$, hence undoing the doubling.

\subsubsection{2PI}
\label{sect:2PIcoinc}

Adding the bilocal source $R$ to the action makes the discussion about the coincidence limit more subtle, as the off-diagonal components couple both branches together and the evolution in \eqref{eq:1PIcoincidence} cannot be written separately as one on the forward branch and one on the backward branch. One would rather impose
\begin{equation}
    \label{eq:2PIcoinc}
    \hat{U}_{J,R}(t_0^2 - t_0^1) = \mathds{1}.
\end{equation}
Therefore, we will use the alternative way of finding the coincidence limit in terms of the sources by demanding that $Z_\mathcal{C}[J,R] = 1$ when $\phi_- = 0$, where
\begin{equation}
        \label{eq:SKZR}
    Z_\mathcal{C}[J,R]:=  \int \mathcal{D} \phi(\vec{x}, t) \mel{\phi_1,t_0}{\rho}{\phi_2,t_0} \exp(iS_\mathcal{C} + i J \cdot \phi + \frac{1}{2} i \phi \cdot R \cdot \phi).
\end{equation}
For the linear sources this gives $J_1 = J_2$ again, while for the bilocal sources we find
\begin{equation}
    \frac{1}{2}\phi_a R^{ab} \phi_b = \frac{1}{2}\phi_+ (R_{11} + R_{22} - R_{12} - R_{21}) \phi_+ + \phi_- (.) \phi_+ + \phi_+(.)\phi_- + \phi_-(.)\phi_-.
\end{equation}
Hence, for this to be zero when $\phi_- = 0$ requires 
\begin{equation}
    R_{--} = R_{11} + R_{22} - R_{12} - R_{21} = 0,
\end{equation}
which is similar to the physicality condition for the propagator \eqref{eq:physicalG} as a similar reasoning to the 1PI case gives through the Legendre relation \eqref{eq:2PILegendre}
\begin{equation}
    G_{--} = 2 \frac{\delta W_\mathcal{C}}{\delta R_{++}} - \frac{\delta W_\mathcal{C}}{\delta J_+} \frac{\delta W_\mathcal{C}}{ \delta J_+}\to 0,
\end{equation}
since $W_\mathcal{C} \equiv W_\mathcal{C}[J_+,0,R_{++},R_{+-},R_{-+},0] = 0$ in this limit, which enforces \eqref{eq:physicalG}. This in turn means $G_{--} = 0$ is an on-shell solution, enforced by $R_{--} = 0$ through 
\begin{equation}
    \fdv{\Gamma_\mathcal{C}}{G_{++}} = - \frac{1}{2} R_{--} 
\end{equation}
by arguing similarly to the 1PI case.
One particular choice for the bilocal sources to satisfy this limit is similar to the one for the linear sources: setting all bilocal sources equal to each other.

The generalisation to arbitrary nPI is now apparent: write the corresponding multilocal source term appearing on the same footing as the action in terms of the $\phi_\pm$ fields, then the term which is proportional to only $\phi_+$ fields leads to the coincidence limit condition for the sources.

\subsection{The propagator}
\label{sect:skG}

Let us discuss the 2PI quantity $G_{ab}$ in more depth. While in the SK 1PI formalism the $G_{ab}$ consists of the Feynman, anti-Feynman, and Wightman propagators, in the SK 2PI formalism they are rather the connected 2-point functions instead. This can be seen from restructuring the defining Legendre transformation \eqref{eq:2PILegendre} as
\begin{equation}
    G_{ab}(x,y) = 2 \fdv{W[J,R]}{R_{ab}(x,y)} - \varphi_a(x) \varphi_b(y).
\end{equation}
Here, in contrast to $W_\mathcal{C}[J,R]$ being the generator for connected $n$-point functions, it follows that instead
\begin{equation}
    2 \fdv{W_\mathcal{C}[J,R]}{R_{ab}(x,y)} = \expval*{\mathcal{T}_\mathcal{C}(\phihat_a(x) \phihat_b(y))} \equiv i G_F(x,y),
\end{equation}
which is the contour-ordered Feynman propagator.
Then indeed\footnote{Note that propagators such as the Feynman one are defined with an extra factor of $i$.}
\begin{equation}
    \label{eq:connected}
    G_{ab}(x,y) = \expval*{\mathcal{T}_\mathcal{C}[(\phihat_a(x)-\varphi_a(x))(\phihat_b(y)-\varphi_b(y))]},
\end{equation}
consistent with \eqref{eq:FallsProp}. This happens because $W_\mathcal{C}[J,R]$ only generates connected $n$-point functions when taking functional derivatives w.r.t.~$J$. 
Nevertheless, the difference is just the 1-point functions, hence
\begin{equation}
    G^\text{2PI}_{ab} = iG^\text{1PI}_{ab} - \varphi_a \varphi_b,
\end{equation}
and for many of the following properties the difference does not strictly matter.

There is a useful decomposition of the propagator in two independent real-valued functions \cite{Berges:2004yj}, namely 
\begin{equation}
    \label{eq:Gsplit}
    G(x,y) = F(x,y) - \frac{1}{2} i~\sign_\mathcal{C}(x^0 - y^0) \rho(x,y),
\end{equation}
with 
\begin{equation}
    \sign_\mathcal{C}(x^0 - y^0) := \Theta_\mathcal{C}(x^0 - y^0) - \Theta_\mathcal{C}(y^0 - x^0).
\end{equation}
The two quantities are the Hadamard propagator $F$ encoding state information, as we will see, and the state-independent Pauli--Jordan propagator $\rho$ 
\begin{equation}    
    F(x,y) = \frac{1}{2} \expval{\acomm{\phihat(x)}{\phihat(y)}} - \varphi(x) \varphi(y), \qquad \rho(x,y) = i \expval{\comm{\phihat(x)}{\phihat(y)}}.
\end{equation}
Note that they obey $F(x,y) =F(y,x)$ and $\rho(x,y) = -\rho(y,x)$. For a canonical pair, one expects
\begin{equation}
    \rho(x,y) |_{x^0=y^0} = 0, \qquad \partial_{x^0} \rho(x,y) |_{x^0=y^0} = \delta(\vec{x} - \vec{y}).
\end{equation}

Recall that $G$ satisfies the relation \eqref{eq:substitution} in a distributional sense, i.e.~we are looking for weak solutions, since $G$ should be understood as a kernel
\begin{equation}
    (G f)(x) = \int \dd[4]{y} G(x,y) f(y).
\end{equation}
Integrating the equations of motion against test functions will be important.

To get the equation of motion for $G$, we can multiply with $G$ from the right and use
\begin{equation}
    \int \dd[4]{z} G^{-1}(x,z) G(z,y) = \delta(x-y)
\end{equation}
to obtain the Kadanoff--Baym equation
\begin{equation}
    \label{eq:KadanoffBaymn}
    iD^{-1} G(x,y) = i\delta(x-y) + i\int \dd[4]{z} (\Sigma(x,z;\varphi,G) + i R(x,z)) G(z,y).
\end{equation}
Making use of the split \eqref{eq:Gsplit}, one can extract the equations of motion for $F$ and $\rho$. Additionally, integrating it against test functions $u(t)$ which have support only near $t_0$ or $t_f$, where $R = 0$, allows one to extract the boundary equations of motion.

Finally, we note that from comparing \eqref{eq:Gsplit} in the mechanical setting with the canonical expressions of Sect.~\ref{sect:moments}, one would expect relations like
\begin{equation}
    \label{eq:Fcanonical}
    \begin{split}
        F(t,t) &= (\Delta q)^2, \\
        \frac{1}{2} m\left(\dv{t} + \dv{t'}\right) F(t,t') |_{t=t'} = \Delta(qp), &\qquad m^2 \dv{t} \dv{t'} F(t,t') |_{t=t'} = (\Delta p)^2.
    \end{split}
\end{equation}
On the diagonal in particular, one has that for all components $G_{ab}(t,t) = F(t,t)$.
The uncertainty relation \eqref{eq:U} can then be recast in a statement about the 1-jet bundle of the positivity condition on $G$ 
\begin{equation}
    F + \frac{i}{2} \rho \geq 0,
\end{equation}
which would become
\begin{equation}
    \label{eq:uncertaintyG}
    \det(\mqty(F & m \partial_t F \\ m \partial_{t'} F & m^2 \partial_t \partial_{t'} F)  + \frac{i}{2} \mqty(\rho & m \partial_t \rho \\ m \partial_{t'} \rho & m^2 \partial_t \partial_{t'} \rho) ) \eval_{t=t'} \geq 0.
\end{equation}
We notice that 
\begin{equation}
    \label{eq:rhoDiagonal}
    \rho(t,t) = 0, \quad m \partial_t \rho(t,t') |_{t=t'} = 1, \quad m^2 \partial_t \partial_{t'} \rho(t,t') |_{t=t'} = 0,
\end{equation}
such that the second matrix is just the usual symplectic matrix.
We will keep these considerations in mind for later.

\section{An nPI SK variational principle}
\label{sect:variational}

Given a nPI effective action $\Gamma$ stemming from a Schwinger--Keldysh path integral which explicitly includes the states as boundary contributions, we define a variational principle for it in the following steps. The dynamical fields, such as a scalar $\varphi$ and the propagator $G$, will collectively be denoted as $\Phi$ which can be multilocal, while the parameters characterising the state are denoted by $\lambda$. We will give both Latin subscripts when we consider their insertions on either the forward branch or backward branch of the time contour $\mathcal{C}$ as in \eqref{eq:Cintegration}.

First, a variation is performed on all fields $\Phi$ and state parameters $\lambda$. The result $\delta \Gamma$ will consist of three types of terms
\begin{enumerate}
    \item There are the usual integrals over bulk equations of motions which are of the form $\Tr_\mathcal{C}(E[\Phi] \delta \Phi)$;
    \item There will be boundary equations of motions characterised by terms of the form \\ $\int_{\Sigma_i} E_\partial[\Phi,\lambda] \delta \Phi(t_i,\vec{x})$ where $t_i$ is either $t_0$ or $t_f$;
    \item There will be boundary terms, not seen as equations of motion, which stem from variations of the state parameters and are of the form 
    $\int_{\Sigma_i} B[\Phi,\lambda] \delta \lambda$.
\end{enumerate}

Important to note is how to extract the boundary equations of motion. For instance, for the original fields $\varphi$ there will be contributions coming from integrating by parts. On the other hand, the equation of motion for the propagator $G$ involves $G^{-1}$ which thus makes it a non-local equation of motion for $G$. This results in `hidden' boundary terms when writing this equation of motion in terms of $G$ instead, see the discussion surrounding the Kadanoff--Baym equation \eqref{eq:KadanoffBaymn}.

After identifying the above three types of terms, we can note the following 
\begin{itemize}
    \item Recall that the nPI effective action is computed through the background field method in a way that $\Phi$ already satisfies its equations of motion but with arbitrary (multilocal) source terms. This means that the bulk fields are off-shell. However, the boundary fields are on-shell, because that is precisely where the sources vanish in order to not influence the state. This leads to a set of equations $E_\partial[\Phi,\lambda] = 0$ relating the boundary values of the dynamical fields to the state parameters;
    \item The remaining boundary terms will only be those proportional to variations of the state parameters. The equations $E_\partial[\Phi,\lambda] = 0$ in turn relate these back to the boundary dynamical fields. After imposing gluing conditions and going to the coincidence limit, and the limit in which the state parameters on the forward branch equal those on the backward branch such that the dynamical fields are genuine expectation values, i.e.~$\lambda_1 = \lambda_2$, the leftover terms will determine the presymplectic potential current.
\end{itemize}

Below, we will show how this procedure works for a quantum mechanical system whose Lagrangian is of the form
\begin{equation}
    \label{eq:mechL}
    L(q,\dot{q}) = \frac{1}{2} m \dot{q}^2 - V(q),
\end{equation}
with $V(q)$ an arbitrary potential not containing any velocities $\dot{q}$. This means the kinetic operator is 
\begin{equation}
    i(D^{-1}(t,t'))^{ab} := iD^{-1} \delta(t-t') c^{ab}, \qquad iD^{-1} =  - \left( m \dv[2]{t} +  V''(q) \right).
\end{equation}

We will show that we get the correct symplectic form for both the 1PI and 2PI effective action as was found by Jackiw--Kerman \cite{Jackiw:1979wf}, who used Dirac's variational principle \cite{Dirac1930} instead, when 
the initial and final states are taken to be Gaussian states, and which also coincides with the Berry curvature computation of Sect.~\ref{sect:berry}.
Crucially, we will recover the Poisson brackets of Sect.~\ref{sect:moments} and the symplectic structure considered in \cite{Berglund:2020har} which used the effective canonical quantum phase space.

\subsection{2PI action with Gaussian initial density matrix}
\label{sect:2PIInitial}

Before we start with our variational principle, we need to bring all the ingredients together: the 2PI effective action, the initial density matrix, and the SK formalism. 
We already know that the functional form of the 2PI effective action stays the same if one remembers that we are now integrating over a time contour. The influence of the initial density matrix in \eqref{eq:SKZ} has not been considered yet.

The initial density matrix will be that of a Gaussian state $\eqref{eq:rhoGaussian}$. The specific form of the symmetric matrix $\Sigma_0$ is not of importance yet, only that it is defined at the initial times $t_0$, such that we define
\begin{equation}
    \Sigma_0(t,t') := \delta(t-t_0)\delta(t'-t_0)\Sigma_0.
\end{equation}
To find the resulting effective action, we apply the background field method \eqref{eq:backgroundField} to the new action, which includes the initial density matrix
\begin{equation}
    S_\mathrm{tot}[Q] = S_\mathcal{C}[Q] + J \cdot Q + \frac{1}{2} Q \cdot R \cdot Q  -i \ln \mel{Q_1,t_0}{\rho}{Q_2,t_0},
\end{equation}
for which \eqref{eq:rhoGaussian}
\begin{equation}
    \begin{split}
    \ln \mel{Q_1,t_0}{\rho}{Q_2,t_0} &= -\frac{1}{2} \mqty(Q_1(t_0) - q_0 & Q_2(t_0) - q_0) \Sigma_0 \mqty(Q_1(t_0) - q_0 \\ Q_2(t_0) - q_0)  \\
    &\quad + ip_0 (Q_1(t_0) - Q_2(t_0)) - i \ln N(t_0), 
    \end{split}
\end{equation}
where $N(t_0)$ is the normalisation constant not containing any of the integration variables $Q_i(t)$.

We now expand around a background/mean field
\begin{equation}
    Q(t) = q(t) + \eta(t).
\end{equation}
Inserting this into $S_\mathcal{C}[Q]$ first, one finds 
\begin{equation}
    \begin{split}
    S_\mathcal{C}[Q] &= S_\mathcal{C}[q] +  E[q] \cdot \eta(t) + m (\dot{q}_2(t_0) \eta_2(t_0) - \dot{q}_1(t_0) \eta_1(t_0)) \\
    &\quad + \frac{1}{2} \eta \cdot iD^{-1} \cdot \eta
    + \frac{1}{2} m (\dot{\eta}_2(t_0) \eta_2(t_0) - \dot{\eta}_1(t_0) \eta_1(t_0)),
    \end{split}
\end{equation}
where $E[q]$ is the homogeneous equation of motion. For the source terms, we have
\begin{equation}
    J \cdot Q + \frac{1}{2} Q \cdot R \cdot Q = J \cdot q + \frac{1}{2} q \cdot R \cdot q + J \cdot \eta + q \cdot R \cdot \eta + \frac{1}{2} \eta \cdot R \cdot \eta.
\end{equation}
Finally, for the initial density matrix, we get
\begin{equation}
    \begin{split}
        -i\ln \mel{Q_1,t_0}{\rho}{Q_2,t_0} &= -i\ln \mel{q_1,t_0}{\rho}{q_2,t_0}
        + (q(t_0) - q_0)_a (i \Sigma_0)^{ab} \eta_b(t_0) \\
        &\quad + p_0(\eta_1(t_0) - \eta_2(t_0)) + \frac{1}{2} \eta_a(t_0)(i \Sigma_0)^{ab} \eta_b(t_0).
    \end{split}
\end{equation}
The zero-order terms conspire together to simply give 
$S_\mathrm{tot}[q]$. 
The linear-order term is
\begin{equation}
    \begin{split}
        \delta_1 S_\mathrm{tot}[Q] &= (E[q] + J + q \cdot R) \cdot \eta  \\
        &\quad + (m \dot{q}_2(t_0) + (q(t_0) - q_0)_a (i\Sigma_0)^{a2} - p_0 ) \eta_2(t_0) \\
        &\quad - (m \dot{q}_1(t_0) - (q(t_0) - q_0)_a (i\Sigma_0)^{a1} - p_0 ) \eta_1(t_0),
    \end{split}
\end{equation}
and gathering the second-order terms yields
\begin{equation}
    \label{eq:secondExpansion}
    \delta_2 S_\mathrm{tot}[Q] = \frac{1}{2} i \Tr_\mathcal{C}( \eta  (D^{-1} + \Sigma_0 -i R)  \eta ) + \frac{1}{2} m (\dot{\eta}_2(t_0) \eta_2(t_0) - \dot{\eta}_1(t_0) \eta_1(t_0)).
\end{equation}
We would now like to use the path integral formula \eqref{eq:GaussianPI} such that we can Legendre transform the result to the effective action. 

First, as a mean field $q(t)$ is assumed to be satisfying the sourced equation of motion $E[q] + J + q \cdot R = 0$, such that the linear bulk term vanishes. We still have a linear boundary term though, and if that does not vanish, we have a non-zero $B$-term in formula \eqref{eq:GaussianPI}. 
Recall that $\eta$ reflects the quantum fluctuations around the mean field, just as explained around \eqref{eq:shiftedAction} and \eqref{eq:vacuumFluct}, if $q$ represents the mean field, then 
\begin{equation}
    \expval*{\hat{Q}(t)} = q(t), \qquad \expval{\hat{\eta}(t)} = 0.
\end{equation}
Nevertheless, the important observation is that the state information should be encoded in the mean fields and not in the fluctuations around it -- the fluctuations should not influence the state. Hence, $\eta_a(t_0) = 0$ is a necessary consistency condition, also following from had we started from the restricted path integral $\eqref{eq:PI}$. Accordingly, all boundary terms drop out. Then the path integral is as before and the same functional form of the 2PI effective action \eqref{eq:2PI} is achieved with one additional change.

From \eqref{eq:secondExpansion}, we see that the initial density matrix necessitates the shift 
\begin{equation}
    D^{-1} \to D^{-1} + \Sigma_0,
\end{equation}
which in turn means \eqref{eq:substitution} becomes 
\begin{equation}
    \label{eq:shiftedG-}
    G^{-1} = D^{-1} + \Sigma_0 -iR.
\end{equation}
This influences the Kadanoff--Baym equation \eqref{eq:KadanoffBaymn} to include the $\Sigma_0$-term. We will later see that since $\Sigma_0$ is only defined for the initial time, it will set the initial conditions for $G$ in accordance with the state parameters in the initial density matrix.

This is an important realisation, because it means that the $G$ appearing inside the loop diagrams in $\Gamma_n[q,G]$ is the propagator whose initial conditions are correlated with the initial state. It was argued in \cite{Calzetta:2008iqa} that initial-time singularities appear whenever this correlation is not satisfied. Hence, our proposal of including the initial density matrix in the effective action resolves this issue.

The final expression for the 2PI effective action to $n$-loop order is thus
\begin{equation}
    \label{eq:gaussianPIAction}
    \Gamma^{\text{$n$-loop}}[q, G] = S_\mathcal{C}[q] -i\ln \mel{q_1,t_0}{\rho}{q_2,t_0} + \frac{1}{2} i \Tr_\mathcal{C}(\ln G^{-1} + D^{-1} G + \Sigma_0 G) +\Gamma_n[q, G].
\end{equation}
This will be our input for the variational principle.

\subsection{1PI symplectic form}

For the 1PI effective action $\Gamma[q]$, the hierarchy of Sect.~\ref{sect:nPI} tells us it is sufficient to look at the leading-order contributions. Therefore, we choose a Gaussian pure state of the form $\rho = \dyad{\Psi}$ with
\begin{equation}
    \label{eq:GaussianState}
    \Psi(q) = (\pi/\mathrm{Re}(\alpha))^{-1/4} \exp(-\frac{\alpha}{2} (q - q^0)^2   
     + i p^0(q-q^0)).
\end{equation}
It is sufficient to let $\alpha \in \mathbb{C}_0$ as it is of order $\hbar$ and only consider $\lambda \equiv (q^0, p^0)$ to represent the state parameters. 
In the 2PI case, $\alpha$ will be a general complex state parameter related to the propagator. 

The full 1PI effective  action following from the Schwinger--Keldysh construction, including higher-order contributions can be deduced from \eqref{eq:gaussianPIAction} to be
\begin{equation}
    \label{eq:1PIexample}
    \begin{split}
    \Gamma[q] &= S[q_1] - S[q_2] + \frac{1}{2}i \alpha_1 (q_1(t_0) - q_1^0)^2 + \frac{1}{2}i \alpha_2^* (q_2(t_0) - q_2^0)^2
    \nonumber \\
    &\quad + p_1^0 (q_1(t_0) - q_1^0) - p_2^0 (q_2(t_0) - q_2^0) + \frac{1}{2}i\Tr_\mathcal{C}(G_0) + \Gamma_2[q],
    \end{split}
\end{equation}
to leading order we may ignore the last two terms. Note that we have chosen the parameters on both branches to be different $\lambda_1 \neq \lambda_2$, which in turn means $\rho = \ket{\Psi_1} \bra{\Psi_2}$. Then, of course, the mean fields would not be genuine  expectation values. Nevertheless, we will see that they do become expectation values when taking the coincidence limit. 

A full variation of all dynamical fields and state parameters is then 
\begin{align}
    \label{eq:1PIvariation}
        \delta \Gamma[q] &= \int E[q_1] \delta q_1 - \int E[q_2]\delta q_2 \\ &\quad + m \dot{q}_1(t_f) \delta q_1(t_f) - m \dot{q}_1(t_0) \delta q_1(t_0) 
        - m \dot{q}_2(t_f) \delta q_2(t_f) + m \dot{q}_2(t_0) \delta q_2(t_0) \nonumber \\
        &\quad + i \alpha_1 (q_1(t_0) - q_1^0) \delta q_1(t_0)  + i \alpha_2^* (q_2(t_0) - q_2^0) \delta q_2(t_0)
        + p_1^0 \delta q_1(t_0) - p_2^0 \delta q_2(t_0) \nonumber \\
        &\quad - i \alpha_1 (q_1(t_0) - q_1^0) \delta q_1^0  -  i \alpha_2^* (q_2(t_0) - q_2^0) \delta q_2^0
        - p_1^0 \delta q_1^0 + p_2^0 \delta q_2^0  \nonumber \\
        &\quad + (q_1(t_0) - q_1^0) \delta p_1^0 - (q_2(t_0) - q_2^0) \delta p_2^0
\end{align}
where $E[q_a]$ are the standard bulk equations of motion for $q_a$.

We start by identifying the boundary equations of motion after a first variation, i.e.~anything multiplied by $\delta q_a(t_i)$ There will be two sources: the integration by parts in $S[q_i]$ and the terms which are already on the boundary containing the state parameters. They are all on the second and third line of \eqref{eq:1PIvariation}.
We gather the following terms
\begin{subequations}
    \begin{align}
    &m\dot{q}_1(t_f) \delta q_1(t_f) - m \dot{q}_2(t_f) \delta q_2(t_f) \\\
    &+ (-m\dot{q}_1(t_0) + i \alpha_1 (q_1(t_0) - q_1^0) + p_1^0) \delta q_1(t_0) \label{eq:1PIboundary1} \\
    &+(m \dot{q}_2(t_0) + i \alpha^*_2 (q_2(t_0) - q_2^0) - p_2^0 )\delta q_2(t_0).
    \label{eq:1PIboundary2}
    \end{align}
\end{subequations}
Since these are boundary equations of motion, where the sources $J_a$ vanish, these are already satisfied through the construction of $\Gamma$, so the boundary fields are automatically on-shell. Let us see what this implies. 

First of all, the contour is defined such that always $q_1(t_f) = q_2(t_f)$, i.e.~the gluing conditions. In particular, variations must always respect these, so $\delta q_1(t_f) = \delta q_2(t_f)$. Then the first line implies that $\dot{q}_1(t_f) = \dot{q}_2(t_f)$ as well, gluing the momenta together. In terms of the SK coordinates, this amounts to 
\begin{equation}
    q_-(t_f) = 0 = m \dot{q}_-(t_f).
\end{equation}
These were previously found in \cite{Horowitz:2026pbz,Horowitz:2026forth} as well. In those works, it is explained how solving the bulk equation of motion for $q_-(t)$ together with these initial conditions then implies $q_-(t) = 0 = \dot{q}_-(t)$ is the unique solution.
In fact, one can directly conclude this due to the absence of gauge symmetry in our model, thereby implying that fixed initial conditions yield unique solutions. Since the last equation provides the initial conditions, determinism then implies it must be unique.
This solution amounts to undoing the doubling, and going to the coincidence limit $q_1(t) = q_2(t)$ for all values of $t$. As we saw in Sect.~\ref{sect:coincidence}, the coincidence limit is reached when setting $J_1 = J_2$, equivalent to letting $q_-$ go on-shell $E[q_-] = 0$. So, these findings are compatible with those from before.

The remaining boundary equations of motion are \eqref{eq:1PIboundary1} and \eqref{eq:1PIboundary2}
\begin{equation}
    p_1^0 = m\dot{q}_1(t_0) - i \alpha_1 (q_1(t_0) - q^0_1), \qquad p_2^0 = m\dot{q}_2(t_0) + i \alpha_2^* (q_2(t_0) - q_2^0)
\end{equation}

In these expressions, the mean fields $q_a(t_0)$ and $\dot{q}_a(t_0)$ are generally complex. One can assure that they become real fields in the coincidence limit \cite{Calzetta:2008iqa}.
For the coming arguments, this reality condition will be important. So, we would need to take the coincidence limit, i.e.\ undo the doubling, after performing a first variation of the action, just as in \cite{Galley:2012hx}. This makes sense physically
as we are interested in the original theory, not the doubled one. The latter is a convenient way of getting the right equation, and taking this limit before varying would make the action collapse to zero.

With the reality assured, we split these conditions in a real and imaginary part, then for the imaginary part 
\begin{equation}
    i \mathrm{Re}(\alpha_a) (q_a(t_0) - q_a^0) = 0
\end{equation}
This implies $q_a(t_0) = q_a^0$, setting the initial conditions for both fields. Then the remaining boundary equations of motion are 
\begin{equation}
    p_a^0 = m \dot{q}_a(t_0),
\end{equation}
setting the initial momenta for the fields.

Note that we are in the coincidence limit for which $q_-(t) = 0$ to ensure these results.
In particular, this must remain true at $t = t_0$. The boundary conditions above are then only compatible with the coincidence limit when $\lambda_1 = \lambda_2$, and thus when they represent genuine expectation values. To summarise
\begin{equation}
    \label{eq:boundaryEoMq}
    q_1(t_0) = q^0 = q_2(t_0), \qquad m \dot{q}_1(t_0) = p^0 =  m \dot{q}_2(t_0).
\end{equation}
In App.~\ref{app:initial} we show how from the SK generating function the same conclusion can be obtained in the coincidence limit if $\lambda_1 = \lambda_2$. This is also consistent with the view from expanding around the mean field in the restricted path integral \eqref{eq:PI}, where the initial values of the mean field are fixed by the boundary conditions and the initial values of the fluctuations are zero, discussed around \eqref{eq:vacuumFluct}.

Due to these results, we can ignore those variations in \eqref{eq:1PIvariation} proportional to $q_a(t_0) - q_a^0$ after imposing the gluing conditions and going to the coincidence limit, denoted by a $\hatequal$. We obtain 
\begin{equation}
    \label{eq:potentialIntermed}
    \delta\Gamma  \hatequal \int_{t_0}^{t_f} E[q_+]\delta q_- +p_2^0\delta q_2^0-p_1^0\delta q_1^0 \hatapprox_\partial \int_{t_0}^{t_f} E[q_+]\delta q_- -p(t_0)\delta q_-(t_0)\,,
\end{equation}
where $E[q_+]$ is the equation of motion in SK coordinates, though because we are in the coincidence limit, it becomes the usual classical equation of motion.

Recall that due to the sources vanishing on the boundary and \eqref{eq:conjugateLegendre}, the boundary equations of motion are always satisfied, so we do not need a special symbol for its restriction.
If we genuinely pull back, denoted by $\approx_\partial$, then $\delta q_a(t_0) = \delta q_a^0$, such that the tangential directions which would lead to variations away from this subspace vanish.
Also, note that we have only restricted to the $q_-=0$ solution space, we have not yet pulled back to it. If we had pulled back, then additionally $\delta q_- \hatapprox 0$, and the remaining bulk equation of motion would become redundant. For the same reason, $\delta q^0_-$ does not vanish for the restriction even though $q_-^0 = 0$.

We can now finally identify the presymplectic potential through \eqref{eq:SKStokes} and  \eqref{eq:contourPotential}
\begin{equation}
     \delta\Gamma \hatapprox_\partial \int_{t_0}^{t_f} E[q_+]\delta q_- + \int_\mathcal{C} \dd{\theta},
\end{equation}
and from this, one would identify
\begin{equation}
    \theta = p \delta q \qquad \Rightarrow \qquad \omega = \delta p \delta q.
\end{equation}
To prove this explicitly, we write 
\begin{equation}
    \label{eq:contourTheta}
    \begin{split}
        \int_\mathcal{C} \dd (p \delta q) &= \int_{t_0}^{t_f} \dd (p_+ \delta q_- + p_- \delta q_+) \\
        &= - p_+(t_0) \delta q_-(t_0)  - p_-(t_0) \delta q_+(t_0)  \hatequal - p_+(t_0) \delta q_-(t_0).
    \end{split}
\end{equation}
First of all, note that due to the gluing conditions $p_-(t_f) = 0 = \delta q_-(t_f)$. This is also the reason why in \eqref{eq:potentialIntermed} there is no presymplectic potential term which could have been identified with $\theta_1(t_f) - \theta_2(t_f)$. This is by definition of the contour, before doing any restriction or pullback. Second, because of the boundary equations of motion in the coincidence limit \eqref{eq:boundaryEoMq}, $p_-(t_0) = 0$ and $p_+(t_0) = p(t_0)$.

Taking a second variation of \eqref{eq:potentialIntermed} and pulling back to the full solution space yields
\begin{equation}
    \label{eq:1PIomegaConserv}
    \delta^2 \Gamma \approx 0 \qquad \Rightarrow \qquad \int_\mathcal{C} \dd \omega = \omega_2(t_0) - \omega_1(t_0) \approx 0.
\end{equation}
This denotes that on-shell of all variables, the doubling of degrees of freedom is redundant. Instead of two canonical pairs, one can work with either $(q_1,p_1)$ or $(q_2,p_2$), as they are dynamically identified, and henceforth call them simply $(q,p)$.

Let us now discuss conservation of the presymplectic form. Since both canonical pairs solve the same equations of motion with the same initial data, in the coincidence limit, it suffices to restrict to one of the two pairs and study the conservation there. Performing this procedure for \eqref{eq:1PIexample} by varying with respect to the forward branch only, one finds
\begin{equation}
    \begin{split}
    \delta \Gamma[q_1] &\hatequal \int_{t_0}^{t_f} E[q_1] \delta q_1 + p_1(t_f) \delta q_1(t_f) - p_1(t_0) \delta q_1^0 \\&
    \hatapprox_\partial \int_{t_0}^{t_f} E[q_1] \delta q_1 + p_1(t_f) \delta q_1(t_f) -  p_1(t_0) \delta q_1(t_0),
    \end{split}
\end{equation}
from which $\theta_1 = p_1 \delta q_1$ can be identified. Then following the same derivation as for \eqref{eq:omegaConserv}, one finds for a fully on-shell variation that $\omega_1(t_0) \approx \omega_1(t_f)$, meaning that the form is conserved on the whole forward branch. Furthermore, recall that $\omega_1\approx\omega_2\approx\omega$.

Finally, in order to construct a phase space, we need to quotient by the vectors lying in the kernel of $\omega$ to obtain a true symplectic form $\Omega$. For the case at hand, these are all field (or rather history) space vectors which have support away from the chosen time instance $t_0$ as long as we are off-shell. On-shell instead, this would not be necessary, because the equations of motion would already restrict which variations are consistent with it. Off-shell, the histories are a priori arbitrary and would thus need data for all instances of time to be described. When we quotient by variations which leave the data at a fixed $t$ invariant, the resulting space is entirely parametrised by data fixed at $t$; coinciding with the on-shell picture (see \cite{Lee:1990nz,Carrozza:2021gju} for discussion of the classical case). Note that for the moment we need not yet worry about the Poisson manifold nature of the effective canonical quantum phase space, as here we only recover its classical limit, which is a symplectic space.

After quotienting with these field space vectors when off-shell, or by going on-shell, the time instance can be chosen arbitrarily and we obtain 
\begin{equation}
    \label{eq:thetaCl}
    \Omega = \delta p \delta q,
\end{equation}
where $p := m \dot{q}$ is identified as the canonical conjugate to $q$. We thus end up with the canonical coordinates $(q,p)$ for the expectation values just as in the canonical quantum phase space.

\subsection{2PI symplectic form}

We start from the same Gaussian pure state \eqref{eq:GaussianState} but let $\alpha$ vary, consisting of two parameters, in the Jackiw--Kerman representation
\begin{equation}
    \alpha = \frac{1}{2 G^0} - 2i\Pi^0.
\end{equation}
The overall initial density matrix is then 
\begin{equation}
    \label{eq:initial2PI}
    \begin{split}
    \ln(\Psi^*[q_2(t_0)]\Psi[q_1(t_0)]) = &-\frac{1}{2}\mqty(q_1(t_0) - q_1^0 & q_2(t_0) - q_2^0) \Sigma_0 \mqty(q_1(t_0) - q_1^0 \\ q_2(t_0) - q_2^0)  \\ 
    &+ ip_1^0 (q_1(t_0) - q_1^0) - i  p_2^0 (q_2(t_0) - q_2^0) - \frac{1}{4}\ln((2\pi)^2 G_1^0 G_2^0),
    \end{split}
\end{equation}
with
\begin{equation}
    \Sigma_0(t,t') = \delta(t-t_0)\delta(t'-t_0) \Sigma_0, \qquad \Sigma_0 = \mqty(\frac{1}{2G_1^0} - 2i \Pi_1^0 & 0 \\ 0 & \frac{1}{2G_2^0} + 2i \Pi_2^0) \equiv \mqty(\alpha_1 & 0 \\ 0 & \alpha_2^*) .
\end{equation}
We again allowed for $\lambda_1 \neq \lambda_2.$
We acquire the following 2PI effective action from \eqref{eq:gaussianPIAction}
\begin{equation}
    \begin{split}
    \Gamma[q,G] &= S[q_1] - S[q_2] + \frac{1}{2}i \alpha_1 (q_1(t_0) - q^0)^2 + \frac{1}{2}i \alpha_2^* (q_2(t_0) - q_2^0)^2
    \\
    &\quad + p_1^0 (q_1(t_0) - q_1^0) - p_2^0 (q_2(t_0) - q_2^0) + \frac{1}{4}i\ln((2\pi)^2 G_1^0 G_2^0) \\
    &\quad + \frac{1}{2}i\Tr_\mathcal{C}(\ln G^{-1} + D^{-1}G + \Sigma_0 G) + \Gamma_2[q,G],
    \end{split}
\end{equation}
The final term $\Gamma_2[q,G]$ contains bubble diagrams which for a polynomial potential $V(q)$ will not contribute any boundary terms, it is additionally at least of order $\hbar^2$. For those reasons, we may ignore it.

The same steps can now be performed as in the 1PI case. Observe that the classical symplectic potential can immediately be identified to be \eqref{eq:thetaCl} through the same steps as the 1PI case. The only additional terms which contain 2PI parameters are the terms stemming from a variation of $\alpha_a$. However, those come with a prefactor of $(q_a(t_0) - q_a^0)^2$ which, as we have established, eventually vanishes due to the boundary equations of motion. Hence, we can completely shift focus to the new second-order terms.

We gather the terms which stem from varying $G$ and $(G_a^0,\Pi_a^0)$ while dropping the ones we mentioned above
\begin{align}
    \label{eq:2PIvariationIntermed}
    \delta_{G,\alpha} \Gamma[q,G] &=
    \frac{1}{2}i \Tr_\mathcal{C}((-G^{-1} + D^{-1} + \Sigma_0)\delta G) \\
    &\quad + \frac{1}{4}i (\delta \ln G_1^0 + \delta \ln G_2^0) - \frac{G_{11}}{4 G_1^0} i  \delta \ln G_1^0 - \frac{G_{22}}{4 G_2^0} i  \delta \ln G_2^0 + G_{11} \delta \Pi^0_1 - G_{22} \delta \Pi^0_2. \nonumber
\end{align}

Note that this variation gives an equation of motion $G^{-1}$, which will eventually lead to boundary terms when turned into an equation of motion for $G$ as discussed around \eqref{eq:KadanoffBaymn}. Using \eqref{eq:shiftedG-} and the derivation of the Kadanoff--Baym equation \eqref{eq:KadanoffBaymn}, we investigate
\begin{equation}
    iD^{-1} G(t,t') + \delta(t-t_0) G(t_0,t') i\Sigma_0 = i\delta(t-t') - \int \dd{\tau} R(t,\tau) G(\tau,t'),
\end{equation}
where we dropped the self-energy contribution $\Sigma$ \eqref{eq:selfEnergy} which is of higher order.

Recall that $G$ is really a distribution, as such its equations of motion should be understood in the weak sense, i.e.~integrating against test functions $u(t)$. So, let us integrate the Kadanoff--Baym equation against a test function with support only near $t = t_0$ on the forward branch where the source $R$ vanishes. Then after an integration by parts, and pushing $t' \to t_0$ one finds for the $(11)$-component
\begin{equation}
    \begin{split}
    &\left(m \dv{t} G_{11}(t,t_0) |_{t=t_0}  - iG(t_0,t_0) (\Sigma_0)_{11}  + i \right) u_1(t_0) \\
    &- \int_{t_0}^{t_f} \dd{t} \left(m \dv{t} G_{11}(t,t_0) \dot{u}_1(t) - V'' G_{11}(t,t_0) u_1(t) \right)
    = 0,
    \end{split}
\end{equation}
where $G(t,t)$ is the diagonal part shared by all $G_{ab}$ with $a,b = 1,2$.
The boundary equation of motion is simply what is multiplied by $u_1(t_0)$ on the first line. 
We can split this equation into a real and imaginary part by splitting the propagator in its two independent real-valued functions $F$ and $\rho$ \eqref{eq:Gsplit}
\begin{equation}
    G_{11}(t,t_0) = F(t,t_0) - \frac{1}{2} i \rho(t,t_0) = G_{21}(t,t_0),
\end{equation}
which works in the coincidence limit as defined in Sect.~\ref{sect:2PIcoinc} in order to satisfy \eqref{eq:physicalG}.
Note that since $t \geq t_0$, even in the limit where we approach $t \to t_0$ from the right, $\sign(t-t_0) = 1$, therefore we find the equations
\begin{equation}
        \label{eq:2PIboundaryFrho}
        m \dv{t} F(t,t_0) |_{t=t_0} = 2 G(t_0,t_0) \Pi^0_1, \qquad 
        \frac{1}{2} m \dv{t} \rho(t,t_0)|_{t=t_0} = 1 - \frac{G(t_0,t_0)}{2G_1^0}.
\end{equation}

Let us analyse the second equation first.
Instead of the equation of motion for the (11)-component, had we picked the (12)-component for which $(\Sigma_0)_{12} = 0$, the corresponding equation of motion would be 
\begin{equation}
    m \dv{t} \rho(t,t_0)|_{t=t_0} = \frac{G(t_0,t_0)}{G_1^0}.
\end{equation}
Hence, it follows that both equations can only be satisfied simultaneously when 
\begin{equation}
    G(t_0,t_0) = G_1^0.
\end{equation}
This yields and equation for $\rho$ which is state-independent and fixed, in accordance to $\rho$ essentially being the commutator expectation value satisfying \eqref{eq:rhoDiagonal}. 

Of course, note that the equation for the $(22)$-component would have given a similar condition now with $G_2^0$. For this to work, $G_1^0 = G_2^0\equiv G^0$. So, equal state parameters on the forward and backward branch. This also follows because the diagonal value of $G_{ab}$ is the same for all components.

The first equation of \eqref{eq:2PIboundaryFrho} then reduces to 
\begin{equation}
    \label{eq:Pidefinition}
    \Pi(t_0) = \frac{m \dv{t} F(t,t_0) |_{t=t_0}}{2 G(t_0,t_0)} \equiv \frac{m \dv{t} G(t,t_0) |_{t=t_0}}{2 G(t_0,t_0)}\equiv \frac{m \dot{G}^0}{2 G^0} = \Pi^0.
\end{equation}
Of course, due to the symmetry of $F$, one could also have written 
\begin{equation}
    \frac{1}{2} m \left(\dv{t} + \dv{t'}\right) F(t,t') |_{t=t'=t_0} = 2 G^0 \Pi^0,
\end{equation}
which is the expression in \cite{Berges:2004yj}. Comparing to the canonical setting \eqref{eq:JackiwForm}, we identify
\begin{equation}
    G^0 \equiv (\Delta q)^2, \qquad 2G^0 \Pi^0 \equiv \Delta(qp),
\end{equation}
which is consistent with our expectation in \eqref{eq:Fcanonical}.

Since $F(t,t')$ is symmetric, it follows that on the diagonal 
\begin{equation}
    \dv{t} F(t,t') |_{t=t'} = \dv{t'} F(t,t') |_{t=t'},
\end{equation}
such that in particular
\begin{equation}
    m^2 \dv{t} \dv{t'} F(t,t') |_{t=t'=t_0} = m \dv{t} \Delta (qp)(t,t') |_{t=t'=t_0} = (\Delta p)^2.
\end{equation}
Then the value of $U$ in terms of $F$ can be determined, and when the set of initial state parameters $((\Delta q)^2, (\Delta p)^2, \Delta(qp))$ satisfies the uncertainty relation $U = 1/4$ for a coherent state, the propagator will satisfy \eqref{eq:uncertaintyG} at the initial time.

Note that we could have also considered the boundary equation of motion at $t_f$ by pushing $t' \to t_f$ first, resulting in 
\begin{equation}
        \label{eq:boundaryEOMGfinal}
        iD^{-1} G(t,t_f) + \delta(t-t_0) G(t_0,t_f) i\Sigma_0 = i\delta(t-t_f).
\end{equation}
Now if one integrates around $t=t_f$, then the $\Sigma_0$-term would not contribute, leading to the usual gap equation, i.e.~discontinuity in $G$ at the boundary being unity, usually satisfied by the solution being in terms of an absolute value.
In particular for the real part of $G$, i.e.~$F$, it implies the gluing conditions for $F$ as one gets that its first derivative at the final point is zero, setting $F_{11} = F_{22}$ there. The discontinuity then goes into the commutator $\rho$ whose first derivative should indeed be unity which is a state-independent condition.

With the boundary equations of motion once more giving us the state parameters in terms of the dynamical fields at the boundary, we find for the variation \eqref{eq:2PIvariationIntermed} that 
\begin{equation}
    \delta_{G,\alpha} \Gamma[q,G] \hatequal \frac{1}{2} i \Tr_\mathcal{C}(E[G]\delta G) + G_{11}(t_0,t_0) \delta \Pi^0_1 - G_{22}(t_0,t_0) \delta \Pi^0_2,
\end{equation}
again restricted but not pulled back to the boundary equations of motion yet. Pulling back to the boundary equations of motion, we find
\begin{equation}
    \int_\mathcal{C} \dd \theta_q = G_{11}(t_0,t_0) \delta \Pi_{11}(t_0,t_0) - G_{22}(t_0,t_0) \delta \Pi_{22}(t_0,t_0) = G(t_0,t_0) \delta \Pi_{--}(t_0,t_0).
\end{equation}
Defining $\Pi_{ab}(t,t)$ through the identification \eqref{eq:Pidefinition}, we can write out explicitly
\begin{equation}
    \begin{split}
        \int_\mathcal{C}\dd( G  \delta \Pi) &= \int_\mathcal{C} \dd(G_{++} \delta \Pi_{--} + G_{+-} \delta \Pi_{-+} + G_{-+} \delta \Pi_{+-} + G_{--} \delta \Pi_{++}) \\
        &\hatequal  \int_\mathcal{C} \dd(G_{++} \delta \Pi_{--}) = - G(t_0,t_0) \delta \Pi_{--}(t_0,t_0).
    \end{split}
\end{equation}
In this expression, we used that the coincidence limit for the bilocal source enforces $G_{--} = 0$, as explained in Sect.~\ref{sect:2PIcoinc}, and that on the diagonal $G_{ab}(t,t) = F(t,t)$ for all $a,b =1,2$, such that $G_{-+}(t,t) = 0 = G_{+-}(t,t)$. Furthermore, the gluing for $F(t,t)$ is preserved if $\delta \Pi_{--}(t_f,t_f) = 0$, as the first derivative is zero there, which we concluded below \eqref{eq:boundaryEOMGfinal}.
Then we can indeed identify
\begin{equation}
    \theta_q = - G(t_0,t_0) \delta \Pi(t_0,t_0) \qquad \Rightarrow  \qquad \omega_q = \delta \Pi(t_0,t_0) \delta G(t_0,t_0).
\end{equation}

The final off-shell $\Omega_q$ is then obtained again by quotienting with field-space vectors having support away from the initial time. Instead of $t_0$, we could do this for any $t$, but we will only show on-shell conservation later. 

Combining with the 1PI result, we thus obtain the total symplectic form 
\begin{equation}
    \label{eq:fullForm}
    \begin{split}
    \Omega &= \delta p \delta q + \delta \Pi \delta G \\
    &= \delta p \delta q + \frac{1}{2(\Delta q)^2} \delta \Delta(qp) \delta (\Delta q)^2.
    \end{split}
\end{equation}
Where in the last line we wrote $\Omega_q$ in canonical variables, since we established that the parameters/diagonal parts of the dynamical fields are essentially the second-order moments from the canonical settings. This agrees with \eqref{eq:MartinForm} from \cite{Berglund:2020har}. That is, it agrees with the symplectic structure for leaves of the effective canonical quantum phase space at semiclassical order, which is one of the consistency conditions we set out to prove. While a priori this only gives one of the brackets \eqref{eq:momentsBrackets}, the other brackets can, in fact, be found through taking time derivatives as explained in Sect.~\ref{sect:moments}. Recall that we are working on the extremal leaf of coherent pure states $U = 1/4$, which allows us to eliminate one second-order moment in favour of the fixed Casimir $U$, and is a symplectic leaf. 

Let us now discuss the spacetime closedness  of this form. In principle, one would expect to be able to show conservation of $\Omega_q$ following the same steps as in equation \eqref{eq:1PIomegaConserv}, which we will prove in future work. Here, we content ourselves with a more direct proof, making use of the equations of motion for the second-order moments \eqref{eq:eomVariance} and \eqref{eq:eomMoments} when we restrict ourselves to a harmonic potential.\footnote{One can generalise this to an arbitrary polynomial potential if one takes into account the truncation to second-order such that terms like $(\Delta q)^3$ are ignored.}
One finds that
\begin{equation}
    \label{eq:dtOmega}
    \dd \Omega_q  = \dv{\Omega_q}{t} \dd{t} \approx \frac{\delta (\Delta q)^2}{2 m (\Delta q)^2} \left(\delta (\Delta p)^2 - 2 \frac{\Delta (qp)}{(\Delta q)^2}\delta \Delta(qp) \right) \dd{t}. 
\end{equation}
The term between brackets can be related to a variation of the Casimir $U$, namely \eqref{eq:U}
\begin{equation}
    \delta U = (\Delta p)^2 \delta (\Delta q)^2 + (\Delta q)^2 \delta (\Delta p)^2 - 2 \Delta(qp) \delta \Delta(qp),
\end{equation}
such that insertion in \eqref{eq:dtOmega} yields
\begin{equation}
    \dd \Omega_q \approx \frac{1}{2m((\Delta q)^2)^2} \delta (\Delta q)^2 \delta U\dd t.
\end{equation}
As long as $\delta U \approx 0$, the symplectic form is conserved on-shell, which is certainly true in our case since we are limited to the extremal leaf of coherent pure states. 

This argument also works had we not restricted $U$ to the particular level set associated to coherent pure states.
While we find that $\Omega_q$ is not conserved over the total manifold of states, it is conserved over submanifolds for which $U$ is a constant, such as the submanifold of coherent pure states. This makes sense: the whole manifold of states, described by 5 degrees if freedom is a degenerate Poisson manifold which does not even admit a symplectic 2-form to begin with, so we cannot ask questions like conservation of it. However, we can define a symplectic foliation by introducing $U$ through the uncertainty relations. This extra equation eliminates one degree of freedom, bringing the total to an even number. This is also what we observed in the canonical setting of Sect.~\ref{sect:moments}. Hence, symplectic leaves are characterised by their value for $U$ and field variations which remain within a leaf have $\delta U = 0$ such that $\Omega_q$ per leaf is indeed conserved on-shell. Since $U$ is related to the purity \eqref{eq:purity}, this is demanding that field variations should leave the purity invariant. 
This is exactly the same symplectic structure with foliation in the level sets of $U$ which was found in \cite{Berglund:2020har}.

\subsection{Berry curvature and the symplectic form}

If one recalls the Berry curvature computation of Sect.~\ref{sect:berry}, then one should notice that the symplectic form \eqref{eq:fullForm} we obtained coincides with the Berry curvature \eqref{eq:berryCurv}. This is not an entirely surprising result. Recall that the boundary equations of motions, such as \eqref{eq:boundaryEoMq} and \eqref{eq:2PIboundaryFrho}, relate the initial values of the fields to the state parameters of the initial density matrix. In particular, when pulled back to this boundary solution space, we get for instance $\delta q_a^0 = \delta q_a(t_0)$ and $\delta G^0_a = \delta G_{aa}(t_0,t_0)$, explicitly equating a state variation to a variation of the dynamical field at the initial time. Since such variations lead to the Berry connection and symplectic potential, respectively, it is not surprising they give the same object. Our formalism makes it clear how the Berry connection and the symplectic potential are related by incorporating both within a single quantum variational principle.
See also \cite{Belin:2018fxe,Kirklin:2019ror,Bhattacharya:2025cld} for discussions on this in field theories. However, recall that these works pertain to obtaining the classical symplectic structure of gravity theories from the Berry connection of a matter QFT in a certain limit. By contrast, here, our result identifying the Berry curvature with the symplectic structure extends to including quantum fluctuations.

Of course, this worked because we started with the same state: compare \eqref{eq:initial2PI} with \eqref{eq:berryWavefunc}. Likewise, one can ask whether there is an ambiguity like the $\mathrm{U}(1)$ gauge symmetry of the Berry connection \eqref{eq:BerryAmbigu} which also applies to our formalism. The answer is affirmative.

Take \eqref{eq:GaussianState} and apply a transformation to a single state as 
\begin{equation}
    \Psi(q) \to e^{-i\chi q^0 p^0} \Psi(q),
\end{equation}
with $\chi \in \mathbb{R}$. This yields the shift 
\begin{equation}
    \Gamma[q] \to \Gamma[q] - \chi_1 q_1^0 p_1^0 + \chi_2 q_2^0 p_2^0,
\end{equation}
and thus additional variations. Note that to be consistent we should also include the variations $\delta \chi_a$, but these cancel each other in the end.
This induces the shift \eqref{eq:potentialIntermed}
\begin{equation}
    p_2^0 \delta q_2^0 - p_1^0 \delta q_1^0 \quad \to \quad (1+\chi_2) p_2^0 \delta q_2^0 - (1+\chi_1)p_1^0 \delta q_1^0 - \chi_1 q_1^0 \delta p_1^0 + \chi_2 q_2^0 \delta p_2^0.
\end{equation}
Going to the coincidence limit for which $\lambda_1 = \lambda_2$, and pulling back to the boundary equations of motion such that the variations can be identified with the variations of the initial values of the fields, we obtain
\begin{equation}
    -p(t_0) \delta q_-(t_0) \quad \to \quad -(1+\chi)p(t_0) \delta q_-(t_0) - \chi q(t_0) \delta p_-(t_0),
\end{equation}
which through \eqref{eq:contourTheta} eventually implies
\begin{equation}
    \theta \to \theta + \chi \delta (qp),
\end{equation}
which is the same as \eqref{eq:BerryAmbigu}.
In particular, we can choose $\chi = 1/2$ to obtain the symmetric variant of the symplectic potential 
\begin{equation}
    \theta' = \frac{1}{2}(p \delta q - q \delta p),
\end{equation}
just like in the Berry computation.

In fact, this symmetric variant could be argued to be somewhat more intuitive in our case since we have an initial value problem instead of a boundary value problem. Recall our intuitive argument for the doubling from the Introduction. We concluded that to recover determinism, we would need to fix the initial position and initial velocity. With the symplectic potential $\theta'$, fixing those variations would indeed set it to zero. Of course, our original $\theta$ would also vanish if we fixed the position, but the symmetric form makes full use of the fixed initial data.

Finally, let us mention that there is another way to get the symmetric variant instead of the usual symplectic potential. Instead of starting with an action using \eqref{eq:mechL}, if one would use the following form instead
\begin{equation}
    L = - \frac{1}{2} m q \ddot{q} - V(q),
\end{equation}
related to \eqref{eq:mechL} by using the Leibniz rule and discarding the total derivative term, one would find the symmetric symplectic potential instead  using the classical covariant phase space or our quantum variational principle.

\section{Conclusion \& Discussion}

We started our inquiry with motivating the goal for combining the effective canonical quantum phase space \cite{EffectiveEq1, EffectiveEq2,EffectiveConstr, EffectiveConstrRel, Bojowald:2009jk, EffectivePoT1, EffectivePoT2, Hohn:2011us, SemiclassicalLie} with the covariant phase space \cite{Witten_Crnkovic,Lee:1990nz, Wald:1993nt, Jacobson:1993vj, Wald:1999wa, Iyer:1994ys, Iyer:1995kg}: to create effective tools to study symmetries, subregions, etc., for field theories and gravity in the semiclassical regime. This requires us to construct a variational principle associated to some action.

To achieve this, we identified three key properties: \textbf{(a)} the action should include state information, \textbf{(b)} all $n$-point function should be independent dynamical fields and \textbf{(c)} they should represent genuine expectation values. 
We concluded that the natural object to consider combining all three properties is the nPI effective action \cite{PhysRevD.10.2428,Berges:2004pu,Berges:2004yj} in the Schwinger--Keldysh formalism \cite{Schwinger:1960qe,Keldysh1964,Vernon:1959vsj,CALDEIRA1983587}.

A peculiarity of this formulation is that it requires a closed time path, i.e.\ evolution from an initial time to a final time and then back to the initial time. 
With the boundary values now referring to quantities at the initial time twice, we actually obtain an initial value problem. These considerations necessitated a doubling of the original degrees of freedom.
Nevertheless, we found that the `undoubling' is achieved by one of the equations of motion, also called the coincidence limit. Hence, at the end of the day, the physical situation is recovered, just as in \cite{Galley:2012hx,Horowitz:2026pbz,Horowitz:2026forth}, which however neither considered a phase space, nor the inclusion of quantum corrections.

Subsequently, we formulated our variational principle using the nPI effective action in SK notation. Variation is with respect to both the effective fields and the state parameters at the initial time coming from the initial density matrix insertion in the original path integral, then followed by taking the coincidence limit to undo the doubling. From these variations, one can identify the boundary contributions, leading to boundary equations of motion which are automatically on-shell due to the stationarity conditions \eqref{eq:stationarity} and the vanishing of the sources on the boundary. These boundary equations of motion correlate the state parameters of the initial density matrix with the initial values of the dynamical fields. Furthermore, this resolves the issue put forward in \cite{Calzetta:2008iqa} that initial time singularities appear when there is no such correlation. 

Before pulling back to the coincidence limit, which would otherwise kill the whole variation, we ended up with a term representing the bulk equation of motion for the remaining physical degrees of freedom and the remaining boundary terms which can be identified with the presymplectic potential.

The above strategy was applied to the case of a generic mechanical Lagrangian with an initial Gaussian density matrix consisting of two squeezed coherent pure states. The resulting symplectic form for the classical variables agreed with the classical result, while the form for the second-order moments agreed with results from \cite{Jackiw:1979wf} and \cite{Berglund:2020har}. In fact, we could identify the correct canonical variables in our setup and recover the picture of the effective canonical quantum phase space at semiclassical order \cite{Berglund:2020har} in which the three second-order moments a priori define a Poisson manifold, but that a symplectic foliation can be performed by considering the level sets of the Casimir $U$. In fact, our example with coherent pure states was limited to the extremal leaf $U = 1/4$. Additionally, we studied the conservation and closedness of the symplectic form and discovered that they corroborate the symplectic foliation -- on-shell spacetime closedness is assured when field variations leave the Casimir invariant.

Finally, we noted that the resulting symplectic form is the same one as coming from a Berry curvature calculation, indicating that there is a link between the two. It turns out this is not surprising, and our framework clarifies this link explicitly. Recall that the Berry curvature is computed by varying the state parameters while the symplectic form comes from boundary variations of the dynamical fields. The boundary equations of motion correlate these two, creating the connection between both the Berry curvature and the symplectic form. This connection was also discussed in \cite{Belin:2018fxe,Kirklin:2019ror,Bhattacharya:2025cld}, but those works exclude quantum corrections and only consider the symplectic structure of a classical gravity theory. 
Moreover, we also discussed how the ambiguity in the definition of the Berry phase and symplectic potential $\theta$ is related to adding an arbitrary phase factor to the initial state, leading to differences in $\theta$ by $\delta$-exact pieces. In fact, this ambiguity is the same as the Jacobson--Kang--Myers ambiguity in the classical covariant phase space \cite{Jacobson:1993vj}, i.e.~the freedom to choose boundary terms in $\theta$.

It would in fact be interesting to work out the geometric picture of our variational principle applied to Gaussian states and its link to the Berry curvature more systematically. In works by Hackl et al. \cite{hackl2018aspects,Hackl:2020viw,Hackl:2020ken}, the geometry of Gaussian states with K\"ahler and symplectic structures, and the geometry of variational ansatzes for closed quantum dynamics using Gaussian states has been extensively investigated. These tools may support to make this link more systematic. We leave this investigation for the actual paper.

The application to the quantum mechanical setup in which we recover the results from the effective canonical quantum phase space turns our example into an important working proof of principle for further generalisations such as mixed states, including higher-order moments, the scalar field theory case, and including gauge symmetries.
Especially the latter two would allow us to systematically extend QRFs into the QFT setting by combining it with the results from Ch.~\ref{ch:equivalence}. Namely, we can implement the gauge symmetries in the same way as in the effective canonical quantum phase space approach to QRFs, leading to an effective PN theory of which we now have a covariant version. Consequently, we can then repeat the techniques used in classical papers on dynamical frames in gauge theory and gravity. This provides us with a clear path forward, which we leave for future exploration.

Let us also briefly mention another interesting calculation which would provide an additional consistency check. In \cite{Jackiw:1979wf}, Jackiw et al. found an effective action for the classical variables and second-order moments starting from Dirac's variational principle \cite{Dirac1930} and inserting squeezed coherent states. This leads to the same symplectic form found as in our proof of principle. It is claimed in another paper, also by Jackiw et al., that their result should be an approximate result to the full 2PI effective action \cite{PhysRevD.10.2428}. It would be interesting to make this link precise, and see how one would get the Jackiw--Kerman effective action directly from the 2PI effective action.

\chapter{Conclusion \& Outlook}
\label{ch:conclusion}

The main theme of this thesis has been the application of QRFs to gauge theories, mainly gravity in the sense of a subgroup of the diffeomorphism group 
being the gauge group. Among the approaches to QRFs, we specifically chose the perspective-neutral approach to permeate most of this thesis since it treats the symmetries as gauge 
and implements the gauge constraint on both the states and the algebra. 
By particularly imposing the boost constraint, generating temporal 
transformations $(\mathds{R},+)$, on the algebra, we realised that this leads to a 
(subalgebra of the) von Neumann crossed product of the system algebra with its modular group, hence facilitating a type III to II transition. 
This result then led us to be able to define a trace and exact density operators on this gauge-invariant algebra for situations containing multiple QRFs at once and for arbitrary states, generalising results from the literature.
Essentially, the clock served as a regularisation or coarse-graining scheme.
While computing entropies remained hard, we found more general conditions under which a semiclassical regime applies, leading to the generalised entropy formula, including linear corrections, and defined its opposite -- the anti-semiclassical regime.
Nevertheless, the boost constraint is a second-order one, while we mainly worked in the linearised theory of quantum fields with gravitons in a subregion. 
An unambiguous explanation, at least for closed Universes, for why one needs to impose this constraint was found in the formalism of linearisation instabilities.
Finally, we established an equivalence, at least for ideal QRFs, between the three approaches to QRFs for gauge symmetries: the perspective-neutral approach, the algebraic one, and the effective semiclassical one; including 
paving the way towards a generalisation to encompass non-ideal QRFs. The equivalence served as a motivation for constructing a novel toolset for systematically extending QRFs to field theories by combining 
the effective semiclassical approach with the covariant phase space, relying on the nPI effective action in the Schwinger--Keldysh formulation. Nevertheless, the resulting variational principle is in fact more universally applicable.
This novel toolset already showed promise by recovering results from the literature which used canonical approaches for mechanical systems.

Let us give a more thorough summary of the results and give an outlook towards future directions.

\section{Summary}

Our inquiry began with the need to internalising reference frames as the profound lesson to be learnt from general relativity.  
This requires a new description of the physics of a system which is entirely internal, in the sense of being made of dynamical degrees of freedom which can (possibly) interact 
with the remaining degrees of freedom we are describing. This required the introduction of relational observables, or more generally, relational dynamics. 
Eventually making those degrees of freedom follow quantum laws brought us to the conception of quantum reference frames which are really applicable to any quantum system exhibiting symmetries, not just for generally-covariant systems.

After a short introduction to the perspective-neutral formalism in Sect.~\ref{sect:DiracQuant}, we took a deep dive in some of the philosophical ramifications and heuristic explanations to build up intuition in Sect.~\ref{sect:musings}. 
What does it mean to have a picture which is entirely relational, what are gauge symmetries and why do they differ from physical symmetries, etc.?
The concept of frame covariance, i.e.~the laws of physics should be the same in any QRF, led us to conclude that there must be quantities that depend on 
the QRF being employed, and in a sense are observer dependent. Since this is similar to how different observers decompose spacetime in time and space differently, as in special relativity, 
we reached the statement that QRFs lead to a generalisation -- subsystem relativity \cite{Hoehn:2023ehz}. Namely, starting from a fixed kinematical subsystem, 
different observers may choose different frames to describe the same subsystem, resulting in them using distinct gauge-invariant algebras.

In Sect.~\ref{sect:divergingEntropy}, our more technical inquiry began:
we described the problem of divergent entropies appearing in the generalised entropy formula when considering quantum fields in some subregion, 
essentially concluding that this is characteristic for a theory described by a type III von Neumann algebra \cite{leutheusser2023causal,leutheusser2023emergent}. 
This problem was overcome in \cite{Chandrasekaran:2022cip} for the case of the de Sitter static patch by introducing an extra observer, and imposing the boost constraint on the algebra, 
thereby creating an algebra of type II -- Takesaki's crossed product \cite{Takesaki2002a}. Afterwards, we identified a remaining question of why one would impose the boost constraint in the first place, as it is of 
second order while the theory we are considering is only of first order. We concluded this must have to do with linearisation instabilities.

To conclude Ch.~\ref{ch:intro}, we noted some challenges for the perspective-neutral approach, such as that explicitly building the physical Hilbert space can be laborious, that including interactions between subsystem and frame is difficult, etc., 
and argued that purely algebraic approaches can help in this regard. This led us to a small introduction of the algebraic approach \cite{QDSR,AlgebraicPoT,AlgebraicClocks} and 
effective semiclassical approach \cite{EffectiveEq1, EffectiveEq2,EffectiveConstr, EffectiveConstrRel}, the latter even preceding the perspective-neutral one, and purported 
that these three are equivalent descriptions in Sect.~\ref{sect:introEquiv}.

Ch.~\ref{ch:qrfReview} was devoted to a thorough technical exposition of the perspective-neutral approach for a one-dimensional gauge group using both the co-invariant \cite{Chandrasekaran:2022cip} and Refined Algebraic Quantisation \cite{Giulini:1998kf,Giulini:1998rk,Landsman:1993xe,Higuchi:1991tm,Marolf:2000iq} methods.
We did this for a plethora of frames: non-degenerate frames (Sect.~\ref{sect:trinity}), degenerate frames (Sect.~\ref{sect:degQRF}), and even briefly periodic frames (Sect.~\ref{sect:periodic}). 
Emphasis was put on subsystem relativity in Sect.~\ref{sect:subsystem relativity} and how this underlines all frame-dependent effects, such as the gravitational entropy of the chapter that follows it. In a nutshell, different observers may decompose 
the full gauge-invariant algebra \eqref{eq:physAlg} differently in system and other QRFs. In particular, frame-dependent effects appear when the observers
describe a given kinematical subsystem relative to their QRF subsystem through \eqref{subalgebras}.
This results in two distinct algebras as seen from \eqref{eq:alginter} which cannot be related to one another by the unitary frame change map \eqref{clockchange} (also see Fig.~\ref{fig:subsystemRel}), since this map changes only the description of the same 
degrees of freedom, not the algebra/degrees of freedom themselves. 
Since the notions of trace and density operators are defined with respect to the algebra, they will not agree on expectation values and notions such as temperature. 

This chapter did not only serve as a review, we also proved some crucial results. First, we emphasise that it was the first time that the co-invariant method was used in the context of the PN approach and shown 
to be equivalent to using RAQ, the PN formalism being applied to von Neumann algebras for the first time as well.
Second, we found that if $\mathcal{A}_S$ is a type III von Neumann algebra, then the gauge-invariant algebra \eqref{eq:gaugeinvalg} of $\mathcal{A}_S \otimes \mathcal{A}_R$ with $\mathcal{A}_R$ an ideal QRF to deparametrise the modular flow is isomorphic to the modular crossed product \eqref{eq:algvNCrossed}, and a subalgebra thereof for a non-ideal QRF, in Sect.~\ref{sect:crux}. 
The crux is that the resulting algebra of relational observables and frame reorientations is a type II algebra, II$_\infty$ for ideal and II$_1$ for non-ideal frames, which allows for well-defined notions of a trace and density operators. 
It shows that the extra observer introduced in CLPW \cite{Chandrasekaran:2022cip} should indeed be thought of as a QRF, more explicitly shown in Sect.~\ref{sect:PWCLPW} which rested on the equivalence between the co-invariant and RAQ methods we proved prior. 
This result essentially underlies a big part of the thesis and was encapsulated in the slogan PW = CLPW.

Furthermore, in Sect.~\ref{sect:vN} we identified one of the caveats left in \cite{Chandrasekaran:2022cip}. Specifically the necessity of having an additional observer/clock in the complementary patch which is not included 
when creating the gauge-invariant algebra. While an algebra may be von Neumann on the kinematical Hilbert space, its physical representation on the physical Hilbert space is not necessarily automatically von Neumann. 
This has to do with the faithfulness of the physical representation $r(.)$, leading to the complimentary clock being necessary. This was expanded upon further in Sect.~\ref{subsec: need for complementary frame}.

The crux above was the starting point of Ch.~\ref{ch:crossedProduct} in which we generalised the setup to include many clocks in the subregion of interest and its complement, as in Fig.~\ref{Figure: observers in subregion}. In fact, all of the following results 
are generalisations of \cite{Chandrasekaran:2022cip,Jensen:2023yxy}: the trace construction using relative modular theory of Sect.~\ref{Section: trace}, and the exact density operator expressions for any state, not just separable ones, of Sect.~\ref{subsec: density operator}.
With the density operators at hand, the entropy of the subregion can be computed in principle. The latter remained a daunting task due to the various non-commuting operators making up the density operator \eqref{Equation: definition of density operator}.
For that purpose, a semiclassical regime in Sect.~\ref{sec_entropy} was formulated in which the QFT fluctuations are suppressed relative to the clock fluctuations -- one in which the clock acts as a ``classical'' parameter for the quantum state. 
In fact, the opposite regime was also considered in Sect.~\ref{sect:antiSemiclassical}. The conditions for the semiclassical regime culminated in reproducing the generalised entropy formula \eqref{Equation: generalised entropy} with some 
additional frame-dependent terms. Afterwards, we also considered non-trivial linear corrections to this formula, again generalising previous work.

The final goal of Ch.~\ref{ch:crossedProduct} was to prove its title by means of an example. Therefore, subsystem relativity for this setup was discussed at length in Sect.~\ref{sect:relativitySources}, including different types of relativity 
and all possible sources leading to differences in the entropy. This was followed by a case study in Sect.~\ref{sect:Shapiro}: a quantum version of Shapiro time delay/the gravitational interferometer of Fig.~\ref{Figure: interferometer}.
By identifying reasonable assumptions, we were able to compute the entropy from two different perspectives, Eqs.~\eqref{eq:entropy1} and \eqref{eq:entropy2}. They exemplified two of the aforementioned sources of entropy relativity: 
a different coarse-graining due to the clocks being non-isomorphic, i.e.~different spectrum, and the tradeoff between superposition in one perspective and entanglement in the other due to the 
non-local nature of the frame change map \eqref{clockchange}. We want to stress again that the horizon entropy, associated to the full subregion including all the clocks, is not frame dependent, as this would be 
the situation depicted in Fig.~\ref{fig:fullPatch} where the algebras with respect to different observers are in fact unitarily related through the frame change map -- the weak form of subsystem relativity.

The gravitational entropy we considered in the previous chapter is that of the quantum field and gravitons living in a subregion in the $\GN \to 0$ limit. 
This means we are looking at a linearised theory. On the contrary, the boost constraint is a second-order constraint in the parameter $\kappa \propto \sqrt{\GN}$ which can be deduced from the fact that 
matter (incl.~clocks) comes into play at two orders higher relative to gravity \eqref{fullaction}, just like the graviton Hamiltonian as it is quadratic in the linear-order perturbation. Then why do we impose a second-order constraint on a linearised theory? 
Answering this question was the central theme of Ch.~\ref{ch:linearisation}. As it turns out, when the background spacetime admits Killing fields, then there is a Taub charge associated to each one of them \eqref{2ndorder},
depending on both the first-order and second-order metric perturbations. These Taub charges constitute relations which must be satisfied if we want the first-order perturbations to constitute a good approximation to the full solution. 
When they are not satisfied, we obtain conical singularities in the solution space (see Fig.~\ref{Figure: linearisation  instability singularities}), and end up with linearisation instabilities \cite{fischer1980structure,Arms:1982ea,Marsden_lectures,Arms:1986vk,Deser:1973zza,Moncrief1,Moncrief:1976un,Moncrief:1978te,Moncrief:1979bg,Arms1,Arms:1979au}.
For spacetimes which have closed Cauchy slices, these Taub charges lead to constraints (Eqs.~(\ref{2ndorder3},~\ref{2ndorderconstraint})), essentially turning into second-order non-trivial equations which the first-order metric perturbation must satisfy.
In Sect.~\ref{ssec_modflow} we found that the Taub charge associated to the Killing field generating time flow precisely is the boost constraint, even when including matter actions representing the clocks.
Hence, this provides justification for imposing the second-order constraint on the linearised theory for spatially closed spacetimes, such as de Sitter in \cite{Chandrasekaran:2022cip}. 

Unfortunately, this does not provide justification for spacetimes which have spatial boundaries and the fields have reasonable fall-off conditions, and for spacetimes without symmetries.
For instance, whilst one can impose second-order constraints in black hole spacetimes using the ADM Hamiltonian on the boundary as a clock, it is not a necessary step as there is no instability. 
Why one would still be interested in imposing second-order constraints was discussed algebraically in Sect.~\ref{sec_generalregions}: basically whenever one is interested in second-order variables such as the area.

Let us also emphasise that only the Taub charge associated to the boost constraint is sufficient to ensure the type transition. It was already noted in \cite{Chandrasekaran:2022cip,Jensen:2023yxy} that this is indeed the only necessary one, and that imposing the one associated 
to spacelike diffeomorphisms does not alter the type transition, see also \cite{Klinger:2026tws}. Moreover, there is a finite number of them, as there is one per Killing field of the background, and there is no need to impose even higher-order constraints as discussed in Sect.~\ref{sssec_instacompact} and in \cite{fischer1980structure,Arms:1982ea,Marsden_lectures,Arms:1986vk,Taub2}.
 
Finally, in Sect.~\ref{sec: Constraints in the covariant phase space} we developed for the first time a universal formalism of linearisation instabilities using the language of the covariant phase space \cite{Witten_Crnkovic,Lee:1990nz, Wald:1993nt, Jacobson:1993vj, Wald:1999wa, Iyer:1994ys, Iyer:1995kg} and rederived the results above in Sect.~\ref{sect:diffCov}. 
Additionally, we applied the new formalism to gravity and some gauge theory examples, and found results which are in line with the literature such as \cite{Arms1,Arms:1979au,Altas:2021htf,Khavkine:2013iei,Arms_1981,arms1981symmetry,Arms:1986vk} and more general ones.

The bulk of the thesis concludes with Ch.~\ref{ch:equivalence} in which our aim was to demonstrate the equivalence between the three approaches to QRFs which treat the symmetries as gauge on their joint domain. 
Besides the PN framework, these other two were the algebraic \cite{QDSR,AlgebraicPoT,AlgebraicClocks} and effective semiclassical approach \cite{EffectiveEq1, EffectiveEq2,EffectiveConstr, EffectiveConstrRel, Bojowald:2009jk, EffectivePoT1, EffectivePoT2, Hohn:2011us, SemiclassicalLie}. 
The former is characterised by not considering Hilbert spaces but only the algebra of operators and linear functionals on that algebra. 
The latter is instead focussed on describing states using expectation values, covariances, and higher-order moments of the elements generating the full algebra, thereby leading to an 
infinite-dimensional quantum phase space with Poisson structure. The adjective ``effective'' then comes from only considering states allowing for a well-defined expansion in $\hbar$ and making a truncation to end up with a finite-dimensional quantum phase space.
Both methods have the advantage of circumventing the explicit construction of the physical Hilbert space, which is a laborious task or may not even exist \cite{Dittrich:2016hvj}.

Sect.~\ref{sect:equivalence} was devoted to showing that, at least for ideal QRFs, both methods are equivalent to the perspective-neutral one. 
Essentially, the PN approach can be reached from the algebraic one through the Hilbert space realisation \eqref{eq:stateReal}, while the semiclassical effective approach is a truncation of the algebraic approach \eqref{sssec_algeffequiv} and said truncation 
maps Dirac observables to Dirac observables to the order of truncation by using \eqref{eq:truncPoisson}. This was summarised in diagram \eqref{eq:quinternity}.

Subsequently, frame transformations and frame dependence in these approaches were the topics of Sects.~\ref{sect:switchingIdeal} and \ref{sect:rel}. Especially in the latter, where we studied the frame dependence -- subsystem relativity -- of covariances, did we show for a simple model how the effective semiclassical framework is an excellent approach as the covariances 
constitute the elementary ingredients. This led us to quickly reproduce the results of \cite{Suleymanov:2025nrr}. Yet, we emphasise that the frame changes we considered in these sections generalise beyond the simple model we studied, see for instance App.~\ref{app:equivalence}.

The way towards including non-ideal frames within the algebraic approach was paved through introducing generalised projections in Sect.~\ref{sect:generalGaugeFreedom}, with an outlook on how one might 
introduce interactions. Perhaps one day they can be used to show that the three approaches are also equivalent for non-ideal frames, or even when interactions are present.

A critical motivation for showing this equivalence is to justify constructing a new tool based on the effective approach to extend QRFs into the QFT domain by combining it with the 
covariant phase space formalism -- the effective covariant quantum phase space. This was the topic of Ch.~\ref{ch:covariant} where we introduced a new variational principle for quantum systems. 
To overcome the challenges of allowing variations over the manifold of states, including all $n$-point functions as independent dynamical fields, and making sure the latter represent genuine expectation values, 
we concluded our input for the variational principle to be the nPI effective action \cite{PhysRevD.10.2428,Berges:2004pu,Berges:2004yj} in the Schwinger--Keldysh formalism \cite{Schwinger:1960qe,Keldysh1964,Vernon:1959vsj,CALDEIRA1983587}. 

For practical reasons, we limited ourselves to applying covariant phase space techniques to the 1PI and 2PI 
effective action for a generic mechanical Lagrangian with a Gaussian initial density matrix. For both cases, we obtained a symplectic form for the classical expectation values of $\hat{q}$ and $\hat{p}$ and its second-order 
moments, agreeing with results from canonical methods \cite{Jackiw:1979wf,Berglund:2020har} and a Berry curvature computation. 
In fact, our variational principle makes the link between Berry curvature and symplectic potential clearer.
An important observation was the explicit use of boundary equations of motion to correlate the initial values of the dynamical field with the initial density matrix parameters, thereby avoiding initial time singularities \cite{Calzetta:2008iqa}.
We also discussed how our initial value variational principle is related to those considered by Galley \cite{Galley:2012hx} and Horowitz \cite{Horowitz:2026pbz,Horowitz:2026forth} in the classical setting. 

The above results are an important proof of principle to show that our variational principle works and recovers the effective canonical quantum phase space underlying the effective approach to QRFs, as explained in Ch.~\ref{ch:equivalence}. 
Next steps consist of considering mixed states and including higher-order moments, extending it to 
scalar fields, introducing interactions, including symmetries, introducing QRFs as in the effective semiclassical method, etc. This will be for future work.
In particular, our work did not refer to any QRF structures, so our formalism is more universally applicable to gauge theories and gravity when extended appropriately.

\section{Outlook}
\label{sect:finalOutlook}

This thesis should have illustrated that the theory of QRFs provides an excellent toolkit for studying gauge theories and gravity.
Especially the results of Chs.~\ref{ch:qrfReview} and \ref{ch:crossedProduct} show a fruitful application of QRFs to high-energy physics and can possibly even be 
extended to cosmology. In fact, I believe it is the first instance of both communities coming together.
In reverse, the high-energy application backreacted on the QRF community, hopefully ushering in an era of collaboration between these communities.\footnote{It will still require some more work to make QRFs better known within the high-energy community as most references in those papers just mention QRFs briefly.}
Let this thesis thereby be a trailblazer.

Nonetheless, the QRF field is still quite young, and there are still some areas or setups to which it cannot be applied yet.
With this in mind, let us offer a couple of future directions.

\subsection*{Interactions and more general groups}

The assumption underlying the PN approach is that the Hilbert space factorises cleanly in a system and reference frame, and likewise that the 
constraint is a sum of two commuting generators \eqref{eq:DiracQConstraint}. This is a realistic assumption in systems such as the translation-invariant model of 
Sect.~\ref{sect:example} but falls short when we consider a Hamiltonian constraint, as usual in gravitational setups.\footnote{Though that the constraint cannot be written as a sum of two operators each acting on one subalgebra factor is not limited to the Hamiltonian case, of course, we would not call it an `interaction' in that case.} 
For any realistic and relevant system, we expect there to be interactions between the constituent components of the full system, hence also between the system and the clock; gravity already couples all degrees of freedom together after all.
Interactions translate into additional interaction Hamiltonians consisting of products of operators associated to the system and clock algebra, as is well-known from both classical physics and QFT.
Moreover, any realistic description of a measurement scheme between the system and clock requires some type of interaction between the two. The hope of having some testable phenomenological consequence of QRFs might rest on the inclusion of interactions.
Very recently, a generalisation of the PN framework was put forward in \cite{Ludescher:2026xsw} by using so-called `covariant instruments', and applied to interacting mechanical systems; so, not for hybrid scenarios as in Ch.~\ref{ch:crossedProduct} which we discuss in the next future direction.

While the PN framework in its current form admits a certain class of interactions \cite{Smith2019quantizingtime,Hoehn:2023axh,Castro-Ruiz:2019nnl}, which includes the important Coulomb and gravitational potential, it is still a non-trivial task to solve 
such a system, i.e.~finding the physical Hilbert space and gauge-invariant algebra. Even more, it is not a priori clear how interactions affect the algebra of gauge-invariant observables \eqref{eq:gaugeinvalg} and whether 
it remains isomorphic to a (subalgebra of the) crossed product. The arguments leading to the algebra of a subregion containing quantum fields and gravitons \cite{leutheusser2023causal,leutheusser2023emergent} also were for free fields, 
and so were most cases in which Haag duality \cite{Leyland:1978iv, Doplicher:1984zz, Schroer:2017nly} holds.\footnote{The timelike tube theorem still holds for interacting fields on a curved spacetime under certain micro-local conditions \cite{Strohmaier:2023hhy,Strohmaier:2023opz}.}

One possible way out is to use the effective semiclassical or algebraic approach discussed in Ch.~\ref{ch:equivalence}. Nevertheless, while progress has been made in those formalisms, the cases they can describe 
still differ from one another and are limited. In \cite{Freidel:2025ous,Freidel:2026stu} a model with interaction terms was studied by first making a transformation to ``decouple'' the fields, leading to a theory describing composite fields rather than fundamental fields.

Let us also briefly mention that while we only considered the translation group throughout this thesis, the PN approach also works for more general groups \cite{delaHamette:2021oex,Ludescher:2026xsw,Araujo-Regado:2025ejs}.
Hence, extending the discussion on the gauge-invariant algebra and crossed product of Ch.~\ref{ch:qrfReview} to more general groups is an avenue open to exploration.
For instance, the Virasoro crossed product was considered in \cite{Freidel:2026stu}, which also employed the PN formalism, while crossed products with non-Abelian locally compact groups were studied in \cite{Brothier_2018}, and those with groupoids and 
quantum groups in \cite{lesieur2004measuredquantumgroupoids, MSMF_2008_2_114__1_0}. The latter being important for developments in generalised symmetries \cite{Gaiotto:2014kfa}.
Note also \cite{Fedida:2026qor} for a formalism of QRFs entirely based on groupoids.

\subsection*{Field-theoretic frames}

While in Ch.~\ref{ch:crossedProduct} we applied QRFs to field theories, the frame itself is a quantum mechanical frame and not a field. 
This was sufficient as we were only considering the translation group $(\mathds{R}, +)$. Of course, this is only a subgroup of the full diffeomorphism group, and describing gravity 
requires the full diffeomorphism group to be gauge. 
Since the latter is infinite-dimensional, to resolve it we would need to make use of a frame with an infinity of degrees of freedom -- a frame field.

This also applies to the whole QRF literature. It is only very recently that the QRF community has started looking at generalisations to encompass QRFs made out of fields.
There are a couple of promising avenues one can explore:
\begin{itemize}
    \item \emph{Parametrised QFT:} in \cite{Hoehn:2023axh} it is explained how Dirac quantisation can be applied in two spacetime dimensions by including embedding fields $X$ and constructing conditional wave functionals $\ket{\psi[X]}$. These embedding fields $X^\mu(x,t)$ give a foliation of Minkowski space 
    in a family of spacelike embeddings $\Sigma$, one for each instance of time. The physical Hilbert space is constructed from which the conditional wave functionals are obtained through a reduction map, leading to the extension of the Page--Wootters formalism to two-dimensional QFTs. Frame changes were also studied in this setup, 
    and a version of the Unruh effect was rediscovered using this framework;
    \item \emph{Relational path integral:} this formalism is essentially based on a path integral approach by DeWitt using the language of fibre bundles \cite{dewitt2003global,Parker_Toms_2009,doi:10.1142/S0217732398002631,G_Kunstatter_1992}. The idea is to create a gauge-invariant path integral using an action functional 
    depending only on relational objects paired with a frame-covariant measure \cite{Aguilar-Gutierrez:2026svf} and locality in terms of a relational spacetime \cite{Carrozza:2022xut,Goeller:2022rsx,Hoehn:2025pmx}. Since it is based on the path integral, it provides a promising avenue to study gravity but also gauge theories.
    An obvious first application could be Jackiw--Teitelboim gravity \cite{JACKIW1985343,TEITELBOIM198341} limited to the disk topology followed by higher-order genus topologies;
    \item \emph{Linearised Quantum reference fields}: the formalism studied in \cite{Chen:2026kui} applies to the case of perturbative quantum gravity. Four scalar quantum fields are introduced which will make up the quantum reference field which enter the diffeomorphism constraints, which are then expanded. 
    These linearised constraints are then used via the PN formalism to create relational observables, study quantum reference field transformations, etc.;
    \item \emph{Edge modes:} these extra degrees of freedom were within high-energy physics systematically studied by \cite{Donnelly_2016} as a necessity to retain gauge-invariance of the presymplectic potential for the subregion under consideration. 
    They have been identified as field-theoretic dynamical reference frames built up from the degrees of freedom in the causal complement of the subregion, thereby living on the boundary between the two, and ultimately dress the subregion \cite{Carrozza:2021gju,Carrozza:2022xut,Araujo-Regado:2024dpr}. 
    In particular, they do not need to be put in by hand but are already present in the global theory prior to specifying a subregion with a boundary. The subregion theory can then be obtained from the global theory after essentially tracing over the complement of the subregion and post-selecting on a set of boundary conditions.
    Nonetheless, these edge modes were classical and recent efforts try to understand them quantum mechanically \cite{Donnelly:2022kfs,Geiller:2019bti,Araujo-Regado:2025ejs}, including our upcoming work \cite{DeVuystQED};
    \item \emph{Effective semiclassical quantum covariant phase space:} this formalism with preliminary results was explained in Ch.~\ref{ch:covariant}.
\end{itemize}
Enlarging QRFs to include frame fields will without a doubt lead to a plethora of novel applications, for example the next future direction.

\subsection*{A semiclassical equivalence principle}

While this thesis was formalism heavy, one might be left wondering what one can actually do with QRFs. 
After all, going through such lengths to develop a new toolset, one would also want to use them.
In Chs.~\ref{ch:qrfReview} and \ref{ch:crossedProduct} we have already considered an application: we have shown, together with \cite{Chandrasekaran:2022cip}, that by describing 
the degrees of freedom associated to a subregion in a gravitational theory relationally to a QRF, to implement the boost constraint, one obtains an intrinsic regularisation of the 
usual QFT UV divergences. This yields well-defined entanglement entropies which we would not acquire in non-relational descriptions. Of course, this was a hybrid scenario and the 
QRF was mechanical, not a quantum reference field. 
Nevertheless, it is still a first example demonstrating the power of relational descriptions using QRFs in gravity.
Extending QRFs to field theories in order to apply them to quantum gravity hence again appears to be an important step.

What could we look at next? In Sects.~\ref{sect:clocksRods} and \ref{sect:simult} we talked about special relativity, frame covariance and how one can consider a similar notion using QRFs. 
One might then wonder if we can define a physical notion of frame covariance in gravity which can be translated into the quantum theory. 
All things considered, special and general relativity can be derived from studying classical reference frames and the relations between them. 
This study of reference frames in quantum gravity seems to be missing in most approaches. Then perhaps, QRFs offer a novel toolset with which to precisely ask and answer such questions in 
the context of quantum gravity, in a similar spirit as was done classically, providing us with new starting points and perspectives to possibly deduce a quantum spacetime structure.
One interesting open problem which relates to frames and the relations between them is that of the equivalence principle in the presence of quantum effects; let us expand on this.

The question of whether an astronaut can safely cross a black hole horizon or would encounter a firewall has led to many debates.  
The equivalence principle would make someone believe that they can safely cross since it tells us that physics near the horizon is locally equivalent to empty space. 
On the other hand, due to strong gravitational effects quantum effects become important close to the horizon which has led others to believe that the astronaut will encounter a UV divergence \cite{Almheiri:2012rt,Nomura:2012sw,PhysRevD.87.124023,Harlow:2013tf,Almheiri:2013hfa}. 
One thing is clear: the first argument uses classical physics whilst the other uses quantum physics. 
If quantum effects are truly important, then we cannot rely on the equivalence principle being a reliable argument due to it being a classical argument. 

While a full solution requires quantum gravity, we can try and make do with semiclassical gravity first, which is within reach and might pave the way towards making testable predictions.
Since we are combining gravity, which tells us reference frames should be internal, and quantum mechanics, a logical next step would be to model the astronaut as a quantum reference frame.
A meaningful question is hence to ask whether a \emph{semiclassical equivalence principle} can be formulated making use of QRFs; after all, a black hole is a finite subregion and should thus be defined in a gauge-invariant manner. 
More concretely: is there an equivalence between physics with respect to a QRF in a superposition of accelerations, and physics with respect to a QRF in a spacetime which is in a superposition of metrics?

An attempt at this question was made in \cite{Giacomini:2020ahk} and very recently in \cite{Shimada:2026njk} using a quantum mechanical frame. As argued previously, this is not sufficient to resolve the infinite-dimensional diffeomorphism group. 
A proper treatment requires a frame field, which could be provided by one of the directions described previously. 
Another attempt, more recently, was made in Jackiw--Teitelboim gravity \cite{Franken:2026bff,Franken:2026lgp} through sending in an Unruh--DeWitt probe in a spacetime described in terms of the 
radar dressing \cite{Blommaert:2019hjr,DeVuyst:2022bua,Mertens:2025rpa} which can be interpreted as a QRF. Their result of violating the equivalence principle but simultaneously not encountering a firewall 
seems to corroborate the findings of \cite{Chandrasekaran:2026gvk}.

It should be stressed that the novelty lies in modelling the astronaut through a QRF. Investigations related to the influence of quantum effects on 
the equivalence principle and tests of it have been considered already in \cite{Lammerzahl:1996se,Viola:1996de,Davies:2004mtb,Zych:2015fka,Rosi:2017ieh,Tino:2020nla} and many others.

\newpage
\phantomsection
\addcontentsline{toc}{section}{Afterword}
\section*{Afterword}
\markboth{Afterword}{Afterword} 

We end this thesis with the Flammarion engraving in Fig.~\ref{fig:Flammarion}, showing a man peering through the firmament, discovering the inner workings of the Universe.
It is seen as symbolising the neverending pursuit of knowledge, a daunting task indeed.

\begin{quote}
    \textit{In the pursuit for knowledge, we must be both the trailblazer and the torchbearer. 
    However, I fear that we are moving towards an era in which truth is engineered rather than discovered.}    
\end{quote}

\begin{flushright}
    --- De Vuyst Julian
\end{flushright}

\begin{figure}[h!]
    \centering
    \includegraphics[width=.50\linewidth]{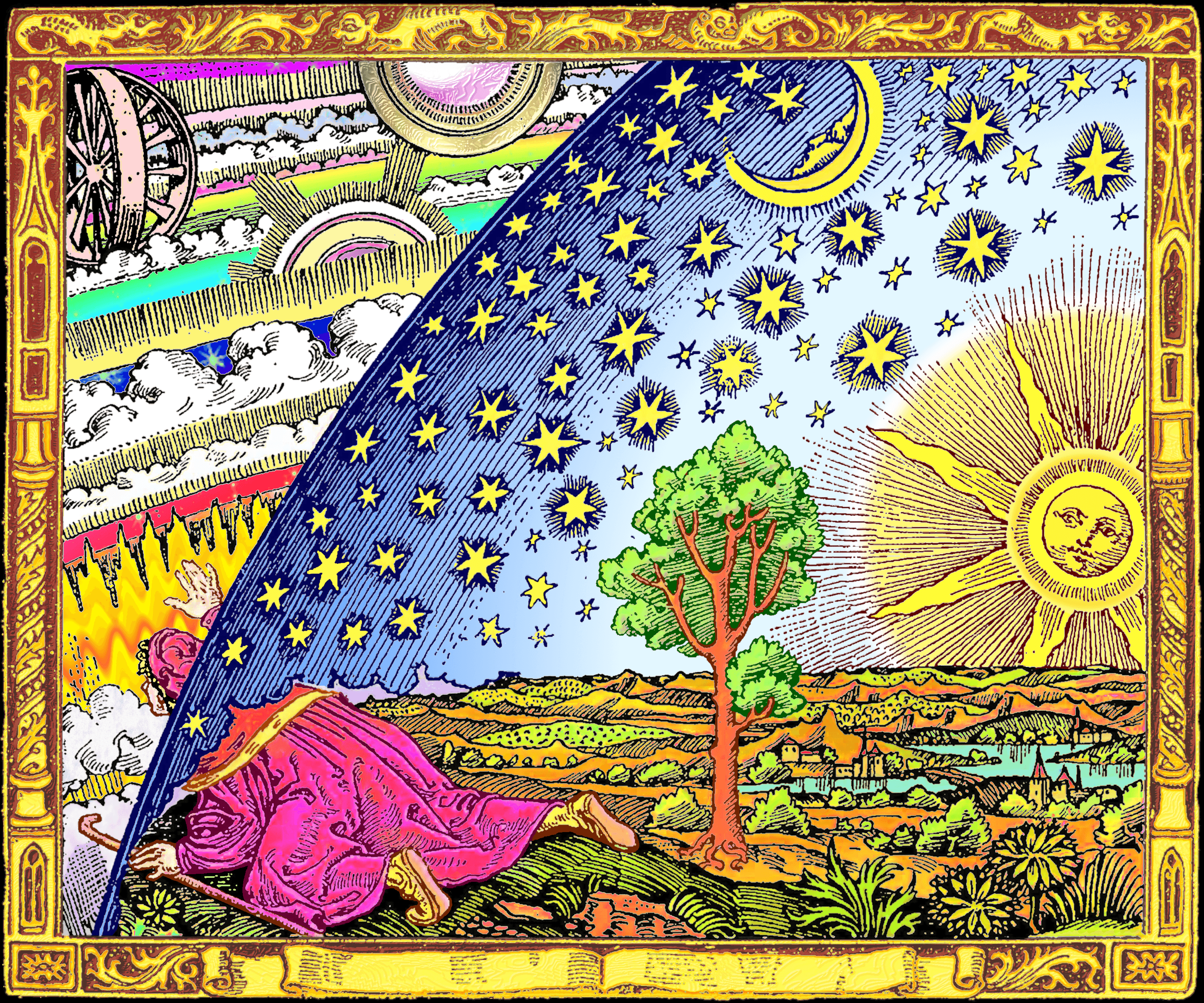}
    \caption[The Flammarion engraving]{The Flammarion engraving, \href{https://commons.wikimedia.org/w/index.php?curid=39827732}{\textcolor{black}{CC BY-SA 4.0}}.}
    \label{fig:Flammarion}
\end{figure}


\newpage
\appendix
\renewcommand{\chaptermark}[1]{%
  \markboth{Appendix \thechapter.\ #1}{}%
}

\phantomsection
\addcontentsline{toc}{chapter}{Appendices}

\chapter{von Neumann algebras and crossed products}
\label{app:vonNeumann}

This appendix is meant to introduce the reader to the theory of von Neumann algebras and Tomita--Takesaki theory which play 
a crucial role in Ch.~\ref{ch:qrfReview} and Ch.~\ref{ch:crossedProduct}. Since it is meant to be a lightning review and to also set notation, 
we will not give any of the proofs and rather refer the reader to the original works \cite{Murray:1936,Murray:1937,Murray:1940,Murray:1943} and \cite{Takesaki:1970aki,10.1007/BF02392041,Takesaki1979,Takesaki2002a,takesaki2013theory} respectively. 
This review will largely follow the works \cite{Witten:2018zxz,Sorce:2023fdx,Liu:2025krl,Landsman:2026cbz}.

We will begin this review with the definition of a von Neumann algebra and factors in Sect.~\ref{app:type} before turning to
Tomita--Takesaki theory, modular flow, and crossed products in \ref{app:tomita}; an explanation of the different types is also considered.

\section{von Neumann algebras and factors} 
\label{app:type}

Consider a Hilbert space $\mathcal{H}$ and a subset $\mathcal{A} \subseteq \mathcal{B}(\mathcal{H})$ where $\mathcal{B}(\mathcal{H})$ is the set of all bounded linear operators on $\mathcal{H}$ \cite{Witten:2018zxz}. 
The commutant $\mathcal{A}'$ of this subset is defined as all bounded operators that commute with all operators in $\mathcal{A}$
\begin{equation}
    \mathcal{A}' := \Big\{ \hat{a} \in \mathcal{B}(\mathcal{H})~\vert~\comm{\hat{a}}{\hat{b}} = 0,~\forall \hat{b} \in \mathcal{A} \Big\}.
\end{equation}
A \emph{von Neumann algebra} is a unital $*$-algebra of $\mathcal{B}(\mathcal{H})$-elements closed under the double commutant: $\mathcal{A}'' = \mathcal{A}$. In particular 
$\mathcal{A}'$ is always a von Neumann algebra even if $\mathcal{A}$ is not.
Moreover, we call a von Neumann algebra $\mathcal{A}$ a \emph{factor} if its center is trivial in the sense that it only consists of multiples of the identity, i.e.
\begin{equation}
    \mathcal{Z} := \mathcal{A} \cap \mathcal{A}' = \{ c \mathds{1}~\vert~c \in \mathbb{C} \}.
\end{equation}
In this case, $\mathcal{B}(\mathcal{H})$ is the smallest von Neumann algebra containing both $\mathcal{A}$ and $\mathcal{A}'$. In other words, 
$\mathcal{B}(\mathcal{H}) = (\mathcal{A} \vee \mathcal{A}')''$.

We can give this definition a more intuitive flavour by considering two spacelike separated regions $\mathcal{U}$ and $\mathcal{U}'$, see Fig.~\ref{fig:causalComplement}. Both have an algebra associated to them, the (not necessarily von Neumann) algebra $\mathcal{A}_\mathcal{U}$ and the von Neumann algebra $\mathcal{A}_{\mathcal{U}'}$ which both can be thought of as  
the algebra of suitably smeared operators in their respective regions in the case of a QFT. If microcausality holds, one expects $\comm{\mathcal{A}_\mathcal{U}}{\mathcal{A}_{\mathcal{U}'}} = 0$, so 
we have the inclusion $\mathcal{A}_{\mathcal{U}'} \subseteq \mathcal{A}_\mathcal{U}'$. The stronger statement $\mathcal{A}_{\mathcal{U}'} = \mathcal{A}_\mathcal{U}'$ is known as \textit{Haag duality} and typically holds when both regions 
are each other's causal complements, i.e.~they are the maximal open sets which are spacelike separated and we call $\mathcal{U}$ causally complete \cite{haag2012local, Bisognano:1976za}. This is similar to the complements $\mathcal{A}$ and $\mathcal{A}'$ when $\mathcal{A}$ is already a von Neumann algebra. 
While Haag duality has a wide range of applicability, it can still fail to hold in some situations \cite{Leyland:1978iv, Doplicher:1984zz, Schroer:2017nly} due to for instance the presence of topological operators.

\begin{figure}[h!]
    \centering
    \includegraphics[width=.55\linewidth]{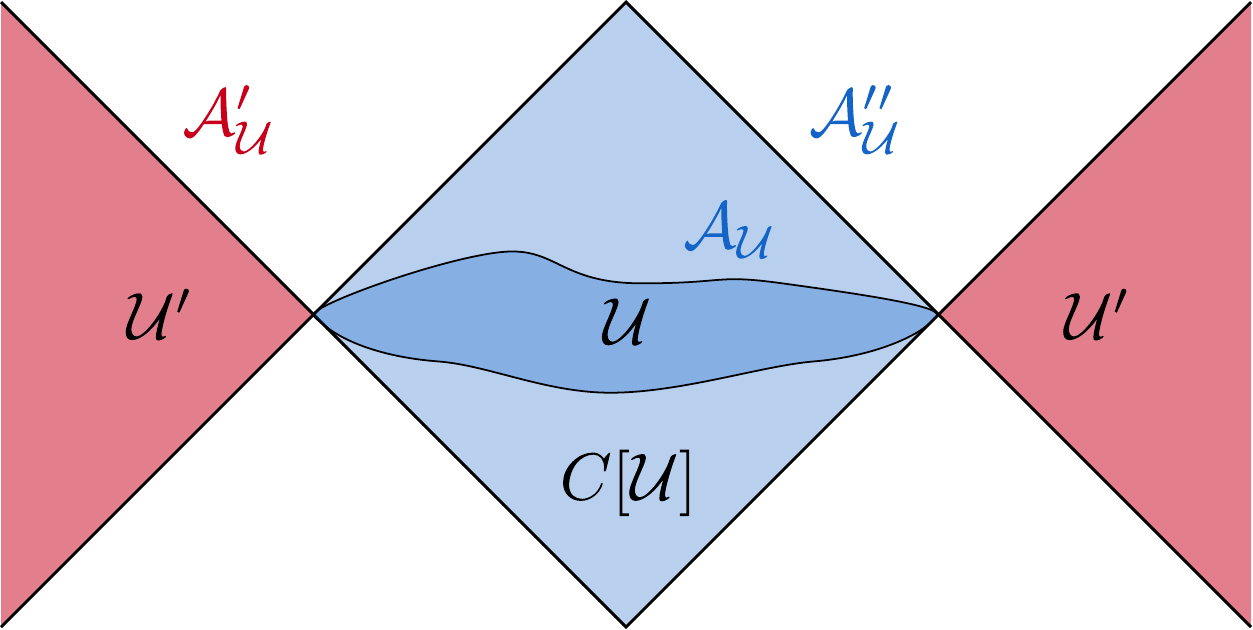}
    \caption[Depiction of a von Neumann algebra as the algebra of the causal completion]{Consider an arbitrary subregion $\mathcal{U}$ described by the algebra $\mathcal{A}_\mathcal{U}$. 
    Its commutant algebra $\mathcal{A}'_\mathcal{U}$ describes the spacelike separated region $\mathcal{U}'$ while the double commutant $\mathcal{A}''_\mathcal{U}$ describes the fully causally completed region $C[\mathcal{U}]$ associated 
    to $\mathcal{U}$.}
    \label{fig:causalComplement}
\end{figure}

One question is how to create a density operator and trace for these algebras. Let us consider a quantum system described by a Hilbert space $\mathcal{H}$ and another one $\mathcal{H}'$ associated to a system causally detached from the former. 
As a local observer, the algebra of accessible operators would be $\mathcal{B}(\mathcal{H}) \otimes \mathds{1}_{\mathcal{H}'}$. Whether or not this algebra allows density matrices 
depends on the dimension $d = \dim \mathcal{B}(\mathcal{H}')$. If $d$ is finite, we can define the density matrices $\rho \otimes \mathds{1}_{\mathcal{H}'} / d$ with 
$\rho$ a density matrix in $\mathcal{B}(\mathcal{H})$. However, this is not true when $d$ is infinite because such density matrices would not be renormalisable with respect to the combined system $\mathcal{H} \otimes \mathcal{H}'$ since we cannot rescale 
them to have unit trace. Nevertheless, local observers have no access to $\mathcal{H}'$ anyway, so we may regard $\rho \otimes \mathds{1}_{\mathcal{H}'}$ as an `effective' density matrix on $\mathcal{B}(\mathcal{H}) \otimes \mathds{1}_{\mathcal{H}'}$ with respect to which it is 
renormalisable. Subsequently, we are allowed to define expectation values as 
\begin{equation}
    \expval*{\hat{a} \otimes \mathds{1}_{\mathcal{H}'}}_{\rho \otimes \mathds{1}_{\mathcal{H}'}} := \Tr_\mathcal{H}( \rho \hat{a} )
\end{equation}
for any $\hat{a} \in \mathcal{B}(\mathcal{H})$. Hence, one may ask whether such a scheme exists to turn positive operators 
into quantum states as above. The aforementioned `renormalisation scheme' can be thought of in terms of a `renormalised trace' such that we can assign expectation values to any operator $\hat{a} \in \mathcal{A}$ with respect to a positive operator $\rho \in \mathcal{A}_+ \subset \mathcal{A}$
\begin{equation}
    \expval*{\hat{a}}_{\rho} = \frac{\tau(\rho \hat{a} )}{\tau(\rho)}.
\end{equation}

In the main body, we will deal with the more specific case of von Neumann factors. They come with an important classification into types, telling us whether density operators like the above exist, whether they 
can be factorised and whether they have well-defined entropies associated to them. In essence, they can be differentiated by three properties: the existence of effective density matrices, the dimension of the projectors, and the renormalised trace. 
The latter constitutes a `renormalisation scheme' for the positive operators of a von Neumann algebra \cite{Sorce:2023fdx}. We will not go too deep into how to exactly classify them but rather emphasise what the important differences are between the types.
Nevertheless, we will leave the classification until after introducing a necessary ingredient -- the modular operator $\Delta_\Psi$.

\section{Tomita--Takesaki theory \& modular flow}
\label{app:tomita}

An important role in the construction of Ch.~\ref{ch:qrfReview} is played by the modular automorphism group generated by a modular Hamiltonian associated to some specific state, usually the vacuum.
Since this works for factors of any type, even the type III ones encountered in QFT possessing infinite entanglement, we will see in what follows that we can give a notion of thermality even 
to states which are not factorisable.

Let us start with a total Hilbert space $\mathcal{H}$ and a spacetime region $\mathcal{U}$ which has an algebra of observables $\mathcal{A}$ with commutant algebra $\mathcal{A}'$, which may or may not satisfy Haag duality.
Next, we consider a cyclic and separating vector $\Psi$, meaning that the set $\{\hat{a} \ket{\Psi} | \hat{a} \in \mathcal{A}\}$ is dense in $\mathcal{H}$, and that $\hat{a} \ket{\Psi} = 0$ implies $\hat{a} = 0$ respectively. The vacuum sector usually is such a vector. 
Given $\Psi$, we define the \emph{Tomita operator} as the anti-linear operator $S_\Psi$ satisfying 
\begin{equation}
    S_\Psi \hat{a} \ket{\Psi} = \hat{a}^\dagger \ket{\Psi}, \quad \forall \hat{a} \in \mathcal{A}.
\end{equation}
Since $S_\Psi^2 = 1$, the Tomita operator is invertible and has a unique polar decomposition 
\begin{equation}
    S_\Psi = J_\Psi \Delta_\Psi^{1/2}
\end{equation}
with the \emph{modular conjugation} $J_\Psi$ as an anti-unitary operator and the \emph{modular operator} $\Delta_\Psi$ being positive-definite and self-adjoint. These operators satisfy 
\begin{equation}
    J_\Psi^2 = 1, \quad J_\Psi \Delta_\Psi^{is} J_\Psi = \Delta_\Psi^{is}, \quad \Delta_\Psi = S_\Psi^\dagger S_\Psi
\end{equation}
for any $s \in \mathbb{R}$. In fact, the modular conjugation $J_\Psi$ maps any element of $\mathcal{A}$ to some element in its commutant $\mathcal{A}'$ \cite{Takesaki:1970aki}.
It is also straightforward to see that since a cyclic and separating state $\Psi$ for $\mathcal{A}$ is also cyclic and separating for $\mathcal{A}'$, one can construct 
a Tomita operator on $\mathcal{A}'$ which has to be equal to the one on $\mathcal{A}$, i.e.~$S_\Psi = S_\Psi'$.

Note that both operators leave the state invariant: $S_\Psi \ket{\Psi} = J_\Psi \ket{\Psi} = \ket{\Psi}$. One can therefore view $\Psi$
as the canonical purification of a thermal equilibrium state in a doubled Hilbert space. This invariance then means that the equilibrium state's thermal evolution 
is trivial, whilst we have a symmetry between operators acting on either of its factors.

Given the modular operator, the \emph{modular automorphism group} is the unitary group generated by $\Delta_{\Psi}^{is},~s \in \mathbb{R}$, and maps $\mathcal{A}$ to itself under conjugation known as a modular flow\footnote{The idea that this modular flow generates a time flow was proposed in \cite{Connes:1994hv}.}
\begin{equation}
    \hat{a}(s) := \Delta_\Psi^{-is} \hat{a} \Delta_\Psi^{is}, \quad \forall \hat{a} \in \mathcal{A}.
    \label{eq:modularAut}
\end{equation} 
This is in contrast to $J_\Psi$ which maps $\mathcal{A} \to \mathcal{A}'$ under conjugation, i.e.~$\mathcal{A}' = J_\Psi \mathcal{A} J_\Psi$. In this context, the \emph{modular Hamiltonian} is the generator of this modular flow and is defined 
as
\begin{equation}
    \hat{H}_\Psi := - \log \Delta_\Psi.
    \label{eq:modularH}
\end{equation}
In fact, the opposite also works where one can construct the unique vacuum state out of a given modular conjugation operator \cite{Ipek:2018dne}.

As an example, consider the vacuum state $\Omega$ of Minkowski space after Euclidean continuation and consider the two Rindler wedges. The modular operator is then $\Delta_\Omega = \exp(-2 \pi \hat{K})$ \cite{Bisognano:1976za}. 
In this expression, $\hat{K}$ generates future-directed boosts in the right wedge and past-directed ones in the left wedge. A similar observation holds in the de Sitter static patch and its causal complement with $\Omega$ being the Bunch--Davies state.
That $\Psi$ is a thermal state with respect to its modular Hamiltonian follows from it giving the state the Kubo--Martin--Schwinger (KMS) property 
\begin{equation}
    \label{eq:KMScondition}
    \expval{\hat{a} \Delta_\Psi^{-is} \hat{b}}{\Psi} = \expval{\hat{b} \Delta_\Psi^{1+is} \hat{a}}{\Psi}, \qquad \forall \hat{a}, \hat{b} \in \mathcal{A}, \, s \in \mathbb{R}.
\end{equation}
Again, this works for factors of all types, leading to a notion of thermality even for type III algebras on which the modular operator does not factorise. 
If the algebra were of type I, then the Hilbert space would be factorisable as $\mathcal{H} = \mathcal{H}_L \otimes \mathcal{H}_R$ and the modular Hamiltonian could be split in a left and right piece
\begin{equation}
    \label{eq:split}
    \hat{H}_\Psi = \hat{H}_L - \hat{H}_R,
\end{equation}
where both $\hat{H}_L$ and $\hat{H}_R$ are separately bounded operators on their respective factors. 
While such a split is formally possible for type III$_1$ factors, and often done, the resulting Hamiltonians are totally divergent and thus non-existent due to the infinite entanglement of 
the state rendering it non-factorisable. Nonetheless, $\hat{H}_\Psi$ remains well-defined in this case.

All of the above seems rather abstract from a physical point of view: essentially getting thermal physics through the KMS property out of rather abstract mathematical notions.
One can also consider the opposite and start by demanding thermal physics through the KMS property for some Hermitian operator. It follows that the only operator which can generate thermal time evolution in this sense 
is precisely the modular operator with the aforementioned properties \cite{Sorce:2023gio}. 

We can also apply the above definitions when we have any arbitrary second vector $\Phi$. This defines the \emph{relative Tomita operator} $S_{\Psi \vert \Phi}$ and \emph{relative modular operator} $\Delta_{\Psi \vert \Phi}$ as
\begin{equation}
    S_{\Phi \vert \Psi} \hat{a} \ket{\Psi} = \hat{a}^\dagger \ket{\Phi}, \quad \Delta_{\Psi \vert \Phi} = S_{\Phi \vert \Psi}^\dagger S_{\Phi \vert \Psi}
    \label{eq:tomitaRel}
\end{equation}
which also allows for a polar decomposition in $J_{\Phi \vert \Psi}$ and $\Delta_{\Phi \vert \Psi}$ with properties
\begin{equation}
    J^\dagger_{\Phi | \Psi} = J_{\Psi | \Phi}, \quad J_{\Phi | \Psi} \Delta_{\Phi | \Psi}^{1/2} J_{\Psi | \Phi} = \Delta_{\Psi | \Phi}^{-1/2},
\end{equation} 
stemming from $S_{\Psi | \Phi} S_{\Phi | \Psi} = \mathds{1}$. While $\Psi$ still needs to be cyclic and separating, this is not necessary 
for $\Phi$.\footnote{In the case that $\Phi$ is not separating, $\text{ker}~S_{\Psi \vert \Phi}$ has to be taken into account, if $\Phi$ is not cyclic the image of $S_{\Phi \vert \Psi}$ is not a dense subspace. 
However, these non-trivialities are not important for what follows.}

The relative modular group is similarly the group of unitary transformations $\Delta_{\Phi \vert \Psi}^{is}, s \in \mathbb{R}$ with relative modular Hamiltonian $\hat{H}_{\Phi \vert \Psi}$, leading 
to a KMS-like property 
\begin{equation}
    \expval{\hat{a} \Delta_{\Phi | \Psi}^{-is} \hat{b}}{\Phi} = \expval{\hat{b} \Delta_{\Phi | \Psi}^{1+is} \hat{a}}{\Psi},  \qquad \forall \hat{a}, \hat{b} \in \mathcal{A}, s \in \mathbb{R}.
\end{equation}
This also gives us a method of computing the relative entropy between the two states $\Phi$ and  $\Psi$. By Araki's formula \cite{Araki:1976zv}, it is the nonnegative quantity 
\begin{equation}
    S_{\Phi \vert \Psi}(\mathcal{U}) := - \expval{\log \Delta_{\Phi \vert \Psi}}{\Psi}.
\end{equation}
In the case that $\Phi = \hat{a}' \Psi$ with $\hat{a}' \in \mathcal{A}'$ and unitary, the relative entropy vanishes and in particular $\expval{\hat{a}}{\Phi} = \expval{\hat{a}}{\Psi}$ for all $\hat{a} \in \mathcal{A}$: this means that the two states cannot be distinguished from each other.
The other extreme is when $\Phi$ is not separating for $\mathcal{A}$ and $\Delta_{\Phi \vert \Psi}$ therefore has a zero eigenvalue, leading to a divergent relative entropy.
Furthermore, the relative entropy defined in this way obeys a similar monotonicity property as in quantum mechanics \cite{Lieb:1973cp}. If $\tilde{U} \subset U$ then it follows that 
$S(U)_{\Phi \vert \Psi} \geq S(\tilde{U})_{\Phi \vert \Psi}$ \cite{Uhlmann1977}. 

In the case of non-relativistic quantum mechanics, we can define density matrices $\rho, \sigma$ associated to the states $\Psi, \Phi$ respectively 
and recover
\begin{equation}
     S_{\Phi \vert \Psi}(\mathcal{U}) = \Tr(\rho \log \rho) - \Tr(\rho \log \sigma).
\end{equation} 
which is usually taken to be the definition of the relative entropy between two density matrices in any textbook.

Finally, we mention two more important objects which relate the modular flow between different states - the \emph{Connes cocycles} \cite{Connes1973, Connes1994}
\begin{equation}
    \begin{split}
        u_{\Phi | \Psi}(s) &:= \Delta^{is}_{\Phi | \Psi} \Delta^{-is}_\Psi = \Delta^{is}_\Phi \Delta^{-is}_{\Psi | \Phi}, \\
        u'_{\Psi | \Phi}(s) &:= \Delta^{-is}_{\Phi | \Psi} \Delta^{is}_\Phi = \Delta^{-is}_\Psi \Delta^{is}_{\Psi | \Phi}.
    \end{split}
\end{equation}
These are two unitary operators lying in $\mathcal{A}$ and $\mathcal{A}'$ respectively. We will only mention them by name and definition, as it is not a crucial element for the main body of this dissertation.

\section{Type classification}

Now that the modular operator has been introduced, let us discuss the type classification of von Neumann factors. In fact, we have already given some 
specifics throughout the previous section, but will gather the relevant differences here. A compact version can be found in table \ref{tab:typeClassification}.

We will begin with the type which is the most severe in the sense of having the least amount of structure: type III. An algebra of this type basically has no well-defined trace nor density matrices but 
does allow for a well-defined Tomita operator from which the modular operator and conjugation follow.
Creating quantum states as discussed in Sect.~\ref{app:type} is impossible and the modular operator 
cannot be factorised in pieces acting on $\mathcal{A}$ and $\mathcal{A}'$ separately which are each non-divergent. In other words, the factorisation 
$\Delta_\Psi = \rho_\Psi (\rho_\Psi')^{-1}$, leading to the split \eqref{eq:split} is not possible. Consequently, absolute entropies are ill-defined, only relative entropies are well-defined.
Such an algebra has necessarily a modular flow which is \emph{outer}, i.e.~the modular Hamiltonian is not an element of the algebra nor is it affiliated to it. 
These are the algebras encountered when considering the algebra of a QFT associated to a subregion $\mathcal{U}$ \cite{WittenRevModPhys.90.045003,10.1143/PTP.32.956}. 
More specifically, they are of type III$_1$.\footnote{More generally, there are type III$_\lambda$ algebras with $\lambda \neq 1$ when there is a periodic action on its center.}

Type I and II algebras are much more well-behaved. For a cyclic-separating state $\Psi$, the factorisation $\Delta_\Psi = \rho_\Psi (\rho_\Psi')^{-1}$ with $\rho_\Psi \in \mathcal{A}$ and 
$\rho_\Psi' \in \mathcal{A}'$ does exist, such that it leads to a well-defined trace on $\mathcal{A}$
\begin{equation}
    \Tr(\hat{a}) := \expval{\rho_\Psi^{-1} \hat{a}}{\Psi}, \qquad \forall \hat{a} \in \mathcal{A},
\end{equation} 
and one can show that this is for instance cyclic by using the properties of the modular operator $\Delta_\Psi$. Consequently, quantum states are well-defined and 
entropies are computable. Moreover, note that the modular flow on $\mathcal{A}$ becomes \emph{inner} as it is generated by (bounded functions of) $- \log \rho_\Psi$ which is an element of $\mathcal{A}$ itself, in contrast 
with a type III algebra. 

The difference between type I and II is that type I allows for pure states while type II only has mixed states.\footnote{In terms of algebraic projectors, some finite projectors 
exist but there does not exist a minimal projector for a type II factor \cite{Sorce:2023fdx,Landsman:2026cbz}.} Consequently, the trace of a type II algebra is not simply a sum over states but rather 
an infinite sum over so-called `weights'.
Additionally, a type II factor can be further subdivided in II$_1$ and II$_\infty$, the difference telling us whether or not there is a state of maximal entropy. 
For type II$_1$ algebras there is one, and all relative entropies are finite, whilst a II$_\infty$ has at least one state of infinite entropy leading to some relative entropies being 
infinite as well. Namely, the 'tracial' state for which $\Delta_\Psi = \mathds{1}$ is not normalisable and leads to a divergent entropy. A type I algebra is essentially regular quantum mechanics, as any $\mathcal{B}(\mathcal{H})$ is of this type. 
For type II algebras, both subclasses are encountered in physics as `gravitational algebras', discussed in Ch.~\ref{ch:crossedProduct}, following from a crossed product construction
which is the topic of the next section.

\begin{table}[h!]
    \centering
    \caption[Type classification of von Neumann factors]{Table of differences in properties between the different types of a von Neumann algebra factor based on the modular operator $\Delta_\Psi$.}
    \label{tab:typeClassification}
    \setlength{\tabcolsep}{12pt}
    \begin{tabular}{lcccc}\toprule
        & I & II$_1$ & II$_\infty$ & III$_1$ \\ \midrule
        Modular operator $\Delta_\Psi$ & \checkmark & \multicolumn{2}{c}{\checkmark} & \checkmark \\\addlinespace
        Factorisable $\Delta_\Psi = \rho_\Psi (\rho_\Psi')^{-1}$ & \checkmark & \multicolumn{2}{c}{\checkmark} & $\times$ \\\addlinespace
        Modular flow $\Delta^{-is}_\Psi \hat{a} \Delta^{is}_\Psi$  & inner & \multicolumn{2}{c}{inner} & outer \\\addlinespace
        Trace $\Tr(.)$ & \checkmark & \multicolumn{2}{c}{\checkmark} & $\times$ \\\addlinespace
        Density operators $\rho \in \mathcal{A}$ & pure \& mixed & \multicolumn{2}{c}{mixed} & $\times$ \\\addlinespace
        Maximal entropy & \checkmark & \checkmark & $\times$ & $\times$ \\ \bottomrule
    \end{tabular}
\end{table}

\section{The crossed product algebra}
\label{app:reviewCrossedProduct}

The final ingredient to understand the construction in Ch.~\ref{ch:qrfReview} and why it works is that of the crossed product and Takesaki duality \cite{10.1007/BF02392041, Takesaki:1970aki, Connes1973, Connes1994, Takesaki2002a}. 
In essence, one can see this as a way of constructing a type II algebra from a type III algebra given some extra degrees of freedom while it reduces to a regular tensor product if the algebra were 
already of type I or II. In other words, given a type III algebra, there is a way to construct an algebra which allows for well-defined density operators with a better behaved entropy. 
Let us spell the construction out, more abstractly first, and then consider the case of modular flow.

We are given a (von Neumann) \emph{covariant system} $(\mathcal{A}, G, \alpha)$ which consists of a von Neumann algebra $\mathcal{A}$, a locally compact group $G$, and a continuous homomorphism 
$\alpha: G \to \text{Aut}(\mathcal{A})$ which is the group of $*$-automorphisms. Through $\alpha$ we acquire an action of $G$ on $\mathcal{A}$. Moreover, on this system we consider a \emph{covariant representation} $(\mathcal{H}, u, \pi)$ 
consisting of a Hilbert space $\mathcal{H}$, a unitary representation $\hat{U}: G \to U(\mathcal{H})$ where $U(\mathcal{H})$ is the unitary group on $\mathcal{H}$, and a normal representation in the algebra of bounded operators $\pi: \mathcal{A} \to \mathcal{B}(\mathcal{H})$,
satisfying the covariance condition 
\begin{equation}
    \hat{U}(g) \pi(\hat{a}) \hat{U}^*(g) = \pi \circ \alpha_g(a), \quad \forall g \in G, \hat{a} \in \mathcal{A}.
\end{equation}
When $\mathcal{A}$ is already represented by a set of operators acting on a Hilbert space, then one can write $\alpha_g(\hat{a}) = \hat{U}(g) \hat{a} \hat{U}^*(g)$ such that $\alpha_g$ is just the adjoint action $\text{Ad}_\mathcal{\hat{U}}$.
The statement above then reduces to the representation $\pi$ commuting with the automorphisms $\alpha_g$.
If $\hat{G}^a$ are the generators of the automorphism group, then the unitary can be written as $\hat{U}(g) = \text{exp}(-i s_a \hat{G}^a)$ where the $s_a \in \mathbb{R}$ parametrise the group element $g$ as coordinates on the group. 
The generators $\hat{G}^a$ are not necessarily elements of $\mathcal{A}$. As we have seen, if there is no unitary $\hat{U} \in \mathcal{A}$ such that $\alpha_g = \text{Ad}_\mathcal{\hat{U}}$, the automorphism group is outer. 

The crossed product is defined using a \emph{regular covariant representation} $(\hat{\mathcal{H}}, \hat{\lambda}, \pi_\alpha)$ on $\hat{\mathcal{H}} \equiv L^2(G , \mathcal{H})$, the space of $L^2$-functions from $G$ to $\mathcal{H}$ with 
\begin{equation}
    \label{eq:crossed}
    \begin{split}
        (\hat{\lambda}(g) \xi)(h) = \xi(g^{-1} h), &\quad (\pi_\alpha(\hat{a}) \xi)(h) = \alpha^{-1}_h(\hat{a})\xi(h), \\
        \Rightarrow \quad \hat{\lambda}(g) \pi_\alpha(\hat{a}) \hat{\lambda}^*(g) &= \pi_\alpha \circ \alpha_g(\hat{a}),
    \end{split}
\end{equation}
$\forall g,h \in G,~\hat{a} \in \mathcal{A},~\xi \in \hat{\mathcal{H}}$.
The first condition tells us $\lambda$ is a left translation/regular unitary representation. The \emph{crossed product} is then defined as 
\begin{equation}
    \mathcal{A} \rtimes_\alpha G := \langle \pi_\alpha(\mathcal{A}), \hat{\lambda}(G) \rangle'',
\end{equation}
where the angular brackets mean the (von Neumann) algebra generated by $\pi_\alpha(\mathcal{A})$ and $\hat{\lambda}(G)$ on $\hat{\mathcal{H}}$.\footnote{In some contexts this is rather called the `reduced crossed product', and the term `crossed product' is reserved for the generalisation where 
the representation is not necessarily regular \cite{Phillips2017}. This is important when considering non-ideal quantum reference frames.} 

Now, how does this apply to our setup of interest: the algebra $\mathcal{A}$ of suitable smeared QFT operators associated to some region $\mathcal{U}$?
Since in this case $\mathcal{A} \subseteq \mathcal{B}(\mathcal{H})$, with $\mathcal{H}$ the global Hilbert space, the representation $\pi$ is rather trivial.
For $G$ we take the modular automorphism group to be the translation group $(\mathbb{R},+)$ such that $\alpha_s(\hat{a})$, where $s \in \mathbb{R}$, is nothing but the modular flow \eqref{eq:modularAut}, and that the unitary $\hat{U}(s)$ is 
identified with the modular operator $\Delta^{is}_\Psi$ for some cyclic and separating state $\Psi$. Hence, it follows that the generator is the modular Hamiltonian $\hat{H}_\Psi$. 
Since $\mathcal{A}$ is a type III$_1$ algebra, $\exp(-is\hat{H}_\Psi) \notin \mathcal{A}$ such that the modular flow is an outer flow. This happens when the modular flow 
is ergodic, which means that the only operators which are invariant under the modular Hamiltonian are multiples of the identity, i.e.~defining the fixed-point algebra $\mathcal{A}^\alpha := \{\hat{a} \in \mathcal{A}~|~\alpha_g(\hat{a}) = \hat{a} \}$, one has that 
$\mathcal{A}^{H_\Psi} = \mathbb{C} \mathds{1}$.\footnote{If the flow were inner, then bounded functions of the modular Hamiltonian would be elements of the fixed-point algebra rendering it non-trivial.}

Then what is the goal of the crossed product? One can interpret this as a construction which internalises the modular flow generated by $\hat{H}_\Psi$ such that the modular flow on this new algebra is 
inner. This has immense consequences, as the following was proven in \cite{Takesaki2002a}
\begin{center}  
    \fbox{ \begin{minipage}[c]{0.9 \textwidth}
            \textit{The modular automorphism group for the crossed product algebra is inner. This means that $\mathcal{A} \rtimes_\alpha G$ is a type I or II factor since a factor with an inner modular automorphism group can never be of type III.}
    \end{minipage}  } 
\end{center}

To internalise the outer modular flow, one requires some extra structure and degrees of freedom. This is essentially the role of the regular covariant representation. 
For the translation group at hand, let us consider $\hat{U}_C(s) = \exp(-is\hat{H}_C) \in \mathcal{B}(\mathcal{H}_C)$ to implement a regular unitary representation of the translation group on the extra Hilbert space $\mathcal{H}_C = L^2(\mathbb{R})$.
Let $\hat{\mathcal{H}} = \mathcal{H} \otimes \mathcal{H}_C$ such that the representation $\pi_\Delta: \mathcal{A} \to \hat{\mathcal{A}}$ is just $\pi_\Delta(\hat{a}) = \hat{a} \otimes \mathds{1}_C$. 
On this larger Hilbert space the crossed product thus becomes 
\begin{equation}
    \label{eq:cross}
    \mathcal{A} \rtimes_\Delta \mathbb{R} = \Big\langle \hat{a} \otimes \mathds{1}_C, e^{-it(\hat{H}_C - \hat{H}_\Psi)} \,\Big|\, \hat{a} \in \mathcal{A}; t \in \mathbb{R} \Big\rangle''.
\end{equation}
This gives us a non-trivial algebra which is at least of type II. For future reference, if there is some canonically conjugate operator $\hat{T}$ to $\hat{H}_C$ such that 
$\comm{\hat{T}}{\hat{H}_C} = i$, then by means of unitary conjugation one can bring this algebra in the alternate `twisted' form 
\begin{equation}
    \label{eq:twistedCrossed}
    \mathcal{A} \rtimes_\Delta \mathbb{R} \cong \Big\langle e^{-i \hat{T} \hat{H}_\Psi} (\hat{a} \otimes \mathds{1}_C) e^{i \hat{T} \hat{H}_\Psi}, e^{-it\hat{H}_C} \,\Big|\, \hat{a} \in \mathcal{A}; t \in \mathbb{R}  \Big\rangle'',
\end{equation}
which will be important in the main body. In fact, the first elements are the relational observables $\dirac{C}{0}{\hat{a}}$ for ideal frames \eqref{eq:idealDirac} while the second ones are the reorientations.

First of all, if the algebra were type I or II already, implying that $\exp(-is\hat{H}_\Psi) \in \mathcal{A}$, then this construction is superfluous as it becomes a regular tensor product.
Secondly, one can now ask whether the crossed product algebra with the modular automorphism group depends on the cyclic and separating vector $\Psi$ we pick to construct the modular operator.
It turns out it does not in fact depend on $\Psi$ up to some equivalence given by the Connes cocycle \cite{Connes1973}.

Finally, how did this construction exactly internalise the modular flow? For this, we need to make use of Takesaki duality to find an algebra isomorphic to the crossed product to see this. 
We will only mention its result, details and proofs 
can be found in \cite{Takesaki2002a, bams/1183537424, Nakagami1976DualAO, 10.2969/jmsj/03030495}, namely that 
the crossed product can be understood as a fixed-point algebra 
\begin{equation}
    \mathcal{A} \rtimes_\alpha G~\cong~(\mathcal{A} \otimes \mathcal{B}(L^2(G)))^{\alpha~\otimes~\rho},
    \label{eq:duality}
\end{equation}
where $\rho$ is an action of $G$ on $\mathcal{B}(L^2(G))$ defined by $\rho(s) = \text{Ad}_{\hat{\lambda}_G}^{-1} (s)$ with 
$(\hat{\lambda}_G(g) \xi)(h) = \xi(g^{-1} h)$ for $\xi \in L^2(G)$.\footnote{This is the same definition as in (\ref{eq:crossed}) but here $\hat{\lambda}_G$ acts on elements of $L^2(G)$ instead of $\hat{\mathcal{H}}$.} 

For the specific case of the modular automorphism group as the translation group we have been considering, we note that $\hat{\lambda}_G(s)$ is essentially generated by 
$\hat{H}_C$ such that $\alpha \otimes \rho$ is generated by $\hat{H}_\Psi + \hat{H}_C$, hence 
\begin{equation}
    \mathcal{A} \rtimes_\Delta \mathbb{R} \cong (\mathcal{A} \otimes \mathcal{B}(\mathcal{H}_C))^{H_\Psi + H_C},
\end{equation}
which is the algebra of operators acting on $\mathcal{H} \otimes \mathcal{H}_C$ commuting with $\hat{H}_\Psi + \hat{H}_C$. 
In this sense, conjugating an element with $\exp(-it\hat{H}_\Psi)$ is the same as conjugating it with $\exp(it\hat{H}_C)$ for 
$t \in \mathbb{R}$. Hence, the modular flow has become inner due to the inclusion of (bounded functions of) $\mathcal{H}_C$ in \eqref{eq:cross}.
Hence, the addition of the reorientations to the relational observables, leading to \eqref{eq:twistedCrossed}, has turned the modular flow inner, resulting in the type transition, 
which will be discussed more in-depth in Ch.~\ref{ch:qrfReview}.

\chapter{The covariant phase space}
\label{app:CPS}

This appendix is meant to give the reader a short overview of the covariant phase space formalism \cite{Witten_Crnkovic,Lee:1990nz, Wald:1993nt, Jacobson:1993vj, Wald:1999wa, Iyer:1994ys, Iyer:1995kg} which 
is used in Ch.~\ref{ch:linearisation} and Ch.~\ref{ch:covariant}.

We will follow the thorough review by Gieres \cite{Gieres:2021ekc}.

\section{Historical note}

Canonical quantisation starts from a Hamiltonian principle on a canonical phase space with a Poisson bracket which is then replaced by a commutator \`a la Dirac. However, because time is treated on a different footing, one needs to pick out a distinguished time coordinate; 
Lorentz or general covariance is not manifest. Subsequently, proofs of relativistic invariance of results are much harder. 
Instead, we want a manifestly covariant way of quantising appropriate for relativistic theories. This leads us to the \textit{covariant phase space formalism} \cite{Witten_Crnkovic,Lee:1990nz, Wald:1993nt, Jacobson:1993vj, Wald:1999wa, Iyer:1994ys, Iyer:1995kg}.
It is a particularly powerful toolkit to study the implications of special and general covariance on concepts such as symmetries, charges, subregions, etc. It notably led to the identification of the black hole entropy 
as a Noether charge by Wald \cite{Wald:1993nt}. It was this paper together with Lee and Wald's exposition on the subject \cite{Lee:1990nz}, and Crnkovi\'c and Witten's construction for Yang-Mills theories and GR \cite{Witten_Crnkovic} that made this formalism more popular and particularly widespread in the GR community and later in the high-energy physics community.\footnote{For a historical overview, see \cite{Khavkine:2014kya}.}

In this approach, we start with a classical field theory defined by a local variational principle for a set of dynamical fields on a spacetime manifold. The solution space of its equations of motion 
is a presymplectic manifold in the presence of gauge symmetries \cite{Souriau1970, PhysRev.89.4, M_Henneaux_1984, Lee:1990nz}. The generating vector fields of these gauge symmetries constitute the null directions of the presymplectic 2-form. After quotienting out the associated gauge group, it becomes a proper symplectic manifold with a Poisson structure given by the inverse 
of the symplectic 2-form; this turns it into a phase space \cite{Kijowski:1973gi, Kijowski:1976ze}. This bracket together with the algebra of smooth functions constitutes a Poisson algebra of observables which can be quantised. 
Relatively recently, a more complete framework for dealing with boundary terms has been introduced in \cite{Harlow:2019yfa}.

\section{Symplectic reduction}

Let us consider a relativistic field theory governed by a Lagrangian density $L(\phi, \partial_\mu \phi)$ built from 
the fields $\phi^a: M \to \mathds{R}$ on a spacetime manifold $M$ of dimension $n$. 
The dynamics of the field $\phi^a$ are as usual governed by an action principle $S[\phi] = \int_M L$. The goal is to extract a Poisson bracket structure from the action principle which can then be  
quantised \`a la Dirac. 

Geometrically, infinitesimal field variations $\delta$ are now regarded as field/vertical derivatives in the space of field configurations $\mathcal{F}$, with local coordinates $\phi^a$, and can be thought of in the same way 
as the exterior derivative $\dd$ in the sense that it similarly defines a Grassmann algebra through the construction of field-space forms such that $\delta: \Omega^k(\mathcal{F}) \to \Omega^{k+1}({\mathcal{F}})$ and $\delta^2 = 0$.  
Because the two operations commute $\comm{\dd}{\delta} = 0$, we can consider combined field-space and spacetime $(k,l)$-forms as elements of the set 
$\Omega^k(\mathcal{F}) \times \Omega^{l}(M) \equiv \Omega^{k,l}(\mathcal{F}, M)$. \footnote{The two can be combined into the more mathematically rigorous variational bicomplex approach on which one considers field and jet bundles instead. For instance, 
a field is a section $s:M \to E$ where $E := M \times \mathcal{F}$ is a vector bundle. Locally it takes the form $s(x) = (x,\phi(x))$.} 
In particular $L$ is a $(0,n)$-form, i.e.~a top form w.r.t.~the spacetime manifold $M$ and is basically a functional times the volume form $\eps$.

Varying the Lagrangian above generally leads to 
\begin{equation}   
    \label{eq:deltaL}
    \delta L = E_a \delta \phi^a + \dd{\theta}
\end{equation}
with $E_a \approx 0$ being the bulk equation of motion, which we use to define the weak equality $\approx$ if they are satisfied, and $\theta \in \Omega^{1,n-1}(\mathcal{F}, M)$ the \textit{presymplectic potential}. From the latter we can construct the 
\textit{presymplectic current} by acting with a field derivative $\omega := \delta \theta \in \Omega^{2,n-1}(\mathcal{F}, M)$, which is spacetime-closed $\dd{\omega} \approx 0$ on-shell, and obviously field-exact. 
Finally, the \textit{presymplectic form} $\Omega$ on the space of 
on-shell configurations $\mathcal{S} \subset \mathcal{F}$
is obtained from integrating the presymplectic current over a Cauchy surface $\Sigma$
\begin{equation}
    \Omega := \int_\Sigma \omega
\end{equation}
which in fact does not depend on the choice of $\Sigma$ on-shell with suitable boundary conditions and is also field-closed $\delta \Omega = 0$. With this 2-form, we can define a Poisson bracket which turns the space of solutions 
$\mathcal{S}$ in a phase space. The \textit{covariant phase space} is precisely this infinite-dimensional space. In flat space, or locally, one can define the Darboux coordinates $(\phi^a, \pi^\mu_a)$ with the latter being the 
conjugate momenta $\pi^\mu_a = \partial L / \partial (\partial_\mu \phi^a)$ in order to obtain more familiar results. The presymplectic potential for instance then takes the canonical form $\theta = \pi^\mu_a \delta \phi^a$.

The fact that $\Omega$ does not depend on the chosen Cauchy slice follows from $\omega$ being closed on-shell, leading to conservation of $\Omega$. Taking another variation of \eqref{eq:deltaL} results in 
\begin{equation}
    0 = \delta^2 L = \delta E_a \delta \phi^a + \dd \omega,
\end{equation}
so $\dd \omega$ is proportional to the equations of motion, such that on-shell it is spacetime closed. Subsequently, integrating $ \dd \omega$ over $N \subset M$ for which $\partial N = \Sigma_0 \cup \Sigma_f \cup \Gamma$, where $\Sigma_i$ are two Cauchy slices connected by a spacelike boundary $\Gamma$, yields
\begin{equation}
    \int_N \dd \omega = \int_{\partial N} \omega = \int_{\Sigma_f} \omega - \int_{\Sigma_i} \omega + \int_\Gamma \omega \approx 0,
\end{equation}
which implies that for suitable fall-off conditions such that $\omega |_\Gamma = 0$, we obtain 
\begin{equation}
    \label{eq:omegaConserv}
    \Omega_1 \approx \Omega_2,
\end{equation}
meaning conservation on-shell.

When no gauge symmetries are present, the above constructions are symplectic and $\mathcal{S}$ is already the physical phase space with a non-degenerate symplectic 2-form $\Omega$. However, 
when a gauge group $G$ is present, generated by some vector fields $\mathcal{X}_\alpha$ forming the Lie algebra $\mathfrak{g}$, then $\Omega$ is degenerate as $ \iota_{\mathcal{X}_\alpha} \Omega \approx 0$.\footnote{In this expression 
$\iota_X: \Omega^k(M) \to \Omega^{k-1}(M)$ is the interior product/contraction of order $-1$.}
So, the infinitesimal generators lie in the kernel of $\Omega$. From the presymplectic structure $(\mathcal{S}, \Omega)$ we can obtain the physical/reduced phase space $\mathcal{P}_\text{phys} := \mathcal{S} / G$ by taking the quotient with respect to the gauge group. 
On this quotient space there is a non-degenerate 2-form $\Omega_\text{phys}$ from which $\Omega$ can be retrieved via the pullback $\Omega = \pi^* \Omega_\text{phys}$ along $\pi: \mathcal{S} \to \mathcal{P}_\text{phys}$, see \cite{Lee:1990nz} for details.
The pair $(\mathcal{P}_\text{phys}, \Omega_\text{phys})$ is now a proper symplectic manifold consisting of a single symplectic leaf.
Having a symplectic 2-form naturally gives $\mathcal{P}_\text{phys}$ a Poisson structure with a non-degenerate Poisson bracket
\begin{equation}
    \acomm{F}{G}_\text{phys} = \Omega_\text{phys}(\pi_* X_F, \pi_*X_G), \quad \iota_{X_F} \Omega = \delta F,
    \label{eq:pBracket}
\end{equation}
with $X_F, X_G$ the Hamiltonian vector fields associated to the functionals $F,G$.
This bracket is equivalent to the Dirac bracket from the constrained Hamiltonian approach when considering observables to be gauge invariant functionals, and can be quantised by replacing it as 
$\acomm{.}{.} \to (i \hbar)^{-1} \comm{.}{.} $.

To relate the Poisson bracket to the symplectic form in terms of components, let us pick a basis $\Phi^a$, then 
\begin{equation}
    \Omega = \frac{1}{2} \Omega_{ab} \delta \Phi^a \delta \Phi^b.
\end{equation}
Knowing the components $\Omega_{ab}$, the Poisson bracket can be written in terms of components as well through 
\begin{equation}
    \label{eq:poissonTensor}
    \acomm{F}{G} = \frac{\partial F}{\partial \Phi^a}   (\Omega^{-1})^{ab} \frac{\partial G}{\partial \Phi^b},
\end{equation}
where $(\Omega^{-1})^{ab}$ is called the Poisson tensor.

\chapter{Derivations concerning Chapter 2}
\label{app:review}

This appendix is essentially the first appendix of \cite{DeVuyst:2024uvd}.

\section{Additional derivations concerning non-ideal frames}
\label{app_additionalnon-ideal}
\subsection{Fourier transform for non-ideal frames}
\label{app_fourier}

While the orientation states in Eq.~\eqref{eq:orientationStates} need not be orthogonal and the frame eigenvalue may not range over the full reals, 
a Fourier transform still exists \cite{Hoehn:2019fsy}. Indeed, 
\begin{eqnarray}
    \ket{\epsilon}=\frac{1}{\sqrt{2\pi \hbar}}\int_\mathbb{R}\dd{s}e^{-ig(\epsilon)}e^{is\epsilon/\hbar}\ket{s}\,
\end{eqnarray}
with overlap
\begin{eqnarray}
   \braket{\epsilon}{s}=\frac{1}{\sqrt{2\pi \hbar}} e^{ig(\epsilon)}e^{-is\epsilon /\hbar} \,.
\end{eqnarray}
Hence, for a state $\ket{\psi}$ with wave function $\psi(s)$
\begin{eqnarray}
    \ket{\psi}=\int\dd{s}\psi(s)\ket{s}
\end{eqnarray}
by making use of (\ref{eq:chi}) we get that
\begin{eqnarray}
    \label{fourier1}
    \tilde\psi(\epsilon):=\braket{\epsilon}{\psi}=\frac{1}{\sqrt{2\pi \hbar}}\int_\mathbb{R}\dd{s}e^{ig(\epsilon)}e^{-is\epsilon/\hbar}\psi(s).
\end{eqnarray}
Conversely, the inverse Fourier transformation returns a ``filtered version'' of the function $\psi(s)$, with eigenvalue support only on the spectrum, which describes an equivalent state on the frame Hilbert space.
\begin{equation}
    \begin{split}
        \label{invfourierfiltered}
        &\bar{\psi}(s):=\frac{1}{\sqrt{2\pi \hbar}}\int_{\sigma_R}\dd{\epsilon} e^{-ig(\epsilon)}e^{is\epsilon/\hbar}\tilde\psi(\epsilon)=\int\dd s'\psi(s')\braket{s}{s'}\,,\\
        &\int \dd s~ \bar{\psi}(s)\ket{s} = \int \dd s~ \psi(s)\ket{s}\,.
    \end{split}
\end{equation}

\subsection{Algebra of gauge-invariant system-frame observables and type conversion}
\label{app_ginvalg}

Here, we prove Eq.~\eqref{eq:gaugeinvalg} from Sect.~\ref{sect:physH}, i.e.\ that the algebra of gauge-invariant system-frame observables is comprised of relational observables, describing $S$ relative to $R$, and reorientations of $R$:
\begin{eqnarray}
    \left(\mathcal{A}_S \otimes \mathcal{B}(\mathcal{H}_R)\right)^{C}=\Big\langle O^\rho_R(\hat{a}_S),\hat{U}_R(s)\,\Big|\,\hat{a}_S\in\mathcal{A}_S;\, s\in\mathbb{R}\Big\rangle.
\end{eqnarray}
\indent To this end, consider any $\hat{O}\in\left(\mathcal{A}_S \otimes \mathcal{B}(\mathcal{H}_R)\right)^{C}$ and consider its `partial matrix elements' in the orientation states Eq.~\eqref{eq:orientationStates}
\begin{equation}
    \hat{O}(s,s'):=\langle s|\hat{O}|s'\rangle.
\end{equation}
Gauge invariance, i.e.\ $[\hat{U}_{SR}(s),\hat{O}]=0$ for all $s \in \mathbb{R}$, implies
\begin{eqnarray}
    \hat{O}(s,s')=\hat{U}_S(s)\hat{O}(0,s'-s)\hat{U}_S^\dag(s).
\end{eqnarray}
Since any such $\hat{O}(0,s'-s)$ can be written as a linear combination (or integral) of objects of the form $f(s'-s)\hat{a}_S$, where $f(t)$ is some function and $\hat{a}_S\in\mathcal{A}_S$, we have that a basis for such partial matrix elements is given by
\begin{equation}
    \{\hat{O}_{\tilde s,\hat{a}_S}(s,s')=\chi(s+\tilde s-s')\hat{U}_S(s)\,\hat{a}_S\,\hat{U}_S^\dag(s)\,|\,\hat{a}_S\in\mathcal{A}_S;~\tilde s\in\mathbb{R}\},
\end{equation}
where $\chi(s)$ is the frame state overlap distribution in Eq.~\eqref{eq:fuzzy}. To see this, consider an arbitrary function $f(s)$ and recall the Fourier transforms in App.~\ref{app_fourier}, setting $g(\epsilon)=0$ for simplicity,
\begin{eqnarray}
    f(s'-s)&=&\frac{1}{\sqrt{2\pi \hbar}}\int_{\sigma_R}\dd{\epsilon}e^{i(s'-s)\epsilon / \hbar}\tilde f(\epsilon)=\frac{1}{2\pi}\int_{\sigma_R}\dd{\epsilon}\int_\mathbb{R}\dd{\tilde s}e^{i(s'-s-\tilde s)\epsilon / \hbar}f(\tilde s)\nonumber\\
    &\underset{\eqref{eq:chi}}{=}&\int_\mathbb{R}\dd{\tilde s}\chi(s'-s-\tilde s) f(\tilde s).
\end{eqnarray}
Now integrating the basis elements and recalling Eq.~\eqref{eq:chi},
\begin{eqnarray}
    \int_\mathbb{R}\dd{s}\dd{s'}\hat{O}_{\tilde s,\hat{a}_S}(s,s')\ket{s}\!\bra{s'}&=&\int_\mathbb{R}\dd{s}\dd{s'}\braket{s+\tilde s}{s'}\ket{s}\!\bra{s'}\otimes \hat{U}_S(s)\,\hat{a}_S\,\hat{U}_S^\dag(s)\nonumber\\
    &=&\int_\mathbb{R}\dd{s}\ket{s}\!\bra{s+\tilde s}\otimes \hat{U}_S(s)\,\hat{a}_S\,\hat{U}_S^\dag(s) \left(\int_\mathbb{R}\dd{s'} \mathds{1}_S \otimes \ket{s'}\!\bra{s'}\right)\nonumber\\
    &\underset{\eqref{eq:relobs}}{=}&O_R^{\rho=0}(\hat{a}_S) \left(\mathds{1}_S \otimes \hat{U}_R^\dag(\tilde s)\right),
\end{eqnarray}
where we made use of the orientation state covariance \eqref{eq:clockcov} in the last line. 
This suffices for the claim since 
\begin{equation}
    \dirac{R}{\rho}{\hat{a}_S}= \hat{U}_R(\rho)\,O_R^{0}(\hat{a}_S)\,\hat{U}_R^\dag(\rho),
\end{equation}
i.e.\ frame reorientations change the $\rho$ label at which the relational observable is evaluated.

Next, we prove the statement in Sect.~\ref{sect:physH} that if $\mathcal{A}_S$ is a von Neumann algebra, then so is the gauge-invariant system-frame algebra $\left(\mathcal{A}_S \otimes \mathcal{B}(\mathcal{H}_R)\right)^{C}$. 
We begin with the case that $\hat{G}_R$ features a non-degenerate spectrum. We can then extend the frame to an auxiliary ideal frame if it is not already ideal. 
We extend the Hilbert space $\mathcal{H}_R$ to a new Hilbert space $\tilde{\mathcal{H}}_R=\mathcal{H}_R\oplus \mathcal{H}_{\rm add}$ by adding all the missing eigenstates to extend $\sigma_R$ over the full real line. 
In particular, by spectral decomposition, we extend the frame generator to a new operator $\tilde G_R$ on $\tilde{\mathcal{H}}_R$ which has a non-degenerate spectrum covering all of $\mathbb{R}$. 
At this stage the frame is ideal and we have $\tilde{\mathcal{H}}_R\simeq L^2(\mathbb{R})$. 

Extending the constraint to the extended kinematical Hilbert space $\tilde{\mathcal{H}}_{\rm kin}:=\mathcal{H}_S \otimes \tilde{\mathcal{H}}_R$, $\hat{C}\to \hat{G}_S + \tilde G_R$, the gauge-invariant algebra becomes a crossed product of $\mathcal{A}_S$ by the translation group generated by the system generator $\hat{G}_S$ \eqref{eq:twistedCrossed}:
\begin{equation}
    \begin{split}
        \label{crossedproductapp}
        \left(\mathcal{A}_S \otimes\mathcal{B}(L^2(\mathbb{R})_R)\right)^{\hat{G}_S + \tilde G_R} &=\mathcal{A}_S\rtimes_{\hat{U}_S}\mathbb{R} \\
        &=\Big\langle e^{-i\tilde R \hat{G}_S } \,\hat{a}_S\, e^{i\tilde R  \hat{G}_S },e^{-is\tilde G_R}\,\big|\,\hat{a}_S\in\mathcal{A}_S;\,s\in\mathbb{R}\Big\rangle'',
    \end{split}
\end{equation}
where $\tilde R$ is the self-adjoint operator conjugate to $\tilde G_R$ on $\tilde{\mathcal{H}}_R$. This is a von Neumann algebra when $\mathcal{A}_S$ is one. 
The crossed product is not necessarily a factor, even if $\mathcal{A}_S$ is. However, it is one when $\mathcal{A}_S$ is a type $\rm{III}_1$ factor and $\hat{G}_S$ is the modular generator associated with a cyclic and separating vector $\ket{\psi_S}$ in $\mathcal{H}_S$ for $\mathcal{A}_S$. 
In this case, the crossed product is a von Neumann factor of type $\rm{II}_\infty$.

Some intuition regarding why such a type transition must occur can be garnered by first noting that type $\rm{III}_1$ algebras have only outer modular flows, meaning that $\hat{G}_S$ itself cannot be an element of $\mathcal{A}_S$. 
However, a related state can easily be identified on $\mathcal{H}_S \otimes \tilde{\mathcal{H}}_R$ for which $\hat{G}_S$ continues to act as the modular generator, now for the full crossed product algebra.  
In particular, the (non-normalisable) state $\ket{\psi_S} \otimes \ket{\tilde s_R=0}$ has this property, as can be easily checked.  A modular flow on elements $\hat{a}_S\in \mathcal{A}_S\rtimes_{\hat{U}_S}\mathbb{R}$ of the crossed product algebra is thus given by
\begin{equation}
    e^{-is \hat{G}_S}\hat{a}_S e^{is \hat{G}_S} 
    = e^{is \tilde G_R}e^{-is (\hat{G}_S+\tilde G_R)}\hat{a}_Se^{is (\hat{G}_S+\tilde G_R)}e^{-is \tilde G_R}
    = e^{is \tilde G_R}\hat{a}_Se^{-is \tilde G_R},
    \quad s\in \mathbb{R}\,,
\end{equation}
where we have used the fact that the crossed product algebra commutes with $\hat{G}_S+\tilde G_R$.  We see that $\tilde G_R$ itself generates a modular flow for the crossed product algebra, and since bounded functions of $\tilde G_R$ are part of the algebra, this is now an inner modular flow.  
The crossed product algebra therefore cannot be of type $\rm{III}$.  In fact, Takesaki \cite{Takesaki1979} further showed how to leverage this inner modular flow to identify a trace on the crossed product algebra, demonstrating that it is of type $\rm{II}_\infty$ (see App.~\ref{app:vonNeumann} and appendix B of \cite{Jensen:2023yxy} for a related summary in this context). 
Thus, it is the addition of the frame reorientations, given by $\tilde G_R$, to the algebra that is responsible for turning the modular flow inner and thereby for the type conversion. This is the same conclusion we drew at the end of App.~\ref{app:reviewCrossedProduct} where we considered the case of a modular Hamiltonian.

To show that the gauge-invariant system-frame algebra for the original (i.e. non-extended) frame generator is also a von Neumann algebra, we first note that $\hat{G}_R=\tilde\Pi_{|R}\tilde{G}_R$, where $\tilde\Pi_{|R}$ is the orthogonal projector on $\tilde{\mathcal{H}}_R$ onto its subspace $\mathcal{H}_R$. 
When $\sigma_R$ is just an interval, it is given by $\tilde\Pi_{|R}:=\Theta(\epsilon_{\rm max}-\tilde{G}_R)\Theta(\tilde{G}_R-\epsilon_{\rm min})$, where $\epsilon_{\rm max/min}$ are the spectral limits of the original $\hat{G}_R$; otherwise, it is given by a sum over such products of $\Theta$-functions over the respective intervals. 
Since the extended frame reorientations $\text{exp}(-is\tilde G_R)$ constitute a basis of bounded functions of $\tilde G_R$, we have that $\tilde\Pi_{|R}$ is contained in the crossed product algebra in Eq.~\eqref{crossedproductapp}.

Next, we note that the orientation states of the two generators according to Eq.~\eqref{eq:orientationStates} are related by $\ket{\rho}=\tilde\Pi_{|R}\ket{\tilde{\rho}}$. Hence,
\begin{equation}\label{tilderelobs}
    O^{0}_R(\hat{a}_S)=\tilde\Pi_{|R}\left(e^{-i\tilde R \hat{G}_S } \,\hat{a}_S\, e^{i\tilde R  \hat{G}_S }\right)\tilde\Pi_{|R}.
\end{equation}
For the original gauge-invariant system-frame algebra, we thus have that it is a subalgebra of the crossed product
\begin{equation}
    \left(\mathcal{A}_S \otimes \mathcal{B}(\mathcal{H}_C)\right)^{C}=\tilde\Pi_{|R}\left(\mathcal{A}_S\rtimes_{\hat{U}_S}\mathbb{R}\right)\tilde\Pi_{|R}.
\end{equation}
In general, $\Pi\mathcal{A}\Pi$ is a von Neumann algebra if $\mathcal{A}$ is a von Neumann algebra containing the projection $\Pi$ \cite[statement EP7, p.~21]{Joneslec}; $\Pi\mathcal{A}\Pi$ is further a factor, if $\mathcal{A}$ is \cite[footnote 7]{Chandrasekaran:2022cip}. 
This proves the claim. In particular, if $\mathcal{A}_S$ is a type $\rm{III}_1$ factor and $\hat{G}_S$ an associated modular generator, then $ \left(\mathcal{A}_S \otimes \mathcal{B}(\mathcal{H}_R)\right)^{C}$ is a type II factor. 
We emphasise that the von Neumann structure is at this stage defined in terms of the kinematical Hilbert space. In Sect.~\ref{sect:vN}, we explore the von Neumann nature of the action of these algebras on the physical Hilbert space.

The case when $\hat{G}_R$ has a degenerate spectrum, but the degeneracy is eigenvalue independent (except possibly in a set of measure zero) follows from this and is discussed in Sect.~\ref{sect:degSuperselection}; 
when there is also an operational superselection, $ \left(\mathcal{A}_S \otimes \mathcal{B}(\mathcal{H}_R)\right)^{C}$ is then still a von Neumann algebra when $\mathcal{A}_S$ is but decomposes across degeneracy sectors and can thus not be a factor.

\subsection{Bounded physical operators from bounded kinematical ones}
\label{app_bounded}

In this appendix, we use the reduction theorem
\begin{equation}
    \mathcal{R}_R(\rho)\mathcal{O}_R^\rho(\hat{a}_S)\mathcal{R}_R^\dag(\rho)=\Pi_{|R}\,\hat{a}_S\,\Pi_{|R},\quad\qquad \hat{a}_S\in\mathcal{L}(\mathcal{H}_S)
\end{equation}
from \cite{Hoehn:2019fsy} in Eqs.~\eqref{obsredthm} and~\eqref{equivred} to briefly prove the statement in Sect.~\ref{sect:obsred} that every element in $\mathcal{B}(\mathcal{H}_{\rm phys})$ can be obtained from an element in $\mathcal{B}(\mathcal{H}_{\rm kin})$ via the relational observable construction in Eq.~\eqref{eq:relobs} 
and that this relational observable is also bounded, hence an element of $\left(\mathcal{B}(\mathcal{H}_{\rm kin})\right)^{C}$. Relational observables are thus complete on the physical Hilbert space.

We begin with the case that $\hat{G}_R$ is non-degenerate. Since $\mathcal{R}_R(\rho)$ is unitary and $\Pi_{|R}$ is bounded, we have that $r({O}_R^\rho(\hat{a}_S))\in\mathcal{B}(\mathcal{H}_{\rm phys})$ 
if and only if $\hat{a}_S\in\mathcal{B}(\mathcal{H}_S)$, where we recall that $r$ is the representation of $\mathcal{A}_{\rm inv}$ on $\mathcal{H}_{\rm phys}$. Similarly, $\hat{a}_S \otimes \mathds{1}_R \in\mathcal{B}(\mathcal{H}_{\rm kin})$ if and only if $\hat{a}_S\in\mathcal{B}(\mathcal{H}_S)$. 
We will now also demonstrate that $\dirac{R}{\rho}{\hat{a}_S}\in\left(\mathcal{B}(\mathcal{H}_{\rm kin})\right)^{C}$ if and only if $\hat{a}_S\in\mathcal{B}(\mathcal{H}_S)$. 
To see this, we again extend $R$ to an auxiliary ideal frame if it is not already ideal, as in App.~\ref{app_ginvalg}. 
On the extended kinematical Hilbert space $\tilde{\mathcal{H}}_{\rm kin}$ we can then write, as in Eq.~\eqref{tilderelobs},
\begin{equation}
    O^{\rho}_R(\hat{a}_S)=\tilde\Pi_{|R}\left(e^{-i(\tilde R-\rho) \hat{G}_S } \,\hat{a}_S\, e^{i(\tilde R-\rho)  \hat{G}_S }\right)\tilde\Pi_{|R}.
\end{equation}
Since $e^{-i(\tilde R-\rho) \hat{G}_S }$ is unitary on  $\tilde{\mathcal{H}}_{\rm kin}$ and $\tilde\Pi_{|R}$ is bounded, we see that $\dirac{R}{\rho}{\hat{a}_S}\in\mathcal{B}(\tilde{\mathcal{H}}_{\rm kin})$ if and only if $\hat{a}_S$ is bounded. 
But if $\dirac{R}{\rho}{\hat{a}_S}$ is bounded on $\tilde{\mathcal{H}}_{\rm kin}$, it clearly is also bounded in the subspace $\mathcal{H}_{\rm kin}=\tilde\Pi_{|R}(\tilde{\mathcal{H}}_{\rm kin})$ on which it has support. 
Since the argument holds for any $\hat{a}_S\in\mathcal{B}(\mathcal{H}_S)$ and since the unitarity of $\mathcal{R}_R$ entails $\mathcal{B}(\mathcal{H}_{\rm phys})\simeq\Pi_{|R}\mathcal{B}(\mathcal{H}_S)\Pi_{|R}$, this proves the claim.

In the case of a frame with eigenvalue-independent $\hat{G}_R$-degeneracy (except possibly in a set of measure zero), this argument holds per $\lambda$-superselection sector, cf.~Sect.~\ref{sect:degclock2}.

\subsection{Reduced Hilbert space decomposition for non-ideal frames}
\label{app_non-idealclockTPS}

Here, we explain the decomposition in Eq.~\eqref{non-idealdecompeq} of the main text, establishing that non-ideal frames induce a direct sum/integral of TPSs on $\mathcal{H}_{\rm phys}$.

Consider the projector $\Pi_{|1}$ in Eq.~\eqref{pi1}. It restricts the eigenvalues of $\hat{G}_S + \hat{G}_2$ on the physical Hilbert space to
\begin{equation}
    \label{eq: eval constraint 1}
    -\epsilon^{\text{max}}_1 \leq \eps_S + \eps_2  \leq -\epsilon^{\text{min}}_1.
\end{equation}
Let us first investigate which system eigenvalues are compatible with \textit{any} eigenvalue of $\hat{G}_2$.  
Employing the extrema of $\sigma_2$ in the bounds \eqref{eq: eval constraint 1} implies that for system eigenvalues in the range
\begin{equation}
    \label{stringent2}
    -\epsilon^{\text{max}}_1 - \epsilon^{\text{min}}_2  \leq \eps_S \leq -\epsilon^{\text{min}}_1 - \epsilon^{\text{max}}_2 ,
\end{equation}
any eigenvalue of $\hat{G}_2$ can occur and remain consistent with the constraint.  This range is non-empty if $\sigma_1$ contains $\sigma_2$.
Denoting by $\Pi_S$ the projector onto this eigenvalue range, we have that the tensor product $\Pi_S(\mathcal{H}_S) \otimes \mathcal{H}_{R_2}$ is a subspace of $\mathcal{H}_{|1}$.

Next, let us consider the eigenvalue range
\begin{equation}
    \label{range2}
    -\epsilon^{\text{min}}_1 - \epsilon^{\text{max}}_2 <\eps_S\leq -\epsilon^{\text{min}}_1 - \epsilon^{\text{min}}_2 .
\end{equation}
System eigenvalues cannot be larger than the upper bound on the right while still satisfying $\eps_S+\eps_2\in-\sigma_1$ for \emph{some} $\eps_2\in\sigma_2$. For any fixed $\eps_S$, the compatible $R_2$ eigenvalues are 
\begin{equation}
    \label{range3}
    \epsilon^{\rm min}_2\leq \eps_2\leq -\epsilon^{\rm min}_1-\eps_S.
\end{equation}
For any $\eps_S$ in the range \eqref{stringent2}, this imposes no restriction on $\eps_2$. However, for $\eps_S$ in the range \eqref{range2} this is different. 
Parametrising such system eigenvalues as $\eps_S=-\epsilon^{\text{min}}_1 - \epsilon^{\text{max}}_2 + \delta$ with $0<\delta\leq+\epsilon_2^{\rm max}-\epsilon_2^{\rm min}$, Eq.~\eqref{range3} entails
\begin{equation}
    \epsilon^{\rm min}_2\leq \eps_2\leq \epsilon_2^{\rm max}-\delta,
\end{equation}
and so the admissible $R_2$ eigenvalues become squashed from above in an $\eps_S$-dependent manner. Assuming $\sigma_S:=\rm{Spec}(\hat{G}_S)$ to be purely continuous, we can thus write these contributions to $\mathcal{H}_{|1}$ as 
\begin{equation}
    \mathcal{H}_{SR_2}^+:=\int^{-\epsilon^{\rm min}_1-\epsilon_2^{\rm min}}_{-\epsilon_1^{\rm min}-\epsilon_2^{\rm max}}\dd{\eps}_S \mathcal{H}_S^{\eps_S} \otimes \Pi_{2}^{[\epsilon_2^{\rm min},-\epsilon_1^{\rm min}-\eps_S]}\left(\mathcal{H}_{R_2}\right),
\end{equation}
where $\Pi_{2}^{[\epsilon_2^{\rm min},-\epsilon_1^{\rm min}-\eps_S]}$ is the projector onto the subspace of $\mathcal{H}_{R_2}$ compatible with Eq.~\eqref{range3} and $\mathcal{H}_S^{\eps_S}$ is the improper subspace spanned by states with fixed eigenvalue $\eps_S$. 
When $\hat{G}_S$ is degenerate, as will typically be the case for modular Hamiltonians of QFTs with multiple species, the tensor product under the integral will be non-trivial. 
Hence, $\mathcal{H}_{SR_2}^+$ is a direct integral of TPSs. When $\sigma_S$ is discrete, this will turn into a direct sum instead.

One similarly treats system eigenvalues in the range
\begin{eqnarray}
    -\epsilon_1^{\rm max}-\epsilon_2^{\rm max}\leq \eps_S<-\epsilon_1^{\rm max}-\epsilon_2^{\rm min},
\end{eqnarray}
resulting in another direct integral/sum of TPSs 
\begin{equation}
    \mathcal{H}_{SR_2}^-:=\int^{-\epsilon^{\rm max}_1-\epsilon_2^{\rm min}}_{-\epsilon_1^{\rm max}-\epsilon_2^{\rm max}}\dd{\eps}_S \mathcal{H}_S^{\eps_S} \otimes \Pi_{2}^{[-\epsilon_1^{\rm max}-\eps_S,\epsilon_2^{\rm max}]}\left(\mathcal{H}_{R_2}\right).
\end{equation} 
This establishes the decomposition in Eq.~\eqref{non-idealdecompeq}.

\chapter{Derivations concerning Chapter 3}
\label{app:crossedProduct}

The contents of this appendix are based on the appendices of \cite{DeVuyst:2024uvd}.

\section{Constraint implementation via the \texorpdfstring{$T$}{T}-map}
\label{app_doublecheck}

Here we briefly check that the $T$-map in Eq.~\eqref{eq:isom} implements the constraint Eq.~\eqref{2clockconstraint2} (with relative minus sign between the clock Hamiltonians as in Eq.~\eqref{extcon}) 
also for non-ideal clocks as used in the main body (\cite[section 4.2]{Chandrasekaran:2022cip} used ideal clocks in their implementation). 

We have
\begin{align}
        T_2\hat{H}\ket{\psi} &= \int_\mathbb{R}\dd{t}e^{-it(\hat{H}_S+\hat{H}_1)}\ket{\hat{H}\psi(t)}=\int_\mathbb{R}\dd{t}e^{-it(\hat{H}_S+\hat{H}_1)}\left((\hat{H}_S+\hat{H}_1)\ket{\psi(t)}-\ket{\hat{H}_2\psi(t)}\right) \nonumber \\
        &= -\int_\mathbb{R}\dd{t} e^{-it(\hat{H}_S+\hat{H}_1)}\left(i\partial_{t}\ket{\psi(t)}+\ket{\hat{H}_2\psi(t)}\right)\,,
\end{align}
where we used partial integration and that $\lim_{t\to\pm\infty}\ket{\psi(t)}=0$, coming from $\ket{\psi}\in\mathcal{H}_{\rm kin}$ being square integrable. Now
\begin{eqnarray}
    \ket{\hat{H}_2\psi(t)}=\bra{t}\hat{H}_2\ket{\psi}=-i\partial_{t}\ket{\psi(t)}\,,
\end{eqnarray}
where we invoked Eq.~\eqref{eq:orientationStates}. Hence, reduced states solve the constraint in the sense that
\begin{eqnarray}
    T_2\hat{H}\ket{\psi}=0\,,\qquad\forall\,\ket{\psi}\in\mathcal{H}_{\rm kin}\,.
\end{eqnarray}

\section{Details of derivation of density operator}
\label{Appendix: density operator details}

We first demonstrate that
\begin{equation}
    S_{\psi_{R_{\bar{i}}}} (\ket{\varphi}\otimes\bra{\zeta}) = e^{\beta \hat{H}_{R_{\bar{i}}}/2} \ket{\zeta} \otimes \bra{\varphi}e^{-\beta \hat{H}_{R_{\bar{i}}}/2}.
\end{equation}
is the Tomita operator of $\ket*{\psi_{R_{\bar{i}}}}$. For any $\hat{a}\in \mathcal{B}(\mathcal{H}_{R_{\bar{i}}})$, one has
\begin{equation}
    \begin{split}
        S_{\psi_{R_{\bar{i}}}} \hat{a} \ket*{\psi_{R_{\bar{i}}}} &= S_{\psi_{R_{\bar{i}}}} \hat{a} \bigotimes_{C_j\in R_{\bar{i}}}\int_{\sigma_j} \dd{\epsilon_j} \ket{\epsilon_j}\otimes \bra{\epsilon_j} e^{-\beta \hat{H}_{R_{\bar{i}}}/2} \\
        &= \bigotimes_{C_j\in R_{\bar{i}}}\int_{\sigma_j} \dd{\epsilon_j} \ket{\epsilon_j}\otimes \bra{\epsilon_j} \hat{a}^\dagger e^{-\beta \hat{H}_{R_{\bar{i}}}/2}\\
        &= \bigotimes_{C_j\in R_{\bar{i}}}\int_{\sigma_j} \dd{\epsilon_j} \int_{\sigma_j} \dd{\epsilon_j'}\ket{\epsilon_j}\otimes \bra{\epsilon_j} \hat{a}^\dagger \ket*{\epsilon_j'}\bra*{\epsilon_j'}e^{-\beta \hat{H}_{R_{\bar{i}}}/2}\\
        &= \bigotimes_{C_j\in R_{\bar{i}}}\int_{\sigma_j} \dd{\epsilon_j} \int_{\sigma_j} \dd{\epsilon_j'}\ket{\epsilon_j} \bra{\epsilon_j} \hat{a}^\dagger \ket*{\epsilon_j'}\otimes\bra*{\epsilon_j'}e^{-\beta \hat{H}_{R_{\bar{i}}}/2}\\
        &= \bigotimes_{C_j\in R_{\bar{i}}} \int_{\sigma_j} \dd{\epsilon_j'}\hat{a}^\dagger \ket*{\epsilon_j'}\otimes\bra*{\epsilon_j'}e^{-\beta \hat{H}_{R_{\bar{i}}}/2}
        = \hat{a}^\dagger \ket*{\psi_{R_{\bar{i}}}} ,
    \end{split}
\end{equation}
as required.

Next, let us show that the state $\ket{\Psi}$ defined in~\eqref{Equation: Psi tracial state} is separating for the algebra $\mathcal{A}_{SR}^H$. Consider the map 
\begin{equation}
    \gamma: \mathcal{H}_S \otimes  \bigotimes_{C_j\in R_{\bar{i}}} \big(\mathcal{H}_j\otimes \mathcal{H}_j^* \big)\otimes \mathcal{H}_i \to \mathcal{H}_S \otimes  \bigotimes_{C_j\in R_{\bar{i}}} \big(\mathcal{H}_j\otimes \mathcal{H}_j^* \big)\otimes \mathcal{B}(\mathcal{H}_i) 
\end{equation}
defined by
\begin{equation}
    \gamma: \ket{\alpha} \mapsto \int_\mathds{R} \dd{t} \exp(-it(\hat{H}_S + \hat{H}_{R_{\bar{i}}} - \hat{H}_{R_{\bar{i}}^*} + \hat{H}_i)) \ket{\alpha} \bra{t}_i e^{\beta \hat{H}_i/2},
\end{equation}
where $\hat{H}_{R_{\bar{i}}} = \sum_{C_j\in R_{\bar{i}}} \hat{H}_j$, and the ${}^*$ in $\hat{H}_{R_{\bar{i}}^*}$ denotes that it is the same operator but acting on the second copy of the frames $R_{\bar{i}}$, i.e.\ on $\mathcal{H}_j^*$. 
Then one may confirm, using the resolution of the identity in terms of the clock states $\ket{t}_i$, and the fact that $(\hat{H}_S + \hat{H}_{R_{\bar{i}}} - \hat{H}_{R_{\bar{i}}^*})\ket*{\psi_{SR_{\bar{i}}}} = 0$, 
\begin{equation}
    \gamma \hat{a} \ket{\Psi} = \hat{a} (\ket*{\psi_{SR_{\bar{i}}}}\otimes \mathds{1}_{i}),
\end{equation}
Since $\ket*{\psi_{SR_{\bar{i}}}}$ is separating, we can have $\gamma \hat{a}\ket{\Psi}=0$ only if $\hat{a}=0$, which implies $\ket{\Psi}$ is separating. 

Let us also show that the state $\ket{\Psi}$ is cyclic over the image $\widetilde{\mathcal{H}}_{SR_{\bar{i}}R_{\bar{i}}^*C_i}$ of the projection operator $\widetilde\Pi$ defined in~\eqref{Equation: trace projection widetilde Pi}. 
Consider a general operator in the algebra, which may be written in the form 
\begin{equation}
    \hat{A} = \int_\mathds{R} \dd{t} \hat{U}_i(t) O_{R_i}^0(\hat{a}(t)) 
    e^{\beta \hat{H}_i/2}\in \mathcal{A}_{SR}^H, 
\end{equation}
with $\hat{a}:\RR\to \mathcal{A}_S\otimes\mathcal{B}(\mathcal{H}_{R_{\bar{i}}})$. Then we have 
\begin{equation}
    \begin{split}
        \hat{A} \ket{\Psi}
        &=\int_\mathds{R} \dd\tau \int_\mathds{R} \dd t~
        e^{-i \tau \hat{H}} \hat{a}(t)\otimes \ket{t}_i\bra{0}_i e^{i\tau \hat{H}}\ket*{\psi_{SR_{\bar{i}}}}\otimes\ket{0}_i\\
        &=\int_\mathds{R} \dd\tau \int_\mathds{R} \dd t~
        \exp(-i\tau(\hat{H}_S+\hat{H}_{R_{\bar{i}}}-\hat{H}_{R^*_{\bar{i}}}+\hat{H}_i)) \bra{\tau}\ket{0}_i \hat{a}(t) \ket*{\psi_{SR_{\bar{i}}}}\otimes\ket{t}_i\\
        &=\widetilde{\Pi}\int_\mathds{R} \dd t ~ \hat{a}(t) \ket*{\psi_{SR_{\bar{i}}}}\otimes\ket{t}_i,
    \end{split}
\end{equation}
where in the second line we used $\bra{0}_i e^{i \tau \hat{H}}\ket*{\psi_{SR_{\bar{i}}}} = \bra{\tau}_i e^{i \tau \hat{H}_{R^*_{\bar{i}}}} \ket*{\psi_{SR_{\bar{i}}}}$ since $(\hat{H}_S+\hat{H}_{R_{\bar{i}}}-\hat{H}_{R^*_{\bar{i}}})\ket*{\psi_{SR_{\bar{i}}}}=0$.
Since $\ket*{\psi_{SR_{\bar{i}}}}$ is cyclic for $\mathcal{A}_S\otimes \mathcal{B}(\mathcal{H}_{R_{\bar{i}}})$, we can vary over all states in $\widetilde{\mathcal{H}}_{SR_{\bar{i}}R_{\bar{i}}^*C_i}$ in this way, so $\ket{\Psi}$ is cyclic over this subspace.

Next, we demonstrate that~\eqref{Equation: Psi tracial Tomita} is the Tomita operator of $\ket{\Psi}$: 
\begin{align}
        &S_\Psi \hat{a} \ket{\Psi}  \nonumber \\
        &= \int_\mathds{R} \dd{t} e^{\beta \hat{H}_i/2} \ket{t}_i\exp(-it(\hat{H}_S + \hat{H}_{R_{\bar{i}}} - \hat{H}_{R_{\bar{i}}^*}))S_{\psi_{SR_{\bar{i}}}} \bra{-t}_i e^{-\beta \hat{H}_i/2} \hat{a} e^{-\beta \hat{H}_i/2}\ket{0}_i \ket*{\psi_{SR_{\bar{i}}}} \nonumber \\
        &= \int_\mathds{R}\dd{t} e^{\beta \hat{H}_i/2} \ket{t}_i\exp(-it(\hat{H}_S + \hat{H}_{R_{\bar{i}}} - \hat{H}_{R_{\bar{i}}^*}))\bra{0}_i e^{-\beta \hat{H}_i/2} \hat{a}^\dagger e^{-\beta \hat{H}_i/2}\ket{-t}_i \ket*{\psi_{SR_{\bar{i}}}} \nonumber \\
        &= \int_\mathds{R}\dd{t} e^{\beta \hat{H}_i/2} \ket{t}_i\bra{t}_i e^{-\beta \hat{H}_i/2} \hat{a}^\dagger e^{-\beta \hat{H}_i/2}\ket{0}_i \ket*{\psi_{SR_{\bar{i}}}} \nonumber \\
        &= \hat{a}^\dagger \ket{\Psi},
\end{align}
as required. We then have the modular operator
\begin{equation}
    \begin{split}
        \Delta_\Psi &= S_\Psi^\dagger S_\Psi\\
        &=\begin{multlined}[t]
            \int_\mathds{R}\dd{t}\int_\mathds{R}\dd{t'} e^{-\beta \hat{H}_i/2} \ket{-t}_i S_{\psi_{SR_{\bar{i}}}}^\dagger \\
            \exp(i(\hat{H}_S + \hat{H}_{R_{\bar{i}}} - \hat{H}_{R_{\bar{i}}^*})(t-t')) \bra{t}_i e^{\beta \hat{H}_i}\ket{t'}_i S_{\psi_{SR_{\bar{i}}}} \bra{-t'}_ie^{-\beta \hat{H}_i/2}
        \end{multlined}\\
        &= \begin{multlined}[t]
            \int_\mathds{R}\dd{t}\int_\mathds{R}\dd{t'} e^{-\beta \hat{H}_i/2} \ket{-t}_i \Delta_{\psi_{SR_{\bar{i}}}} \\
            \exp(i(\hat{H}_S + \hat{H}_{R_{\bar{i}}} - \hat{H}_{R_{\bar{i}}^*})(t-t')) \bra{t'}_i e^{\beta \hat{H}_i}\ket{t}_i \bra{-t'}_ie^{-\beta \hat{H}_i/2}
        \end{multlined}\\
        &= \int_\mathds{R} \dd{t}\int_\mathds{R}\dd{t'} \exp(-i(\hat{H}_S + \hat{H}_{R_{\bar{i}}} - \hat{H}_{R_{\bar{i}}^*}+\hat{H}_i)t)e^{\beta \hat{H}_i/2}\ket{-t'}_i\braket{t}{0}_i \bra{-t'}_i e^{-\beta \hat{H}_i/2} \\
        &= \widetilde{\Pi}.
    \end{split}
\end{equation}
where in the third line we used that 
\begin{equation}
    \exp(i(t-t')(\hat{H}_S + \hat{H}_{R_{\bar{i}}} - \hat{H}_{R_{\bar{i}}^*}))S_{\psi_{SR_{\bar{i}}}} \exp(-i(t-t')(\hat{H}_S + \hat{H}_{R_{\bar{i}}} - \hat{H}_{R_{\bar{i}}^*})) = S_{\psi_{SR_{\bar{i}}}},
\end{equation}
and in the fourth line we changed variables $t \to  t'-t - i\beta$. Thus $\Delta_\Psi$ is the identity (on $\widetilde{\mathcal{H}}_{SR_{\bar{i}}R_{\bar{i}}^*C_i}$).

Next, we show that~\eqref{Equation: phi Psi relative tomita} is the relative Tomita operator from $\ket{\Psi}$ to a physical state $\Ket{\phi}$ with $\ket*{\phi_{|i}(\tau)} = \mathcal{R}_i(\tau)\Ket{\phi}$.
This may be confirmed as follows:
\begin{equation}
    \begin{split}
        S_{\phi|\Psi}\hat{a}\ket{\Psi} &= \Pi_{\text{phys}}\int_\mathds{R}\dd{t}\ket{t}_i S_{\phi_{|i}(0)|\psi_{SR_{\bar{i}}}}\bra{0}_i \hat{a} \ket{t}_i\ket*{\psi_{SR_{\bar{i}}}} \\
        &= \Pi_{\text{phys}} \int_\mathds{R}\dd{t}\ket{t}_i \bra{t}_i \hat{a}^\dagger \ket{0}_i\ket*{\phi_{|i}(0)} \\
        &= \Pi_{\text{phys}} \hat{a}^\dagger \ket*{\phi_{|i}(0)}\ket{0}_i \\
        &= r(\hat{a})^\dagger \Pi_{\text{phys}} \ket*{\phi_{|i}(0)}\ket{0}_i = r(\hat{a})^\dagger \Ket{\phi}.
    \end{split}
\end{equation}
Using the identity
\begin{equation}
    \exp\Big(-it(\hat{H}_S+\sum_{j\ne i} \hat{H}_j) \Big) S_{\phi_{|i}(0)|\psi_{SR_{\bar{i}}}} \exp(it(\hat{H}_S+\hat{H}_{R_{\bar{i}}}-\hat{H}_{R_{\bar{i}}^*})) = S_{\phi_{|i}(t)|\psi_{SR_{\bar{i}}}},
\end{equation}
we thus have the relative modular operator (na\"ively in computing this object we might get a $\Pi_{\text{phys}}^2$, but the target space of the relative Tomita operator is the physical Hilbert space, whose inner product we should use when contracting $S_{\phi|\Psi}^\dagger$ with $S_{\phi|\Psi}$ -- this removes one factor of $\Pi_{\text{phys}}$, as described in Sect.~\ref{sect:physH})
\begin{align}
        \Delta_{\phi|\Psi} &= S_{\phi|\Psi}^\dagger S_{\phi|\Psi} \\
    &= 
    \begin{multlined}[t]
        \int_\mathds{R}\dd{t}\exp(i(t-i\beta/2)(\hat{H}_S+\hat{H}_{R_{\bar{i}}}-\hat{H}_{R_{\bar{i}}^*}+\hat{H}_i))\ket{0}_i S_{\phi_{|i}(0)|\psi_{SR_{\bar{i}}}}^\dagger\bra{t}_i \\
        \int_\mathds{R} \dd{t'}\exp(-it'(\hat{H}_S+\sum_{j=1}^n \hat{H}_{j})) \\
        \int_\mathds{R}\dd{t''}\ket{t''}_i S_{\phi_{|i}(0)|\psi_{SR_{\bar{i}}}}\bra{0}_i \exp(-i(t''+i\beta/2)(\hat{H}_S+\hat{H}_{R_{\bar{i}}}-\hat{H}_{R_{\bar{i}}^*}+\hat{H}_i))
    \end{multlined} \nonumber\\
    &= 
    \begin{multlined}[t]
        e^{\beta \hat{H}_i/2}\int_\mathds{R}\dd{t}\int_\mathds{R}\dd{t'}\int_\mathds{R}\dd{t''}\exp(i(t-t')(\hat{H}_S+\hat{H}_{R_{\bar{i}}}-\hat{H}_{R_{\bar{i}}^*}))\ket{-t}_i \bra{t''}\ket{t-t'}_i  \\
        \Delta_{\psi_{SR_{\bar{i}}}}^{-1/2} S_{\phi_{|i}(-t')|\psi_{SR_{\bar{i}}}}^\dagger S_{\phi_{|i}(0)|\psi_{SR_{\bar{i}}}}\Delta_{\psi_{SR_{\bar{i}}}}^{-1/2}\bra{-t''}_i \exp(-it''(\hat{H}_S+\hat{H}_{R_{\bar{i}}}-\hat{H}_{R_{\bar{i}}^*}))e^{\beta \hat{H}_i/2}
    \end{multlined}\nonumber\\
    &= 
    \begin{multlined}[t]
        e^{\beta \hat{H}_i/2}\int_\mathds{R}\dd{t}\exp(it(\hat{H}_S+\hat{H}_{R_{\bar{i}}}-\hat{H}_{R_{\bar{i}}^*}+\hat{H}_i))\bra{0}\ket{t}_i\int_\mathds{R}\dd{t'}\int_\mathds{R}\dd{t''}  \\
        \exp(-it''(\hat{H}_S+\hat{H}_{R_{\bar{i}}}-\hat{H}_{R_{\bar{i}}^*}))\Delta_{\psi_{SR_{\bar{i}}}}^{-1/2} S_{\phi_{|i}(t')|\psi_{SR_{\bar{i}}}}^\dagger S_{\phi_{|i}(0)|\psi_{SR_{\bar{i}}}}\Delta_{\psi_{SR_{\bar{i}}}}^{-1/2}\\
        \otimes e^{-it'\hat{H}_i}\ket{t''}_i\bra{t''}_i \exp(it''(\hat{H}_S+\hat{H}_{R_{\bar{i}}}-\hat{H}_{R_{\bar{i}}^*}))e^{\beta \hat{H}_i/2}
    \end{multlined}\nonumber\\
    &= \widetilde{\Pi} e^{\beta \hat{H}_i/2}\int_\mathds{R} \dd{t'} e^{-it'\hat{H}_i} O_{R_i}^0(\Delta_{\psi_{SR_{\bar{i}}}}^{-1/2} S_{\phi_{|i}(t')|\psi_{SR_{\bar{i}}}}^\dagger S_{\phi_{|i}(0)|\psi_{SR_{\bar{i}}}}\Delta_{\psi_{SR_{\bar{i}}}}^{-1/2}) e^{\beta \hat{H}_i/2}.\nonumber
\end{align}
In the fourth line we changed variables $t\to t+t'+t''$, $t'\to -t'$, and $t''\to -t''$. Note that we can get rid of the $\widetilde{\Pi}$ at the front, if we treat this as an operator acting on $\widetilde{\mathcal{H}}_{SR_{\bar{i}}R_{\bar{i}}^*C_i}$. To summarise the above, we have
\begin{equation}
    \Delta_{\phi|\Psi} = e^{\beta \hat{H}_i/2}\int_\mathds{R} \dd{t} e^{-it\hat{H}_i} O_{C_i}^\tau(\Delta_{\psi_{SR_{\bar{i}}}}^{-1/2} S_{\phi_{|i}(\tau+t)|\psi_{SR_{\bar{i}}}}^\dagger S_{\phi_{|i}(\tau)|\psi_{SR_{\bar{i}}}}\Delta_{\psi_{SR_{\bar{i}}}}^{-1/2}) e^{\beta \hat{H}_i/2},
\end{equation}
where we have also used covariance of the dressed observable to include an additional $\tau$ parametrisation.

We have
\begin{equation}
    \Delta_{\psi_{SR_{\bar{i}}}}^{-1/2} S_{\phi_{|i}(t')|\psi_{SR_{\bar{i}}}}^\dagger S_{\phi_{|i}(0)|\psi_{SR_{\bar{i}}}}\Delta_{\psi_{SR_{\bar{i}}}}^{-1/2} \in \mathcal{A}_S\otimes\mathcal{B}(\mathcal{H}_{R_{\bar{i}}}),
    \label{Equation: modular combination in the algebra}
\end{equation}
which is what justifies writing the term in the integrand above as a dressed observable. To see this, suppose $\hat{a},\hat{b},\hat{c}\in\mathcal{A}_S\otimes\mathcal{B}(\mathcal{H}_{R_{\bar{i}}})$. Then 
\begin{equation}
    \begin{split}
        \MoveEqLeft\bra*{\psi_{SR_{\bar{i}}}} \hat{a} S_{\psi_{SR_{\bar{i}}}}^\dagger S_{\phi_{|i}(t')|\psi_{SR_{\bar{i}}}}^\dagger S_{\phi_{|i}(0)|\psi_{SR_{\bar{i}}}}S_{\psi_{SR_{\bar{i}}}} \hat{b}\hat{c} \ket*{\psi_{SR_{\bar{i}}}} \\
    &= \bra*{\psi_{SR_{\bar{i}}}} \hat{b}\hat{c} S_{\phi_{|i}(0)|\psi_{SR_{\bar{i}}}}^\dagger S_{\phi_{|i}(t')|\psi_{SR_{\bar{i}}}}\hat{a}\ket*{\psi_{SR_{\bar{i}}}} \\
    &= \bra*{\phi_{|i}(t')}\hat{a}\hat{b}\hat{c}\ket*{\phi_{|i}(0)} \\
    &= \bra*{\psi_{SR_{\bar{i}}}} \hat{a}\hat{b} S_{\psi_{SR_{\bar{i}}}}^\dagger S_{\phi_{|i}(t')|\psi_{SR_{\bar{i}}}}^\dagger S_{\phi_{|i}(0)|\psi_{SR_{\bar{i}}}}S_{\psi_{SR_{\bar{i}}}} \hat{c} \ket*{\psi_{SR_{\bar{i}}}}.
    \end{split}
\end{equation}
Since $\ket*{\psi_{SR_{\bar{i}}}}$ is cyclic, we may conclude that 
\begin{equation}
    S_{\psi_{SR_{\bar{i}}}}^\dagger S_{\phi_{|i}(t')|\psi_{SR_{\bar{i}}}}^\dagger S_{\phi_{|i}(0)|\psi_{SR_{\bar{i}}}}S_{\psi_{SR_{\bar{i}}}} \in (\mathcal{A}\otimes\mathcal{B}(\mathcal{H}_{R_{\bar{i}}}))'.
\end{equation}
But we have
\begin{equation}
    \Delta_{\psi_{SR_{\bar{i}}}}^{-1/2} S_{\phi_{|i}(t')|\psi_{SR_{\bar{i}}}}^\dagger S_{\phi_{|i}(0)|\psi_{SR_{\bar{i}}}}\Delta_{\psi_{SR_{\bar{i}}}}^{-1/2} = J_{\psi_{SR_{\bar{i}}}}\qty\big(S_{\psi_{SR_{\bar{i}}}}^\dagger S_{\phi_{|i}(t')|\psi_{SR_{\bar{i}}}}^\dagger S_{\phi_{|i}(0)|\psi_{SR_{\bar{i}}}}S_{\psi_{SR_{\bar{i}}}})J_{\psi_{SR_{\bar{i}}}},
\end{equation}
where $J_{\psi_{SR_{\bar{i}}}}$ is the modular conjugation of $\ket*{\psi_{SR_{\bar{i}}}}$. Since the modular conjugation gives an isomorphism between the algebra and its commutant, we have~\eqref{Equation: modular combination in the algebra}.

Within the perspective of a clock $C_i\in R$, at time $\tau$, the density operator is given by \eqref{eq:reducedDensityIntermed}. We can show this as follows:
\begin{equation}
    \begin{split}
        \rho_{\phi|i}(\tau) &= \mathcal{R}_i(\tau)\rho_\phi \mathcal{R}_i(\tau)^\dagger  \\
    &= 
    \begin{multlined}[t]
    e^{-S_{0,R}}e^{-\beta(\hat{H}_S+\sum_{j\ne i}\hat{H}_j)/2} \int_\mathds{R} \dd{t} e^{it(\hat{H}_S+\sum_{j\ne i} \hat{H}_j)}\\
    \Pi_{|i}\Delta_{\psi_{SR_{\bar{i}}}}^{-1/2} S_{\phi_{|i}(\tau+t)|\psi_{SR_{\bar{i}}}}^\dagger S_{\phi_{|i}(\tau)|\psi_{SR_{\bar{i}}}}\Delta_{\psi_{SR_{\bar{i}}}}^{-1/2}\Pi_{|i} e^{-\beta(\hat{H}_S+\sum_{j\ne i}\hat{H}_j)/2} 
    \end{multlined}\\
    &= e^{-S_{0,R}-\beta (\hat{H}_{R^c}+\hat{H}_{R_{\bar{i}}^*})} \int_\mathds{R} \dd{t} e^{it(\hat{H}_S+\sum_{j\ne i}\hat{H}_j)} \Pi_{|i} S_{\phi_{|i}(\tau+t)|\psi_{SR_{\bar{i}}}}^\dagger S_{\phi_{|i}(\tau)|\psi_{SR_{\bar{i}}}}\Pi_{|i}.
    \end{split}
\end{equation}
Note that
\begin{align}
        S_{\phi_{|i}(\tau+t)|\psi_{SR_{\bar{i}}}}^\dagger &S_{\phi_{|i}(\tau)|\psi_{SR_{\bar{i}}}}\Pi_{|i} = \int_\mathds{R}\dd{t'} S_{\phi_{|i}(\tau+t)|\psi_{SR_{\bar{i}}}}^\dagger S_{\phi_{|i}(\tau)|\psi_{SR_{\bar{i}}}} e^{-it'(\hat{H}_S+\sum_{j\ne i}\hat{H}_j)} \braket{0}{t'}_i \nonumber \\
    &= \int_\mathds{R}\dd{t'} e^{-it'(\hat{H}_S+\sum_{j\ne i}\hat{H}_j)}S_{\phi_{|i}(\tau+t-t')|\psi_{SR_{\bar{i}}}}^\dagger S_{\braket{t'}{0}_i \phi_{|i}(\tau-t')|\psi_{SR_{\bar{i}}}}.
\end{align}
Using this in the formula for $\rho_{\phi|i}(\tau)$, and changing variables $t \to t+t'$, we get
\begin{equation}
    \rho_{\phi|i}(\tau) = e^{-S_{0,R}-\beta (\hat{H}_{R^c}+\hat{H}_{R_{\bar{i}}^*})} \int_\mathds{R} \dd{t} e^{it(\hat{H}_S+\sum_{j\ne i}\hat{H}_j)} \Pi_{|i} S_{\phi_{|i}(\tau+t)|\psi_{SR_{\bar{i}}}}^\dagger 
    \int_\mathds{R} \dd{t'} S_{\braket{t'}{0}_i\phi_{|i}(\tau-t')|\psi_{SR_{\bar{i}}}}.
\end{equation}
But
\begin{equation}
    \int_\mathds{R} \dd{t'} S_{\braket{t'}{0}_i\phi_{|i}(\tau-t')|\psi_{SR_{\bar{i}}}} = S_{\Pi_{|i}\phi_{|i}(\tau)|\psi_{SR_{\bar{i}}}} = S_{\phi_{|i}(\tau)|\psi_{SR_{\bar{i}}}},
\end{equation}
since $\phi_i(\tau)$ is in the image of $\Pi_{|i}$. So
\begin{equation}
    \rho_{\phi|i}(\tau) = \Pi_{|i} e^{-S_{0,R}-\beta (\hat{H}_{R^c}+\hat{H}_{R_{\bar{i}}^*})} \int_\mathds{R}\dd{t} e^{it(\hat{H}_S+\sum_{j\ne i}\hat{H}_j)} S_{\phi_{|i}(\tau+t)|\psi_{SR_{\bar{i}}}}^\dagger S_{\phi_{|i}(\tau)|\psi_{SR_{\bar{i}}}},
\end{equation}
as required.

Finally, suppose we decompose the reduced state $\ket*{\phi_{|i}(\tau)}$ as in~\eqref{Equation: reduced perspective bipartite decomposition}. Then one has
\begin{equation}
    S_{\phi_{|i}(\tau)|\psi_{SR_{\bar{i}}}} = \sum_I S_{\phi_S^I(\tau)|\psi_S} \otimes S_{\tilde\phi^I(\tau)|\psi_{R_{\bar{i}}}},
\end{equation}
so
\begin{equation}
    S_{\phi_{|i}(\tau+t)|\psi_{SR_{\bar{i}}}}^\dagger S_{\phi_{|i}(\tau)|\psi_{SR_{\bar{i}}}} = \sum_{I,J} S_{\phi_S^I(\tau+t)|\psi_S}^\dagger S_{\phi_S^J(\tau)|\psi_S} \otimes S_{\tilde\phi^I(\tau+t)|\psi_{R_{\bar{i}}}}^\dagger S_{\tilde\phi^J(\tau)|\psi_{R_{\bar{i}}}} 
\end{equation}
Using
\begin{equation}
    \bra*{\psi_{R_{\bar{i}}}}\hat{a} S_{\tilde\phi^I(\tau+t)|\psi_{R_{\bar{i}}}}^\dagger S_{\tilde\phi^J(\tau)|\psi_{R_{\bar{i}}}} \hat{b} \ket*{\psi_{R_{\bar{i}}}} = \bra*{\tilde\phi^J(\tau)}\hat{b}\hat{a}\ket*{\tilde\phi^I(\tau+t)},
\end{equation}
for any $\hat{a},\hat{b}\in\mathcal{B}(\mathcal{H}_{R_{\bar{i}}})$, we may identify
\begin{equation}
    S_{\tilde\phi^I(\tau+t)|\psi_{R_{\bar{i}}}}^\dagger S_{\tilde\phi^J(\tau)|\psi_{R_{\bar{i}}}} = e^{\beta \hat{H}_{R_{\bar{i}}^*}} \tr_{R^c}(\ket*{\tilde\phi^I(\tau+t)}\bra*{\tilde\phi^J(\tau)}).
\end{equation}
Substituting this into the formula for the density matrix, one has
\begin{equation}
    \begin{split}
    \rho_{\phi|i}(\tau) &= \Pi_{|i} e^{-S_{0,R}-\beta \hat{H}_{R^c}} \int_\mathds{R}\dd{t} e^{it(\hat{H}_S+\sum_{j\ne i}\hat{H}_j)} \\
    &\quad \sum_{I,J} S_{\phi_S^I(\tau+t)|\psi_S}^\dagger S_{\phi_S^J(\tau)|\psi_S}\otimes \tr_{R^c}(\ket*{\tilde\phi^I(\tau+t)}\bra*{\tilde\phi^J(\tau)}),\label{eq: appendix density matrix}
    \end{split}
\end{equation}
as reported in the main text, Eq.~\eqref{eq:reducedDensityOperator}.  A related expression will prove useful when the state decomposition between QFT and frame factors is expressed in terms of a continuous parameter instead of a discrete sum: 
\begin{equation}\begin{split}\label{eq: continuous state decomp, appendix}
    \ket*{\phi_{|i}(t)}&:=\int_\mathds{R} \dd{\mu} \ket*{\phi^{\mu}_S(t)}\otimes\ket*{\tilde{\phi}^{\mu}_{R_{\bar{i}}{R^c}}(t)} ~\in \mathcal{H}_{|R_i},
\end{split}\end{equation}  
The direct analogue of equation \eqref{eq: appendix density matrix} for this state is
\begin{equation}\begin{split}\label{eq: density op SR_i}
  \rho_{\phi|i}&
  \begin{multlined}[t]
      =\Pi_{|i}e^{-S_{0,R}-\beta \hat{H}_{{R^c}}}\int_\mathds{R}\dd{t}\dd{\mu}\dd{\nu}~  e^{it(\hat{H}_S+\hat{H}_{R_{\bar{i}}}+\hat{H}_{R^c})}
      S_{\phi^\nu_S(t)|\psi_{S}}^\dagger S_{\phi^\mu_S(0)|\psi_{S}}\\
      \otimes
      \Tr_{{R^c}}
        \left(
        \ket*{\tilde{\phi}^{\nu}_{R_{\bar{i}}{R^c}}(t)}
        \bra*{\tilde{\phi}^{\mu}_{R_{\bar{i}}{R^c}}(0)}
        \right)
  \end{multlined}
  \\
  &\begin{multlined}[t]
  =\Pi_{|i}e^{-S_{0,R}-\beta \hat{H}_{{R^c}}}\int_\mathds{R}\dd{\mu}\dd{\nu}~ 
  S_{\phi^\nu_S(0)|\psi_{S}}^\dagger \\
  \qquad\qquad\bigg(
\int_\mathds{R}\dd{t}
  e^{it(\hat{H}_S-\hat{H}_{R_{\bar{i}}}-\hat{H}_{R^c})}
  \Tr_{{R^c}}
    \left(
    \ket*{\tilde{\phi}^{\mu}_{R_{\bar{i}}{R^c}}(0)}
    \bra*{\tilde{\phi}^{\nu}_{R_{\bar{i}}{R^c}}(t)}
    \right)
  \bigg)S_{\phi^\mu_S(0)|\psi_{S}}.
  \end{multlined}
\end{split}\end{equation}
In the second expression we have isolated the $t$-integral between the relative Tomita operators, which are taken to act as complex conjugation in the energy bases of the frames.  Finally, if we are interested in cases where the set $R_{\bar{i}}$ is empty (so that the algebra considered is just the QFT subregion algebra dressed by a single frame), then the trace in the above expression becomes an inner product, and we have
\begin{equation}\begin{split}\label{eq: rho without R_ibar}
  &\rho_{\phi|i}=
  \Pi_{|i}e^{-S_{0,R}-\beta \hat{H}_{{R^c}}}\int_\mathds{R}\dd{\mu}\dd{\nu}~ 
  S_{\phi^\nu_S(0)|\psi_{S}}^\dagger \bigg(
\int_\mathds{R}\dd{t}
  e^{it(\hat{H}_S-\hat{H}_{R^c})}
    \bra{\tilde{\phi}^{\nu}_{R^c}(t)}\ket{\tilde{\phi}^{\mu}_{R^c}(0)}
  \bigg)S_{\phi^\mu_S(0)|\psi_{S}}.
\end{split}\end{equation}
This expression will be referred to in several computations.

\section{Details of semiclassical approximations}
\label{Appendix: semiclassical approximation details}

Let us write $\rho_{\phi|i}(\tau)=\Pi_{|i}\tilde\rho_{\phi|i}(\tau)$, where
\begin{equation}
    \tilde\rho_{\phi|i}(\tau) = e^{-S_{0,R}-\beta (\hat{H}_{R^c}+\hat{H}_{R_{\bar{i}}^*})} \int_\mathds{R}\dd{t} e^{it(\hat{H}_S+\sum_{j\ne i}\hat{H}_j)} S_{\phi_{|i}(\tau+t)|\psi_{SR_{\bar{i}}}}^\dagger S_{\phi_{|i}(\tau)|\psi_{SR_{\bar{i}}}}.
    \label{Equation: rho tilde}
\end{equation}
One may confirm that $\tilde\rho_{\phi|i}(\tau)$ is Hermitian; since $\rho_{\phi|i}(\tau)$ is also Hermitian, we have
\begin{equation}
    \Pi_{|i}\tilde\rho_{\phi|i}(\tau) = \rho_{\phi|i}(\tau) = \rho_{\phi|i}(\tau)^\dagger = \tilde\rho_{\phi|i}(\tau)\Pi_{|i},
\end{equation}
so $\tilde\rho_{\phi|i}(\tau)$ commutes with $\Pi_{|i}$, and so we may write
\begin{equation}
    \log\rho_{\phi|i}(\tau) = \Pi_{|i}\log\tilde\rho_{\phi|i}(\tau).
\end{equation}
The entropy of the density matrix may therefore be written as
\begin{equation}
    \label{Equation: tilde entropy}
    \begin{split}
        S[\phi] = -\Bra{\phi}\log\rho_\phi\Ket{\phi} &= -\bra*{\phi_{|i}(\tau)}\log\rho_{\phi|i}(\tau)\ket*{\phi_{|i}(\tau)} \\
        &= -\bra*{\phi_{|i}(\tau)}\log\tilde\rho_{\phi|i}(\tau)\ket*{\phi_{|i}(\tau)}.
    \end{split}
\end{equation}
We will show now that~\eqref{Equation: hat entropy} holds in the semiclassical regime.  First, note that, for any $\hat{a},\hat{b}\in\mathcal{A}_{\mathcal{U}}\otimes\mathcal{B}(\mathcal{H}_{R_{\bar{i}}})$, by the definition of the relative Tomita operators, we have
\begin{equation}
    \mel*{\psi_{SR_{\bar{i}}}}{\hat{b} S_{\phi_{|i}(t+\tau)|\psi_{SR_{\bar{i}}}}^\dagger S_{\phi_{|i}(\tau)|\psi_{SR_{\bar{i}}}}\hat{a}}{\psi_{SR_{\bar{i}}}} = \Mel{\phi}{\mathcal{O}_{C_i}^\tau(\hat{a}\hat{b})\hat{V}_i(t)^\dagger}{\phi},
\end{equation}
so~\eqref{Equation: semiclassical condition 1} implies
\begin{equation}
    \abs{\mel*{\psi_{SR_{\bar{i}}}}{\hat{b} S_{\phi_{|i}(t+\tau)|\psi_{SR_{\bar{i}}}}^\dagger S_{\phi_{|i}(\tau)|\psi_{SR_{\bar{i}}}}\hat{a}}{\psi_{SR_{\bar{i}}}}} \ll \abs{\mel*{\psi_{SR_{\bar{i}}}}{\hat{b} S_{\phi_{|i}(\tau)|\psi_{SR_{\bar{i}}}}^\dagger S_{\phi_{|i}(\tau)|\psi_{SR_{\bar{i}}}}\hat{a}}{\psi_{SR_{\bar{i}}}}},
\end{equation}
if $\abs{t}>\order{\epsilon}$. Since $\ket*{\psi_{SR_{\bar{i}}}}$ is cyclic, it must be that the operator $S_{\phi(t+\tau)|\psi_{SR_{\bar{i}}}}^\dagger S_{\phi(\tau)|\psi_{SR_{\bar{i}}}}$ is itself sharply peaked within $\abs{t}<\order{\epsilon}$. Thus, one may ignore contributions outside of this window in the integral in~\eqref{Equation: rho tilde}. Consider 
\begin{align}
    \label{Equation: rho tilde n}
    &\bra*{\phi_{|i}(\tau)}(\tilde\rho_{\phi|i}(\tau))^n\ket*{\phi_{|i}(\tau)} \\
    &=\bra*{\phi_{|i}(\tau)}\qty(e^{-S_{0,R}-\beta (\hat{H}_{R^c}+\hat{H}_{R_{\bar{i}}^*})} \int_\mathds{R}\dd{t} e^{it(\hat{H}_S+\sum_{j\ne i}\hat{H}_j)} S_{\phi_{|i}(\tau+t)|\psi_{SR_{\bar{i}}}}^\dagger S_{\phi_{|i}(\tau)|\psi_{SR_{\bar{i}}}})^n\ket*{\phi_{|i}(\tau)}. \nonumber
\end{align}
By~\eqref{Equation: semiclassical condition 2}, for $\abs{t'}< \order{\epsilon}$, we have
\begin{equation}
    \begin{split}
    e^{-it'\hat{H}_S} S_{\phi_{|i}(\tau+t)|\psi_{SR_{\bar{i}}}}^\dagger S_{\phi_{|i}(\tau)|\psi_{SR_{\bar{i}}}}e^{it'\hat{H}_S} 
    &= S_{e^{-it'\hat{H}_S}\phi_{|i}(\tau+t)|\psi_{SR_{\bar{i}}}}^\dagger S_{e^{-it'\hat{H}_S}\phi_{|i}(\tau)|\psi_{SR_{\bar{i}}}} \\
    &\approx S_{\phi_{|i}(\tau+t)|\psi_{SR_{\bar{i}}}}^\dagger S_{\phi_{|i}(\tau)|\psi_{SR_{\bar{i}}}}.
    \end{split}
\end{equation}
Since each of the $t$ integrals that appears in~\eqref{Equation: rho tilde n} is peaked around $\abs{t}< \order{\epsilon}$, we can use this to (approximately) commute all the $e^{it\hat{H}_S}$ factors to the right, where we can then use $e^{it\hat{H}_S}\ket*{\phi_{|i}(\tau)}\approx e^{it\mathcal{E}}\ket*{\phi_{|i}(\tau)}$. We thus obtain
\begin{equation}
    \label{Equation: rho tilde n 2}
    \begin{split}
    &\bra*{\phi_{|i}(\tau)}(\tilde\rho_{\phi|i}(\tau))^n\ket*{\phi_{|i}(\tau)} \\
    &\approx\bra*{\phi_{|i}(\tau)}\qty(e^{-S_{0,R}-\beta (\hat{H}_{R^c}+\hat{H}_{R_{\bar{i}}^*})} \int_\mathds{R}\dd{t} e^{it(\mathcal{E}+\sum_{j\ne i}\hat{H}_j)} S_{\phi_{|i}(\tau+t)|\psi_{SR_{\bar{i}}}}^\dagger S_{\phi_{|i}(\tau)|\psi_{SR_{\bar{i}}}})^n\ket*{\phi_{|i}(\tau)}.
    \end{split}
\end{equation}
Moreover, by~\eqref{Equation: semiclassical condition 2}, in the window $\abs{t}<\order{\epsilon}$ we can write $\ket*{\phi_{|i}(\tau+t)}\approx e^{-it\mathcal{E}}\ket*{\hat\phi(\tau+t)}$, where
\begin{equation}
    \ket*{\hat\phi(\tau+t)} = e^{-it\sum_{j\ne i}\hat{H}_j}\ket*{\phi_{|i}(\tau)}.
\end{equation}
One therefore has the approximation
\begin{equation}
    \bra*{\phi_{|i}(\tau)}(\tilde\rho_{\phi|i}(\tau))^n\ket*{\phi_{|i}(\tau)} 
    \approx\bra*{\hat\phi(\tau)}(\hat\rho_{\phi}(\tau))^n\ket*{\hat\phi(\tau)}
    \label{Equation: hat tilde n}
\end{equation}
where (using $S^\dagger_{\phi_{|i}(\tau+t)|\psi_{SR_{\bar{i}}}} \approx e^{-it\mathcal{E}}S^\dagger_{\hat\phi(\tau+t)|\psi_{SR_{\bar{i}}}}$)
\begin{equation}
    \hat\rho_{\phi}(\tau) = e^{-S_{0,R}-\beta (\hat{H}_{R^c}+\hat{H}_{R_{\bar{i}}^*})} \int_\mathds{R}\dd{t} e^{it\sum_{j\ne i}\hat{H}_j} S_{\hat\phi(\tau+t)|\psi_{SR_{\bar{i}}}}^\dagger S_{\hat\phi(\tau)|\psi_{SR_{\bar{i}}}}.
    \label{Equation: appendix hat rho}
\end{equation}
Finally, taking an $n$ derivative of~\eqref{Equation: hat tilde n}, and then setting $n=0$, one finds
\begin{equation}
    S[\phi] = -\bra*{\phi_{|i}(\tau)}\log\tilde\rho_{\phi|i}(\tau)\ket*{\phi_{|i}(\tau)} 
    \approx-\bra*{\hat\phi(\tau)}\log\hat\rho_{\phi}(\tau)\ket*{\hat\phi(\tau)}.
    \label{Equation: hat tilde entropy}
\end{equation}
In combination with~\eqref{Equation: tilde entropy}, this implies~\eqref{Equation: hat entropy}.

Consider the state $\ket*{\widehat\Psi}$ defined in~\eqref{Equation: semiclassical Psi}, and let  $a(\hat{H}_{R^c}),b(\hat{H}_{R^c})$ be any two elements of $\widehat{\mathcal{A}}$ (written as $\mathcal{A}_S\otimes\mathcal{B}(\mathcal{H}_{R_{\bar{i}}})$-valued functions of $\hat{H}_{R^c}$). Then we have
\begin{equation}
    \begin{split}
    \bra*{\widehat\Psi}a(\hat{H}_{R^c})e^{-\beta \hat{H}_S} \hat\rho_\phi(\tau)b(\hat{H}_{R^c})\ket*{\widehat\Psi} 
    &= \frac1{2\pi}\int_{\sigma_{R^c}}\dd{E}\bra*{\psi_S}\tr_{R_{\bar{i}}}\qty(a(E) \Delta_\psi b(E))\ket*{\psi_S} \\
    &= \frac1{2\pi}\int_{\sigma_{R^c}}\dd{E}\bra*{\psi_S}\tr_{R_{\bar{i}}}\qty(b(E) a(E))\ket*{\psi_S} \\
    &= \bra*{\widehat\Psi}b(\hat{H}_{R^c}) a(\hat{H}_{R^c})\ket*{\widehat\Psi}, 
    \end{split}
\end{equation}
so $e^{-\beta \hat{H}_S} = \Delta_{\widehat\Psi}$ is the modular operator of $\Psi$. Similarly, we have
\begin{align}
    \MoveEqLeft\bra*{\widehat\Psi}a(\hat{H}_{R^c})e^{S_{0,R}+\beta \hat{H}_{R^c}} \hat\rho_\phi(\tau)b(\hat{H}_{R^c})\ket*{\widehat\Psi} \\
    &= \frac1{2\pi}\int_{\sigma_{R^c}}\dd{E}\bra*{\psi_S}\tr_{R_{\bar{i}}}\qty(a(E) e^{-\beta \hat{H}_{R_{\bar{i}}^*}} \int_\mathds{R}\dd{t} e^{it(\hat{H}_{R_{\bar{i}}}+E)} S_{\hat\phi(\tau+t)|\psi_{SR_{\bar{i}}}}^\dagger S_{\hat\phi(\tau)|\psi_{SR_{\bar{i}}}}b(E))\ket*{\psi_S}\nonumber \\
    &= \frac1{2\pi}\int_{\sigma_{R^c}}\dd{E}\bra*{\psi_{SR_{\bar{i}}}}a(E) \int_\mathds{R}\dd{t} e^{it(\hat{H}_{R_{\bar{i}}}+E)} S_{\hat\phi(\tau+t)|\psi_{SR_{\bar{i}}}}^\dagger S_{\hat\phi(\tau)|\psi_{SR_{\bar{i}}}}b(E)\ket*{\psi_{SR_{\bar{i}}}}\nonumber \\
    &= \frac1{2\pi}\int_{\sigma_{R^c}}\dd{E}\int_\mathds{R}\dd{t}\bra*{\psi_{SR_{\bar{i}}}}a(E)  e^{it(\hat{H}_{R_{\bar{i}}}+E)} S_{\hat\phi(\tau+t)|\psi_{SR_{\bar{i}}}}^\dagger S_{\hat\phi(\tau)|\psi_{SR_{\bar{i}}}}b(E)\ket*{\psi_{SR_{\bar{i}}}} \nonumber\\
    &= \frac1{2\pi}\int_{\sigma_{R^c}}\dd{E}\int_\mathds{R}\dd{t}\bra*{\hat\phi(\tau)} b(E)a(E)e^{it(\hat{H}_{R_{\bar{i}}}+E)} \ket*{\hat\phi(\tau+t)}\nonumber\\
    &= \frac1{2\pi}\int_{\sigma_{R^c}}\dd{E}\int_\mathds{R}\dd{t}\bra*{\hat\phi(\tau)} b(E)a(E)e^{it(E-\hat{H}_{R^c})} \ket*{\hat\phi(\tau)}\nonumber\\
    &= \bra*{\hat\phi(\tau)} b(\hat{H}_{R^c}) a(\hat{H}_{R^c}) \ket*{\hat\phi(\tau)}    \nonumber
\end{align}
which shows that~\eqref{Equation: semiclassical relative modular} holds.

\subsection{Linear corrections}
\label{Appendix: linear corrections}

Let us now consider the corrections to~\eqref{Equation: hat tilde entropy}. We start by writing the exact density operator as
\begin{equation}
    \rho_{\phi|i}(\tau) = \Pi_{|i} e^{-S_{0,R}-\beta(\hat{H}_{R^c}+\hat{H}_{R_{\bar{i}}^*})} \int_\mathds{R}\dd{t} e^{it(\hat{H}_S+\sum_{j\ne i}\hat{H}_i)}\qty(e^{-it\mathcal{E}}S^\dagger_{\hat\phi(\tau+t)|\psi_{SR_{\bar{i}}}}S_{\hat\phi(\tau)|\psi_{SR_{\bar{i}}}} + Y(t)),
\end{equation}
where
\begin{equation}
    Y(t) = S^\dagger_{\phi_{|i}(\tau+t)|\psi_{SR_{\bar{i}}}}S_{\phi_{|i}(\tau)|\psi_{SR_{\bar{i}}}} - S^\dagger_{e^{-it\mathcal{E}}\hat\phi(\tau+t)|\psi_{SR_{\bar{i}}}}S_{\hat\phi(\tau)|\psi_{SR_{\bar{i}}}}.
\end{equation}
The small parameter in which we are expanding is $\eta = \norm*{\epsilon (\hat{H}_S-\mathcal{E})\ket*{\phi_{|i}(\tau)}}$. By the semiclassical assumption, for $\abs{t}<\order{\epsilon}$, we have $Y(t) = \order{\eta}$, so we can write the exact density operator as a dominant part $\rho^{(0)}_{\phi|i}(\tau)$ plus an $\order{\eta}$ correction $\rho^{(Y)}_{\phi|i}(\tau)$:
\begin{equation}
    \rho_{\phi|i}(\tau) = \rho^{(0)} + \delta^{(Y)}\rho,
\end{equation}
where
\begin{equation}
    \begin{split}
         \rho^{(0)} &= \Pi_{|i} e^{-S_{0,R}-\beta(\hat{H}_{R^c}+\hat{H}_{R_{\bar{i}}^*})} \int_\mathds{R}\dd{t} e^{it(\hat{H}_S-\mathcal{E}+\sum_{j\ne i}\hat{H}_i)}S^\dagger_{\hat\phi(\tau+t)|\psi_{SR_{\bar{i}}}}S_{\hat\phi(\tau)|\psi_{SR_{\bar{i}}}},\\
    \delta^{(Y)}\rho &= \Pi_{|i} e^{-S_{0,R}-\beta(\hat{H}_{R^c}+\hat{H}_{R_{\bar{i}}^*})} \int_\mathds{R}\dd{t} e^{it(\hat{H}_S+\sum_{j\ne i}\hat{H}_i)} Y(t).
    \end{split}
\end{equation}
We may further expand $e^{it(\hat{H}_S-\mathcal{E})}=1 + it(\hat{H}_S-\mathcal{E})e^{it(\hat{H}_S-\mathcal{E})} + \dots$ in $\rho^{(0)}_{\phi|i}(\tau)$ to obtain
\begin{align}
    \rho^{(0)} &= \Pi_{|i}\hat\rho_\phi(\tau) \\
    &+ \Pi_{|i} e^{-S_{0,R}-\beta(\hat{H}_{R^c}+\hat{H}_{R_{\bar{i}}^*})} \int_\mathds{R}\dd{t} i e^{it(\hat{H}_S-\mathcal{E}+\sum_{j\ne i}\hat{H}_i)}t(\hat{H}_S-\mathcal{E})S^\dagger_{\hat\phi(\tau+t)|\psi_{SR_{\bar{i}}}}S_{\hat\phi(\tau)|\psi_{SR_{\bar{i}}}} + \dots. \nonumber
\end{align}
The second term is $\order{\eta}$ (because the integral is dominated by $\abs{t}<\order{\epsilon}$), and the remaining terms in the ellipsis are $\order{\eta^2}$ (here these approximations hold when one computes expectation values of functions of these operators, in the state $\ket*{\phi_{|i}(\tau)}$). 

Using the integral formula
\begin{equation}
    \dv{s}\log X(s) = \int_0^\infty\dd{\lambda} \frac1{\lambda+X(s)} \dv{X(s)}{s}  \frac1{\lambda+ X(s)},
    \label{Equation: logarithm derivative integral}
\end{equation}
we may then Taylor expand to obtain
\begin{align}
    &\log \rho_{\phi|i}^{(0)}(\tau) = \Pi_{|i}\Big[\log\hat\rho_\phi(\tau) \\
   &+ \int_\mathds{R}\dd{t}\int_0^\infty\dd{\lambda}\frac1{\lambda+\Delta_{\hat\phi(\tau)|\widehat\Psi}}i(\hat{H}_S-\mathcal{E})te^{i\sum_{j\ne i}\hat{H}_it}S^\dagger_{\hat\phi(\tau+t)|\psi_{SR_{\bar{i}}}}S_{\hat\phi(\tau)|\psi_{SR_{\bar{i}}}}\frac1{\lambda+\Delta_{\hat\phi(\tau)|\widehat\Psi}}\Big] + \order{\eta^2}.\nonumber
\end{align}
By inserting an integral over the projection-valued measure for the energy of the complementary frames defined in~\eqref{Equation: complementary energy pvm}, and using~\eqref{Equation: energy conditioned relative modular}, with similar techniques to those used in Sect.~\ref{Subsection: complementary energy} this may be rewritten as
\begin{align}
    &\log \rho_{\phi|i}^{(0)}(\tau) = \Pi_{|i}\Big[\log\hat\rho_\phi(\tau) \\
   &+ 2\pi\int_{\sigma_{R^c}}\dd{E}P(E)\int_0^\infty\dd{\lambda}\frac1{\lambda+p_E\Delta_{\phi_E|\bar\psi}}(\hat{H}_S-\mathcal{E}) \partial_E\qty(p_E \Delta_{\phi_E|\bar\psi})\frac1{\lambda+p_E\Delta_{\phi_E|\bar\psi}}\Big] + \order{\eta^2}. \nonumber
\end{align}
After a change of variables $\lambda\to p_E \lambda$, this takes the form
\begin{align}
    &\log \rho_{\phi|i}^{(0)}(\tau) = \Pi_{|i}\Big[\log\hat\rho_\phi(\tau) \\
   &+ 2\pi \int_{\sigma_{R^c}}\dd{E}P(E)\frac1{p_E}\int_0^\infty\dd{\lambda}\frac1{\lambda+\Delta_{\phi_E|\bar\psi}}(\hat{H}_S-\mathcal{E}) \partial_E\qty(p_E \Delta_{\phi_E|\bar\psi})\frac1{\lambda+\Delta_{\phi_E|\bar\psi}}\Big] + \order{\eta^2}.\nonumber
\end{align}
Taking an expectation value in the state $\ket*{\phi_{|i}(\tau)}=\ket*{\hat\phi(\tau)}$ thus yields the entropy
\begin{align}
    S[\phi] &= S_0[\phi] - 2\pi \int_{\sigma_{R^c}} \dd{E} \int_0^\infty\dd{\lambda} \phi_E\qty(\frac1{\lambda+\Delta_{\phi_E|\bar\psi}}(\hat{H}_S-\mathcal{E}) \partial_E\qty(p_E \Delta_{\phi_E|\bar\psi})\frac1{\lambda+\Delta_{\phi_E|\bar\psi}}) \nonumber \\ 
    &\quad + \order{\eta^2},
\end{align}
where $S_0[\phi]$ is the leading order semiclassical contribution.

To make progress, we will now impose a UV cutoff on the fields, such that we may decompose $\hat{H}_S=\hat{H}_\xi-\hat{H}'_\xi$, and all algebras have well-defined density operators. Then we can write
\begin{equation}
    \Delta_{\phi_E|\bar\psi} = \rho_E (\rho'_{\bar\psi})^{-1},
\end{equation}
where $\rho_E$ is the density operator for $\phi_E$ in the algebra $\mathcal{A}_S\otimes\mathcal{B}(\mathcal{H}_{R_{\bar{i}}})$, and $\rho'_{\bar\psi}$ is the density operator for $\bar\psi$ in its complement; as in Sect.~\ref{Subsection: generalised entropy}, we have $\rho'_{\bar\psi} = e^{-\beta \hat{H}_\xi'}/Z_\xi$. With this, we can decompose the entropy as
\begin{equation}
    S[\phi] = S_0[\phi] - \delta S +\delta'S + \order{\eta^2},
\end{equation}
where
\begin{equation}
    \begin{split}
        \delta S &= 2\pi \int_{\sigma_{R^c}} \dd{E} \int_0^\infty\dd{\lambda} \phi_E\qty(\frac1{\lambda+\rho_E(\rho'_{\bar\psi})^{-1}}(\hat{H}_\xi-\mathcal{E}) \partial_E\qty(p_E \rho_E(\rho'_{\bar\psi})^{-1})\frac1{\lambda+\rho_E(\rho'_{\bar\psi})^{-1}}),\\
        \delta' S &= 2\pi \int_{\sigma_{R^c}} \dd{E} \int_0^\infty\dd{\lambda} \phi_E\qty(\frac1{\lambda+\rho_E(\rho'_{\bar\psi})^{-1}}\hat{H}_\xi' \partial_E\qty(p_E \rho_E(\rho'_{\bar\psi})^{-1})\frac1{\lambda+\rho_E(\rho'_{\bar\psi})^{-1}}).
    \end{split}
\end{equation}

Recognising the $\dd{E}$ integrand in $\delta S$ as 
\begin{equation}
  \dv{s}\log(\qty(\rho_E+s(\hat{H}_\xi-\mathcal{E}) \partial_E(p_E\rho_E))(\rho'_{\bar\psi})^{-1}) =  \dv{s}\log(\rho_E+s(\hat{H}_\xi-\mathcal{E}) \partial_E(p_E\rho_E)), 
\end{equation}
we can write it as
\begin{equation}
  \delta S = 2\pi \int_{\sigma_{R^c}} \dd{E} \int_0^\infty\dd{\lambda} \phi_E\qty(\frac1{\lambda+\rho_E}(\hat{H}_\xi-\mathcal{E}) \partial_E\qty(p_E \rho_E)\frac1{\lambda+\rho_E}).
\end{equation}
Every operator that appears here is now an element of $\mathcal{A}_S\otimes\mathcal{B}(\mathcal{H}_{R_{\bar{i}}})$, so we can write $\phi_E(\cdot)$ as $\Tr(\rho_E(\cdot))$, where $\Tr$ is the trace on $\mathcal{A}_S\otimes\mathcal{B}(\mathcal{H}_{R_{\bar{i}}})$. Then, using the cyclic property of the trace we have
\begin{equation}
    \begin{split}
          \delta S &= 2\pi \int_{\sigma_{R^c}} \dd{E} \int_0^\infty\dd{\lambda} \Tr\qty(\frac1{\lambda+\rho_E}\rho_E\frac1{\lambda+\rho_E}(\hat{H}_\xi-\mathcal{E}) \partial_E\qty(p_E \rho_E))\\
           &= 2\pi \int_{\sigma_{R^c}} \dd{E} \Tr\qty((\hat{H}_\xi-\mathcal{E}) \partial_E\qty(p_E \rho_E))\\
           &= 2\pi \int_{\sigma_{R^c}} \dd{E} \partial_E \qty(p_E (\phi_E\qty(\hat{H}_\xi)-\mathcal{E})).
    \end{split}
\end{equation}
In the second line, we just did the $\lambda$ integral.
For $\delta'S$, we note that $\hat{H}'_\xi$ commutes with $\rho_E(\rho'_{\bar\psi})^{-1}$, so
\begin{equation}
    \begin{split}
          \delta' S &= 2\pi \int_{\sigma_{R^c}} \dd{E} \int_0^\infty\dd{\lambda} \phi_E\qty(\hat{H}_\xi' \frac1{\lambda+\rho_E(\rho'_{\bar\psi})^{-1}}\partial_E\qty(p_E \rho_E(\rho'_{\bar\psi})^{-1})\frac1{\lambda+\rho_E(\rho'_{\bar\psi})^{-1}})\\
  &= 2\pi \int_{\sigma_{R^c}} \dd{E} \phi_E\qty(\hat{H}_\xi' \qty(\partial_E p_E + p_E\partial_E\log \rho_E))\\
  &= 2\pi \int_{\sigma_{R^c}} \dd{E} p_E\phi_E\qty(\hat{H}_\xi'\partial_E \log\qty(p_E\rho_E)).
    \end{split}
\end{equation}
So overall we have
\begin{equation}
  S[\phi] = S_0[\phi] - 2\pi\int_{\sigma_{R^c}}\dd{E}\qty[\partial_E\qty\Big(p_E \qty\big(\phi_E\qty(\hat{H}_\xi)-\mathcal{E})) - p_E\phi_E\qty(\hat{H}_\xi'\partial_E \log\qty(p_E\rho_E))] + \order{\eta^2}.
\end{equation}

\section{Comparing density operators to prior work}
\label{app: comparison to prior work} 

For the sake of comparing to works \cite{Chandrasekaran:2022cip} (CLPW) and \cite{Jensen:2023yxy} (JSS), we consider the case of two clock frames, which we label $C$ and $C'$, both possibly non-ideal.  Suppose that in reduced perspective of clock $C'$ at orientation $\tau_{C'}=0$, the state is unentangled (up to the affect of the projector) between the QFT and clock $C$ factors.  A frame change map $V_{C'\rightarrow C}:=\int_\mathds{R} \dd t e^{-it\hat{H}_S}\ket{t}_{C}\bra{-t}_{C'}$ takes this state to the perspective of frame $C$ at orientation $\tau_C=0$, which we write in terms of an integral decomposition between QFT and frame $C'$ factor:
\begin{subequations}
    \begin{align}
    \label{eq: C' perspective}
    &\ket*{\hat{\Phi}}_{|C'}:=\sqrt{N} \Pi_{|C'}\ket*{\Phi}\otimes \ket{f}_C\\
    \label{eq: C perspective}
    &\ket*{\hat{\Phi}}_{|C}=V_{C'\rightarrow C}\ket*{\hat{\Phi}}_{|C'}
    =\int_\mathds{R} \dd t \left(\ket*{\phi_S^\mu(t)}\right)\otimes\left( \ket*{\tilde{\phi}^\mu_{C'}(t)}\right)\\
    \label{eq: S state}
    &\ket*{\phi_S^\mu(t)}:=\ket{\phi_S(t+\mu)},\\
    \label{eq: C' state}
    &\ket*{\tilde{\phi}^\mu_{C'}(t)}:=\sqrt{N}\braket{-\mu}{f}_{C}\ket{\mu+t}_{C'}
    \end{align}
\end{subequations}
In \eqref{eq: C' perspective} we have included a projector, $\Pi_{|C'}$, which is necessary if clock $C'$ is non-ideal, and a normalisation constant, $N:=\left(\bra{\Phi}\otimes\bra{f}_C\Pi_{|C'} \ket{\Phi}\otimes\ket{f}_C\right)^{-1}$.  In terms of the decomposition \eqref{eq: C perspective}, the general density matrix for the algebra $\mathcal{A}^H_{SC}$ in the perspective of clock $C$ is (see equation \eqref{eq: rho without R_ibar})
\begin{equation}\begin{split}\label{eq: density op with time integral}
  \rho_{\hat{\Phi}|C} 
  &=\Pi_{|C}e^{-S_{0,C}-\beta \hat{H}_{C'}}\int_\mathds{R}\dd{\mu}\dd{\nu}~  
  S_{\phi^\nu_S(0)|\psi_{S}}^\dagger \bigg(\int_\mathds{R} \dd t e^{it(\hat{H}_S-\hat{H}_{C'})} 
    \braket{\tilde{\phi}^{\nu}_{C'}(t)}{\tilde{\phi}^{\mu}_{C'}(0)}
    \bigg)S_{\phi^\mu_S(0)|\psi_{S}}.
\end{split}\end{equation}
Plugging in states \eqref{eq: C' state} to the central $t$-integral gives
\begin{align}
    \label{eq: just time integral}
    &\int_\mathds{R} \dd{t} e^{it(\hat{H}_S-\hat{H}_{C'})}
    \braket{\tilde{\phi}^{\nu}_{C'}(t)}{\tilde{\phi}^{\mu}_{C'}(0)} \\
    &=N\int_\mathds{R}\dd{t}e^{it(\hat{H}_S-\hat{H}_{C'})}
    \braket{f}{-\nu}_{C}\braket{-\mu}{f}_{C}\braket{\nu+t}{\mu}_{C'} \nonumber\\
    &=\frac{N}{2\pi}
    \left(\int_{\sigma'_{C}}\dd\epsilon'_{C}
    e^{-i\nu (\hat{H}_S-\hat{H}_{C'}-\epsilon'_{C})}f^*(\epsilon'_{C})\right)
    \Pi(\hat{H}_S-\hat{H}_{C'},-\sigma_{C'}) \nonumber \\
    &\quad \left(\int_{\sigma_{C}}\dd\epsilon_{C} e^{i\mu (\hat{H}_S-\hat{H}_{C'}-\epsilon_{C})}f(\epsilon_{C})\right). \nonumber
\end{align}
Recall that $\Pi(\hat{a},\sigma):=\Theta(\hat{a}-\sigma_{\text{min}})\Theta(\sigma_{\text{max}}-\hat{a}))$ denotes a projector that limits the operator $A$ to the spectral range $\sigma$.
The density operator thus becomes
\begin{align}
    \label{eq: density op C perspective}
    \rho_{\hat{\Phi}|C}
  &=\frac{N}{2\pi} \Pi_{|C} \left(\int_\mathds{R}\dd{\nu}\int_{\sigma'_{C}}\dd\epsilon'_{C}e^{-i\nu (\hat{H}_S+\hat{H}_{C'}+\epsilon'_{C})}f(\epsilon'_{C})\right)S_{\phi_S(0)|\psi_{S}}^\dagger \Pi(\hat{H}_S-\hat{H}_{C'},-\sigma_{C'})S_{\phi_S(0)|\psi_{S}} \nonumber\\
  &\qquad\quad \left(\int_\mathds{R}\dd{\mu} \int_{\sigma_{C}}\dd\epsilon_{C} e^{i\mu (\hat{H}_S+\hat{H}_{C'}+\epsilon_{C})}f^*(\epsilon_{C})\right)\Pi_{|C}e^{-S_{0,C}-\beta \hat{H}_{C'}}\\
  &=2\pi N \Pi_{|C} f(-\hat{H}_S-\hat{H}_{C'})
  S_{\phi_S(0)|\psi_{S}}^\dagger \Pi(\hat{H}_S-\hat{H}_{C'},-\sigma_{C'}) \nonumber \\
  &\qquad \quad S_{\phi_S(0)|\psi_{S}} f^*(-\hat{H}_S-\hat{H}_{C'})\Pi_{|C}e^{-S_{0,C}-\beta \hat{H}_{C'}}.\nonumber
\end{align}
In writing the first line we used the convenient fact that the continuous index $\mu$ on the QFT contribution \eqref{eq: S state} can be expressed as a time translation (because we started with a simple product state): $\ket{\phi_S^\mu(t)}=\ket{\phi_S(t+\mu)}$.  
Eq.~\eqref{eq: density op C perspective} gives the density operator in the perspective of frame $C$.  Conjugating with the inverse of the above frame change map returns from the perspective of clock $C$ at orientation $\tau_{C}=0$ to that of clock $C'$ at orientation $\tau_{C'}=0$, providing the density operator relevant for comparison to CLPW and JSS: 
\begin{equation}
    \rho_{\Phi|C'}(\tau'=0):=V_{C \rightarrow C'}~\rho_{\Phi|C}(\tau=0)~V_{C' \rightarrow C}.
\end{equation}
We use the fact that 
\begin{equation}
    V_{C\rightarrow C'}\mathcal{F}(\hat{H}_S+\hat{H}_{C'}) \Pi_{|C}\Pi_{C'}= \mathcal{F}(-\hat{H}_C)\Pi_{C}\Pi_{|C'}V_{C\rightarrow C'},
\end{equation}
and
\begin{equation}
    V_{C\rightarrow C'}\mathcal{F}(\hat{H}_{C'})\Pi_{|C}\Pi_{C'} = \mathcal{F}(-\hat{H}_S-\hat{H}_C)\Pi_{C}\Pi_{|C'}V_{C\rightarrow C'},
\end{equation}
where $\mathcal{F}$ is any bounded function of its argument, and similar identities for $V_{C'\rightarrow C}$.  
This leads to the following expression for the $C$-perspective density operator:
\begin{equation}
    \label{eq: density op C' perspective, appendix}
    \begin{split}
    \rho_{\hat{\Phi}|C'}
    =2\pi N \Pi_{|C'} f(\hat{H}_{C}) &V_{C\rightarrow C'}
    S_{\phi_S(0)|\psi_{S}}^\dagger \Pi(\hat{H}_S-\hat{H}_{C'},-\sigma_{C'})S_{\phi_S(0)|\psi_{S}}\\
    &V_{C'\rightarrow C} f^*(\hat{H}_C)\Pi_{|C'}e^{-S_{0,C}+\beta (\hat{H}_S+\hat{H}_{C})}.
    \end{split}
\end{equation}
This looks rather different from the expressions of JSS and CLPW.  We can find an alternative expression by manipulating the central terms as follows:
\begin{subequations}
\begin{align}
  \nonumber &V_{C\rightarrow C'} S_{\phi_S|\psi_{S}}^\dagger \Pi(\hat{H}_S-\hat{H}_{C'},-\sigma_{C'})S_{\phi_S|\psi_{S}}V_{C'\rightarrow C}\\
  &\label{1st}
  \begin{multlined}[t]
      =\left(\int_\mathds{R} \dd t e^{-it \hat{H}_S}\ket{t}_C\bra{-t}_{C'}\right)
      S_{\phi_S|\psi_{S}}^\dagger \left(\int_\mathds{R} \dd t' e^{-it'(\hat{H}_S-\hat{H}_{C'})}\bra{0}\ket{t'}_{C'}\right)S_{\phi_S|\psi_{S}}\\
      \left(\int_\mathds{R} \dd t'' e^{it'' \hat{H}_S}\ket{-t''}_{C'}\bra{t''}_{C}\right)
  \end{multlined}\\
  &\label{2nd}=\int_\mathds{R} \dd t \dd t' \dd t'' e^{-it \hat{H}_S}\ket{t}_C
  \Delta^{\frac{1}{2}}_{\phi_S|\psi_{S}}  
  e^{-it'\tilde{H}_S}\bra{0}\ket{t'}_{C'}
  \braket{t''+t'}{t}_{C'}
  \Delta^{\frac{1}{2}}_{\phi_S|\psi_{S}}
  e^{it'' \hat{H}_S}\bra{t''}_{C}\\
  &\label{3rd}
  \begin{multlined}[t]
      =\int_\mathds{R} \dd t \dd t' \dd t'' \dd \alpha~
      e^{-it \hat{H}_S}\ket{t}_C
      \Delta^{\frac{1}{2}}_{\phi_S|\psi_{S}}  
      e^{-it'\tilde{H}_S}\braket{0}{t'}_{C'}
      \braket{\alpha}{t}_{C'}\\
      \delta(t''+t'-\alpha)
      \Delta^{\frac{1}{2}}_{\phi_S|\psi_{S}}
  e^{it'' \hat{H}_S}\bra{t''}_{C}
  \end{multlined}\\
  &\label{4th}
  \begin{multlined}[t]
      =\int_\mathds{R} \dd t \dd t' \dd t'' \dd \alpha~
      e^{-i(t+\alpha) \hat{H}_S}\ket{t+\alpha}_C \braket{0}{t}_{C'}
      \Delta^{\frac{1}{2}}_{\phi_S|\psi_{S}}  
      e^{-it'\tilde{H}_S}\braket{0}{t'}_{C'}\\
      \delta(t''+t'-\alpha)
      \Delta^{\frac{1}{2}}_{\phi_S|\psi_{S}}
      e^{it'' \hat{H}_S}\bra{t''}_{C}
  \end{multlined}\\
  &\label{5th}=\Pi_{|C'}\int_\mathds{R} \dd \alpha \dd t' \dd t''~
  e^{-i \alpha \hat{H}_S}\ket{\alpha}_C 
  \Delta^{\frac{1}{2}}_{\phi_S|\psi_{S}}  
  e^{-it'\tilde{H}_S}\braket{0}{t'}_{C'}
  \braket{\alpha}{t''+t'}^{\text{ext}}_C
  \Delta^{\frac{1}{2}}_{\phi_S|\psi_{S}}
  e^{it'' \hat{H}_S}\bra{t''}_{C}\\
  &\label{6th}=\Pi_{|C'}\Pi^{(\mathbb{R}\rightarrow\sigma_C)}_Ce^{-i\hat{H}_S \hat{T}^{\text{ext}}_C }
  \Delta^{\frac{1}{2}}_{\phi_S|\psi_{S}}  
  \int_\mathds{R} \dd t' e^{-it'(\tilde{H}_S+\hat{H}^{\text{ext}}_C)}\braket{0}{t'}_{C'}
  \Delta^{\frac{1}{2}}_{\phi_S|\psi_{S}}
  e^{i \hat{T}^{\text{ext}}_C \hat{H}_S}\Pi^{(\sigma_C\rightarrow\mathbb{R})}_C\\
  &\label{7th}=\Pi_{|C'}\Pi^{(\mathbb{R}\rightarrow\sigma_C)}_{C}e^{-i\hat{T}^{\text{ext}}_C\hat{H}_S}
  S^\dagger_{\phi_S|\psi_{S}}  
  \Pi^{\text{ext}}_{|C'}
  S_{\phi_S|\psi_{S}}
  e^{i\hat{T}^{\text{ext}}_C \hat{H}_S}\Pi^{(\sigma_C\rightarrow\mathbb{R})}_C.
\end{align}
\end{subequations}
In \eqref{1st} we have just written out integrals explicitly.
In \eqref{2nd} we replaced the relative Tomitas with relative modular operators using $S_{\phi_S|\psi_S} = J_{\phi|\psi}\Delta^{\frac{1}{2}}_{\phi|\psi}$ and letting the relative conjugation operators act via complex conjugation in the energy basis on the intermediate frame factors.  We also introduced the notation $\tilde{H}_S:=J_{\phi|\psi}\hat{H}_S J_{\phi|\psi}$. In \eqref{3rd}, we introduced an additional integral over $\alpha$ and a delta function $\delta(t''+t'-\alpha)$.  In \eqref{4th}, we shifted $t\rightarrow t+\alpha$ and then isolated $t$-dependent terms to the left.  In line \eqref{5th}, further isolating the $t$-dependence allows us to replace the $t$-integral with the projector $\Pi_{|C'}$ on the left.  We also write the delta function as if it arises from a bra and ket on an extended/ideal clock $C$ Hilbert space $\braket{\alpha}{t''+t'}_C^{\text{ext}}$.  This makes the following steps more clear.  In line \eqref{6th} we rewrite the $\alpha$ and $t''$ integrals in terms of $e^{\pm \hat{H}_S \hat{T}^{\text{ext}}_C}$, with extended clock operators acting on acting an extended/ideal frame $C$ Hilbert space.  This requires the inclusion of the projectors $\Pi^{(\mathbb{R}\rightarrow \sigma_C)}_C:=\int_{\sigma_C}\dd\epsilon\ket{\epsilon}_C\bra{\epsilon}^{\text{ext}}_{C}$ and $\Pi^{(\sigma_C\rightarrow \mathbb{R})}_C:=\int_{\sigma_C}\dd\epsilon\ket{\epsilon}^{\text{ext}}_C\bra{\epsilon}_{C}$ on the outer sides of these operators, mapping back to the non-ideal clock $C$ Hilbert space.  In line \eqref{7th} we again replace the relative modular operators with relative Tomitas, which results in the $t'$ integral giving the projector $\Pi^{\text{ext}}_{|C'}:=\Pi(\hat{H}_S+\hat{H}_C^{\text{ext}},-\sigma')$. Finally, employing this expression in \eqref{eq: density op C' perspective, appendix}, we arrive at an expression for the density operator which is more amenable to comparison with the JSS and CLPW expressions:
\begin{equation}
    \begin{split}\label{eq: final density op C' perspective, appendix}
  \rho_{\hat{\Phi}|C'}
  &=2\pi N  f(\hat{H}_{C})\Pi_{|C'}\Pi^{(\mathbb{R}\rightarrow\sigma_C)}_{C} \\
  &e^{-i\hat{T}^{\text{ext}}_C\hat{H}_S}
  S^\dagger_{\phi_S|\psi_{S}}  
  \Pi^{\text{ext}}_{|C'}
  S_{\phi_S|\psi_{S}}
  e^{i\hat{T}^{\text{ext}}_C\hat{H}_S}\Pi^{(\sigma_C\rightarrow\mathbb{R})}_Cf^*(\hat{H}_C)e^{-S_{0,C}+\beta (\hat{H}_S+\hat{H}_{C})}.\\
\end{split}
\end{equation}

\subsection*{Alternative derivation}
\label{app: alternate method}

We now give an alternate derivation of the density operator \eqref{eq: final density op C' perspective, appendix}.  We first recall the method of JSS for deriving density operators in the case of two frames that are both ideal.  In this case, the relevant algebra is
\begin{equation}
    \mathcal{A}^{H^{\text{ext}}}_{SC}=\Big\langle e^{-i \hat{T}^{\text{ext}}_C \hat{H}_S } \hat{a}_S e^{i\hat{T}^{\text{ext}}_C \hat{H}_S }, e^{-it \hat{H}^{\text{ext}}_C}\,\Big|\, \hat{a}_S \in \mathcal{A}_S; t\in \mathbb{R} \Big\rangle'',
\end{equation}
where the superscript ``ext" again indicates the extension to ideal clock Hilbert spaces and operators.  For any state $\ket*{\hat{\Phi}} \in \mathcal{H}_{S}\otimes L^2(\mathbb{R})$ that is cyclic and separating for this algebra, the density operator may be found by a two step process.  First, the modular operator for this state and algebra, $\Delta^{\text{ext}}_{\hat{\Phi}}$, is identified by `solving' its defining equation:
\begin{equation}
    \label{eq: mod op defining equation, appendix}
    \bra*{\hat{\Phi}}\hat{a}\hat{b}\ket*{\hat{\Phi}}=
    \bra*{\hat{\Phi}}\hat{b}\Delta^{\text{ext}}_{\hat{\Phi}}\hat{a}\ket*{\hat{\Phi}}, \qquad \forall \hat{a}, \hat{b} \in \mathcal{A}^{H^{\text{ext}}}_{SC}.
\end{equation}
For von Neumann factors of type I and II, the modular operator can be written as a product of elements affiliated with $\mathcal{A}^{H^{\text{ext}}}_{SC}$ and elements affiliated with $(\mathcal{A}^{H^{\text{ext}}}_{SC})'$.  The former piece is (up to normalisation) the density operator $\rho^{\text{ext}}_{\hat{\Phi}}$ for the algebra:
\begin{equation}
    \begin{split}
    &\Delta^{\text{ext}}_{\hat{\Phi}} = \rho^{\text{ext}}_{\hat{\Phi}}(\rho'^{\text{ext}}_{\hat{\Phi}})^{-1},
    \qquad \rho^{\text{ext}}_{\hat{\Phi}}\in \mathcal{A}^{H^{\text{ext}}}_{SC}, 
    ~\rho'^{\text{ext}}_{\hat{\Phi}}\in (\mathcal{A}^{H^{\text{ext}}}_{SC})',
    \\
    &\Tr\left(\rho^{\text{ext}}_{\hat{\Phi}}\hat{a}\right) = \bra*{\hat{\Phi}}\hat{a}\ket*{\hat{\Phi}},
    \qquad \forall \hat{a}\in \mathcal{A}^{H^{\text{ext}}}_{SC}.
\end{split}
\end{equation}

If we now consider a non-ideal clock $C$, with $C'$ still ideal, the relevant algebra is then $\Pi_{C}\mathcal{A}^{H^{\text{ext}}}_{SC}\Pi_{C}$, where $\Pi_C$ is the projector onto the finite spectral range of the non-ideal clock Hamiltonian $\hat{H}_C$.  Since $\Pi_{C} \in \mathcal{A}^{H^{\text{ext}}}_{SC}$, this is a proper subalgebra of $\mathcal{A}^{H^{\text{ext}}}_{SC}$.  This implies that $\Delta^{\text{ext}}_{\hat{\Phi}}$ continues to satisfy equation \eqref{eq: mod op defining equation, appendix} and $\rho^{\text{ext}}_{\hat{\Phi}}$ continues to give the correct expectation values for all $\hat{a}, \hat{b}\in \Pi_{C}\mathcal{A}^{H^{\text{ext}}}_{SC}\Pi_{C}$.  Projecting the latter as $\Pi_{C}\rho^{\text{ext}}_{\hat{\Phi}}\Pi_{C}$ renders it an element of  $\Pi_{C}\mathcal{A}^{H^{\text{ext}}}_{SC}\Pi_{C}$, which then serves as the density operator for this projected algebra.

If we instead take the case that $C'$ is non-ideal while $C$ is ideal, the relevant algebra is then $\Pi_{|C'}\mathcal{A}^{H^{\text{ext}}}_{SC}$.   The projector $\Pi_{|C'}$ restricts $-(\hat{H}_S+\hat{H}_{C})$ to the spectral range of $\hat{H}_{C'}$, since this is the constraint-equivalent of $\hat{H}_{C'}$ acting on $\mathcal{H}_{|C'}$.  Since $\Pi_{|C'}\in (\mathcal{A}^{H^{\text{ext}}}_{SC})'$, this projected algebra is not a subalgebra of $\mathcal{A}^{H^{\text{ext}}}_{SC}$, and the same modular operator $\Delta^{\text{ext}}_{\hat{\Phi}}$ is not guaranteed to satisfy \eqref{eq: mod op defining equation, appendix} for elements of this modified algebra.  We might instead try to seek a new modular operator $\tilde{\Delta}_{\hat{\Phi}}$ for this projected algebra.  This would entail satisfying
\begin{equation}\label{eq: mod op projected state?}
    \bra*{\hat{\Phi}}\hat{a}\Pi_{|C'}\hat{b}\ket*{\hat{\Phi}}=
    \bra*{\hat{\Phi}}\hat{b}\Pi_{|C'}\tilde{\Delta}_{\hat{\Phi}}\Pi_{|C'}\hat{a}\ket*{\hat{\Phi}}, \qquad \forall \hat{a}, \hat{b} \in \mathcal{A}^{H^{\text{ext}}}_{SC}.
\end{equation}
However the state $\ket*{\hat{\Phi}}$ cannot be separating for a projected algebra of this form.  In the absence of a cyclic-separating state, we cannot hope to find the modular operator $\tilde{\Delta}_{\hat{\Phi}}$.  Instead, we determine to find a relative modular operator $\Delta_{\Pi_{|C'}\hat{\Phi}|\hat{\Phi}}$ for the unprojected algebra.  This would entail satisfying
\begin{equation}\label{eq: relative mod op to projected state, appendix}
    \bra*{\hat{\Phi}}\hat{a}\Pi_{|C'}\hat{b}\ket*{\hat{\Phi}}=
    \bra*{\hat{\Phi}}\hat{b}\Delta_{\Pi_{|C'}\hat{\Phi}|\hat{\Phi}}\hat{a}\ket*{\hat{\Phi}}, \qquad \forall \hat{a}, \hat{b} \in \mathcal{A}^{H^{\text{ext}}}_{SC}
\end{equation}
This relative modular operator will be decomposable as
\begin{equation}\begin{split}
    &\Delta_{\Pi_{|C'}\hat{\Phi}|\hat{\Phi}} = \rho_{\Pi_{|C'}\hat{\Phi}}(\rho'_{\hat{\Phi}})^{-1},
    \qquad \rho_{\Pi_{|C'}\hat{\Phi}}\in \mathcal{A}^{H^{\text{ext}}}_{SC}, 
    \quad\rho'_{\hat{\Phi}}\in (\mathcal{A}^{H^{\text{ext}}}_{SC})',
    \\
    &\Tr\left(\rho_{\Pi_{|C'}\hat{\Phi}}\hat{a}\right) = \bra*{\hat{\Phi}}\Pi_{|C'}\hat{a}\ket*{\hat{\Phi}},
    \qquad \forall \hat{a}\in \mathcal{A}^{H^{\text{ext}}}_{SC}
    \text{ or } \Pi_{|C'}\mathcal{A}^{H^{\text{ext}}}_{SC}.
\end{split}\end{equation}
The projected operator $\Pi_{|C'}\rho_{\Pi_{|C'}\hat{\Phi}}\in \Pi_{|C'}\mathcal{A}^{H^{\text{ext}}}_{SC}$ will then serve as the density matrix for the projected algebra, continuing to give the right expectation values for all its elements.  To find $\rho_{\Pi_{|C'}\hat{\Phi}}$ we therefore first find $\Delta_{\Pi_{|C'}\hat{\Phi}|\hat{\Phi}}$ satisfying equation \eqref{eq: relative mod op to projected state, appendix}.
Using the notation $\hat{a}_t :=e^{-it\hat{H}_S}\hat{a}e^{it\hat{H}_S}$, we let
\begin{equation}
    \label{eq: a and b}
    \tilde{a} = \hat{a}_{\hat{T}^{\text{ext}}_C}e^{iu\hat{H}^{\text{ext}}_C}, \qquad
    \tilde{b} = \hat{a}_{\hat{T}^{\text{ext}}_C}e^{iv\hat{H}^{\text{ext}}_C},
\end{equation}
with $\hat{a}, \hat{b} \in \mathcal{A}_S$ and $u, v\in \mathbb{R}$, so that $\tilde{a}$ and $\tilde{b}$ are elements of the unprojected/ideal algebra.  
For readability we will hereafter drop the superscript `ext' in the remainer of this section, but all $\hat{H}_C$ and $\hat{T}_C$ below should be understood as the ideal operators.  
Elements of the form $\Pi_{|C'}\tilde{a}$ and $\Pi_{|C'}\tilde{b}$ additively generate the algebra $\Pi_{|C'}\mathcal{A}^H_{SC}$, so we only need to seek 
$\Delta_{\Pi_{|C'}\hat{\Phi}|\hat{\Phi}}$ satisfying equation \eqref{eq: relative mod op to projected state, appendix} for arbitrary such elements.  
We first consider the left hand side of that equation.  For the frame, we employ bras and kets in the clock basis unless otherwise specified, and we let $f$ denote the energy basis wave function while $\tilde{f}$ denotes the time basis wave function
\begin{align}
    \label{eq: LHS appendix}
    &\bra*{\hat{\Phi}}\tilde{a}\Pi_{|C'}\tilde{b}\ket*{\hat{\Phi}} \nonumber \\
    &=\int_\mathds{R} \dd s' \dd s \dd t \chi_{C'}(-t) \tilde{f}^*(s')\tilde{f}(s)
    \bra{\Phi}\bra{s'}_C \hat{a}_{\hat{T}_C}e^{iu\hat{H}_C}e^{-i t(\hat{H}_S+\hat{H}_C)}\hat{b}_{\hat{T}_C}e^{iv\hat{H}_C}\ket{\Phi}\ket{s}_C \nonumber\\
    &=\int_\mathds{R} \dd s' \dd s \dd t \chi_{C'}(-t) \tilde{f}^*(s')\tilde{f}(s)\bra{s'+u}\ket{s-v+t}_C\bra{\Phi}\hat{a}_{s'}e^{-i t \hat{H}_S}\hat{b}_{s-v}\ket{\Phi} \nonumber\\
    &=\int_\mathds{R} \dd s' \dd s \dd t \chi_{C'}(-t) \tilde{f}^*(s')\tilde{f}(s)\braket{s'+u}{s-v+t}_C\bra{\Psi}\hat{b}_{s-v}S^\dagger_{\Phi|\Psi}e^{i t \hat{H}_S}S_{\Phi|\Psi}\hat{a}_{s'}\ket{\Psi} \nonumber  \\
    &=\int_\mathds{R} \dd s' \dd s \dd t \chi_{C'}(-t) \tilde{f}^*(s')\tilde{f}(s) \nonumber \\
    &\qquad\qquad \bra{\Psi}\bra{-s+v}_C \hat{b}_{-v}e^{is\hat{H}_S}S^{\dagger}_{\Phi|\Psi}e^{i t (\hat{H}_S+\hat{H}_C)}S_{\Phi|\Psi}e^{-is'\hat{H}_S}\hat{a}\ket{-s'-u}_C\ket{\Psi} \nonumber \displaybreak \\
    &= \bra{\Psi,v} \hat{b}_{-v}\left(\int \dd s\tilde{f}(s) e^{is(\hat{H}_S-\hat{H}_C)}\right)S^\dagger_{\Phi|\Psi} \\
    &\qquad\qquad\left(\int \dd t e^{i t (\hat{H}_S+\hat{H}_{C})}\chi_{C'}(t)\right)S_{\Phi|\Psi}\left(\int \dd s' \dd t\tilde{f}^*(s')e^{-is'(\hat{H}_S-\hat{H}_C)}\right)\hat{a}\ket{\Psi,-u} \nonumber\\
    &=2\pi \bra{\Psi,v} \hat{b} e^{-i\hat{T}_C\hat{H}_S}f(\hat{H}_C-\hat{H}_S)S^\dagger_{\Phi|\Psi}\Pi_{|C'}S_{\Phi|\Psi}f^*(\hat{H}_C-\hat{H}_S)\hat{a}\ket{\Psi,-u}. \nonumber
\end{align}
In going from the second to third line, we used 
\begin{equation}
    \bra{\Phi}\hat{a}_{s'}e^{-i t \hat{H}_S}\hat{b}_{s-v}\ket{\Phi}=\bra{\Psi}\hat{b}_{s-v}S^\dagger_{\Phi|\Psi}e^{i t \hat{H}_S}S_{\Phi|\Psi}\hat{a}_{s'}\ket{\Psi}.
\end{equation}
Next we turn to the right hand side of equation \eqref{eq: relative mod op to projected state, appendix}:
\begin{align}
    \label{eq: RHS appendix}
    &\bra*{\hat{\Phi}}\tilde{b}\Delta_{\Pi_{|C'}\hat{\Phi}|\hat{\Phi}}\tilde{a}\ket*{\hat{\Phi}}=\int_\mathds{R} \dd s' \dd s \tilde{f}^*(s')\tilde{f}(s)\bra*{\Phi}\bra*{s'}_C \hat{b}_{\hat{T}_C}e^{iv\hat{H}_C}\Delta_{\Pi_{|C'}\hat{\Phi}|\hat{\Phi}}
    \hat{a}_{\hat{T}_C}e^{iu\hat{H}_C}\ket*{\Phi}\ket{s}_C \nonumber\\
    &=\int_\mathds{R} \dd s' \dd s \tilde{f}^*(s')\tilde{f}(s)\bra*{\Phi}\bra*{s'+v}_C \hat{b}_{s'}\Delta_{\Pi_{|C'}\hat{\Phi}|\hat{\Phi}}\hat{a}_{s-u}\ket*{\Phi}\ket{s-u}_C \\
    &=\int_\mathds{R} \dd s' \dd s \tilde{f}^*(s')\tilde{f}(s)\bra*{\Psi}\bra*{s'+v}_C S_{\Psi}^\dagger S^\dagger_{\Phi|\Psi} \hat{b}_{s'}\Delta_{\Pi_{|C'}\hat{\Phi}|\hat{\Phi}}\hat{a}_{s-u}S_{\Phi|\Psi}S_{\Psi}\ket*{\Psi}\ket*{s-u}_C \nonumber\\
    &=\int_\mathds{R} \dd s' \dd s \tilde{f}^*(s')\tilde{f}(s)\bra*{\Psi}\bra*{s'+v}_C \hat{b}_{s'}S_{\Psi}^\dagger S^\dagger_{\Phi|\Psi}\Delta_{\Pi_{|C'}\hat{\Phi}|\hat{\Phi}}S_{\Phi|\Psi}S_{\Psi}\hat{a}_{s-u}\ket*{\Psi}\ket*{s-u}_C \nonumber\\
    &=\int_\mathds{R} \dd s' \dd s \tilde{f}^*(s')\tilde{f}(s)\bra*{\Psi,v}\hat{b}e^{is'(\hat{H}_S+\hat{H}_C)}S_{\Psi}^\dagger S^\dagger_{\Phi|\Psi}\Delta_{\Pi_{|C'}\hat{\Phi}|\hat{\Phi}}S_{\Phi|\Psi}S_{\Psi}e^{-is(\hat{H}_S+\hat{H}_C)}\hat{a}_{-u}\ket*{\Psi,-u} \nonumber\\
    &=2\pi \bra*{\Psi,v} \hat{b} f^*(\hat{H}_S+\hat{H}_C)S_{\Psi}^\dagger S^\dagger_{\Phi|\Psi}\Delta_{\Pi_{|C'}\hat{\Phi}|\hat{\Phi}}S_{\Phi|\Psi}S_{\Psi}f(\hat{H}_S+\hat{H}_C)e^{-i\hat{T}_C\hat{H}_S}\hat{a}\ket*{\Psi,-u} \nonumber
\end{align}
We have used that $S_{\Phi|\Psi}S_\Psi$ is an element affiliated with $\mathcal{A}'_S$.  Putting together equations \eqref{eq: LHS appendix} and \eqref{eq: RHS appendix} allows us write $\Delta_{\Pi_{|C'}\hat{\Phi}|\hat{\Phi}}$ as
\begin{equation}\begin{split}\label{eq: combined}
    &\Delta_{\Pi_{|C'}\hat{\Phi}|\hat{\Phi}}=
    S^\dagger_{\Psi|\Phi}S^\dagger_{\Psi}\frac{1}{f^*(\hat{H}_S+\hat{H}_C)}
    e^{-i\hat{T}_C\hat{H}_S}f(\hat{H}_C-\hat{H}_S)S^\dagger_{\Phi|\Psi}\\
    &\qquad\qquad\Pi_{|C'}S_{\Phi|\Psi}f^*(\hat{H}_C-\hat{H}_S)e^{i\hat{T}_C\hat{H}_S}\frac{1}{f(\hat{H}_S+\hat{H}_C)}S_\Psi S_{\Psi|\Phi}\\
    &=
    S^\dagger_{\Psi|\Phi}S^\dagger_{\Psi}\frac{e^{-\frac{\beta}{2}(\hat{H}_S+\hat{H}_C)}}{f^*(\hat{H}_S+\hat{H}_C)}
    \bigg[e^{\frac{\beta}{2}\hat{H}_C}f(\hat{H}_C)e^{-i\hat{T}_C\hat{H}_S}\Delta^{-1/2}_{\Psi}\Delta^{1/2}_{\Phi|\Psi}J^\dagger_{\Phi|\Psi}\\
    &\qquad\qquad\Pi_{|C'}J_{\Phi|\Psi}\Delta^{1/2}_{\Phi|\Psi}\Delta^{-1/2}_{\Psi}e^{i\hat{T}_C\hat{H}_S}f^*(\hat{H}_C)e^{\frac{\beta}{2}\hat{H}_C}\bigg]\frac{e^{-\frac{\beta}{2}(\hat{H}_S+\hat{H}_C)}}{f(\hat{H}_S+\hat{H}_C)}S_\Psi S_{\Psi|\Phi}\\
\end{split}\end{equation}
The second expression is arranged so that terms inside brackets are affiliated with $\mathcal{A}^H_{SC}$ while those outside the brackets are affiliated with $(\mathcal{A}^H_{SC})'$.  This is straightforward to see for the terms outside the brackets, by recalling that $S_\Psi S_{\Psi|\Phi}$ is affiliated with $(\mathcal{A}^H_{SC})'$, as are any functions of the combination $\hat{H}_S+\hat{H}_C$. 
To see that the terms inside the brackets are affiliated with $\mathcal{A}^H_{SC}$, note that although $\Pi_{|C'}$ is itself affiliated with $(\mathcal{A}^H_{SC})'$, it can be written as
\begin{equation}\begin{split}
    \Pi(\hat{H}_S+\hat{H}_C,-\sigma_{C'})
    &=e^{-i\hat{T}_C\hat{H}_S}\Pi(\hat{H}_C,-\sigma_{C'})e^{i\hat{T}_C\hat{H}_S} \\
    &=J_\Psi e^{i\hat{T}_C\hat{H}_S}\Pi(\hat{H}_C,-\sigma_{C'})e^{-i\hat{T}_C\hat{H}_S} J_\Psi
\end{split}\end{equation}
The terms in brackets in \eqref{eq: combined} may then be written as
\begin{equation}\begin{split}\label{eq: affiliated with A}
    &e^{\frac{\beta}{2}\hat{H}_C}f(\hat{H}_C)e^{-i\hat{T}_C\hat{H}_S}\Delta^{-1/2}_{\Psi}\Delta^{1/2}_{\Phi|\Psi}J_{\Psi|\Phi}J_\Psi e^{i\hat{T}_C \hat{H}_S}\\
    &~\Pi(\hat{H}_C,-\sigma_{C'}) e^{-i\hat{T}_C \hat{H}_S} J_\Psi J_{\Phi|\Psi}\Delta^{1/2}_{\Phi|\Psi}\Delta^{-1/2}_{\Psi}e^{i\hat{T}_C\hat{H}_S}f^*(\hat{H}_C)e^{\frac{\beta}{2}\hat{H}_C}.
\end{split}\end{equation}
The combinations $J_\Psi J_{\Phi|\Psi}\Delta^{1/2}_{\Phi|\Psi}\Delta^{-1/2}_\Psi$ and $\Delta^{-1/2}_{\Psi}\Delta^{1/2}_{\Phi|\Psi}J_{\Psi|\Phi}J_\Psi$ are both affiliated with $\mathcal{A}_S$ (see, e.g. \cite{Jensen:2023yxy} appendix C), so conjugating them with $e^{\pm i\hat{T}_C \hat{H}_S}$ results in operators affiliated to $\mathcal{A}^H_{SC}$.  
All the other terms, including the projector in the middle, are now functions of $\hat{H}_C$ and are therefore affiliated with $\mathcal{A}^H_{SC}$.  Given that the full term in brackets in \eqref{eq: combined} is affiliated with $\mathcal{A}^H_{SC}$, the relative modular operator may be completely factorised between $\mathcal{A}^H_{SC}$ and $(\mathcal{A}^H_{SC})'$:
\begin{equation}\begin{split}
    \label{eq: rel mod op result, appendix}&\Delta_{\Pi_{|C'}\hat{\Phi}|\hat{\Phi}}=S^\dagger_{\Psi|\Phi}S^\dagger_{\Psi}\frac{e^{-\beta(\hat{H}_S+\hat{H}_C)}}{|f(\hat{H}_S+\hat{H}_C)|^2}S_\Psi S_{\Psi|\Phi}\\
    &\qquad e^{\frac{\beta}{2}(\hat{H}_S+\hat{H}_C)}f(\hat{H}_C)e^{-i\hat{T}_C\hat{H}_S}S^\dagger_{\Phi|\Psi}\Pi_{|C'}S_{\Phi|\Psi}e^{i\hat{T}_C\hat{H}_S}f^*(\hat{H}_C)e^{\frac{\beta}{2}(\hat{H}_S+\hat{H}_C)}.
\end{split}\end{equation}

After some minor simplifications we therefore find
\begin{align}
    \rho'_{\hat{\Phi}}&=
    S_{\Phi|\Psi} J_\Psi |f(\hat{H}_S+\hat{H}_C)|^2e^{\beta \hat{H}_C} J_\Psi S^\dagger_{\Phi|\Psi}
\end{align}
as the density matrix for the commutant algebra, which equivalent to \cite[Eq.~5.21]{Jensen:2023yxy}. The second line of \eqref{eq: rel mod op result, appendix} gives the density operator for $\mathcal{A}^{H^{\text{ext}}}_{SC}$ in the state $\Pi_{|C'}\ket*{\hat{\Phi}}$, which upon projection with $\Pi_{|C'}$ acts as the density matrix for the algebra $\Pi_{|C'}\mathcal{A}^{H^{\text{ext}}}_{SC}$:
\begin{align}
    \rho_{\Pi_{|C'}\hat{\Phi}}&=\Pi_{|C'}e^{\frac{\beta}{2}(\hat{H}_S+\hat{H}_C)}f(\hat{H}_C)e^{-i\hat{T}_C\hat{H}_S}S^\dagger_{\Phi|\Psi}\Pi_{|C'}S_{\Phi|\Psi}e^{i\hat{T}_C\hat{H}_S}f^*(\hat{H}_C)e^{\frac{\beta}{2}(\hat{H}_S+\hat{H}_C)}.
\end{align}
Recalling that all operators in this expression are extended/ideal operators, conjugating this density operator with projectors $\Pi_C$, $\Pi_{|C'}$, to the appropriate reduced Hilbert space $\mathcal{H}_{|C'}$ then gives an expression equivalent to equation \eqref{eq: final density op C' perspective, appendix} from the previous subsection.

\section{Details of the gravitational interferometer example}
\label{app: grav interferometer}

In this appendix we will give a more detailed account of the calculations involved in Sect.~\ref{sect:Shapiro} concerning the ``gravitational interferometer'' example.  
Before considering that particular state, we will consider density operators associated with a broader (but still very special) class of states, namely those which appear completely or approximately unentangled from the perspective of a specified frame. 
Despite being very special, these states provide a paradigmatic example of the frame dependence of certain properties, particularly those related to entanglement.   
We will first consider the density operators associated with such states (for two different gauge-invariant algebras) without imposing any semiclassicality conditions.  
Then, in order to compute entropies, we will need to further specify a state and make several approximations.  
Here we will make assumptions that run broadly parallel to the semiclassical assumptions of Sect.~\ref{sec_entropy} but are slightly different.  
Finally, we will restrict to the state used in the ``gravitational interferometer'' example of Sect.~\ref{sect:Shapiro}, which is one such approximate product state.

\subsection*{Approximate product states: $C_1$ perspective versus $C_2$ perspective}
\label{app:  approximate product states}
Consider the case of three clocks, $\{C_1, C_2, C_3\}$.  We stipulate that in the perspective of frame $C_1$, the state exhibits no explicit entanglement across factors:
\begin{equation}
    \label{eq: unentangled state}
    \ket*{\phi_{|1}(0)}=\sqrt{N}\Pi_{|1} (\ket{\phi_S} \otimes \ket{f}_2 \otimes \ket{g}_3).
\end{equation}
Here $N = \left(\bra{\phi_S}\bra{f}_2\bra{g}_3 \Pi_{|1}\ket{\phi_S}\ket{f}_2\ket{g}_3\right)$ is an overall normalisation factor, while we take the states on each factor to be individually normalised: $\braket{\phi_S}{\phi_S} = \braket{f}{f}_2 = \braket{g}{g}_3 =1$. 
We will also let $f$ and $g$ represent the energy basis wave functions on the frame factors, for example $\ket{f}_2=\int_{\sigma_2}\dd\epsilon f(\epsilon)\ket{\epsilon}_2$.  
We say that the state \eqref{eq: unentangled state} exhibits no ``explicit" entanglement because if clock $C_1$ is non-ideal, the projector $\Pi_{|1}$ is non-trivial, and the reduced Hilbert space does not have simple tensor product structure.  
This inhibits our ability to discuss entanglement across factors because the state space does not fully factorise (see App.~\ref{app_non-idealclockTPS} for discussion of how a projected Hilbert space can be decomposed as a direct integral or sum of tensor product factorisations).  
Nevertheless, considering their structure on the extended (prior to projection) Hilbert space, these states are unentangled ``up to'' the effect of the projector, and becomes completely unentangled in the limit of an ideal frame $C_1$. 

A state which is approximately unentangled in the perspective of one frame will generically be highly entangled from the perspective of another frame.
The frame-change map \eqref{clockchange} allows us to map the state \eqref{eq: unentangled state} to the perspective of another frame (we consider clock $C_2$), meaning from the reduced Hilbert space $\mathcal{H}_{|1}$ to the reduced Hilbert space $\mathcal{H}_{|2}$:
\begin{align}
    \label{eq: unentangled state, change perspective}
    \ket*{\phi_{|2}(0)}
    &=V_{1\rightarrow 2}^{0,0}\ket*{\phi_{|1}(0)}\nonumber\\
    &=\sqrt{N} \bra{0}_2 \int_\mathds{R} \dd t e^{-it(\hat{H}_S+\hat{H}_1+\hat{H}_2+\hat{H}_3)}\ket{0}_1 \int_\mathds{R}\dd t' e^{-it'(\hat{H}_S+\hat{H}_2+\hat{H}_3)}\braket{0}{t'}_1\ket{\phi_S}\ket{f}_2\ket{g}_3\nonumber\\
    &=\sqrt{N} \bra{0}_2 \int_\mathds{R} \dd t \int_\mathds{R} \dd t' e^{-it(\hat{H}_S+\hat{H}_2+\hat{H}_3)}\ket{t-t'}_1\braket{-t'}{0}_1\ket{\phi_S}\ket{f}_2\ket{g}_3\\
    &=\sqrt{N} \int_\mathds{R} \dd t e^{-it(\hat{H}_S+\hat{H}_3)}\ket{\phi_S} \ket{t}_1 \braket{-t}{f}_2\ket{g}_3 \nonumber\\
    &=\sqrt{2\pi N}\Pi_{|2}f(-\hat{H}_S-\hat{H}_1-\hat{H}_3)\ket{\phi_S}\ket{0}_1 \ket{g}_3\nonumber
\end{align}
The last two lines give alternate expressions that may both be useful. These make apparent that the state is generically entangled between the QFT and remaining frame factors.  The states \eqref{eq: unentangled state} and $\eqref{eq: unentangled state, change perspective}$ descend from the same physical state under different gauge fixings. The statement that these represent ``unentangled" and ``entangled" states, respectively, refers to the tensor product structure of the extended (unprojected) reduced Hilbert spaces.

\subsection*{Density operators: exact expressions}
We will now consider the reduced density operators associated with two different gauge invariant algebras, those of the QFT subregion operators dressed with respect to frame $C_1$ or frame $C_2$, along with reorientations of the same frame.  We have elsewhere denoted these algebras $\mathcal{A}_{SC_1}^H$ and $\mathcal{A}_{SC_2}^H$.  
In Sect.~\ref{Section: arbitrary number of observers} (and App.~\ref{Appendix: density operator details}), we derived a general density matrix expression for the algebra $\mathcal{A}^H_{SR}$ (or rather its representation on the physical Hilbert space, $r(\mathcal{A}^H_{SR})$) in the perspective of a clock $C_i$, where $R=C_i\cup R_{\bar{i}}$ is any subset of the clocks and $C_i$ is any one of its members.  
In the case that there is only one clock in $R$ (so that $R_{\bar{i}}$ is empty) the density operator is \eqref{eq: rho without R_ibar}, expressed in terms of the state decomposition $\eqref{eq: continuous state decomp, appendix}$.  These expressions cover the cases of interest here (algebras $r(\mathcal{A}^H_{SC_1})$ and $r(\mathcal{A}^H_{SC_2})$), under different interpretations of $R$ and $R^c$. 
More specifically, we will solve for the density operators lying in the algebras $\mathcal{A}^\mathrm{phys}_{S|C_1}$ and $\mathcal{A}^\mathrm{phys}_{S|C_2}$ \eqref{Equation: reduced algebra}, unitarily related to the physical ones \eqref{redalg}.

We first focus on $r(\mathcal{A}^H_{SC_1})$.  This means taking $R=\{C_1\}$ and $R^c=\{C_2,C_3\}$. To proceed we must write the state from the perspective of $C_1$, Eq.~\eqref{eq: unentangled state}, in terms of the decomposition \eqref{eq: continuous state decomp, appendix}.  Explicitly writing out the projector $\Pi_{|1}$ on this state leads to:
\begin{subequations}
    \begin{align}
    \label{eq: full state C1}
    &\ket*{\phi_{|1}(0)}=\int_\mathds{R} \dd \mu \left(e^{-i\mu \hat{H}_S}\ket{\phi_S}\right) \otimes \left(\sqrt{N}\braket{0}{\mu}_1 e^{-i\mu(\hat{H}_2+\hat{H}_3)}\ket{f}_2\ket{g}_3\right)\\
    &\qquad\implies\nonumber\\
    \label{eq: QFT state C1}
    &\ket{\phi^{\mu}_S(t)}
    :=e^{-i(\mu+t) \hat{H}_S}\ket{\phi_S}
    =\ket{\phi(\mu+t)}_S,\\
    \label{eq: frame state C1}
    &\ket*{\tilde{\phi}^{\mu}_{C_2C_3}(t)}
    :=\sqrt{N}\braket{0}{\mu}_1 e^{-i(\mu+t)(\hat{H}_2+\hat{H}_3)}\ket{f}_2\ket{g}_3.
    \end{align}
\end{subequations} 
It will be useful to work out the central time integral that appears in the density operator expression \eqref{eq: rho without R_ibar} using the state \eqref{eq: frame state C1}.  With the abbreviation $\bar{H}'_1:=\hat{H}_S-\hat{H}_2-\hat{H}_3$, this gives
\begin{align}
    \label{eq: time integral rho1}
    \int_\mathds{R}&\dd t
    e^{i\bar{H}'_1t}\bra*{\tilde{\phi}_{C_2C_3}^{\nu}(t)}\ket*{\tilde{\phi}_{C_2C_3}^{\mu}(0)} \\
    &=N\int_\mathds{R} \dd t e^{i\bar{H}'_1 t} \braket{\nu}{0}_1\braket{0}{\mu}_1
    \bra{f}_2\bra{g}_3 e^{i(\nu+t-\mu)(\hat{H}_2+\hat{H}_3)} \ket{f}_2 \ket{g}_3 \nonumber\\
    &=\frac{N}{2\pi}\int \dd \epsilon_1 \dd \epsilon'_1 \dd \epsilon_2 \Pi(\bar{H}'_1+\epsilon_2,-\sigma_3) |f(\epsilon_2)|^2|g(-\bar{H}'_1-\epsilon_2)|^2
    e^{i\nu(\epsilon_1-\bar{H}'_1)}
    e^{-i\mu(\epsilon'_1-\bar{H}'_1)}. \nonumber
\end{align}
In the last line, $\Pi(\hat{a},\sigma)$ denotes the projector that restricts the operator $\hat{a}$ to the spectral range $\sigma$. Each energy integral in this expression ranges over its full spectra, implicitly specified by the subscripts on the integration parameters $\epsilon_i$.  We now insert this expression into the full density operator, leading to
\begin{align}
    \label{eq: final density op SC1}
      &\rho_{\phi|1} =
  \frac{N}{2\pi}e^{-S_{0,1}-\beta (\hat{H}_2+\hat{H}_3)}\Pi_{|1}\int_\mathds{R}\dd{\mu}\dd{\nu}~ 
  S_{\phi_S(\nu)|\psi_{S}}^\dagger \\
  &\bigg(\int \dd \epsilon_1 \dd \epsilon'_1 \dd \epsilon_2 \Pi(\bar{H}'_1+\epsilon_2,-\sigma_3) |f(\epsilon_2)|^2|g(-\bar{H}'_1-\epsilon_2)|^2
    e^{i\nu(\epsilon_1-\bar{H}'_1)}
    e^{-i\mu(\epsilon'_1-\bar{H}'_1)}
  \bigg)S_{\phi_S(\mu)|\psi_{S}} \nonumber\\
  &=\frac{N}{2\pi}e^{-S_{0,1}-\beta (\hat{H}_2+\hat{H}_3)}\Pi_{|1}
  \left(\int_\mathds{R}\dd\nu \int_{\sigma_1}\dd \epsilon_1e^{-i\nu(\epsilon_1+\hat{H}_S+\hat{H}_2+\hat{H}_3)}\right)S_{\phi_S(0)|\psi_{S}}^\dagger \nonumber\\
  &\int_{\sigma_2}\dd\epsilon_2\Pi(\bar{H}'_1+\epsilon_2,-\sigma_3) |f(\epsilon_2)|^2|g(-\bar{H}'_1-\epsilon_2)|^2
  S_{\phi_S(0)|\psi_{S}}
  \left(\int_\mathds{R}\dd\mu \int_{\sigma_1}\dd \epsilon'_1e^{i\mu(\epsilon'_1+\hat{H}_S+\hat{H}_2+\hat{H}_3)}\right) \nonumber\\
  &=2\pi Ne^{-S_{0,1}-\beta (\hat{H}_2+\hat{H}_3)}
  \Pi_{|1} S_{\phi_S|\psi_{S}}^\dagger
  \int_{\sigma_2}\dd\epsilon_2\Pi(\bar{H}'_1+\epsilon_2,-\sigma_3) |f(\epsilon_2)|^2|g(-\bar{H}'_1-\epsilon_2)|^2
  S_{\phi_S|\psi_{S}}
  \Pi_{|1}. \nonumber
\end{align}
Moving to the second expression we have brought the $\mu$- and $\nu$-dependent terms outside of the relative Tomitas, using the fact that $e^{-i\nu\hat{H}_S }S^\dagger_{\phi_S(0)}e^{i\nu\hat{H}_S} = S^\dagger_{\phi_S(\nu)}$.  The integrals in round brackets then reduce to projectors $\Pi_{|1}:=\Pi(\hat{H}_S+\hat{H}_2+\hat{H}_3,-\sigma_1)$, simplifying the final expression.

We now repeat the above steps for the $r(\mathcal{A}_{SC_2}^H)$ algebra.   This means we now take $R=\{C_2\}$ and $R^c=\{C_1,C_3\}$. We must express the state from clock $C_2$ perspective, Eq.~$\eqref{eq: unentangled state, change perspective}$, in terms of a decomposition across frame and QFT factors:
\begin{subequations}
    \begin{align}
    \label{eq: full state C2}
    &\ket*{\phi_{|2}(0)}
    =\int_\mathds{R} \dd \mu \left(e^{-i \mu \hat{H}_S}\ket{\phi_S}\right) \otimes 
    \left(\sqrt{N} \ket{\mu}_1 \braket{-\mu}{f}_2 e^{-i\mu \hat{H}_3}\ket{g}_3\right)\\
    &\qquad\implies\nonumber\\
    \label{eq: QFT state C2}
    &\ket{\phi^{\mu}_S(t)}
    :=e^{-i (\mu+t) \hat{H}_S}\ket{\phi_S}
    =\ket{\phi(\mu+t)}_S\\
    \label{eq: frame state C2}
    &\ket*{\tilde{\phi}_{C_1C_3}^{\mu}(t)}
    :=\sqrt{N}\ket{\mu+t}_1 \braket{-\mu}{f}_2 e^{-i(\mu+t) \hat{H}_3}\ket{g}_3.
 \end{align}
\end{subequations}
Employing \eqref{eq: frame state C2} in the central time integral, with the abbreviation $\bar{H}'_2:=\hat{H}_S-\hat{H}_1-\hat{H}_3$, we have
\begin{align}
    \label{eq: time integral rho C2}
    \int_\mathds{R} &\dd t e^{i\bar{H}'_2t} \bra*{\tilde{\phi}_{C_1C_3}^{\nu}(t)}\ket*{\tilde{\phi}_{C_1C_3}^{\mu}(0)} \\
    &=N \int_\mathds{R} \dd t e^{i\bar{H}'_2 t} \braket{f}{-\nu}_2\braket{-\mu}{f}_2 \braket{\nu+t}{\mu}_1
    \bra{g}_3 e^{i(\nu+t-\mu)\hat{H}_3}\ket{g}_3 \nonumber\\
    &=\frac{N}{2\pi}
    \int \dd \epsilon_1 \dd \epsilon_2 \dd \epsilon'_2
    \Pi(\bar{H}'_2+\epsilon_1,-\sigma_3)
    f^*(\epsilon_2)f(\epsilon'_2) |g(-\bar{H}'_2-\epsilon_1)|^2
    e^{i\nu (\epsilon_2-\bar{H}'_2)}e^{-i\mu (\epsilon'_2-\bar{H}'_2)}.\nonumber
\end{align}
Plugging this into the density operator for the case of $r(\mathcal{A}_{SC_2}^H)$ gives
\begin{equation}
    \label{eq: final density op SC2}
    \begin{split} 
      \rho_{\phi|2}
  &=\frac{N}{2\pi}e^{-S_{0,2}-\beta (\hat{H}_1+\hat{H}_3))}\Pi_{|2}
  \left(\int_\mathds{R}\dd\nu \int_{\sigma_2}\dd \epsilon_2 f(\epsilon_2)e^{-i\nu(\epsilon_2+\hat{H}_S+\hat{H}_1+\hat{H}_3)}\right)S_{\phi_S(0)|\psi_{S}}^\dagger\\
  &\qquad
  \int_{\sigma_1}\dd\epsilon_1\Pi(\bar{H}'_2+\epsilon_1,-\sigma_3)|g(-\bar{H}'_2-\epsilon_1)|^2
  S_{\phi_S(0)|\psi_{S}}  \\
  &\qquad \left(\int_\mathds{R}\dd\mu \int_{\sigma_2}\dd \epsilon'_2f^*(\epsilon'_2)e^{i\mu(\epsilon'_2+\hat{H}_S+\hat{H}_1+\hat{H}_3)} \right)  \\
  &=2\pi Ne^{-S_{0,2}-\beta (\hat{H}_1+\hat{H}_3)}
  \Pi_{|2}f(\bar{H}_2) S_{\phi_S|\psi_{S}}^\dagger \\
  &\qquad \int_{\sigma_1}\dd\epsilon_1\Pi(\bar{H}'_2+\epsilon_1,-\sigma_3) |g(-\bar{H}'_2-\epsilon_1)|^2 S_{\phi_S|\psi_{S}}f^*(\bar{H}_2) \Pi_{|2}.
    \end{split}
\end{equation}
In the last line, we have also defined $\bar{H}_2:=-\hat{H}_S-\hat{H}_1-\hat{H}_3$ as the constraint-equivalent of $\hat{H}_2$ on $\mathcal{H}_{|2}$.

Collecting results from \eqref{eq: final density op SC1} and \eqref{eq: final density op SC2} we have
\begin{equation}
    \begin{split}
        \label{eq: rho1 and rho2}
    \rho_{\phi|1}
    &=2\pi Ne^{-S_{0,1}-\beta (\hat{H}_2+\hat{H}_3))}
    \Pi_{|1} S_{\phi_S|\psi_{S}}^\dagger\\
    &\qquad \int_{\sigma_2}\dd\epsilon_2\Pi(\bar{H}'_1+\epsilon_2,-\sigma_3) |f(\epsilon_2)|^2|g(-\bar{H}'_1-\epsilon_2)|^2
  S_{\phi_S|\psi_{S}}
  \Pi_{|1},\\
  \rho_{\phi|2}
  &=2\pi Ne^{-S_{0,2}-\beta (\hat{H}_1+\hat{H}_3)}
  \Pi_{|2}f(\bar{H}_2) S_{\phi_S|\psi_{S}}^\dagger \\
  &\qquad \int_{\sigma_1}\dd\epsilon_1\Pi(\bar{H}'_2+\epsilon_1,-\sigma_3) |g(-\bar{H}'_2-\epsilon_1)|^2 S_{\phi_S|\psi_{S}}f^*(\bar{H}_2) \Pi_{|2},\\
   \end{split}
\end{equation}
where $\bar{H}'_1:=\hat{H}_S-\hat{H}_2-\hat{H}_3$, $\bar{H}'_2:=\hat{H}_S-\hat{H}_1-\hat{H}_3$, and $\bar{H}_2:=-\hat{H}_S-\hat{H}_1-\hat{H}_3$.  
Recall that these are the density operators for algebras $r(\mathcal{A}^H_{SC_1})$ and $r(\mathcal{A}^H_{SC_2})$, respectively, for the same physical state, which is distinguished by the fact that in the perspective of clock $C_1$ it looks approximately unentangled (equation \eqref{eq: unentangled state}).

\section{Linear expansion of the symmetric BCH-formula} 
\label{sect:BCH}

The density operators in Sect.~\ref{sect:Shapiro} in general contain non-commuting operators. Essentially, these are the relative modular Hamiltonian $\hat{H}_{\phi_S \vert \psi_S}$ and the modular Hamiltonian $\hat{H}_S$ related to the KMS-state $\psi_S$. To calculate the entropy, we need to take the logarithm of a product of exponentials of such operators, which can be done with the BCH formula. A direct application of this will involve nested commutators of $\hat{H}_S$ and $\hat{H}_{\phi_S \vert \psi_S}$, but without further conditions on these operators, one cannot be certain that the BCH formula converges.

However, a useful expansion can be performed when one of the operators can be expanded in a small parameter, allowing us to consider corrections to the leading order/commuting piece. This is true for the second density operator in the gravitational interferometer we consider in Sect.~\ref{sect:Shapiro}.

For this purpose, we make use of the following well-known form of the BCH-formula for $\log(e^{\hat{X}} e^{\hat{Y}})$ which one writes as a nested commutator expansion acting on powers of $\hat{Y}$
\begin{align}
    \log(e^{\hat{X}} e^{\hat{Y}}) = \hat{X} + \frac{\text{ad}_{\hat{X}}}{\mathds{1} - e^{- \text{ad}_{\hat{X}}}} \hat{Y} + \order{\hat{Y}^2}, \quad \text{ad}_{\hat{X}}(\hat{Y}) := \comm*{\hat{X}}{\hat{Y}},
    \label{eq:BCHlinear}
\end{align}
in which $\text{ad}_{\hat{X}}$ is the adjoint action by $\hat{X}$. 
The second term here may be functionally expanded as
\begin{equation}
    \frac{x}{1 - e^{- x}} = 1 + \frac{x}{2} + \frac{x^2}{12} - ...,
    \label{eq:AdExpand}
\end{equation}
The leading order piece here gives for commuting operators $\log(e^{\hat{X}}e^{\hat{Y}}) = \hat{X} + \hat{Y}$ as expected. 
In the more general case, one can omit terms in~\eqref{eq:BCHlinear} of order $\hat{Y}^2$, to obtain an expansion of $\log(e^{\hat{X}}e^{\hat{Y}})$ in terms of nested commutators of $\hat{X}$ with $\hat{Y}$.

We will also need the following general formula in order to switch orders
\begin{equation}
    \log(e^{\hat{X}} e^{\hat{Y}}) = - \log(e^{-\hat{Y}} e^{-\hat{X}}),
    \label{eq:BCHswitch}
\end{equation}
which is a special case of $\log(x)=-\log(x^{-1})$.

We now turn our attention towards the structure we are interested in, namely $e^{\hat{Y}} e^{\hat{X}} e^{\hat{Y}^\dagger}$. We start by applying (\ref{eq:BCHlinear}) to $\log(e^{\hat{X}} e^{\hat{Y}^\dagger})$ and then switch the order through (\ref{eq:BCHswitch})
to apply it a second time. This leads to
\begin{equation}
    \begin{split}
            \log(e^{\hat{Y}} e^{\hat{X}} e^{\hat{Y}^\dagger}) &= - \log(e^{- \hat{X} - \frac{\text{ad}_{\hat{X}}}{\mathds{1} - e^{- \text{ad}_{\hat{X}}}} \hat{Y}^\dagger + \mathcal{O}(\hat{Y}^{\dagger 2}) } e^{-\hat{Y}} )  \\
    &= \hat{X} + \frac{\text{ad}_{\hat{X}}}{\mathds{1} - e^{- \text{ad}_{\hat{X}}}} \hat{Y}^\dagger - \frac{\text{ad}_{\hat{X}}}{\mathds{1} - e^{ \text{ad}_{\hat{X}}}} \hat{Y} + \mathcal{O}(\hat{Y}^2).
    \end{split}
\end{equation}
Where in the last line we made the approximation
\begin{equation}
    - \hat{X} - \frac{\text{ad}_{\hat{X}}}{\mathds{1} - e^{- \text{ad}_{\hat{X}}}} \hat{Y}^\dagger = -\hat{X} + \mathcal{O}(\hat{Y}),
\end{equation}
since this will act again on $\hat{Y}$ through the adjoint action.
This expression can be rewritten in a slightly more useful form
\begin{equation}
    \log(e^{\hat{Y}} e^{\hat{X}} e^{\hat{Y}^\dagger}) \approx \hat{X} + 
    \frac{\text{ad}_{\hat{X}}}{2} \coth(\frac{\text{ad}_{\hat{X}}}{2}) (\hat{Y} + \hat{Y}^\dagger) - \frac{1}{2} \text{ad}_{\hat{X}} (\hat{Y} - \hat{Y}^\dagger),
    \label{eq:linearBCH}
\end{equation}
which is the one mentioned in the main body for the gravitational interferometer in Sect.~\ref{sect:Shapiro}.

\chapter{Derivations concerning Chapter 4}
\label{app:linearisation}

The contents of this appendix are based on the appendices of \cite{DeVuyst:2024grw}.

\section{Isometries and linearised constraints}
\label{app_isolin}

Here, we shall briefly paraphrase \cite[Lemmas 1.1 \& 1.5]{fischer1980structure}, establishing Eq.~\eqref{vanish}. This will be instructive for understanding why this line of argument is difficult to generalise to non-trivial matter backgrounds and generalised gravity theories. These challenges are sidestepped by our general covariant phase space analysis in Sect.~\ref{sec: Constraints in the covariant phase space}.

Expanding the contracted Bianchi identities $\nabla^\mu G_{\mu \nu}[g]=0$ in $\kappa$, we have
\begin{equation}\label{A1}
\kappa\left(\left(\nabla^{(1)}(h)\right)^\mu\,G_{\mu \nu}[g_0] +(\nabla^{(0)})^\mu G^{(1)}_{\mu \nu}(h)\right)+O(\kappa^2)=0\,,
\end{equation}
where $\nabla^{(1)}(h)$ is the linear term in a $\kappa$-expansion of $\nabla$.  Thus, the background equations of motion $E^{(0)}[g_0]=0$ imply that the linearised Einstein tensor is divergence free with respect to the background as $\kappa\to0$, \emph{off-shell} of the linearised equations of motion $E^{(1)}[g_0;h]=0$:
\begin{equation}\label{A2}
   (\nabla^{(0)})^\mu G^{(1)}_{\mu \nu}(h) =O(\kappa)\,.
\end{equation}
Therefore, for a background Killing field $\xi$, also $G_{\mu \nu}^{(1)}\xi^\nu$ is divergence free with respect to the background as $\kappa\to0$. Supposing that $\xi$ is compactly supported and invoking Stokes' theorem yields
\begin{equation}
    \int_{\Sigma_1}C_{\kappa\xi}=\int_{\Sigma_2}C_{\kappa\xi}+O(\kappa)
\end{equation}
for two disjoint Cauchy slices $\Sigma_1,\Sigma_2$. Now this holds off-shell of $E^{(1)}[g_0;h]=0$. For any off-shell graviton field $h$, we can thus choose $h'$ such that $h=h'$ on $\Sigma_1$ and  $h'=0$ on $\Sigma_2$. This yields the claim
\begin{equation}
    \int_{\Sigma_1}C_{\kappa\xi}(h)=\int_{\Sigma_1}C_{\kappa\xi}(h')=\int_{\Sigma_2}C_{\kappa\xi}(h')+O(\kappa)=0+O(\kappa)\,.
\end{equation}

It is unfortunately not feasible to extend this argument to backgrounds with matter because $\nabla^\mu T_{\mu \nu}=0$ typically only holds on-shell of the matter equations of motion or on-shell of the Einstein equations. That is, the analog of Eq.~\eqref{A1} with $G_{\mu \nu}\to G_{\mu \nu}-\frac{1}{4}T_{\mu \nu}$ only holds partially or fully on-shell and for field variations tangential to the space of solutions. This again means, however, that Eq.~\eqref{A2} with $G_{\mu \nu}\to G_{\mu \nu}-\frac{1}{4}T_{\mu \nu}$ would only hold partially or fully on-shell of the linearised equations of motion. This would defeat the argument leading to the analog of Eq.~\eqref{2ndorder3}, which relied on Eq.~\eqref{A2} being an off-shell identity. The covariant phase space will overcome this issue.

\section{Einstein-Hilbert gravity with matter} \label{sect: EH with matter}
For the gravitational case, we restrict our explicit analysis to the identification of the constraints themselves, illustrating that the presence of various forms of matter can alter the usual form of the diffeomorphism constraint non-trivially.  This is certainly well known to experts in the field, but to the novice, seeing how it occurs is informative.  The first- and second-order constraint densities are in principle determined by Eqs.~\eqref{eq: first order constraint, general} and \eqref{eq: second order constraint, general}, which we avoid writing out in full detail, given that they are rather convoluted.

Suppose we take the gravitational action to be the Einstein-Hilbert (EH) action, possibly extended to include a cosmological constant, and some matter Lagrangian $L_{\text{M}}$ for non-metric fields which we collectively denote $\phi$.  We assume the matter can be rescaled such that it contributes as a source of the background solutions. We then work with a total Lagrangian that has been stripped of a $1/\kappa^2$ factor.
\begin{equation}\begin{split}\label{eq: Einstein Hilbert with matter system}
    L[g, \phi]&:=L_{\text{EH}}[g]+L_{\text{M}}[g,\phi],\\
    L_{\text{EH}}&:=2\left(R-2\Lambda \right)\epsilon,\\ L_{\text{M}}&:=\mathcal{L}_{\text{M}}\epsilon,
\end{split}\end{equation}
with $\epsilon$ being the volume form. The field space variation of the Einstein-Hilbert Lagrangian gives
\begin{equation}\begin{split}
    \fd L_{\text{EH}} &= -2G_{(\Lambda)}^{\mu\nu} \fd g_{\mu\nu}\epsilon +\sd \theta_{\text{EH}},\\
    G_{(\Lambda)\mu\nu}&=R_{\mu\nu}-\frac{1}{2}(R-2\Lambda)g_{\mu\nu},\\
    \theta_{\text{EH}}&=2\left(g^{\alpha\mu}g^{\nu\beta}-g^{\mu\nu}g^{\alpha\beta}\right)\nabla_{\beta}\delta g_{\mu\nu}\epsilon_\alpha,\\
    \omega &:=\fd\theta_{\text{EH}}= 2P^{\alpha\beta\gamma\lambda\mu\nu}\epsilon_\alpha \fd g_{\beta\gamma}\nabla_\lambda \fd g_{\mu\nu}\,,
\end{split}\end{equation}
where $\epsilon_\alpha:=\partial_\alpha\sins \epsilon$, and
\begin{equation}\begin{split}\label{eq: omega projector for GR}
    P^{\alpha\beta\gamma\lambda\mu\nu}&:=
    \left(g^{\alpha\nu}g^{\lambda\gamma}g^{\beta\mu}-\frac{1}{2}g^{\alpha\beta}g^{\lambda\gamma}g^{\mu\nu}-\frac{1}{2}g^{\alpha\mu}g^{\lambda\nu}g^{\beta\gamma}+\frac{1}{2}g^{\alpha\lambda}g^{\mu\nu}g^{\beta\gamma}-\frac{1}{2}g^{\alpha\lambda}g^{\nu\gamma}g^{\beta\mu}\right)\,.
\end{split}\end{equation}
Without specifying the form of the matter Lagrangian we can write
\begin{equation}\begin{split}
    \fd L_{\text{M}} &= \frac{1}{2}T^{\mu\nu}\fd g_{\mu\nu}\epsilon+ E_{\phi^a}  \fd\phi^a \epsilon +\sd\theta_{\text{M}},\\
    T_{\mu\nu}&=g_{\mu\nu}\mathcal{L}_{\text{M}} -2\frac{\partial\mathcal{L}_{\text{M}}}{\partial g^{\mu\nu}},\\
    \omega_{\text{M}}&:=\fd\theta_{\text{M}}\,.
\end{split}\end{equation}
All together, the variation of the action becomes:
\begin{equation}\begin{split}
    \fd L&=
    -2E_{g}^{\mu\nu}\delta g_{\mu\nu}\epsilon+E_{\phi^a}\delta\phi^a\epsilon+\extd\left(\theta_{\text{EH}}+\theta_M\right),\\
    E_{g}^{\mu\nu}&:=G_{(\Lambda)}^{\mu\nu}-\frac{1}{4} T^{\mu\nu}.\\
\end{split}\end{equation}
The Noether current $J_\xi$ associated to a diffeomorphism generating vector $\xi$ can be divided into contributions coming from the Einstein-Hilbert piece (plus cosmological constant) and a matter piece:
\begin{equation}\begin{split}
    J_\xi:=\left(\hat{\xi}\cdot\theta_{\text{EH}} -\xi\sins L_{\text{EH}}\right)+ \left(\hat{\xi}\cdot\theta_{\text{M}} -\xi\sins L_{\text{M}}\right).
\end{split}\end{equation}
After some manipulation, the first two terms can be written
\begin{equation}\begin{split}
    \left(\hat{\xi}\cdot\theta_{\text{EH}} -\xi\sins L_{\text{EH}}\right)
    &=  4\epsilon_\alpha \left(\nabla_\beta \nabla^{[\beta}\xi^{\alpha]}+\xi_\beta G_{(\Lambda)}^{\alpha \beta}\right)\\
    &=  \sd q_\xi+ \left(4E_{g}^{\alpha\beta}+T^{\alpha\beta}\right)\xi_\beta\epsilon_\alpha,
\end{split}\end{equation}
with
\begin{equation}\begin{split}\label{eq: gravitational charge contribution}
    q_\xi&:=-2\nabla^{\alpha}\xi^\beta \epsilon_{\alpha\beta}\,.
\end{split}\end{equation}
Here we have used the identity $\nabla_\beta V^{[\beta\alpha]}\epsilon_\beta = -\frac{1}{2}\sd (V^{\alpha\beta}\epsilon_{\alpha\beta})$ for any two-index tensor $V^{\alpha\beta}$, with $\epsilon_{\alpha\beta}:=
    \partial_\beta\sins\partial_\alpha\sins \epsilon$.
We cannot fully decompose the matter contribution to the current $J_\xi$ without further specifying the matter Lagrangian, but we can use
\begin{equation}
\xi\sins L_{\text{M}}
=\mathcal{L}_{\text{M}}g^{\alpha\beta}\xi_\beta\epsilon_\alpha
=\left(T^{\alpha\beta}+2\frac{\partial \mathcal{L}_{\text{M}}}{\partial g_{\alpha\beta}}\right)\xi_\beta\epsilon_\alpha
\end{equation}
to write the full diffeomorphism current as
\begin{equation}\begin{split}\label{eq: general current}
    J_{\xi}
    &=\extd q_\xi + \left(4E^{\alpha\beta}_{g}-2\frac{\partial \mathcal{L}_{\text{M}}}{\partial g_{\alpha\beta}}\right)\xi_\beta\epsilon_\alpha
    +\hat{\xi}\cdot\theta_{\text{M}}\,.
\end{split}\end{equation} 
In the absence of matter fields, it is already apparent from \eqref{eq: general current} that the diffeomorphism current decomposes simply as
\begin{equation}\begin{split}\label{eq: diffeo current vacuum}
    J_\xi^{\text{vac}}&:=\sd Q^{\text{vac}}_\xi+C^{\text{vac}}_\xi\\
    Q^{\text{vac}}_\xi&:=q_\xi,\\
    C_\xi^{\text{vac}}&:=4G^{\alpha\beta}_{(\Lambda)}\xi_\beta\epsilon_\alpha,
\end{split}\end{equation}
with $q_\xi$ given defined as the pure gravity contribution in \eqref{eq: gravitational charge contribution}.
More generally, the decomposition will depend on the nature of the matter fields.

To complete the decomposition into constraint and charge pieces, we must specify the form of matter and consider the last two terms of \eqref{eq: general current}. We here give two examples, with the matter Lagrangian being that of either a single scalar field, or an electromagnetic gauge field.  In the former case, we have
\begin{equation}\begin{split}
L_{\text{M}}&=\mathcal{L}_\phi\epsilon:= \left(-\frac{1}{2}\nabla_\mu \phi \nabla^\mu\phi-V(\phi)\right)\epsilon,\\
\fd L_{\text{M}}&=\left(\nabla_\mu\nabla^\mu\phi-V'(\phi)\right)\fd\phi\epsilon - \sd(\nabla^\mu\phi\epsilon_\mu \fd\phi),\\
&\implies\\
-2\frac{\partial \mathcal{L}_\phi}{\partial g_{\alpha\beta}}\xi_\alpha\epsilon_\beta
+\hat{\xi}\cdot\theta_\phi
&=\nabla^\alpha \phi \nabla^\beta \phi\xi_\alpha\epsilon_\beta
-\epsilon_\beta\nabla^\beta\phi \delta_\xi \phi.
\end{split}\end{equation}
This is seen to vanish identically upon replacing $\delta_\xi\phi = \sL_\xi\phi=\xi^\alpha\nabla_\alpha \phi$.
We conclude that for scalar fields, the full diffeomorphism current is
\begin{equation}\begin{split}\label{eq:resultsScalar}
 J^{\phi}_\xi &= \extd Q^{\phi}_\xi + C^{\phi}_\xi,\\
 Q^{\phi}_\xi &= q_\xi,\\
 C^{\phi}_\xi &= 4 E^{\alpha\beta}_{(g)}\xi_\beta \epsilon_\alpha .
\end{split}\end{equation}
In this case, the charge piece $Q^\phi_\xi$ is unchanged from that of vacuum gravity, while the constraint $C_\xi^\phi$ is modified only by the inclusion of the stress tensor in the gravity equation of motion.

For an EM action, we have
\begin{equation}\begin{split}
L_{\text{M}}&=\mathcal{L}_{\text{EM}}\epsilon:= -\frac{1}{4}F_{\mu\nu}F^{\mu\nu} \epsilon,\\
\fd L_{\text{M}}&=\nabla_\mu F^{\mu\nu}\fd A_\nu \epsilon
-\sd\left(F^{\mu\nu}\fd A_\nu \epsilon_\mu\right),
\end{split}\end{equation}
with $F_{\mu\nu}:=\nabla_\mu A_\nu-\nabla_\mu A_\nu$.
This leads to
\begin{equation}\begin{split}\label{eq: EM field current contribution, app}
-2\frac{\partial \mathcal{L}_{\text{EM}}}{\partial g_{\alpha\beta}}\xi_\alpha\epsilon_\beta
+\hat{\xi}\cdot\theta_{\text{EM}}
&=F^{\alpha\mu}F^{\beta}_{~\mu}\xi_\alpha\epsilon_\beta
-\epsilon_\beta F^{\beta\mu}\delta_\xi A_\mu\\
&=F^{\alpha\mu}F^{\beta}_{~\mu} \xi_\alpha\epsilon_\beta
-\epsilon_\beta F^{\beta\mu}(\xi^\alpha \nabla_\alpha A_\mu + A_\alpha\nabla_\mu \xi^\alpha )\\
&=(\nabla_\mu F^{\beta\mu}A^\alpha)\xi_\alpha\epsilon_\beta
-\frac{1}{2}\extd(F^{\beta\mu}A^\alpha \xi_\alpha \epsilon_{\beta\mu} ).
\end{split}\end{equation}
Here we have used the diffeomorphism action on the gauge field, $\delta_\xi A_\mu = \sL_\xi A_\mu = \xi^\alpha\nabla_\alpha A_\mu +\nabla_\mu \xi^\alpha A_\alpha$. The final equality follows from an integration by parts on the $\nabla_\mu\xi^\alpha$ term, using the definition $F_{\mu\alpha}:=\nabla_\mu A_\alpha-\nabla_\mu A_\alpha$, and employing the identity $\nabla_\alpha V^{[\beta\alpha]}\epsilon_\beta = \frac{1}{2}\extd (V^{\alpha\beta}\epsilon_{\alpha\beta})$ for any two-index tensor $V^{\alpha\beta}$.  Notice that the first term of the final expression vanishes on-shell of the gauge field equation of motion, $\nabla_\mu F^{\mu\nu}=0$.
Having identified the charge and constraint contributions in \eqref{eq: EM field current contribution, app}, we see that for EM fields
\begin{equation}\begin{split}\label{eq:resultsEM}
 j^{\text{EM}}_\xi &= \extd q^{\text{EM}}_\xi + C^{\text{EM}}_\xi,\\
 Q^{\text{EM}}_\xi &=q_\xi  -\frac{1}{2}F^{\alpha\beta}A^\mu\xi_\mu\epsilon_{\alpha\beta},\\
 C^{\text{EM}}_\xi &= \left(4 E^{\alpha\beta}_{(g)}+\nabla_\mu F^{\alpha\mu}A^\beta\right)\xi_\beta \epsilon_\alpha.
\end{split}\end{equation}
Thus, in the presence of gauge fields, both the charge piece $Q^{\text{EM}}_\xi$ and the constraint piece $C_\xi^{\text{EM}}$ include non-trivial extensions to the vacuum gravity expressions.  For general expressions of the constraint in the presence of matter fields of arbitrary spin, see \cite{Seifert:2006kv} for example.

\section{Gauge theory computations}
\label{app: gauge theory examples}

This appendix gathers the explicit calculations of the perturbative constraint densities for gauge theories discussed in Sect.~\ref{sec: gauge theory examples}. As discussed there, we will set all couplings to unity.

\subsection{Yang-Mills theory}
\label{app:YM}
We start from a non-Abelian Yang-Mills Lagrangian form
\begin{equation}\label{eq: YM action}
    L^{(\text{YM})} = -\frac{1}{2} \Tr(F\wedge\star F).\\
\end{equation}
This Lagrangian is completely invariant under the gauge transformation \eqref{eq: infinitesimal gauge action}:
\begin{equation}
    \hat{\lambda}\fins\fd L^{(\text{YM})} = 0,
\end{equation}
so we can take 
\begin{equation}
    \alpha^{(\text{YM})}_{\lambda}=0,
\end{equation}
where $\alpha_X$ was defined for general gauge transformations through equation \eqref{eq: covariant L general}.  The equations of motion and symplectic potential form follow from
\begin{align}
    \delta L^{(\text{YM})} 
    =-\Tr\left(\delta A\wedge \DD\star F\right)&-\sd\Tr\left(\delta A\wedge \star F\right) \nonumber\\
    &\implies\\
    E^{(\text{YM})}:=-\Tr(\fd A\wedge \DD\star F), \quad \theta^{(\text{YM})}&:=-\Tr(\fd A\wedge\star F),\quad \omega^{(\text{YM})}:=\Tr(\delta A\wedge \star \DD \delta A). \nonumber
\end{align}
We can write the gauge current as (referring to Eqs.~\eqref{eq: define J general} and \eqref{eq: decompose J general}) 
\begin{equation}\begin{split}
    J^{(\text{YM})}_{\lambda}
    &:=\hat{\lambda}\fins\theta^{(\text{YM})} 
    = -\Tr(\DD\lambda\wedge\star F)\\
    &=\Tr(\lambda\DD\star F)-\sd\Tr(\lambda\star F)\\
    &\implies\\
    C^{(\text{YM})}_\lambda&:=\Tr(\lambda\DD\star F), \qquad Q^{(\text{YM})}_\lambda:=-\Tr(\lambda\star F).
\end{split}\end{equation}
We likewise need to decompose $\fL_{\hat{\lambda}}\theta^{(\text{YM})}$ (which corresponds to $\fL_{\hat{X}}\theta-\fd\alpha_X$ of Eq.~\eqref{eq: define tilde C, tilde q general} for general gauge transformations) into a term which vanishes on-shell and a spacetime exact piece:\footnote{More explicit details of similar computations are shown in section 7 of \cite{Carrozza:2021gju}, for example.  Note that in that work the gauge transformation rule differs by a sign and the gauge parameter is denoted $\alpha$, so to compare with conventions here one should replace $\alpha\rightarrow-\lambda$.} 
\begin{equation}\begin{split}
    \fL_{\hat{\lambda}}\theta^{(\text{YM})}
    &=\Tr(\delta\lambda ~\DD\star F)-\sd\Tr(\delta\lambda\star F)\\
    &\implies\\
    \mathcal{C}^{(\text{YM})}_{\lambda}
    &:=\Tr(\delta\lambda~\DD\star F),\qquad
    \mathcal{Q}^{(\text{YM})}_{\lambda}
    :=-\Tr(\delta\lambda\star F),
\end{split}\end{equation}
where for generality we have allowed for field-dependent gauge parameters $\lambda$. We can now write the boundary $(d-2,1)$-form defined in \eqref{eq: boundary term general} for Yang-Mills theory as
\begin{equation}\label{eq: boundary piece, YM}
    B^{(\text{YM})}_{\lambda}:=\mathcal{Q}^{(\text{YM})}_{\lambda}-\fd Q^{(\text{YM})}_{\lambda}
    =\Tr(\lambda~\fd\star F)\,.
\end{equation}
One can check that the variation of the constraint density respects the decomposition of equation \eqref{eq: delta C general 2}, giving
\begin{equation}\begin{split}\label{eq: delta C YM}
    \delta C^{(\text{YM})}_{\lambda} 
    &=-\hat{\lambda}\cdot \omega^{(\text{YM})} + \mathcal{C}^{(\text{YM})}_{\lambda}+\sd B^{(\text{YM})}_\lambda\\
    &=-\hat{\lambda}\cdot \omega^{(\text{YM})} + \Tr(\delta\lambda ~\DD\star F)+\sd\Tr(\lambda \fd \star F)\,.
\end{split}\end{equation}
One could employ an explicit form of $\omega^{(\text{YM})}$ to re-express the right-hand side and write
\begin{equation}\label{eq: delta C YM alternate expression}
    \delta C_{\lambda}^{\text{(YM)}}=\Tr\left((\delta\lambda) D_A\star F+\lambda\delta D_A\star F\right).
\end{equation}
However, the decomposition \eqref{eq: delta C YM} is advantageous for our purposes because it explicitly separates terms which vanish on background solutions ($\Tr(\delta\lambda ~\DD \star F)$), terms which vanish when the fields satisfy a symmetry ($-\hat{\lambda}\fins \omega^{\text{(YM)}}$), and a boundary term which remains in both circumstances ($\extd \Tr(\lambda \fd \star F)$).

Let us now perform the perturbative analysis by acting with the Lie derivative \eqref{eq:fieldExpansion} along $\hat{V}$ \eqref{eq: define V}. For the first-order constraint density it is fairly straightforward given expression \eqref{eq: delta C YM alternate expression} as 
\begin{align}
    \delta C_\lambda^{(\text{YM)}} &= \Tr(\delta \lambda \DD \star F + \lambda \DD \star \DD \delta A + \lambda \comm{\delta A}{\star F}) \nonumber \\
    &= \Tr(\delta \lambda \DD \star F - \DD \lambda \wedge \star \DD \delta A + \lambda \comm{\delta A}{\star F}) + \dd \Tr(\lambda \star \DD \delta A),
\end{align}
where we made use of $\delta \DD \eta = \DD \delta \eta + \comm{\delta A}{\eta}$ for an arbitrary form $\eta$, the relation $\delta \DD F = \DD \delta A$, and that the Hodge star $\star$ commutes with $\delta$ since the metric is taken to be a background field. The first-order constraint density can then be computed from this expression as 
\begin{align}
        \label{eq:YMfirstConstraintCalc}
        C_\lambda^{(\text{YM},1)}
        &= \Tr(-\DD \lambda \wedge \star \DD \dv{A}{\eps} + \dv{\lambda}{\eps} \star F + \lambda \comm{\dv{A}{\eps}}{\star F} ) \eval_{\eps = 0} + \dd \Tr(\lambda \star \DD \dv{A}{\eps}) \eval_{\eps = 0}
        \nonumber\\
        &= \Tr(-\DD^{(0)} \lambda^{(0)} \wedge \star \DD^{(0)} A^{(1)} + \lambda^{(1)}\DD^{(0)} \star F^{(0)} + A^{(1)} \wedge \comm{\star F^{(0)}}{\lambda^{(0)}} )\nonumber \\ 
        &\hspace{10pt} + \dd \Tr(\lambda^{(0)} \star \DD^{(0)} A^{(1)}),
\end{align}
where we also used the following identity
\begin{equation}
    \Tr(\lambda^{(0)} \comm{A^{(1)}}{\star F^{(0)}}) = \Tr(A^{(1)} \wedge \comm{\star F^{(0)}}{\lambda^{(0)}}),
    \label{eq:traceSwitch}
\end{equation}
which follows straightforwardly from the general statement that Lie algebra-valued forms behave as ordinary forms within the trace. When the background field is left invariant by the gauge transformation, i.e.~$\DD^{(0)} \lambda_s^{(0)} = 0$, and the background equation of motion is satisfied, i.e.~$\DD^{(0)} \star F^{(0)} = 0$, or the gauge parameter is field independent $(\lambda_s=\lambda_s^{(0)})$, then we are left with the result quoted in the main body \eqref{eq:YMConstraintFirst} which is a pure boundary term
\begin{equation}
    C_{\lambda_s}^{(\text{YM},1)} = \dd \Tr(\lambda_s \star \DD^{(0)} A^{(1)}).
\end{equation}
To realise this, note that the third term vanishes because $\comm*{\star F^{(0)}}{\lambda}$ does. It is the gauge transformation of $\star F^{(0)}$ which is zero, since we assumed it leaves $A^{(0)}$ invariant as well.

For the second-order constraint density, we act with another $\delta$ on the first line of \eqref{eq:YMfirstConstraintCalc}, use the same manipulations as before, and then insert the vector $\hat{V}$, so 
\begin{align}
        &C_\lambda^{(\text{YM},2)}
        = -\Tr(\left(\DD \dv{\lambda}{\eps} + \comm{\dv{A}{\eps}}{\lambda} \right) \wedge \star \DD \dv{A}{\eps} + \DD \lambda \wedge \star \left(\DD \dv[2]{A}{\eps} + \comm{\dv{A}{\eps}}{\dv{A}{\eps}} \right) ) \eval_{\eps = 0}
        \nonumber \\
        &\hspace{10pt} + \Tr(\dv[2]{\lambda}{\eps}\DD \star F + \dv{\lambda}{\eps} \left(\DD \star \DD \dv{A}{\eps} + \comm{\dv{A}{\eps}}{\star F} \right)) \eval_{\eps = 0}
        \nonumber \\
        &\hspace{10pt} +\Tr( \dv[2]{A}{\eps} \wedge \comm{\star F}{\lambda} + \dv{A}{\eps} \wedge \comm{\star \DD \dv{A}{\eps}}{\lambda} + \dv{A}{\eps} \wedge \comm{\star F}{\dv{\lambda}{\eps}} ) \eval_{\eps = 0}
        \nonumber \\
        &\hspace{10pt} + \dd \Tr(\dv{\lambda}{\eps} \star \DD \dv{A}{\eps}+ \lambda\star \left(\DD \dv[2]{A}{\eps} + \comm{\dv{A}{\eps}}{\dv{A}{\eps}} \right)) \eval_{\eps = 0}
        \nonumber \\
        &= -\Tr(\left(\DD^{(0)} \lambda^{(1)} + \comm{A^{(1)}}{\lambda^{(0)}} \right) \wedge \star \DD^{(0)} A^{(1)} 
        \DD^{(0)} \lambda^{(0)} \wedge \star \left(\DD^{(0)} A^{(2)} + \comm{A^{(1)}}{A^{(1)}} \right) ) \nonumber
        \nonumber \\
        &\hspace{10pt} + \Tr(\lambda^{(2)}\DD^{(0)} \star F^{(0)} + \lambda^{(1)} \left(\DD^{(0)} \star \DD^{(0)} A^{(1)} + \comm{A^{(1)}}{\star F^{(0)}} \right)) 
        \nonumber \\
        &\hspace{10pt} +\Tr( A^{(2)} \wedge \comm{\star F^{(0)}}{\lambda^{(0)}} + A^{(1)} \wedge \comm{\star \DD^{(0)} A^{(1)}}{\lambda^{(0)}} + A^{(1)} \wedge \comm{\star F^{(0)}}{\lambda^{(1)}} ) 
        \nonumber \\
        &\hspace{10pt} + \dd \Tr(\lambda^{(1)} \star \DD^{(0)} A^{(1)} + \lambda^{(0)} \star\left(\DD^{(0)} A^{(2)} + \comm{A^{(1)}}{A^{(1)}} \right)), 
\end{align}
Under the same assumptions as before (including field-independent $\lambda_s=\lambda_s^{(0)}$), this reduces to \eqref{eq:YMConstraintSecond}
\begin{equation}
\begin{split}
    C_{\lambda_s}^{(\text{YM},2)} 
    &= \Tr(-\comm{A^{(1)}}{\lambda_s}  \wedge \star \DD^{(0)} A^{(1)} + A^{(1)} \wedge \comm{\star \DD^{(0)} A^{(1)}}{\lambda_s} ) 
    \\
    &\hspace{10pt} + \dd \Tr( \lambda_s\star \left(\DD^{(0)} A^{(2)} + \comm{A^{(1)}}{A^{(1)}} \right)) \\
    &= 2\Tr(A^{(1)} \wedge \comm{\star \DD^{(0)} A^{(1)}}{\lambda_s} ) 
    + \dd \Tr( \lambda_s \star \left(\DD^{(0)} A^{(2)} + \comm{A^{(1)}}{A^{(1)}} \right)),
\end{split}
\end{equation}
where for the first two terms we made use of a similar identity as \eqref{eq:traceSwitch}.
The same results can be confirmed by directly using Eqs.~\eqref{eq: first order constraint, general} and \eqref{eq: second order constraint, general} in terms of $\mathcal{C}_\lambda^{(\text{YM})}$,  $\omega^{(\text{YM})}$, and $B_\lambda^{(\text{YM})}$ computed earlier in this appendix.

\subsection{Scalar electrodynamics}
\label{app:sED}

Let us derive the results from Sect.~\ref{ssec_QED} where we look at scalar electrodynamics (sED) on a fixed background with Lagrangian form
\begin{equation}
    L^{(\text{sED})} = -\frac{1}{2} F \wedge \star F - ((\DD \phi)^* \wedge \star \DD \phi - m^2 \phi^* \phi \eps), \quad \DD = \dd + iA.
\end{equation}
Variation of the Lagrangian form leads to 
\begin{align}
    \delta L^{(\text{sED})} =~&- \delta A \wedge \dd \star F - \dd(\delta A \wedge \star F) + \delta A \wedge \star j \nonumber \\
    &-  (\DD \delta \phi)^* \wedge \star \DD \phi - \DD \delta \phi \wedge \star (\DD \phi)^*  + m^2 (\delta \phi^* \phi + \phi^* \delta \phi) \eps, 
\end{align}
with the covariant definition of the $U(1)$ current
\begin{equation}
    \star j = \frac{1}{\sqrt{-g}} \fdv{S_\text{matter}}{A} = i (\phi^* \star \DD \phi - (\star \DD \phi)^* \phi).
\end{equation}
To massage it into a form from which we can read off the equations of motion and the symplectic prepotential, let us focus on the $\delta \phi$ part first and use the Leibniz rule on the exterior derivative $\dd$, then
\begin{equation}
    -\DD \delta \phi \wedge \star (\DD \phi)^* + m^2  \phi^* \delta\phi \eps 
    = -\dd(\delta \phi \wedge \star (\DD \phi)^*) + (\DD^* \star (\DD \phi)^* + m^2\phi^* \eps) \delta \phi. 
\end{equation}
A similar result holds for the $\delta \phi^*$ part such that we can rewrite $\delta L^{(\text{sED})}$ as 
\begin{equation}
    \begin{split}
        \delta L^{(\text{sED})} = &-\delta A \wedge (\dd \star F - \star j) - \dd(\delta A \wedge \star F) \\
    &+ (\DD \star \DD \phi + m^2 \phi \eps) \delta\phi^* + ((\DD \star \DD \phi)^* + m^2 \phi^* \eps) \delta \phi \\
    &- \dd(\delta \phi \wedge \star (\DD \phi)^* + \delta \phi^* \wedge \star \DD \phi).
    \end{split}
\end{equation}
We can thus read off the equations of motion
\begin{equation}
    \dd \star F = \star j, \quad (\DD \star \DD + m^2 \eps) \phi = 0,
\end{equation}
and the presympletic potential and current 
\begin{equation}
    \begin{split}
    \theta^{(\text{sED})} &= - \delta A \wedge \star F - \delta \phi \wedge \star (\DD \phi)^* - \delta \phi^* \wedge \star \DD \phi \\ 
    &\implies\\ 
    \omega^{(\text{sED})} &= \delta A \wedge \delta \star F  + \delta \phi \wedge \star \delta (\DD \phi)^* + \delta \phi^* \wedge \star \delta \DD \phi.
    \end{split}
\end{equation}

To find the associated Noether current \eqref{eq: define J general} we use the infinitesimal gauge transformation
\begin{equation}
    \hat{\lambda}\fins \delta \phi = - i\lambda \phi, \quad\hat{\lambda}\fins\delta A = \dd \lambda,
\end{equation}
such that
\begin{equation}
    \hat{\lambda} \cdot \theta^{(\text{sED})} = - \dd (\lambda \star F) +  \lambda (\dd \star F -  \star j).
\end{equation}
We also require
\begin{align}
    \hat{\lambda} \cdot \delta L^{(\text{sED})} = i \lambda \phi^* \DD \star \DD \phi - i \lambda \phi(\DD \star \DD)^*  \phi^*  - \lambda \dd \star j,
\end{align}
in which the last term can be written as 
\begin{align}
    d \star j  
    = i (\phi^* \DD \star \DD \phi - (\DD \star \DD \phi)^* \phi),
\end{align}
This then leads to 
\begin{equation}
    \hat{\lambda} \cdot \delta L^{(\text{sED})} = 0.
\end{equation}
Therefore, the Noether current is simply 
\begin{equation}
    J^{(\text{sED})}_\lambda =  \lambda (\dd \star F - \star j) - \dd (\lambda \star F),
\end{equation}
from which we read off
\begin{equation}
    C^{(\text{sED})}_\lambda = \lambda (\dd \star F - \star j), \qquad Q^{(\text{sED})}_\lambda = - \lambda \star F.
\end{equation}

\subsection{Non-Abelian Chern-Simons theory}
\label{app:CS}

We start with the Lagrangian form for 3d non-Abelian Chern--Simons theory
\begin{equation}\label{eq: CS lagrangian}
    L^{(\text{CS})} = \frac{1}{2}\Tr(A \wedge \dd{A} + \frac{2}{3} A \wedge A \wedge A),
\end{equation}
Under an infinitesimal gauge transformation \eqref{eq: infinitesimal gauge action}, this Lagrangian changes by a boundary term, which we can write as
\begin{equation}\begin{split}
    \hat{\lambda}\fins\fd L^{(\text{CS})} &= \frac{1}{2}\sd\Tr(A\wedge \sd \lambda).\\
\end{split}\end{equation}
We can then take
\begin{equation}\begin{split}
    \alpha^{(\text{CS})}_\lambda&:=\frac{1}{2}\Tr(A\wedge\sd\lambda),
\end{split}\end{equation}
where $\alpha_{X}$ was defined for general gauge transformations in \eqref{eq: covariant L general}. 
The equations of motion and symplectic potential form for this Lagrangian follow from
\begin{align}
    \delta L^{(\text{CS})} 
    &=\Tr(\fd A\wedge F) +\frac{1}{2}\sd\Tr(\fd A\wedge A) \nonumber\\
    &\implies\\
    E^{(\text{CS})}:=\Tr(\fd A\wedge F), \qquad \theta^{(\text{CS})}&:=\frac{1}{2}\Tr(\fd A\wedge A), \qquad
    \omega^{(CS)}:=-\frac{1}{2}\Tr(\fd A\wedge \fd A). \nonumber
\end{align}
Referring to Eqs.~\eqref{eq: define J general} and \eqref{eq: decompose J general}, we write the gauge current and its decomposition as 
\begin{equation}\begin{split}
    J^{(\text{CS})}_{\lambda}&:=\hat{\lambda}_{\lambda}\fins\theta^{(\text{CS})} -\alpha^{(\text{CS})}_\lambda\\
    &=-\Tr(\lambda F)+\sd\Tr(\lambda A)\\
    &\implies\\
    C^{(\text{CS})}_\lambda&:=-\Tr(\lambda F), \qquad Q^{(\text{CS})}_\lambda:=\Tr(\lambda A).
\end{split}\end{equation}
We next seek the analogous decomposition of the terms $\fL_{\hat{X}}\theta-\fd\alpha_{\hat{X}}$ (referring to equation \eqref{eq: define tilde C, tilde q general}), which leads to 
\begin{equation}\begin{split}
    \fL_{\hat{\lambda}}\theta^{(\text{CS})}-\delta\alpha^{(\text{CS})}_{\hat{\lambda}}
    &=-\Tr(\fd\lambda~ F)+\sd\Tr(\fd\lambda~ A)\\
    &\implies\\
    \mathcal{C}^{(\text{CS})}_{\lambda}&:=-\Tr(\delta\lambda~ F),
    \qquad
    \mathcal{Q}^{(\text{CS})}_{\lambda}:=\Tr(\delta\lambda~ A).
\end{split}\end{equation}
Again, for generality we have allowed the gauge parameters $\lambda$ to be field dependent.  We can now write the boundary piece \eqref{eq: boundary term general} for non-Abelian Chern-Simons as
\begin{equation}\label{eq: boundary term, CS}
    B^{(\text{CS})}_\lambda:=\mathcal{Q}^{(\text{CS})}_\lambda-\fd Q^{(\text{CS})}_\lambda
    =-\Tr(\lambda~ \fd A).
\end{equation}
One can confirm that the variation of the constraint decomposes according to equation \eqref{eq: delta C general 2} as
\begin{equation}\begin{split}\label{eq: delta C CS}
    \delta C^{(\text{CS})}_{\lambda }
    &=-\hat{\lambda}\cdot \omega^{(\text{CS})} + \mathcal{C}^{(\text{CS})}_{\lambda}+\extd B^{(\text{CS})}_\lambda\\
    &=-\hat{\lambda}\cdot \omega^{(\text{CS})} - \Tr(\delta\lambda~ F)-\sd\Tr(\lambda~ \fd A).
\end{split}\end{equation}

Let us now perform the perturbative analysis similar to the Yang--Mills case. We will start from the form $\eqref{eq: delta C CS}$ with presymplectic current \eqref{eq:CSpresymplcurrent}, hence 
\begin{equation}
    \delta C^{(\text{CS})}_{\lambda} 
    =  \Tr(\DD \lambda \wedge \delta A - \delta\lambda F)-\sd\Tr(\lambda \fd A).
\end{equation}
From this expression follows 
\begin{equation}
    \begin{split}
        C_\lambda^{(\text{CS},1)} &=  \Tr(\DD \lambda \wedge \dv{A}{\eps} - \dv{\lambda}{\eps} F)  \eval_{\eps = 0} -  \dd \Tr(\lambda \dv{A}{\eps}) \eval_{\eps = 0}
        \\
        &=  \Tr(\DD^{(0)} \lambda^{(0)} \wedge A^{(1)} - \lambda^{(1)} F^{(0)}) -  \dd \Tr(\lambda^{(0)} A^{(1)}).
    \end{split}
\end{equation}
With the assumptions of background invariance $\DD^{(0)} \lambda_s^{(0)} = 0$, the background being a solution to $F^{(0)} = 0$, and field-independence of $\lambda_s$, we arrive at the first-order constraint density quoted in the main body \eqref{eq:CSconstraint1}
\begin{equation}
    C_{\lambda_s}^{(\text{CS},1)} = -  \dd \Tr(\lambda_s A^{(1)}).
\end{equation}
Then, for the second-order constraint density we can compute
\begin{equation}
    \begin{split}
        C_\lambda^{(\text{CS},2)} &=  \Tr( \left(\DD \dv{\lambda}{\eps} + \comm{\dv{A}{\eps}}{\lambda} \right) \wedge \dv{A}{\eps} + \DD \lambda \wedge \dv[2]{A}{\eps}) \eval_{\eps = 0}
        \\
        &\hspace{10pt} -  \Tr( \dv[2]{\lambda}{\eps} F +\dv{\lambda}{\eps} \DD \dv{A}{\eps}) \eval_{\eps = 0}
        \\
        &\hspace{10pt} -  \dd \Tr(\dv{\lambda}{\eps} \dv{A}{\eps} + \lambda \dv[2]{A}{\eps}) \eval_{\eps = 0}
        \\&=  \Tr( \left(\DD^{(0)} \lambda^{(1)} + \comm{A^{(1)}}{\lambda^{(0)}} \right) \wedge A^{(1)} + \DD^{(0)} \lambda^{(0)} \wedge A^{(2)})
        \\&\hspace{10pt} -  \Tr( \lambda^{(2)} F^{(0)}  + \lambda^{(1)} \DD^{(0)} A^{(1)})
        \\&\hspace{10pt} -  \dd \Tr(\lambda^{(1)} A^{(1)} + \lambda^{(0)} A^{(2)}).
    \end{split}
\end{equation}
Finally, under the same background symmetry assumptions we arrive at \eqref{eq:CSconstraint1}
\begin{equation}
    C_{\lambda_s}^{(\text{CS},2)} =  \Tr( \comm{A^{(1)}}{\lambda_s} \wedge A^{(1)})
    -  \dd \Tr(\lambda_s A^{(2)}).
\end{equation}

\section{Perturbative constraints with explicit parameter dependence}
\label{App: perturbative constraints with explicit dependence}
The formalism outlined in Sect.~\ref{subsec: perturbative constraints} for establishing perturbative constraints assumes that the non-perturbative constraints have no \textit{explicit} dependence on the perturbative parameter.
We can also consider the case that the Lagrangian, and therefore constraints, depend explicitly on the perturbative parameter $\varepsilon$ (as in the case of gravity when the matter Lagrangian and gravitational Lagrangian differ by an explicit power of $\kappa^2$). To establish a perturbative expansion of the constraint, we assume the Lagrangian has been rescaled by a multiple of $\varepsilon$ such that the $\varepsilon\rightarrow 0$ limit gives a finite result. 
We can then utilise Eq.~\eqref{eq: delta C general 2} to write the analogues \eqref{eq: first order constraint, general} and \eqref{eq: second order constraint, general}.  
The background ``on-shell" condition is now
$E[\Phi^{(0)},\epsilon=0;\delta\Phi]=0$, which also implies $\mathcal{C}_X[\Phi^{(0)},\varepsilon=0;\delta\Phi]=0$. Note that the $\epsilon=0$ argument is important because the order at which various field equations should be imposed can now differ based on the explicit $\epsilon$ dependence.  For example in the gravity case, the $g^{(0)}$ equation of motion enters at a lower order than the $\phi^{(0)}$ equation of motion for some matter scalar $\Phi$, because the latter only enters in a matter Lagrangian which is offset by $\kappa^2$ from the gravity Lagrangian.

Working on shell of $\Phi^{(0)}$,
\begin{align}\label{eq: first order constraint with explicit parameter, general}
     &C_{X}^{(1)}:=\left(\left(\fL_{\hat{V}}+\frac{\partial}{\partial\varepsilon}\right)C_{X}[\Phi,\varepsilon]\right)\bigg|_{\varepsilon=0} \nonumber\\
     &= \left(\mathcal{C}_X\left[\Phi,\varepsilon;\frac{\sd\Phi}{\sd\varepsilon}\right]-\omega\left[\Phi,\varepsilon;\delta_X \Phi,\frac{\extd \Phi}{\extd \varepsilon}\right]+ \sd B_{X}\left[\Phi,\varepsilon; \frac{\extd \Phi}{\extd \varepsilon}\right]
     +\frac{\partial}{\partial\varepsilon}C_X[\Phi,\epsilon]\right)\bigg|_{\varepsilon=0} \nonumber\\
     &= \mathcal{C}_X\left[\Phi^{(0)},\varepsilon=0;\Phi^{(1)}\right]
     -\omega\left[\Phi^{(0)},\varepsilon=0;\delta_X\Phi^{(0)}, \Phi^{(1)}\right]+ \sd B_{X}\left[\Phi^{(0)},\varepsilon=0; \Phi^{(1)}\right] \nonumber \\
     &\hspace{10pt} +\left(\frac{\partial}{\partial\varepsilon}C_X[\Phi^{(0)},\epsilon]\right)\bigg|_{\varepsilon=0}\,,
\end{align}
and
\begin{align}\label{eq: second order constraint with explicit parameter, general}
     &C_{X}^{(2)} :=\left(\left(\fL_{\hat{V}}+\frac{\partial}{\partial\varepsilon}\right)^2 C_{X}[\Phi,\varepsilon]\right)\bigg|_{\varepsilon=0}\\
     &= \left(2\frac{\partial}{\partial\varepsilon}\left(\mathcal{C}_X\left[\Phi,\varepsilon;\frac{\sd\Phi}{\sd\varepsilon}\right]-\omega\left[\Phi,\varepsilon;\delta_X \Phi,\frac{\extd \Phi}{\extd \varepsilon}\right]+ \sd B_{X}\left[\Phi,\varepsilon; \frac{\extd \Phi}{\extd \varepsilon}\right]\right)
     +\frac{\partial^2}{\partial\varepsilon^2}C_X[\Phi,\epsilon]\right)\bigg|_{\varepsilon=0} \nonumber \\
     &\quad+\left(\frac{\sd}{\sd\varepsilon}\left(\mathcal{C}_X\left[\Phi,\varepsilon=0;\frac{\sd\Phi}{\sd\varepsilon}\right]-\omega\left[\Phi,\varepsilon=0;\delta_X \Phi,\frac{\extd \Phi}{\extd \varepsilon}\right]+ \sd B_{X}\left[\Phi,\varepsilon=0; \frac{\extd \Phi}{\extd \varepsilon}\right]\right)\right)\bigg|_{\varepsilon=0}
     \nonumber \\
     &= \left(2\frac{\partial}{\partial\varepsilon}\left(\mathcal{C}_X\left[\Phi^{(0)},\varepsilon;\Phi^{(1)}\right]-\omega\left[\Phi^{(0)},\varepsilon;\delta_X \Phi^{(0)},\Phi^{(1)}\right]+ \sd B_{X}\left[\Phi^{(0)},\varepsilon; \Phi^{(1)}\right]\right)
     \right. \nonumber \\
     &\quad +\left.\frac{\partial^2}{\partial\varepsilon^2}C_X[\Phi^{(0)},\epsilon]\right)\bigg|_{\varepsilon=0} \nonumber \\
     &\quad+\left(\frac{\sd}{\sd\varepsilon}\left(\mathcal{C}_X\left[\Phi,\varepsilon=0;\Phi^{(1)}\right]-\omega\left[\Phi,\varepsilon=0;\delta_X \Phi^{(0)},\Phi^{(1)}\right]+ \sd B_{X}\left[\Phi,\varepsilon=0; \Phi^{(1)}\right]\right)\right)\bigg|_{\varepsilon=0}
     \nonumber \\
     &\quad+\left(
     -\omega\left[\Phi^{(0)},\varepsilon=0;\delta_X \Phi^{(1)},\Phi^{(1)}\right]
     -\omega\left[\Phi^{(0)},\varepsilon=0;\delta_X \Phi^{(0)},\Phi^{(2)}\right] \right. \nonumber \\
     &\quad \left. + \sd B_{X}\left[\Phi^{(0)},\varepsilon=0; \Phi^{(2)}\right]\right)\,. \nonumber
\end{align}
These expressions are rather complicated, but they simplify substantially if the explicit dependence on $\varepsilon$ is at least quadratic (as in the case of the Einstein-Hilbert action coupled some matter Lagrangian differing by an explicit overall factor of $\kappa^2$):
\begin{equation}\begin{split}\label{eq: first order constraint, quadratic parameter, general}
     C_{X}^{(1)}&= -\omega\left[\Phi^{(0)},\varepsilon=0;\delta_X\Phi^{(0)}, \Phi^{(1)}\right]+ \sd B_{X}\left[\Phi^{(0)},\varepsilon=0; \Phi^{(1)}\right]\,,
\end{split}\end{equation}
and
\begin{align}\label{eq: second order constraint, quadratic parameter, general}
     &C_{X}^{(2)} =
     \left(\frac{\partial^2}{\partial\varepsilon^2}C_X[\Phi^{(0)},\epsilon]\right)\bigg|_{\varepsilon=0} \\
     &\quad +\left(\frac{\sd}{\sd\varepsilon}\left(\mathcal{C}_X\left[\Phi,\varepsilon=0;\Phi^{(1)}\right]-\omega\left[\Phi,\varepsilon=0;\delta_X \Phi^{(0)},\Phi^{(1)}\right]+ \sd B_{X}\left[\Phi,\varepsilon=0; \Phi^{(1)}\right]\right)\right)\bigg|_{\varepsilon=0}
     \nonumber \\
     &\quad+\left(
     -\omega\left[\Phi^{(0)},\varepsilon=0;\delta_X \Phi^{(1)},\Phi^{(1)}\right]
     -\omega\left[\Phi^{(0)},\varepsilon=0;\delta_X \Phi^{(0)},\Phi^{(2)}\right] \right. \nonumber \\
     &\quad + \left. \sd B_{X}\left[\Phi^{(0)},\varepsilon=0; \Phi^{(2)}\right]\right)\,. \nonumber
\end{align}
We see in that in such cases, when there is a background symmetry $\fd_{X_s}\Phi^{(0)}=0$, the first-order constraint density is again an exact form, and in the second-order constraint, the second-order fields $\Phi^{(2)}$ enter in an identical exact form:
\begin{equation}\begin{split}\label{eq: first order constraint, quadratic parameter with sym, general}
     C_{X_s}^{(1)}&= \sd B_{X_s}\left[\Phi^{(0)},\varepsilon=0; \Phi^{(1)}\right]\,,
\end{split}\end{equation}
and
\begin{align}\label{eq: second order constraint, quadratic parameter with sym, general}
     &C_{X_s}^{(2)}=
     \left(\frac{\partial^2}{\partial\varepsilon^2}C_{X_s}[\Phi^{(0)},\epsilon]\right)\bigg|_{\varepsilon=0}
     +\left(\frac{\sd}{\sd\varepsilon}\left(\mathcal{C}_{X_s}\left[\Phi,\varepsilon=0;\Phi^{(1)}\right]+ \sd B_{X_s}\left[\Phi,\varepsilon=0; \Phi^{(1)}\right]\right)\right)\bigg|_{\varepsilon=0}
     \nonumber\\
     &\qquad+\left(
     -\omega\left[\Phi^{(0)},\varepsilon=0;\delta_{X_s} \Phi^{(1)},\Phi^{(1)}\right]+ \sd B_{X_s}\left[\Phi^{(0)},\varepsilon=0; \Phi^{(2)}\right]\right)\,.
\end{align}

\subsection{Gravitational case}\label{app_lalala}

Suppose we now want to find perturbative solutions around some matter-free background as in Sect.~\ref{sec:gravitonsandmatter}, and treating $\kappa=\sqrt{32\pi G_N}$ as a formal parameter (taking the place of $\varepsilon$ in Sect.~\ref{subsec: perturbative constraints}).
Retaining the notation that the background configuration is $\Phi^{(0)}:=\Phi|_{\kappa=0}$, it is useful to rescale the constraint and all associated quantities in \eqref{eq: Hamilton's equation} by $\kappa^2$, so that the leading-order gravitational Lagrangian density is finite in the $\kappa\rightarrow 0$ limit. The matter Lagrangian then comes with an explicit power of $\kappa^2$, so it will not contribute to the constraints until second order. The first-order constraint density (for an on-shell background configuration) is given by
\begin{equation}\begin{split}
    C^{(1)}_\xi:=\left[\left(V\fins\fd+\frac{\partial}{\partial\kappa}\right)C_\xi\right]\bigg|_{\kappa=0}
     = -\omega\left[\Phi^{(0)},\kappa=0;\sL_\xi\Phi^{(0)}, \Phi^{(1)}\right]+ \sd B_{\xi}\left[\Phi^{(0)},\kappa=0; \Phi^{(1)}\right]
\end{split}\end{equation}
while the second-order constraint density (for an on-shell background \textit{and} first order configuration) is
\begin{align}\label{eq: second order constraint, diffeo app}
     C_\xi^{(2)}
      &=\left[\left(V\fins\fd+\frac{\partial}{\partial\kappa}\right)^2C_\xi\right]\bigg|_{\kappa=0}
      =\left[\hat{V}\fins\fd~ \hat{V}\fins\fd C_\xi+\frac{\partial^2 C_\xi}{\partial\kappa^2}\right]\bigg|_{\kappa=0}\\
      &=
      -\omega\left[\Phi^{(0)},\kappa=0;\sL_\xi\Phi^{(1)},\Phi^{(1)}\right] \nonumber \\
      &\quad +\left(\frac{\extd}{\extd\kappa}\left(
      - \omega\left[\Phi,\kappa=0; \sL_\xi\Phi^{(0)},\Phi^{(1)}\right]
      +  \sd B_\xi\left[\Phi,\kappa=0;\Phi^{(1)}\right]
      \right)  \right) \bigg|_{\kappa=0} 
      \nonumber \\
      &\quad
      -\omega\left[\Phi^{(0)},\kappa=0;\sL_\xi\Phi^{(0)},\Phi^{(2)}\right]
      +\sd B_\xi\left[\Phi^{(0)},\kappa=0;\Phi^{(2)}\right]+\frac{\partial^2}{\partial\kappa^2}C_\xi[\Phi^{(0)}]\bigg|_{\kappa=0}\,. \nonumber 
\end{align}
In both constraints we have used the fact that the explicit $\kappa$ dependence is quadratic.  For all but the very last term of the second constraint, setting $\kappa=0$ eliminates the contribution from the matter Lagrangian.  This has the implication that these terms depend only on the metric (so that the $\Phi^{(n)}$ in those terms can be replaced with just the metric degrees of freedom $g^{(n)}$). For any background metric with a Killing symmetry $\xi_s$, we then have
\begin{equation}\begin{split}\label{eq: first order constraint, diffeo with sym app}
     C_{\xi_s}^{(1)}
     &= \sd B_{\xi_s}\left[\Phi^{(0)},\kappa=0; \Phi^{(1)}\right],
\end{split}\end{equation}
and
\begin{equation}\begin{split}\label{eq: second order constraint, diffeo with sym app}
     C_{\xi_s}^{(2)}
      =&-\omega\left[\Phi^{(0)},\kappa=0;\sL_{\xi_s}\Phi^{(1)},\Phi^{(1)}\right]
      +\left(\frac{\extd}{\extd\kappa}\sd B_{\xi_s}\left[\Phi,\kappa=0;\Phi^{(1)}\right]
      \right)\bigg|_{\kappa=0}\\
      &~
      +\sd B_{\xi_s}\left[\Phi^{(0)},\kappa=0;\Phi^{(2)}\right]
      +\frac{\partial^2}{\partial\kappa^2}C_\xi[\Phi^{(0)},\kappa]\bigg|_{\kappa=0}\,.
\end{split}\end{equation}

Let us now show how to write the $\omega$ term in~\eqref{eq: second order constraint, diffeo with sym app} in terms of a stress tensor for gravitons and matter, in the case of general relativity. Note that setting $\kappa=0$ in $\omega$ leaves just the Einstein-Hilbert contribution. For the (rescaled by $\kappa^2$) Einstein-Hilbert action we have
\begin{equation}\begin{split}
    \fd L_{\text{EH}} = -2 G^{\mu\nu}\fd g_{\mu\nu}\epsilon+\sd \theta_{\text{EH}}\\
\end{split}\end{equation}
and for the corresponding contribution to the current we have
\begin{equation}\begin{split}
    \hat{\xi_s}\fins\theta_{\text{EH}}-\xi\sins L_{\text{EH}}
    =\sd q_\xi +4\xi_\beta \epsilon_\alpha G^{\alpha\beta}
\end{split}\end{equation}
where $q_\xi$ is the standard gravitational charge aspect (multiplied by $\kappa^2$). This allows us to write
\begin{equation}
    -\hat{\xi}\fins\omega_{\text{EH}}
    =\xi\sins \left(-2G^{\mu\nu}\fd g_{\mu\nu}\epsilon\right)
    -\sd \left(\xi\sins\theta_{\text{EH}}-\fd q_\xi\right)
    +4\fd\left(\xi_\beta\epsilon_\alpha G^{\alpha\beta}\right),
\end{equation}
which then gives
\begin{equation}\begin{split}
    -\hat{V}\fins\hat{\xi}\fins\omega_{\text{EH}}
    &=-\omega_{\text{EH}}\left[g;\sL_\xi g, \frac{\sd g}{\sd\kappa}\right]\\
    &=-2G^{\mu\nu} \frac{\sd g_{\mu\nu}}{\sd\kappa}\xi^\alpha\epsilon_\alpha
    -\sd B_{\xi,\text{EH}}\left[g;\frac{\sd g}{\sd\kappa}\right]
    +4\frac{\sd}{\sd\kappa}\left(\xi_\beta\epsilon_\alpha G^{\alpha\beta}\right),
\end{split}\end{equation}
where $B_{\xi\text{EH}}:=\xi\sins\theta_{\text{EH}}-\fd q_\xi$.  Acting again with $\hat{V}\fins \fd$ gives
\begin{equation}\begin{split}
    -\omega_{\text{EH}}\left[g;\sL_\xi \frac{\sd g}{\sd\kappa}, \frac{\sd g}{\sd\kappa}\right]+\dots
    &=-2\frac{\sd}{\sd\kappa}\left(G^{\mu\nu} \frac{\sd g_{\mu\nu}}{\sd\kappa}\xi^\alpha\epsilon_\alpha\right)
    -\sd \frac{\sd}{\sd\kappa}B_{\xi,\text{EH}}\left[g;\frac{\sd g}{\sd\kappa}\right] \\
    &\quad +4\frac{\sd^2}{\sd\kappa^2}\left(\xi_\beta\epsilon_\alpha G^{\alpha\beta}\right),
\end{split}\end{equation}
where the $\dots$ on the right-hand side indicates pieces that will vanish when $\sL_\xi g=0$. If we evaluate this at $\kappa=0$, on-shell of the background and first order metric (note that although $G^{\mu\nu}$ is not the full metric equations of motion, it \textit{is} sufficient for the zero-th and first order equations of motion since the matter stress tensor only enters at order $\kappa^2$), we get
\begin{equation}\begin{split}\label{eq: intermediate omega EH}
    -\omega_{\text{EH}}\left[g^{(0)};\sL_\xi  g^{(1)}, g^{(1)}\right]+\dots
    &=
    -\sd \left(\frac{\sd}{\sd\kappa}B_{\xi,\text{EH}}\left[g;g^{(1)}\right]\big|_{\kappa=0}+B_{\xi,\text{EH}}\left[g^{(0)};g^{(2)}\right]\right)\\
    &\qquad
    +4 \qty(G^{\alpha(2)}_{~\beta}(g^{(1)},g^{(1)}) + G^{\alpha(1)}_{~\beta}(g^{(2)})) \xi^\beta\epsilon^{(0)}_\alpha.
\end{split}\end{equation}
The terms involving $g^{(2)}$ cancel out (this is just the off-shell first-order constraint) leaving only
\begin{equation}\begin{split}\label{eq: final omega EH}
    -\omega_{\text{EH}}\left[g^{(0)};\sL_\xi g^{(1)}, g^{(1)}\right]+\dots
    &=
    -\sd \frac{\sd}{\sd\kappa}B_{\xi,\text{EH}}\left[g;g^{(1)}\right]\big|_{\kappa=0}
    +4 G^{\alpha(2)}_{~\beta}(g^{(1)},g^{(1)})\xi^\beta\epsilon^{(0)}_\alpha.
\end{split}\end{equation}
Employing this in equation \eqref{eq: second order constraint, diffeo with sym app} lets us re-express the second-order constraint as
\begin{equation}\begin{split}
     C_{\xi_s}^{(2)}
      &=4G^{\alpha(2)}_{~\beta}[g^{(1)},g^{(1)}]\xi^\beta\epsilon^{(0)}_{\alpha}
      +\sd B_{\xi_s}\left[\Phi^{(0)},\kappa=0;\Phi^{(2)}\right]
      +\frac{\partial^2}{\partial\kappa^2}C_\xi[\Phi^{(0)}]\bigg|_{\kappa=0}\\
      &=\left(4G^{\alpha(2)}_{~\beta}[g^{(1)},g^{(1)}]-2 T^{\alpha(0)}_{~\beta}\right)\xi^\beta\epsilon^{(0)}_{\alpha}
      +\sd B_{\xi_s,\text{EH}}\left[g^{(0)},\Phi^{(2)}\right],
\end{split}\end{equation}
where $T^{\alpha(0)}_{~\beta}$ is the background matter stress tensor (which comes from the final term in \\ \eqref{eq: second order constraint, diffeo with sym app}). 
In particular, changing the notation $g^{(1)}\to h$, and integrating over a Cauchy surface $\Sigma$, one recovers Eq.~\eqref{2ndorder}.

\chapter{Derivations concerning Chapter 5}
\label{app:equivalence}

The contents of this appendix are based on the appendices of \cite{DeVuyst:2025ezt}.

\section{Expectation values in gauge-fixed algebraic states}
\label{app:equivalenceAlgebraic}

Here, we will explicitly derive equation~\eqref{eq:equivalenceAlgebraic}.
We make use of the definition of the Dirac observable with respect to an ideal frame (\ref{eq:idealDirac}) to write the left hand side for general orientation $\rho$ as
\begin{align}
    \omega_{R \vert \rho'}(O_R^{\rho}(\hat{a}_S)) &= 
    \omega_{R \vert \rho'} \left( e^{-i(\hat{q}_R - \rho ) \hat{G}_S / \hbar} \hat{a}_S e^{i(\hat{q}_R - \rho ) \hat{G}_S / \hbar} \right).
\end{align}
We now make use of \eqref{eq:algebraicFrame}. For the exponential of two commuting operators to the left of $\hat{a}_S$ this is trivial: we expand it as an infinite series, use the frame gauge-fixing condition,  \eqref{eq:algebraicFrame} and write the resulting series as an exponential again. 
However, care has to be taken for the exponential on the right, since generally $\comm*{\hat{a}_S}{\hat{G}_S} \neq 0$. In this case, we similarly expand the exponential since $\comm*{\hat{q}_R}{\hat{G}_S} = 0$, and make use of the algebraic constraint property \eqref{eq:algebraicFrame} to write
\begin{align}
    \omega_{R \vert \rho'}(O_R^{\rho}(\hat{a}_S)) &= \omega_{R \vert \rho'}( e^{-i(\rho' - \rho ) \hat{G}_S / \hbar} \hat{a}_S e^{i(\hat{q}_R - \rho ) \hat{G}_S / \hbar}) \nonumber \\
    &= \omega_{R \vert \rho'} \left( e^{-i(\rho' - \rho) \hat{G}_S / \hbar} \hat{a}_S 
    \left[ \sum_{n = 0}^{+ \infty} \frac{i^n}{n!}  \hbar^{-n} (\hat{q}_R - \rho )^n \hat{G}_S^n \right] \right)  \\
    &= \omega_{R \vert \rho'} \left(e^{-i(\rho' - \rho) \hat{G}_S / \hbar} \hat{a}_S 
    \left[ \sum_{n = 0}^{+ \infty} \frac{i^n}{n!} \hbar^{-n} (\hat{q}_R - \rho )^n (- \hat{p}_R)^n  \right] \right). \nonumber
\end{align}
Since $\hat{p}_R$ and $\hat{q}_R$ both commute with $\hat{a}_S$ and $\hat{G}_S$ we can commute the sum inside the square parentheses all the way to the left. Using the algebraic frame gauge condition again, we obtain
\begin{align}
    \omega_{R \vert \rho'}( e^{-i(\rho' - \rho) \hat{G}_S / \hbar} \hat{a}_S e^{i(\hat{q}_R - \rho ) \hat{G}_S / \hbar} ) =
    \omega_{R \vert \rho'} \left( \left[ \sum_{n = 0}^{+ \infty} \frac{i^n}{n!} \hbar^{-n} (\rho' - \rho)^n (- \hat{p}_R)^n  \right] e^{-i(\rho' - \rho) \hat{G}_S / \hbar} \hat{a}_S \right).
\end{align}
Finally, we reverse the steps by commuting this series to the right, use the algebraic constraint property, and finally rewrite the series as an exponential to get
\begin{equation}
    \omega_{R \vert \rho'}(O_R^{\rho}(\hat{a}_S)) = \omega_{R \vert \rho'}( e^{-i(\rho' - \rho) \hat{G}_S / \hbar} \hat{a}_S e^{i(\rho' - \rho) \hat{G}_S / \hbar}).
\end{equation}
The equality (\ref{eq:equivalenceAlgebraic}) clearly follows after setting $\rho = \rho'$ as claimed.

Next, let us prove that, for the concrete realisation of the gauge-fixed algebraic state provided by~\eqref{eq:stateReal}, the relation \eqref{eq:equivalenceAlgebraic} holds even for a non-ideal frame $R$ (still assumed to be non-interacting). We simply evaluate
\begin{align}
    \omega_{R \vert \rho}( \hat{a}_S ) 
    &= \expval{(\mathds{1}_S \otimes \dyad{\rho}_R )\hat{a}_S}{\Psi} \nonumber \\
    &= \expval{(\mathds{1}_S \otimes \dyad{\rho}_R ) \,\Pi_\mathrm{phys}
    \,(\mathds{1}_S \otimes \dyad{\rho}_R ) \hat{a}_S}{\Psi} \\
    &= \expval{(\mathds{1}_S \otimes \dyad{\rho}_R ) \,O_R^{\rho}(\hat{a}_S)\, }{\Psi} = 
    \omega_{R \vert \rho}(O_R^{\rho}(\hat{a}_S)) . \nonumber
\end{align}
To go to the second line, we made use of the identity $\Pi_\mathrm{phys}\left(\mathds1_S \otimes \dyad{\rho}_R\right)\Pi_\mathrm{phys} = \Pi_\mathrm{phys}$, which follows from the resolution of the identity~\eqref{eq:resid} (note that $\bra{\Psi}$ contains a $\Pi_\mathrm{phys}$). 
To go to the last line, we made use of Eqs.~\eqref{sloppy}, and~\eqref{eq:PWExpVal}.

\section{Frame transformation for algebraic states}
\label{sect:algebraicFrameSwitchting}

To prove \eqref{eq:algTransf} we start with the form taken by relational Dirac observables in an ideal reference frame~\eqref{eq:idealDirac}, and use the fact that $[\hat{G}_S, \hat{a}_B]=0$ and $[\hat{a}_S, \hat{p}_B] = 0$ 
\begin{align}
    \omega_{B \vert \rho_B}(\dirac{A}{\rho_A}{\hat{a}_S \hat{a}_B}) &= 
    \omega_{B \vert \rho_B}( e^{-i (\hat{q}_A - \rho_A) \hat{p}_B/\hbar} 
    \hat{a}_S e^{i (\hat{q}_A - \rho_A) \hat{p}_B/\hbar} 
    e^{-i (\hat{q}_A - \rho_A) \hat{G}_S/\hbar} 
    \hat{a}_B e^{i (\hat{q}_A - \rho_A) \hat{G}_S/\hbar}) \nonumber \\
    &= \omega_{B \vert \rho_B}(\dirac{A}{\rho_A}{\hat{a}_S} e^{-i (\hat{q}_A - \rho_A) \hat{p}_B/\hbar} 
    \hat{a}_B e^{i (\hat{q}_A - \rho_A) \hat{p}_B/\hbar} 
    ).
\end{align}
Even though the definition of $\dirac{A}{\rho_A}{\hat{a}_S}$ requires there to be an extra $\hat{p}_B$ 
in the exponentials next to $\hat{a}_S$ since here the transformations of the observed system $SB$\ are generated by $(\hat{G}_S+\hat{p}_B)$, they simply annihilate to an identity operator 
because $\hat{p}_B$ and $\hat{a}_S$ commute. Next, we note that $[\hat{q}_B, e^{i (\hat{q}_A - \rho_A) \hat{p}_B/\hbar} ]=-(\hat{q}_A - \rho_A)  e^{i (\hat{q}_A - \rho_A) \hat{p}_B/\hbar} $, so that conjugation by this exponential gives
\[
e^{-i (\hat{q}_A - \rho_A) \hat{p}_B/\hbar} \hat{q}_B e^{i (\hat{q}_A - \rho_A) \hat{p}_B/\hbar} = \hat{q}_B- (\hat{q}_A - \rho_A) \ .
\]
Since $\hat{a}_B$\ is some polynomial $a_B$ in $\hat{p}_B$, and $\hat{q}_B$, conjugation has the effect of shifting every $\hat{q}_B$\ in the expression for $\hat{a}_B$\ in the way above, giving us
\begin{equation}
\begin{split}
    \omega_{B \vert \rho_B}(\dirac{A}{\rho_A}{\hat{a}_S \hat{a}_B}) &= \omega_{B \vert \rho_B}(\dirac{A}{\rho_A}{\hat{a}_S} a_B(\hat{q}_B - (\hat{q}_A - \rho_A), \hat{p}_B) 
    )  \\
    &= \omega_{B \vert \rho_B}(\dirac{A}{\rho_A}{\hat{a}_S} a_B(\rho_B - (\hat{q}_A - \rho_A), \hat{p}_B) 
    ).
\end{split}
\end{equation}
In the last step we made use of the algebraic frame property \eqref{eq:algebraicFrame} and the fact that $\hat{a}_B$\ is ordered so that powers of its first argument appear on the left. 
The final step consists of commuting $\hat{a}_B$ to the right, $\dirac{A}{\rho_A}{\hat{a}_S}$ is made up of operators which commute with $\hat{q}_A$ and $\hat{p}_B$, 
and make use of the algebraic constraint property \eqref{eq:algebraicFrame} to obtain
\begin{equation}
    \omega_{B \vert \rho_B}(\dirac{A}{\rho_A}{\hat{a}_S \hat{a}_B}) = \omega_{B \vert \rho_B}(\dirac{A}{\rho_A}{\hat{a}_S} a_B(\rho_B - (\hat{q}_A - \rho_A), -\hat{p}_A - \hat{G}_S) ).
\end{equation}
Together with \eqref{eq:algFrameChange} this leads to the desired result \eqref{eq:algTransf}.

\section{Additional example: System algebra generated by $\mathfrak{su}$(2)}
\label{app:spin}

In this appendix we explicitly work out some of the QRF transformations for a model where the generating observables of system $S$\ form an $\mathfrak{su}$(2) Lie algebra with respect to the commutator $\comm*{\hat{J}_i}{\hat{J}_j} = i \hbar \eps_{ijk} \hat{J}_k$, where the indices $i, j, k$\ take values $x$, $y$, or $z$. We consider the following simple constraint
\begin{equation}
    \hat{C} =  \hat{p}_A + \hat{p}_B - \beta \hat{J}_z,
\end{equation}
with $\beta$ a constant such that the three terms have the same dimension. The transformations for observables associated purely with the reference systems $A$\ and $B$\ are given directly by~\eqref{eq:algTransf} with $\hat{a}_S$\ set to $\mathds{1}_S$, and are not sensitive to the properties of $\hat{G}_S$. 
We therefore focus on the transformations associated with system $S$ variables, starting with the generators $\hat{J}_i$. Eq.~(\ref{eq:changeGenerator}) immediately yields $\omega_{A \vert \rho_A}(\hat{J}_z) = \omega_{B \vert \rho_B}(\hat{J}_z)$:  $\hat{J_z}$ clearly commutes with the system generator and is therefore a Dirac observable.

For a non-trivial transformation, we look at $\hat{J}_x$. 
The Dirac observable associated to $\hat{J}_x$ can be found from writing (\ref{eq:idealDirac}) as an infinite sum over nested commutators \cite{Hoehn:2019fsy} and subsequently splitting it in an even and odd part
\begin{align}
    \label{eq:spinDirac}
    \dirac{A}{\rho_A}{\hat{J}_x} &= \sum_{n=0} \frac{(-i \beta (\hat{q}_A-\rho_A))^n}{\hbar^n n!}  \comm*{\hat{J}_x}{\hat{J}_z}_n \nonumber \\
    &= \sum_{n=0} \frac{(i \beta (\hat{q}_A-\rho_A))^{2n}}{(2n)!} \hat{J}_x + i \sum_{n=0} \frac{(i \beta (\hat{q}_A-\rho_A))^{2n+1}}{(2n+1)!} \hat{J}_y \\
    &= \cos(\beta(\hat{q}_A - \rho_A)) \hat{J}_x - \sin(\beta(\hat{q}_A - \rho_A)) \hat{J}_y , \nonumber
\end{align}
with $\comm*{\hat{J}_x}{\hat{J}_z}_n$ being the $n$th nested commutator of $\hat{J}_x$\ with $\hat{J}_z$.
The factor of $\hbar^{-n}$ gets canceled by the $\hbar^n$ stemming from the $n$th nested commutator. A similar expression can be derived for $\hat{J}_y$.
Hence, the transformation \eqref{eq:algFrameChange} reads
\begin{equation}\label{eq:StateJxTransformation}
    \omega_{A \vert \rho_A}(\hat{J}_x)
    = \omega_{B \vert \rho_B} \left( 
     \cos(\beta(\hat{q}_A - \rho_A  )) \hat{J}_x - \sin(\beta(\hat{q}_A - \rho_A )) \hat{J}_y
     \right). 
\end{equation}

To write the effective transformation following~\eqref{eq:truncatedSwitching}, we create a truncated version of this expression. A direct way of accomplishing this is to expand the expression inside the state on the right hand side of~\eqref{eq:StateJxTransformation} by writing generators as $\hat{y}_i = \widehat{\Delta y}_i + \expval*{\hat{y}_i}$\ and keeping terms up to second order in products of $\widehat{\Delta y}_i$ (operators in products in~\eqref{eq:spinDirac} commute so there will not be explicit powers of $\hbar$\ in the expansion).\footnote{It is also possible to use the general procedure (\ref{eq:effExpand}), which assumes Weyl ordering of generators inside of the expression being expanded. This is easy to implement for an expression such as~\eqref{eq:spinDirac} where generators appearing in products commute with each other.}
However, note that we are expanding the argument of a function $\expval*{F(\hat{q}_A)}$ 
about $\expval*{\hat{q}_A} \equiv q_A$ which is not equal to $\rho_A \equiv \expval*{\hat{q}_A}_{A | \rho_A}$ when evaluated in a $B$-gauge state. 
We find to second order
\begin{align}
    \label{eq:EffectiveJxTransformation}
    \mathscr{T}_2(J_x)_{A | \rho_A} &= (O^{\rho_A}_A(J_x))_{B | \rho_B}
    - \beta \sin(\beta (q_A - \rho_A  )_{B | \rho_B}) \Delta(J_x q_A)_{B | \rho_B} \\
    &\hspace{10pt}- \beta \cos(\beta(q_A - \rho_A  )_{B | \rho_B} ) \Delta(J_y q_A)_{B | \rho_B}
    - \frac{1}{2} \beta^2 (O^{\rho_A}_A(J_x))_{B | \rho_B} (\Delta q_A)^2_{B | \rho_B}
    , \nonumber
\end{align}
where for compactness we use $(O^{\rho_A}_A(J_x))_{B | \rho_B}$\ to denote the ``classical'' expression for this relational Dirac observable evaluated in the $B$-frame. That is
\begin{equation}\label{eq:DiracObservableClassical}
    (O^{\rho_A}_A(J_x))_{B | \rho_B} := 
    \cos(\beta(q_A - \rho_A )_{B | \rho_B}) (J_x)_{B | \rho_B} - \sin(\beta(q_A - \rho_A)_{B | \rho_B}) (J_y)_{B | \rho_B},
\end{equation}
and recall that $(.)_{i | \rho_i}$ with $i = A,B$ means that expectation values of operators, such as $q_i$ and $J_i$, are  evaluated in that gauge. As a quick check, we see that setting $B=A$, with $\rho_B=\rho_A$\ on the right hand side and imposing the corresponding gauge conditions $\Delta(q_A y_i)_{A | \rho_A} = 0$\ and $(q_A)_{A|\rho_A} =\rho_A$, recovers $(J_x)_{A | \rho_A}$.

A system algebra $\mathcal{A}_{SB}$\ corresponding to the QRF $A$ has five generators $\{\hat{J}_i; \hat{q}_B, \hat{p}_B\}$. When expanded to semiclassical order $M=2$\ it should possess 20 degrees of freedom~\cite{SemiclassicalLie}, explicitly we have five expectation values, 
five uncertainties $(\Delta y_i)^2$, and ten covariances: $\Delta(q_Bp_B)$, three each of the forms $\Delta(J_i q_B)$\ and $\Delta(J_i p_B)$, and three of the form $\Delta (J_i J_j)$, $i\neq j$. The truncated degrees of freedom of the observed system in gauge $B$\ are instead generated by $\{\hat{J}_i; \hat{q}_A, \hat{p}_A\}$\ and can be accounted for in an identical fashion. 
Creating an explicit transformation from $B$\ to $A$\ therefore involves expressing all 20 classical and quantum variables of frame $A$\ in terms of those of frame $B$. We already see how this is accomplished for transforming expectation values in~\eqref{eq:EffectiveJxTransformation} let us now show how to create an explicit frame transformation for a second-order moment, using $\Delta(J_x q_B )$\ as the example. 
Note that, in frame $B$, $\Delta(J_x q_B )=0$\ is one of the gauge conditions, however, when we transform into frame $A$, $\Delta(J_x q_B )$\ becomes an independent unrestricted degree of freedom.

To find the value this covariance takes upon transforming from $B$\ to $A$\ we make use of \eqref{eq:effectiveMomentSwitching}
\begin{equation}
    \Delta(J_x q_B)_{A | \rho_A} = \expval{O_A^{\rho_A} (\hat{J}_x) \ O_A^{\rho_A}(\hat{q}_B)  }_{B | \rho_B} - \expval{O_A^{\rho_A}(\hat{J}_x)}_{B | \rho_B} \expval{ O_A^{\rho_A}(\hat{q}_B)}_{B | \rho_B}  \ .
    \label{eq:qubitCovar}
\end{equation}
Expanding the first term on the right hand side to order $M = 2$ in $B$-gauge by making use of \eqref{eq:idQRFposrel} and \eqref{eq:spinDirac}
leads to
\begin{align}
    \label{eq:trCovarIntermed}
    \mathscr{T}_2 &\expval{O_A^{\rho_A}(\hat{J}_x) (\hat{q}_B - \hat{q}_A + \rho_A )  }_{B | \rho_B} = (O_A^{\rho_A}(J_x))_{B | \rho_B} (\rho_B + \rho_A - q_A)_{B | \rho_B} 
    \\
    &\hspace{10pt} -[\cos(\beta(q_A - \rho_A )_{B | \rho_B})+ \beta (\rho_B + \rho_A - q_A)_{B | \rho_B} \sin(\beta(q_A - \rho_A )_{B | \rho_B})] \Delta(J_x q_A)_{B | \rho_B} \nonumber  \\
    &\hspace{10pt}+[\sin(\beta (q_A - \rho_A)_{B | \rho_B}) - \beta (\rho_B + \rho_A - q_A)_{B | \rho_B} \cos(\beta(q_A-\rho_A )_{B | \rho_B}) ] \Delta(J_y q_A)_{B | \rho_B} \nonumber \\
    &\hspace{10pt}+ \frac{1}{2} \Big[ \beta \sin(\beta(q_A-\rho_A )_{B | \rho_B})(J_x)_{B | \rho_B} 
    + \beta \cos(\beta(q_A - \rho_A )_{B | \rho_B})(J_y)_{B | \rho_B} \nonumber \\
    &\hspace{10pt}- \beta^2 (\rho_B + \rho_A - q_A)_{B | \rho_B} (O_A^{\rho_A}(J_x))_{B | \rho_B} \Big] (\Delta q_A)^2_{B | \rho_B}, \nonumber
\end{align}
where we once again use \eqref{eq:DiracObservableClassical}\ for compactness. Generally, there would also be terms like $\Delta(J_x q_B)$ and $\Delta(J_y q_B)$, but because of the $B$-gauge condition these are set to zero. They do, however, show up in $A$-gauge.
Combining this result with \eqref{eq:EffectiveJxTransformation}, we find for the covariance \eqref{eq:qubitCovar}
\begin{align}\label{eq:EffectiveqBJxTransformation}
    \mathscr{T}_2 &\Delta(J_x q_B)_{A | \rho_A} =
    -\cos(\beta(q_A - \rho_A )_{B | \rho_B}) \Delta(J_x q_A)_{B | \rho_B} +\sin(\beta (q_A - \rho_A)_{B | \rho_B}) \Delta(J_y q_A)_{B | \rho_B} \nonumber \\
    &+ \frac{1}{2} \left[ \beta \sin(\beta(q_A-\rho_A )_{B | \rho_B})J_x 
    + \beta \cos(\beta(q_A - \rho_A )_{B | \rho_B})J_y \right](\Delta q_A)^2_{B | \rho_B}. 
\end{align}
Note that, unlike \eqref{eq:EffectiveJxTransformation}, imposing the $A$-gauge conditions $\Delta(y_i q_A)_{A | \rho_A} = 0$\ on the right hand side of~\eqref{eq:EffectiveqBJxTransformation}, makes it vanish. 
This operation corresponds to setting $B=A$\ and the result is entirely expected, because $\Delta(J_x q_A)_{A | \rho_A}=0$\ is itself one of the gauge conditions for frame $A$.

The covariance transformation~\eqref{eq:EffectiveqBJxTransformation} is more complicated than its counterpart in the translationally invariant model~\eqref{eq:clockcovTra} in two important ways. 
First, due to the $\mathfrak{su}(2)$ algebra structure, the relational Dirac observables themselves \eqref{eq:spinDirac} are more complicated, leading to the transformation being explicitly dependent on the classical variables and not just moments. 
Second, the complete moments expansion of $\left\langle O^{\rho_A}_A(\hat{q}_B)O^{\rho_A}_A(\hat{q}_C)\right\rangle$\ terminates at second order, meaning that~\eqref{eq:clockcovTra} does not change as one increases the order of truncation. 
On the other hand, the expansion of  $\left\langle O^{\rho_A}_A(\hat{J}_x) O^{\rho_A}_A(\hat{q}_B)\right\rangle$\ receives additional terms at all orders due to the power series form of the $\cos$- and $\sin$- functions, so that $\mathscr{T}_M \Delta(J_x q_B)_{A | \rho_A}$, for $M>2$ would have additional higher-order terms not captured in~\eqref{eq:EffectiveqBJxTransformation}. We note that these features of transformation~\eqref{eq:EffectiveqBJxTransformation} are the rule and the simplicity of transformation~\eqref{eq:clockcovTra} is the exception.

\chapter{Additional details concerning Chapter 6}
\label{app:covariant}

This appendix accompanies Ch.~\ref{ch:covariant}.

\section{Gaussian states}
\subsection{Gaussian density matrix}
\label{app:gaussian}

Let us derive the expression for a general Gaussian density matrix. We start from its Wigner quasiprobability distribution 
\begin{equation}
    W(q,p) = \frac{1}{2\pi \sqrt{U}} e^{-\frac{1}{2} R^T \cdot \sigma^{-1} \cdot R},
\end{equation}
with
\begin{equation}
    R = \mqty(q \\ p), \qquad \sigma = \mqty( (\Delta q)^2 & \Delta(qp) \\ \Delta(qp) & (\Delta p)^2)
\end{equation}
and then subsequently write in the position representation via  
\begin{equation}
    \mel{q_1}{\rho_0}{q_2} = \int_{\mathds{R}} \dd{p} e^{ip(q_1-q_2)} W \left(\frac{q_1 + q_2}{2},p\right).
\end{equation}

Performing the Gaussian integral, one finds
\begin{align}
    \mel{q_1}{\rho_0}{q_2} = &\frac{1}{2\pi \sqrt{U}} \sqrt{\frac{2\pi U}{(\Delta q)^2}}  \\ 
    &\exp(- \frac{1}{2} \left(\frac{a}{4} - \frac{b^2}{4c} + \frac{1}{c}\right)(q_1^2 + q_2^2) - \left(\frac{a}{4} - \frac{b^2}{4c} - \frac{1}{c} \right) q_1 q_2 - i \frac{b}{2c} (q_1^2 - q_2^2)). \nonumber
\end{align}
In these expressions we defined
\begin{equation}
    \sigma^{-1} = \frac{1}{U} \mqty( (\Delta p)^2 & -\Delta(qp) \\ -\Delta(qp) & (\Delta q)^2) \equiv \mqty( a & b \\ b & c),
\end{equation}
where
\begin{equation}
    U = (\Delta q)^2 (\Delta p)^2 - (\Delta(qp))^2 \geq \frac{1}{4}.
\end{equation}

Plugging this in leads to the density matrix in the position representation
\begin{equation}
    \mel{q_1}{\rho_0}{q_2} = \frac{1}{\sqrt{2\pi (\Delta q)^2}} e^{\frac{i}{2} q^T \cdot i\Sigma_0 \cdot q},
\end{equation}
in which
\begin{equation}
     \Sigma_0 = \mqty(\frac{1+4U}{4(\Delta q)^2} - i \frac{\Delta(qp)}{(\Delta q)^2} & \frac{1-4U}{4(\Delta q)^2} \\ \frac{1-4U}{4(\Delta q)^2} & \frac{1+4U}{4(\Delta q)^2} + i \frac{\Delta(qp)}{(\Delta q)^2} ).
\end{equation}

\subsection{Squeezed coherent state in the position basis}
\label{app:squeezedPosition}

Let us work out what \eqref{eq:squeezedCoherent} looks like in the position basis, which will be of importance later. 

First note that using the canonical commutation relation $\comm{\hat{q}}{\hat{p}} = i$
\begin{equation}
    e^{i(p \hat{q} - q \hat{p})} = e^{ip \hat{q}} e^{-iq\hat{p}} e^{- \frac{1}{2} i qp}, 
\end{equation}
using the BCH formula. 
We then acquire by acting on \eqref{eq:squeezedCoherent} with a $\bra{q'}$
\begin{equation}
    \begin{split}
        \Psi(q') &= e^{-iqp} e^{ipq'} \bra{q'-q} e^{-\frac{1}{2} \hat{q} \alpha \hat{q}} \ket{\Omega} \\
        &= e^{-\frac{1}{2}(\alpha + m \omega)(q'-q)^2 + i p (q' - q)}.
    \end{split}
\end{equation}
where the ground state wave function is given by 
\begin{equation}
    \Omega(q) \propto e^{- \frac{m \omega}{2 \hbar} q^2}.
\end{equation}

\section{Effective actions}

\subsection{1PI effective action for free theories}
\label{app:free}

Let us apply the formalism to compute the 1PI effective action of Sect.~\ref{sect:1PI} to a simple case. We will essentially prove that the effective action of a free theory is equal to the original action where the fields are replaced with their expectation values.

For any free theory, we can write its action, up to boundary terms, as 
\begin{equation}
    S[\phi] = - \frac{1}{2} \int \dd[4]{x} \phi(x) D_0^{-1} \phi(x) + \int \dd[4]{x} K(x) \phi(x)
    \label{freeAction}
\end{equation}
where $D_0^{-1}$ is the kinetic operator and may contain $\delta$-functions stemming from integration by parts. $K(x)$ is a source term whose explicit form we assume to be known but is not important for what comes. Since free theories are Gaussian, the path integral is just the exponential evaluated at its stationary point together with the functional determinant. However, since the functional determinant for a free theory is field independent, it gives an unimportant constant contribution. Therefore, we find that 
\begin{equation}
    W[J] = \frac{1}{2} \int \dd[4]{x} \dd[4]{y} (J(x) + K(x)) iG_0(x,y) (J(y) + K(y)) + \text{const}.
\end{equation}
In this expression, the inverse $iG_0(x,y)$ is the Green function/propagator associated to $D_0^{-1}$.\footnote{Whether this is the Feynman propagator or any other one, depending on the boundary condition one enforces, is not of importance here. We will later see what picks out the Feynman propagator.}
Next, we need to use the Legendre relation (\ref{eq:LegendreRelation}) to find the stationary point 
\begin{equation}
    \varphi(x) = \int \dd[4]{y} iG_0(x,y) (J_\varphi(y) + K(y)).
\end{equation}
To invert this relation, we can apply the operator $D_0^{-1}$ to find that 
\begin{equation}
    D_0^{-1} \varphi(x) = J_\varphi(x) + K(x).
\end{equation}
Finally, the 1PI effective action is
\begin{align}
    \Gamma[\varphi] &= \frac{1}{2} \int \dd[4]{x} \varphi(x) D_0^{-1} \varphi(x) - \int \dd[4]{x} \varphi(x) D_0^{-1} \varphi(x) + \int  \dd[4]{x} K(x) \varphi(x) + \text{const.} \nonumber \\
    &= -\frac{1}{2} \int \dd[4]{x} \varphi(x) D_0^{-1} \varphi(x)
    + \int  \dd[4]{x} K(x) \varphi(x) + \text{const.}
\end{align}
which is indeed of the same functional form as the original action (\ref{freeAction}) up to a constant.

\subsection{Non-locality and non-renormalisability}
\label{app:nonlocal}

The 1PI effective action is generally non-local and non-renormalisable \cite{Peskin:1995ev, Weinberg:1996kr, 10.1093/acprof:oso/9780198509233.001.0001, Srednicki:2007qs, Schwartz:2014sze, Scrucca}. This is a consequence of integrating out all particles, i.e. all local degrees of freedom. For instance, if we 
integrate out a massive particle mediating the interaction between other particles then its propagator will not show up in any diagram anymore. Furthermore, this changes the type of possible interactions 
and therefore the dimension of its interaction strength. This way, one can obtain effective vertices between more fields in the effective theory than was possible in the full theory. Some of these terms 
are actually not invariant under the gauge symmetry of the original theory. Such non-local interactions can be made local by 
Taylor expanding the propagator in a series of local interactions which renders the effective theory nonrenormalisable because the series is formally infinite.\footnote{The converse can be used to argue that general relativity must be an effective field theory.} 
This is no obstacle in terms of predictive power below a certain scale since the Taylor expansion relies on the energies involved to remain less than the 
mass of the particle we integrated out. Even though this means that in the effective theory we cannot have diagrams with loops built out of the propagators of the particles we integrated out, formally the effective 
action is still an exact result because the effect of the loops is now hidden in the new effective vertices.

An obvious theory where this happens is in the weak interaction. The weak interaction is mediated by the massive $W^\pm$- and $Z^0$-bosons with tree-level scattering processes between two 
particles proportional to $(k^2 + M^2)^{-1}$ with $M$ the mass of either boson. When we integrate out these bosons, for energies far lower than the lightest gauge boson the propagator can be expanded in local interactions. The lowest-order is given 
by the Fermi 4-point interaction which is known to be non-renormalisable because of the negative energy dimension of its coupling strength $G_F$.

Starting from the weak interaction, we can integrate out the $W$-boson to tree-level by setting it equal to its classical equations of motion \cite{Schwartz:2014sze}. This will be a good approximation for 
energies far below the mass scale $m_W$ where its quantum fluctuations are indeed suppressed. This leads to the non-local interaction
\begin{equation}
    S_W \propto g^2 \int \dd[4]{x} \dd[4]{y} \bar{\psi}(x) \gamma^\mu \psi(x) D^{\mu \nu}(x,y) \bar{\psi}(y) \gamma^\nu \psi(y) ,
\end{equation}
with the $W$-boson propagator 
\begin{equation}
    D^{\mu \nu}(x,y) = \frac{g^{\mu \nu}}{\Box + m_W^2} \int \frac{\dd[4]{p}}{(2\pi)^4} e^{ip \cdot (x-y)} .
\end{equation}
We define the Fermi constant as $G_F \propto g^2 / m^2_W$ and expand the propagator as 
\begin{equation}
    \frac{g^2}{\Box + m_W^2} = G_F^2 \left(1 - \frac{\Box}{m_W^2} + \mathcal{O}\left( \frac{\Box^2}{m_W^4} \right) \right).
\end{equation}
This leads to a set of local, effective interactions where all the fields are taken at the same spacetime point 
\begin{equation}
    S_W \propto G_F \int \dd[4]{x} \left( (\bar{\psi} \gamma^\mu \psi) (\bar{\psi} \gamma_\mu \psi) -  (\bar{\psi} \gamma^\mu \psi) \frac{\Box}{m_W^2} (\bar{\psi} \gamma_\mu \psi) + \mathcal{O}\left(\frac{\Box^2}{m_W^4} \right)  \right).
\end{equation}
The leading-order term is indeed the Fermi 4-point interaction $G_F (\bar{\psi} \gamma^\mu \psi) (\bar{\psi} \gamma_\mu \psi)$ which is nonrenormalisable 
since $[G_F] = [E]^{-2}$.

\subsection{Hierarchy of the nPI effective action}
\label{app:hierarchy}

Let us consider and prove some of the (in)equivalences of the nPI effective actions in Sect. \ref{sect:nPI}.

A lot of equivalences already stem from the observation that the amount of loops restricts the amount of possible internal lines and therefore also how many $v_n$ of each vertex $V_n$ can appear
\begin{equation}
    L = \frac{1}{2} v_3 + v_4 + \frac{3}{2} v_5 + ... + \frac{n-2}{2} v_n + 1.
\end{equation}
For instance, taking $L= 2$ tells us the effective actions will not depend on $V_{m \geq 5}$, for $L = 3$ we would have no dependence on $V_{m \geq 6}$, and so on. 

The remaining equivalences are shown by employing the stationarity conditions. One possibility is that they lead to trivial results in the sense that $V_m = V_{0m}$, i.e.~as if the Legendre transformation never happened and 
the source associated to $V_5$ was set to zero from the beginning. Obviously, if the original theory did not include an $m$-point interaction this would tell us $V_m = 0$. 
For example, pick $L = 3$ and $m = 5$ and formally include a term $V_{05}$ in the action. It follows that the only possibility for which $v_5 \neq 0$ is $v_3 = v_5 = 1$ which leads to a diagram $\propto G^4 V_{05} V_{03}$. 
After performing the Legendre transformation one obtains in the end $V_5 = V_{05} \to 0$ since this interaction was absent.
A second possibility is that  $V_m$ can be written in terms of classical vertices only and when plugged into the loop expansion it would show direct equivalence.

Inequivalences between effective actions like $\Gamma^{\text{3-loop}}[\varphi, G] \neq \Gamma^{\text{3-loop}}[\varphi, G, V_3]$ stem from the observation that 
stationarity for $\Gamma^{\text{3-loop}}[\varphi, G, V_3]$ will generally lead to an iterative equation for $V_3$ with terms containing classical vertices. Therefore, $V_3$ sums an infinite amount of contributions in terms of the original vertices.
If $V_3^\text{os}$ was its solution, it would constitute an infinite series of diagrams for the 2PI action $\Gamma^{\text{3-loop}}[\varphi, G, V_3^\text{os}]$ that goes beyond $\Gamma^{\text{3-loop}}[\varphi, G]$.

\subsection{Feynman propagator from boundary conditions}
\label{app:QHO}

A natural example to study the consequences of including the quantum state in the path integral would be the vacuum-to-vacuum amplitude $\braket{\Omega}{\Omega}$ which would be equivalent to the generating functional $\mathcal{Z}$. The inclusion of these wave functionals is important in the sense that it naturally leads to the $i \eps$-description. Moreover, it will lead to additional boundary conditions such that in the computation of the propagator it picks out the correct contour integral associated to the Feynman propagator \cite{Woodard:2023vcw}. 
We will work this out below.

To show the importance of eq.~(\ref{eq:generalPI}) we will work out the Feynman propagator for the quantum harmonic oscillator in detail. Its action is 
\begin{equation}
    \label{eq:QHO}
    S[q] = \frac{1}{2} m\int_{t_0}^{t_f} \dd{t} \left (  \dot{q}^2(t) -  \omega^2 q^2(t) \right ) 
\end{equation}
with the vacuum now being represented by the ground state wave function
\begin{equation}
    \Omega(q) = \left( \frac{\pi m \omega}{\hbar} \right)^{1/4} e^{- \frac{m \omega}{2 \hbar} q^2}
\end{equation}
To compute the propagator, we make use of the generating functional
\begin{equation}
    \expval{\mathcal{T}(\hat{q}(t)\hat{q}(t'))} = (-i \hbar)^2 \frac{1}{Z[0]} \frac{\delta^2 Z[J]}{\delta J(t) \delta J(t')} \eval_{J=0}
    \label{eq:prop}
\end{equation}
where $\mathcal{T}$ is the time-ordering operator.
Making use of (\ref{eq:generalPI}) the generating functional is 
\begin{align}
    Z[J] &= \int \mathcal{D} q(t)~\Omega^*[q(t_f)] \Omega[q(t_0)]~\exp(\frac{i}{\hbar} \int_{t_0}^{t_f} \dd{t} \left ( \frac{1}{2} m \dot{q}(t)^2 - \frac{1}{2} m \omega^2 q(t)^2 + J(t) q(t) \right))  \nonumber \\
    &= \int \mathcal{D} q(t)~\mathrm{exp}\left(\frac{i}{\hbar} \int_{t_0}^{t_f} \dd{t} \left ( \frac{1}{2} m \dot{q}(t)^2 - \frac{1}{2} m \omega^2 q(t)^2 + J(t) q(t) \right) \right. \\
    &\qquad+ \left.\frac{i}{\hbar} \frac{i m \omega}{2} (q^2(t_f) + q^2(t_0))  \right) . \nonumber
\end{align}
We dropped the overall constant in front of the ground state wave function since this will not matter for any correlation function.

The integral is Gaussian so we just have to evaluate it at the stationary point of the exponential. In other words, 
\begin{equation}
    \begin{split}
    &-m \left( \dv[2]{}{t} + \omega^2  \right) q(t) + J(t) \\
    &+ m \delta(t-t_f)[ \dot{q}(t_f) + i \omega q(t_f)] - m \delta(t-t_0)[\dot{q}(t_0) - i \omega q(t_0)] = 0.
    \end{split}
\end{equation}
By making use of the method of the Green function, the solution is 
\begin{equation}
    q[J(t)] = \frac{i}{\hbar} \int_{t_0}^{t_f} \dd{\tau} i G_0(t, \tau) J(\tau)
\end{equation}
with $iG_0(t,\tau)$ the solution of 
\begin{equation}
    \frac{im}{\hbar} \left( \dv[2]{}{t} + \omega^2 \right)~iG_0(t,\tau) = \delta(t - \tau)
    \label{eq:eomQHO}
\end{equation}
and satisfying the boundary conditions
\begin{equation}
    \dot{q}(t_f) + i \omega q(t_f) = 0, \quad \dot{q}(t_0) - i \omega q(t_0) = 0,
\end{equation}
which means $q(t)$ is actually complex.
Note that both conditions are a combination of the surface term variation and the ground state wave function. The path integral is therefore 
\begin{equation}
    \label{eq:QHOZ}
    Z[J] = \exp(-\frac{1}{2\hbar^2} \int_{t_0}^{t_f} \dd{t} \int_{t_0}^{t_f} \dd{\tau} J(t) iG_0(t,\tau) J(\tau)).
\end{equation}
Using (\ref{eq:prop}) it is easy to verify that $\expval{\mathcal{T}(\hat{q}(t)\hat{q}(t'))} = i G_0(t,t')$.

We have yet to show that the boundary conditions indeed pick out the correct contour integral when computing $i G_0(t,\tau)$. Returning to (\ref{eq:eomQHO}), we Fourier transform the equation and directly find the solution
\begin{equation}
    i G_0(t,\tau) = \frac{\hbar}{m} \oint_\mathcal{C} \frac{\dd{E}}{2\pi} \frac{i e^{-iE (t - \tau)}}{E^2 - \omega^2}.
\end{equation}
We immediately notice the two poles on the real axis $E = \pm \omega$. So, ideally we should add a small $i \eps$ to the denominator to shift these off the real axis. However, the question remains in what direction we should shift them and how we should define the contour $\mathcal{C}$. Applying the boundary condition at $t_f$ to our solution, we are essentially looking at the behaviour of 
\begin{equation}
    \dot{q}(t_f) + i \omega q(t_f) \propto \oint \frac{\dd{E}}{2\pi} \frac{E-\omega}{(E-\omega)(E+\omega)} e^{-iE(t_f - \tau)} J(\tau) = 0.
\end{equation}
This contour integral only has one pole: $E = - \omega$. There is an easy way for the contour integral to be zero: we make the sure the contour does not enclose the pole at all. Since $t_f - \tau \geq 0$, we get that for the argument of the integral to be analytic $\text{Im}~E < 0$, i.e. we need to close our contour in the lower half-plane. To not encircle the pole we thus have to shift it upwards into the upper half-plane, or equivalently we need to go under the left pole. 
Similarly, the boundary conditions at $t_0$ dictates that we should go over the right pole. Hence, together 
\begin{equation}
    i G_0(t,\tau) = \frac{\hbar}{m} \lim_{\eps \to 0^+} \oint_\mathcal{C} \frac{\dd{E}}{2\pi} \frac{i e^{-iE (t - \tau)}}{(E + \omega - i \eps)(E - \omega + i \eps)}.
\end{equation}
with $\mathcal{C}$ going under the left pole but over the right pole. This is indeed the contour that gives the Feynman propagator, as depicted in Fig.~\ref{fig: contour integral}

\begin{figure}[h!]
    \centering
    \includegraphics[width=.5\linewidth]{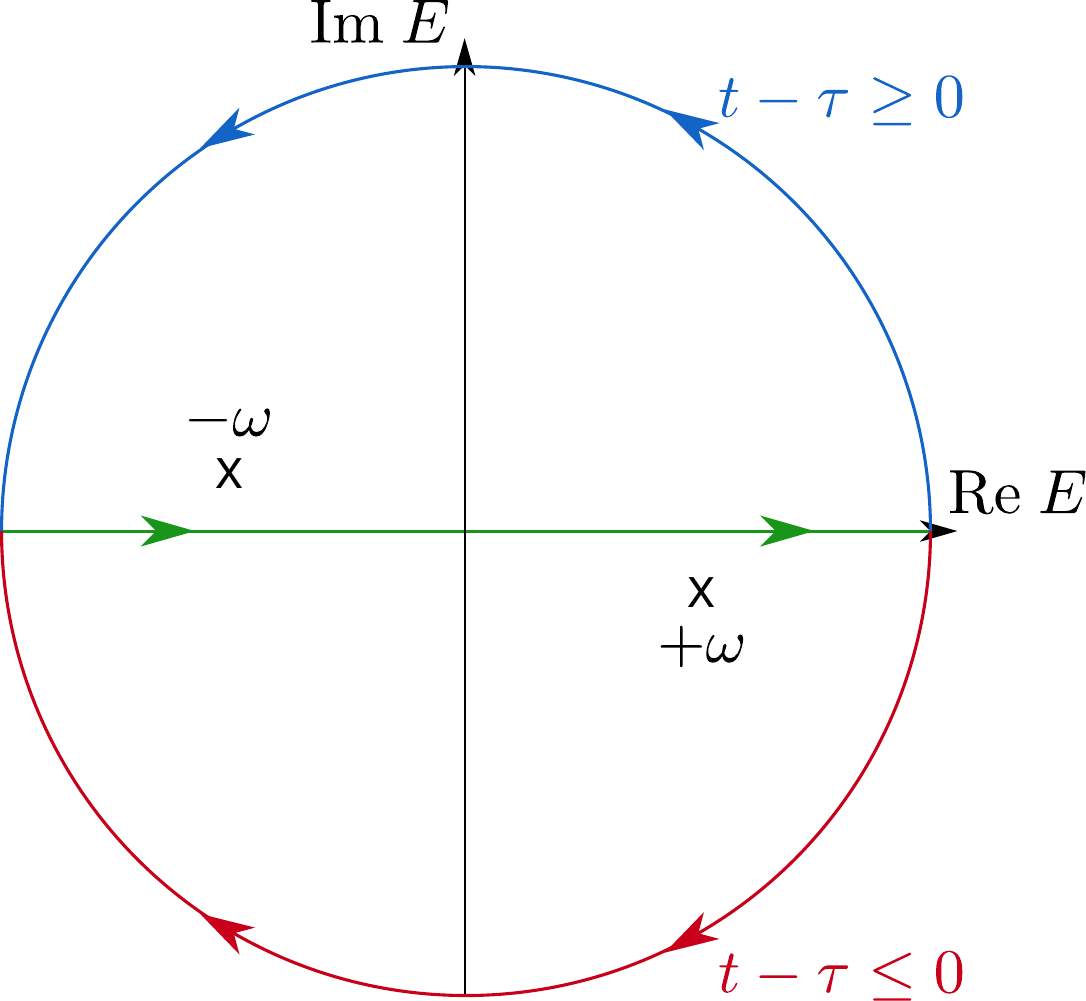}
    \caption[Contour integral for the Feynman propagator]{The contour integral in the complex plane leading to the Feynman propagator. The section along the real part goes under the left pole and over the right pole, it then subsequently 
    closes either in the upper half plane for $t - \tau \geq 0$ or the lower half plane for $t - \tau \leq 0$.}
    \label{fig: contour integral}
\end{figure}

Finally, with the contour known we can explicitly compute the contour integral. Starting with the case that $t - \tau \geq 0$ we have to close the contour in the lower half-plane by the same argument as above. Hence, the residue theorem then states that we only pick up the right pole at $E = \omega$
\begin{equation}
    i G_0(t,\tau) = -\frac{i\hbar}{m} \lim_{E \to \omega} (E-\omega) \frac{i e^{-iE(t - \tau)}}{(E- \omega)(E+\omega)} = \frac{\hbar}{2 m \omega} e^{-i \omega (t - \tau)}, \quad t - \tau > 0
\end{equation}
where we had to include an extra minus sign because we are encircling the right pole in a clockwise fashion. In a completely similar way we find for the other case that 
\begin{equation}
    i G_0(t,\tau) = \frac{\hbar}{2 m \omega} e^{i \omega (t - \tau)}, \quad t - \tau < 0.
\end{equation}
Combining these results leads to the known expression
\begin{equation}
    \label{eq:QHOPropagator}
    i G_0(t,\tau) = \frac{\hbar}{2 m \omega} e^{-i \omega \abs{t - \tau}}.
\end{equation}

\subsection{Shifting the sources instead}
\label{app:shiftedSources}

The include state dependence, let us for a moment assume that our initial state is well-described by some Gaussian. Following the procedure of including the wave function(al)s, these will show up in the path integral as if we added them to the action directly using \eqref{eq:initialMethod1}
\begin{equation}
    S[\phi] \to S[\phi] + \alpha_0 + \int \dd[4]{x} \alpha_1(x) \phi(x) + \frac{1}{2} \int \int \dd[4]{x} \dd[4]{y} \phi(x) \alpha_2(x,y) \phi(y).
\end{equation}
So, the state parameters appear as additional sources entirely localized on the initial and final time slice. In the above equation, this is left implicit in the definition of $\alpha_i$, which contain $\delta$-functions on time.

One could say that $\alpha_0$ is not important and can just be ignored in the loop expansion. Nevertheless, we will keep it here as $\alpha_0$ can vary from state to state, and therefore the total action for each sector/state can differ as well. A rudimentary explanation is that it weighs the partition function with a factor $e^{i \alpha_0}$.

How will this change the 2PI effective description of our system? We add the additional sources $J(x)$ and $R(x,y)$ as before leading to the total action
\begin{equation}
    S[\phi] + \alpha_0 + \int \dd[4]{x} (J(x)+\alpha_1(x)) \phi(x) + \frac{1}{2} \int \int \dd[4]{x} \dd[4]{y} \phi(x) (R(x,y) + \alpha_2(x,y)) \phi(y).
\end{equation}
One may interpret the above form of the action as encoding complete information on the system, including state and (fictitious) external sources information. One could pick out different state sectors by choosing different $(\alpha_0,\alpha_1,\alpha_2)$. In each sector, one could then vary the action and obtain the equations of motions for $\expval*{\phihat(x)}_\alpha, \expval*{\phihat(x) \phihat(y)}_\alpha$ which defines the solution space within that sector. 

Given this master action, how can we create the action describing the correct dynamics for quantities in that state? For this, let us recall the Legendre transformation performed to get to the quantum effective action, we have
\begin{equation}
    \Gamma[\varphi,G] = W[J,R] - \int \dd[4]{x} \fdv{W}{J(x)} J(x) -  \int \dd[4]{x} \dd[4]{y} \fdv{W}{R(x,y)} R(x,y),
\end{equation}
with the opposite transformation
\begin{equation}
    W[J,R] = \Gamma[\varphi,G] - \int \dd[4]{x} \fdv{\Gamma}{\varphi(x)} \varphi(x) -  \int \dd[4]{x} \dd[4]{y} \fdv{\Gamma}{G(x,y)} G(x,y).
\end{equation}
To let the interpretation of $\varphi$ and $G$ remain the expectation value of the 1-point and 2-point function in $\ket{J,R}$ respectively, we require
\begin{equation}
    \fdv{W}{J(x)} = \varphi(x), \quad \fdv{W}{R(x,y)} = \frac{1}{2} \left(\varphi(x) \varphi(y) + G(x,y) \right).
\end{equation}

The stationary conditions are what ultimately determines in what state the $n$-point functions are evaluated. For instance, let us recall the vacuum case
\begin{equation}
    \fdv{\Gamma}{\varphi(x)} = -J(x) - \int \dd[4]{y} R(x,y) \varphi(y), \quad \fdv{\Gamma}{G(x,y)} = - \frac{1}{2} R(x,y).
\end{equation}
Since the left hand side gives us the equation of motion for the quantities $\varphi(x)$ and $G(x,y)$, the right hand side needs to vanish if these solutions should represent the extremal points of $\Gamma$. This leads to the requirement $J = 0 = R$ and thus of $\varphi(x)$ and $G(x,y)$ as the interpretation of the 1-point and 2-point function in vacuum, after combining with the $W[J,R]$ partial derivatives which generate these functions.

Instead of requiring $J = 0 =R$, to go away from the vacuum we require them to take the particular values of the state of interest in a way that the interpretation of the extremal points is still valid. Therefore,
\begin{equation}
    \begin{split}
    \fdv{\Gamma}{\varphi(x)} &= -(J(x) + \alpha_1(x)) - \int \dd[4]{y} (R(x,y) + \alpha_2(x,y)) \varphi(y), \\
    \fdv{\Gamma}{G(x,y)} &= - \frac{1}{2} (R(x,y) + \alpha_2(x,y)).
    \end{split}
\end{equation}
Extremisation then requires that $J(x) = - \alpha_1(x)$ and $R(x,y) = - \alpha_2(x,y)$ instead of picking out the vacuum state. This would lead to the inverse Legendre transformation
\begin{align}
    W[J,R] = \Gamma[\varphi,G] &+ \int \dd[4]{x} (J(x) + \alpha_1(x)) \varphi(x) \nonumber \\
    &+ \frac{1}{2} \int \dd[4]{x} \dd[4]{y} (R(x,y) + \alpha_2(x,y)) (\varphi(x) \varphi(y) +G(x,y)).
\end{align}
The forward Legendre transformation is then characterised by 
\begin{equation}
    \fdv{W}{J(x)} = \varphi(x), \quad \fdv{W}{R(x,y)} = \frac{1}{2} (\varphi(x) \varphi(y) + G(x,y)),
\end{equation}
which are the same as before such that the interpretation remains unchanged, just as we wanted. 

Then the forward Legendre transformation takes the form
\begin{equation}
    \label{eq:sourceLegendre}
    \begin{split}
    \Gamma[\varphi,G] &= W[J,R] - \int \dd[4]{x} (J(x) + \alpha_1(x)) \varphi(x) \\ 
    &\quad - \frac{1}{2}  \int \dd[4]{x} \dd[4]{y} \varphi(x) (R(x,y) + \alpha_2(x,y)) \varphi(y) \\ 
    &\quad - \frac{1}{2}  \int \dd[4]{x} \dd[4]{y} G(x,y) (R(x,y) + \alpha_2(x,y)).
    \end{split}
\end{equation}

The resulting two Legendre transformations make the following fact, also used in \cite{Berges:2004pu,Berges:2004yj}, apparent: one can define new sources
\begin{equation}
    \tilde{J}(x) := J(x) + \alpha_1(x), \quad \tilde{R}(x,y) := R(x,y) + \alpha_2(x,y),
\end{equation}
and apply the usual transformations for the vacuum case with the sources $\tilde{J}(x)$ and $\tilde{R}(x,y)$ instead. The stationarity conditions would then lead to taking the vacuum $\tilde{J} = 0 = \tilde{R}$, which is  just the previous statement that $J = - \alpha_1$ and $R = - \alpha_2$.

An instructive example to work out these ideas in is the quantum harmonic oscillator specified by \eqref{eq:QHO}.
In this action the state dependence is implicit: one would determine the equation of motion, solve them, and then impose initial values to pick out a unique solution.

We can also write down the action in an explicit state dependent form, e.g. we can restrict to the space of semiclassical states known as coherent states \eqref{eq:berryWavefunc}.\footnote{Technically, 
the procedure of state dependence extends to all states. Nevertheless, in the end we want to expand in the $\hbar \to 0$ limit so it is better that our choice of states reflects this idea. 
Energy eigenstates for instance would not work since they vanish in this limit, except for the ground state. In fact, coherent states have their own variational/path integral formulation, explained in the review \cite{RevModPhys.62.867}.}  
We choose the parametrisation
\begin{equation}
    \Psi(q) = \left(\frac{m \omega}{\pi}\right)^{1/4} e^{- \frac{m \omega}{2} (q - q_0)^2 + \frac{i}{\hbar} p_0  q}.
    \label{eq:coherentState}
\end{equation}

We can use these wave functions as input for (\ref{eq:generalPI}) to obtain the state-dependent partition function
\begin{align}
    Z_\Psi = \int \mathcal{D}q(t)~\Psi[q(t_f)]^* \Psi[q(t_i)] e^{i S[q(t),\dot{q}(t)]} =  \int \mathcal{D}q(t)~e^{i S_\Psi[q(t),\dot{q}(t)]},
    \label{eq:coherentPI}
\end{align}
where we defined the state-dependent action as 
\begin{equation}
    \begin{split}
            S_\Psi[q(t),\dot{q}(t)] &= S[q(t),\dot{q}(t)] + \frac{1}{2} i m \omega(q^2(t_i) - q^2(t_f))  \\
        &\hspace{1pt} - (p_f + i m \omega q_f) q(t_f) + (p_i - i m \omega q_i) q(t_i).
    \label{eq:coherentAction}
    \end{split}
\end{equation}
The second term on the first line is the same contribution stemming from purely the ground state. The two source terms on the second line is hence what differentiates 
the different coherent states. 

From our discussion around (\ref{eq:initialMethod1}), this is a situation with $\alpha_{i \geq 3} = 0$ such that the resulting effective action will look similar 
to the ground state case but with shifted sources. It is instructive to work this out via shifting the sources and comparing with the literature. For this purpose, we define a new source term 
\begin{equation}
    \tilde{J}(t) := J(t) - 2 \delta(t-t_f)(p_f + i m \omega q_f) + 2 \delta(t-t_i)(p_i - i m \omega q_i) \equiv J(t) - j(t).
    \label{eq:coherentSource}
\end{equation}
After adding a linear source term to (\ref{eq:coherentPI}) and performing the shift, what remains is the usual path integral of the oscillator with a source term. This can be readily solved as \eqref{eq:QHOZ} 
\begin{equation}
    Z_\Psi[\tilde{J}] = \exp(-\frac{1}{2} \int_{t_i}^{t_f} \dd{t} \dd{t'} \tilde{J}(t) i G_0(t-t') \tilde{J}(t')), 
    \label{eq:QHOPI}
\end{equation}
with $i G_0(t-t')$ the Feynman propagator associated to the ground state \eqref{eq:QHOPropagator}. This is indeed of the same form as purely the ground state path integral as to what we alluded to before. 
Likewise, this partition function is the generating functional for transition amplitudes between coherent states 
\begin{equation}
    \mel{\Psi_f}{\mathcal{T}(\hat{q}(t_1)...\hat{q}(t_n))}{\Psi_i} = (-i)^n \frac{1}{Z_\Psi[j]} \left( \frac{\delta^n}{\delta \tilde{J}(t_1) ... \delta \tilde{J}(t_n)} Z_\Psi[\tilde{J}] \right) \eval_{\tilde{J} = -j}.
\end{equation}
Notice how each functional derivation will lead to an integral which will ultimately get `eliminated' by the $\delta$-function in $j(t)$ (\ref{eq:coherentSource}). 
We easily find the 1-point function as 
\begin{equation}
    \mel{\Psi_f}{\hat{q}(t_1)}{\Psi_i} = -i (p_f + i m \omega q_f) i G_0(t_1 - t_f) + i (p_i - i m \omega q_i) i G_0(t_1 - t_i),
\end{equation}
from which also the 2-point function readily follows via 
\begin{equation}
    \mel{\Psi_f}{\mathcal{T}(\hat{q}(t_1) \hat{q}(t_2))}{\Psi_i} = i G_0(t_1 - t_2) + \mel{\Psi_f}{\hat{q}(t_1)}{\Psi_i} \mel{\Psi_f}{\hat{q}(t_2)}{\Psi_i}.
    \label{eq:coherentProp}
\end{equation}
The second term can be seen as the purely state-dependent part and vanishes when considering the ground state only. These results agree with \cite{Klauder2011, Blasone:2018rgx}.

\section{Initial conditions from the coincidence limit}
\label{app:initial}

To compute the initial conditions for the mean field of the system discussed in Sect.~\ref{sect:variational}, we go back to its definition through the Legendre transformation \eqref{eq:LegendreRelation}
\begin{equation}
    q_a(t) = \fdv{W}{J_a(t)},
\end{equation}
or essentially we are computing one-point functions like 
\begin{equation}
    \Tr(\hat{q}_a(t) e^{i \hat{H} t_0} \rho  e^{-i \hat{H} t_0}) \equiv \Tr(\hat{q}_a(t) \rho(t_0)) = -i\fdv{Z_\mathcal{C}[J]}{J_a(t)} \eval_{J_1=J_2=0},
\end{equation}
where $Z_\mathcal{C}[J]$ is the SK path integral \eqref{eq:SKZJ}. In particular, for $t = t_0$ and splitting the path integral along the forward and backward branch, i.e.~
\begin{equation}
    Z_\mathcal{C}[J] = Z[q_1^0,q_f|J_1] Z^*[q_2^0,q_f|J_2],
\end{equation}
one has
\begin{equation}
    -i\fdv{J_1(t_0)} Z_\mathcal{C}[J] = -i\int \dd{q_f} \dd{q_1^0} \dd{q_2^0} \rho(q_1^0,q_2^0) \fdv{Z[q_1^0,q_f|J_q]}{J^1(t_0)} Z^*[q_2^0,q_f|J_2],
\end{equation}
where $\rho(q_1^0,q_2^0)$ is the most general form for the Gaussian initial density matrix \eqref{eq:rhoGaussian}.
Further manipulations lead to 
\begin{equation}
    \begin{split}
    ... &= \int \dd{q_f} \dd{q_1^0} \dd{q_2^0} \rho(q_1^0,q_2^0) \int_{q_1(t_0) = q_1^0}^{q_1(t_f) = q_f} \mathcal{D}'q_1(t)~q_1(t_0) e^{iS[q_1] + i \cdot J_1 \cdot q_1} Z^*[q_2^0,q_f|J_2]  \\
    &= \int \dd{q_f} \dd{q_1^0} \dd{q_2^0}  \rho(q_1^0,q_2^0) q_1^0 Z[q_1^0,q_f|J_1] Z^*[q_2^0,q_f|J_2]  \\
    &= \int \dd{q_f} \dd{q_1^0} \dd{q_2^0} \mel{q_1^0}{\rho}{q_2^0} q_1^0 \mel{q_f}{\hat{U}_{J_+}(t_f-t_0)}{q_1^0} \mel{q_2^0}{\hat{U}_{J_2}(t_0-t_f)}{q_f} \\
    &= \int \dd{q_1^0} q_1^0 \expval{\rho \hat{U}_{J_2}(t_0-t_f) \hat{U}_{J_1}(t_f-t_0)}{q_1^0} \\
    &\stackrel{J_1 \to J_2}{=} \int \dd{q_1^0} q_1^0 \expval{\rho}{q_1^0} = q^0.
    \end{split}
\end{equation}
For these manipulations we utilised two things: in the restricted path integral we set $q_1(t_0)$ equal to its boundary value $q_1^0$ due to the restriction on the path integral, note that $\dd q_1^0$ is not part of the measure $\mathcal{D}'q$ \eqref{eq:wiener}. Secondly, we used that the matrix elements of the evolution operator for the $J$-sourced Hamiltonian are
\begin{equation}
    Z[q_a^0,q_f|J_a] = \mel{q_f}{\hat{U}_{J_a}(t_f-t_0)}{q_a^0},
\end{equation}
and that this sourced evolution operator is still unitary. Remark that the final result is only in the coincidence limit $J_1=J_2$ such that the product of the unitaries reduces to the identity \eqref{eq:1PIcoincidence}.

Repeating this calculation for $q_2(t_0)$ instead by acting on $Z^*$, one finds 
\begin{equation}
    \label{eq:initialq}
    i\fdv{J_2(t_0)} Z_\mathcal{C}[J_1,J_2] |_{J_1 = J_2} = q_0.
\end{equation}
Note the additional minus sign because $J_2$ is inserted on the backwards branch.

Let us do the same for the 2-point function, we have 
\begin{equation}
    G_{ab}(t,t') = 2 \fdv{W}{R_{ab}(t,t')} - q_a(t)q_b(t').
\end{equation}
So, in particular 
\begin{equation}
    G_{ab}(t_0,t_0) \stackrel{J_1 \to J_2}{=} 2 \fdv{W}{R_{ab}(t_0,t'_0)}\eval_{J_1 = J_2} - q_0^2.
\end{equation}
So, we compute for instance using \eqref{eq:SKZR}
\begin{equation}
    \begin{split}
    -2i&\fdv{{R_{11}(t_0,t_0)}}Z_\mathcal{C}[J,R]  \\
    &= \int \dd{q_1^0} \dd{q_2^0} \rho(q_1^0,q_2^0) \int_{q(t_0^1) = q_1^0}^{q(t_0^2) = q_2^0} \mathcal{D}'q(t)~ q_1(t_0) q_1(t_0) e^{iS_\mathcal{C}[q] + i J \cdot q + \frac{i}{2} q \cdot R \cdot q}  \\
    &= \int \dd{q_1^0} \dd{q_2^0} (q_1^0)^2\rho(q_1^0,q_2^0) \mel{q_2^0}{\hat{U}_{J,R}(t_0^2 - t_0^1)}{q_1^0}  \\
    &= \int \dd{q_1^0} (q_1^0)^2 \expval{\rho \hat{U}_{J,R}(t_0^2 - t_0^1)}{q_1^0} \to q_0^2.
    \end{split}
\end{equation}
The path integral can in this case not be split into a separate one for the forward branch and one for the backwards branch due to the bilocal source $R_{ab}$ creating couplings between both. Nevertheless, the coincidence limit such that \eqref{eq:2PIcoinc} holds was defined in Sect.~\ref{sect:2PIcoinc}.


\bibliographystyle{utphys}
\bibliography{bibliography}

\addcontentsline{toc}{chapter}{Bibliography}

\end{document}